\documentclass[10pt,b5paper, twoside,openany]{book}
\usepackage{newtxtext}

\usepackage[PetersLenny]{fncychap}
\usepackage{fancyhdr}
\usepackage[colorlinks=true,linkcolor=blue]{hyperref}
\usepackage[utf8]{inputenc}
\usepackage[T1]{fontenc} 
\usepackage{graphicx} 
\usepackage{color} 
\usepackage{amsmath,amssymb, amsfonts, stmaryrd,amsthm, amscd,color,enumerate,eucal,latexsym,mathrsfs,mathtools,cancel,tikz} 
\usepackage{multicol}
\usepackage{accents}
\usepackage{tocbibind}
\usepackage{braket}
\usepackage{epigraph}
\usepackage{listings} 
\usepackage{booktabs} 
\usepackage{xspace} 
\usepackage{tabularx}
\usepackage{slashed}
\usepackage[printonlyused,withpage]{acronym} 
\usepackage{rotating} 
\usepackage{microtype} 
\usepackage{amsmath}
\usepackage{amssymb}
\usepackage{amsthm}
\usepackage{amsmath}
\DeclareFontFamily{U}{mathx}{\hyphenchar\font45}
\DeclareFontShape{U}{mathx}{m}{n}{<-> mathx10}{}
\DeclareSymbolFont{mathx}{U}{mathx}{m}{n}
\DeclareMathAccent{\widecheck}{0}{mathx}{"71}
\usepackage{mathrsfs}
\usepackage{enumitem}
\usepackage{tikz-cd}
\usepackage{wrapfig}
\usepackage{dsfont}
\usepackage{lipsum}
\usepackage{longtable}
\usepackage{siunitx}
\usepackage{subfiles}
\usepackage{pifont}
\graphicspath{{images/}{../images/}}
\usepackage{epsfig, hieroglf, protosem}  
\usepackage{simpler-wick, bm}

\newcommand{\wickk}[1]{:\!{#1}\!:}
\usepackage{verbatim}
\usepackage{hyperref}
\usepackage[all,cmtip]{xy}
\usetikzlibrary{matrix,calc}
\usepackage[most]{tcolorbox}

\usepackage[toc,page]{appendix}

\usepackage{twemojis}
\usepackage[geometry, clock, weather, alpine, misc, electronic]{ifsym}
\usepackage[
    backend=bibtex,
    style=phys,
    citestyle=alphabetic,
    bibstyle=alphabetic,
    sorting=nyt,
    labelalpha,
    minalphanames=3,
    useprefix
]{biblatex}

\usepackage{lmodern} 

\newcommand{\mcN}{\mathcal{N}}

\definecolor{amber}{rgb}{1.0, 0.49, 0.0}

\newcommand{\bigslant}[2]{{\raisebox{.2em}{$#1$}\left/\raisebox{-.2em}{$#2$}\right.}}
\def\mcG{{\mathcal{G}}}

\def\mcL{{\mathcal{L}}}
\def\bC{{\mathbb{C}}}
\def\bH{{\mathbb{H}}}
\def\bR{{\mathbb{R}}}

\newcommand{\mcM}{\mathcal{M}}

\newcommand{\Loc}{\boldsymbol{\mathrm{Loc}}}
\newcommand{\Vect}{\boldsymbol{\mathrm{Vec}}}

\newcommand{\Obj}{\mathrm{Obj}}
\newcommand{\Hom}{\mathrm{Hom}}

\newcommand{\Dfun}{\mathfrak{D}}
\newcommand{\Floc}{\mathfrak{F}_{\mathrm{loc}}}
\newcommand{\Cfun}{\mathfrak{C}}

\usepackage[top=2cm,bottom=2cm,headsep=10pt,inner=2cm,outer=2cm, b5paper]{geometry}

\usepackage{afterpage}

\newcommand\blankpage{%
	\null
	\thispagestyle{empty}%
	\newpage}

\renewcommand{\chaptermark}[1]{%
	\markboth{#1}{}}
\definecolor{amaranth}{rgb}{0.9, 0.17, 0.31}
\definecolor{bostonred}{rgb}{.8,0,0}
\hypersetup{colorlinks, breaklinks, linkcolor=bostonred,citecolor=bostonred,filecolor=black,urlcolor=bostonred} 

\makeatletter
\renewcommand{\fnum@figure}{\textsc{\figurename~\thefigure}} 
\makeatother

\def\mcM{{\mathcal{M}}}

\newtheoremstyle{classicthm}
{12pt}
{12pt}
{\slshape}
{}
{\bfseries}
{.}
{.5em}
{}

\swapnumbers
\theoremstyle{classicthm}

\newtheorem{theoremd}{Theorem}[section]
\newenvironment{theorem}{\begin{theoremd}}{ \end{theoremd}}

\newtheorem{cord}[theoremd]{Corollary}

\newtheorem{assumption}{Assumption}[section]

\newtheorem{*cor}[theoremd]{$^*$Corollary}
\newtheorem{**cor}[theoremd]{$^{**}$Corollary}
\newtheorem{lemd}[theoremd]{Lemma}

\newtheorem{*lemd}[theoremd]{$^*$Lemma}
\newenvironment{*lem}{\begin{*lemd}}{ \end{*lemd}}

\newtheorem{propd}[theoremd]{Proposition}

\newtheorem{*propd}[theoremd]{$^*$Proposition}
\newenvironment{*prop}{\begin{*propd}}{ \end{*propd}}
\newtheorem{**prop}[theoremd]{$^{**}$Proposition}

\newtheorem{axiom*}{Axiom}

\newtheorem{definitiond}[theoremd]{Definition}
\tcolorboxenvironment{definitiond}{%
    enhanced,
    breakable,
    colback=blue!3,
    colframe=bostonred,
    boxrule=0.6pt,
    arc=1.5pt,
    left=6pt,
    right=6pt,
    top=6pt,
    bottom=6pt,
    before skip=12pt,
    after skip=12pt
}
\newenvironment{definition}{\begin{definitiond}}{\end{definitiond}}

\newtheorem{*definitiond}[theoremd]{$^*$Definition}
\tcolorboxenvironment{*definitiond}{%
    enhanced,
    breakable,
    colback=blue!3,
    colframe=bostonred,
    boxrule=0.6pt,
    arc=1.5pt,
    left=6pt,
    right=6pt,
    top=6pt,
    bottom=6pt,
    before skip=12pt,
    after skip=12pt
}
\newenvironment{*definition}{\begin{*definitiond}}{\end{*definitiond}}

\newtheorem{notation*}{Notation}
\newtheorem{notation}[theoremd]{Convention}

\newtheorem{remark*}{Remark}
\newtheorem{remark}[theoremd]{Remark}

\theoremstyle{definition}
\newtheorem{ossd}[theoremd]{Observation}
\newenvironment{oss}{\begin{ossd}}{ \end{ossd}}
\newtheorem{exercised}[theoremd]{Exercise}

\newenvironment{esercise*}{\begin{exercised}}{\end{exercised}}
\newtheorem{*oss}[theoremd]{$^*$Observation}
\newenvironment{*comment}{\begin{*oss}}{ \end{*oss}}
\newenvironment{comment*}{\begin{oss}}{ \end{oss}}
\newtheorem{exampled}[theoremd]{Example}
\newenvironment{example}{\begin{exampled}}{
	\end{exampled}}
	\newtheorem{*exampled}[theoremd]{$^*$Example}
	\newenvironment{*example}{\begin{*exampled}}{	\end{*exampled}}
	\newtheorem{remd}[theoremd]{Remark} 
	
	\newtheorem{noted}{Note}[theoremd] 

	\usepackage{tikz}
	\usetikzlibrary{calc}
	\usepackage{pgfplots}
	\usepackage{tikz-3dplot}
	\usetikzlibrary{decorations.markings}
	\usetikzlibrary{shapes,arrows}

	\usetikzlibrary{shadings, calc, decorations.markings}
	\tikzset{->-/.style={decoration={
				markings,
				mark=at position #1 with {\arrow{>}}},postaction={decorate}},
		->-/.default=0.5,
	}

	\def\XXint#1#2#3{{\setbox0=\hbox{$#1{#2#3}{\int}$} 
			\vcenter{\hbox{$#2#3$}}\kern-.5\wd0}}

	\renewcommand{\hat}[1]{\widehat{#1}}
	\renewcommand{\theta}{\vartheta}
	\renewcommand{\epsilon}{\varepsilon}

			\lstnewenvironment{pseudoc}{\lstset{frame=lines,language=C,mathescape=true}}{}
			\lstnewenvironment{logs}{\lstset{frame=lines,basicstyle=\footnotesize\ttfamily,numbers=none}}{}
			\lstnewenvironment{cc}{\lstset{frame=lines,language=C}}{}
			\lstnewenvironment{c64}{\lstset{backgroundcolor=\color{c64},basewidth=0.65em,basicstyle=\commodoreface\color{c64light},numbers=none,framerule=10pt,rulecolor=\color{c64light},frame=tb,framexbottommargin=30pt}}{}
			\lstnewenvironment{html}{\lstset{frame=lines,language=html,numbers=none}}{}
			\lstnewenvironment{pseudo}{\lstset{frame=lines,mathescape=true,morekeywords={learn_string_domain, save_model}}}{}
			\lstnewenvironment{pseudoctiny}{\lstset{language=C,mathescape=true,basicstyle=\tiny\sffamily}}{}
			\lstnewenvironment{cctiny}{\lstset{language=C,basicstyle=\tiny\sffamily}}{}
			\lstnewenvironment{pseudotiny}{\lstset{mathescape=true,basicstyle=\tiny\sffamily}}{}

\begin{document}
\begin{titlepage}
	\centering
\includegraphics[width=0.2\textwidth]{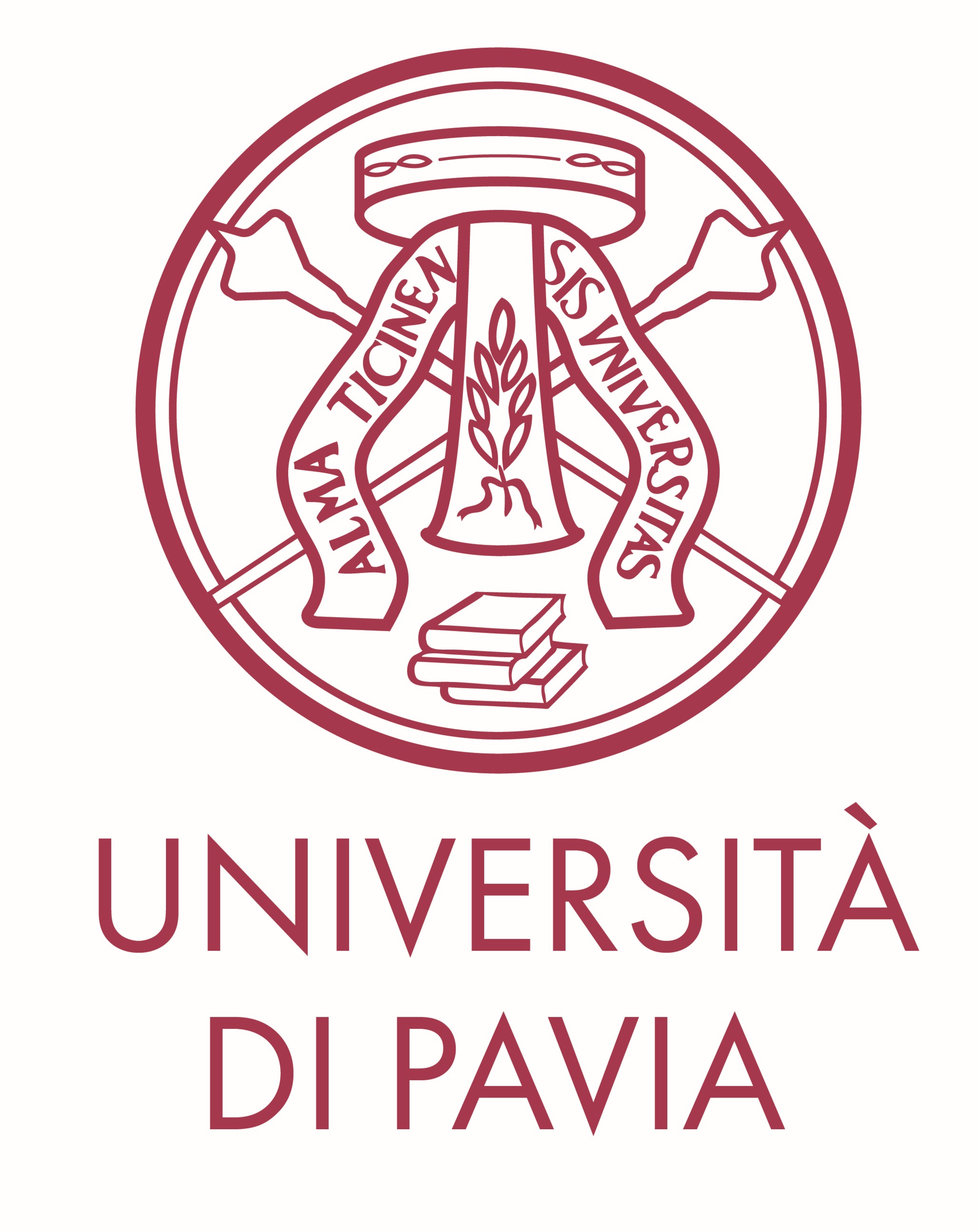}\par\vspace{0.5cm}
	Universit\`a degli Studi di Pavia\par
	\vspace{0.1cm}
	{\scshape \textit{Department of Physics}\par
		\vspace{0.2cm}
		DOTTORATO DI RICERCA IN FISICA - XXXIX CICLO}\par
	\vspace{0.2cm}
	\rule{14cm}{0.1pt}
	
\vspace{0.5cm}
	{\huge Perturbatively Interacting Algebraic Quantum Field Theory on Globally Hyperbolic Spacetimes and its Interplay with Timelike Boundaries \par}
	\vspace{1.0cm}

	\Large{\textbf{Beatrice Costeri}}

	\vspace{1cm}
	\begin{center}
	    Submitted to the Graduate School of Physics in partial \\ fulfilment of the requirements for the degree of \\ \emph{Dottore di Ricerca in Fisica} \\
        \emph{Doctor of Philosophy in Physics} \\
        at the \\
        University of Pavia
	\end{center}
    \vspace{1cm}
		Supervisor:\\
		\textbf{Prof. Claudio Dappiaggi}\\[.3cm] 
        Co-supervisor: \\
        \textbf{Prof. Paolo Rinaldi}\\
     [.3cm]

\end{titlepage}
   
   \blankpage
   
 \cleardoublepage
\thispagestyle{empty}
\vspace*{\stretch{1}}
\begin{flushright}
\itshape A mamma e papà \\
A nonna Rita \\
\end{flushright}
\vspace{2cm}
\begin{flushright}
    MATHEMATICS \emph{The synthesis of the calculus of $n$-variables and of $n$-dimensional geometry is the basis of what Seldon once called "my little algebra of humanity"...}\\
--- ENCYCLOPEDIA GALACTICA
\end{flushright}
\vspace{\stretch{2}}
\blankpage

\newenvironment{myabstract}
  {\null\vfill
   \begin{center}
   \textbf{Abstract}
   \end{center}
   \par\medskip\noindent}
  {\par\vfill\null}

\begin{myabstract}
This thesis investigates the algebraic approach to quantum field theory in two complementary settings: free scalar fields on spacetimes with timelike boundary, subject to suitable boundary conditions, and self-interacting scalar fields on globally hyperbolic backgrounds with empty boundary. After recalling the geometric and analytic tools needed throughout the work, Chapters \ref{chapter2} and \ref{chapter3} are devoted to the construction of fundamental solutions and Hadamard states for a real scalar field, first on $d$-dimensional half-Minkowski spacetime and then on a standard static globally hyperbolic spacetime with timelike boundary. Starting from the classical theory, we construct the advanced and retarded propagators for the Klein-Gordon operator with Robin boundary conditions. In the limiting cases of Dirichlet and Neumann conditions, the method of images gives an explicit description of the propagators. For general static Robin conditions, however, the structure of the fundamental solutions and their causal support properties are more subtle. The construction developed in the thesis is complementary to the spectral approach of Dappiaggi, Drago and Ferreira in \cite{Dappiaggi-Drago_2019}, since it yields explicit formulae from which the singular structure of the relevant distributions can be analysed directly. The main results are a Radzikowski-type characterization of the Hadamard condition adapted to this boundary setting, including the equivalence between local Hadamard form and global microlocal spectrum condition, and the derivation of an explicit local Hadamard form for the two-point function.
The final chapter studies the stress-energy tensor of a real scalar field with cubic or quartic self-interaction on boundaryless backgrounds. The aim is to identify sufficient conditions on the renormalization freedoms which ensure the conservation of the Wick-ordered quantum stress-energy tensor. Building on Moretti’s construction for the free theory \cite{Moretti_2000}, we show that one can add to the classical stress-energy tensor a term proportional to the interacting equation of motion. This term vanishes on shell at the classical level, but contributes non-trivially after quantization and can be used to restore the conservation law perturbatively. This provides a complementary route to the conservation results of Hollands and Wald \cite{HollandsWald2005}, adapted to the class of interacting models considered here. In the conformal quartic case on four-dimensional Minkowski spacetime, we also compute the corresponding trace anomaly, thereby making explicit how the anomaly is affected by the interacting dynamics.
\end{myabstract}

   	\noindent 
   	
   	\hfill
 
   	\noindent 

\blankpage

    \frontmatter
    \tableofcontents
    
    \blankpage
    \blankpage

\chapter{Acknowledgements}

\begin{flushright}
    \emph{``I will not say: do not weep; for not all tears are an evil.''}\\
-- Gandalf The White, The Return of the King. 
\end{flushright}

\vskip .2cm 

I would like to sincerely thank the referees of this thesis, Felix Finster and Vincenzo Morinelli, for the time and attention they devoted to my work and, perhaps most importantly, for their patience in making their way through nearly three hundred pages.

With regard to institutional support, I gratefully acknowledge the University of Pavia and the INFN -- Sezione di Pavia for the financial support provided throughout my doctoral studies. I am also grateful to the Gruppo Nazionale di Fisica Matematica (GNFM), part of INdAM, and in particular to the “Progetto Giovani 2025”, carried out in collaboration with Simone Murro at the University of Genoa. I further acknowledge the financial support provided through the “Bando Cassini Junior 2025”, which gave me the opportunity, for the first time, to take the lead in organizing a scientific conference and, in doing so, to further develop my organizational and communication skills. In this regard, I owe special thanks to my former college, Collegio Ghislieri, and to everyone involved in making the event possible, particularly for generously providing the venue and supporting its organization. Finally, I am grateful to the COST Action programme for the travel grant that supported my Short-Term Scientific Mission to York.

I would also like to express my non-convergent gratitude, not even in the weak-$\ast$ topology, to my supervisors, Claudio Dappiaggi and Paolo Rinaldi, for their guidance and support throughout these years. In particular, I am deeply grateful to Claudio for his constant encouragement in pursuing my goals, even when the way forward was far from clear and success seemed anything but guaranteed.

My sincere thanks also go to Gandalf Lechner, not only for the remarkable amount of time and support he devoted to helping me prepare postdoctoral applications throughout the summer, but also for the many valuable scientific exchanges we shared during my stay in Erlangen. Above all, I am deeply grateful to him for agreeing to act as my advisor should these applications be successful.

I am extremely grateful to all my scientific collaborators, listed here in alphabetical order and emphatically not in order of importance: Alberto Bonicelli, Michele Goi, Benito Juárez-Aubry, Simone Murro, Gabriel Schmid, and Raman Deep Singh. I am equally grateful to the many members of the Mathematical Physics community with whom I have had the pleasure of sharing stimulating discussions, ideas, and, occasionally, the less glamorous realities of academic life.

A special place in these acknowledgements belongs to the research groups based in Pavia, Genoa, Trento, and York. Even if what follows may appear to be a gratuitously long list of names, I would nevertheless like to mention each of them here. In Pavia, in addition to my supervisors and Raman, I would particularly like to thank Andrea Parpinel; in Genoa, Nicolò Drago, Pietro Falzoni, and Nicola Pinamonti; in Trento, Carmine De Rosa, Paolo Meda, Valter Moretti, and Lorenzo Pettinari; and in York, Stefano Galanda, Kasia Rejzner, and Filippo Nava. I never expected to encounter such cohesive and welcoming groups, and I am deeply grateful for the many occasions on which they made me feel completely at home, both scientifically and personally.

My sincere thanks go especially to Kasia Rejzner for her generosity with her time, her support, and, most notably, for uploading one of my reference letters at 1 a.m., an act of academic generosity that deserves to be permanently recorded.

\vskip .1cm

Although they do not strictly belong to the Mathematical Physics group, I would also like to acknowledge Giacomo Guarnieri and Giulia Mancini, whose guidance, advice, and support have been invaluable throughout these years. More than that, they are two people on whom I know I can always rely.

  \setcounter{page}{1}
  
     \pagestyle{fancy}
     \fancyhf{}
     \fancyhead[LE,RO]{\chaptermark \ INTRODUCTION}
     \fancyfoot[LE,RO]{\thepage}

     
    \chapter{Introduction}
\label{introduction}

\begin{flushright}
\emph{``If there is a sense of reality, then there must also be something we can call a sense of possibility.''}\\
--- Robert Musil, \emph{The Man Without Qualities}
\end{flushright} 

\begin{flushright}
\emph{``The world was to me a secret which I desired to devine.''}\\
--- Mary Shelley, \emph{Frankenstein}
\end{flushright}

\vspace{.2cm}

\noindent The aim of this introductory chapter is to outline the motivations and guiding ideas underlying my doctoral research, while providing a concise overview of the results presented in this thesis. My Ph.D. project investigates the interplay between the perturbative algebraic approach to quantum field theory on curved spacetimes, field interactions, and boundary effects. To make the following discussion both comprehensive and as self-contained as possible, I will first review the state of the art, referring throughout to the relevant literature. This will provide the necessary context for presenting the results obtained during my doctoral studies. 

\vspace{.2cm}

Quantum fields constitute the fundamental building blocks of our current description of matter and its interactions. Their mathematical formulation starts from an underlying classical field theory, whose configurations are described by real- or complex-valued functions on spacetime or, more generally, by sections of suitable vector bundles when additional geometric or internal degrees of freedom, such as spin or gauge degrees of freedom, are present \cite{Rejzner_2016}. In a free theory, the dynamics is governed by a linear partial differential equation, usually obtained from an action principle; configurations satisfying this equation are said to be \emph{on shell}. For a second-order hyperbolic equation, such as the Klein-Gordon equation described below, a well-posed dynamical problem requires the specification of suitable initial data on a Cauchy hypersurface and, when the underlying spacetime has a boundary, of appropriate boundary conditions. Upon quantization, classical fields give rise, in a given representation, to operator-valued distributions known as \emph{quantum fields}. Accordingly, the quantum field is defined through its action on compactly supported test functions or test sections, rather than as an operator assigned to each spacetime point. For free fields on Minkowski spacetime, Poincaré invariance together with the positive-energy condition singles out the standard vacuum state, whose GNS representation yields the familiar Fock-space construction and the associated particle interpretation \cite{Wald_1994, Fewster-Rejzner_2019, Birrell_Davies_1982}.  On a generic curved spacetime, however, no comparable canonical choice of state, representation, or particle notion is available. The prototypical example of Minkowski spacetime is therefore inadequate whenever spacetime curvature has a non-negligible effect on the propagation and quantum behaviour of matter fields. This motivates the study of quantum field theory on curved backgrounds, in which the spacetime geometry is treated classically while matter fields are quantized. Hawking radiation in black-hole spacetimes and cosmological particle creation in expanding universes are among the most prominent consequences of this interplay \cite{Wald_1984}. Most notably, the absence of preferred global structures on curved spacetimes calls for a formulation of quantum field theory based instead on local and covariant principles. Such a formulation is provided by algebraic quantum field theory (AQFT), whose foundations were laid in the early 1960s by Haag and Kastler in their seminal work \cite{HaagKastler1964}. Since then, the algebraic approach has gained increasing prominence within the mathematical physics community concerned with the rigorous formulation of quantum field theories on curved backgrounds. At the heart of this framework lies the idea of avoiding the selection of a particular Hilbert-space representation from the outset and instead encoding observables, together with their localisation properties, in an abstract algebraic structure. Its emphasis on locality makes it particularly well suited to describe quantum fields on curved backgrounds, providing at the same time the conceptual and mathematical foundations for the perturbative construction of interacting theories. In this regard, \emph{microlocal analysis} provides an essential set of tools for characterising and controlling the singular structure of propagators and correlation functions through their wave-front sets. It thereby plays a central rôle both in the formulation of physically admissible states, through the microlocal spectrum condition, and in the construction of local quantum observables, as discussed below \cite{Radzikowski_1996, brunetti}. Moreover, it is worth stressing that the algebraic approach is sufficiently flexible to accommodate non-trivial geometric settings while remaining amenable to explicit computations. Its formulation can be organised into two main steps.

The first step calls for the identification of a unital $C^*$-algebra $\mathcal{A}_{\mathrm{cl}}$, defined independently of any particular Hilbert-space representation, whose elements are the physical observables of the system. These include, for instance, the improved stress-energy tensor (SET), \textit{i.e.}, a fundamental local observable encoding the energy and momentum densities, stresses, and energy fluxes associated with the underlying classical field, see Chapter \ref{Chapter 4}. The classical algebra $\mathcal{A}_{\mathrm{cl}}$ is moreover endowed with a pointwise product $\cdot$ and an involution $\ast$, defined by complex conjugation of functionals. This involutive structure singles out real observables as the self-adjoint elements of the algebra. One may further associate to each suitable spacetime region a \emph{local algebra} generated by observables supported within that region. In this way, the causal and geometric structure of spacetime is reflected algebraically through properties such as locality, which constrains observables associated with causally disjoint regions, and covariance, which governs the behaviour of the algebras under admissible spacetime transformations. The classical dynamics enters this construction through the \emph{space of solutions} to the equation of motion. For a real scalar field on a globally hyperbolic spacetime, in particular, the dynamics is governed by a second-order Green hyperbolic operator, the \emph{Klein-Gordon operator}, 
$$P \doteq \Box_g + m^2 + \xi \mathrm{R}, \qquad m^2 \ge 0, \; \xi \in \mathbb{R},$$
where $\Box_g \doteq g^{\mu \, \nu} \nabla_{\mu} \nabla_\nu$ is the D'Alembert operator in the model sign convention, while $\mathrm{R}$ denotes the scalar curvature of the underlying spacetime. On a globally hyperbolic spacetime with empty boundary, it is well known that $P$ admits unique advanced $(+)$ and retarded $(-)$ fundamental solutions, denoted in the literature by either $G^\pm$ or $\Delta^{A/R}$, \textit{cf.}, \cite{Rejzner_2016}. The causal (or Pauli-Jordan) propagator is then defined by $G \doteq G^- - G^+$ (or, equivalently, $\Delta \doteq \Delta^R - \Delta^A$). This construction hence identifies a symplectic space $\mathrm{Sol}(P)$, whose symplectic form is induced by the causal, or Pauli-Jordan, propagator of the underlying classical theory.

It is worth mentioning that, in addition to the advanced and retarded propagators, one may introduce the Feynman propagator $G_F$ and the Dyson (or anti-Feynman) propagator $G_{AF}$, equivalently denoted throughout this thesis by $\Delta_F$ and $\Delta_{AF}$, respectively. These are distinguished fundamental solutions of $P$, characterized by complementary microlocal properties, and encode time-ordered and anti-time-ordered propagation, respectively. Propagators play a central r\^ole in the algebraic formulation of quantum field theory: the advanced and retarded fundamental solutions determine the causal propagator, which in turn encodes the canonical commutation relations (CCR) for Bosonic fields. Analogously, for Fermionic theories, the corresponding causal propagator associated with the relevant Green-hyperbolic operator enters the formulation of the canonical anti-commutation relations (CAR). 

\vskip .1cm
 
The second step consists of constructing suitable states, which encode the admissible physical configurations of the quantum system and determine the expectation values, fluctuations, and correlations of its observables. In the algebraic framework, a state is defined as a positive, normalised linear functional $\omega:\mathcal{A}\to\mathbb{C}$ on the algebra of quantum observables $\mathcal{A}$. While these conditions ensure the usual probabilistic interpretation, they are not sufficient to guarantee that a state is physically admissible in quantum field theory. Additional requirements, reflecting the physical and singularity structure expected of quantum states, must therefore be imposed. We now briefly review the main conditions used for this purpose. Among the plethora of admissible states, particular attention is devoted to \emph{quasi-free}, or Gaussian, \emph{states}. These are completely determined by their two-point correlation function: all odd $n$-point functions vanish, while the even $n$-point functions are obtained from the two-point function through Wick's rule. The term "Gaussian" refers precisely to this factorisation property of the correlation functions. Quasi-free states alone are not sufficient for our purposes, since the requirement of a state being quasi-free imposes no restriction on the short-distance singularities of the associated two-point function. To solve this quandary, one requires the ultraviolet behaviour of physically admissible states to agree locally with that of the Minkowski vacuum. This requirement is encoded by the \emph{Hadamard condition}, which fixes the singular part of the two-point function, dubbed the \emph{Hadamard parametrix}, while leaving its smooth, state-dependent contribution unrestricted. Moreover, its antisymmetric part is fixed by the canonical commutation relations and it is given by the causal propagator, namely, $\omega_2(x,x')-\omega_2(x',x)=iG(x,x').$ This implies that the state dependence is entirely encoded in the symmetric part of the two-point function. This structure, in turn, provides the basis for the local and covariant renormalization of Wick polynomials and local observables, such as the quantum stress-energy tensor, whose expectation values can thereby be defined in a finite and well-controlled manner. Furthermore, as a byproduct of such requirement, suitably smeared local observables have well-defined quantum fluctuations. \emph{Hadamard states} therefore provide the natural class of states for formulating quantum field theory on curved spacetimes, since they retain desired physical features. Under additional geometric and dynamical assumptions, such as staticity of the underlying spacetime and suitable positivity conditions on the field dynamics, one may identify a distinguished ground state playing the r\^ole of a \emph{canonical vacuum}.

Within this framework, quantization is implemented by deforming the commutative pointwise product on the classical algebra of observables into a non-commutative star product. The deformation encodes quantum fluctuations through contractions determined by a suitable bidistribution, whose antisymmetric part reproduces the canonical commutation or anti-commutation relations fixed by the causal propagator. A convenient choice is the two-point function of a Hadamard state: its prescribed singularity structure ensures that the contractions entering the star product are well-defined on the relevant class of functionals and, hence, it permits the subsequent construction of Wick polynomials and other renormalized observables. Different choices of Hadamard two-point function lead to canonically isomorphic algebras, so that the resulting algebraic theory does not depend on the auxiliary state used in the construction.

The principal advantage of the Haag-Kastler formulation of algebraic quantum field theory is its intrinsically local character. To each suitable relatively compact open region $\mathcal{O}\subset\mcM$, one associates an algebra $\mathcal{A}(\mathcal{O})$ of observables localized in $\mathcal{O}$, generated, in concrete field-theoretic models, by fields smeared with test functions supported therein. This assignment defines a \emph{local net},
$$\mathcal{O}\longmapsto\mathcal{A}(\mathcal{O}),$$
whose structural properties encode the fundamental principles of the theory. These include isotony, locality or Einstein causality, covariance, and the time-slice axiom \cite{klaus,BrunettiFredenhagenVerch2003}. On a generic curved spacetime, covariance is most naturally formulated in the framework of locally covariant quantum field theory, where the assignment of algebras to spacetimes is required to be functorial with respect to admissible spacetime embeddings.

\vskip .1cm

The aforementioned steps are sufficient to fully describe a free theory. For an interacting field theory, additional structures need to be introduced. Within the perturbative AQFT framework, interactions can be dealt with via a \emph{perturbative }approach. In order to encode the information of a non-linear potential into the algebra, the perturbative approach to quantum field theory relies on two key ingredients: the $S$-matrix and the \emph{Bogoliubov map}. The former encodes the effect of the interaction on the dynamics and, in particular, serves as the basic object from which interacting observables are constructed. As a matter of fact, given a local interaction functional $V$, which typically depends polynomially on the fields, the Bogoliubov map associates with each free observable $\tilde{F}$ an interacting observable by differentiating the relative S-matrix with respect to an auxiliary coupling. More precisely, when applied to an observable $\tilde{F}$, it explicitly reads
\begin{equation*}
    R_{\lambda V}(\tilde{F}) \doteq \mathcal{S}^{\star-1}(\lambda V) \star [\mathcal{S}(\lambda V) \star_F \tilde{F}], 
\end{equation*}
where $\mathcal{S}^{\star-1}$ denotes the formal inverse of the S-matrix with respect to the deformed product $\star$, whilst  $\star_F$ denotes a further deformation of the pointwise product, commonly referred to as the \emph{time-ordered product}, which is defined in terms of the Feynman parametrix $H_F$, thereby providing the algebraic implementation of time ordering underlying the perturbative $S$-matrix. The Bogoliubov map therefore allows interacting fields to be constructed locally and covariantly within the algebra of the free theory, without relying on a preferred Hilbert-space representation or on the existence of a global scattering matrix. Moreover, since its definition involves renormalized time-ordered products, it provides the natural framework in which the renormalization ambiguities of the interacting theory can be identified and controlled. A physically distinguished example of an interacting scalar field theory is the $\varphi^4$ model. For a single real scalar field, the quartic self-interaction is the simplest non-linear local polynomial potential compatible with the reflection symmetry $\varphi\mapsto-\varphi$ and it is power-counting renormalizable in four spacetime dimensions. Despite its apparent simplicity, the model displays a rich physical structure. Its Euclidean formulation provides a continuum description of systems in the Ising universality class and has played a central r\^ole in the renormalization-group analysis of phase transitions and critical phenomena \cite{Wilson1971I,Wilson1971II,WilsonFisher1972, Cos26}. For suitable choices of the quadratic and quartic couplings, it also provides a basic model of spontaneous symmetry breaking, while closely related scalar theories illustrate how symmetry breaking may be generated by radiative corrections \cite{ColemanWeinberg1973}. Quartic scalar interactions further constitute an essential ingredient of the Higgs sector of the Standard Model, although the Higgs field carries a non-trivial internal and gauge structure rather than being a single real scalar field \cite{EnglertBrout1964,Higgs1964}. The $\varphi^4$ theory therefore serves as a fundamental testing ground for perturbative and non-perturbative methods in quantum field theory and statistical mechanics.

\vskip .1cm

Within the $\varphi^4$ model described above, a particularly significant local observable is the stress-energy tensor, whose renormalized interacting counterpart can be constructed within pAQFT. Its analysis makes it possible to determine which classical properties survive quantization and, in particular, under which renormalization prescriptions the quantum stress-energy tensor remains divergence-free. This conservation law is essential in semiclassical gravity, since consistency of the semiclassical Einstein equation requires the expectation value of the quantum stress-energy tensor to be conserved, in accordance with the contracted Bianchi identity satisfied by the Einstein tensor. At the quantum level, however, the simultaneous preservation of all classical properties is generally obstructed by renormalization. Most notably, even when conservation is enforced, the trace of the renormalized stress-energy tensor may acquire additional state-independent local contributions, collectively referred to as the \emph{trace anomaly}. For interacting theories, these may also contain interaction-dependent terms related to the running of the coupling constants. The renormalization of the stress-energy tensor has been extensively studied in the literature. In \cite{moretti}, the finite renormalization needed to obtain a conserved tensor is identified within a specific construction, whereas \cite{HollandsWald2005} develops an axiomatic classification of the admissible local and covariant renormalization ambiguities. In the high-energy physics literature, the trace anomaly is crucially linked to a property of the energy-momentum tensor known as the D-term, \textit{cf.}, \cite{Maynard2025EnergyMomentumPhi4, PolyakovSchweitzer2018ForcesInsideHadrons}. In contrast with other form factors, the D-term is not framed by fundamental properties of particles, like mass or spin, but, being related to the variation of the spatial components of the spacetime metric, it can be expressed in terms of the stress-energy tensor. Yet, in view of the complexity of both hadronic structures and of computations in quantum chromodynamics (QCD), the D-term is more conveniently studied for simpler field theories. For instance, for a scalar field theory on Minkowski spacetime, it has been explicitly computed in the literature, see, \textit{e.g.}, \cite{HudsonSchweitzer2017DTermSpin0}. Furthermore, in \cite{Maynard2025EnergyMomentumPhi4}, it was shown that the D-term for the $\varphi^4$ theory is strongly affected by interactions. The same finding was obtained for the cubic self-interaction, suggesting that this behaviour should be independent of the type of interaction, at least for renormalizable field theories and local potentials. Most notably, it implies that the D-term must be the particle property most sensitive to the variations of the dynamics in a system. 

\vskip .2cm

Among the many physical systems amenable to algebraic quantum field-theoretic methods, the interplay between quantum phenomena and boundary effects stands out as a fundamental and timely problem at the forefront of research in mathematical physics. The presence of boundaries may change the spectral properties of the operators governing the dynamics, affect the propagation of singularities \cite{Gannot_2022,Costeri_261}, and restrict or enlarge the class of admissible quantum states \cite{StrohmaierVerchWollenberg2002, DappiaggiFerreiraMarta2018}. These effects occur in several areas of mathematical physics, from edge modes in gauge theory \cite{MathieuMurraySchenkelTeh2020EdgeModes} to holographic constructions on asymptotically anti-de Sitter backgrounds \cite{Wrochna}.  An emblematic example of such boundary-induced phenomena, with applications across several areas in physics and material sciences, is the Casimir effect. When the quantum electromagnetic field is confined between two perfectly conducting parallel mirrors separated by a microscopic distance, the modification of its allowed modes gives rise to an attractive force whose magnitude depends on the plate separation and on the boundary conditions imposed at the interfaces. However, boundary-induced quantum effects are by no means restricted to this idealised setting. Boundary conditions play a central r\^ole in shaping quantum phenomena in condensed-matter systems and may have direct implications for the design and operation of micro- and nanoelectromechanical systems (MEMS and NEMS). Mathematically, this has motivated refined analyses of relative traces and functional determinants for several boundary conditions and geometries \cite{FangStrohmaier2022CasimirInteractions,HanischStrohmaierWaters2022RelativeTrace,HofmannStrohmaier2026RelativeTrace}. A further setting in which boundary conditions play a prominent r\^ole arises in General Relativity, particularly in the study of quantum fields on $d$-dimensional anti-de Sitter spacetime $\mathbb{A}d{\mathbb{S}}$, with $d > 2$. This spacetime is a maximally symmetric solution of Einstein's equations with negative cosmological constant. To eliminate the closed timelike curves present in its standard realization, one ordinarily passes to the universal covering spacetime. For the analysis of field dynamics, it is often convenient to restrict attention to the Poincaré patch $\mathbb{PA}d\mathbb{S}$, which is conformal to the Minkowski half-space and possesses a conformal boundary at $z=0$. After a suitable conformal transformation, the Klein-Gordon equation acquires a potential that is singular at the boundary and must therefore be treated with particular care. Anti-de Sitter spacetime thus provides a canonical setting in which boundary effects become an intrinsic component of field dynamics. Since its conformal boundary is timelike, boundary conditions are required to obtain a well-posed evolution and they directly affect the propagators, admissible quantum states, and local observables of the theory. These structural questions acquire further significance through the central r\^ole of anti-de Sitter spacetime in holography, where one investigates whether, and to what extent, bulk degrees of freedom can be reconstructed from observables localized at the boundary \cite{Wrochna}.

\vskip .1cm 

These examples motivate the development of a systematic algebraic framework capable of describing boundary-induced quantum phenomena within a unified setting. Implementing the AQFT construction on spacetimes with timelike boundary, however, requires substantial modifications at both the classical and quantum levels, since the standard results valid on globally hyperbolic spacetimes without boundary no longer apply automatically. In particular, initial data on a Cauchy hypersurface do not determine a unique solution of the Klein-Gordon equation unless they are supplemented by suitable boundary conditions. The latter enter directly into the definition of the advanced and retarded Green operators, which must solve the corresponding initial-boundary value problem. Among the admissible boundary conditions, Dirichlet and Neumann ones occupy a distinguished position. In simple geometries, such as the Minkowski half-space, their propagators can be obtained from the ones on the whole Minkowski spacetimes by the method of images, using respectively an odd or even reflection across the boundary. This construction has been implemented within the algebraic framework in \cite{Dappiaggi-Nosari_2016}. From the viewpoint of wave propagation, both conditions describe perfectly reflecting boundaries, with reflection coefficients given by the constant phases $-1$ and $+1$, respectively. Geometric optics nevertheless suggests a richer range of possible responses at an interface. An incident wave may be reflected or transmitted into the adjacent medium, with the direction of the transmitted component governed by Snell's law. In addition, suitable interfaces may also support evanescent or surface-localized modes propagating tangentially to the boundary. Since the systems considered in this thesis are intended to be closed, transmission across the boundary is discarded, and one restricts attention to boundary conditions ensuring vanishing flux through it. It is nonetheless desirable to retain a non-trivial response of the field at the interface. For a free scalar field $\varphi$, the simplest such generalization is provided by Robin boundary conditions,
$$
B_\kappa\varphi \doteq \left(\gamma_1+\kappa\gamma_0\right)\varphi
=\left.\left(\nabla_\mathsf{n}\varphi+\kappa\varphi\right)\right|_{\partial \mcM}=0,
$$
where $\gamma_0$ and $\gamma_1$ denote the Dirichlet and normal traces defined on the appropriate Sobolev spaces, respectively, $\mathsf n$ is the inward pointing normal vector field to the boundary, and $\kappa$ is a real boundary parameter. In contrast with Dirichlet and Neumann conditions, Robin conditions produce a momentum-dependent reflection phase and therefore encode a non-trivial interaction between the field and the boundary while preserving perfect reflection. For suitable values of $\kappa$, they may also support modes that decay exponentially in the normal direction while propagating tangentially along the boundary \cite{Lima2013UnstableScalarFields, FelipePitelli2024}. Such boundary-localized modes provide a simple scalar-field model of surface or boundary-layer phenomena, reminiscent, at a heuristic level, of skin-depth effects. Robin boundary conditions therefore describe a broader and physically more flexible class of interfaces than their Dirichlet and Neumann counterparts, while remaining compatible with the interpretation of the field as a closed system \cite{Costeri_25}. For completeness, we mention that substantially more general boundary conditions have been investigated in \cite{Dappiaggi-Marta_2021}. In that framework, the relation between the Dirichlet and Neumann boundary data is encoded by a suitable self-adjoint pseudodifferential operator acting on the timelike boundary. This class includes Robin conditions with a smooth spacetime-dependent coefficient $\kappa$, as well as non-local conditions whose response may depend on the tangential frequency of the incident field. A distinguished example is provided by generalized Wentzell boundary conditions, in which the boundary operator contains second-order tangential derivatives and the boundary value of the bulk field consequently satisfies a genuine dynamical equation along the boundary. In this thesis, we restrict attention to ordinary Robin boundary conditions with a smooth real coefficient $\kappa$, excluding pseudodifferential and Wentzell-type conditions in order to isolate the effects of reflection and boundary localization without introducing additional non-local or independent boundary dynamics.
Even after an admissible boundary condition has been selected, existence, uniqueness, and the expected causal support properties of the Green operators must be established independently. On static backgrounds, they can be constructed by spectral calculus from suitable self-adjoint extensions of the spatial operator \cite{Dappiaggi-Drago_2019}. Their causal support is commonly proved through energy estimates, see, \textit{e.g.}, \cite[Thm.~6]{Juarez-Aubry_Weder:2020}, but this method requires an energy functional adapted to the boundary condition and therefore generally entails a case-by-case analysis.

A further issue concerns the interplay between locality and the global influence of the boundary. In regions whose causal development does not meet the boundary, the local propagators, and hence the associated algebras of observables, should agree with those of the corresponding boundaryless theory. When the causal development reaches the boundary, by contrast, the propagators acquire additional contributions generated by reflection. Accordingly, their singularities no longer travel only along ordinary null geodesics, but also along broken null trajectories reflected at the boundary. The microlocal analysis of this phenomenon is governed by propagation-of-singularities results for boundary-value problems, such as those established by Gannot and Wrochna for Klein--Gordon fields on asymptotically anti-de Sitter spacetimes with Dirichlet, Neumann, or Robin boundary conditions \cite{Gannot_2022}. More generally, the singularity structure of propagators is closely connected with the construction of physically admissible quantum states. Microlocal constructions of distinguished parametrices and Feynman propagators, such as that developed by Islam and Strohmaier on globally hyperbolic spacetimes without boundary \cite{Islam_2024}, clarify the relation between propagator wavefront sets, positivity, and the Hadamard condition. In the presence of a timelike boundary, these structures must be reconsidered in a framework that simultaneously accounts for the imposed boundary condition, reflected singularities, and the resulting modification of the local algebras and admissible states. 

Despite this progress, a boundary counterpart of Radzikowski's characterization \cite{Radzikowski_1996,Radzikowski_1996_1} remained unavailable. The central unresolved problem was to determine the local form of the integral kernel of a Hadamard two-point function in neighbourhoods intersecting the boundary, where the singular structure must account simultaneously for direct and reflected null propagation, and to prove its equivalence with the global boundary-adapted microlocal spectrum condition. Resolving this problem is also essential for perturbative AQFT, since an explicit local Hadamard representation provides the subtraction terms required to construct Wick polynomials, the stress-energy tensor, and other renormalized local observables.

\vspace{.2cm}

The goal of my thesis is to present the results obtained in \cite{Costeri_25}, \cite{Costeri_261} and \cite{costeri2026conservation}. These will be covered respectively in Chapters \ref{chapter2}, \ref{chapter3} and \ref{Chapter 4}. The remaining part of the introduction will be devoted to a succinct overview of the motivations, methodology and key results achieved in this work. We refer to the respective chapter for a detailed exposition of these topics.  

\paragraph{Robin fundamental solutions and Hadamard states on half-Minkowski spacetime \cite{Costeri_25}.} We consider a real scalar field $\varphi: \mathbb{H}^d \to \mathbb{R}$ on $d$-dimensional half-Minkowski spacetime $$(\mathbb{H}^d, \eta), \qquad \mathbb{H}^d \doteq \mathbb{R}_t \times \mathbb{R}^{d-2} \times [0, \infty)$$ and we denote by $z$ the coordinate normal to the timelike boundary at $z=0$. The advantages of considering a scalar field are twofold. On the one hand, it avoids the additional complications associated with spin; on the other, despite its relative simplicity, it already provides a rich and informative model with numerous applications in high-energy physics. As discussed in the second half of this introductory chapter, the dynamics is governed by the Klein--Gordon operator $P=\Box_\eta+m^2$, which must be supplemented by suitable initial data and boundary conditions in order to define a well-posed initial-boundary value problem. In Chapter \ref{chapter2}, we restrict our attention to static Robin boundary conditions, imposed here in the form $(\partial_z+\kappa)\varphi\vert_{z=0}=0$, with $\kappa\leq 0$. With the sign convention adopted here, this restriction excludes boundary-localized bound states. Such modes correspond to discrete spectral components localized near the boundary and, in the unstable regime, may give rise to solutions growing exponentially in time, thereby obstructing the construction of a ground state of Hadamard form.

Under these assumptions, in the first half of the chapter, we characterize the classical solution theory by explicitly constructing the advanced and retarded fundamental solutions $G_\kappa^\pm$. Inspired by the seminal work of Bondurant and Fulling \cite{Bondurant_2005}, we generalize the Robin-to-Dirichlet map considered there in the two-dimensional setting to arbitrary spacetime dimension $d$ and use it to derive explicit expressions for the Robin propagators in terms of their Dirichlet and Neumann counterparts. The basic idea is to define a map $\tilde{T}_\kappa$ sending smooth functions satisfying Robin boundary conditions to smooth functions satisfying Dirichlet boundary conditions at $z=0$. We then construct a distributional inverse of $\tilde{T}_\kappa$, represented by
$\mathcal{L}_\kappa=-\Theta(-z)e^{-\kappa z}\in\mathcal{S}'(\mathbb{R})$,
which constitutes the key ingredient in the construction of the Robin propagators. In particular, we prove that the Robin causal propagator admits either of the following equivalent representations:
\begin{equation*}
G_\kappa = (\mathcal{L}_\kappa \otimes \delta) \star G_D \circ (\mathbb{I} \otimes \tilde{T}_\kappa) = G_N - 2 \kappa (\mathcal{L}_\kappa \otimes \delta) \star G_r,
\end{equation*}
where $G_r$ denotes the reflected fundamental solution on $\mathbb{R}^d$. These explicit formulae allow us to verify directly that the advanced and retarded propagators satisfy the required causal support properties, thus providing an alternative to the argument based on energy estimates employed in \cite{Dappiaggi-Drago_2019}. A standard uniqueness argument then shows that $G_\kappa^\pm$ coincide with the propagators obtained by spectral methods.

Finally, the standard exact-sequence argument identifies the space of spacelike-compact solutions to the Robin Klein--Gordon equation with the quotient of the space of compactly supported test functions by the image of the Klein--Gordon operator, or equivalently with the range of $G_\kappa$. Together with the symplectic form induced by the causal propagator, this completely determines the corresponding classical linear field theory.

The second part of the chapter is devoted to formulating a notion of Hadamard state adapted to this setting. In the presence of a timelike boundary, the global Hadamard condition must account not only for direct propagation but also for singularities reflected at the boundary. This is achieved by requiring that pairs of covectors in the wavefront set of the two-point function be related by a generalized broken bicharacteristic (GBB), \textit{i.e.}, 
\begin{equation}
\label{Eq: reflected Hadamard wfset}
    \operatorname{WF}(\omega_{2,\kappa}) = \{(x,k,x', -k') \in \mathring{T}^*(\mathbb{H}^d \times \mathbb{H}^d) \, \vert \, (x,k) \dot{\sim} (x',k'), \, k \triangleright 0\}, 
\end{equation}
see Appendix \ref{Sec: GBB} for the relevant geometric framework. A Hadamard two-point function is therefore characterized by the following properties: it is a bi-solution of the Klein-Gordon equation satisfying the Robin boundary condition in each argument; it is of positive type; its antisymmetric part is fixed by the causal propagator $G_\kappa$; and its wavefront set satisfies the Hadamard condition stated in Equation \eqref{Eq: reflected Hadamard wfset}. Similarly to the strategy adopted to build the propagators, we exploit the action of $\mathcal{L}_\kappa$ to obtain an explicit formula of $\omega_{2,\kappa}$ in terms of the Neumann two-point function $\omega_{2,N}$, from which the wavefront set can be directly read. 

The principal original result of Chapter \ref{chapter2} is the derivation of a local Hadamard representation for Robin two-point functions that explicitly incorporates the singularities generated by reflection at the boundary. For an open region $\mathcal{O}$ whose causal development does not meet the boundary, the integral kernel of $\omega_{2,\kappa}$ has the standard local Hadamard form familiar from globally hyperbolic spacetimes without boundary:
\begin{equation*}
    \omega_{2,\kappa} (x,x') = \lim_{\epsilon \to 0^+} \frac{U(x,x')}{\sigma_{\epsilon}^{\frac{d-2}{2}}} + \delta_d V(x,x') \ln\left( \frac{\sigma_\epsilon}{\zeta^2}\right) \, \, \text{mod} \, C^\infty,
\end{equation*}
where $\delta_d=1$ when $d$ is even and $\delta_d=0$ when $d$ is odd, while $\sigma_\epsilon$ denotes the usual regularization of Synge world function. The smooth Hadamard coefficients $U$ and $V$ are determined locally by the geometry and the Klein-Gordon operator through the associated transport equations, commonly referred to as the \emph{Hadamard recursion relations}. The genuinely new feature appears when $\mathcal{O}$ intersects the boundary. In this case, we prove that the kernel of $\omega_{2,\kappa}$ acquires two further contributions whose singular supports are associated with null rays reflected at the boundary, namely, modulus smooth contributions, 
\begin{equation*}
    \omega_{2,\kappa} (x,x') = \lim_{\epsilon \to 0^+} \frac{U(x,x')}{\sigma_{\epsilon}^{\frac{d-2}{2}}} + \delta_d V(x,x') \ln\left( \frac{\sigma_\epsilon}{\zeta^2}\right) +  \frac{U'(x,x')}{\sigma_{-,\epsilon}^{\frac{d-2}{2}}} + \delta_d V'(x,x') \ln\left( \frac{\sigma_{-,\epsilon}}{\zeta^2}\right),
\end{equation*}
where $\sigma_-$ is the reflected Synge world function. The smooth coefficients $U', V'$ can be expanded in formal power series of the reflected Synge world function, obtaining the \emph{reflected Hadamard recursion relations} to be supplemented by boundary conditions. 
These local representations are essential for the explicit evaluation and renormalization of physically relevant observables. By isolating the universal singular part of the two-point function, they provide the subtraction terms required in point-splitting prescriptions and hence permit the construction of Wick polynomials, the renormalized stress-energy tensor, and their expectation values. Building on these expressions, we establish a boundary-adapted counterpart of Radzikowski's theorems \cite{Radzikowski_1996, Radzikowski_1996_1}. More precisely, the central result \ref{Thm: Radzikowski} proves the equivalence between the local Hadamard representation of a Robin two-point function and the corresponding global microlocal spectrum condition.

\paragraph{Robin fundamental solutions and Hadamard states on globally hyperbolic spacetimes with timelike boundary \cite{Costeri_261}.} Chapter \ref{chapter3} extends the analysis of the previous chapter from half-Minkowski spacetime to a broader class of standard static globally hyperbolic spacetimes with timelike boundary, subject to suitable geometric assumptions, including weak convexity of the boundary and bounded geometry of the Cauchy hypersurface. The first original contribution is geometric. Since the reflection symmetry available in the flat half-space has no analogue on a generic curved background, we introduce an intrinsic $N$-reflected exponential map, encoding broken geodesics undergoing an arbitrary finite number $N$ of specular reflections at the boundary. From the observation that distinct reflected geodesics may connect the same pair of points, the associated reflected Synge world function is in general not globally single-valued. We therefore introduce regular $N$-reflected branch charts and, on each branch labelled by $(N,\alpha)$, with $\alpha \in \mathbb{N}$, we define a smooth branchwise reflected Synge world function $\sigma_{-,N,\alpha}$. Under suitable regularity assumptions excluding reflected conjugate points and guaranteeing smooth matching across each reflection, we show that all reflected null trajectories with finitely many reflections can be organized into a countable family of such smooth local branches. These constructions provide the geometric framework required to distinguish direct singularities from the singular contributions generated by multiple reflections at the boundary.

The second part develops the classical solution theory for the Klein-Gordon operator with Robin boundary conditions through two complementary approaches. On the one hand, building on the spectral construction of \cite{Dappiaggi-Drago_2019}, in the static setting we exploit a conformal reduction to an ultrastatic problem and associate the Robin boundary condition with a suitable self-adjoint realization of the spatial Klein-Gordon operator. Under the assumption that this realization is bounded from below, together with the bounded-geometry hypotheses required to control the relevant Sobolev trace maps, this yields the existence and uniqueness of the advanced and retarded Robin Green operators and their causal support properties. On the other hand, we develop a direct variational construction of the mixed Cauchy problem, which does not rely on the spectral decomposition of a time-independent spatial operator. Within this framework, we first construct the Dirichlet propagators from the Green operators of an ambient globally hyperbolic spacetime without boundary $(\mcM',g')$, using boundary-layer and Poisson operators, and prove by uniqueness that they coincide, whenever both constructions apply, with the propagators obtained by spectral calculus. The Robin propagators are then obtained by isolating explicitly the correction induced by the boundary condition. In particular, the retarded Green operator is characterized in terms of the retarded Dirichlet-to-Robin map $\mathcal{P}_\kappa^-$ by
\begin{equation*}
\mathcal{G}_\kappa^- = \mathcal{G}^-_D - \mathcal{P}_\kappa^-\gamma_1 \widetilde{\mathcal{G}}_D^-,
\end{equation*}
with an equivalent formulation in terms of the retarded Dirichlet-to-Neumann map. Besides making the dependence on the boundary data explicit, this variational formulation provides an alternative route to the construction of the propagators which is potentially adaptable to settings in which the spectral approach is unavailable or inconvenient. Of paramount relevance is the complete microlocal characterization of the propagators. Under the no-glancing hypothesis or, equivalently, requiring weak local convexity of the boundary, and under a local finiteness assumption on the reflected null dynamics, which excludes Zeno-type accumulation of infinitely many reflections in a bounded time interval, we prove
\begin{equation*}
\operatorname{WF}(\mathcal{G}_\kappa \vert_{\mcM \times \mathring{\mcM}}) = \mathcal{C}_{b}(\mathring{\mcM}),
\end{equation*}
where $\mathcal{C}_{b}(\mathring{\mcM})$ consists precisely of pairs of covectors connected by finite broken null bicharacteristics. Singularities therefore propagate along null bicharacteristics in the bulk and undergo specular reflection whenever they meet the timelike boundary, including trajectories involving an arbitrary finite number of reflections. Corresponding characterizations are obtained for the advanced and retarded propagators. Most notably, the geometric assumptions required for the subsequent construction of the local Hadamard form are stronger than those needed for this microlocal characterization: the latter relies only on the hypotheses needed to control propagation along broken bicharacteristics and to exclude accumulation of reflections.

The final part concerns Hadamard states. We introduce a boundary-adapted microlocal spectrum condition by requiring
\begin{equation*}
\operatorname{WF}(\omega_{2,\kappa} \vert_{\mcM \times \mathring{\mcM}}) = \mathcal{C}^{\triangleright}_{b}(\mathring{\mcM}),
\end{equation*}
where the first covector is future pointing. Under suitable positivity and domain assumptions on the self-adjoint Robin realization of the spatial operator, we construct an explicit ground-state two-point function and prove that it satisfies this condition. We then develop a genuinely multi-reflection local Hadamard form. For every causally convex, geodesically convex open subset $\mathcal{O} \Subset \mathring{\mathcal{N}}$, the two-point function takes the form
\begin{equation*}
\omega_{2,\kappa} \vert_{\mathcal{O} \times \mathcal{O}}
=
H_{\mathcal{O}}
+
H_{\kappa,\mathcal{N}}^{\mathrm{ref}} \vert_{\mathcal{O} \times \mathcal{O}}
+
W_{\kappa,\mathcal{O}},
\end{equation*}
where $H_{\mathcal{O}}$ is the usual directed Hadamard parametrix, $W_{\kappa,\mathcal{O}}$ is smooth, while $H_{\kappa,\mathcal{N}}^{\mathrm{ref}}$ is assembled from the reflected singular kernels associated with the countably many regular branches $(N,\alpha)$. Each branch is governed by the corresponding reflected Synge world function $\sigma_{-,N,\alpha}$. The reflected (smooth) Hadamard coefficients are constructed recursively along the associated chain of reflections from their direct counterparts, with the Robin boundary condition providing the matching relations at every reflection point. The corresponding transport and matching equations are derived separately in even and odd spacetime dimensions.

A further subtlety is that countability of the reflected branches does not by itself guarantee local finiteness of the resulting family of singular kernels. We therefore introduce a microlocal admissibility condition requiring the reflected sum to converge in the appropriate H\"ormander topology without generating additional singular directions. Under this condition, the analysis culminates in a counterpart of Radzikowski's theorems: the branchwise local Robin-Hadamard form is equivalent to the global boundary-adapted microlocal spectrum condition. In particular, any Robin-Hadamard two-point function differs by a smooth contribution from a microlocally branchwise local representative. These results extend the half-Minkowski analysis of Chapter \ref{chapter2} to genuinely curved spacetimes with timelike boundary, accounting for the substantially richer singularity structure generated by multiple reflected null trajectories.

\paragraph{Conservation law and trace anomaly of the interacting stress-energy tensor \cite{costeri2026conservation}.} In Chapter \ref{Chapter 4}, we turn from boundary effects to the perturbative analysis of a distinguished local observable, namely the stress-energy tensor of a self-interacting scalar field. The stress-energy tensor encodes the local energy and momentum content of the theory and, in semiclassical gravity, acts as the source of the Einstein equation. Its covariant conservation is therefore indispensable, since the Einstein tensor is identically divergence-free by the contracted Bianchi identity. At the quantum level, however, the stress-energy tensor involves products of fields at coinciding spacetime points and must be defined through Wick ordering, \textit{cf.}, also Appendix \ref{App: Wick Polynomials}. Since the Hadamard parametrix used in this construction solves the Klein-Gordon equation only modulo a smooth remainder, the conservation law satisfied by the classical tensor is not automatically preserved after quantization. The chapter begins by reviewing the resolution of this problem for a free massive scalar field. Following the construction of \cite{moretti}, one exploits the freedom to modify the classical stress-energy tensor by a term proportional to $g_{\mu\nu}\varphi P\varphi$, which vanishes on shell and therefore does not alter the classical theory. For a suitable choice of its coefficient, the Wick-ordered tensor becomes conserved, although its trace acquires an additional state-independent local contribution, known as the \emph{trace anomaly}. This approach is complementary to the local and covariant classification of the renormalization ambiguities of the stress-energy tensor developed in \cite{HollandsWald2005}. The main goal of the chapter is to determine whether this mechanism survives in the presence of interactions. We thus consider a massive real scalar field on a four-dimensional globally hyperbolic spacetime with interaction potential $\lambda\frac{\varphi^n}{n!}$, where $n=3,4$, and construct the interacting stress-energy tensor perturbatively through the Bogoliubov map. The classical tensor is modified by the on-shell vanishing contribution which reads 
\begin{equation*}
    \eta g_{\mu \, \nu} \left(\varphi P \varphi - \frac{\lambda}{(n-1)!} \varphi^n \right).
\end{equation*}
The crucial result is that the interaction-dependent contributions to its divergence cancel through second order in $\lambda$ precisely when $\eta=1/n$. On Minkowski spacetime, where the relevant Hadamard coefficient $v_1(z,z)$ is constant, this yields
\begin{equation*}
    \nabla^\mu R_{\lambda V} (\mathcal{T}^\eta_{\mu \, nu})(z) \vert_{\varphi =0} = \mathcal{O}(\lambda^3). 
\end{equation*}
Thus, for both cubic and quartic self-interactions, the expectation value of the Wick-ordered interacting stress-energy tensor can be made divergence-free up to the perturbative order considered. On a general curved background, a residual local geometric term proportional to $\nabla_\nu v_1(z,z)$ remains. Hence, we explain how it can be removed by exploiting the finite, local and covariant renormalization freedom characterized in \cite{HollandsWald2005}. The final part investigates the corresponding modification of the trace. For a quartic interaction, conformal curvature coupling $\xi=\frac{1}{6}$, and setting $\eta=\frac{1}{4}$, the trace through second perturbative order is
\begin{equation*}
       g^{\mu \, \nu}R_{\lambda V}(\boldsymbol{\mathcal{T}}^\eta_{\mu \, \nu})(z)\vert_{\varphi=0} = -m^2(R_{\lambda V}^{(0)}(\Phi^2)+R_{\lambda V}^{(2)}(\Phi^2))\vert_{\varphi=0}(z)+\mathcal{O}(\lambda^3).
\end{equation*}
In particular, the interaction modifies the trace through the interacting Wick square, while this correction vanishes in the massless theory. Consequently, no new $\lambda$-dependent contribution to the trace anomaly appears at this order in the massless conformally coupled $\varphi^4$ model. This is consistent with the perturbative analysis of \cite{Hathrell1982TraceAnomaliesPhi4}. For a cubic interaction, by contrast, an explicit contribution proportional to $\lambda^2$ remains in the trace and can be attributed directly to the fact that interaction potential breaks conformal invariance. These results show that the conservation mechanism developed for free fields extends non-trivially to interacting theories, while also identifying the additional renormalization freedom and trace corrections generated by the interaction.

\vspace{.2cm}

A synopsis of the thesis is as follows. Chapter \ref{chapter1} fixes the notation and conventions adopted throughout the thesis and reviews the geometric and analytic preliminaries required for the presentation of the original results obtained during my doctoral studies. Chapter \ref{chapter2} is based on \cite{Costeri_25} and concerns the construction of fundamental solutions and Hadamard states for a real scalar field on half-Minkowski spacetime subject to Robin boundary conditions. In particular, we establish an analogue of the celebrated theorems by Radzikowski \cite{Radzikowski_1996, Radzikowski_1996_1} in this setting, proving the equivalence between the global microlocal spectrum condition and a local Hadamard representation of the two-point function encompassing the reflected singularities. Building on the framework developed in the preceding chapter, Chapter \ref{chapter3}, based on \cite{Costeri_261}, extends this analysis to standard static globally hyperbolic spacetimes with timelike boundary. The first part introduces the geometric notions required to describe reflected propagation, while the remainder of the chapter presents the geometric hypotheses and analytic constructions underlying the existence and characterization of Hadamard states in this more general setting. Chapter \ref{Chapter 4} shifts the focus from boundary field theories to the perturbative analysis of the stress-energy tensor for a self-interacting scalar field on four-dimensional globally hyperbolic spacetimes without boundary. The chapter encompasses the content of \cite{costeri2026conservation}. More precisely, it investigates the renormalization conditions required to obtain a conserved interacting quantum stress-energy tensor and the corresponding anomalous contribution to its trace. The appendices collect the technical material supporting the main developments of the thesis. Appendix \ref{App: Jet bundles} complements Chapter \ref{chapter1} by introducing the jet-bundle formalism used to describe local functionals, their functional derivatives, and the differential-geometric structures underlying the algebraic formulation of classical and quantum field theory. Appendix \ref{App: microlocal analysis} reviews the microlocal tools needed in Chapters \ref{chapter1}, \ref{chapter2}, and \ref{chapter3} to analyse the singular structure of propagators and other relevant bidistributions. Appendix \ref{App: Wick Polynomials} presents the established axiomatic construction of Wick polynomials and time-ordered products, providing an alternative perspective on the renormalization of local quantum observables. Finally, Appendices \ref{App: Boundary triples} and \ref{Sec: GBB} supplement the treatment of propagators and their singularities in Chapters \ref{chapter2} and \ref{chapter3}, respectively, by reviewing the theory of boundary triples and the fundamentals of $b$-calculus \cite{Melrose_1993}.

\section*{Main contributions} 
In the following, I specify my contributions to the works on which this thesis is based: 
\begin{itemize}
    \item[1.] \cite{Costeri_25} is based on Raman Deep Singh's M.Sc. thesis, which I co-supervised, contributing directly to the early development of the work. I verified and corrected the preliminary computations, played a substantial r\^ole in establishing a half-space analogue of Radzikowski's theorem, and helped shape and strengthen the overall mathematical argument. I subsequently drafted and revised substantial portions of the manuscript and coordinated its development into the final publication, see Chapter \ref{chapter2}.
    \item[2.] In \cite{Costeri_261}, my main contributions concerned the variational construction of solutions to the mixed Cauchy problem and the derivation of explicit formulae for the Dirichlet and Robin propagators. More precisely, I constructed the corresponding fundamental solutions from those of an ambient globally hyperbolic spacetime and proved, by uniqueness, that they coincide with the propagators obtained through spectral methods. I also contributed substantially to the identification and formulation of the geometric assumptions underlying the analysis and derived the Hadamard recursion relations for both the direct and reflected coefficients. Chapter \ref{chapter3} reflects only a preliminary version of the manuscript. The results were subsequently extended to general globally hyperbolic spacetimes with timelike boundary by removing the staticity assumption. I also made an essential contribution to this extension, in particular by verifying and adapting the variational construction to the more general setting and by revising the proof of the corresponding wavefront-set characterization. 
    This analysis was informed by the existing literature on globally hyperbolic spacetimes with timelike boundary and on propagation of singularities for Robin-type boundary conditions, in particular the works of Taylor \cite{Taylor1976} and Melrose and Sj\"ostrand \cite{Melrose_1978,Melrose_1982}, see Chapter \ref{chapter3}.
    \item[3.] In \cite{costeri2026conservation}, I established the key conservation result for the interacting theory and carried out the renormalization analysis required to obtain a conserved Wick-ordered quantum stress-energy tensor and a consistent trace anomaly, including the interaction-dependent corrections. In so doing, I corrected and completed the existing computations, extended the analysis from Minkowski spacetime to four-dimensional globally hyperbolic backgrounds, and identified the precise renormalization freedoms available at the relevant order of the perturbative expansion, thereby extending the results of Moretti \cite{moretti} to the interacting setting. The project built on an initial analysis contained in Michele Goi's M.Sc. thesis, submitted in partial fulfillment of the requirements to obtain a M.Sc. degree in Theoretical Physics. I performed and checked the computations, drafted substantial parts of the manuscript, and coordinated its revision, see Chapter \ref{Chapter 4}. 
\end{itemize}
    \setcounter{page}{1}
    \mainmatter
   
   \fancyhf{}
   \fancyhead[LE]{\leftmark}
   \fancyhead[RO]{\leftmark}
   \fancyfoot[LE,RO]{\thepage}
   
   
   
    \chapter{Geometric and Analytic Preliminaries}
\label{chapter1}

\begin{flushright}
\emph{``Nothing is of its own explanation. \\ Is there a better description of a cube than that of its construction?''}\\
--- The Brutalist, directed by Brady Corbet (2024) 
\end{flushright}

\begin{flushright}
\emph{``To succeed, planning alone is insufficient. One must improvise as well.''}\\
--- Isaac Asimov, \emph{Foundation}, Part V
\end{flushright}

This chapter is devoted to setting the stage for the analysis carried out in the rest of the work. The main object under investigation will be a real scalar field on globally hyperbolic spacetimes, both with and without boundary. In order to keep the presentation coherent, we postpone the geometric discussion of manifolds with timelike boundary to Chapter \ref{chapter2}. In this preliminary part, we restrict our attention to the boundaryless case and introduce the main geometric, classical, and quantum structures underlying the algebraic approach to quantum field theory.

The outline of the chapter is as follows.

In Section \ref{Sec: Geometric preliminaries}, we fix the notation used throughout the chapter and briefly recall some useful notions from Lorentzian geometry, under the standing assumption that the underlying background has empty boundary. Particular emphasis will be devoted to the causal structure of the underlying spacetime and to the geometric setting in which normally hyperbolic operators admit well-behaved advanced and retarded fundamental solutions. 

In Section \ref{Sec: Quantum field theory on vector bundles}, we detail the algebraic approach to quantum field theory (AQFT), starting with the kinematical structure in Section \ref{Sec: kinematical structure}. We then move to classical field theory on vector bundles, describing fields as smooth sections and formulating their dynamics in terms of differential operators acting on such sections, see Section \ref{Sec: Classical dynamics on vector bundles}. This point of view provides the natural bridge between the geometric properties of spacetime and the analytic features of the equations of motion. After presenting the general framework for fields defined as sections of vector bundles, we specialize the analysis to the case of a real, massive scalar field, which is the main object of study in this work, see Sections \ref{Sec: kinematics of a real scalar field} and \ref{Sec: Dynamics and fundamental solutions for a real scalar field}. In particular, we introduce the four distinguished fundamental solutions of the Klein-Gordon operator and discuss their microlocal structure and main properties.

Section \ref{Sec: Quantization of a free scalar field theory} is devoted to quantization. We adopt the algebraic viewpoint, in which the primary object is not a distinguished Hilbert space representation, but rather an abstract algebra of observables encoding the structural properties of the theory. This framework, originating in the Haag-Kastler approach \cite{HaagKastler1964} and later developed in the locally covariant and perturbative setting by Brunetti, Fredenhagen, Verch and others \cite{brunetti, klaus, Brunetti_1996, BrunettiFredenhagenVerch2003}, is particularly well suited to quantum field theory on curved backgrounds.
In Section \ref{Sec: States and the GNS theorem} we focus on the study of a notable class of states, called Hadamard states, which are characterized by a microlocal constraint on the singular structure of their associated two-point functions. In the same section, we also state the GNS Theorem \ref{Thm: GNS}, which associates to each state a representation of the algebra of observables on a Hilbert space, together with a cyclic vector inducing the state. In Section \ref{Sec: Deformation Quantization}, we illustrate the key steps of the deformation quantization procedure. Finally, in Section \ref{Sec: Interacting Theories in pAQFT}, interactions are included within this perturbative formalism. In particular, we discuss time-ordered products and define the Bogoliubov map, which assigns to each free observable its interacting counterpart, see Equation \eqref{Eq: Bogoliubov map}. We conclude the chapter by presenting a relevant example in which computations can be performed explicitly, see Section \ref{Sec: Examples}.

\section{Lorentzian geometry}
\label{Sec: Geometric preliminaries}
Aim of this section is to succinctly recall the basic notions of Lorentzian geometry that will be used throughout the work. We refer to \cite{ONeill83, Baer_2007} for a comprehensive treatment of these topics, and restrict ourselves here to a concise overview of the definitions and conventions needed for the ensuing discussion. 

Throughout this section, we let $\mcM$ be a smooth, oriented and connected manifold without boundary, that is, $\partial\mcM=\emptyset$. Henceforth, we shall always implicitly assume that $\mcM$ is second-countable and Hausdorff. We shall postpone the discussion on how the notions introduced below extend to manifolds with a timelike boundary to Section \ref{Sec: Geometric setting}. 

We begin our discussion by giving the definition of Lorentzian manifold, see, \textit{e.g.}, \cite[Ch. 3]{ONeill83} or \cite[Sec. 1.3]{Baer_2007}.  

\begin{definition}
\label{Def: Lorentzian manifold}
    A \textbf{Lorentzian manifold} is a pair $(\mcM,g)$, where $\mcM$ is a smooth, $d$-dimensional manifold and $g$ is a smooth, non-degenerate, symmetric $(0,2)$-tensor field with signature $(1,d-1)$, that is, $(+, -, \ldots, -)$.
\end{definition}

\noindent Henceforth, we require that $(\mcM, g)$ is also {\em time-oriented}, namely, that there exists a continuous, everywhere non-vanishing timelike vector field $\chi\in\Gamma^{\infty}(T\mcM)$ which has been selected once and for all. 

\begin{definition}
    \label{Def: spacetime}
 A Lorentzian manifold $(\mcM, g)$ as per Definition \ref{Def: Lorentzian manifold}, together with a choice of time-orientation $\chi \in \Gamma^\infty(T \mcM)$, is called \textbf{spacetime}.
\end{definition}

A piecewise differentiable curve in a spacetime $(\mcM,g)$ is said to be \emph{timelike}, \emph{lightlike}, \emph{causal}, \emph{spacelike}, \emph{future-directed}, or \emph{past-directed} if its tangent vectors, wherever defined, have the corresponding property. Moreover, a piecewise $C^1-$curve $\gamma:I\to\mcM$, with $I \subseteq \mathbb{R}$ open, is called \emph{inextendible} if there exists no piecewise $C^1-$curve
$\widetilde{\gamma}:\widetilde I\to\mcM$, defined on an interval $\widetilde I$ strictly containing $I$, such that $\widetilde{\gamma}\vert_I=\gamma$. In particular, a subset $\Sigma\subset \mcM$ is called a \emph{Cauchy hypersurface} if every inextendible timelike curve in $\mcM$ intersects $\Sigma$ exactly once. 

\begin{definition}
    Given a spacetime $(\mcM, g)$ as per Definition \ref{Def: spacetime}, we call: 
\begin{itemize}
    \item[\ding{104}] \textbf{chronological future} (\textit{resp}. \textbf{past}) of a point $p \in \mcM$ the set of points reached by future (\textit{resp}. past) directed timelike curves issuing from $p$ and we denote it by $I^+(p)$ (\textit{resp}. $I^{-}(p)$). Similarly, the chronological future (\textit{resp}. past) of a subset $\mathcal{O} \subset \mcM$ is defined as $I^\pm(\mathcal{O}) \doteq \bigcup_{p \in \mathcal{O}} I^\pm(p)$. 
    \item[\ding{104}] \textbf{causal future} (\textit{resp}. \textbf{past}) of a point $p \in \mcM$ the set of points (including $p$ itself) reached by future (\textit{resp}. past) directed causal curves and we indicate it by $J^\pm(p)$. Analogously, the causal future (\textit{resp}. past) of a subset $\mathcal{O} \subset \mcM$ is defined as $J^\pm(\mathcal{O}) \doteq \bigcup_{p \in \mathcal{O}} J^\pm(p)$.
    \item[\ding{104}] A subset $\mathcal{O} \subset \mcM$ \textbf{future} (\textit{resp}. \textbf{past}) \textbf{compact} if $\mathcal{O} \cap J^\pm(p)$ is compact for all $p \in \mcM$. 
\end{itemize}
Furthermore, for any $\mathcal{O} \subset \mcM$, we shall denote by $$J(\mathcal{O}) \doteq J^+(\mathcal{O}) \cup J^-(\mathcal{O}).$$
\end{definition}

\begin{definition}
\label{Def: geodesically convex}
    Let $\mathcal{O} \subset \mcM$ be an open subset of a spacetime $(\mcM, g)$, \textit{cf}., Definition \ref{Def: spacetime}. We say that $\mathcal{O}$ is: 
    \begin{itemize}
        \item[\ding{104}] \textbf{geodesically star-shaped} with respect to a fixed $p \in \mcM$ if there exists an open subset $V \subset T_p \mcM$, which is star-shaped with respect to the origin, \textit{i.e.}, $$v \in V \Rightarrow s v \in V, \quad \text{for every} \, s \in [0,1],$$ such that the exponential map at $p$, $\exp_p: V \to \mathcal{O}$, is a diffeomorphism, \textit{cf.} \cite[Ch. 5]{Lee_2018}. 
        \item[\ding{104}] \textbf{geodesically convex} if it is geodesically star-shaped with respect to all $p \in \mathcal{O}$.  
        \item[\ding{104}] \textbf{causal} if $\overline{\mathcal{O}} \subset \mathcal{O}'$, with $\mathcal{O}'$ geodesically convex, and if for all $p, q \in \overline{\mathcal{O}}$, the intersection $(J^+(p) \cap J^+(q)) \cap \mathcal{O}' \subset \overline{\mathcal{O}}$ is compact. 
    \end{itemize}
\end{definition}

On a geodesically convex open set $\mathcal{O} \subset \mcM$, one can introduce a convenient system of local coordinates, as discussed in the following remark, see also \cite[Ch. 5]{Lee_2018}.

\begin{remark}
\label{Rmk: normal coordinates}
Fix $p \in \mcM$ and let $\mathcal{O} \subset \mcM$ be a geodesically convex open neighbourhood of $p$. Denote by $\exp_p: V \subset T_p \mcM \to \mathcal{O}$ the exponential map at $p$ with domain $V$. On $\mathcal{O}$, it is possible to define a local coordinate chart as follows. Choose a basis $\{e_i\}_{i=1, ..., d}$ of $T_p \mathcal{M}$, which yields an isomorphism $$E: \mathbb{R}^d \rightarrow T_p \mathcal{M}, \quad E(x_1, ..., x_d) = x^i e_i.$$ We can thus introduce the coordinate chart $\varphi \doteq E^{-1} \circ \exp_p^{-1}: \mathcal{O} \rightarrow \mathbb{R}^d$. The pair $(\mathcal{O}, \varphi)$ defines \emph{normal coordinates centred at $p \in \mathcal{M}$}. With this choice of coordinates, $(\mathcal{O}, \varphi)$ is diffeomorphic to an open subset of $\mathbb{R}^d$ and the metric $g_p$ at $p$ coincides with the Minkowski metric $\eta$. 
\end{remark}

\begin{definition}
\label{Def: achronal set and Cauchy hypersurface}
    Let $(\mcM, g)$ be a connected, time-oriented Lorentzian manifold. A subset $S \subset \mcM$ is called \textbf{achronal} if and only if each timelike curve intersects $S$ at most once. A \textbf{Cauchy hypersurface} is a subset $\Sigma \subset \mcM$ with the property that every inextensible timelike curve intersects it at exactly one point. 
\end{definition}

\noindent As a direct consequence of the above definition, every Cauchy hypersurface is achronal and any two Cauchy hypersurfaces in $\mcM$ are homeomorphic. In addition, \cite[Ch. 14, Lem. 40]{ONeill83} entails that, if $\Sigma$ is a Cauchy hypersurface in $\mcM$, then $J^\pm(\Sigma)$ is past- and future-compact, respectively. 

\begin{definition}
    \label{Def: causality condition}
Let $(\mcM,g)$ be a Lorentzian manifold as in Definition \ref{Def: Lorentzian manifold}. We say that $(\mcM,g)$ satisfies the \textbf{causality condition} if no closed causal curve exists in $\mcM$. We say that $(\mcM,g)$ is \textbf{strongly causal} if, for every point $p\in\mcM$ and every open neighbourhood $\mathcal{O}\subset\mcM$ of $p$, there exists an open neighbourhood $\mathcal{V}\subset\mathcal{O}$ of $p$ such that any causal curve in $\mcM$ whose endpoints lie in $\mathcal{V}$ is entirely contained in $\mathcal{O}$. 
\end{definition}

\noindent The strong causality condition immediately implies the causality condition. The converse, however, does not hold true in general as illustrated by the following example.

\begin{exampled}
As an example of a spacetime which is causal but not strongly causal, consider the two-dimensional \emph{Misner-type cylinder}, \textit{i.e.}, 
$$\mcM \equiv \mathbb{S}^1 \times \mathbb{R}, \qquad g = -du \, dv + v^2 du^2,$$
where $u \simeq u+2\pi$ is an angular variable, while $v$ is real-valued. A direct computation shows that the only closed causal curve in $\mcM$ is the circle $\{v=0\}$. Let us now construct a new spacetime $\tilde{\mcM}$ by removing one point $p$ from the curve $\{v=0\}$. Then $(\tilde{\mcM}, g)$ is causal in the sense of Definition \ref{Def: causality condition}, since the removal of $p$ destroys the only closed causal curve. Nevertheless, the strong causality condition fails at every point $q \in \tilde{\mcM}$ with $v = 0$. Indeed, causal curves with arbitrarily small non-zero values of $v$ can wind around the cylinder and return arbitrarily close to $q$, thereby violating the defining condition for strong causality, see \cite[Sec. 3.5]{Witten_2020}.
\end{exampled}

Among the plethora of admissible spacetimes, we single out a distinguished class which will be the object of investigation throughout the rest of this work. The reason for restricting our attention to \emph{globally hyperbolic} spacetimes, see Definition \ref{Def: globally hyperbolic manifold}, which in particular satisfy the strong causality condition, is that they provide the natural geometric arena for formulating quantum field theories in an algebraic language. Indeed, already for the real massive scalar field, global hyperbolicity of the underlying background guarantees the well-posedness of the Cauchy problem for the Klein-Gordon operator ruling the dynamics, \textit{cf.}, Section \ref{Sec: Formulation of the Problem}. Moreover, under this assumption, causal propagation is hard-coded in the support properties of the advanced and retarded fundamental solutions, whose difference yields the causal propagator entering the canonical commutation relations. We now recall the precise definition of a globally hyperbolic spacetime.

\begin{definition}
    \label{Def: globally hyperbolic manifold}
    Let $(\mcM, g)$ be a connected, oriented and time-oriented Lorentzian manifold as per Definition \ref{Def: Lorentzian manifold}. We say that $(\mcM, g)$ is \textbf{globally hyperbolic} if it satisfies the following two requirements: 
    \begin{itemize}
        \item[1.] $(\mcM, g)$ is strongly causal, in the sense of Definition \ref{Def: causality condition}, 
        \item[2.] for any pair of points $p, q \in \mcM$, the causal diamond $J^+(p) \cap J^-(q)$ is compact. 
    \end{itemize}
\end{definition}

\begin{remark}
If $(\mcM,g)$ is globally hyperbolic and $\mathcal{O}\subset\mcM$ is a non-empty open subset such that, for every $p,q\in\mathcal{O}$, the set
$(J^+(p)\cap J^-(q)) \cap\mathcal{O}$ is compact in $\mathcal{O}$, then $\mathcal{O}$ is itself globally hyperbolic with the induced metric. In particular, causally convex open subsets of globally hyperbolic spacetimes satisfying this compactness property are again globally hyperbolic. 
\end{remark}

The following theorem gives a convenient characterization of globally hyperbolic spacetimes. A sketch of the proof can be found in \cite[Thm. 1.3.10]{Baer_2007}.

\begin{theorem}
\label{Thm: globally hyperbolic}
Let $(\mcM, g)$ be a spacetime as per Definition \ref{Def: spacetime}. Then, the following three statements are equivalent: 
    \begin{itemize}
        \item[(i)] $(\mcM, g)$ is globally hyperbolic, see Definition \ref{Def: globally hyperbolic manifold}. 
        \item[(ii)] $(\mcM, g)$ admits a Cauchy hypersurface $\Sigma \subset \mcM$ as per Definition \ref{Def: achronal set and Cauchy hypersurface}.
        \item[(iii)] There exists an isometry $\psi: \mathbb{R} \times \Sigma \rightarrow \mathcal{M}$ such that the line element associated to $\psi^* g$ is of the form
\begin{equation}
	\label{Eq: line element psi*g no boundary}
	ds^2 = \beta dt^2 - h_t,
\end{equation}
where $\{t\}\times\Sigma$ is a smooth, spacelike Cauchy hypersurface for all $t\in\bR$, while $t: \mathbb{R} \times \Sigma \rightarrow \mathbb{R}$ is a temporal function. In addition $\beta \in C^{\infty}(\mathbb{R} \times \Sigma;(0,\infty))$, while $\{h_t\}_{t \in \mathbb{R}}$ is a family of smooth Riemannian metrics on $\{t\} \times \Sigma$, varying smoothly with $t$.
    \end{itemize}
\end{theorem}

For the sake of the ensuing discussion, we introduce a notable subclass of globally hyperbolic spacetimes, namely, \emph{standard static spacetimes}, whose definition is recalled here for the reader's convenience.

\begin{definition}
\label{Def: Standard Static Spacetime without boundary}
Let $(\mcM,g)$ be a $d$-dimensional, globally hyperbolic spacetime as per Definition \ref{Def: globally hyperbolic manifold}. We call it \textbf{(standard) static} if, considering its representation as in Equation \eqref{Eq: line element psi*g no boundary}, $\partial_t$ is a timelike Killing field, namely $\beta\neq\beta(t)$ and $h_t=h_0$ for all $t\in\bR$.
\end{definition}

\noindent Standard static spacetimes will play a key r\^ole in the following chapters, since the existence of a preferred time-translation symmetry allows one to exploit spectral methods on the Cauchy hypersurface $\Sigma$ and to construct distinguished classes of states, such as ground states and thermal equilibrium states. They therefore provide a natural setting in which the relation between hyperbolic evolution, Green's operators, and the microlocal structure of two-point functions can be made particularly explicit, see, for instance, \cite{Fulling_1978, Fulling_1981, Kay_1991, Baer_2007, Fewster_2015}.

\begin{exampled}
Let us illustrate some notable instances of globally hyperbolic spacetimes: 
\begin{itemize}
\item[\ding{104}] A standard example of a globally hyperbolic spacetime, in the sense of Definition \ref{Def: globally hyperbolic manifold}, is $d$-dimensional Minkowski spacetime $(\mathbb{R}^d,\eta)$, where $\eta$ denotes the Minkowski metric with mostly minus signature. In global Cartesian coordinates, the associated line element is given by $dt^2-\sum_{i=1}^{d-1} dx_i^2.$
Indeed, identifying $\mathbb{R}^d$ with $\mathbb{R}\times\mathbb{R}^{d-1}$, the metric can be written as $dt^2+h,$ where $h$ is the Euclidean metric on $\mathbb{R}^{d-1}$, independent of $t$. Moreover, each hypersurface $\{t=\mathrm{const.}\}$ is a Cauchy hypersurface. Hence $(\mathbb{R}^d,\eta)$ satisfies item $(iii)$ of Theorem \ref{Thm: globally hyperbolic}. Furthermore, $(\mathbb{R}^d, \eta)$ is also standard static as per Definition \ref{Def: Standard Static Spacetime without boundary}. 
\item[\ding{104}] Let $I \subset \mathbb{R}$ be an open interval and $f: I \to \mathbb{R}$ be a smooth, positive function. Denote by $(\mathrm{N}, h)$ a connected Riemannian manifold. Then, the manifold $\mcM = I \times \mathrm{N}$, where $\mathrm{N}$ with metric $g = - dt^2 + f(t)^2 h$, is globally hyperbolic, provided that $(\mathrm{N}, h)$ is complete. A notable example is provided by $d-$dimensional \emph{de Sitter spacetime} where $I = \mathbb{R}$, $\mathrm{N} = \mathbb{S}^{d-1}$, $h$ is the canonical metric of $\mathbb{S}^{d-1}$ and $f(t) = \cosh(t)$. By contrast, \emph{anti-de Sitter spacetime} is not globally hyperbolic, see Example \ref{Ex: AdS}.
\end{itemize}
\end{exampled}

For later convenience, we also give the following definitions. 

\begin{definition}
\label{Def: spacelike and timelike compact set}
Let $(\mcM,g)$ be a globally hyperbolic spacetime. A closed subset $A \subset \mcM$ is called 
\begin{itemize}
    \item[\ding{104}] \textbf{timelike compact} if there exist two real numbers $a < b$ such that
\begin{equation*}
A \subset t^{-1}([a,b]),
\end{equation*}
with $t:\mcM \to \mathbb{R}$ a smooth Cauchy temporal function. This entails that the subset $A$ is contained between two smooth spacelike Cauchy hypersurfaces. 
\item[\ding{104}] \textbf{spacelike compact} if there exists a compact subset $K\subset \mcM$ such that
\begin{equation*}
A \subset J(K).
\end{equation*}
Equivalently, the set $A \cap \Sigma$ is compact for every smooth spacelike Cauchy hypersurface $\Sigma \subset \mcM$.
\end{itemize}
\end{definition}

Having fixed the geometric background, we now introduce one further ingredient which will play a central r\^ole in the computation of explicit, local expressions for Green's operators and parametrices in Section \ref{Sec: Dynamics and fundamental solutions for a real scalar field}. To lay the groundwork for these constructions, we introduce a useful local function of the geodesic distance, namely the \emph{Synge's world function}, and briefly recall some of its most notable properties, \textit{cf}. \cite[Sec. 1.5]{Poisson_2011}.

\begin{definition}
\label{Def: Synge's world function on manifolds without boundary}
Let $(\mathcal{M}, g)$ be a globally hyperbolic spacetime with empty boundary as per Definition \ref{Def: globally hyperbolic manifold}. Fix $p \in \mathcal{M}$ and consider any among its geodesically convex open neighbourhoods $\mathcal{O} \subset \mathcal{M}$ as per Definition \ref{Def: geodesically convex}. For any pair of points $p', p'' \in \mathcal{O}$, let $\gamma: [0,1] \rightarrow \mathcal{O}$ be the unique geodesic connecting $p' =: \gamma(0)$ and $p'' =: \gamma(1)$. We call \textbf{ Synge's world function} on $\mathcal{O} \times \mathcal{O}$, the smooth function
\begin{equation}
    \label{Eq: Synge's world function on manifolds without boundary}
   \sigma_{\mathcal{O}} (p',p'') \doteq \frac{1}{2} \int_0^1 g(\dot{\gamma}(s),\dot{\gamma}(s)) ds.
\end{equation}
\end{definition}

For the sake of notational brevity, we shall henceforth suppress the subscript $\mathcal{O}$ in Equation \eqref{Eq: Synge's world function on manifolds without boundary}, leaving understood that the Synge's world function in the present setting is intrinsically local. 

\begin{remark}
Fix a point $p \in \mathcal{M}$ and consider any among its geodesically convex normal neighbourhoods $\mathcal{O} \subseteq \mathcal{M}$. 
We denote by $\sigma_\mu \doteq \partial_\mu \sigma$, where $\partial_{\mu}$ are the partial derivatives subordinated to the choice of normal coordinates in $\mathcal{O}$, see \cite[Ch. 5]{Lee_2018}. It holds that
	\begin{equation}
		\label{Eq: notable relations with sigma}
			\sigma^\mu \sigma_\mu = 2\sigma. 
	\end{equation} 
Furthermore, for any smooth function $f:\mathcal{O} \to\bR$ depending only on $\sigma$, the action of derivative operators can be rewritten as follows: 
\begin{equation}
	\label{Eq: derivative operators with sigma, sigma-}
	\begin{cases}
		\partial_{\mu} = \sigma_\mu \frac{\partial}{\partial \sigma}, \\
		\Box_g = \sigma^{\mu}{}_\mu \frac{\partial}{\partial \sigma} + 2\sigma \frac{\partial^2}{\partial \sigma^2},
	\end{cases}
\end{equation}
where we employed the notation $\sigma_{\mu \, \nu}\doteq \nabla_{\mu} \sigma_{\nu}$ and $g^{\mu \, \nu} \sigma_{\mu \, \nu} \doteq \sigma^{\mu}{}_{\mu}$.
\end{remark}

To conclude the section, we introduce one last convention. 

\begin{definition}
    \label{Def: coinciding point limit}
    Given a spacetime $(\mcM,g)$ as per Definition \ref{Def: spacetime} and a geodesically convex open neighbourhood $\mathcal{O} \subseteq \mcM$ of a point $p \in \mathcal{M}$ in the sense of Definition \ref{Def: geodesically convex}, for any scalar, continuous function $B:\mathcal{O}\times\mathcal{O}\to\bC$, we can define its {\bf coinciding point limit} as
\begin{equation}
\label{Eq: Coinciding Point limits}
	[B]:\mathcal{O}\to\bC,\quad p^\prime\mapsto [B](p^\prime)\doteq B(p',p').
\end{equation}
\end{definition}

In particular, as shown in \cite[Sec. 3]{Poisson_2011}, we can apply the above definition to some notable functions constructed out of the geodesic distance, for instance,
\begin{equation}
\label{Eq: Notable Coinciding Point Limits}
[\sigma_{\mu \, \nu}] = g_{\mu \, \nu}\quad\textrm{and}\quad [\sigma^{\mu}{}_{\mu}] = d,
\end{equation} 
where $d$ is the dimension of the underlying manifold.

\section{Quantum field theory on vector bundles}
\label{Sec: Quantum field theory on vector bundles}
Having introduced the necessary geometric preliminaries, we can now turn our attention to classical and quantum fields, regarded as smooth sections of a suitable vector bundle. This general framework provides the natural language for the analysis carried out in the rest of this work. Indeed, vector bundles allow one to treat fields as geometric objects over spacetime, while encoding both their kinematical content and their dynamical behaviour in an intrinsic way. This perspective is particularly useful on curved backgrounds, where there is in general no preferred notion of vacuum state and no global Fourier transform to momentum space analogous to the one available in Minkowski spacetime.

For these reasons, we shall adopt the algebraic viewpoint. Instead of starting from a distinguished Hilbert space representation, one first constructs an abstract algebra of observables associated with the field theory. The classical dynamics enters through the differential operator governing the equations of motion and through the corresponding fundamental solutions, which encode causal propagation, see Sections \ref{Sec: Classical dynamics on vector bundles} and \ref{Sec: Dynamics and fundamental solutions for a real scalar field}. Quantization is then implemented at the level of the algebra via a suitable deformation of the algebra product, \textit{cf.}, Section \ref{Sec: Deformation Quantization}. In this picture, (algebraic) states are understood as positive, normalized linear functionals on the quantum algebra. In this way, the separation between observables and states becomes explicit: the former describe the intrinsic content of the theory, whereas the latter encode the possible physical preparations.

After presenting the kinematical and classical structures in the general setting of vector bundles, we specialize to the case of a real,  massive scalar field. This will serve as the main model throughout the work and will allow us to introduce explicitly the relevant quantization procedures and the perturbative construction of interacting observables, thereby highlighting the computational efficiency of the pAQFT framework. 

For a more detailed account of the algebraic approach to quantum field theory, we refer the reader to the existing literature. In particular, \cite{brunetti2019algebraic} provides a systematic treatment of the real scalar field at the classical level, including the r\^ole of the equations of motion, fundamental solutions, and the associated symplectic structure. For the quantum theory and, more specifically, for the construction of the algebra of observables, the r\^ole of states, the microlocal formulation of the Hadamard condition, and the perturbative treatment of interactions, we mainly refer to \cite{Rejzner_2016, Brunetti_1996, brunetti, klaus}.

\subsection{Kinematical structure}
\label{Sec: kinematical structure}
Let $(\mcM, g)$ be a $d-$dimensional globally hyperbolic spacetime as per Definition \ref{Def: globally hyperbolic manifold}. Consider thereon some finite-rank vector bundle $E \equiv E[\mcM, \pi, V]$, where the fibre $V$ is a finite-dimensional vector space, \textit{i.e.}, $\text{dim} (V) = n \in \mathbb{N}$. We denote by $\mathcal{E}(\mcM, E) \doteq \Gamma^{\infty}(\mcM, E)$ the \textbf{configuration space} of the field theory under scrutiny, corresponding to the space $C^\infty(E \leftarrow \mcM)$ of smooth sections of the bundle $E$. 

\begin{exampled} We now present some illustrative examples of configuration spaces.
    \begin{itemize}
        \item[(i)] Consider $n \in \mathbb{N}$ real or complex scalar fields on $(\mcM, g)$. In this case, $E \equiv E[\mcM, \pi, \mathbb{K}^n]$ is the trivial $\mathbb{K}$-vector bundle over $\mcM$, \textit{i.e.}, $E$ is globally diffeomorphic to $\mcM \times \mathbb{K}^n$. Smooth sections of this bundle $\mathcal{E}(\mcM, E) \doteq \Gamma^{\infty}(\mcM, E) \simeq C^{\infty}(\mcM) \otimes \mathbb{K}^n$ correspond to \emph{field multiplets}, where $\otimes$ denotes the algebraic tensor product. In particular, for a real scalar field, $E \simeq \mcM \times \mathbb{R}$. In this case, the kinematical field configurations are identified with smooth, real-valued functions on $\mcM$, that is, $\mathcal{E}(\mcM) \doteq \Gamma^{\infty}(\mcM \times \mathbb{R}) \simeq C^{\infty}(\mcM, \mathbb{R})$. 
        \item[(ii)] Under the additional assumptions that $\mcM$ is spin with a trivial spin bundle $S\mcM$, the r\^ole of $E$ is played the Dirac bundle $D\mcM = S\mcM \times_{\sigma_d} \Sigma_d$, where $\Sigma_d \simeq \mathbb{C}^{N_d}$ is the \emph{spinor space}, whilst $\sigma_d: \text{Spin}(d) \rightarrow GL(\Sigma_d)$ is the \emph{spinor representation}, see, \textit{e.g.}, \cite{LawsonMichelsohn1989}. Spinor fields are smooth sections of the Dirac bundle, \textit{i.e.}, $\Gamma^{\infty}(D\mcM) \simeq C^{\infty}(\mcM, \Sigma_d)$. 
        \item[(iii)] Let $\mathrm{G}$ be a compact Lie group and denote by $(\mathfrak{g}, [\cdot, \cdot]_\mathfrak{g})$ the corresponding Lie algebra. For Yang-Mills theories with a trivial principal bundle $\mathrm{P} \simeq \mathcal{M} \times \mathrm{G}$, the adjoint bundle $ \text{Ad}(\mathrm{P}) \simeq \mcM \times \mathfrak{g}$ plays the r\^ole of the vector bundle $E$. In this setting, the space of field configurations coincides with the space of $\mathfrak{g}-$valued $1-$forms on $\mcM$, \textit{i.e.}, $\mathcal{E}(\text{Ad}(\mathrm{P})) \doteq \Omega^1 (\mcM, \text{Ad}(\mathrm{P})) \simeq \Omega^1 (\mcM, \mathfrak{g})$  -- see \cite[Ch. 7]{Rejzner_2016}. 
    \end{itemize}
\end{exampled}

The configuration space $\mathcal{E}(\mcM, E)$ can be equipped with a Fréchet topology induced by a suitable family of seminorms, constructed as follows.
Since per hypothesis $\mcM$ is a smooth, second-countable, Hausdorff manifold and, hence, paracompact, it can be endowed with a Riemannian metric, $g_R \in \Gamma^\infty(T^*\mcM \otimes_s T^*\mcM)$ such that, at any point $p \in \mcM$, $(g_R)_p$ yields a positive-definite inner product on $\mcM$. On the finite-rank vector bundle $E$, choose a fibre metric $h$, \textit{i.e.}, a smooth section of $E^* \otimes E^*$ which is symmetric and positive-definite pointwise\footnote{More precisely, we call \emph{fibre metric} on $E$ a map $h: E \times_\mcM E \rightarrow \mathbb{R}$ such that for every $p \in \mcM$, $h_p = h \vert_{{E_p} \times{E_p}}$ is a positive-definite inner product on the finite-dimensional vector space $E_p$ and the map $p \mapsto h_p(s(p), s'(p))$ is smooth for any $s,s' \in \Gamma^{\infty}(\mcM, E)$.}, and a connection $\nabla^E$ compatible with $h$, namely, $X(h(s,s')) = h(\nabla^E_X s, s') + h(s, \nabla^E_X s')$ for all $X \in \mathfrak{X}(\mcM)$ and $s,s' \in \Gamma^\infty(E)$. Let $\{K_m\}_{m \in \mathbb{N}}$ be an exhaustion of $\mcM$ by compact sets\footnote{We say that $\{K_m\}_{m \in \mathbb{N}}$ is an \emph{exhaustion by compact sets of $\mcM$} if, for all $m \in \mathbb{N}$, $K_m \subset \mcM$ are compact sets such that $K_m \subset \mathring{K}_{m+1}$ and $\mcM = \bigcup_{m \in \mathbb{N}} K_m$.}. Define the seminorms
\begin{equation}
    \label{Eq: Frechet seminorms}
    p_{j, m} (s) \doteq \sup_{x \in K_m} || \nabla^j s(x) ||_{g_R, h}, \quad \, s \in \Gamma^\infty(E),
\end{equation}
where $\nabla^j$ denotes the covariant derivative, whilst $||\cdot||_{g_R, h}$ is the norm on $T^* \mcM^{\otimes_j} \otimes E$ induced by the Riemannian norm $||\cdot||_{g_R}$ and the fibre metric norm $||\cdot||_h \doteq \sqrt{h_x(\cdot,\cdot)}$. The family of seminorms $\{p_{j,m}\}_{j, m}$ defines a locally convex topology $\tau$ on $\mathcal{E}(\mcM, E) \equiv \Gamma^\infty(E)$, which is therefore a nuclear Fréchet space, \textit{cf}., \cite[Ch. 10]{Treves_1967}, in particular, Example I. for the discussion of the trivial bundle case. 


\begin{remark}
For the sake of completeness, we present an alternative, albeit equivalent, way to endow $\mathcal{E}(\mcM, E)$ with a Fréchet topology, in the same spirit of \cite[Ch. VI, Sec. 30]{Kriegl_1997}. 
Consider an atlas $\{(U_{\alpha}, \varphi_{\alpha})\}$ of $\mcM$ and let $\psi_{\alpha}: E \vert_{U_{\alpha}} \rightarrow U_{\alpha} \times \mathbb{R}^n$ be a local trivialization of $E$ over $U_{\alpha}$. Any compact set $K_m \subset \mcM$ of the exhaustion $\{K_m\}_{m \in \mathbb{N}}$ admits a finite sub-cover, that is, $K_m \subset \bigcup_{i =1}^N U_{\alpha_i}$. On each compact set $K_{m, i} \doteq K_m \cap U_{\alpha_i}$, we introduce the collection of seminorms 
\begin{equation}
    \label{Eq: Frechet seminorms 2}
    p_{K_{m,i}, j} (s) \doteq \sup_{x \in K_{m, i}} \max_{|\beta| \le j} | \partial^\beta (s_{i})(x)|,
\end{equation}
where $s_{i} \doteq \text{pr}_2 \circ \psi_{\alpha_i} \circ s \vert_{U_{\alpha_i}}$, $\text{pr}_2: U_\alpha \times \mathbb{R}^n \rightarrow \mathbb{R}^n$ being the natural projection onto the second factor of the local trivialization. Equation \eqref{Eq: Frechet seminorms 2} does not depend on the choice of the atlas nor on any other geometric data, including the choice of a local trivialization of $E$. Consequently, it can be proven that the topology induced by the seminorms Equation \eqref{Eq: Frechet seminorms 2} is equivalent to the one induced by Equation \eqref{Eq: Frechet seminorms}. 
\end{remark}

In this context, physically relevant observables can be modelled -- both at a classical and quantum level -- as smooth functionals from the configuration space $\mathcal{E}(\mcM, E)$ of the underlying theory to the complex field $\mathbb{C}$. The reason for considering complex-valued objects, as opposed to real-valued ones, lies in the fact that the quantization procedure, even for real field theories, inherently involves the introduction of a complex structure. 
Henceforth, we shall confine our attention to those complex-valued functionals $F: \mathcal{E}(\mcM, E) \rightarrow \mathbb{C}$, which are smooth in the Bastiani sense, \textit{cf.}, \cite{Bastiani_1964}, \cite{Hamilton_1982}, \cite{Milnor_1984}, \cite{Nee_2006}. In particular, to define the functional derivatives of such $F$, we shall adopt the Michal-Bastiani notion of differentiability, which we recall here for the reader's convenience, see also \cite{Michal_1940} and \cite{Michor_1984}.

\begin{definition}
\label{Def: Bastiani smoothness}
Let $F: \mathcal{U} \subseteq \mathcal{E}(\mcM, E) \rightarrow \mathbb{C}$ be a map, where $\mathcal{U}$ denotes an open subset of the Fréchet space $\mathcal{E}(\mcM, E)$. The (first) directional derivative $F^{(1)}$ of $F$ at $\varphi$ in the direction $\eta \in \mathcal{E}(\mcM, E)$, if it exists, is defined as 
\begin{equation}
\label{Eq: 1st derivative}
    \langle F^{(1)}(\varphi), \eta \rangle \doteq \lim_{s \rightarrow 0} \frac{F(\varphi + s\eta) - F(\varphi)}{s}. 
\end{equation}
We say that: 
\begin{itemize}
    \item[\ding{104}] $F$ is \emph{differentiable} at $\varphi$ if the limit in Equation \eqref{Eq: 1st derivative} exists for all $\eta \in \mathcal{E}(\mcM, E)$,
    \item[\ding{104}] $F$ is \emph{continuously differentiable} if it is differentiable at all $\varphi \in \mathcal{U}$ and the map $F^{(1)}: \mathcal{U} \times \mathcal{E}(\mcM, E) \to \mathbb{C}, (\varphi, \eta) \mapsto  \langle F^{(1)}(\varphi), \eta \rangle$ is jointly continuous with respect to the product topology on $\mathcal{U} \times \mathcal{E}(\mcM, E)$. In this case, for each $\varphi \in \mathcal{U}$, the map $F^{(1)}(\varphi): \mathcal{E}(\mcM, E) \to \mathbb{C}$ is a continuous linear functional. 
    \item[\ding{104}] $F$ is \emph{of class $C^k$ for $k \in \mathbb{N}$}, if the map 
    \begin{flalign}
        \label{Eq: higher functional derivatives}
        \notag
        F^{(k)}: \mathcal{U} \times &\underbrace{\mathcal{E}(\mcM, E) \times \ldots \times \mathcal{E}(\mcM, E)}_{k-\text{times}} \to \mathbb{C} \\ \langle F^{(k)}(\varphi), \eta_1 \otimes \ldots \otimes \eta_k \rangle &\doteq \frac{\partial^k}{\partial s_1 \ldots \partial s_k} F(\varphi + s_1 \eta_1 + \ldots + s_k \eta_k) \bigg \vert_{s_1 = \ldots = s_k = 0},
    \end{flalign}
is jointly continuous in the locally convex topology of $\mathcal{U} \times \mathcal{E}(\mcM, E)^{k}$. 
\end{itemize}
We say that $F$ is \emph{Bastiani smooth}, if it is $C^k$ for any $k \in \mathbb{N}.$
\end{definition}

\noindent Notice that, per definition, if $F^{(1)}$ exists, it can be read as an element of the complexified (topological) dual space $\mathcal{E}'(E) \otimes \mathbb{C}$. Furthermore, if $F: \mathcal{E}(\mcM, E) \rightarrow \mathbb{C}$ is Bastiani smooth as per previous definition, then its $k-$th functional derivatives $F^{(k)}(\varphi)$ are $k-$linear and continuous as complex-valued maps defined on $\mathcal{E}(\mcM, E)^k$ for each $k \in \mathbb{N}$. We denote by \begin{equation}
    \label{Eq: space of functionals on E}
    \mathcal{F}(E) \doteq \{F: \mathcal{E}(\mcM, E) \to \mathbb{C} \, | \, F \, \text{is Bastiani smooth in the sense of Definition \ref{Def: Bastiani smoothness}} \},
\end{equation}
the \textbf{space of functionals} of the underlying field theory.

\begin{remark}
\label{Rmk: higher functional derivatives}
Via the Schwartz kernel theorem \cite[Ch. 5]{Hormander_1990}, the functional derivatives $F^{(k)}(\varphi)$ can be identified  with a distributional section of $(E^*)^{\boxtimes k}$, \textit{i.e.}, $F^{(k)}(\varphi) \in \mathcal{D}'(\mcM^k, (E^*)^{\boxtimes k})$, where the symbol $\boxtimes$ refers to the external tensor product of vector bundles, while $E^*$ is the dual bundle to $E$, see \cite{Kobayashi_1963} for additional details. 
\end{remark}

First and foremost, we need to equip the space $\mathcal{F}(E)$ with a suitable notion of \emph{localisation} of functionals on the spacetime manifold $\mathcal{M}$. The underlying motivation is that physical observables are intrinsically local. Therefore, in the framework of algebraic quantum field theory, one aims to associate algebraic structures to bounded regions of spacetime in a way compatible with causality, \textit{cf.}, \cite{brunetti}, \cite{Haag_1996}, \cite{Araki_1999}. In this regard, it is essential to distinguish functionals according to the region of spacetime on which they effectively depend. This allows one to determine whether a given observable is localized in a prescribed region and, consequently, to organize $\mathcal{F}(E)$ into a net of local algebras $\mathcal{O} \mapsto \mathcal{A}(\mathcal{O})$ indexed by suitable spacetime domains $\mathcal{O} \subset \mathcal{M}$. More precisely, localisation provides the appropriate framework to formulate Einstein causality, namely, if $\mathcal{O}_1$ and $\mathcal{O}_2$ are spacelike separated regions, all observables in $\mathcal{A}(\mathcal{O}_1)$ commute with all observables in $\mathcal{A}(\mathcal{O}_2)$. From a functional analytic viewpoint, the localisation properties of functionals also play a crucial r\^ole in ensuring that algebraic operations remain compatible with the microlocal regularity conditions required for their well-definiteness, see \cite{Hormander_1990},\cite{Brunetti_1996}, \cite{Rejzner_2016}. To this end, we introduce the notion of \emph{spacetime support} of functionals. 

\begin{definition}
    \label{Def: spacetime support}
    Let $F \in \mathcal{F}(E)$ be as per Equation \eqref{Eq: space of functionals on E}. We call \emph{spacetime support} of $F$ the set 
    \begin{equation}
        \label{Eq: spacetime support}
        \text{supp}(F) \doteq \{ p \in \mcM \, | \, \forall \mathcal{O}_p, \exists \eta, \theta \in \mathcal{E}(\mcM, E), \text{supp}(\theta) \subset \mathcal{O}_p \, \text{such that} \, F(\eta + \theta) \ne F(\eta) \}, 
    \end{equation}
where $\mathcal{O}_x \subset \mcM$ is a neighbourhood of $x$ in $\mcM$. 
\end{definition}

\begin{remark}
Definition \ref{Def: spacetime support} can be generalised to functions of several variables. For instance, the spacetime support of the $k-$th functional derivatives of $F$, $F^{(k)}(\varphi): \mathcal{E}(\mcM, E)^k \to \mathbb{C}$, is characterised as 
\begin{flalign}
\notag 
    \label{Eq: spacetime support of functional derivatives}
    \text{supp}(F^{(k)}(\varphi)) \doteq \{&p \in \mcM \, | \, \forall \mathcal{O}_p \, \text{neighbourhood of} \, x, \\ & \notag  \exists \eta_1, \ldots, \eta_k, \theta  \in \mathcal{E}(\mcM, E), \text{supp}(\theta) \subset \mathcal{O}_p, \\ &\notag \text{such that} \, F(\eta_1, \ldots, \eta_i + \theta, \ldots, \eta_k) \ne F(\eta_1, \ldots, \eta_k), \\ & \text{for some} \, i \in \{1, \ldots, k\}\}.
\end{flalign}
\end{remark}

Although $\mathcal{F}(E)$ can be endowed with an algebra structure via the pointwise product of functionals, see Definition \ref{Def: classical algebra} below, a central aspect of the algebraic framework is the deformation of this product in order to encode features of the underlying physical model, \textit{e.g.}, the quantum correlations. This deformation naturally yields expressions involving products between functional derivatives and certain singular distributional kernels. Yet, such products are not always well-defined, on account of H\"ormander’s criterion \cite[Thm. 8.2.10]{Hormander_1990}, see also Appendix \ref{App: microlocal analysis}. To overcome this obstruction, it is necessary to restrict the class of functionals under consideration by imposing suitable conditions on their singular structure. In the following we shall make extensive use of concepts and tools proper of microlocal analysis. A succinct summary is available in Appendix \ref{App: microlocal analysis}, while an extensive analysis can be found in \cite{Hormander_1990}.

\begin{notation}
\label{Not: dotted product}
For the sake of notational brevity, henceforth we set $\mathring{T}^*\mcM := T^*\mcM \setminus \{\boldsymbol{0} \}$, where $\boldsymbol{0}$ denotes the zero section. Furthermore, given two cones $\Gamma_a, \Gamma_b \subset \mathring{T}^* \mcM$, we define their dotted product 
\begin{equation*}
    \Gamma_a \dot{\times} \Gamma_b \doteq (\Gamma_a \times \Gamma_b) \cup (\boldsymbol{0} \times \Gamma_b) \cup (\Gamma_a \times \boldsymbol{0}) \subset \mathring{T}^*(\mcM \times \mcM).  
\end{equation*}
More generally, for a cone $\Gamma \subset \mathring{T}^*\mcM$, its $k-$fold dotted product is defined as
\begin{equation}
    \label{Eq: nfold dot product}
    \Gamma^{\dot{\times} k} = \{(x_1, \ldots, x_k; \xi_1, \ldots, \xi_k) \in \mathring{T}^* \mcM^k \, | \, \xi_j \in \Gamma \cup \{\boldsymbol{0}\}, \forall j, (\xi_1, \ldots, \xi_k) \ne 0 \}.
\end{equation}
\end{notation}

\begin{definition}
    \label{Def: microcausal, regular and local functional}
With the notation introduced in \ref{Not: dotted product}, a functional $F \in \mathcal{F}(E)$ as in Equation \eqref{Eq: space of functionals on E} is said to be: 
\begin{itemize}
\item[\ding{104}] \textbf{polynomial} if there exists $\tilde{k}\in\mathbb{N}$ such that $F^{(k)}=0$ for all $k\geq\tilde{k}$, \textit{cf.}, Equation \eqref{Eq: higher functional derivatives}. We indicate by $\mathcal{P}(E) \subset \mathcal{F}(E)$ the collection of all polynomial functionals. 
\item[\ding{104}] \textbf{microcausal} if, for all $\varphi \in \mathcal{E}(\mcM, E)$ and for all $k \in \mathbb{N}$, 
\begin{equation}
\label{Eq: microcausal condition}
    \operatorname{WF}(F^{(k)}(\varphi)) \subseteq \Xi_k, \quad \Xi_k \doteq T^* (\mcM^k \setminus \Gamma_k),
\end{equation}
with 
\begin{flalign*}
    \Gamma_k \doteq (\overline{V}^+)^{\dot{\times} k} \cup (\overline{V}^-)^{\dot{\times} k} = &\{(x_1, \ldots, x_k; \xi_1, \ldots, \xi_k) \in \mathring{T}^*\mcM^k \, \vert \, \xi_j \notin \overline{V}^+_{x_j}, \forall j \} \\ &\cup \{(x_1, \ldots, x_k; \xi_1, \ldots, \xi_k) \in \mathring{T}^*\mcM^k \, \vert \, \xi_j \notin \overline{V}^-_{x_j}, \forall j \}
\end{flalign*}
where $\overline{V}^\pm_x$ are the counterpart in $T^*_x \mcM^k$ of the future $(+)$ and past $(-)$ light cones at $x \in \mcM$ and $\operatorname{WF}(F^{(k)}(\varphi))$ is defined in the sense of vector-valued distributions, \textit{cf}., Definition \ref{Def: WF vector valued distributions}. We denote by $\mathcal{F}_{\mu c}(E)$ the space of microcausal functionals and we call microcausal polynomial functional any element of $\mathcal{P}_{\mu c}(E) \doteq \mathcal{F}_{\mu c}(E) \cap \mathcal{P}(E)$.
\item[\ding{104}] \textbf{regular} if $F^{(k)} \in \mathcal{D}(\mathcal{M}^k, (E^*)^{\boxtimes k})$ for all $k \in \mathbb{N}$. The space of regular functionals will be denoted by $\mathcal{F}_{reg}(E)$, while the collection of regular functionals which are also of polynomial type is defined by $\mathcal{P}_{reg}(E) \doteq \mathcal{F}_{reg}(E) \cap \mathcal{P}(E)$.
\item[\ding{104}] \textbf{local} if, for any fixed field configuration $\overline{\varphi} \in \mathcal{E}(\mcM, E)$, there exists $\mathcal{U} \subset \mathcal{E}(\mcM, E)$ open neighbourhood of $\overline{\varphi}$, and $k \in \mathbb{N}$ such that 
    \begin{equation}
        \label{Eq: local functionals}
        F(\varphi) = \int_\mcM \alpha(j^k_x(\varphi)), \quad \text{for all} \, \varphi \in \mathcal{U}, 
    \end{equation}
    where $\alpha$ is a density-valued function on the jet bundle and $j^k_x(\varphi)$ denotes the $k-$th jet prolongation of $\varphi$, see Appendix \ref{App: Jet bundles}. We indicate by $\mathcal{F}_{loc}(E)$ the space of local functionals. In addition, we denote by $\mathcal{P}_{loc}(E) \doteq \mathcal{F}_{loc}(E) \cap \mathcal{P}(E)$ the space of local polynomial functionals. 
\end{itemize}
\end{definition}

\begin{remark}
An equivalent formulation of the microcausal condition in
Equation~\eqref{Eq: microcausal condition} is obtained by requiring that
$$
    \operatorname{WF}\big(F^{(k)}(\varphi)\big)\cap \Gamma_k=\emptyset,
$$
for every $\varphi\in \mathcal{E}(\mcM, E)$ and every $k\in\mathbb{N}$,
see also \cite[Def.~4.1]{hawkins2024}. Observe that, in the literature, one often imposes the additional requirement that the map $\varphi \mapsto F^{(1)}(\varphi)$ be smooth from $\mathcal{E}(\mcM, E)$ to
$\mathcal{E}(E^*)^{\mathbb{C}}$; see, for instance, \cite{brunetti2012}. Microcausal functionals satisfying this stronger condition are sometimes referred to as
\emph{strongly microcausal}.
\end{remark}

\begin{remark}
Observe that if $F \in \mathcal{F}_{loc}(E)$, then the distribution $F^{(k)}(\varphi)$ has support on the thin diagonal $$\text{Diag}_k(\mcM) \doteq \{(x_1, \ldots, x_k) \in \mcM^k \, | \, x_1 = \ldots = x_d \}.$$
\end{remark}

The space of microcausal functionals $\mathcal{F}_{\mu c}(E)$ can be endowed with a natural locally convex topology. To this avail, let $\mathcal{E}'_{\Xi_k}(\mcM^k)$ denote the space of compactly supported distributions on $\mcM^k$ whose wavefront set is contained in the open cone $\Xi_k$. This space is equipped with the inductive limit topology over a countable family of spaces $(\mathcal{D}'_C(\mcM^k), \tau_H)$, where $C \subset \Xi_k$ ranges over suitable closed cones, see \cite[Lemma 4.0.18]{brunetti2019algebraic}. Here $\tau_H$ denotes the H\"ormander topology, see, \textit{e.g.}, \cite[Sec. 8.2]{Hormander_1990}. After complexification, these spaces are used to define the corresponding topology on $\mathcal{F}_{\mu c}(E)$. However, with this choice one obtains a non-complete topological vector space, see \cite{klaus}. An alternative approach to the problem was developed in \cite{DB14}. It consists in replacing the H\"ormander topology on $\mathcal{D}'_C(\mcM^k)$ with the normal topology $\tau_N$. Together with a suitable modification of the definition of microcausal functionals, this construction yields a complete locally convex space. Since these functional-analytic refinements are not needed for the purposes of the present work, we shall not discuss them further, \textit{cf}. \cite{Rejzner_2016}.

On the space of microcausal functionals $\mathcal{F}_{\mu c}(E)$, one can define
a binary operation
\begin{flalign*}
    \cdot: \mathcal{F}_{\mu c}(E) \times \mathcal{F}_{\mu c}(E)
    &\to \mathcal{F}_{\mu c}(E), \\
    (F_1, F_2) &\mapsto F_1\cdot F_2 \doteq \iota^*(F_1\otimes F_2),
\end{flalign*}
where $\iota^*$ denotes the pullback induced by the diagonal map on $\mathcal{E}(\mcM, E)$
\begin{equation*}
    \iota: \mathcal{E}(\mcM, E) \to \mathcal{E}(\mcM, E)\times \mathcal{E}(\mcM, E),
    \qquad
    \varphi \mapsto \iota(\varphi)\doteq (\varphi,\varphi).
\end{equation*}
This operation is commutative and is called the \emph{pointwise product}. Explicitly,
given $F_1, F_2 \in \mathcal{F}_{\mu c}(E)$, their pointwise product is defined by
\begin{equation}
    \label{Eq: pointwise product}
    (F_1 \cdot F_2)(\varphi)\doteq F_1(\varphi) F_2(\varphi),
    \qquad \varphi\in\mathcal E(E).
\end{equation}

\noindent We observe that Equation \eqref{Eq: pointwise product} might be ill-defined since it involves the pull-back of the tensor product of two distributions along the diagonal. Yet, all the assumptions that we make on the structural properties of the underlying functionals entail that this is not case, as one can see using microlocal techniques \cite{Hormander_1990}.

\begin{remark}
\label{Rmk: multi-local functionals}
The space $\mathcal{F}_{loc}(E)$ of local functionals is of particular interest,
as its elements represent the local physical observables of the theory, see, for instance, Chapter \ref{Chapter 4}. Yet, $\mathcal{F}_{loc}(E)$ is not, in general, closed under the pointwise product
introduced in Equation \eqref{Eq: pointwise product}. Indeed, the product of two
local functionals is typically not local, but rather multi-local. This motivates the introduction of the space $\mathcal{F}_{m-loc}(E)$ of multi-local
functionals, defined as the algebraic closure of $\mathcal{F}_{loc}(E)$ under
the pointwise product. 
\end{remark}

\noindent On $\mathcal{F}_{\mu c}(E)$ one can also define an involution by
\begin{equation}
    \label{Eq: involution}
    *: \mathcal{F}_{\mu c}(E) \to \mathcal{F}_{\mu c}(E),
    \qquad
    F^*(\varphi) \doteq \overline{F(\varphi)},
    \qquad
    \varphi \in \mathcal{E}(\mcM, E),
\end{equation}
where $\overline{(\cdot)}$ denotes complex conjugation in $\mathbb{C}$. With these operations at hand, we can introduce the following definition.

\begin{definition}
\label{Def: classical algebra}
We call \textbf{classical microcausal algebra} the commutative, unital $^*$-algebra $$\mathcal{A}_{cl}(E) \doteq (\mathcal{F}_{\mu c}(E), \cdot, \ast), $$
of microcausal functionals $\mathcal{F}_{\mu c}(E)$ as per Definition \ref{Def: microcausal, regular and local functional}, where $\cdot$ is the pointwise product in Equation \eqref{Eq: pointwise product}, while $\ast$ is the involution as per Equation \eqref{Eq: involution}. Moreover, since $\mathcal{F}_{m-loc}(E) \subset \mathcal{F}_{\mu c}(E)$ is stable under both the pointwise product and the involution, $$\mathcal{A}_{cl, m-loc}(E) \doteq (\mathcal{F}_{m-loc}(E), \cdot, \ast),$$ defines a commutative, unital $*$-subalgebra of the classical microcausal
algebra $\mathcal{A}_{cl}(E)$.
\end{definition}

\begin{remark}
With a manifest notation, we denote by
\begin{equation*}
\mathrm{Pol}_{cl}(E)
    \doteq
    \big(\mathcal{P}_{\mu c}(E),\cdot, \ast\big)
\end{equation*}
the \emph{classical algebra of microcausal polynomial functionals}. Since the
pointwise product of two polynomial functionals is again polynomial, and since
the involution preserves both polynomiality and the microcausal wavefront-set
condition, $\mathrm{Pol}_{cl}(E)$ is a commutative, unital
$*$-subalgebra of $\mathcal{A}_{cl}(E)$.
\end{remark}

A subtle point in working with microcausal functionals is that this class is not, in general, stable under the Peierls bracket. The latter provides the covariant analogue of the Poisson bracket and is defined in terms of the causal propagator of the underlying field equation, see \cite[Sec.~4.4.1]{Rejzner_2016} and Definition \ref{Def: Peierls brackets}. More precisely, the Peierls bracket of two microcausal functionals need not define again a smooth microcausal functional, and may even fail to be continuous with respect to the relevant locally convex topologies, see \cite{hawkins2024}. To bypass this hurdle, one is led to restrict attention to the smaller class of \emph{equicausal functionals}.

\begin{definition}
    \label{Def: equicausal functionals}
    A smooth functional $F \in \mathcal{F}(E)$ is called \textbf{equicausal} if the following two conditions hold: 
\begin{enumerate}
\item $F$ is microcausal as per Definition \ref{Def: microcausal, regular and local functional}, 
\item For every $k\in\mathbb N$ and every compact subset $C \subset \mathcal E(E)$, the family of linear maps
\begin{equation*}
        \left\{
        \widetilde F^{(k)}(\varphi):
        \mathcal D'_{\Gamma_k}\big(\mathcal M^k;E^{\boxtimes k}\big)
        \longrightarrow \mathbb C
        \ \vert \ 
        \varphi\in C
        \right\} 
\end{equation*}
is equicontinuous in the sense of \cite[Def. 2.1]{hawkins2024}.
\end{enumerate}
Here $F^{(k)}(\varphi)$ is regarded as a compactly supported distributional
section of the dual density bundle
$$E^{!\boxtimes k}
    \doteq
    (E^*)^{\boxtimes k}\otimes \operatorname{Dens}(\mathcal M^k),
$$
and $\widetilde F^{(k)}(\varphi)$
denotes the unique continuous extension of the pairing with
$F^{(k)}(\varphi)$ from smooth compactly supported sections to $\mathcal D'_{\Gamma_k}\big(\mathcal M^k;E^{\boxtimes k}\big),$
the space of distributional sections whose wavefront set is contained in $\Gamma_k$, endowed with the corresponding H\"ormander topology.
\end{definition}

We shall not discuss these refinements in further detail, referring the
interested reader to \cite{hawkins2024}. In the sequel, our analysis is confined
to polynomial functionals of finite degree, whose distributional kernels are
compactly supported and satisfy the standard microcausal wavefront set
condition. For this class of functionals, the uniform equicontinuity condition in item $2.$ in Definition \ref{Def: equicausal functionals} is automatic
under the above assumptions, and hence need not be imposed separately.

\begin{remark}
\label{Rmk: category theory 1}
It is worth mentioning that the constructions introduced above can be formulated in a locally covariant
fashion. More precisely, let $\mathbf{Loc}$ denote the category whose objects are oriented and time-oriented globally hyperbolic spacetimes $\mcM$ and whose morphisms are isometric embeddings preserving causality and both orientations. Assuming
that the field bundle is assigned functorially to each spacetime, the corresponding configuration spaces define a contravariant functor
\begin{equation*}
    \mathfrak{C}: \mathbf{Loc} \to \mathbf{Vec}, 
\end{equation*}
which associates to each spacetime $\mcM \in\mathrm{Obj}(\mathbf{Loc})$ the space $\mathfrak C(\mathcal M) \doteq \mathcal E(E_{\mathcal M})$ of smooth sections of the vector bundle $E_\mcM \equiv E[\mcM, \pi, V]$. If
$\chi:\mathcal M\to\mathcal N$ is a morphism in $\mathbf{Loc}$, the induced
map on configurations is given by pullback,
\begin{equation*}
\mathfrak{C}(\chi): \mathcal{E}(E_{\mcM}) \to \mathcal{E} (E_{\mathcal{N}}), \qquad \varphi \mapsto \chi^* \varphi.
\end{equation*}
Dually, spaces of local functionals define a covariant functor
\begin{equation*}
\Floc: \mathbf{Loc} \to \mathbf{Vec}, 
\end{equation*}
For a morphism $\chi:\mathcal M\to\mathcal N$, the corresponding map is defined by 
\begin{equation*}
\Floc(\chi): \Floc(\mcM) \to  \Floc (\mathcal{N}), \quad (\Floc(\chi) F)(\varphi) \doteq F(\chi^* \varphi), \, \, \varphi \in \mathcal{E}(E_\mathcal{N}).
\end{equation*}
In other words, local functionals are transported covariantly by pre-composition
with the contravariant pullback of configurations. This is the standard
locally covariant formulation underlying perturbative algebraic quantum field
theory, see, \textit{e.g.}, \cite{brunetti, Fredenhagen2015}.
\end{remark}

\paragraph{The real scalar field.}\label{Sec: kinematics of a real scalar field}
In the case of the real scalar field on $(\mcM,g)$, corresponding to the trivial
line bundle $E=\mcM\times\mathbb{R}$, the preceding definitions simplify
considerably. The configuration space is
$\mathcal{E}(\mcM)\doteq C^{\infty}(\mcM;\mathbb{R})$, endowed with its standard
Fréchet topology. For instance, after fixing an auxiliary Riemannian metric on
$\mcM$, this topology is induced by the family of seminorms
\begin{equation*}
    ||\varphi||_{k,C} \doteq
    \sup_{x\in C}\max_{0\leq j\leq k}|\nabla^j\varphi(x)|,
\end{equation*}
where $C\subset\mcM$ is compact and $k\in\mathbb{N}$. We denote by
\begin{equation}
    \label{Eq: space of functionals for the real scalar field}
    \mathcal{F}(\mcM)
    \doteq
    \{F:\mathcal{E}(\mcM)\to\mathbb{C} \, | \, F \, \text{is Bastiani smooth} \}
\end{equation}
the corresponding space of smooth functionals and by $\mathcal{D}(\mcM) \doteq C^\infty_0(\mcM; \mathbb{R})$ the space of real-valued test functions, equipped with its standard locally convex inductive-limit topology. Motivated by the conventions
used in theoretical high-energy physics, we shall use the following shorthand
notation for the directional derivative of $F$ along
$\eta\in\mathcal{E}(\mcM)$:
\begin{equation}
    \label{Eq: directional derivative for scalar field}
    \delta_\eta:\mathcal{F}(\mcM)\to\mathcal{F}(\mcM),
    \qquad
    [\delta_\eta F](\varphi)\doteq F^{(1)}(\eta;\varphi).
\end{equation}
Higher functional derivatives are defined as in Equation
\eqref{Eq: higher functional derivatives}. For every
$\varphi\in\mathcal{E}(\mcM)$ and every $k\in\mathbb{N}$, the $k$-th derivative
$F^{(k)}(\varphi)$ can be identified, by the Schwartz kernel theorem, with a
compactly supported distributional kernel on $\mcM^k$, whenever such a kernel
exists. Thus, in the scalar case, the definitions of regular and microcausal
functionals are obtained from the general vector-bundle setting by suppressing
the bundle indices. In particular, microcausality is expressed by the same
wavefront-set condition on the distributional kernels $F^{(k)}(\varphi)$.

In this setting, local functionals can be described without explicitly invoking
the jet-bundle formalism. Namely, we set
\begin{equation}
    \label{Eq: local functionals scalar field}
    \mathcal{F}_{loc}(\mcM)
    \doteq
    \left\{
    F\in\mathcal{F}_{\mu c}(\mcM)
    \, \middle| \,
    \operatorname{supp}(F^{(k)}(\varphi))
    \subset \operatorname{Diag}_k(\mcM),
    \ \forall \varphi\in\mathcal{E}(\mcM),
    \ \forall k\in\mathbb{N}
    \right\},
\end{equation}
where $\operatorname{supp}$ is the spacetime support as per Definition \ref{Def: spacetime support}, while $\operatorname{Diag}_k(\mcM)$ denotes the thin diagonal of $\mcM^k$.
Equivalently, local functionals are those which can be written, locally on the
configuration space, as integrals of compactly supported densities depending on
the field and on finitely many of its derivatives. For instance, one may
consider the functional
\begin{equation*}
    (\partial_\mu\Phi\partial_\nu\Phi)[\varphi,h]
    =
    \int_{\mcM}d\mu_x\,
    \partial_\mu\varphi(x)\partial_\nu\varphi(x)h^{\mu\nu}(x),
\end{equation*}
where $h\in\Gamma_0(S^2T\mcM)$. Functionals of this kind appear, for example,
in the definition of quantities of physical interest such as the stress-energy
tensor, \textit{cf.} Chapter \ref{Chapter 4}. We stress that, with a slight abuse of notation, we keep the tensorial
indices in the expression above, even though the corresponding functional is
evaluated against a compactly supported section of the bundle $S^2 T\mcM$. Since displaying explicitly the test section at each occurrence would make the notation unnecessarily
cumbersome, we shall often work directly at the level of the associated
integral kernels.

Let us now discuss a simple example illustrating the definitions above. 

\begin{example}
Let $f\in\mathcal{D}(\mcM)$. The \emph{smeared real scalar field} associated with
$f$ is the functional
\begin{flalign}
    \Phi_f &: \mathcal{E}(\mcM) \rightarrow \mathbb{C}, \notag\\
    \varphi &\mapsto
    \Phi_f(\varphi) \doteq
    \int_{\mcM} d\mu_x\, \varphi(x)f(x),
    \label{Eq: Field Generator}
\end{flalign}
where $d\mu_x$ denotes the metric-induced volume measure. Its first functional
derivative is given by
\begin{equation*}
    \Phi_f^{(1)}(\eta;\varphi)
    =
    [\delta_{\eta}\Phi_f](\varphi)
    =
    \int_{\mcM} d\mu_x\, f(x)\eta(x),
    \qquad
    \eta\in\mathcal{E}(\mcM),
\end{equation*}
while all higher functional derivatives vanish,
\begin{equation*}
    \Phi_f^{(k)}(\eta_1\otimes\cdots\otimes\eta_k;\varphi)=0,
    \qquad
    \forall k\geq 2.
\end{equation*}
Equivalently, the first derivative is represented by the compactly supported
distributional kernel $f\,d\mu_g$. Hence,
$\operatorname{supp}(\Phi_f^{(1)}(\varphi))=\operatorname{supp}(f)\subset\mcM
=\operatorname{Diag}_1(\mcM)$, while the supports of all higher derivatives are
empty. It descends that $\Phi_f\in\mathcal{F}_{loc}(\mcM)$ for every
$f\in\mathcal{D}(\mcM)$, \textit{cf.}, Equation
\eqref{Eq: local functionals scalar field}.
\end{example}

In the present setting, we shall denote by 
\begin{equation}
\label{Eq: classical algebra for the scalar field}
\mathcal{A}_{cl}(\mcM) \doteq (\mathcal{F}_{\mu c}(\mcM), \cdot, \ast),
\end{equation}
the commutative, unital $^*$-algebra of microcausal functionals $\mathcal{F}_{\mu c}$ over $\mathcal{E}(\mcM)$, endowed with the pointwise product as per Equation \eqref{Eq: pointwise product} and with the involution in Equation \eqref{Eq: involution}.

\begin{remark}
\label{Rmk: Generators}
For later convenience, observe that the classical algebra $\mathcal{A}_{cl}(\mcM)$ includes
    \begin{enumerate}
    \item the identity functionals $\textbf{I}_f$ defined by     $$\textbf{I}_f(\phi)\doteq\int\limits_{\mathcal{M}}d\mu_x\, f(x),$$
    where $d\mu_x$ is the metric induced volume form on $\mcM$.
\item the powers of the smeared field in Equation \eqref{Eq: Field Generator}, namely, for $k\in\mathbb{N}$ and $f\in\mathcal{D}(\mathcal{M})$, 
     \begin{flalign*}
        \Phi^k_f &: \mathcal{E}(\mathcal{M}) \rightarrow \mathbb{C}, \\
        \phi &\mapsto \Phi^k_f(\phi) \doteq \int_{\mathcal{M}}d\mu_x\, \phi^k(x) f(x).
    \end{flalign*}
    \end{enumerate}
\end{remark}

\subsection{Classical dynamics on vector bundles}
\label{Sec: Classical dynamics on vector bundles}

Having described the kinematical configuration space associated with a general
finite-rank vector bundle $E \equiv E[\mcM, \pi, V]$, we now turn to the dynamical structure of the classical theory. At this level, the dynamics is encoded by a
local action functional on the configuration space $\mathcal{E}(\mcM, E) \doteq \Gamma^{\infty}(\mcM, E)$, see Equation \eqref{Eq: local action functional}, whose first variation determines the Euler-Lagrange equations, \textit{cf.}, Equation \eqref{Eq: Euler-Lagrange equations}. In the linear case, this amounts to specifying a differential operator acting on sections of $E$, or,
after identifying $E$ with its dual by means of a fibre metric and the metric volume density, an operator
\begin{equation*}
    P: \Gamma^{\infty}(\mcM, E) \to \Gamma^{\infty}(\mcM, E). 
\end{equation*}
Since the applications considered in the following chapters concern scalar field models, we shall keep the general discussion brief yet self-contained and then specialize to the case of the real massive scalar field, corresponding to the trivial line bundle $E \equiv \mcM \times \mathbb{R}$, see Section \ref{Sec: Dynamics and fundamental solutions for a real scalar field}. We refer mainly to \cite[Ch. 4]{Rejzner_2016} and \cite{brunetti2012} for a detailed account of these topics. 

Throughout this section let $\mathcal{M} \doteq (\mcM, g)$ be a $d-$dimensional, globally hyperbolic spacetime with empty boundary and let $E \equiv E[\mcM, \pi, V]$ be a finite-rank vector bundle over $\mcM$. We begin our analysis by giving some preliminary definitions, with the goal of generalizing the Lagrangian formalism used in classical mechanics to the quantum field theoretical setting. 

\begin{definition}
\label{Def: generalized Lagrangian}
    A map $L: \mathcal{D}(\mcM) \to \mathcal{F}_{loc}(E)$ is called \textbf{generalized Lagrangian} on $\mcM$ if it satisfies the following properties: 
    \begin{itemize}
        \item[(i)] \textbf{Additivity}: $L(f_1 + f_2 + f_3) = L(f_1 + f_2) - L(f_2) + L(f_2 + f_3)$ for any $f_i \in \mathcal{D}(\mcM)$ for $i=1,2,3$, with $\operatorname{supp}(f_1) \cap \operatorname{supp}(f_3) = \emptyset$ 
        \item[(ii)] \textbf{Support}: $\operatorname{supp}(L(f)) \subseteq \operatorname{supp}(f)$ for any $f \in \mathcal{D}(\mcM)$.
        \item[(iii)] \textbf{Covariance}: $L(f)( \mathrm{g}^* \varphi) = L(\mathrm{g}_{*}f)(\varphi)$, for any $f \in \mathcal{D}(\mcM)$, $\varphi \in \mathcal{E}(\mcM)$ and $\mathrm{g} \in \mathrm{G}$, where $\mathrm{G}$ is the isometry group of $\mcM$. 
    \end{itemize}
\end{definition}

\begin{remark}
    Observe that item (i) in Definition \ref{Def: generalized Lagrangian} entails that $L(f)$ is an additive functional on the configuration space $\mathcal{E}(\mcM)$. Furthermore, \cite{brunetti2012}, for any but fixed $f \in \mathcal{D}(\mcM)$, it is possible to express $L(f)$ as a finite sum of functionals with arbitrarily small support, which are additive in the sense clarified above. 
\end{remark}

To make contact with classical mechanics, $L(f)$ can be interpreted as the local functional obtained by integrating a Lagrangian density $\mathcal{L}(x)[\varphi]$, depending locally on the field configuration, against a test function $f\in \mathcal{D}(\mcM)$. The compact support of $f$ plays the r\^ole of a spacetime cut-off and guarantees that the integral is well-defined, since globally hyperbolic spacetimes are, in general, non-compact. A possible alternative would be to restrict the configuration space to compactly supported sections of $E$, namely, to $\varphi\in \Gamma^\infty_0(E)$. This choice, however, is unsuitable once dynamics is imposed. Indeed, by finite propagation speed and uniqueness, a solution of a normally hyperbolic equation with compact spacetime support must be trivial. Observe, however, that the cut-off $f$ is merely an auxiliary device and carries no physical meaning. Therefore, the relevant structures introduced in the sequel must be independent of the particular choice of $f$, see, \textit{e.g.}, Definition \ref{Def: Euler-Lagrange derivative}.

\begin{exampled}
\label{Ex: generalized lagrangians}
We can now discuss some notable examples of generalized Lagrangians as per Definition \ref{Def: generalized Lagrangian}.
\begin{itemize}
    \item[\ding{104}] For the free scalar field on $(\mcM, g)$, the generalized Lagrangian reads
    \begin{equation}
        \label{Eq: generalized Lagrangian free scalar field}
        L_0(f) [\varphi] := \frac{1}{2} \int_\mcM d\mu_x \, \left( \nabla_{\mu} \varphi (x) \nabla^\mu \varphi(x) - m^2 \varphi^2(x) - \xi \mathrm{R}(x) \varphi^2(x)\right) f(x),
    \end{equation}
    for any $f \in \mathcal{D}(\mcM)$ and $\varphi \in \mathcal{E}(\mcM)$, where $d\mu_x$ is the metric-induced volume measure on $(\mcM, g)$, whilst $\nabla$ denotes the covariant derivative. Moreover, $\xi \in \mathbb{R}$ is a real coupling constant, while $\mathrm{R}(x)$ denotes the scalar curvature of $g$.
\item[\ding{104}]  If one considers the interacting $\lambda \varphi^4$ model, the interaction term can be described by a generalized Lagrangian of the form 
\begin{equation}
    \label{Eq: generalized Lagrangian interaction term}
    L_I(f)[\varphi] \doteq V_f[\varphi] =\int_{\mcM} d\mu_x \, \frac{1}{4!} \varphi^4(x) f(x), \quad f \in \mathcal{D}(\mcM), \, \varphi \in \mathcal{E}(\mcM). 
\end{equation}
\item[\ding{104}] The Yang--Mills Lagrangian can be written as
\begin{equation*}
    L^{YM}(f)[A] \doteq -\frac{1}{2} \int_\mcM f \, \operatorname{tr}(\mathrm{F} \wedge *\mathrm{F}),
\end{equation*}
where $A \in \Omega^1(\mcM,\mathfrak{g})$ is a $\mathfrak{g}$-valued connection $1$-form and
$\mathrm{F}=dA+\frac{1}{2}[A,A]_{\mathfrak{g}}$ denotes its curvature. Moreover, $*$ is the Hodge operator associated with the spacetime metric, while $\operatorname{tr}$ denotes the invariant bilinear form on $\mathfrak{g}$ induced by the trace in the adjoint representation, \textit{i.e.}, the Killing-Cartan form.
\end{itemize}

\end{exampled}

\begin{definition}
\label{Def: Euler-Lagrange derivative}
Let $L: \mathcal{D}(\mcM) \to \mathcal{F}_{loc}(E)$ be a generalized Lagrangian on $\mcM$ as per Definition \ref{Def: generalized Lagrangian} and denote by $\mathcal{D}'(E)^{\mathbb{C}}$ the complexified space of compactly supported distributional configurations in $\Gamma^\infty_0(E)$. We call \textbf{Euler-Lagrange derivative} of $L$ a map 
    \begin{equation}
        \label{Eq: Euler-Lagrange derivative}
        S': \mathcal{E}(\mcM, E) \to \mathcal{D}'(E)^{\mathbb{C}}, \qquad \langle S'(\varphi), \tilde{f} \rangle \doteq \langle L(f)^{(1)}[\varphi], \tilde{f}\rangle,
    \end{equation}
where $\tilde{f} \in \Gamma^\infty_0(E)$ and $f \in \mathcal{D}(\mcM)$ is such that $f \equiv 1$ on $\operatorname{supp}(\tilde{f}).$
\end{definition}

\begin{remark}
Let $L': \mathcal{D}(\mcM) \to \mathcal{F}_{loc}(E)$ be a generalized Lagrangian such that
$\operatorname{supp}(L') \cap \operatorname{supp}(\tilde{f}) = \emptyset$. Then $L'$ does not contribute to the variation localized by $\tilde{f}$. Consequently, the Euler-Lagrange derivative of $L+L'$ coincides with that of $L$ on $\operatorname{supp}(\tilde{f})$.
\end{remark}

The preceding remark shows that the dynamical information carried by a generalized Lagrangian is invariant under modifications which do not affect its Euler-Lagrange derivative as per Equation \eqref{Eq: Euler-Lagrange derivative}. Therefore, the natural objects to consider are equivalence classes of generalized Lagrangians rather than individual representatives. This is analogous to the familiar fact that two Lagrangian densities differing by a total divergence determine the same equations of motion. The corresponding equivalence class encodes the dynamical content of the theory and is called the \emph{action}. This leads to the following definition.

\begin{definition}
\label{Def: action}
An \textbf{action} is an equivalence class of generalized Lagrangians with equivalence relation specified by
    \begin{equation}
    \label{Eq: local action functional}
L_1 \sim L_2 \quad \Longleftrightarrow \quad \operatorname{supp}((L_1 - L_2)(f)) \subset \operatorname{supp}(df). 
\end{equation}
With standard notation, we shall henceforth denote the equivalence class $[L]$ by $S$.
\end{definition}


We are now in a position to introduce the dynamical structure of a classical field theory on $E$. 

\begin{definition}
 \label{Def: EOMs}
Given an action $S$ as per previous definition, we call \textbf{equation of motion} (EOM) corresponding to $S$, the equation
    \begin{equation}
    \label{Eq: Euler-Lagrange equations}
   S'(\varphi) = 0. 
\end{equation}
This has to be read as a condition on $\varphi \in \mathcal{E}(\mcM, E)$. The space of smooth configurations satisfying Equation \eqref{Eq: Euler-Lagrange equations} is called \textbf{solution space} and it is denoted by $\mathcal{E}_s(E)$. In particular, $\mathcal{E}_s(E)$ identifies a submanifold of $\mathcal{E}(\mcM, E)$.  
\end{definition}

\begin{remark}
In light of Remark \ref{Rmk: multi-local functionals}, observe that the space of multi-local functionals $\mathcal{F}_{m-loc}(E)$ can be defined as the quotient
\begin{equation*}
    \mathcal{F}_{m-loc}(E) \doteq \frac{\mathcal{F}(E)}{\mathcal{J}_s}, 
\end{equation*}
where we denote by $\mathcal{J}_s$ the ideal of $\mathcal{F}(E)$ formed by all functionals vanishing on the solution space $\mathcal{E}_s(E)$; cf. Definition \ref{Def: EOMs}.
\end{remark}

Let $S$ be an action as per Definition \ref{Def: action}. We can introduce its second variational derivative to be the linear map
\begin{equation}
    S'': \mathcal{E}(\mcM, E) \to \mathcal{L}(\mathcal{D}(\mcM, E) \times \mathcal{D}(\mcM, E), \mathbb{C}), \quad \langle S''(\varphi), \tilde{f}_1 \otimes \tilde{f}_2 \rangle \doteq \langle L^{(2)}(f)[\varphi], \tilde{f}_1 \otimes \tilde{f}_2 \rangle, 
\end{equation}
where $\tilde{f}_i \in \mathcal{D}(\mcM, E)$ and $f \in \mathcal{D}(\mcM)$ is chosen in such a way that $f \equiv 1$ on $\operatorname{supp}(\tilde{f}_1) \cup \operatorname{supp}(\tilde{f}_2)$. By the Schwartz kernel theorem, $S''(\varphi)$ extends to a bilinear map on $\mathcal{D}(\mcM, E) \times \mathcal{E}(\mcM, E)$ and it yields a continuous linear operator 
\begin{equation}
    \label{Eq: operator PS}
    P_S(\varphi): \mathcal{E}(\mcM, E)^{\mathbb{C}} \to \mathcal{E}(\mcM, E^*)^{\mathbb{C}},
\end{equation}
where $E^*$ denotes the dual bundle of $E$. Moreover, if $S$ depends at most quadratically on $\varphi$, then the second variation is independent of the background configuration. In this case, $P_S(\varphi)\equiv P$ for all $\varphi\in \mathcal{E}(\mcM, E)$. If, in addition, no linear term is present, the Euler--Lagrange derivative takes the form
$S'(\varphi) = P\varphi$, and the equations of motion are given simply by $P\varphi=0$. 

One of the crucial assumptions underlying the perturbative algebraic approach to quantum field theory is that the operator $P_S(\varphi)$ in Equation \eqref{Eq: operator PS} is normally hyperbolic. This means that its principal symbol is of metric type, namely
\begin{equation*}
    \sigma_p(P_S(\varphi))(\xi)
    =
    g^{-1}(\xi,\xi)\operatorname{id}_{E_x},
    \qquad \forall \xi\in T_x^*\mcM,\ x\in \mcM,
\end{equation*}
where $\operatorname{id}_{E_x}$ denotes the identity endomorphism of the fibre $E_x$, see \cite{Baer_2007}. Under this assumption on $P_S(\varphi)$, it is well-known in the literature \cite{klaus} and \cite[Sec. 3.4]{Baer_2007} the existence and uniqueness of \emph{advanced (A)} and \emph{retarded (R) Green's operator} $\Delta^{A}_S, \Delta^{R}_S: \mathcal{D}(\mcM, E^*)^{\mathbb{C}} \to \mathcal{E}(\mcM, E)^\mathbb{C}$ which are uniquely determined by the requirements 
\begin{equation}
    \label{Eq: left and right inverse of PS}
    P_S(\varphi) \circ \Delta^{A/R}_S = \operatorname{id} \vert_{\mathcal{D}(\mcM, E^*)^{\mathbb{C}}}, \qquad \Delta^{A/R}_S \circ  P_S(\varphi)\vert_{\mathcal{D}(\mcM, E)} = \operatorname{id} \vert_{\mathcal{D}(\mcM, E^*)^{\mathbb{C}}}
\end{equation}
together with the \emph{causal support properties}:
\begin{equation}
    \label{Eq: causal support properties of PS}
    \operatorname{supp}(\Delta^{A/R}_S (f)) \subseteq J^{\mp} (\operatorname{supp}(f)), \quad \forall f \in \mathcal{E}(E^*)^{\mathbb{C}}. 
\end{equation}
The \emph{causal} or \emph{Pauli-Jordan Green's operator} is defined by taking the difference of the retarded and advanced Green's operators, that is, 
\begin{equation}
    \label{Eq: causal propagator PS}
    \Delta_S \doteq \Delta^R_S - \Delta^A_S.
\end{equation}
By the Schwartz kernel theorem, one can associate to both $\Delta^{A/R}_S$ and $\Delta_S$ bi-distributions lying in $$\Delta^{A/R}_S, \Delta_S \in \mathcal{D}'(\mcM \times \mcM; E\boxtimes E)^{\mathbb{C}},$$ which with a slight abuse of notation we will still denote by $\Delta^{A/R}_S$ and $\Delta_S$, respectively. In particular, at the level of integral kernels, it holds that $\Delta^R_S(x,y) = \Delta^A_S(y,x)$. As a direct consequence, notice that the causal propagator is antisymmetric, that is, $\Delta_S(y,x) = - \Delta_S(x,y)$. 

\begin{remark}
    Using the convention discussed above, the differential operator $P_{S_0}$ obtained by taking the second derivative of the free Klein-Gordon action $S_0$ associated to $L_0(f)[\varphi]$, see Equation \eqref{Eq: generalized Lagrangian free scalar field}, is minus the usual Klein-Gordon operator, \textit{i.e.}, $P_{S_0} = -(\Box_g + m^2+ \xi \mathrm{R}) \doteq - P$, where $\Box_g =  g^{\mu \, \nu} \nabla_{\mu} \nabla_{\nu}$ is the D'Alembert wave operator on $(\mcM, g)$. Consequently, $\Delta^{A/R}_{S_0} = - \Delta^{A/R}$, where $\Delta^{A/R}$ denote the advanced and retarded Green's operator associated to the Klein-Gordon operator $P$. 
\end{remark}

\begin{notation}
\label{Not: propagators}
 Throughout the paper, we shall occasionally adopt equivalent notation. More precisely, in the case of the real massive scalar field, we shall also denote the advanced $(+)$ and retarded $(-)$ Green operators by $\mathcal{G}^{\pm}$ respectively. Furthermore, we shall distinguish them from the advanced $(+)$ and retarded $(-)$ fundamental solutions denoted by $G^\pm$, \textit{cf}., Section \ref{Sec: Dynamics and fundamental solutions for a real scalar field}.
\end{notation}

\begin{remark}
Generalized Lagrangians can also be formulated in the language of category theory. More precisely, for every $\mcM \in \Obj(\Loc)$, a \emph{generalized Lagrangian} is a family of maps
$$L_\mcM: \Dfun(\mcM) \to \Floc(\mcM),$$
where $\Dfun: \Loc \to \Vect$ is the functor defined by
$\mcM \mapsto \Dfun(\mcM) \doteq \mathcal{D}(\mcM, E)$, while $\Floc$ is as in Remark \ref{Rmk: category theory 1}. These maps are required to satisfy the covariance condition
$$L_{\mcM}(f)(\Cfun\chi(\varphi)) = L_{\mathcal{N}}(\Dfun\chi f)(\varphi),
$$
for every $\chi \in \Hom(\mcM,\mathcal{N})$, $f \in \Dfun(\mcM)$, and $\varphi \in \Cfun(\mathcal{N})$, see \cite[Sec. 4.2]{Rejzner_2016} for additional details. 
\end{remark}

From now on, in order to avoid unnecessary technical complications, we restrict the analysis to the case of a trivial vector bundle of rank $1$, namely $E \equiv \mcM \times \mathbb{R}$. We point out, however, that most of the results discussed below remain valid for sections of finite-rank vector bundles, see, \textit{e.g.}, \cite{Baer_2007}. 

\subsection{Classical dynamics and fundamental solutions for a real scalar field}
\label{Sec: Dynamics and fundamental solutions for a real scalar field}

In this section, we review several well-established analytic results concerning wave-type operators and their associated solution theory. As main references for this part, we consider \cite[Ch. 3]{Baer_2007} and \cite{Hormander_1990}, while for a concise account of the microlocal tools used below, we advise the reader to consult Appendix \ref{App: microlocal analysis}.

Henceforth, by $(\mathcal{M}, g)$ we denote a globally hyperbolic spacetime as per Definition \ref{Def: globally hyperbolic manifold} with an empty boundary, $\partial\mcM=\emptyset$. For later convenience, we also introduce the following real vector subspaces of the configuration space $\mathcal{E}(\mcM) \doteq C^\infty(\mcM; \mathbb{R})$: 
\begin{itemize}
    \item[\ding{104}] We denote by $C^{\infty}_{\mathrm{sc}}(\mcM)$ the space of \emph{spacelike compact} real-valued, smooth functions which consists of all $\varphi \in \mathcal{E}(\mcM)$ with spacelike compact support, namely, for which there exists a compact subset $K \subset \mcM$ such that $\operatorname{supp}(\varphi) \subset J(K)$, \textit{cf.}, Definition \ref{Def: spacelike and timelike compact set}. We endow $C^{\infty}_{\mathrm{sc}}(\mcM)$ with its natural locally convex inductive limit topology, whose convergent sequences can be characterized as follows: we say that a sequence $\{\varphi_j\}_{j \in \mathbb{N}} \subset C^{\infty}_{\mathrm{sc}}(\mcM)$ converges to $\varphi \in C^{\infty}_{\mathrm{sc}}(\mcM)$ is $\exists K \subset \mcM$ compact such that
    \begin{enumerate}
        \item $\operatorname{supp}(\varphi_j), \operatorname{supp}(\varphi) \subset J(K)$, for all $j \in \mathbb{N}$.
        \item for any $k \in \mathbb{N}$ and all compact subsets $K' \subset \mcM$, $||\varphi_j - \varphi||_{C^k(K')} \rightarrow 0$ as $j \to \infty$. 
    \end{enumerate}
    \item[\ding{104}] We indicate by $C^{\infty}_{\mathrm{tc}}(\mcM)$ the space of \emph{timelike compact} real-valued smooth functions, consisting of all $\varphi \in \mathcal{E}(\mcM)$ which have timelike compact support, \textit{i.e.}, for which $\operatorname{supp}(\varphi)$ is a timelike compact set in the sense of Definition \ref{Def: spacelike and timelike compact set}.  We can equip the space $C^{\infty}_{\mathrm{tc}}(\mcM)$ with locally convex inductive limit topology. In particular, we say that a sequence $\{\varphi_j\}_{j \in \mathbb{N}} \subset C^{\infty}_{\mathrm{tc}}(\mcM)$ converges to $\varphi \in C^{\infty}_{\mathrm{tc}}(\mcM)$ if there exist $a<b$ such that
\begin{enumerate}
\item  for all $j \in \mathbb{N}$, $\operatorname{supp}(\varphi_j), \operatorname{supp}(\varphi) \subset t^{-1}([a,b])$ with $t: \mcM \to \mathbb{R}$ a temporal function.
\item For every $k\in\mathbb{N}$ and every compact subset $K'\subset \mcM$, $||\varphi_j-\varphi||_{C^k(K')} \to 0$ as $j\to\infty$.
\end{enumerate}
\end{itemize}

On top of $(\mcM, g)$ we consider a real massive scalar field $\varphi:\mcM\to\bR$ and the associated Cauchy problem
\begin{equation}
	\label{Eq: Cauchy initial value problem}
	\begin{cases}
		P\varphi \doteq \left(\Box_g + m^2 + \xi \mathrm{R}\right)\varphi= f\\
		\varphi \vert_{\Sigma} = \varphi_0, \quad 
		\nabla_{\mathfrak{n}} \varphi \vert_{\Sigma} = \varphi_1,
	\end{cases}
\end{equation}
where $\Box_g \doteq -g^{\mu \, \nu} \nabla_{\mu} \nabla_{\nu}$ is the D'Alembert wave operator, $m^2 \ge 0$ is a parameter to be interpreted as squared mass of the field, while $\xi \in \mathbb{R}$ is a free coupling to the scalar curvature $\mathrm{R}$ built out of $g$. In addition $f\in C^\infty_0(\mcM)\equiv\mathcal{D}(\mathcal{M})$ is a source term, while $\Sigma \subset \mathcal{M}$ is a spacelike Cauchy hypersurface with $\mathfrak{n}$ its future-directed timelike unit normal vector field. For definiteness we choose the initial data $(\varphi_0, \varphi_1)$ both as elements lying in $\mathcal{D}(\mcM)$ although this specific assumption plays no r\^ole in our analysis.

The action describing the free theory can be expressed in the form
\begin{equation}
    \label{Eq: action of a free scalar field}
    S_0(f)[\varphi] := \frac{1}{2} \int_\mcM d\mu_x \, \left( \nabla_{\mu} \varphi (x) \nabla^\mu \varphi(x) - m^2 \varphi^2(x) - \xi \mathrm{R}(x) \varphi^2(x)\right) f(x), 
\end{equation}
for $f \in \mathcal{D}(\mcM)$ and $\varphi \in \mathcal{E}(\mcM)$, see also Example \ref{Ex: generalized lagrangians}. In order to conform with the standard literature on the subject, we shall employ the notation $S_0(f)[\varphi]$, instead of $L_0(f)[\varphi]$ for the functional in Equation \eqref{Eq: action of a free scalar field}. Yet, we stress that the functional $S_0(f)[\varphi] \in \mathcal{F}_{loc}(\mcM)$ should be understood as a representative of an action $S_0$ defined as an equivalence class of generalized Lagrangians, see Definition \ref{Def: generalized Lagrangian}. 

\begin{remark}
We shall keep the curvature coupling term $\xi \mathrm{R}$ in Equation \eqref{Eq: action of a free scalar field}, since it plays an important r\^ole in the discussion of the renormalization freedoms of the stress-energy tensor. Nevertheless, this term is often omitted in applications concerned only with the existence, uniqueness, and microlocal structure of the fundamental solutions. Indeed, $\xi \mathrm{R}$ is a smooth zeroth-order term and, therefore, it does not affect the principal symbol of the Klein-Gordon operator, its characteristic set, or the propagation of singularities. 
\end{remark}

We are now in the position to discuss the advanced and retarded fundamental solutions of the Klein-Gordon operator as per Equation \eqref{Eq: Cauchy initial value problem}, focusing on their existence, uniqueness, and causal support properties. We then introduce the associated parametrices and derive explicit, local expressions for their integral kernels on Minkowski spacetime.

\paragraph{Advanced and Retarded Propagators.} \label{Sec: adv and ret fund sol} As a matter of fact, the solution theory for Equation \eqref{Eq: Cauchy initial value problem} is fully under control on globally hyperbolic spacetimes; see \cite{Baer_2007}. This is best understood in terms of the theory of fundamental solutions, which guarantees that, for normally hyperbolic operators such as the Klein-Gordon operator, the Cauchy problem admits a \emph{unique} smooth solution for every smooth compactly supported initial datum prescribed on a spacelike Cauchy hypersurface, with causal control of the support and continuous dependence on the data. Most notably the following result holds true \cite[Thm. 3.3.1, Cor. 3.4.3 \& Prop 3.4.8]{Baer_2007}.

\begin{propd}\label{Prop: Advanced and Retarded fundamental Solutions}
	Let $(\mcM,g)$ be a globally hyperbolic spacetime as per Definition \ref{Def: globally hyperbolic manifold} and let $P$ be as per Equation \eqref{Eq: Cauchy initial value problem}. Then there exists unique \textbf{retarded $(-)$ and advanced $(+)$ Green's operators} $$\mathcal{G}^\pm:\mathcal{D}(\mcM)\to C^\infty(\mcM),$$ such that these maps are continuous and
	\begin{itemize}
	\item[1.] $P\circ\mathcal{G}^\pm=\mathrm{id}|_{\mathcal{D}(\mcM)}$ and $\mathcal{G}^\pm\circ P|_{\mathcal{D}(\mcM)}=\mathrm{id}|_{\mathcal{D}(\mcM)},$
	\item[2.] for any $f\in\mathcal{D}(\mcM)$, they abide by the \emph{causal support property}, \textit{i.e.}, 
	$$\mathrm{supp}(\mathcal{G}^\pm(f))\subseteq J^\mp(\mathrm{supp}(f)).$$
	\end{itemize}
\end{propd}

\noindent In view of Proposition \ref{Prop: Advanced and Retarded fundamental Solutions} and of the Schwartz kernel theorem, we can associate to $\mathcal{G}^\pm: \mathcal{D}(\mcM) \to C^\infty(\mcM)$ unique bi-distributions $G^\pm\in\mathcal{D}^\prime(\mcM\times \mcM)$. Henceforth we shall mainly work at this level and we shall still refer to them as {\em advanced $(+)$ and retarded $(-)$ propagators}. 

A key ingredient in the algebraic formulation of quantum field theories on curved backgrounds is the \textbf{retarded-minus-advanced (causal) propagator}
    \begin{equation}
    \label{Eq: causal propagator}
        G=G^--G^+ \in \mathcal{D}'(\mcM \times \mcM).
    \end{equation}
Indeed, for a Bosonic field, the canonical commutation relations [CCR] are are implemented in terms of a $*-$ideal, built out of a symplectic form defined in terms of the retarded-minus-advanced propagator $G$, see Section \ref{Sec: Deformation Quantization}. For this reason, $G$ is sometimes referred to in the literature as \emph{commutator function}. Note that such $G$ can be realized as the solutions of the following distributional initial value problem on $\mcM$:
	\begin{equation}
    \label{Eq: Initial Value Problem for G}
		\begin{cases}
			(P\otimes\mathbb{I})G=(\mathbb{I}\otimes P)G=0\\
			\left.G\right|_{t=t^\prime}=0\quad\textrm{and}\quad\left.\partial_tG\right|_{t=t^\prime}=\left.-\partial_{t^\prime}G\right|_{t=t^\prime}=\delta_\Sigma,
		\end{cases}
	\end{equation}
where $\delta_\Sigma$ is the Dirac delta distribution supported on the diagonal of $\Sigma\times\Sigma$, while the symbol $(\cdot)|_{t=t^\prime}$ is a concise notation to denote the pullback of $G\in\mathcal{D}^\prime(\mcM\times\mcM)$ to $(\{t\}\times\Sigma)\times(\{t\}\times\Sigma)$. Observe that such operation is well-defined on account of standard microlocal arguments, in particular \cite[Thm 8.2.4]{Hormander_1990}. Notice in addition that, working at the level of integral kernels, for any $p, p' \in \mcM$, we can write
	\begin{equation}
    \label{Eq: Smart Trick}
	G^-(p,p^\prime)=\Theta(t(p)-t(p^\prime))G(p,p^\prime)\quad\textrm{and}\quad G^+(p,p^\prime)=-\Theta(t(p^\prime)-t(p))G(p,p^\prime),
	\end{equation}
where $\Theta$ denotes the Heaviside step function, while $t: \mcM \to \mathbb{R}$ is a smooth Cauchy temporal function, whose level sets are smooth spacelike Cauchy hypersurfaces. The existence of such a temporal function is guaranteed on account of the global hyperbolicity of the underlying background, \textit{cf}., Theorem \ref{Thm: globally hyperbolic}.

\begin{remark}
     Observe that the construction in Equation \eqref{Eq: Smart Trick} is well-defined on a globally hyperbolic spacetime. In particular, $t-t^\prime$ is a globally defined smooth function on $\mcM \times \mcM$, and therefore the distributions $\Theta(t-t^\prime)$ and $\Theta(t^\prime -t)$ are globally meaningful. Furthermore, their wavefront sets are contained in the conormal bundle of the hypersurface ${t=t^\prime}$. Notice that, by Remark \ref{Rmk: property of WF set of homogeneous solutions} together with Equation \eqref{Eq: Initial Value Problem for G}, the wavefront set of the causal propagator $G$ is contained in the characteristic set of the Klein-Gordon operator $P$. Since $dt$ is timelike, Hörmander's criterion \cite[Thm. 8.2.10]{Hormander_1990} for the product of distributions is satisfied, and hence the products appearing in Equation \eqref{Eq: Smart Trick} are well-defined as bi-distributions living on $\mcM \times \mcM$. Finally, since $t$ is strictly increasing along future-directed causal curves, the Heaviside factors select respectively the future and past parts of the causal propagator. This yields the advanced and retarded fundamental solutions, up to the adopted sign convention.
\end{remark}

\noindent Although global hyperbolicity of the underlying background is a sufficient requirement for the existence and uniqueness of the advanced and retarded Green's operators associated to $P$, \cite{Baer_2007, Baer_2015}, establishing explicit expressions is in most of the cases not possible, notable exceptions being maximally symmetric backgrounds or static spacetimes as per Definition \ref{Def: Standard Static Spacetime without boundary} where one can employ spectral techniques, see {\it e.g.}, \cite{Derezinski_Siemssen_2017}. More precisely, in the standard static case, the Klein-Gordon equation can be reduced to an evolution equation generated by a time-independent spatial operator. Let $g =-\beta dt^2+ h$ be a standard static metric on $\mcM = \mathbb{R} \times \Sigma$, with $\beta\in C^\infty(\Sigma;(0,\infty))$, and consider the conformally related ultra-static metric $\widetilde{g} \doteq \beta^{-1}g$.  Writing $d_{\Sigma} = \dim\Sigma$, the conformal reduction of the wave operator yields an operator of the form
\begin{equation}
\label{Eq: conformally rescaled Klein-Gordon operator}
    P \doteq \partial_t^2+A ,
\end{equation}
where
\begin{equation*}
    A\doteq
 \Delta_{\beta^{-1}h}
+\frac{1-d_{\Sigma}}{2}\beta^{-\frac{1}{2}}
\Delta_{\beta^{-1}h}\bigl(\beta^{\frac12}\bigr)
-\frac{(1-d_{\Sigma})(d_{\Sigma}-3)}{4}
h^{ij}\nabla_i\beta \, \nabla_j\beta + m^2 + \xi \mathrm{R}.
\end{equation*}
Here $\Delta_{\beta^{-1}h}$ denotes the non-negative Laplace-Beltrami operator associated with the optical metric $\beta^{-1}h$. Under suitable hypotheses on $\beta$ and on the spatial geometry, $A$ is a uniformly elliptic symmetric operator on $L^2(\Sigma,d\mu_h)$. If $A$ admits a self-adjoint realization, still denoted with a mild abuse of notation by $A$, whose spectrum is bounded from below, then the causal propagator associated with $\partial_t^2+A$ is defined by functional calculus as
\begin{equation}
    \label{Eq: spectral causal propagator no boundary}
    G(f_1,f_2)
\doteq
\int_{\mathbb R^2}dt \,dt',
\left(
f_1(t) \,\middle|\,
A^{-\frac12}
\sin\left[A^{\frac12}(t-t')\right]
f_2(t')
\right)_{L^2(\Sigma)} ,
\end{equation}
for $f_1,f_2\in C^\infty_c(\mathbb R,H^\infty(\Sigma))$. The corresponding advanced and retarded propagators are obtained from $G$ by multiplication with the appropriate Heaviside factors in the time variables.

\begin{remark}
A concrete example in this regard is $d$-dimensional Minkowski spacetime $(\mathbb{R}^d, \eta)$, $d\geq 2$. Using complex analytic techniques, it is possible to compute the advanced and retarded propagators, denoted by $G^{\pm}_{\bR^d}$. In particular, working at the level of integral kernels, it turns out that the retarded-minus-advanced fundamental solution reads
\begin{equation*}
	G_{\bR^d}(x,x^\prime)=\int_{\mathbb{R}^{d-1}} d^{d-1}k \frac{e^{-i \boldsymbol{k} \cdot (\boldsymbol{x}-\boldsymbol{x}')}}{2 \sqrt{|\boldsymbol{k}|^2 + m^2}} \left( e^{i \sqrt{|\boldsymbol{k}|^2 + m^2}(t-t')} - e^{-i \sqrt{|\boldsymbol{k}|^2 + m^2}(t-t')}  \right),
\end{equation*}
where we adopt the short-hand notation $(t, \boldsymbol{x}) \equiv (t, x_1, ..., x_{d-1}) \in \mathbb{R}^d$. The above equation admits a closed form expression as
\begin{equation}
	G_{\bR^d}(x,x^\prime)=\begin{cases}
		(-1)^{k-1}\,\dfrac{\mathrm{sgn}(t-t^\prime)}{(2\pi)^{k}}\,
		\Bigg(\dfrac{\partial}{\partial\sigma}\Bigg)^{k-1}
		\Big[J_0\!\big(m\, \sqrt{2\sigma}\,\big)\,\Theta(\sigma)\Big], & d=2k, \\[1.2em]
		\,\dfrac{\mathrm{sgn}(t-t^\prime)}{(2\pi)^{\,k+\frac12}}\,
		\Big(\dfrac{m}{\sqrt{2\sigma}}\Big)^{k-\frac{1}{2}}
		J_{\,k-\frac{1}{2}}\!\big( m\, \sqrt{2\sigma}\,\big)\,\Theta(\sigma), & d=2k+1.
	\end{cases}	
	\label{Eq: Causal Propagator in d Minkowski}
\end{equation}
where $\sigma(x,x^\prime)$ is the Synge's world function which takes the form of Equation \eqref{Eq: Synge's world function on manifolds without boundary}. In addition, $\mathrm{sgn}$ and $\Theta$ denote respectively the sign and the Heaviside function, while $J_\nu$ is the Bessel function of first kind of order $\nu$. The corresponding advanced and retarded propagators can be constructed using Equation \eqref{Eq: Smart Trick}. 
\end{remark}

We conclude this paragraph by introducing an additional structure on the space of microcausal, polynomial functionals, which will play a key r\^ole in the deformation quantization procedure discussed in Section \ref{Sec: Deformation Quantization}. The space $\mathcal{P}_{\mu c}(\mcM)$ can indeed be endowed with a Poisson bracket, known as the \emph{Peierls bracket}, see \cite{Peierls_1952}. This construction has two main advantages. First, the Peierls bracket is defined without reference to a Hamiltonian and is therefore naturally formulated within the Lagrangian framework. Second, it is intrinsically covariant, since it does not require the choice of a foliation of the underlying spacetime by Cauchy hypersurfaces.

\begin{definition}
\label{Def: Peierls brackets}
Let $F, \tilde{F} \in \mathcal{P}_{\mu c}(\mcM)$. We define the \textbf{Peierls bracket} by
\begin{equation}
\label{Eq: Peierls bracket}
\lfloor F, \tilde{F} \rfloor(\varphi) \doteq
\left\langle F^{(1)}(\varphi), G \tilde{F}^{(1)}(\varphi) \right\rangle,
\end{equation}
where $G$ denotes the complex-linear extension of the causal propagator associated with $P$ as per Equation \eqref{Eq: Cauchy initial value problem}.
\end{definition}

\noindent The bracket in Equation \eqref{Eq: Peierls bracket} is bilinear and antisymmetric, and it satisfies the Jacobi identity. Moreover, the space of microcausal, polynomial functionals is closed under the Peierls bracket.

\paragraph{Parametrices. } \label{Par: Parametrices} In place of looking for the explicit construction of propagators, a more efficient and informative tool to work with is that of a \emph{parametrix}. Despite being a standard concept, we feel worth recalling succinctly its definition, see \textit{e.g.}, \cite{Garabedian_1964}.

\begin{definitiond}\label{Def: Parametrix}
	Let $(\mcM,g)$ be a globally hyperbolic spacetime without boundary and let $P$ be the Klein-Gordon operator as per Equation \eqref{Eq: Cauchy initial value problem}. We call {\bf parametrix} associated to $P$ any $H\in\mathcal{D}^\prime(\mcM\times\mcM)$ such that 
		$$(P\otimes\mathbb{I})H=\delta+R_1\quad\text{and}\quad(\mathbb{I}\otimes P)H=\delta+R_2,$$
		where $R_1,R_2\in C^\infty(\mcM\times\mcM)$.
\end{definitiond}

Among the infinitely many parametrices associated with the Klein-Gordon operator $P$, four of them are known to be {\em distinguished} due to their specific singular structure codified in their wavefront set. Two of them $H^\pm$ are nothing but the propagators $G^\pm$ in Proposition \ref{Prop: Advanced and Retarded fundamental Solutions} up to a smooth remainder, while the other two, denoted by $H^F,H^{\bar{F}}$, are called the Feynman and anti-Feynman (or Dyson) parametrices. The underlying theory has been developed in \cite{Duistermaat_1972} and it can be seen as one of the pillars of the modern formulation of quantum field theory on curved backgrounds. We shall not delve into the details, but we content ourselves with recalling the microlocal characterization of these distinguished parametrices, which will be sufficient for the purposes of the following discussion, see also see Example \ref{Ex: WF set of propagators for KG}:
\begin{subequations}
			\begin{equation*}
			\text{WF}(H^\pm) = \{(x,k_x, x', k_{x'}) \in \mathring{T}^*(\mathcal{M} \times \mathcal{M}) \, | \, (x,k_x) \sim_{\pm} (x', -k_{x'}), k_x \ne 0 \} \cup \text{WF}(\delta_{2}), 
		\end{equation*}
		\begin{equation*}
			\text{WF}(H^{F/\overline{F}}) = \{(x,k_x, x', k_{x'}) \in \mathring{T}^*(\mathcal{M} \times \mathcal{M}) \, | \, (x,k_x) \sim_{F/\overline{F}} (x', -k_{x'}), k_x \ne 0 \} \cup \text{WF}(\delta_{2}), 
		\end{equation*}
		\end{subequations}
    where $\mathring{T}^*(\mcM \times \mcM) \doteq T^*(\mcM \times \mcM) \setminus \{\boldsymbol{0}\}$ is the punctured cotangent bundle. In the first equation $\sim_{\pm}$ entails that $x \in J^{\pm}(x')$ and that there exists a lightlike geodesic $\gamma$ connecting $x$ to $x'$ such that $-k_{x'}$ is the parallel transport of $k_x$ along $\gamma$, while $\delta_2$ is the Dirac delta supported on the diagonal of $\mathcal{M} \times \mathcal{M}$. In the second one, instead, $\sim_{F}$ ({\em resp.} $\sim_{\overline{F}}$) entails that there exists a lightlike geodesic $\gamma$ connecting $x$ to $x'$ such that $-k_{x'}$ is the parallel transport of $k_x$ along $\gamma$ and, if $x' \in J^{+}(x)$, then $k_x \triangleright 0$ (\emph{resp}. $k_x \triangleleft 0$), while if $x' \in J^{-}(x)$, then $k_x \triangleleft 0$ (\emph{resp}. $k_x \triangleright 0$). The symbol $\triangleright \,  0$ ({\em resp.} $\triangleleft \, 0$) signifies that a vector is causal and future ({\em resp.} past) directed.

\paragraph{Space of solutions to the Klein-Gordon equation.} In this paragraph, as a first step towards the construction of the quantum algebra of observables for the free scalar field, we explicitly characterise the space of solutions to Equation \eqref{Eq: Cauchy initial value problem}.

To this end, a preliminary question to address is whether the Cauchy problem in Equation \eqref{Eq: Cauchy initial value problem} is well-posed. The existence and uniqueness of smooth solutions $\varphi \in C^\infty(\mcM)$ to the Klein-Gordon equation, once smooth, compactly supported initial data have been assigned on a Cauchy hypersurface, is a standard result in the theory of hyperbolic partial differential equations, see \cite[Thm. 3.2.11]{Baer_2007}. It is worth mentioning that this result also provides a support estimate for the solution in terms of the support of the initial data. These facts underlie the exactness of the complex associated with the causal propagator, recalled below, which identifies the space of spacelike-compact solutions with the quotient $\frac{\mathcal{D}(\mcM)}{P[\mathcal{D}(\mcM)]}$, where $\mathcal{D}(\mcM) \doteq C^\infty_0(\mcM, \mathbb{R})$ is the space of real-valued smooth, compactly supported test functions, see \cite[Thm. 3.4.7]{Baer_2007}.

\begin{theorem}
\label{Thm: exactness of the complex}
Let $(\mcM, g)$ be a globally hyperbolic spacetime as per Definition \ref{Def: globally hyperbolic manifold} and consider the advanced $(+)$ and retarded $(-)$ Green's operator $\mathcal{G}^\pm$ for the Klein-Gordon operator $P$ as per Proposition \ref{Prop: Advanced and Retarded fundamental Solutions}. Denoting by 
$$\mathcal{G} \doteq \mathcal{G}^- - \mathcal{G}^+: \mathcal{D}(\mcM) \to C^{\infty}_{\mathrm{sc}}(\mcM),$$ the Green's operator associated to the causal propagator $G \doteq G^- - G^+ \in \mathcal{D}'(\mcM \times \mcM)$, the sequence of linear maps
\begin{equation}
    \label{Eq: complex}
    0 \to \mathcal{D}(\mcM) \xrightarrow{P} \mathcal{D}(\mcM) \xrightarrow{\mathcal{G}}C^{\infty}_{\mathrm{sc}}(\mcM) \xrightarrow{P} C^{\infty}_{\mathrm{sc}}(\mcM) \rightarrow 0, 
\end{equation}
defines an exact complex. 
\end{theorem}

\noindent We can now give a characterization of the solution space to Equation \eqref{Eq: Cauchy initial value problem}.

\begin{lemd}
\label{Lem: space of solutions}
Let $P$ be the Klein-Gordon operator and let $\mathcal{G}: \mathcal{D}(\mcM) \to C^\infty(\mcM)$ be as in Theorem \ref{Thm: exactness of the complex}. Define
\begin{equation}
    \label{Eq: SP}
    \mathcal{S}_P (\mcM) \doteq \{\varphi_f \in C^\infty(\mcM) \, | \, \exists f \in \mathcal{D}(\mcM) \, \text{such that} \, \varphi_f = \mathcal{G}(f) \}.
\end{equation}
Then, there exists an isomorphism of vector spaces 
\begin{equation}
    \label{Eq: isomorphism}
    \mathcal{S}_P(\mcM) \simeq \frac{\mathcal{D}(\mcM)}{P[\mathcal{D}(\mcM)]}.
\end{equation}
Furthermore, the space $\mathcal{S}_P(\mcM)$ is in one to one correspondence with the space of solutions of the Cauchy problem in Equation \eqref{Eq: Cauchy initial value problem}, \textit{i.e.}, with the assignment of initial data $(\varphi_0, \varphi_1) \in C^\infty_0(\Sigma; \mathbb{R}) \oplus C^\infty_0(\Sigma, \mathbb{R}).$
\end{lemd}

\noindent Lemma \ref{Lem: space of solutions} is a standard consequence of Theorem \ref{Thm: exactness of the complex}, and, in the broader Green-hyperbolic setting, of \cite[Thm. 3.22]{Baer_2015}. The corresponding characterization of $\mathcal{S}_P(\mcM)$ in terms of compactly supported Cauchy data follows from the well-posedness of the Cauchy problem, see \cite[Thm. 3.2.11]{Baer_2007}.

Exploiting the identification between $\mathcal{S}_P(\mcM)$ and the space of solutions to the Cauchy problem in Equation \eqref{Eq: Cauchy initial value problem}, we can endow $\mathcal{S}_P(\mcM)$ with a weakly non-degenerate symplectic form. For $\varphi,\psi \in \mathcal{S}_P(\mcM)$, this is defined by
\begin{equation}
\label{Eq: symplectic form on the space of initial data}
\Omega(\varphi,\psi) \doteq \int_{\Sigma} \left( \varphi \nabla_n \psi - \psi \nabla_n \varphi \right) \, d\mu_h,
\end{equation}
where $\nabla_n$ denotes the covariant derivative along the future-directed unit normal vector field to the Cauchy hypersurface $\Sigma$, while $d\mu_h$ is the volume measure induced by the Riemannian metric $h$ on $\Sigma$. Moreover, the value of $\Omega(\varphi,\psi)$ does not depend on the choice of the Cauchy hypersurface $\Sigma$. 

We conclude this section by stating a result which identifies the symplectic structure on the space of spacelike-compact solutions with the bilinear form induced by the causal propagator on test functions modulo the equations of motion. It therefore provides the precise link between the on-shell description of the classical phase space and its off-shell realisation as a quotient of compactly supported test functions. For a proof, see \cite[Sec. 4.3, Eq. (4.6)]{Baer_2007}, together with Theorem \ref{Thm: exactness of the complex}.

\begin{propd}
    Let $P$ be the Klein-Gordon operator as per Equation \eqref{Eq: Cauchy initial value problem} and let $G \in \mathcal{D}'(\mcM \times \mcM)$ be the retarded-minus-advanced propagator associated to the Green's operator $\mathcal{G}$ via the Schwartz kernel theorem. Then, there exists a symplectomorphism between the symplectic spaces $(\mathcal{S}_P(\mcM), \Omega)$ and $\left(\frac{\mathcal{D}(\mcM)}{P[\mathcal{D}(\mcM)]}, \mathcal{G} \right)$, explicitly realized by
    \begin{equation}
        \label{Eq: correspondence between sigma and G}
        \Omega(\varphi_f, \psi_{f'}) = G(f \otimes f'), \quad \text{for all} \, f,f'\in C^\infty_0(\mcM), 
    \end{equation}
where $\varphi_f \doteq \mathcal{G}(f)$ and $\psi_{f'} \doteq \mathcal{G}(f')$. 
\end{propd}

\section{Quantization of a free scalar field theory}
\label{Sec: Quantization of a free scalar field theory}

In this section, we discuss the quantization scheme for a free scalar field theory on globally hyperbolic spacetimes based on the \emph{Borchers-Uhlmann algebra}, see, \textit{e.g.}, \cite{BratteliRobinson2, Brunetti_2015}. Its main advantage is that it yields an abstract free field quantum algebra which is universal and independent of the choice of a state. Yet, this approach is intrinsically on-shell and is therefore not ideally suited to the perturbative treatment of interactions. To this end, we shall also discuss the deformation quantization scheme, following mainly \cite{brunetti, Rejzner_2016}, which relies on a deformation of the pointwise product on the classical microcausal algebra $\mathcal{A}_{cl}(\mcM)$ introduced in Definition~\ref{Def: classical algebra}. This construction provides a functional realization of the same abstract algebra and, at the same time, offers a more flexible framework for perturbation theory. The price to pay for extending the algebra so as to include Wick polynomials and local observables is that the deformation must be implemented with respect to a Hadamard bi-distribution, or equivalently a choice of normal ordering, which is usually associated with a Hadamard state. Different choices, however, lead to isomorphic algebras. Before delving into the details, a notational remark is in order.

\begin{notation}
\label{Not: conventions on space of test functions}
Throughout this part, in contrast with some conventions adopted in the literature, see \textit{e.g.}, \cite[Ch.~5]{Brunetti_2015}, we shall denote by
$\mathcal{D}(\mcM) \doteq C^\infty_0(\mcM,\mathbb{R})$
the space of real-valued smooth, compactly supported test functions, endowed with its standard locally convex topology. Its complexification will be denoted by
$\mathcal{D}(\mcM,\mathbb{C}) \doteq C^\infty_0(\mcM)$
namely, $\mathcal{D}(\mcM,\mathbb{C})
\doteq \mathcal{D}(\mcM)\oplus i\mathcal{D}(\mcM).$
\end{notation}

\subsection{Quantum algebra of observables}
From a conceptual standpoint, a classical observable can be regarded as an assignment of a real number to a dynamical configuration of a physical system. In the abstract algebraic picture, we can identify a classical (linear) observable with a linear functional on the solution space $\mathcal{S}_P(\mcM)$, where $P$ is the Klein-Gordon operator in Equation \eqref{Eq: Cauchy initial value problem}, ruling the dynamics of the underlying classical field theory. Hence, the natural object which encompasses the linearity property of those functionals, enabling at the same time simultaneous measurements of different observables, is a $*$-algebra. In the seminal papers by Borchers and Uhlmann \cite{Borchers1962, Uhlmann1962}, the building block to construct the $*$-algebra of fields is the \emph{Borchers-Uhlmann algebra}, whose definition is here recalled for the reader's convenience. 

\begin{definition}
We call \emph{Borchers-Uhlmann algebra} the unital tensor algebra defined by   
    \begin{equation}
    \label{Eq: Borchers-Uhlmann}
        \mathcal{T}(\mcM) \doteq \bigoplus_{k=0}^\infty C^\infty_0(\mcM)^{\otimes k}, \quad C^\infty_0(\mcM)^{\otimes 0} \doteq \mathbb{C}, 
    \end{equation}
endowed with the $*$-operation $*: \mathcal{T}(\mcM) \to \mathcal{T}(\mcM)$, whose action on $C^\infty_0(\mcM)^{\otimes k}$ reads 
\begin{equation*}
    f_1 \otimes \ldots \otimes f_k \mapsto *(f_1 \otimes \ldots \otimes f_k) = \overline{f_1} \otimes \ldots \otimes \overline{f_k},
\end{equation*}
where $\overline{(\cdot)}$ denotes complex conjugation. The direct sum in Equation \eqref{Eq: Borchers-Uhlmann} is algebraic, so every element has only finitely many non-vanishing components. 
\end{definition}

\begin{remark}
Notice that the Borchers-Uhlmann algebra is built from $C^\infty_0(\mcM)$, \textit{i.e.}, the complexification of the space $\mathcal{D}(\mcM) \doteq C^\infty_0(\mcM, \mathbb{R})$ of real-valued test functions. This complexification is required since the quantum algebra of observables is naturally described as a complex $*$-algebra.
\end{remark}

\noindent The free scalar field algebra is then obtained from $\mathcal{T}(\mcM)$ by imposing the equation of motion [EOM] and the canonical commutation relations [CCR]. More precisely, let $\mathcal{I}$ denote the two-sided ideal in $\mathcal{T}(\mcM)$ generated by all elements of the form
$$P f, \qquad f\in C^\infty_0(\mcM), \qquad [\mathrm{EOM}] $$ and $$f\otimes f'-f'\otimes f
-i\hbar G(f,f')\mathbf{1},
\qquad f,f'\in C^\infty_0(\mcM), \qquad [\mathrm{CCR}]$$
where $G \in \mathcal{D}'(\mcM \times \mcM)$ is the retarded-minus-advanced propagator associated to $P$, see Section \ref{Sec: adv and ret fund sol}. 
We define the unital $*$-algebra of the free scalar field on $(\mcM,g)$ as the quotient
\begin{equation}
   \mathcal{F}_P(\mcM) \doteq \frac{\mathcal{T}(\mcM)}{\mathcal{I}}. 
\end{equation}

A more modern, albeit equivalent, construction of the $*$-algebra of fields
starts from the classical linear observables. Let
$\mathcal{D}(\mcM)\doteq C^\infty_0(\mcM,\mathbb{R})$
and let $\mathcal{S}_P(\mcM)$ denote the real vector space of smooth real-valued solutions of $P\varphi=0$. For every $f\in \mathcal{D}(\mcM)$, we define
\begin{equation}
    \label{Eq: pairing}
       \Phi_f:\mathcal{S}_P(\mcM)\to \mathbb{R}, 
   \qquad  \Phi_f(\varphi)\doteq \int_\mcM \varphi(x) f(x)\,d\mu_x .
\end{equation}
We call $\Phi_f$ a linear observable on $\mathcal{S}_P(\mcM)$. The family of such observables is required to be \emph{separating}, namely, for every
non-vanishing $\varphi\in\mathcal{S}_P(\mcM)$, there exists $f\in\mathcal{D}(\mcM)$ such that $\Phi_f(\varphi)\neq 0$. The passage to the quantum theory is then performed after complexifying the space of classical observables. In this setting, one replaces the real test-function space $\mathcal{D}(\mcM)$ with its complexification $C^\infty_0(\mcM)$, and defines the corresponding pairing by the same formula as in Equation \eqref{Eq: pairing}, now extended by complex linearity. Henceforth, unless otherwise stated, we shall work with the complexified space $C^\infty_0(\mcM)$ in order to define a complex $*$-algebra of smeared fields, see Definition \ref{Def: algebra of smeared fields}.

\begin{notation}
In order to make contact with the standard literature on the subject, given $f\in C^\infty_0(\mcM)$ we shall write $\Phi(f) \equiv \Phi_f$ for the associated classical linear observable and $\hat{\Phi}(f) \equiv \hat{\Phi}_f$ for the corresponding smeared field. When no ambiguity can arise, we shall simply denote this observable by $f$ itself.
\end{notation}

\noindent At this stage, the collection of all linear observables does not carry any information on the underlying dynamics, which is governed by the Klein-Gordon operator $P$. This information can be incorporated algebraically by passing to the quotient
\begin{equation}
\label{Eq: quotient}
    \mathcal{Q} (\mcM) \doteq \frac{C^\infty_0(\mcM)}{P[C^\infty_0(\mcM)]}. 
\end{equation}
Indeed, if $f$ and $f + Pf'$ differ by an element in the image of $P$, then, by the formal self-adjointness of $P$, they define the same linear observable on the space $\mathcal{S}_P(\mcM)$ of smooth solutions of $P\varphi=0$.
With respect to the pairing in Equation~\eqref{Eq: pairing}, the resulting vector space is both separating and optimal. More explicitly, the optimality condition~\cite{Ben16} states that, whenever $[f]\neq [f']$ in $\mathcal{Q}(\mcM)$, there exists $\varphi\in \mathcal{S}_P(\mcM)$ such that
$\Phi_f(\varphi)\neq \Phi_{f'}(\varphi).$
Thus, after taking the quotient by $P[C^\infty_0(\mcM)]$, distinct linear observables are genuinely distinguishable on the solution space and no redundant on-shell information remains.

\begin{definition}
\label{Def: algebra of smeared fields}
Consider a real massive scalar field on a globally hyperbolic spacetime $(\mcM, g)$, whose dynamics is ruled by the Klein-Gordon operator $P$ and let $\mathcal{S}_P(\mcM)$ be the space of smooth solutions to the Klein-Gordon equation as per Equation \eqref{Eq: SP}. We call \textbf{$*$-algebra of fields} or \textbf{CCR algebra} the quotient 
    \begin{equation}
        \label{Eq: star algebra of fields}
        \mathcal{F}_{P}(\mcM) \doteq \frac{\mathcal{T}_{\mathcal{Q}}(\mcM)}{\mathcal{I}_P(\mcM)}, 
    \end{equation}
where 
\begin{itemize}
    \item[\ding{104}] $\mathcal{T}_{\mathcal{Q}}(\mcM)$ is the \textbf{universal tensor algebra}, that is 
    \begin{equation}
        \mathcal{T}_{\mathcal{Q}}(\mcM) \doteq \bigoplus_{k=0}^\infty \mathcal{Q}(\mcM)^{\otimes k}, \quad \mathcal{Q}(\mcM)^{\otimes 0} \doteq \mathbb{C}, 
    \end{equation}
    equipped with an involution $\ast: \mathcal{T}_{\mathcal{Q}}(\mcM) \to \mathcal{T}_{\mathcal{Q}}(\mcM)$ acting on $\mathcal{Q}(\mcM)^{\otimes k}$ as
    \begin{equation*}
        [f_1] \otimes \ldots \otimes [f_k] \to *([f_1] \otimes \ldots \otimes [f_k] ) = [\overline{f_k}] \otimes \ldots \otimes [\overline{f_1}].  
    \end{equation*}
    \item[\ding{104}] $\mathcal{I}_P(\mcM)$ is the $*$-ideal generated by the [CCR] via the relation 
    \begin{equation*}
        [f_1] \otimes [f_2] - [f_2] \otimes [f_1] = i \hbar G(f_1, f_2) \boldsymbol{1}, \quad \text{for any} \, [f_1], [f_2] \in \mathcal{Q}(\mcM), 
    \end{equation*}
    where $G \in \mathcal{D}'(\mcM \times \mcM)$ is the retarded-minus-advanced propagator introduced in Section \ref{Sec: adv and ret fund sol}. 
\end{itemize}
\end{definition}

\noindent Observe that the $*$-algebra $\mathcal{F}_P(\mcM)$ is generated by the smeared fields $\hat{\Phi}(f)$ with the constraints: 
\begin{itemize}
    \item[(i)] \textbf{Linearity}: for all $f,f' \in C^\infty_0(\mcM)$ and for all $\lambda, \mu \in \mathbb{C}$, $\hat{\Phi}(\lambda f + \mu f') = \lambda \hat{\Phi}(f) + \mu \hat{\Phi}(f')$.
    \item[(ii)] \textbf{Reality condition}: $\hat{\Phi}(f)^* = \hat{\Phi}(\overline{f})$, for all $f \in C^\infty(\mcM)$. 
    \item[(iii)] \textbf{Equations of motion [EOM]}: $\hat{\Phi}(Pf) = 0$ where $P$ is the Klein-Gordon operator in Equation \eqref{Eq: Cauchy initial value problem}. 
    \item[(iv)] \textbf{[CCR]}: $[\hat{\Phi}(f), \hat{\Phi}(f')] = i \hbar G(f,f') \boldsymbol{1}$, for all $f,f' \in C^\infty_0(\mcM).$
\end{itemize}
Observe that the real nature of the scalar field is encoded by the $*$-structure: real-valued test functions $f\in\mathcal{D}(\mcM) \doteq C^\infty_0(\mcM, \mathbb{R})$ give rise to self-adjoint smeared fields $\hat{\Phi}(f)^* = \hat{\Phi}(f)$.

Definition~\ref{Def: algebra of smeared fields} is, in some respects, unsatisfactory from the operator-algebraic viewpoint. On the one hand, it would be desirable to work with a $C^*$-algebra rather than with a mere $*$-algebra, since every state on a $C^*$-algebra yields, by the \emph{Gelfand-Naimark-Segal (GNS) theorem}~\ref{Thm: GNS}, a representation by bounded operators on a suitable Hilbert space. On the other hand, the smeared fields $\hat{\Phi}(f)$ are expected to be represented by unbounded operators and therefore cannot, in general, be elements of a $C^*$-algebra. It is thus natural to replace them by their exponentiated counterparts, the \emph{Weyl generators}, which encode the canonical commutation relations in bounded form and give rise to a genuinely $C^*$-algebraic formulation.

\begin{definition}
\label{Def: Weyl algebra}
Consider the symplectic space $(\mathcal{S}_P(\mcM), \Omega)$ as per Lemma \ref{Lem: space of solutions} and Equation \eqref{Eq: symplectic form on the space of initial data}. The \textbf{Weyl algebra} $\mathcal{W}_P(\mcM)$ is the unique, up to $*$-isometries, unitary $C^*$-algebra generated by $W(\varphi), \, \varphi \in \mathcal{S}_P(\mcM)$ such that
\begin{equation}
    \label{Eq: Weyl generators relations}
    W(\varphi)^* = W(-\varphi), \quad W(\varphi) W(\varphi') = e^{\frac{i}{2} \Omega(\varphi, \varphi')} W(\varphi + \varphi'), 
\end{equation}
for all $\varphi, \varphi' \in \mathcal{S}_P(\mcM)$. 
\end{definition}

\begin{remark}
\label{Rmk: star isomorphism}
Via a $*$-isomorphism, we can associate to each Weyl generator $W(\varphi)$ a counterpart $V([f])$, for $[f] \in \mathcal{Q}(\mcM)$, which satisfies the defining relations in Equation \eqref{Eq: Weyl generators relations} with the symplectic form $\Omega$ replaced by the causal propagator $G$. Formally, $V([f])$ can be interpreted as the exponential of the smeared field and it will sometimes be denoted by $V(f)$, with a slight abuse of notation.
\end{remark}

\noindent The Weyl algebra $\mathcal{W}_P(\mcM)$ enjoys a series of notable properties: 
\begin{itemize}
    \item[\ding{104}] \textbf{Isotony}: let $\mathcal{O} \Subset \mcM$ be a relatively compact open set and denote by $\mathcal{A}(\mathcal{O})$ the subalgebra of $\mathcal{W}_P(\mcM)$ generated by $\{V(f) \, \vert \, \operatorname{supp}(f) \subset \mathcal{O}\}$, where the $*$-isomorphism is left implicit, see Remark \ref{Rmk: star isomorphism}. Then, for any $\mathcal{O}' \subset \mathcal{O}$, it holds that $\mathcal{A}(\mathcal{O}') \subset \mathcal{A}(\mathcal{O})$ and the full \emph{algebra of observables} is 
    \begin{equation}
        \label{Eq: full algebra of observables}
        \mathcal{A} = \bigcup_{\mathcal{O} \subset \mcM} \mathcal{A}(\mathcal{O}).
    \end{equation}
    \item[\ding{104}] \textbf{Causality}: for any $\mathcal{O}, \mathcal{O}' \subset \mcM$ with $\mathcal{O} \cap J(\mathcal{O}') = \emptyset$, then $[\mathcal{A}(\mathcal{O}), \mathcal{A}(\mathcal{O'})] = 0$. This entails that observables which are supported in spacelike separated regions must commute. 
    \item[\ding{104}] \textbf{Covariance}: consider an isometry $\psi:\mcM \to \tilde{\mcM}$ between two globally hyperbolic spacetimes $(\mcM, g)$ and $(\tilde{\mcM}, \tilde{g})$. There exists an injective $*$-isomorphism $\alpha_\psi: \mathcal{W}_P(\mcM) \to \mathcal{W}_P(\tilde{\mcM})$ satisfying $\alpha_{\mathrm{id}_\mcM} = \operatorname{id}_{\mathcal{W}_P(\mcM)}$ and $\alpha_{\chi \circ \psi} = \alpha_{\chi} \circ \alpha_{\psi}$ for any other isomorphism $\chi: \mcM \to \tilde{\mcM}$. The action of this isomorphism on the Weyl generators is specified by $\alpha_\psi (V_\mcM (f)) = V_{\tilde{\mcM}} (\psi_* f)$, \textit{cf.}, \cite{BrunettiFredenhagenVerch2003} and \cite{Dimock1980}. It descends that, under the action of $\psi$, $\alpha_{\psi}(\mathcal{A}(\mathcal{O})) = \tilde{\mathcal{A}}(\psi(\mathcal{O}))$, where $\{\mathcal{A}(\mathcal{O}) \, \vert \, \mathcal{O} \Subset \mcM\}$ is a local net on $\mcM$.  
    \item[\ding{104}] \textbf{Primitivity}: the algebra of observables $\mathcal{A}$ is \emph{primitive}, namely, it admits an irreducible, faithful representation. 
    \item[\ding{104}] \textbf{Time-slice axiom}: if $\mathcal{O} \subset \mcM$ is a neighbourhood of a Cauchy surface in $\mcM$, then $\mathcal{A}(\mathcal{O}) = \mathcal{A}(\mcM)$, see \cite{Fredenhagen2004, BrunettiFredenhagenVerch2003}.
\end{itemize}

The properties discussed above are precisely those underlying the algebraic construction of the free scalar field on a globally hyperbolic spacetime, as formulated by Dimock in \cite{Dimock1980}. In that framework, one assigns to suitable spacetime regions local Weyl algebras generated by the classical phase space of the Klein-Gordon equation. The resulting net of algebras satisfies the usual structural requirements of algebraic quantum field theory, such as isotony, covariance with respect to admissible isometric embeddings, locality for causally disjoint regions, and compatibility with the symplectic form entering the Weyl relations. Thus, the Weyl algebra realizes the canonical commutation relations in a geometrically covariant manner.

\begin{remark}
We observe that in \cite{Dimock1980} a second causality axiom is imposed. Heuristically, this axiom encodes the basic dynamical principle that the past determines
the future in a suitable local sense. Yet, since this additional requirement is not part of the usual Haag-Kastler framework, we shall not assume it in the present discussion. 
\end{remark}

\begin{remark}
    The \emph{time-slice axiom} can be understood as the algebraic analogue of the deterministic character of the Cauchy problem. Indeed, since the initial data on a Cauchy hypersurface uniquely determine the corresponding classical solution, the observables localized in any open neighbourhood of such a hypersurface should already encode the full dynamics of the theory. Algebraically, this amounts to requiring that the algebra associated with such a neighbourhood coincides with, or generates, the full algebra of observables.
\end{remark}


\subsection{States and the GNS theorem}
\label{Sec: States and the GNS theorem}
The abstract algebra introduced in Equation \eqref{Eq: full algebra of observables} encodes the observables of the quantum system, together with structural features such as the dynamics and the canonical commutation relations [CCR]. In the algebraic approach to quantum field theory, this algebra is first treated independently of any particular Hilbert space representation. Such representations are obtained only after specifying a \emph{quantum state}, which allows one to realize the abstract observables as linear operators on a suitable Hilbert space through the Gelfand-Naimark-Segal construction, see Theorem \ref{Thm: GNS}. We therefore turn to the second key ingredient in the formulation of perturbative algebraic quantum field theory, namely the notion of (algebraic) state.

\begin{definition}
    \label{Def: state}
    Given a unital $*$-algebra $\mathcal{A}$, an (algebraic) state is a linear functional $\omega:\mathcal{A}\to\mathbb{C}$, with the following properties: 
\begin{itemize}
    \item[(i)] \textbf{Positivity}: $\omega(a^*a)\geq 0,\;\forall a\in\mathcal{A},$
    \item[(ii)] \textbf{Normalization}: $\omega(\mathbf{1})=1$, where $\mathbf{1}$ is the identity element of $\mathcal{A}$. 
\end{itemize}
\end{definition}

\noindent The pair $(\mathcal{A},\omega)$ allows one to recover the probabilistic interpretation proper of a quantum theory by means of the \emph{Gelfand-Naimark-Segal (GNS) theorem}, which we report below for the reader's convenience, \textit{cf.}, \cite[Thm. 2.3.16]{BratteliRobinson1987}.

\begin{theorem}
\label{Thm: GNS}
Let $\mathcal{A}$ be a unital ${}*$-algebra and let $\omega: \mathcal{A} \to \mathbb{C}$ be an algebraic state over $\mathcal{A}$ as per Definition \ref{Def: state}. Then there exist: 
\begin{itemize}
    \item[\ding{104}] a dense subspace $\mathcal{D}_\omega$ of a Hilbert space $\mathcal{H}_\omega$ with inner product $(\cdot, \cdot)_{\mathcal{H}_\omega}$, 
    \item[\ding{104}] a representation $\pi_\omega: \mathcal{A} \to \mathcal{L}(\mathcal{D}_\omega)$ of the algebra $\mathcal{A}$ into linear operators on the dense domain, 
    \item[\ding{104}] a vector $\Omega_\omega \in \mathcal{H}_\omega$ with unit norm,
\end{itemize}
such that, for all $a \in \mathcal{A}$, it holds
\begin{equation*}
    \omega(a) = (\Omega_\omega, \pi_\omega(a) \Omega_\omega)_{\mathcal{H}_\omega}, \qquad \mathcal{D}_\omega \doteq \{\pi_\omega(a) \Omega_\omega, \, \forall a \in \mathcal{A}\}.
\end{equation*}
The set $(\mathcal{D}_\omega, \pi_\omega, \Omega_\omega)$ is known as the \textbf{GNS triple} and it is unique modulo unitary equivalence. 
\end{theorem}

\begin{remark}
If $\mathcal{A}$ is a $C^*$-algebra, the GNS representation associated with a state $\omega: \mathcal{A} \to \mathbb{C}$ is a representation by bounded operators on the Hilbert space $\mathcal{H}_\omega$, namely
$$
\pi_\omega:\mathcal{A}\to \mathcal{B}(\mathcal{H}_\omega).
$$
In general, $\pi_\omega(\mathcal{A})$ is only a $*$-subalgebra of $\mathcal{B}(\mathcal{H}_\omega)$ and need not coincide with the whole algebra of bounded operators.
\end{remark}

A natural candidate for the $*$-algebra $\mathcal{A}$ in the present setting is either the Weyl algebra $\mathcal{W}_P(\mcM)$, as in Definition \ref{Def: Weyl algebra}, or the CCR algebra of fields $\mathcal{F}_P(\mcM)$, see Equation \eqref{Eq: star algebra of fields}. Following the standard literature on the subject, see \textit{e.g.}, \cite[Ch.~5]{Brunetti_2015}, we shall take
$\mathcal{A}\doteq \mathcal{F}_P(\mcM).$ After choosing a suitable state $\omega$ on $\mathcal{F}_P(\mcM)$, the associated GNS representation may be realized on a Fock space, where the field observables can be expressed in terms of creation and annihilation operators, \textit{cf.}, Theorem \ref{Thm: creation and annihilation operators}. Since this construction plays only a marginal r\^ole in the present analysis, we shall not discuss it in detail and refer instead to \cite{BratteliRobinson1987} and \cite[Ch.~5]{Brunetti_2015} for a comprehensive treatment. In what follows, we restrict our attention to the aspects that are relevant for our purposes.

Among the plethora of existing states on the CCR algebra of fields, not all are physically sensible. As a first step toward selecting the relevant ones, we consider states on the Borchers-Uhlmann algebra $\mathcal{T}(\mcM)$, \textit{i.e.}, positive, normalized, linear functionals $\tilde{\omega}: \mathcal{T}(\mcM) \to C$. Each of these states naturally identifies a collection of maps 
$$\tilde{\omega}_n: \underbrace{C^\infty_0(\mcM) \times \ldots \times C^\infty_0(\mcM)}_{n-\text{times}} \doteq  C^\infty_0(\mcM)^{n} \to \mathbb{C}, \quad n \ge 1,$$
called \emph{n-point functions}, defined by 
\begin{equation*}
    \tilde{\omega}_n(f_1, \ldots, f_n) \equiv \tilde{\omega}_n (f_1 \otimes \ldots \otimes f_n) \doteq \tilde{\omega}(0, \ldots, f_1 \otimes \ldots \otimes f_n, 0, \ldots), 
\end{equation*}
which are continuous with respect to the standard Fréchet topology on $C^\infty_0(\mcM^{n})$. Hence, we can write $\tilde{\omega}_n \in \mathcal{D}'(\mcM^n, \mathbb{C})$, where $\mcM^n \doteq \underbrace{\mcM \times \ldots \times \mcM}_{n-\text{times}}$, \textit{cf.}, Convention \ref{Not: conventions on space of test functions}. Henceforth, we shall denote by $\omega_n \in \mathcal{D}'(\mcM^n, \mathbb{C})$ the $n$-point correlation functions on the algebra of smeared fields $\mathcal{F}_P(\mcM)$, see Equation \eqref{Eq: star algebra of fields}, and by $\omega$ the corresponding state, induced by the one on the Borchers--Uhlmann algebra, here denoted by $\tilde{\omega}$.

A natural question at this stage is whether the assignment of a collection $\{\omega_n\}_{n\in \mathbb{N}}$ of distributions, with $\omega_n \in \mathcal{D}'(\mcM^n, \mathbb{C})$, is sufficient to reconstruct unambiguously a state $\omega: \mathcal{F}_P(\mcM) \to \mathbb{C}$ on the algebra of smeared fields. In particular, the $n$-point functions must be compatible, for every $n \in \mathbb{N}$, with the positivity of the state, as well as with the dynamics and the canonical commutation relations. At first sight, this seems to imply that the full specification of a state requires the knowledge of infinitely many distributions. This issue can be overcome by restricting attention to a distinguished class of states, whose higher-order correlation functions are completely determined by a structural property of the two-point function. 

\begin{propd}\label{Prop: 2-pt function}
Given a state $\omega: \mathcal{F}_P(\mcM) \to \mathbb{C}$, denote by $\omega_2: C^\infty_0(\mcM) \times C^\infty_0(\mcM) \to \mathbb{C}$ the associated two-point correlation function. The following conditions hold true: for any $f,f' \in C^\infty_0(\mcM)$, 
\begin{enumerate}
    \item $\omega_2$ satisfies the Klein-Gordon equation in both entries, namely, 
    \begin{equation}
        \label{Eq: eoms omega2}
        \omega_2(Pf, f') = \omega_2(f, Pf') = 0,
    \end{equation}
    or, equivalently, $(P \otimes \mathbb{I}) \omega_2 = (\mathbb{I} \times P) \omega_2 = 0$. 
    \item denoting by $G \in \mathcal{D}'(\mcM \times \mcM)$ the causal propagator of $P$,
    \begin{equation}
    \label{Eq: antisymmetric part of omega2}
        \omega_2(f,f') - \omega_2(f',f) = i G(f,f').
    \end{equation}
    \item $\mathfrak{Im}(\omega_2(f,f')) = \frac{1}{2} G(f,f')$, where $\mathfrak{Im}(\cdot)$ is the imaginary part. 
    \item $\frac{1}{4} |G(f,f')|^2 \le \omega_2 (f,f) \omega_2(f',f')$. 
\end{enumerate}
\end{propd}

Proposition \ref{Prop: 2-pt function} allows one to identify a particularly useful class of states for the free scalar field, namely, \emph{quasi-free/Gaussian states}. These states are the algebraic analogue of Gaussian states and are completely determined by their one- and two-point functions. 

\begin{definition}
    \label{Def: quasi-free state}
 A state $\omega: \mathcal{F}_P(\mcM) \to \mathbb{C}$ on the algebra of fields $\mathcal{F}_P(\mcM)$ is called \textbf{quasi-free/Gaussian} if all odd $n$-point functions $\omega_{2n +1} \in \mathcal{D}'(\mcM^{ {2n+1}}, \mathbb{C})$ are vanishing for all $n \ge 1$ and all even $n$-point functions $\omega_{2n} \in \mathcal{D}'(\mcM^{{2n}}, \mathbb{C})$ are obtained from the two-point function by
    \begin{equation*}
        \omega_{2n} (f_1, \ldots, f_{2n}) = \sum_{\sigma_p \in S'_{2n}} \prod_{i=1}^n \omega_2(f_{\sigma_p(i-1)} \otimes f_{\sigma_p(i)}), 
    \end{equation*}
where $S'_{2n}$ denotes the set of ordered permutations of $2n$ elements. 
\end{definition}

\noindent Thus, once a bi-distribution $\omega_2$ satisfying the field equation, the canonical commutation relations and positivity is fixed, the corresponding quasi-free state is uniquely determined. This makes quasi-free states especially convenient in the free theory, where they provide the natural starting point for the construction of Fock representations and, in curved spacetime, for the formulation of the Hadamard condition, see Definition \ref{Def: Hadamard 2-pt function}.

To relate the preceding algebraic construction to the standard operatorial framework of quantum field theory, we now consider the GNS representation associated with quasi-free states. This representation allows one to realize the abstract field algebra on a Hilbert space and leads naturally to the notion of \emph{quantum fields} as operator-valued distributions.

\begin{definition}
\label{Def: quantum field}
Consider a state $\omega: \mathcal{F}_P(\mcM) \to \mathbb{C}$ on the algebra of fields $\mathcal{F}_P(\mcM)$, see Equation \eqref{Eq: star algebra of fields}, and let us denote by $(\mathcal{D}_\omega, \pi_\omega, \Omega_\omega)$ the associated GNS triple as per Theorem \ref{Thm: GNS}. A \textbf{quantum field} is the operator-valued distribution 
\begin{equation*}
    \hat{\Phi}_\omega: C^\infty_0(\mcM) \to \mathcal{L}(\mathcal{H}_\omega), \qquad f \mapsto \hat{\Phi}_\omega(f) \doteq \pi_\omega(f), 
\end{equation*}
where $\mathcal{L}(\mathcal{H}_\omega)$ denotes the space of linear operators on the Hilbert space $\mathcal{H}_\omega$ constructed from $\mathcal{D}_{\omega}$. For any but fixed $f \in C^\infty_0(\mcM)$, $\hat{\Phi}_\omega(f)$ is a densely-defined operator with domain $\mathcal{D}_\omega$, called \textbf{smeared quantum field}. 
\end{definition}

\begin{remark}
    If the smeared quantum field $\hat{\Phi}_\omega(f)$ is essentially self-adjoint for all $f \in C^\infty_0(\mcM)$, we say that the corresponding state $\omega$ is \emph{regular}. 
\end{remark}

With this definition, we can now clarify the relation between the algebraic construction and the standard Fock-space description of the free quantum field. More precisely, the GNS representation induced by a quasi-free state satisfying the canonical commutation relations gives rise to a Bosonic Fock representation, in which the field operators can be expressed in terms of creation and annihilation operators. The precise statement is collected in the following theorem. For the proof, we refer to \cite[Prop.~3.1 and Lem.~A.2]{Kay_1991} or \cite[Thm. 5.2.24]{Brunetti_2015}.

\begin{theorem}
\label{Thm: creation and annihilation operators}
    Let $\omega: \mathcal{F}_P(\mcM) \to \mathbb{C}$ be a quasi-free state on the algebra of fields $\mathcal{F}_P(\mcM)$, \textit{cf.}, Equation \eqref{Eq: star algebra of fields} and Definition \ref{Def: quasi-free state}. Then, 
    \begin{enumerate}
        \item the two-point correlation function $\omega_2 \in \mathcal{D}'(\mcM^2, \mathbb{C})$ satisfies 
        \begin{equation}
        \label{Eq: omega2 in terms of G}
            \omega_2(f,f') = \mu(\mathcal{G}(f), \mathcal{G}(f')) + \frac{i}{2} G(f,f'),  \quad \forall f,f' \in \mathcal{D}(\mcM), 
        \end{equation}
        where $\mathcal{G}$ denotes the Green's operator of $P$, whose distributional kernel coincides with the retarded-minus-advanced propagator $G$. Here $\mu$ defines a real scalar product on the solution space $\mathcal{S}_P(\mcM)$ by
        \begin{equation*}
            \mu(\varphi_f, \varphi_f') \doteq \omega_2^\text{sym}(f,f'), \quad \text{for all} \, \varphi_f, \varphi_f' \in \mathcal{S}_P(\mcM) \, \text{with} \, f,f' \in \mathcal{D}(\mcM), 
        \end{equation*}
        where $\omega_2^{\text{sym}}$ is the real part of the two-point function, \textit{i.e.}, 
        \begin{equation*}
    \omega_2^{\mathrm{sym}}(f,f')
    \doteq
    \frac{1}{2}\bigl(\omega_2(f,f')+\omega_2(f',f)\bigr), \quad \forall f,f' \in \mathcal{D}(\mcM). 
\end{equation*}
    \item The GNS triple $(\mathcal{D}_\omega, \pi_\omega, \Omega_\omega)$ associated to $(\mathcal{F}_P(\mcM), \omega)$ is such that 
    \begin{itemize}
        \item[(i)] $\mathcal{H}_\omega = \overline{\pi_\omega[\mathcal{F}_P(\mcM)]\Omega_\omega}$ is a Bosonic symmetric Fock space
        \begin{equation*}
            \mathcal{H}_\omega = \bigoplus_{k=0}^\infty H^{\otimes k}, \quad H^{\otimes 0} = \mathbb{C}, 
        \end{equation*}
        where $H \doteq \overline{K[\mathcal{S}_P(\mcM)] + i K[\mathcal{S}_P(\mcM)]}$ is the $1$-particle Hilbert space, with $$K: \mathcal{S_P(\mcM)} \to H, \qquad \langle K(\varphi_f), K(\varphi_{f'}) \rangle_H = \omega_2(f,f'), \, \forall f, f' \in \mathcal{D}(\mcM).$$
        \item[(ii)] $\Omega_\omega \doteq |0\rangle_\omega$ is the vacuum vector of the Fock space $\mathcal{H}_\omega$. 
        \item[(iii)] $\mathcal{D}_\omega \subset \mathcal{H}_\omega$ is the dense subspace of all finite complex linear combinations of $\Omega_\omega$ and of all the vectors of the form 
        \begin{equation*}
            a^\dagger (\varphi_{f_1}) \ldots  a^\dagger (\varphi_{f_n}) \Omega_\omega, \quad \varphi_{f_1}, \ldots, \varphi_{f_n} \in \mathcal{S}_P(\mcM), \forall n \in \mathbb{N},
        \end{equation*}
        where $a^\dagger: \mathcal{S}_P(\mcM) \to \mathcal{L}(\mathcal{H}_\omega)$ is the creation operator with domain $\mathcal{D}_\omega$. Its restriction to $H^{\otimes k}$ acts as follows: 
        \begin{flalign*}
            a^\dagger \vert_{H^{\otimes k}}: & \mathcal{S}_P(\mcM) \to \mathcal{L}(H^{\otimes k}, H^{\otimes (k+1)}) \\
            a^\dagger \vert_{H^{\otimes k}}(\varphi_f)&(K(\varphi_{f_1}) \otimes \ldots \otimes K(\varphi_{f_k})) = \sqrt{k+1} K(\varphi_{f}) \otimes K(\varphi_{f_1}) \otimes \ldots \otimes K(\varphi_{f_k}). 
        \end{flalign*}
        The annihilation operator with domain $\mathcal{D}_\omega$ is $a: \mathcal{S}_P(\mcM) \to \mathcal{L}(\mathcal{H}_\omega)$, whose restriction to $H^{\otimes k}$ is defined by  
        \begin{flalign*}
            a \vert_{H^{\otimes k}}: & \mathcal{S}_P(\mcM) \to \mathcal{L}(H^{\otimes k}, H^{\otimes (k-1)}) \\
            a \vert_{H^{\otimes k}}(\varphi_f)&(K(\varphi_{f_1}) \otimes \ldots \otimes K(\varphi_{f_k})) = \sqrt{k} \langle K(\varphi_{f}), K(\varphi_{f_1}) \rangle_H K(\varphi_{f_2}) \otimes \ldots \otimes K(\varphi_{f_k}). 
        \end{flalign*}
    \end{itemize}
    \item The representation $\pi_\omega: \mathcal{F}_P(\mcM) \to \mathcal{L}(\mathcal{D}_\omega)$ is an algebra homomorphism, fully characterized by the creation and annihilation operators via the relation
    \begin{equation*}
        \hat{\Phi}_{\omega} (f) \equiv \pi_\omega(f) = a(\mathcal{G}(f)) + a^\dagger (\mathcal{G}(f)), \quad \forall f \in C^\infty_0(\mcM) 
    \end{equation*}
    where $\mathcal{G}: C^\infty_0(\mcM) \to C^\infty(\mcM)$ is the natural extension by $\mathbb{C}-$linearity of the causal Green's operator. 
    \end{enumerate}
\end{theorem}

\paragraph{Hadamard states.}\label{Sec: Hadamard States}
Quasi-free states provide a fundamental class of states in the algebraic formulation, as they are completely determined by their two-point function. However, this property alone does not ensure physical admissibility: without further restrictions on the singular structure of $\omega_2$, expectation values of relevant composite observables, such as Wick polynomials or the stress-energy tensor, need not be well-defined. This conundrum can be avoided by imposing the Hadamard condition. We review its definition and consequences with a particular attention to the structures relevant in perturbative algebraic quantum field theory (pAQFT). For definitiveness we restrict our attention to the scenario of interest in this work, namely a real scalar field on a $d-$dimensional, $d > 2$, globally hyperbolic spacetime $(\mcM, g)$ without boundary, see Definitions \ref{Def: spacetime} and \ref{Def: globally hyperbolic manifold}. 

Recalling the characterization of wavefront set of scalar distributions on manifolds reported in Appendix \ref{App: microlocal analysis}, see Definition \ref{Def: wavefront set of distributions on manifolds} and Proposition \ref{Prop: 2-pt function}, we can give the following definition of \emph{Hadamard two-point function}.

\begin{definition}\label{Def: Hadamard 2-pt}
Let $(\mcM,g)$ be a globally hyperbolic spacetime and let $P$ be as per Equation \eqref{Eq: Cauchy initial value problem}.
We say that $\omega_2 \in\mathcal{D}^\prime(\mathcal{M}^2, \mathbb{C})$ is a \textbf{(global) Hadamard two-point function} if the following requirements are met: 
\begin{enumerate}
    \item $\omega_2$ is a bi-solution to the Klein-Gordon equation, namely,  $\left(P\otimes\mathbb{I}\right)\omega_2=\left(\mathbb{I}\otimes P\right)\omega_2 =0$, 
    where $P$ is as per Equation \eqref{Eq: Cauchy initial value problem}, 
    \item for any pair of test-functions $f,f^\prime\in C^\infty_0(\mathcal{M})$
    $$\omega_2(\overline{f},f)\geq 0 \; [\boldsymbol{\mathrm{Pos}}] \quad \textrm{and}\quad \omega_2(f,f^\prime)-\omega_2(f^\prime,f)=iG(f,f^\prime), \; [\boldsymbol{\mathrm{CCR}}]$$
    where the causal propagator $G\doteq G^--G^+$ is extended complex-bilinearly from $\mathcal{D}(\mcM)$ to $\mathcal{D}(\mcM,\mathbb{C})$, 
    \item the wavefront set of $\omega_2$ is of \emph{Hadamard form}, that is, 
    \begin{equation}\label{Eq: WF omega2}
        \operatorname{WF}(\omega_2)=\{(x,k_x,y,-k_y)\in \mathring{T}^*(\mathcal{M}\times\mathcal{M})\;|\;(x,k_x)\sim (y,k_y)\;\textrm{and}\; k_x\triangleright 0\}, 
    \end{equation}
    where the symbol $\sim$ implies that $x$ and $y$ are connected by a lightlike geodesic $\gamma$ to which $k_x$ is cotangent, while $k_y$ is obtained by parallel transport along $\gamma$. Furthermore $k_x\triangleright 0$ entails that $k_x$ is future-pointing.
\end{enumerate}
\end{definition}

\begin{notation}
\label{Not: two-point function}
For the sake of notation ease, in Chapter \ref{Chapter 4}, a Hadamard two-point function will also be denoted by $\Delta_+ \in \mathcal{D}'(\mcM^2,\mathbb{C})$. The subscript $+$ is meant to emphasize its positive-frequency character, in the microlocal sense encoded by the Hadamard condition, and it is consistent with the notation introduced in Convention \ref{Not: propagators}.
\end{notation}

\noindent It is worth emphasizing that, in Definition \ref{Def: Hadamard 2-pt}, only condition $4$ establishes a constraint on the singular structure of the underlying two-point function and, in some instances, it is considered as the lone defining condition for a Hadamard two-point function. Condition 1-2 are, instead, necessary to guarantee that $\omega_2$ identifies unambiguously a quasi-free/Gaussian state on the algebra of observables for a free scalar field theory, see Proposition \ref{Prop: 2-pt function}. A direct consequence of the positivity and the canonical commutation relations is also that for any pair of test-functions $f,f^\prime \in C^\infty_0(\mathcal{M})$, it holds that
    $$|G(\overline{f},f^\prime)|^2\leq 4\omega_2(\overline{f},f)\omega_2(\overline{f^\prime},f^\prime),$$
see item $4$ in Proposition \ref{Prop: 2-pt function}. 

\begin{remark}
For real-valued test functions $f,f'\in\mathcal{D}(\mcM) \doteq C^\infty_0(\mcM, \mathbb{R})$, the canonical commutation relations, together with hermiticity, imply
$$
\mathfrak{Im} \, \omega_2(f,f')=\frac{1}{2}G(f,f').
$$
Equivalently, the symmetric part $\omega_2^{\text{sym}}$ of $\omega_2$ is real, while its antisymmetric part is fixed by the causal propagator. 
\end{remark}

The existence of bi-distributions $\omega_2$ abiding by Definition \ref{Def: Hadamard 2-pt} is a well-established result, see \cite[Ch.~5]{Brunetti_1996} and the references therein. It is worth emphasizing, however, that the arguments proving their existence also show that, unless the background spacetime possesses sufficiently many symmetries, explicit examples of Hadamard states are in general difficult to construct. Nevertheless, Hadamard states are indispensable in quantum field theory on curved spacetimes for several reasons, see \cite{Fewster:2013lqa}. Among the most relevant ones are the control of quantum fluctuations of physically meaningful observables and the possibility of constructing a local and covariant algebra of Wick polynomials, see \cite{HollandsWald2001, HollandsWald2002} and \cite[Chap.~5]{Brunetti_2015}. For this reason, especially in the theoretical physics literature, one often works with bi-distributions whose singular structure is described locally, namely with bi-distributions of \emph{local Hadamard form}.

\begin{definition}
\label{Def: local Hadamard 2-pt}
We say that $\omega_2 \in\mathcal{D}^\prime(\mathcal{M}^2, \mathbb{C})$ is a \textbf{(local) Hadamard two-point function} if it abides by conditions 1-2 in Definition \ref{Def: Hadamard 2-pt} and if, working at the level of integral kernels, for all geodesically convex open neighbourhood $\mathcal{O}\subset \mathcal{M}$ and for all $x,y\in\mathcal{O}$, 
\begin{equation}
\label{Eq: local Hadamard two-point function}
\omega_2 (x,y)=\lim\limits_{\epsilon\to 0^+}\frac{\Gamma(\frac{d}{2}-1)}{2(2\pi)^{\frac{d}{2}}} \left(\frac{U(x,y)}{4 \pi\sigma^{\frac{d-2}{2}}_\epsilon(x,y)}+ \delta_d V(x,y)\ln \frac{\sigma_\epsilon(x,y)}{\zeta^2}\right)+W(x,y),
\end{equation}
where $\zeta \in\mathbb{R}^+$ is a reference scale length, $U,V,W\in C^\infty(\mathcal{O}\times\mathcal{O})$, whilst $\sigma_{\epsilon}(x,x') = \sigma(x,x') + i \epsilon (t(x) - t(x')) + \epsilon^2$. Here $\sigma$ is the Synge world function as per Definition \ref{Def: Synge's world function on manifolds without boundary}, while $t: \mathcal{M} \rightarrow \mathbb{R}$ is a temporal function. In addition, 
\begin{equation*}
    \delta_d = \begin{cases}
        1 \, \, \text{if $d$ is even}, \\
        0 \, \, \text{if $d$ is odd}.
    \end{cases}
\end{equation*} 
\end{definition}

\begin{notation}
\label{Not: points on M}
Throughout the geometric part of the work, we usually denote abstract points of $\mcM$ by $p, q$. However, when dealing with kernels and bi-distributions on $\mcM\times\mcM$, and in particular with Hadamard two-point functions as per Equation \eqref{Eq: local Hadamard two-point function}, we shall often write $x,y\in\mathcal{O} \subset \mcM$ for the two spacetime variables. In this context, $x$ and $y$ denote points of the manifold, not coordinate functions. Whenever local coordinates are needed, they will be denoted explicitly by $x^\mu=\phi^\mu(x)$ and $y^\nu=\phi^\nu(y)$ with respect to a local chart $(\mathcal{O}, \phi)$.
\end{notation}

\noindent The functions $U,V,W\in C^\infty(\mathcal{O}\times\mathcal{O})$ and, while $W$ encodes the local freedom in choosing a Hadamard states, the others are fully determined by the underlying geometry and equations of motion. More precisely, see \cite{Friedlander_1975}, starting from Equation \eqref{Eq: local Hadamard parametrix}, it is convenient to expand $U$ and $V$ as  formal power series in $\sigma$, namely,
\begin{flalign}
	\label{Eq: U power series}
	U = \sum_{j=0}^{\infty} u_j(x, x') \left( \frac{\sigma}{\lambda} \right)^j\;\textrm{and}\; V = \sum_{k=0}^{\infty} v_j(x, x') \left( \frac{\sigma}{\lambda} \right)^j,\quad u_j,v_j \in C^{\infty}(\mathcal{O} \times \mathcal{O}).
\end{flalign}
By imposing the equations of motion, one obtains {\em the Hadamard recursion relations} for the coefficients $\{u_j\}_{j=0}^{\infty}$ and
$\{v_j\}_{j=0}^{\infty}$, see also \cite{Decanini:2005eg}. In \emph{even} dimensions, setting $u_{-1}=v_{-1}=0$, they read for $j \in \mathbb{N}_0\cup\{-1\}$,
\begin{equation}
\label{Eq: Hadamard recursion relations on M even}
      \begin{cases}
        Pu_j + (2j + 4 -d) \sigma^{\mu} \partial_{\mu} u_{j+1} + \left[(j+1) \left( \sigma^{\mu}{}_{\mu} + 2j + 4 - 2d\right) + \frac{(2-d)}{2} (\sigma^{\mu}{}_{\mu} -d)\right]  u_{j+1} = 0, \\
        [u_0]=1,\;\textrm{and}\;[u_{j+1}] = -\frac{ [Pu_j]}{(j+1)(2j+4-d)},  \\\\
        Pv_j + 2(j+1) \sigma^\mu \partial_\mu v_{j+1} + (j+1) (\sigma^{\mu}{}_{\mu} + 2j) v_{j+1} = 0, \\
        [v_0] = - \frac{[Pu_{\frac{d}{2} - 2}]}{(d-2)}\;\textrm{and}\;[v_{j+1}] = - \frac{[Pv_j]}{(j+1)(d+2j)},
    \end{cases}
\end{equation}
whilst in \emph{odd} dimensions they become 
\begin{equation}
    \label{Eq: Hadamard recursion relations on M odd}
     \begin{cases}
        Pu_j + (2j + 4 -d) \sigma^{\mu} \partial_{\mu} u_{j+1} + \left[(j+1) \left( \sigma^{\mu}{}_{\mu} + 2j + 4 - 2d\right) + \frac{(2-d)}{2} (\sigma^{\mu}{}_{\mu} -d)\right]  u_{j+1} = 0, \\
        [u_0]=1,\;\textrm{and}\;[u_{j+1}] = -\frac{ [Pu_j]}{(j+1)(2j+4-d)}.
    \end{cases}
\end{equation}
Here the bracket $[\cdot]$ is defined as per Equation \eqref{Eq: Coinciding Point limits}. Observe that Equations \eqref{Eq: Hadamard recursion relations on M even} and \eqref{Eq: Hadamard recursion relations on M odd} are a set of transport equations with prescribed initial conditions in terms of coinciding point limits. 

\begin{remark}\label{Rem: Asymptotic series}
	Although individually the Hadamard recursion relations admit a solution and in addition all the coefficients are symmetric functions \cite{Moretti_2000}, the series in Equation \eqref{Eq: U power series} are in general only asymptotic, unless the underlying background is analytic. In this case convergence to an analytic function can be established on compact subsets, see \cite[Thm 4.3.1]{Friedlander_1975}.
\end{remark}

\noindent Definition \ref{Def: Hadamard 2-pt} and Definition \ref{Def: local Hadamard 2-pt} are actually two sides of the same coin as established by the celebrated \emph{Radzikowski theorems}. In the seminal papers by Radzikowski \cite{Radzikowski_1996,Radzikowski_1996_1}, the equivalence between the global Hadamard condition and its local formulation was established for scalar fields on four-dimensional globally hyperbolic spacetimes. Subsequent works extended this result to more general settings, including vector-valued fields on globally hyperbolic spacetimes of dimension $d\geq 3$, see \cite{Sahlmann_Verch_2001}, and generalized free fields, see \cite{Sanders2010}.

\begin{theoremd}
\label{Thm: Radzikowski}
	Let $(\mcM,g)$ be a globally hyperbolic spacetime without boundary and let $P$ be the Klein-Gordon operator as per Equation \eqref{Eq: Cauchy initial value problem}. Then a bi-distribution $\omega_2\in\mathcal{D}^\prime(\mcM^2, \mathbb{C})$ is of global Hadamard form if and only if it is of local Hadamard form. 
\end{theoremd}

\begin{remark}
\label{Rmk: the massless scalar field in 2D}
The two-dimensional scenario with vanishing mass ($d=2, m=0$) deserves a separate comment. Indeed, for the massless scalar field in two dimensions the construction of a positive Hadamard two-point function for the field itself is affected by the presence of zero-mode or infrared effects. Equivalently, the logarithmic behaviour of the two-point function forces one to introduce an infrared scale or to modify the class of observables under consideration, for instance by working with derivative fields or by imposing suitable restrictions on test functions. Hence, the usual perturbative algebraic construction can still be treated locally, but the choice of the reference Hadamard two-point function requires additional care. In what follows, we shall avoid this infrared subtlety by excluding this scenario, or by assuming that a suitable Hadamard two-point function has been fixed.
\end{remark}

One of the most important aspects of Equation \eqref{Eq: local Hadamard two-point function} is the realization that, locally, the singular component of any Hadamard state as per Definition \ref{Def: Hadamard 2-pt} is fully determined by the underlying geometry and dynamics. For this reason it is customary to call \emph{Hadamard parametrix} the singular component in Equation \eqref{Eq: local Hadamard two-point function}, \textit{i.e.}, 
\begin{equation}
\label{Eq: local Hadamard parametrix}
    H_\zeta(x,y)=\lim\limits_{\epsilon\to 0^+}\frac{U(x,y)}{4 \pi \sigma^{\frac{d-2}{2}}_\epsilon(x,y)}+ \delta_d V(x,y)\ln \frac{\sigma_\epsilon(x,y)}{\zeta^2}. 
\end{equation}
In comparison to Definition \ref{Def: Parametrix}, this nomenclature might appear ambiguous since $H_\zeta$ does not identify a bi-distribution on the whole manifold $\mcM$, but rather only on any but fixed convex geodesic open neighbourhood $\mathcal{O}_x$. In addition $H_\zeta$ is a bi-solution of the equation of motion rather than an inverse up to a smooth contribution. Yet, since this nomenclature is ubiquitous in the literature, we shall employ it.

\begin{remark}
\label{Rmk: critical dependence of H on zeta}
The Hadamard parametrix in Equation \eqref{Eq: local Hadamard parametrix} depends critically on $\zeta$. This plays a distinguished r\^{o}le in individuating the freedom in the local and covariant construction of Wick polynomials, but, with a slight abuse of notation, we shall leave this dependence implicit to avoid a heavy notation. As a matter of fact, such freedom will not be crucial in the derivation of our results and therefore, highlighting it when unnecessary, might jeopardize a smooth reading of this work. 
\end{remark}

Following this analysis we can combine point {\em 2.} in Definition \ref{Def: Hadamard 2-pt} with Equation \eqref{Eq: local Hadamard two-point function} to infer a local expression for the integral kernel of $G$, the retarded-minus-advanced fundamental solution of the Klein-Gordon operator, which reads
\begin{equation}
	\label{Eq: local propagator form}
	G(x,y) \doteq \begin{cases}
		\mathrm{sgn}(\Delta t)\frac{V(x,y)}{2}\Theta(\sigma(x,y)), & d=2, \\[1.2em]
		\mathrm{sgn}(\Delta t)\left(\frac{(-1)^{\,\frac{d-2}{2}}}{2(2\pi)^{\frac{d-2}{2}}}\,U(x,y)\delta^{\frac{d-4}{2}}(\sigma)+\pi V(x,y) \Theta(\sigma(x,y))\right), & d=2k,\;k>1, \\[1.2em]
		\mathrm{sgn}(\Delta t)\,\frac{(-1)^{\frac{d-1}{2}}}{2\pi^\frac{d}{2}}\frac{U(x,y)}{(2\sigma)^{\frac{d-2}{2}}(x,y)}\Theta(\sigma(x,y)),
        & d=2k+1.
	\end{cases}	 
\end{equation}

\paragraph{Feynman propagator and parametrix.} Having established the concept of Hadamard two-point function as per Definition \ref{Def: Hadamard 2-pt}, we can now establish a different albeit equivalent characterization of the \emph{Feynman propagator} for the Klein-Gordon operator on a globally hyperbolic spacetime $(\mcM,g)$ without boundary, namely \cite{Rejzner_2016}
\begin{equation}
\label{Eq: Feynman propagator}
G^F \doteq  G^+-i\omega_2
\end{equation}
where $\omega_2$ is as per Definition \ref{Def: Hadamard 2-pt} while $G^+$ is the retarded propagator as per Proposition \ref{Prop: Advanced and Retarded fundamental Solutions}. 
Observe that Equation \eqref{Eq: Feynman propagator} differs from part of the literature by a multiplicative constant $i$. We stress that, in what follows, the notations $\Delta_F$ and $G^F$ will be used interchangeably. 

Note that, on the one hand, we call $G_F$ a propagator to keep the convention used in the literature although $(P \otimes \mathbb{I}) G_F= (\mathbb{I} \otimes P) G_F = i\delta_2$, while, on the other hand, $G_F$ is non unique since it depends on the choice of $\omega_2$. Using the propagation of singularities theorem \cite{Radzikowski_1996, Radzikowski_1996_1}, one can show that
\begin{equation}\label{Eq: WF of HF}
\mathrm{WF}(G_F)=\{(x,k_x,y,-k_y)\in\mathring{T}^*(\mathcal{M}\times\mathcal{M}) \;|\;(x,k_x)\sim_F (y,k_y)\}\cup\mathrm{WF}(\delta_2),
\end{equation}
see Example \ref{Ex: WF set of propagators for KG}. To avoid this arbitrariness related to the choice of a Hadamard two-point function $\omega_2$, one can work with the \emph{Feynman parametrix} $H_F\in\mathcal{D}^\prime(\mathcal{M}^2, \mathbb{C})$, such that $G_F-H_F\in C^\infty(\mathcal{M}^2)$. Its existence is guaranteed by Duistermaat-H\"ormander theory of distinguished parametrices \cite{Duistermaat_1972}. Similarly to Equation \eqref{Eq: local Hadamard parametrix}, we can characterize explicitly the integral kernel of $H_F$, namely, on every but fixed geodesically convex open neighbourhood $\mathcal{O} \subset \mathcal{M}$,
\begin{equation}
    \label{Eq: local form of the Feynman parametrix}
    H^F_\zeta(x,y) = \lim_{\epsilon \rightarrow 0^+} \frac{U(x,y)}{ \sigma_{\epsilon, F}^{\frac{d-2}{2}}(x,y)} + \delta_d V(x,y) \ln \frac{\sigma_{\epsilon, F}(x,y)}{\zeta^2},
\end{equation}
where $\sigma_{\epsilon, F}(x,y) \doteq \sigma(x,y) + i \epsilon$. Here $\zeta \in \mathbb{R}_+$, $\sigma(x,y)$ is the Synge's world function on $(\mcM,g)$ as in Definition \ref{Def: Synge's world function on manifolds without boundary} while the smooth functions $U$ and $V$ abide by the Hadamard recursion relations as per Equations \eqref{Eq: Hadamard recursion relations on M even} and \eqref{Eq: Hadamard recursion relations on M odd}. 

\begin{remark}\label{Rem: Powers of HF}
In the context of perturbative algebraic quantum field theory, we shall consider also powers of the Feynman parametrix $H_F$. Yet, a close inspection of Equation \eqref{Eq: WF of HF} shows that H\"ormander criterion for the multiplication of two distributions in not abided by, see Theorem \ref{Thm: Hormander criterion}. Hence, regardless of the spacetime dimension, we can only conclude that, for all $k\geq 2$, $H_F^k\in\mathcal{D}^\prime(\mathcal{M}^2\setminus X, \mathbb{C})$, where $X$ is the collection of points $(x,y)\in\mathcal{M}\times\mathcal{M}$ connected by a lightlike geodesic. This prompts the question whether $H_F^k$ admits an extension to the whole manifold $\mathcal{M}\times\mathcal{M}$. Using Theorem \ref{Thm: Degree of divergence}, it turns out that an answer can be found estimating the scaling degree of $H_F$, see Example \ref{Ex: scaling degree of propagators}. To this end, it is convenient and sufficient to consider Equation \eqref{Eq: local form of the Feynman parametrix} according to which the leading singularity is ruled by $\sigma^{\frac{2-d}{2}}$, a power of the geodesic distance, provided that $\dim\mathcal{M} \doteq d>2$. If $d=2$ it turns out that the only singularity occurring in $H_F$ is logarithmic in $\sigma$. Hence, in this case, all powers of $H_F$ are automatically well-defined on the whole $\mathcal{M}\times\mathcal{M}$. Focusing instead on $d>2$, a direct computation yields that, for $k\geq 1$, the scaling degree along the diagonal of $\mcM \times \mcM$ is $$\mathrm{sd}_{\mathrm{Diag}(\mcM)}(H^k_F)=\mathrm{sd}_{\mathrm{Diag}(\mcM)}(\sigma^{\frac{k(2-d)}{2}})=(d-2)k.$$ Using the language of Theorem \ref{Thm: Degree of divergence}, this entails that the degree of divergence $\rho_{k,F}$ of $H^k_F$ is always finite and therefore one or more extensions to the whole manifold $\mathcal{M}\times\mathcal{M}$ exist. In the physically relevant scenario where $d=4$, one has that $\rho_{k,F}=2k-4$ which is always greater or equal to zero if $k\geq 2$. Hence there is a freedom in extending the powers of the Feynman propagator to $\mathcal{M}\times\mathcal{M}$, namely, as well known, a renormalization procedure is necessary.
\end{remark}

\subsection{Deformation Quantization}
\label{Sec: Deformation Quantization}
In the following, we outline an alternative quantization scheme, better suited to the treatment of interacting theories within the perturbative framework. This procedure, known as \emph{deformation quantization}, lies at the core of pAQFT, as it encodes both the underlying dynamics and the building blocks of the quantum theory. This scheme consists of a modification of the commutative product of the classical algebra $\mathcal{A}_{cl}(\mathcal{M})$ as in Definition \ref{Def: classical algebra} by means of a deformation parameter $\hbar$ and of a bi-distribution $K \in \mathcal{D}^\prime(\mathcal{M} \times \mathcal{M}, \mathbb{C}) \doteq \mathcal{D}'(\mcM^2, \mathbb{C})$, while the underlying space of microcausal functionals is left untouched. As a result we obtain a new algebra $\mathcal{A}_K(\mathcal{M}) \doteq (\mathcal{F}_{\mu c} (\mathcal{M}), \star_{K}, \ast)$, where for all $F_1,F_2 \in \mathcal{F}_{\mu c}(\mathcal{M})$, the non-commutative deformed product $\star_K$ is defined as follows  
\begin{flalign}
\label{Eq: star product}
    F_1 &\star_{K} F_2 = \iota^* \circ e^{D_{\hbar K}} [F_1 \otimes F_2], \\ \notag 
    D_{\hbar K} &\doteq \langle \hbar K, \frac{\delta}{\delta \phi} \otimes \frac{\delta}{\delta \phi} \rangle \doteq \int_{\mathcal{M}^2} d\mu_x \, d\mu_y \, \hbar K(x,y) \frac{\delta}{\delta \phi(x)} \otimes \frac{\delta}{\delta \phi(y)},
\end{flalign}
where $K(x,y)$ denotes the integral kernel of the bi-distribution $K$. Let us stress that the exponential map of the differential operator $D_{\hbar K}$ has to be intended as a formal power series in the parameter $\hbar$. In addition, working with microcausal functionals, each term on the exponential series might involve a priori ill-defined operations among distribution. In order to avoid this functional analytical hurdle, a specific and physically motivated choice for the bi-distribution $K$ has to be made. Furthermore, to keep the presentation technically manageable, we shall restrict our attention to polynomial functionals, \textit{i.e.} elements of $\mathcal{P}_{\mu c}(\mcM)$. 

With these ingredients at hand, we recall that the Poisson structure of the classical algebra is encoded by the Peierls bracket, which is defined in terms of the causal propagator $G$ associated with the underlying field equation, see \textit{e.g.}, \cite[Chap.~4]{Rejzner_2016} and Definition \ref{Def: Peierls brackets}. Accordingly, the deformation is governed by the same causal propagator. However, in order to obtain a well-defined product on the algebra of microcausal functionals, one usually implements the deformation by means of a Hadamard two-point function, whose antisymmetric part is fixed by $G$, see \cite[Chap.~5]{Rejzner_2016}. We stress that this choice is not canonical: different choices of Hadamard two-point functions give rise to equivalent star products, since their difference is smooth as highlighted in Remark \ref{Rmk: choice of two-point function}.

\begin{definition}
\label{Def: quantum microcausal algebra}
Let $(\mathcal{M}, g)$ be a globally hyperbolic spacetime and let $\mathrm{Pol}_{cl}(\mathcal{M})$ be the classical microcausal algebra of polynomial functionals associated to a real scalar field theory as per Definition \ref{Def: classical algebra}. Let $\omega_2 \in \mathcal{D}^\prime(\mathcal{M}^2, \mathbb{C})$ be a Hadamard bi-distribution as per Definition \ref{Def: Hadamard 2-pt}. We call \textbf{quantum algebra of microcausal functionals} $\mathrm{Pol}_{\omega_2} (\mathcal{M}) = (\mathcal{P}_{\mu c}(\mathcal{M}), \star_{\omega_2}, \ast)$, whose associative product is obtained via Equation \eqref{Eq: star product}, setting $K = \omega_2$. 
\end{definition}

\noindent On account of the singular structure of the two-point function in Equation \eqref{Eq: WF omega2} and of Definition \ref{Def: microcausal, regular and local functional}, each term of the exponential series in Equation \eqref{Eq: star product} with $K$ replaced by $\omega_2$ is well-defined from a microlocal viewpoint, see Appendix \ref{App: microlocal analysis}. Furthermore, since we confine our attention to polynomial functionals, the action of the exponential series yields only a finite number of non-vanishing contributions and hence convergence is not an issue.

\begin{remark}\label{Rem: Expectation value}
Since in the algebra $\mathrm{Pol}_{\omega_2} (\mathcal{M})$ the information concerning the choice of an underlying quantum state has already been encoded in the product $\star_{\omega_2}$, the expectation value of a functional $A\in\mathrm{Pol}_{\omega_2} (\mathcal{M})$ is codified by the evaluation at the vanishing configuration, namely
\begin{equation*}
    \langle A \rangle = A \vert_{\varphi = 0}.
\end{equation*}
\end{remark}

We briefly illustrate Equation \eqref{Eq: star product} through an explicit example, namely the star product of quadratic field functionals, \textit{cf.} Section \ref{Sec: kinematics of a real scalar field}. This computation will be relevant for the construction of the quantum stress-energy tensor in Chapter \ref{Chapter 4}.

\begin{example}\label{Exam: Wick polynomials}
Let $(\mathcal{M}, g)$ be a globally hyperbolic spacetime and let $\mathrm{Pol}_{\omega_2}(\mathcal{M})$ be the quantum algebra of microcausal, polynomial functionals associated to a real scalar field thereon as per Definition \ref{Def: quantum microcausal algebra}. Consider the local functionals,  \begin{equation}
        \Phi^2_f(\varphi) \doteq \int_{\mathcal{M}} d\mu_x \, \varphi^2(x) f(x), \, \,  \Phi^2_{f'}(\varphi) \doteq \int_{\mathcal{M}} d\mu_y \, \varphi^2(y) f'(y), 
    \end{equation}
where $\varphi \in \mathcal{E}(\mathcal{M})$ and $f, f' \in \mathcal{D}(\mathcal{M})$. A direct computation using Equation \eqref{Eq: star product} yields 
    \begin{flalign*}
        \Phi^2_f(\varphi) \star_{\Delta_+} \Phi^2_{f'}(\varphi) & = \int_{\mathcal{M}^2} d\mu_x d\mu_y \, \varphi^2(x) \varphi^2(y) f(x) f'(y) \\ &+ 4\hbar \int_{\mathcal{M}^2} d\mu_x d\mu_y \, \varphi(x) \varphi(y) \Delta_+(x,y) f(x) f'(y) \\ &+ 2\hbar^2 \int_{\mathcal{M}^2} d\mu_x d\mu_y \, \Delta_+^2(x,y) f(x) f'(y), 
    \end{flalign*}
where we use the equivalent notation $\omega_2 \equiv \Delta_+$, see Convention \ref{Not: two-point function}, in order to make explicit contact with the computations carried out in Chapter \ref{Chapter 4}. Observe that $\Delta_+^2$ is a well-defined element of $\mathcal{D}^\prime(\mathcal{M}^2, \mathbb{C})$ on account of Equation \eqref{Eq: WF omega2} and of H\"ormander criterion for the product of two distributions, see Theorem \ref{Thm: Hormander criterion}. 
\end{example}

From the viewpoint of microlocal analysis, in order to make sense of Definition \ref{Def: quantum microcausal algebra} we are allowed to consider in place of $\omega_2$ any bi-distribution $H\in\mathcal{D}^\prime(\mathcal{M}^2, \mathbb{C})$ such that $\omega_2-H\in C^\infty(\mathcal{M}\times\mathcal{M})$. One might protest that we are using the same symbol as in Equation \eqref{Eq: local Hadamard parametrix} and this is, indeed, a slight abuse of notation motivated by the following remark.

\begin{remark}
\label{Rmk: choice of two-point function}
As one can infer from Definition \ref{Def: local Hadamard 2-pt} as well as from Theorem \ref{Thm: Radzikowski}, if one seeks a local and covariant structure, when restricting the attention to geodesically convex open neighbourhoods $\mathcal{O}$ of $\mcM$, it is more appropriate to work with the Hadamard parametrix $H\in\mathcal{D}^\prime(\mathcal{O}\times\mathcal{O}, \mathbb{C})$. This allows for example the identification of a local and covariant notion of Wick ordering, see \cite{HollandsWald2001}. Yet, as pointed out in Definition \ref{Def: local Hadamard 2-pt}, the restriction to $\mathcal{O}\times\mathcal{O}$ of $\omega_2$ and therefore also of any $H\in\mathcal{D}^\prime(\mathcal{M}^2, \mathbb{C})$ such that $\omega_2-H\in C^\infty(\mathcal{M}\times\mathcal{M})$, coincides with Equation \eqref{Eq: local Hadamard parametrix} up to a smooth remainder. 
\end{remark}

\begin{definition}\label{Def: Local and Covariant algebra}
Given a globally hyperbolic spacetime $(\mathcal{M}, g)$, we call \textbf{local and covariant algebra of microcausal polynomial functionals} and we denote it by $\mathrm{Pol}(\mathcal{M})$, the algebraic closure of the local algebra $\mathrm{Pol}_{loc}(\mathcal{M})$ under the product $\star_H$. This is the deformed product as per Equation \eqref{Eq: star product} with respect to the $H\in\mathcal{D}^\prime(\mathcal{M}^2, \mathbb{C})$ such that $\omega_2-H\in C^\infty(\mathcal{M}\times\mathcal{M})$.
\end{definition}

Having defined the local and covariant algebra of polynomial functionals, we now introduce the notion of \emph{(abstract) Wick ordering} of observables through a functional-analytic formulation, better suited to the functional framework adopted throughout this work, \textit{cf.}, Appendix~\ref{App: Wick Polynomials} for an overview of the construction of Wick-ordered observables from an operatorial perspective, instead. 

\begin{definition}
\label{Def: Wick ordering}
Let $\mathrm{Pol}(\mathcal{M})$ be the local and covariant algebra of polynomial functionals as per Definition \ref{Def: Local and Covariant algebra} and let 
\begin{equation}
    \alpha_H: \mathrm{Pol}(\mathcal{M}) \to \mathrm{Pol}(\mathcal{M}), \quad A \mapsto \alpha_H(A) \doteq e^{ \frac{1}{2}\langle H, \frac{\delta^2}{\delta \phi(x)\delta \phi(y)}\rangle}  A, 
\end{equation}
where $H$ is chosen as in Definition \ref{Def: Local and Covariant algebra}. 
We call \textbf{(abstract) Wick-ordering} of $A\in\mathrm{Pol}(\mathcal{M})$
\begin{equation}\label{Eq: Wick ordering}
    :A:_H \doteq \alpha^{-1}_H(A)=\alpha_{-H}(A).
    \end{equation}
\end{definition}

\noindent Observe that $\mathrm{Pol}(\mathcal{M})$ is $*$-isomorphic to $\mathrm{Pol}_{\omega_2}(\mathcal{M})$ via the map $$\alpha_W:\mathrm{Pol}_{\mu c} (\mathcal{M})\to\mathrm{Pol}_{\mu c} (\mathcal{M})$$ with $W\doteq \omega_2 -H\in C^\infty(\mathcal{M}\times\mathcal{M})$, see \cite{Rejzner_2016}. In other words, for all $F_1,F_2\in\mathrm{Pol} (\mathcal{M})$
$$F_1\star_H F_2=\alpha_W\left(\alpha^{-1}_W(F_1)\star_{\omega_2}\alpha^{-1}_W(F_2)\right),$$
where $\alpha_W$ is defined as in Equation \eqref{Eq: Wick ordering} with $-H$ replaced by $W$.
We have all the ingredients to give a definition of Wick-ordering, focusing for simplicity on the subalgebra of polynomial functionals.

\noindent We stress once more that, upon restricting to an arbitrary but fixed geodesically convex open subset of $\mathcal{M}$, one recovers the results of \cite{HollandsWald2001}. This new algebraic structure allows the elements of $\mathrm{Pol}(\mathcal{M})$ to be interpreted as Wick powers and their composition as a Wick-ordered product, as discussed in detail in \cite{Rejzner_2016}, see also Appendix \ref{App: Wick Polynomials}. However, establishing this interpretation requires one further step.

\begin{definition}\label{Def: Concrete Wick ordering}
     Let $\mathrm{Pol}(\mathcal{M})$ be the local and covariant algebra of microcausal microcausal functionals as per Definition \ref{Def: Local and Covariant algebra}. Given a Hadamard state $\omega_2 \in\mathcal{D}^\prime(\mathcal{M}^2, \mathbb{C})$, as per Definition \ref{Def: Hadamard 2-pt}, we call \textbf{operator ordering map} of $\mathrm{Pol}(\mathcal{M})$ in $\mathrm{Pol}_{\omega_2}(\mathcal{M})$ the application 
    $$\alpha_{\omega_2}:\mathrm{Pol}(\mathcal{M})\to\mathrm{Pol}_{\omega_2}(\mathcal{M})$$
    where $\alpha_{\omega_2}$ is defined as per Equation \eqref{Eq: Wick ordering} with $-H$ replaced by $\hbar\omega_2$. This is a $*$-isomorphism, namely, for all $F_1,F_2\in\mathrm{Pol}_{\omega_2}(\mathcal{M})$,
    \begin{equation}\label{Eq: Wick products}
    F_1\star_{\omega_2}F_2=\alpha_{\omega_2}(\alpha^{-1}_{\omega_2}(F_1) \, \alpha^{-1}_{\omega_2}(F_2)).
    \end{equation}
\end{definition}

\noindent As a consequence of this last definition, we can work with abstract Wick polynomials $:A:_H$ as per Equation \eqref{Eq: Wick ordering} using the map $\alpha_{\omega_2}$ whenever we wish to recover the standard notion of regularization used in quantum field theory.

\begin{example}\label{Exam: Wick ordering}
In order to clarify this last statement, we discuss an explicit example, namely, given $f\in\mathcal{D}(\mathcal{M})$, we consider the functional $\Phi^2_f$ as per Example \ref{Exam: Wick polynomials} and its abstract Wick ordered counterpart $:\Phi^2_f:_H=\alpha_{-H}(\Phi^2_f)$, see Definition \ref{Def: Wick ordering}. Applying in turn Definition \ref{Def: Concrete Wick ordering} and denoting $\omega_2 \equiv \Delta_+$, we have that, for all $\varphi\in\mathcal{E}(\mathcal{M})$, the concrete realization of $:\Phi^2_f:_H$ into the algebra $\mathrm{Pol}_{\Delta_+}(\mcM)$ is
$$\alpha_{\Delta_+}(:\Phi^2_f:_H)(\varphi)=\alpha_{\Delta_+-H}(\Phi^2_f)(\varphi)=\Phi^2_f(\varphi)+\int\limits_{\mathcal{M}}d\mu_x \,  W(x,x)f(x),$$
where $W\in C^\infty(\mathcal{M}\times\mathcal{M})$ is the smooth function whose expression in any geodesically convex open neighbourhood of $\mcM$ abides by Equation \eqref{Eq: local Hadamard two-point function}. Evaluating this expression at the vanishing configuration $\varphi=0$ as per Remark \ref{Rem: Expectation value} yields the standard expression for the expectation value of the Wick-ordered squared scalar field on a Hadamard state. Furthermore, using Equation \eqref{Eq: Wick products}, we can also recover the standard structure of the product of two Wick powers, namely
\begin{equation*}
\Phi^2_f(\varphi) \star_{\Delta_+} \Phi^2_{f'}(\varphi) = \Phi^2_f(\varphi) \Phi^2_{f'}(\varphi)+4\hbar\Delta_+(f,f^\prime)\Phi_f(\varphi) \Phi_{f'}(\varphi)+2\hbar^2\Delta_+^2(f,f^\prime),
\end{equation*}
where $\Phi_f^2$ denotes the normal-ordered operator in $\mathrm{Pol}_{\Delta_+}(\mcM)$. 
In the standard formulation of quantum field theory, the product between Wick polynomials is presented as the implementation of contractions between fields. This pictorial interpretation is particularly useful when dealing with long computations and, hence, we remark for future convenience that the same convention can be adopted in the algebraic formulation:
\begin{equation*}
 \Phi^2_f(\phi) \star_{\Delta_+} \Phi^2_{f'}(\phi) = \Phi^2_f(\phi) \Phi^2_{f'}(\phi) + 4 \hbar \wick{
        \c1 \Phi^2_f(\phi)
        \c1 \Phi^2_{f'}(\phi) } +
 + 2 \hbar^2 \wick{
        \c1 \Phi_f(\phi) \c2 \Phi_{f}(\phi)
        \c1 \Phi_{f'}(\phi) \c2 \Phi_{f'}(\phi)},
\end{equation*}
where each contraction is performed by means of $\Delta_+$. 
\end{example}

\section{Introduction to perturbative Algebraic Quantum \\ Field Theory}
\label{Sec: Introduction to pAQFT}
Perturbative Algebraic Quantum Field Theory (pAQFT) provides a mathematically robust framework for the construction of interacting quantum field theories on curved spacetimes. Its central idea is to formulate the theory directly at the level of local observables, treating interactions perturbatively by means of local functionals, time-ordered products, and the associated renormalized S-matrix. This approach, originally developed in the algebraic setting through microlocal methods and Epstein-Glaser renormalization \cite{EpsteinGlaser1973}, has become a standard tool for the analysis of perturbative interactions on globally hyperbolic spacetimes.

In this section we recall the basic ingredients of pAQFT that will be needed in the sequel. Although the framework has a much wider range of applicability \cite{brunetti,klaus,Rejzner_2016}, for definiteness we shall have in mind a self-interacting massive scalar field $\varphi \in \mathcal{E}(\mcM)$ on a globally hyperbolic spacetime $(\mcM, g)$, $\partial \mcM = \emptyset$, with $\dim\mathcal{M}= d \ge 2$ and whose dynamics is ruled by 
\begin{equation}
\label{Eq: non-linear dynamics}
P\varphi= \lambda V^{(1)}(\varphi), 
\end{equation}
where the \emph{interacting potential} $V \in \mathcal{P}_{loc}(\mcM)$ is a local functional which depends polynomially on the fields, but not on their derivatives, while $P$ is the Klein-Gordon operator on $(\mcM, g)$ as per Equation \eqref{Eq: Cauchy initial value problem}. Here $\lambda\in\mathbb{R}_+$ denotes a coupling constant, which will play the r\^ole of expansion parameter in the perturbative formulation. In particular, in Chapter \ref{Chapter 4}, we shall confine our attention to four-dimensional backgrounds and consider a specific form for the interaction term, that is, 
\begin{equation}
    \label{Eq: explicit form of the interaction}
    \lambda V^{(1)}(\varphi) \doteq \frac{\lambda}{(n-1)!}\varphi^{n-1}, \qquad n = 3, 4.
\end{equation}  
Although the results presented below hold in greater generality, for the sake of this work, we specialize from the outset to the case in which the first-order Fréchet derivative of potential is of the form in Equation \eqref{Eq: explicit form of the interaction}. For the purposes of this section, the dimension of the underlying spacetime may be kept arbitrary, provided that it is greater than $2$.

\subsection{Interacting Theories in pAQFT}\label{Sec: Interacting Theories in pAQFT}
In the previous sections we have detailed the building blocks necessary to analyse non-interacting scalar field theories. If we wish to account also for non-linear interactions, additional structures are necessary. To this avail, we denote by $S$ the total action of the underlying field theory as per Definition \ref{Def: action} and, in order to isolate the interaction potential $V$, we decompose it as 
\begin{equation}\label{Eq: Action Splitting}
        S(\varphi) = S_0(\varphi) + \lambda V(\varphi),
    \end{equation}
where $S_0$ is the action of the underlying free system. In the case under scrutiny and working already at the level of the associated local functionals we shall consider
\begin{flalign}\label{Eq: Action Terms}
\notag 
S_0 (\varphi) &=-\int\limits_{\mathcal{M}}d\mu_x\, f(x)\left(\frac{1}{2}g^{\mu\nu}(x)\partial_\mu\varphi(x)\partial_\nu\varphi(x) +\frac{1}{2}(m^2+\xi R(x))\varphi^2(x)\right), \\ V_h(\phi) &= - \frac{1}{n!}\int\limits_{\mathcal{M}}d\mu_x\, \varphi^n(x) h(x), \qquad n=3,4,
\end{flalign}
where $f, h \in C^\infty_0(\mcM, \mathbb{R})$ are suitable real-valued, cut-off functions. 

\begin{remark}
\label{Rmk: On the splitting of the full action}
    In Equation \eqref{Eq: Action Splitting} the splitting between a free and interacting contribution has a degree of arbitrariness, since nothing prevents us from incorporating the terms in the action, quadratic in the field, partly or completely in the potential $V_h(\varphi)$. Such freedom does not alter globally the results of our analysis, but this statement relies on a rather technical and important property known as \emph{principle of perturbative agreement}, see Remark \ref{Rmk: principle of perturbative agreement}. We refer in particular to \cite{DragoHackPinamonti2017} for a discussion of this topic.
\end{remark}

In order to encode the information of the non-linear potential in Equation \eqref{Eq: Action Splitting}, the perturbative approach to quantum field theory relies on two key ingredients: the $S$-matrix and the Bogoliubov map. Henceforth, we shall thus give a succinct overview of the approach developed in \cite{brunetti,klaus,Rejzner_2016}, albeit tailored to the case of a self-interacting, real scalar field.

The starting point is the {\em time ordered product} which is here defined in terms of a time ordering map $T$ acting on the space of multi-local, polynomials functionals, which are tensor products of elements lying in $\mathcal{P}_{loc}(\mathcal{M})$ as in Definition \ref{Def: microcausal, regular and local functional}. More precisely $T$ is constructed out of a family of multi-linear maps
\[ T_n : \mathcal{P}_{loc}^{\otimes n}(\mathcal{M}) \rightarrow
   \mathcal{P}_{\mu c}(\mathcal{M}), \qquad n \ge 0, \]
which satisfy the constraints $T_0 = 1$ and $T_1 = \mathrm{id}$. The link between $T$ and $T_n$ is codified by the identity
\begin{equation}
	T \left(
	\prod_{j = 1}^n F_j \right) =T_n \left( \bigotimes_{j = 1}^n F_j
	\right).
\end{equation} 
In addition, one requires the maps $T_n$ to be such that $T$ is symmetric and to satisfy a causal factorization property, see also Axioms T6 and T8 in Appendix \ref{Par: Axiomatic construction of time-ordered products}. This can be stated as follows: consider two arbitrary families of local, polynomial functionals $\{F_i \}_{i=1,\ldots, n}, \{G_j \}_{j=1,\ldots, m} \subset\mathcal{P}_{loc}(\mathcal{M})$ such that $F_i \gtrsim G_j$ for any $i, j$. The symbol $\gtrsim$ entails that $\mathrm{supp} (F_i) \cap J^- (\mathrm{supp} (G_j)) = \emptyset$, where the support of a functional is defined as per Equation \eqref{Eq: spacetime support}. It descends that
\begin{equation}
\label{Eq:factoriz-time-ordering}
  T \left( \bigotimes_i F_i  \bigotimes_j G_j \right) = T
  \left( \bigotimes_i F_i \right) \star_K T\left( \bigotimes_j G_j
  \right), 
\end{equation}
where $\star_K$ is defined in Equation \eqref{Eq: star product} for a suitable distributional kernel $K$. In the following we shall make a concrete choice for $K$. Yet, observe that, for local functionals, the hypotheses at the heart of Equation \eqref{Eq:factoriz-time-ordering} might not be satisfied because of singularities on the thin diagonal. The time-ordered product $T$ must therefore be constructed by renormalized extension, while retaining causal factorization as a defining property. In the algebraic approach to quantum field theory, this is encoded in the Epstein-Glaser inductive procedure \cite{EpsteinGlaser1973, HollandsWald2001}. Since we will not need to delve into the details of this aspect of pAQFT, we shall not discuss it further, advising the reader to consult Appendix \ref{Par: Axiomatic construction of time-ordered products} for an overview of the axiomatic approach.

On the contrary, we focus on the following key fact: if we work with the algebra $\mathrm{Pol}_{\omega_2}(\mathcal{M})$ as per Definition \ref{Def: quantum microcausal algebra}, an explicit realization of the time-ordering map is completely characterized by the identity
\begin{equation}
\label{Eq: time-ordered product}
	T^{\hbar H_F}  (F_1 \otimes \ldots \otimes F_n)\doteq
	  F_1 \star_{F} \ldots \star_{F} F_n =
	\mathsf{M} \circ e^{\sum_{\ell < j}^n D^{\ell j}_{\hbar H_F}}  (F_1
	\otimes \ldots \otimes F_n), 
\end{equation}
where $\mathsf{M}$ denotes the pullback on $\mathcal{P}_{\mu c}(\mathcal{M})\otimes
	\mathcal{P}_{\mu c}(\mathcal{M})$ via the diagonal map
	\begin{align*}
		\iota :\, &\mathcal{E} (\mathcal{M})\rightarrow \mathcal{E} (\mathcal{M}) \times \mathcal{E} (\mathcal{M})\\
		&\varphi \longrightarrow\iota (\varphi)=(\varphi, \varphi).
	\end{align*}
while $F_i\in\mathcal{P}_{\mu c}(\mathcal{M})$, for all $i=1,\dots,n$. Here $H_F\in\mathcal{D}'(\mathcal{M}^2, \mathbb{C})$ denotes the Feynman parametrix as in Equation \eqref{Eq: local form of the Feynman parametrix}, while 
$$ D^{\ell j}_{\hbar H_F}\doteq \langle \hbar H_F, \frac{\delta}{\delta \varphi_{\ell}}\otimes\frac{\delta}
   {\delta \varphi_j}\rangle,$$
which is manifestly symmetric under exchange of the indices $j$ and $\ell$.

\subsubsection{The S-matrix and the Bogoliubov map}\label{Sec: Bogoliubov map}
\noindent Starting from Equation \eqref{Eq: time-ordered product}, we can define the key structures at the heart of our analysis. Although the whole procedure can be applied to a large class of interacting field theories, we shall always focus on theories governed by Equation \eqref{Eq: Action Splitting} and on functionals of polynomial type, so as to avoid the additional analytic subtleties arising from non-polynomial interactions.

We begin by introducing a convenient short-hand notation. We denote by $\mathcal{P}_{\mu c}[[\lambda]](\mathcal{M})$ (\textit{resp}. $\mathcal{P}_{reg}[[\lambda]](\mathcal{M})$) the collection of all microcausal (\textit{resp.} regular) polynomial functionals defined as a formal power series in the parameter $\lambda$, \textit{i.e.}, $F\in \mathcal{P}_{\mu c}[[\lambda]](\mathcal{M})$ (\textit{resp}. $F\in \mathcal{P}_{reg}[[\lambda]](\mathcal{M})$)  if $F=\sum\limits_{n=0}^\infty\lambda^n F_n$ with $F_n \in\mathcal{P}_{\mu c}(\mathcal{M})$ (\textit{resp}. $F_n \in\mathcal{P}_{reg}(\mathcal{M})$). Similarly, let $\mathcal{P}_{\mu c}(\hbar)[[\lambda]](\mcM)$ (\textit{resp}. $\mathcal{P}_{reg}(\hbar)[[\lambda]](\mcM)$) be the space of microcausal (\textit{resp}. regular) polynomial functionals which can be expressed as formal power series in $\lambda$ with coefficients in Laurent series in $\hbar$. 

\begin{definition}
\label{Def: formal S-matrix}
    Adopting the above notation, we can define the \textbf{formal S-matrix} as the  map
    \begin{equation}
    \label{Eq: formal S matrix}
    \mathcal{S}: \mathcal{P}_{reg}[[\lambda]](\mcM) \to \mathcal{P}_{reg}(\hbar)[[\lambda]](\mcM), \qquad 
          \mathcal{S}(F) \doteq e^{i \frac{F}{\hbar}}_T = T\left(e^{i\frac{(T^{-1}F)}{\hbar}} \right), 
    \end{equation}
    where $T$ is the time ordering map introduced in the previous section and $F$ is a regular polynomial functional of order at least $\lambda$. 
\end{definition}

The formal S-matrix cannot in general be defined by the naive
time-ordered exponential on arbitrary microcausal or local polynomial functionals. Notice that for regular functionals the time-ordered product is well defined by the standard contraction formula with the Feynman propagator. For local polynomial functionals, however, the functional derivatives are distributional and supported on thin diagonals, so that the naive time-ordered product involves ill-defined products of distributions. Therefore, as already mentioned in the previous section, one first constructs, by Epstein-Glaser extension, renormalized
time-ordered products
and only then defines the S-matrix as per Equation \eqref{Eq: formal S matrix}. Leaving such a renormalized extension understood, we give an equivalent characterization of the S-matrix on microcausal polynomial functionals which will come in handy in performing explicit computations. 

\begin{definition}
\label{Def: S matrix}
Let $(\mathcal{M}, g)$ be a globally hyperbolic spacetime without boundary and let $V \in \mathcal{P}_{loc}(\mathcal{M})$ be the interacting potential. If we denote by $\star_F$ the time-ordered product between local functionals, we call \textbf{S-matrix} the functional
    \begin{flalign}
        \mathcal{S}(\lambda V) &\doteq \sum_{n \ge 0} \frac{1}{n!} \left( \frac{i \lambda}{\hbar} \right)^n \underbrace{V \star_F ... \star_F V}_{n-\text{times}},\label{Eq: S-Matrix}
    \end{flalign}
where $\lambda \in \mathbb{R}_+$ is the coupling constant. 
\end{definition}

\begin{remark}
\label{Rmk: S matrix laurent series}
We stress that the S-matrix as per Equation \eqref{Eq: S-Matrix} is also a Laurent series with respect to the parameter $\hbar$, \textit{cf}., Definition \ref{Def: formal S-matrix}. Since, in the following, we are more interested in controlling a perturbative expansion with respect to the coupling constant $\lambda$, we suppress this dependency, leaving it implicit. 
\end{remark}

\begin{remark}
Notice, in addition, that the S-matrix is not unitary, namely, $\mathcal{S}(\lambda V^*)^* \star \mathcal{S}(\lambda V) \ne \boldsymbol{1}$, unless the interacting potential bears a linear dependence on the field. This issue is linked to the non-locality of non-linear interactions, see \cite{BahnsDoplicherFredenhagenPiacitelli2002, Efimov1967NonlocalScalarField}. 
\end{remark}

The S-matrix admits an inverse in the sense of formal power series. It is useful for later purposes to express it explicitly by means of the \emph{anti-Feynman parametrix}, \textit{i.e.}, 
\begin{equation}
\label{Eq: Anti-Feynman Parametrix}
    H_{AF} \doteq H - i G^- = H_F^*\in\mathcal{D}^\prime(\mathcal{M}^2, \mathbb{C}),
\end{equation}
where $G^-\in \mathcal{D}^\prime(\mathcal{M}^2, \mathbb{C})$ denotes the retarded fundamental kernel associated to the Klein-Gordon operator $P$ as in Equation \eqref{Eq: Cauchy initial value problem}, while $H \in \mathcal{D}'(\mathcal{M}^2, \mathbb{C})$ is any bi-distribution differing from the two-point correlation function of a Hadamard state by a smooth remainder. The identity $H_{AF}=H^*_F$ should be read as a statement that $H_{AF}$ is the formal adjoint of $H_F$. Thus, we can write the inverse of $\mathcal{S}(\lambda V)$ as
\begin{equation}
\label{Eq: inverse of S matrix}
    \mathcal{S}^{\star -1} (\lambda V) \doteq \sum_{n \ge 0} \frac{1}{n!} \left( - \frac{i \lambda}{\hbar} \right)^n \underbrace{V \star_{AF} ... \star_{AF} V}_{n-\text{times}}, 
\end{equation}
where $\star_{AF}$ denotes the product defined via Equation \eqref{Eq: star product} using $H_{AF}$ in place of $K$. In addition the superscript $\star$ indicates that $\mathcal{S}^{\star -1}$ is the inverse of the S-matrix in the sense of a formal power series with respect to the product induced by $\star_H$, namely, denoting by $\textbf{1}$ the identity functional
$$\mathcal{S}(\lambda V)\star_H\mathcal{S}^{\star -1} (\lambda V)=\mathcal{S}^{\star -1} (\lambda V)\star_H\mathcal{S}(\lambda V)=\textbf{1}.$$

\noindent The second key ingredient is the \emph{Bogoliubov map}, which allows to represent the interacting observables in terms of their free counterparts. We define it specifically in the scenario under investigation, see also \cite[Eqs. (48), (49)]{brunetti2012}.

\begin{definition} 
Let $(\mathcal{M}, g)$ be a $d$-dimensional globally hyperbolic spacetime without boundary, $d \ge 2$, and let $V \in \mathcal{P}_{loc}(\mathcal{M})$ be a potential describing an interaction of a real scalar field thereon, whose dynamics is ruled by the action in Equation \eqref{Eq: Action Splitting}. Let $\mathcal{S}$ be the S-matrix as per Definition \ref{Def: S matrix} and let its inverse be as per Equation \eqref{Eq: inverse of S matrix}. Given $F\in \mathcal{P}_{loc}(\mathcal{M})$, we call \textbf{Bogoliubov map},
\begin{equation}
\label{Eq: Bogoliubov map}
    R_{\lambda V}(F)\doteq -i \hbar \frac{d}{dt} (\mathcal{S}(\lambda V)^{\star -1} \star \mathcal{S}(\lambda V + t F)) \bigg \vert_{t=0} = \mathcal{S}^{\star -1}(\lambda V) \star_H [\mathcal{S}(\lambda V) \star_F F], 
\end{equation}
where $\star_{H}$ and $\star_F$ are defined as in Equation \eqref{Eq: star product} with the kernel $K$ replaced by $H$ and by $H_F$,  respectively.
\end{definition}

\noindent On account of Remark \ref{Rmk: S matrix laurent series}, given an observable $F \in \mathcal{F}_{loc}(\mathcal{M})$ of the free theory, its interacting counterpart $R_{\lambda V}(F)\in \mathcal{F}_{\mu \, c}[[\lambda]](\mathcal{M})$ is, \textit{a priori}, expressed as a formal power series in the coupling constant $\lambda$ with coefficients in Laurent series in $\hbar$. However, as proven in \cite[Cor.~5.6]{HawkinsRejzner2020}, the Laurent series in $\hbar$ defining the Bogoliubov map contains no negative powers of $\hbar$. This shows that the negative powers of $\hbar$ appearing in the formal S-matrix do not survive in the corresponding interacting fields. Consequently, the Bogoliubov map takes values in ordinary formal power series in $\hbar$, so that the expansion separates naturally into a classical contribution and higher-order quantum corrections. 

\begin{remark}
The leading term in the $\hbar$-expansion of the Bogoliubov map, equivalently of the quantum M{\o}ller map, is the corresponding classical M{\o}ller map. More precisely, for an interaction $\lambda V$, let $R_{\lambda V}$ denote the Bogoliubov map as per Equation \eqref{Eq: Bogoliubov map} and let $r_{\lambda V}$ denote the classical retarded M{\o}ller map. Then, for regular functionals,
$$
R_{\lambda V}(F)\big|_{\hbar=0}=r_{\lambda V}(F).
$$
The map $r_{\lambda V}$ is a Poisson isomorphism between the classical theories with actions $S_0+\lambda V$ and $S_0$. In particular,
$$
\lfloor r_{\lambda V}(F),r_{\lambda V}(\tilde{F})\rfloor_{S_0}
=
r_{\lambda V} \lfloor F, \tilde{F} \rfloor_{S_0+\lambda V},
$$
and therefore it intertwines the corresponding Peierls brackets, see \cite[Secs.~4.4.1, 4.6, 6.2.4]{Rejzner_2016} and \cite[Prop.~5.7]{HawkinsRejzner2020}.
\end{remark}

\subsubsection{Notable examples}\label{Sec: Examples}
In this section, we discuss an instructive example which shows how to explicitly compute the interacting fields via the Bogoliubov map in Equation \eqref{Eq: Bogoliubov map}. 
A reader who is already acquainted with the framework can safely skip this subsection. Under the same hypotheses of the preceding analysis, we consider, for any $f \in \mathcal{D}(\mathcal{M})$ and $\varphi\in\mathcal{E}(\mathcal{M})$, the observables
\begin{equation}
\label{Eq: Examples of Functionals}
    \Phi_f(\varphi) \doteq \int_{\mathcal{M}} d\mu_x \, \varphi(x) f(x), \, \, \, \,  \Phi^2_f(\varphi) \doteq \int_{\mathcal{M}} d\mu_x\, \varphi^2(x) f(x), 
\end{equation}
as well as an interaction potential 
\begin{equation*}
    V_h (\varphi) \doteq - \frac{1}{n!} \int_{\mathcal{M}}d\mu_x\, \varphi^n(x) h(x), \qquad n = 3,4, \, h \in \mathcal{D}(\mathcal{M}). 
\end{equation*}
To make contact with the analysis in Section \ref{Sec: Interacting Stress-Energy Tensor}, we are interested in computing the expectation value of the interacting counterparts of Equation \eqref{Eq: Examples of Functionals} at second order in the coupling parameter $\lambda$, namely, $R_{\lambda V}(\Phi_f) \vert_{\varphi = 0}$ and $R_{\lambda V}(\Phi^2_f) \vert_{\varphi = 0}$.  As pointed out in Remark \ref{Rem: Expectation value}, in this formalism, if we work with states rather then with parametrices the expectation value of any observable corresponds to the evaluation at the configuration $\varphi = 0$. For this reason and, in preparation to Section \ref{Sec: Interacting Stress-Energy Tensor}, we shall consider the evaluation at $\varphi=0$ even though all deformations are considered with reference to parametrices. We start from the S-matrix in Equation \eqref{Eq: S-Matrix}, expanding it as
\begin{flalign}
    \mathcal{S}(\lambda V) & = \mathbf{1} + \frac{i \lambda}{\hbar} V - \frac{1}{2} \frac{\lambda^2}{\hbar^2} V \star_F V + \mathcal{O}(\lambda^3), \\
     \mathcal{S}^{\star -1}(\lambda V) & = \mathbf{1} - \frac{i \lambda}{\hbar} V - \frac{1}{2} \frac{\lambda^2}{\hbar^2} V \star_{AF} V + \mathcal{O}(\lambda^3).
\end{flalign}
Focusing on the interacting field expanded up to order $\mathcal{O}(\lambda^3)$, we obtain 
\begin{flalign}
    R_{\lambda V}(\Phi_f) &=_{\mathcal{O}(\lambda^3)} \Phi_f + \frac{i \lambda}{\hbar} \left( V_h \star_F \Phi_f - V_h \star_H \Phi_f \right) \notag \\ & -\frac{\lambda^2}{2 \hbar^2} \left[ (V_h \star_{AF} V_h) \star_H \Phi_f + (V_h \star_F V_h) \star_F \Phi_f - 2 V_h \star_H (V_h \star_F \Phi_f)\right],\label{Eq: First Order Expansion}
\end{flalign}
and
\begin{flalign}
    R_{\lambda V}(\Phi^2_f) &=_{\mathcal{O}(\lambda^3)} \Phi^2_f + \frac{i \lambda}{\hbar} \left( V_h \star_F \Phi^2_f - V_h \star_H \Phi^2_f \right) \notag \\ & -\frac{\lambda^2}{2 \hbar^2} \left[ (V_h \star_{AF} V_h) \star_H \Phi^2_f + (V_h \star_F V_h) \star_F \Phi^2_f - 2 V_h \star_H (V_h \star_F \Phi^2_f)\right], \label{Eq: Second Order Expansion}
\end{flalign}
where $=_{\mathcal{O}(\lambda^3)}$ entails a truncation at second order in the coupling constant $\lambda$. In the above formulae, we refrain from specifying the field configuration not to burden the notation. Hence, only terms which are not proportional to $\Phi^k$, $k\geq 1$, do contribute and we refer to these elements as \emph{maximally-contracted addenda}. Although in the examples discussed, one can infer by direct inspection which are these terms, for more complicated functionals, it is convenient to adopt a graphical formalism as in Example \ref{Exam: Wick ordering}, without making all computations explicit. To outline its implementation, let us consider $R_{\lambda V} (\Phi_f)$ as per Equation \eqref{Eq: First Order Expansion} and observe that  
\begin{itemize}
    \item[\ding{104}] at first order in $\lambda$, all contributions vanish when $\varphi = 0$, since they are linear in the field; 
    \item[\ding{104}] no maximally contracted terms do exist, even at second order. 
\end{itemize}
As a consequence $$R_{\lambda V} (\Phi_f) \vert_{\varphi = 0} = \mathcal{O}(\lambda^3).$$ Actually, an inductive argument yields that $R_{\lambda V}(\Phi_f)\vert_{\varphi = 0} = 0$ at any order in perturbation theory, since all the admissible contractions among the fields always leave an unpaired term. Focusing instead on $R_{\lambda V}(\Phi^2_f)$ as per Equation \eqref{Eq: Second Order Expansion}, it is possible to infer that 
\begin{itemize}
    \item[\ding{104}] none of the terms of the first order expansion survives. In fact, in $V_h \star \Phi_f^2$ as well as in $V_h \star_F \Phi_f^2$, it is possible to perform at most two contractions, hence leaving at least one power of $\Phi_f$ remaining,
    \item[\ding{104}] at second order in perturbation theory, from $(V_h \star_{AF} V_h) \star \Phi_f^2$, it is possible to obtain 
     \begin{equation*}
        \wick{
        (\c1 \Phi_h \c2 \Phi_{h} \c3 \Phi_{h} \c4 \Phi_{h} \, \, \;
        \c2 \Phi_{h} \c3 \Phi_{h} \c4 \Phi_{h} \c5 \Phi_{h}) \, \,
        \c1 \Phi_{f} \c5 \Phi_{f}}
    \end{equation*}
    in the case $n=4$ and 
    \begin{equation*}
         \wick{
        (\c1 \Phi_h \c2 \Phi_{h} \c3 \Phi_{h} \, \, \;
        \c2 \Phi_{h} \c3 \Phi_{h} \c5 \Phi_{h}) \, \,
        \c1 \Phi_{f} \c5 \Phi_{f}}
    \end{equation*}
    in the case $n=3$. Since the contractions between elements lying within the round brackets are implemented by $H_{AF}$, see Equation \eqref{Eq: Anti-Feynman Parametrix}, while all others by the Hadamard parametrix $H$, see Equation \eqref{Eq: local Hadamard parametrix}, at the level of integral kernels we obtain
    \begin{equation}
        - \frac{\lambda^2 \hbar^{(n-1)}}{(n-1)!} \int_{\mathcal{M}^3}d \mu_x d \mu_y d \mu_z\, h(x) h(y) f(z) H^{(n-1)}_{AF} (x,y) H(x,z) H(y,z).
    \end{equation}
    \item[\ding{104}] Focusing instead on $(V_h \star_F V_h) \star_F \Phi^2_f$ in Equation \eqref{Eq: Second Order Expansion}, at a graphical level the same contractions contribute. However, they are related to different kernels and therefore the analytic expression becomes
    \begin{equation}
         - \frac{\lambda^2 \hbar^{(n-1)}}{(n-1)!} \int_{\mathcal{M}^3}d \mu_x d \mu_y d \mu_z\, h(x) h(y) f(z) H^{(n-1)}_{F} (x,y) H_F(x,z) H_F(y,z),
    \end{equation}
    with $n$ either $3$ or $4$. 
    \item[\ding{104}] The last remaining contribution in Equation \eqref{Eq: Second Order Expansion} is $V_h \star_H (V_h \star_F \Phi^2_f)$, which yields at a graphical level
    \begin{equation*}
        \wick{
        \c1 \Phi_h \c2 \Phi_{h} \c3 \Phi_{h} \c4 \Phi_{h} \, \, 
        (\c2 \Phi_{h} \c3 \Phi_{h} \c4 \Phi_{h} \c5 \Phi_{h}) \, \,
        \c1 \Phi_{f} \c5 \Phi_{f}}
    \end{equation*}
    in the case $n =4$, while if $n=3$, 
    \begin{equation*}
        \wick{
        \c1 \Phi_h \c2 \Phi_{h} \c3 \Phi_{h} \, \, 
        (\c1 \Phi_{h} \c2 \Phi_{h} \c4 \Phi_{h}) \, \,
        \c3 \Phi_{f} \c4 \Phi_{f}}
    \end{equation*}
    At the level of integral kernels this translates as 
    \begin{equation*}
       - \frac{\lambda^2 \hbar^{(n-1)}}{(n-1)} \int_{\mathcal{M}^3} d\mu_x d\mu_y d\mu_z \, h(x) h(y) f(z) H^{(n-1)}(x,y) H(x,z) H_F(y,z). 
    \end{equation*}
\end{itemize}
Collecting all contributions, we end up with
\begin{flalign}
    R_{\lambda V} (\Phi^2_f) \vert_{\varphi = 0} = & \frac{\lambda^2 \hbar^{(n-1)}}{(n-1)!} \int_{\mathcal{M}^3}d\mu_x d\mu_y d\mu_z\,  h(x) h(y) f(z) [2H^{(n-1)}(x,y) H(x,z) H_F(y,z) \notag \\  &- H^{(n-1)}_F(x,y) H_F(x,z) H_F(y,z) - H^{(n-1)}_{AF}(x,y) H(x,z) H(y,z) ]. \label{Eq: Perturbative Squared Field}
\end{flalign}

\begin{remark}\label{Rem: Renormalization ambiguities in the example}
    Observe that Equation \eqref{Eq: Perturbative Squared Field} is merely formal at this stage, since, if $n=3,4$, we have to deal with powers of the parametrices $H,H_F$ and $H_{AF}$. While Equation \eqref{Eq: WF omega2}, combined with the identity $$\mathrm{WF}(\omega_2)\bigg|_{T^*(\mathcal{O}\times\mathcal{O})}=\mathrm{WF}(H)$$ and with Theorem \ref{Thm: Hormander criterion} entails that $H^{(n-1)}\in\mathcal{D}^\prime(\mathcal{O}\times\mathcal{O}, \mathbb{C})$, this is not the case for $H^{(n-1)}_F$ and for $H^{(n-1)}_{AF}$. Yet, as discussed in Remark \ref{Rem: Powers of HF}, $H^{(n-1)}_F\in\mathcal{D}^\prime(\mathcal{M}^2 \setminus X, \mathbb{C})$, where $X$ is the collection of points $(x,y)\in\mathcal{M}\times\mathcal{M}$ connected by a lightlike
geodesic. Therefore an extension procedure is necessary and this leads to the well-known renormalization ambiguities. Since they do not play a key r\^{o}le in the derivation of the results of this paper, we do not discuss them in detail. Observe that, being $H_{AF}$ the formal adjoint of $H_F$, the same conclusion can be drawn for its powers.  
\end{remark}

    \chapter{Robin fundamental solutions and Hadamard states on half-Minkowski spacetime}
\label{chapter2}

\begin{flushright}
\emph{``Perhaps the mystery is a little too plain.''}\\
--- Edgar Allan Poe, \emph{The Purloined Letter}
\end{flushright}

\begin{flushright}
\emph{``It pays to be obvious, especially if you have a reputation for subtlety.''}\\
--- Isaac Asimov, \emph{Foundation}, Part III
\end{flushright}

\noindent This chapter is based on: 
\begin{itemize}
    \item[\ding{104}]  \underline{Costeri, B.}, Dappiaggi, C., Ju\'arez-aubry, B.A. and Singh, R.D. (2026). \emph{The Hadamard Parametrix on Half-Minkowski with Robin Boundary Conditions: Fundamental Solutions and Hadamard States}. In: Annales Henri Poincaré, Cham: Springer International Publishing.
\end{itemize}

\begin{center}
    \textbf{Abstract}   
\end{center}
We address the problem of constructing fundamental solutions and Hadamard states for a Klein-Gordon field in half-Minkowski spacetime with Robin boundary conditions in $d \geq 2$ spacetime dimensions. First, using a generalisation of the Robin-to-Dirichlet map exploited by Bondurant and Fulling \cite{Bondurant_2005} in dimension $2$, we obtain a representation for the advanced and retarded Green operators in terms of a convolution with the kernel of the inverse Robin-to-Dirichlet map. This allows us to prove the uniqueness and support properties of the Green operators. Second, we obtain a local representation for the Hadamard parametrix that provides the correct local definition of Hadamard states in $d \geq 2$ dimensions, capturing `reflected' singularities from the spacetime boundary. We show that our fundamental solutions abide by this local parametrix representation. Finally, we prove the equivalence of our local Hadamard condition and the global Hadamard condition with a wave-front set described in terms of generalized broken bi-characteristics, obtaining a Radzikowski-like theorem in half-Minkowski spacetime.

\vskip.1cm

\textbf{Main contributions}: This work is based on Raman Deep Singh's M.Sc. thesis, which I co-supervised, contributing directly to the early development of the work. I verified and corrected the preliminary computations, played a substantial r\^ole in establishing a half-space analogue of Radzikowski's theorem \ref{Thm: Radzikowski}, and helped shape and strengthen the overall mathematical argument. I subsequently drafted and revised substantial portions of the manuscript and coordinated its development into the final publication.

\section{Introduction}\label{Sec: Introduction} 
Boundary value problems for hyperbolic operators on spacetimes with timelike boundary have attracted a lot of attention in the past few years due to their relevance in the formulation of several different physical models at a classical but, especially, at a quantum level. Among these, certainly noteworthy are those whose underlying ambient manifold is the $d$-dimensional anti-de Sitter spacetime $\mathbb{A}d\mathbb{S}_d$, which is a maximally symmetric solution of Einstein's equations with a negative cosmological constant. In the Poincar\'e patch, $\mathbb{A}d\mathbb{S}_d$ is conformal to a subset of Minkowski spacetime $(\bR^d,\eta)$, namely, $\mathring{\bH}^d\doteq\{(t,x_1,\dots,x_{d-2},z)\;|\;z>0\}$. This entails that $\mathbb{A}d\mathbb{S}_d$ has a conformal boundary, which is located at $z=0$ in $\bR^d$.  

The presence of a timelike boundary is the source of several complications especially in the study of quantum field theoretical models, since our current understanding of these theories is mainly based on the assumption that the underlying background is globally hyperbolic, see, {\it e.g.}, \cite[Def. 1.3.8]{Baer_2007}. Here, we consider the algebraic formulation of quantum field theory, which is a versatile, computationally efficient framework, which allows to discuss with mathematical rigour both free and perturbatively interacting theories, see, {\it e.g.}, \cite{klaus, Rejzner_2016} for recent introductions. Focusing on the example of a real scalar field, which is the case considered in this work, we can summarize the algebraic approach as a two-step procedure, \textit{cf}. Chapter \ref{chapter1}, in particular, Sections \ref{Sec: Dynamics and fundamental solutions for a real scalar field} and \ref{Sec: Deformation Quantization}. The first step calls for the identification of a unital $*$-algebra of observables which encompasses all the structural properties of the underlying theory, such as locality, dynamics and the canonical commutation or anti-commutation relations. This first element of the algebraic quantization scheme relies on a main ingredient, namely the difference between the advanced and retarded propagators of the operator which encodes the dynamics. On a globally hyperbolic spacetime, for symmetric hyperbolic operators, these propagators exist, they are unique and, most notably, they are causally supported, see Section \ref{Sec: adv and ret fund sol} and \cite{Baer_2007}. 

The second step consists of the identification of a quantum state, namely a normalized and positive, linear functional on the algebra, out of which one can recover the probabilistic interpretation proper of quantum theories via the Gelfand-Naimark-Segal theorem \ref{Thm: GNS}. Among the plethora of possible quantum states, one usually restricts the attention to the {\it Gaussian} or {\it quasi-free} ones as per Definition \ref{Def: quasi-free state}, which are completely determined by the underlying two-point correlation function. This is a bi-distribution which codifies structural properties such as positivity, the equations of motion and, if we restrict the attention to scalar fields, the canonical commutation relations [CCR]. Nonetheless, in order to guarantee the existence of a covariant renormalization scheme as well as that the quantum fluctuations of all observables are finite, one needs to further restrict the class of admissible two-point correlation functions by imposing the {\em Hadamard condition}, see e.g. \cite{Fewster:2013lqa}. Roughly speaking, this can be stated as a constraint on the singular structure of the underlying two-point correlation function, say $\omega_2$, which is best codified using the language of microlocal analysis in terms of the wavefront set of $\omega_2$, see Definition \ref{Def: Hadamard 2-pt function}. In addition, as shown by Radzikowski in his seminal works \cite{Radzikowski_1996, Radzikowski_1996_1} this is fully equivalent to establishing that, on each geodesically convex neighbourhood of the underlying manifold, the integral kernel of $\omega_2$ has to acquire a specific expression, known as {\em local Hadamard form}, \textit{cf.} Equation \eqref{Eq: local Hadamard two-point function}, which is unique up to smooth remainders as first characterized by Kay and Wald \cite{Kay_1991}, see also \cite{Moretti:2021}.

The situation is drastically different as soon as one drops the assumption of the underlying manifold being globally hyperbolic in the sense of \cite[Def. 1.3.8]{Baer_2007} and a timelike boundary is allowed to exist. All the results listed above are no longer automatically valid and, to avoid a lengthy and possibly tedious discussion we content ourselves with listing the two main complications that arise in this context: 
\begin{enumerate}
	\item Advanced and retarded propagators associated to the operator ruling the field dynamics are no longer unique. If one considers a normally hyperbolic operator, such as the Klein-Gordon one, initial data on a Cauchy surface do not suffice to identify a unique solution to Equation \eqref{Eq: Cauchy initial value problem} unless they are supplemented with suitable boundary conditions. These can be selected imposing that we work with a closed system, a feature which translates at a mathematical level in a suitable Green's identity holding true. Yet, even after choosing an admissible boundary condition, existence and uniqueness of the advanced and retarded propagators are not guaranteed {\it a priori} nor it is automatic that, even if existent, they abide by the standard causal properties.
	\item The notion of a Hadamard two-point correlation function $\omega_2$ is strongly tied to the propagation of singularities theorem, which guarantees that the singular structure of $\omega_2$ is localized along light cones. Yet, the presence of a timelike boundary drastically changes the picture, since one needs to account for the reflection of light rays at the boundary. This classical phenomenon has far-reaching consequences. In particular, this setting is not covered by the results of \cite{Radzikowski_1996, Radzikowski_1996_1}, leading to the necessity of establishing a novel notion of Hadamard states tailored to these scenarios.
\end{enumerate}

Although in the past decade these questions have been investigated and significant progress has been made, a fully cohesive and satisfactory picture is still missing. From the PDE perspective of classifying admissible boundary conditions and of establishing the existence of advanced and retarded propagators, if the underlying manifold is static, one can resort to boundary triples and spectral techniques to give a complete answer, see \cite{Dappiaggi-Drago_2019}. In this reference, the causal support properties of the propagators are established through energy estimates, see also Theorem 6 in \cite{Juarez-Aubry_Weder:2020}. This approach, however, requires the construction of a suitable energy functional adapted to the boundary condition under consideration. Since such a functional may be highly non-trivial to identify, the argument typically has to be carried out on a case-by-case basis. At the level of two-point correlation functions, the literature is quite vast, especially if one restricts the attention to anti-de Sitter spacetimes. In order to summarize succinctly the current status with reference to the problem investigated in this paper, also in this case we list the main results and open issues:
\begin{enumerate}
	\item From the viewpoint of microlocal analysis, using $b$-calculus techniques, it has been proven a generalization of the propagation of singularities theorem, first considering Robin boundary conditions, see \cite{Gannot_2022}, and then more general scenarios in \cite{Dappiaggi-Marta_2020}.
	\item A notion of Hadamard states in terms of the wavefront set of the underlying two-point correlation function has been formulated by different research groups and it accounts both for the propagation of singularities along light directions and for their reflection at the timelike boundary, see, {\it e.g.}, \cite{Baskin_2025, Dappiaggi:2017wvj, Dappiaggi-Marta_2021, Gannot_2022, Wrochna}.
\end{enumerate}  
Yet, in the literature, a counterpart of the results due to Radzikowski is still missing, the main difficulty lying in the characterization of the integral kernel of the two-point correlation function in a geodesic neighbourhood that intersects the boundary. Herein, one needs to account at the same time both for the standard propagation along light geodesics and for their reflection at the boundary. In addition, finding a characterization of the admissible two-point correlation functions both at a microlocal level and at that of integral kernel is of paramount relevance if one wants to fully exploit the effectiveness of the algebraic, perturbative approach to interacting quantum field theories, see Section \ref{Sec: Interacting Theories in pAQFT}.

In this chapter, we shall focus on the $d$-dimensional half-Minkowski spacetime, $$\bH^d\doteq\{(t,x_1,\dots,x_{d-2},z)\;|\;z\geq 0\},$$ leaving the analysis of the curved background scenario to Chapter \ref{chapter3}. On the one hand $\bH^d$ is the simplest Lorentzian manifold with a timelike boundary and, for this class of spacetimes, it plays the same r\^ole of the $d$-dimensional Minkowski spacetime for globally hyperbolic backgrounds. On the other hand, since our ultimate goal is to solve the problems discussed above on a generic curved background with a timelike boundary, one should keep in mind that, locally, any of these manifolds is diffeomorphic to an open subset of $\bH^d$. Thus, establishing an analogue of Radzikowski's theorems on \(\mathbb{H}^d\) is a natural preliminary step towards proving corresponding results in more general settings.

On top of $\bH^d$ we consider, a real, massive Klein–Gordon field $\varphi$ whose dynamics is ruled by the operator $P \doteq \Box_\eta + m^2$, where $\Box_\eta$ is the D'Alembert operator built out of the Minkowski metric while $m^2\geq 0$. We endow it with Robin boundary conditions at $z=0$, namely,
\begin{equation}\label{Eq: RobinBC}
	(\partial_z + \kappa)\varphi \big|_{z=0}=0,\qquad \kappa\le 0.
\end{equation}
Robin boundary conditions are of special relevance since, on the one hand, they include as special cases, those of Neumann ($\kappa=0$) and of Dirichlet ($\kappa\to-\infty$) type. For these cases the advanced and retarded propagators as well as the two-point correlation functions for the ground state can be constructed explicitly from their counterpart on the full Minkowski spacetime $(\bR^d,\eta)$ employing the method of images, see, {\it e.g.}, \cite{Dappiaggi-Nosari_2016}. On the other hand, Robin boundary conditions are of great physical relevance since they do not lead to total reflection at the boundary, but they allow for the existence of a smooth tail propagating at $z=0$, see, {\it e.g.}, \cite{Bondurant_2005}. We observe that we restrict the attention to $\kappa<0$ since, with our sign conventions, if $\kappa>0$, the two-point correlation function exhibits bound-state modes which are exponentially suppressed in space though exponentially growing in time, see \cite{Dappiaggi-Drago_2019}.

Our aim is twofold: First of all we construct advanced and retarded propagators of $P$ on $\bH^d$ subordinated to the boundary condition in Equation \eqref{Eq: RobinBC}, proving uniqueness and, above all, causal support, hence extending the results of \cite{Dappiaggi-Drago_2019} with which we make contact in Section \ref{Sec: BV problem}. Secondly we discuss the notion of Hadamard states, both globally using microlocal techniques and locally working at the level of integral kernel. We prove that one can individuate on $\bH^d$ a two-point correlation function, denoted by $\omega_{2,\kappa}\in\mathcal{D}^\prime(\bH^d\times\bH^d)$ which is consistent with both notions. This allows us in Section \ref{Sec: Comparison of Hadamard states} to prove a counterpart of Radzikowski's theorems in the case under scrutiny.

Most notably, when working at the level of integral kernels, we can show that Hadamard states abiding by Robin boundary conditions as per Equation \eqref{Eq: RobinBC}, can be written as the sum of a smooth function and of a singular kernel, called {\em Robin-Hadamard parametrix} which is in turn built out of two constituents. The first is the same Hadamard parametrix which appears in the analysis of the Klein-Gordon equation on a globally hyperbolic spacetime, such as Minkowski, while, the second is a novel contribution which is defined out of $\sigma_-$, a \emph{reflected} counterpart of the standard Synge world function, associated to mirror points across $\partial \bH^d$. We can therefore summarize our main results as follows: 

\begin{itemize}
	\item[\ding{104}]\emph{Propagators for Robin boundary conditions.} Extending the application of the Robin-to-Dirichlet transform introduced by Bondurant and Fulling in \cite{Bondurant_2005} for the analysis of the two-dimensional scenario, we construct distributions $G_\kappa^\pm\in\mathcal{D}^\prime(\bH^d\times\bH^d)$ which are inverses of the Klein-Gordon operator $P$ and which satisfy the boundary condition as per Equation \eqref{Eq: RobinBC} in both entries. In particular, using spectral theory arguments, we prove uniqueness, whereas convolution techniques allow us to establish that $G^\pm_\kappa$ enjoy the support properties of advanced and retarded propagators. 
	\item[\ding{104}] \emph{Robin Hadamard states and local Robin parametrix.}
	Adapting the global Hadamard condition to $\bH^d$, see, {\it e.g.}, \cite{Dappiaggi:2017wvj}, we characterize admissible two–point functions $\omega_{2,\kappa}$ in terms of their wavefront set, here modified so to encompass the existence of a boundary using the language of $b$-calculus. In our framework we can establish the existence of a canonical choice for $\omega_{2,\kappa}$ which is obtained out of the Poincar\'e vacuum two-point correlation function. In addition we can show that the integral kernel of $\omega_{2,\kappa}$ has the \emph{local Robin Hadamard form}, that is its singular part is the sum of a standard Hadamard parametrix written in terms of the Synge world function $\sigma$ and of a reflected counterpart built out of $\sigma_{-}$. More precisely we establish that
		\begin{gather*} 
		\omega_{2,\kappa}(x,x') = \tilde{H}_\kappa(x,x^\prime)+W(x,x^\prime)=\notag\\
		\lim\limits_{\epsilon\to 0^+}\frac{U(x,x^\prime)}{\sigma_\epsilon^{\frac{d-2}{2}}} + \delta_d V(x,x^\prime) \ln \left(\frac{\sigma_\epsilon}{\zeta^2}\right) + \frac{U'(x,x^\prime)}{\sigma_{-,\epsilon}^{\frac{d-2}{2}}} + \delta_d V'(x,x^\prime) \ln \left(\frac{\sigma_{-,\epsilon}}{\zeta^2}\right)+W(x,x'),
	\end{gather*}
	where $W$ is smooth, $\zeta$ is a reference length, $\delta_d=0$ if $d$ is odd and $1$ if $d$ is even, while $\sigma_{\epsilon}(x,x') = \sigma(x,x') + i \epsilon (t(x) - t(x')) + \epsilon^2$, $t$ being the time function. In addition, the functions $U, V$ and $U^\prime, V^\prime$ can be written as a formal power series in $\sigma$ and $\sigma_-$ respectively, whose coefficients can be determined in terms of a set of recursive transport equations with prescribed initial data in the first case and boundary mathcing conditions in the second. The first ones are nothing but the standard Hadamard recursion relations while the second ones account for the boundary conditions and for both reflection and propagation along $\partial\bH^d$. A similar idea has been recently investigated in \cite{Pitelli_2025} on spacetimes with conical singularities.
	\item[\ding{104}] \emph{Equivalence of global and local formulations; Feynman parametrices.}
	We extend the classic Radzikowski theorem on $\bH^d$ proving that the local Robin Hadamard form implies and it is implied by the global counterpart expressed in term of a wavefront set condition on the underlying two-point correlation function. Hence we  establish an equivalence between local and global Hadamard states in this boundary setting, which entails, as a byproduct, the possibility of defining a Feynman parametrix, the building block of the perturbative approach to interacting quantum field theories.	
\end{itemize}

While the main results of this work are derived under the assumption that the underlying background is $(\bH^d,\eta)$, we expect that they can be suitably generalized to globally hyperbolic spacetimes with a timelike boundary, as defined in \cite{Ak_Hau_2020}. Yet, such extension requires a lengthy and rather challenging analysis, which is postponed to Chapter \ref{chapter3}. The reason mainly rests on the existence of two hurdles. On the one hand, on $\bH^d$, there exists a global coordinate system and consequently the whole manifold is covered by a lone geodesic neighbourhood. On the other hand, our construction relies on the fact that the Klein-Gordon operator commutes with the Robin-to-Dirichlet map $\partial_z+\kappa \mathbb{I}_z$, see Equation \eqref{Eq: RobinBC}. As soon as one considers a non-flat background, this property is no longer necessarily true.

\paragraph*{Synopsis.} The outline of the chapter is the following.  

In Section \ref{Sec: Geometric setting} we fix the geometric and analytical setting on half-Minkowski spacetime $\bH^d$, we introduce the reflection map $\iota_z$ and the associated reflected Synge world function $\sigma_{-}$. 

In Section \ref{Sec: BV problem} we construct the advanced and retarded propagators for the Klein-Gordon operator $P$ with Robin boundary conditions. After defining the Robin-to-Dirichlet map $T_\kappa$, generalizing the work of Bondurant-Fulling \cite{Bondurant_2005}, as well as the kernel $\mathcal{L}_\kappa$ of its inverse, we prove via suitable convolution estimates the causal support properties and we establish uniqueness. 

In Section \ref{Sec: Hadamard Recursion Relations} we develop a notion of Hadamard two-point correlation function $\omega_{2, \kappa}$, tailored to Robin boundary conditions. We establish a global Hadamard condition on $\bH^d$ adapting the one already present in the literature and using the language of $b$-calculus. In particular we show that $\omega_{2,\kappa}$ can be written as the sum between the Neumann two-point function ($\kappa=0$) and a correction term which is less singular and it accounts for propagation along the boundary. Furthermore we prove that $\omega_{2, \kappa}$ has the desired wavefront set and we construct a \emph{local Robin Hadamard parametrix} whose singular part is a sum of standard and reflected Hadamard terms. These are determined as power series in both $\sigma$ and $\sigma_-$ whose coefficients abide by suitable recursive transport equations. We conclude by proving the equivalence between the local and global formulations of Hadamard states and by constructing a Feynman parametrix $G_\kappa^{\mathrm{F}}$. 

\section{Geometric setting}\label{Sec: Geometric setting}

The goal of this section is to set the main conventions and to introduce succinctly the geometric structures that we shall be employing throughout the chapter. More precisely we call \emph{$d$-dimensional Minkowski half-space} $(\mathbb{H}^d, \eta)$, with $d\geq 2$, the subset of $\bR^d$, which, on standard Cartesian coordinates $(t, x_1, ..., x_{d-2}, z) \equiv (\underline{x},z) \in \mathbb{R}^d$, coincides with the upper half-space
    \begin{equation} \label{Eq: half Minkowski}
    \mathbb{H}^d \doteq \{(\underline{x},z) \in \mathbb{R}^d \, \vert \, z\ge0 \}, \hspace{0.2cm} d \ge 2,
\end{equation}
endowed with a Lorentzian metric $\eta$ of signature $(+,\underbrace{-, \ldots, -}_{d-1})$. The associated line element reads
\begin{equation*}
    \label{Eq: line element H^d}
    ds^2_{\mathbb{H}^d} = dt^2 - \sum_{i=1}^{d-2} dx_i^2 - dz^2.
\end{equation*}
Note that the boundary $\partial \mathbb{H}^d \doteq\{(\underline{x},0) \in \mathbb{R}^d\}$ is isometric to Minkowski spacetime $(\mathbb{R}^{d-1}, \eta)$ in dimension $d-1$. As mentioned in the introduction this is the prototype of a globally hyperbolic spacetime with a timelike boundary in the sense of \cite{Ak_Hau_2020} and therefore it is the starting point to understand quantum field theories on this larger class of backgrounds.

\begin{remark}\label{Rem: Euclidean half space}
For later convenience, we denote by $(\mathbb{H}^{d-1}, \delta)$, $d\geq 2$, the subset of $\bR^{d-1}$, which, on standard Cartesian coordinates $(x_1, ..., x_{d-2}, z) \equiv (\mathsf{x},z) \in \mathbb{R}^{d-1}$, coincides with the upper half-space
\begin{equation} \label{Eq: half Euclidean}
	\mathbb{H}^{d-1} \doteq \{(\mathsf{x},z) \in \mathbb{R}^{d-1} \, \vert \, z\ge0 \}, \hspace{0.2cm} d \ge 2,
\end{equation}
endowed with the Euclidean metric $\delta$ of signature $(-, \ldots, -)$. The associated line element reads
\begin{equation*}
	\label{Eq: line element H^d-1}
	ds^2_{\mathbb{H}^{d-1}} = - \sum_{i=1}^{d-2} dx_i^2 - dz^2.
\end{equation*}
This can be read as the model space for a constant time hypersurface in half-Minkowski spacetime via the embedding $\bH^{d-1}\mapsto\{t\}\times\bH^{d-1}\subset\bH^d$, for all $t\in\bR$.
\end{remark}

\begin{remark}\label{Ex: AdS}
It is worth mentioning that, in the mathematical physics literature, the idea of a background with a timelike boundary is often implicitly associated to the $d$-dimensional Anti-de Sitter spacetime $\mathbb{A}d\mathbb{S}_{d}$, for $d >2$, which corresponds to maximally symmetric solutions of Einstein's field equations with a negative cosmological constant $\Lambda < 0$. Since this possesses closed, timelike curves which violate any strong causality assumption, it is customary to restrict the attention to the \emph{Poincaré patch} $P\mathbb{A}d\mathbb{S}_{d}$. This is isometric to $\mathbb{H}^d \setminus \partial \mathbb{H}^d$ and the associated line element in standard Cartesian coordinates $(t, x_1, ..., x_{d-2}, z)\in \mathbb{R}^{d-1} \times \mathbb{R}_{+}$ reads
\begin{equation}
\label{Eq: line element of PAdS}
ds^2_{P\mathbb{A}d\mathbb{S}_{d}} = \frac{l^2}{z^2}(dt^2 - \sum_{i=1}^{d-2} dx_i^2 - dz^2), \, \, l^2 = - \frac{(d-1)(d-2)}{2 \Lambda}.
\end{equation}
Being the metric in Equation \eqref{Eq: line element of PAdS} singular in the limit $z \rightarrow 0^+$, the Poincar\'e patch of Anti-de Sitter is \emph{not} a globally hyperbolic spacetime with a timelike boundary. Yet, if we consider a conformal transformation we recover $\bH^d\setminus\partial\bH^d$, see Equation \eqref{Eq: half Minkowski}. In other words $P\mathbb{A}d\mathbb{S}_d$ can be endowed with a conformal timelike boundary. Our analysis can be used to study models also on this class of backgrounds provided that one reformulate them on $\bH^d$ by means of a suitable conformal transformation.
\end{remark}

%

In this work we will be using some basic geometric functions, whose definitions are here recollected for the reader's convenience and to set the notation once and for all. For definiteness, we specialize the attention to the class of backgrounds we are interested in, although this is not strictly necessary in what follows, see also the discussion in Section \ref{Sec: Geodesic and Reflected Geodesic Distances Claudio} at the beginning of Chapter \ref{chapter3}.

\begin{definition}
\label{Def: Synge world function}
Let $(\bH^d,\eta)$ be half-Minkowski spacetime as per Equation \eqref{Eq: half Minkowski}. Given $x \in\bH^d$ and any among its normal convex neighborhoods $\mathcal{O}_x \subseteq \bH^d$, see \cite[Ch. 6]{Lee_2018}, we call \emph{geodesic distance} between $x$ and $x' \in \mathcal{O}_x$ the length of the unique geodesic connecting the two points and we denote it by $s(x,x')$. Furthermore we define the \textbf{Synge world function} as
    \begin{equation}
        \label{Eq: Synge world function}
        \sigma(x,x') \doteq \frac{1}{2} s(x,x')^2= \frac{1}{2} \eta_{\mu \, \nu} (x-x')^{\mu} (x-x')^{\nu} = \frac{1}{2}  \big[(t-t')^2 - \sum_{j=1}^{d-2} (x_j-x'_j)^2 - (z-z')^2\big].
    \end{equation}
\end{definition}

We also stress that a very powerful analytic tool on half-Minkowski spacetime is the method of images. This relies on a counterpart of the Synge world function which encodes the reflective nature of the boundary and which is here defined for later convenience using a geometric language. 

\begin{definition}
\label{Def: Reflected Synge world function}
Consider $d$-dimensional Minkowski spacetime $(\mathbb{R}^d, \eta)$ and define the reflection map $$\iota_z: \mathbb{R}^d \rightarrow \mathbb{R}^d, \qquad (\underline{x},z) \mapsto (\underline{x}, -z).$$ We call \textbf{reflected Synge world function} the map $\sigma_-: \mathbb{R}^d \times \mathbb{R}^d \to \mathbb{R}$
\begin{equation}
\label{Eq: reflected Synge world function}
    \sigma_{-} (x,x') \doteq ({\iota_{z'}})^* \sigma (x,x'), \quad \text{for all} \; x,x' \in \mathbb{R}^d
\end{equation}
whose expression in Cartesian coordinates is   
\begin{equation}
	\label{Eq: reflected Synge world function H^d}
	\sigma_- (x, x') = \frac{1}{2} \big[(t-t')^2 -\sum_{j=1}^{d-2} (x_j-x'_j)^2 - (z+z')^2  \big],
\end{equation}
for $x \equiv (t,x_1, \ldots, x_{d-2}, z)$ and  $x' \equiv (t',x'_1, \ldots, x'_{d-2}, z')$. 
\end{definition}

\noindent Observe that, by restriction, Equation \eqref{Eq: reflected Synge world function H^d} is meaningful also on $\bH^d$, while its geometric counterpart in Equation \eqref{Eq: reflected Synge world function} requires the full Minkowski spacetime. The Synge world functions plays a prominent r\^ole in the theory of parametrices for normally hyperbolic operators as well as in that of Hadamard states for quantum fields on a curved background. Therefore we shall be using it extensively and we shall enjoy some of its notable properties. In the following remark we list those which are relevant to us, following \cite[Sec. 3.3]{Poisson_2011} to which we refer for a thorough analysis. We highlight that all identities are given both for $\sigma$ and for its reflected counterpart $\sigma_-$ and the derivation of the latter ones follows slavishly that of the former. Hence we omit it.

\begin{remark}
Consider a geodesically convex open neighborhood $\mathcal{O} \subset\bR^d$ and, bearing in mind Definition \ref{Def: Synge world function} we denote by $\sigma_\mu \doteq \partial_\mu \sigma$ and $(\sigma_-)_\mu \doteq \partial_\mu \sigma_-$, where $\partial_{\mu}$ are the partial derivatives subordinated to a choice of local coordinates in $\mathcal{O}$. It holds that
	\begin{equation}
		\label{Eq: notable relations with sigma, sigma-}
		\begin{cases}
			\sigma^\mu \sigma_\mu = 2\sigma, \\
			\sigma_-^\mu (\sigma_-)_\mu = 2\sigma_-.
		\end{cases}
	\end{equation} 
	Furthermore, given any smooth function $f:\bR^d \times \bR^d \to\bR$ which depends only on $\sigma$ and $\sigma_-$, namely $f\equiv f(\sigma,\sigma_-)$, it holds that we can rewrite as follows the action of derivative operators:
	\begin{equation}
		\label{Eq: derivative operators with sigma, sigma- on Minkowski}
		\begin{cases}
			\partial_\mu = \sigma_\mu \frac{\partial}{\partial \sigma} + (\sigma_-)_\mu \frac{\partial}{\partial \sigma_-}, \\
			\Box_{\eta} = d \frac{\partial}{\partial \sigma} + 2\sigma \frac{\partial^2}{\partial^2 \sigma} + 2\sigma^\mu (\sigma_-)_\mu \frac{\partial^2}{\partial \sigma \partial \sigma_-} + d \frac{\partial}{\partial \sigma_-} + 2\sigma_- \frac{\partial^2}{\partial^2 \sigma_-}.
		\end{cases}
	\end{equation}
\end{remark}

\vskip .3cm

To conclude the section, we introduce a last convention: Given $(\bH^d,\eta)$ and a geodesically convex open neighbourhood $\mathcal{O}_x\subseteq\bH^d$ of a point $x \in\bH^d$, for any scalar, continuous function $B:\mathcal{O}_x\times\mathcal{O}_x\to\bC$, we can define its {\bf coinciding point limit}
\begin{equation}\label{Eq: Coinciding Point limits flat}
	[B]:\mathcal{O}_x\to\bC,\quad x^\prime\mapsto [B](x^\prime)\doteq B(x,x).
\end{equation}
In particular, as shown in \cite[Sec. 3]{Poisson_2011}, we can apply this definition to some notable functions constructed out of the geodesic distance: denoting by  $ \sigma_{\mu \, \nu} \doteq \nabla_\mu \partial_\nu \sigma$ and by $\sigma^{\mu}{}_\mu \doteq g^{\mu \, \nu} \sigma_{\mu \, \nu}$, one can verify that
\begin{equation}\label{Eq: Notable Coinciding Point Limits flat}
[\sigma_{\mu \, \nu}] = \eta_{\mu \, \nu}\quad\textrm{and}\quad [\sigma^{\mu}{}_{\mu}] = d,
\end{equation}
where $d$ is the dimension of the underlying manifold. The same relations remain valid upon replacing $\sigma$ by $\sigma_-$.

\section{Fundamental Solutions on half-Minkowski Spacetime}\label{Sec: BV problem}

In this section we formulate the central problem of this chapter, focusing henceforth our attention to half-Minkowski spacetime $(\bH^d,\eta)$ as in Equation \eqref{Eq: half Minkowski}. In particular we consider a real scalar field abiding by the Klein-Gordon equation with Robin boundary conditions and we address the problem of constructing the advanced and retarded propagators proving in particular their causal support properties.

\subsection{Formulation of the problem}\label{Sec: Formulation of the Problem}

On top of $(\bH^d,\eta)$ we consider a real, scalar field $\varphi:\bH^d\to\bR$ which abides by the Klein-Gordon equation
\begin{equation}
\label{Eq: KG equation}
    P\varphi=(\Box_\eta+m^2)\varphi=0,
\end{equation}
where $\Box_\eta$ is the D'Alembert wave operator, while $m^2\geq 0$. Yet, contrary to the scenario considered in Section \ref{Sec: Dynamics and fundamental solutions for a real scalar field}, the presence of a non-empty timelike boundary $\partial\bH^d\neq\emptyset$ entails that the Cauchy problem is not well-defined and, in order to guarantee both existence and uniqueness of the solutions, one needs to supplement initial data with boundary conditions assigned at $\partial\bH^d$. 

This hurdle has therefore a deep impact on all those structures which we have introduced in Section \ref{Sec: Dynamics and fundamental solutions for a real scalar field} starting from an initial value problem, namely the advanced and retarded propagators $G^\pm$, {\it cf.} Equations \eqref{Eq: Smart Trick} and \eqref{Eq: Initial Value Problem for G}, and the Hadamard distributions, see Definition \ref{Def: Local Hadamard State}. Among the infinitely many boundary conditions which can be consistently assigned, in this work we shall consider those of \emph{Robin type} and, to start with, we give a definition of advanced and retarded propagators, tailored to this choice. We stress that generalizations of the ensuing characterization to other boundary conditions are straightforward. Similarly the following concept can be extended almost \textit{verbatim} to any globally hyperbolic spacetime with a timelike boundary, see \cite{Ak_Hau_2020, Dappiaggi-Drago_2019} and also Section \ref{Sec: BV problem curved} for a formulation of the problem in this setting. Before doing so, a notational caveat is in due order. 

\begin{notation}
\label{Not: convention on complexification of propagators on Hd}
Note that Klein-Gordon operator in Equation \eqref{Eq: KG equation} has real coefficients. This entails that its advanced and retarded Green's operators are first defined on real-valued test functions, and then extended by complex linearity to complex-valued test functions. For the sake of notational brevity, throughout this chapter, we will write $\mathcal{D}(\mathbb{H}^d)$ and $\mathcal{D}'(\mathbb{H}^d)$ (and, similarly, for the other functional spaces involved) without explicitly indicating whether real or complex test functions and distributions are being used, leaving this distinction understood from the context.  
\end{notation}

\begin{definition}\label{Def: SolFond on boundary flat}
	Given half-Minkowski spacetime $(\bH^d,\eta)$ as per Equation \eqref{Eq: half Minkowski} as well as $P$, the Klein-Gordon operator as per Equation \eqref{Eq: Cauchy initial value problem}, we call \textbf{retarded $(-)$ and advanced $(+)$ Green's operators with Robin boundary condition} any linear map $$\mathcal{G}^\pm_\kappa:C^\infty_0(\bH^d)\to\mathcal{D}^\prime(\bH^d)$$ such that, denoting by $\mathring{\bH}^d=\bH^d\setminus\partial\bH^d$, 
    \begin{equation}\label{Eq: Boundary Green's Operators}
    P\circ\mathcal{G}^\pm_\kappa=\mathcal{G}^\pm_\kappa\circ P|_{C^\infty_0(\mathring{\bH}^d)}=\mathrm{id}|_{C^\infty_0(\mathring{\bH}^d)}.
    \end{equation}
    In addition, for all $f\in C^\infty_0(\bH^d)$,
    \begin{equation}\label{Eq: Support at the boundary flat}
	\textrm{supp}(\mcG^\pm_\kappa(f))\subseteq J^\mp(\textrm{supp}(f)),
	\end{equation}
	while
    \begin{equation}\label{Eq: Boundary conditions Green}
	(\partial_{\mathsf{n}}+\kappa)\mathcal{G}^\pm_\kappa(f)=0,\quad\kappa \le 0,
	\end{equation}
	where $\partial_{\mathsf{n}}\equiv\partial_z$ denotes the derivative along the direction normal to $\partial\bH^d$, while the sign of $\kappa$ is chosen as explained in Remark \ref{Rem: Positive kappa} to avoid the occurrence of bound states. 
\end{definition}

\begin{remark}\label{Rem: Dirichlet boundary conditions}
In the same spirit of Section \ref{Sec: adv and ret fund sol}, using the Schwartz kernel theorem, we can rewrite Definition \ref{Def: SolFond on boundary flat} at the level of integral kernels. More precisely we call \textbf{retarded $(-)$ and advanced $(+)$ propagators with Robin boundary conditions} any $G^\pm_\kappa\in\mathcal{D}^\prime(\bH^d\times\bH^d)$ such that
	\begin{equation}\label{Eq: Boundary and PDE}
	(P\otimes\mathbb{I})G^\pm_\kappa\vert_{\mathring{\bH}^d\times\mathring{\bH}^d}=\delta\vert_{\mathring{\bH}^d\times\mathring{\bH}^d}\quad\textrm{and}\quad(\mathbb{I}\otimes P)G^\pm_\kappa\vert_{\mathring{\bH}^d\times\mathring{\bH}^d}=\delta\vert_{\mathring{\bH}^d\times\mathring{\bH}^d},
	\end{equation}
	and
	\begin{equation}\label{Eq: Boundary conditions}
	(\partial_{\mathsf{n}}\otimes\mathbb{I})G^\pm_\kappa|_{\partial\bH^d \times \mathring{\mathbb{H}}^d}=(-\kappa\otimes\mathbb{I})G^\pm_\kappa|_{\partial\bH^d \times \mathring{\mathbb{H}}^d},\quad\kappa\le 0,
	\end{equation}
	where $(\cdot)\vert_{\partial\bH^d}$ stands for the pull back of the bidistribution within the brackets to $\partial\bH^d$ along the first entry. Furthermore $G^\pm_\kappa$ must be causally supported, namely they abide by the counterpart at the level of integral kernels of Equation \eqref{Eq: Support at the boundary flat}.  
    Observe that Equation \eqref{Eq: Boundary conditions} can be generalized including formally $\kappa\to - \infty$ as the case corresponding to Dirichlet boundary conditions, that is $G^\pm_{-\infty}|_{\partial\bH^d}=0$. Furthermore, the pull-back to $z=0$ of both $(\partial_{\mathsf{n}}\otimes\mathbb{I})G^\pm_\kappa$ and $G^\pm_\kappa$ might be a priori ill-defined. Yet, we will prove that the advanced and retarded fundamental solutions that we construct have the same singular structure as those investigated in \cite{Gannot_2022}. This entails that the restriction to $\partial\bH^d$ exists since we can apply Theorem \ref{Thm: wavefront set of pullback}.
\end{remark}

\noindent In the same spirit of Proposition \ref{Prop: Advanced and Retarded fundamental Solutions} it is convenient to introduce the {\em retarded-minus-advanced (causal or Pauli-Jordan) propagator} $G_\kappa\doteq G^-_\kappa-G^+_\kappa\in\mathcal{D}^\prime(\bH^d\times\bH^d)$ abiding by the following distributional mixed initial and boundary value problem: 

\begin{equation}
	\label{Eq: BV for G}
	\begin{cases}
		(P \otimes \mathbb{I}) G_\kappa= (\mathbb{I} \otimes P) G_\kappa = 0, \\
		G_\kappa \vert_{t=t'} = 0, \, \partial_t G_\kappa \vert_{t=t'} = - \partial_{t'} G_\kappa \vert_{t=t'} = \delta_{\mathring{\Sigma}},\\
		(\partial_{\mathbf{n}} G_\kappa + \kappa G_\kappa) \vert_{\partial\bH^d} = 0, \, \, \kappa \in \mathbb{R},
	\end{cases}
\end{equation}
where the symbol $G_\kappa\vert_{t=t'}$ denotes the pull back of $G_\kappa$ on the initial value surface while $\mathring{\Sigma}=\Sigma\setminus\partial\Sigma$ denotes the interior of a constant time Cauchy surface of $\bH^d$. Observe that, since the first two lines in Equation \eqref{Eq: BV for G} correspond to Equation \eqref{Eq: Boundary and PDE}, we should be denoting a restriction of $G_\kappa$ to $\mathring{\bH}^d\times\mathring{\bH}^d$. Yet, we prefer avoiding it since it would make the notation too heavy and we feel that the meaning is clear from the context. As mentioned in the introduction, we reiterate two remarkable facts concerning advanced and retarded propagators on globally hyperbolic manifolds with a timelike boundary and abiding by Robin boundary conditions: 
\begin{itemize}
	\item[\ding{104}] existence of $G_\kappa$ has already been proven in \cite[Thm. 30]{Dappiaggi-Drago_2019} on every static, globally hyperbolic spacetime with a timelike boundary using spectral analytic techniques. In addition, the causal support properties stated in Proposition \ref{Prop: Advanced and Retarded fundamental Solutions} for the propagators $G^\pm_\kappa$, constructed via Equation \eqref{Eq: Smart Trick}, have been established through energy estimates. These estimates, however, depend sensitively on the specific model under consideration. Furthermore, the resulting spectral formulae are too implicit to allow for a direct investigation of the singular structure of the propagators. A counterpart of Radzikowski's theorem in the present setting therefore requires a more explicit microlocal analysis. 
	\item[\ding{104}] there is no known counterpart for Equation \eqref{Eq: local propagator form}. For geodesically convex neighbourhoods lying entirely in the interior $\mathring{\mathbb{H}}^d$, the local formula is expected to reduce to the standard expression valid on globally hyperbolic spacetimes without boundary, see Equation \eqref{Eq: local Hadamard two-point function}. By contrast, for neighbourhoods centred at a point $x\in\partial\mathbb{H}^d$, the presence of the boundary affects the local geometry and one must account for the reflected contribution.
\end{itemize}

\noindent In the following we devise a procedure which will allows us to give an answer to both these questions. 

\begin{remark}\label{Rem: Positive kappa}
    In Equation \eqref{Eq: BV for G}, \textit{a priori} we can formulate the Robin boundary conditions for every value of $\kappa\in\bR$. As far we work at the level of fundamental solutions, this requirement is harmless, but, when considering instead two-point correlation functions as in Section \ref{Sec: Hadamard Recursion Relations}, for $\kappa > 0$ bound states exponentially growing in time are present. These modes lead to models which are considered to be unstable from the physical viewpoint, see \cite{FelipePitelli2024}. For this reason, henceforth we shall restrict our attention to $\kappa\leq 0$.
\end{remark}

\subsection{Fundamental solutions on \texorpdfstring{$\bH^d$}{Hd} with Robin boundary conditions}\label{Sec: Existence of Robin fundamental solutions} 

As explained in the introduction the strategy that we follow is based on several separate steps which we discuss in the following.

\paragraph{Dirichlet and Neumann boundary conditions.} Our first step consists of considering on $\bH^d$ Equation \eqref{Eq: BV for G} though with two distinguished boundary conditions: {\em Dirichlet} and {\em Neumann}, corresponding respectively to $\kappa\to-\infty$ and $\kappa=0$ in Equation \eqref{Eq: Boundary conditions}. Denoting for simplicity the associated propagators respectively by $G_D$ and $G_N$, we are imposing
\begin{equation}\label{Eq: D and N Boundary Conditions}
G_D\vert_{\partial\bH^d} = 0\quad\textrm{and}\quad\partial_z G_N\vert_{\partial\bH^d} = 0
\end{equation}
where the pull-back to $\partial\bH^d$ refers only to the first entry of the bi-distributions. As clarified above, such choice is purely conventional, as both $G_D$ and $G_N$ abide by the boundary conditions in both entries. Adapting to the case in hand the {\em method of images} the following statement holds true, see also \cite{Dappiaggi-Nosari_2016}.

\begin{propd}\label{Prop: D and N Causal Propagator}
	Let $(\bH^d,\eta)$, with $d\geq 2$, denote half-Minkowski spacetime as per Equation \eqref{Eq: half Minkowski}. Let $P$ be the Klein-Gordon operator as per Equation \eqref{Eq: Cauchy initial value problem} and  $G_{\bR^d}$ be the retarded-minus-advanced fundamental solution of $P$ on the whole Minkowski spacetime as per Equation \eqref{Eq: Causal Propagator in d Minkowski}. It holds that, working at the level of integral kernels, for every $(\underline{x}, z), (\underline{x'}, z')\in\bH^d$, the bi-distributions 
	\begin{flalign}
		\label{Eq: G_D}
		G_D (\underline{x}, z, \underline{x'}, z') &= G_{\bR^d} (\underline{x}- \underline{x'}, z - z') - G_{\bR^d} (\underline{x}- \underline{x'}, z + z'), \\ 
		\label{Eq: G_N}  
		G_N (\underline{x}, z, \underline{x'}, z') &= G_{\bR^d} (\underline{x}- \underline{x'}, z-z') + G_{\bR^d} (\underline{x} - \underline{x'}, z+z'),
	\end{flalign}
are the unique solution of Equation \eqref{Eq: BV for G} with boundary condition as in Equation \eqref{Eq: D and N Boundary Conditions}. 
\end{propd}

\begin{proof}
	Observe that $G_{\bR^d} (\underline{x} - \underline{x'}, z+z')$ is the integral kernel of  $\left(\iota^*_z\otimes\mathrm{id}|_{\bR^d}\right)G_{\bR^d}$ where   
	$$\iota_z:\bR^d\to \bR^d, \qquad (\underline{x},z)\mapsto\iota_z(\underline{x},z)=(\underline{x},-z)$$
    is the reflection map. Since $\iota_z$ is a discrete isometry of the Minkowski metric, it holds that 
	$$(P\otimes\mathbb{I})\circ\left(\iota^*_z\otimes\mathrm{id}|_{\bR^d}\right)G_{\bR^d}=\left(\iota^*_z\otimes\mathrm{id}|_{\bR^d}\right)\circ (P\otimes\mathbb{I})G_{\bR^d}=0,$$
	from which it descends that $G_{D/N}$ are distributional solutions of the Klein-Gordon equation in both entries. In addition, the boundary conditions in Equation \eqref{Eq: D and N Boundary Conditions} are satisfied as one can infer per direct inspection. With reference to Equation \eqref{Eq: BV for G}, only the initial conditions are left to be checked. Yet, still Equation \eqref{Eq: Causal Propagator in d Minkowski} entails that, denoting by $\underline{x} \equiv (t,x_1,\dots,x_{d-2})$ and, similarly, by $\underline{x}^\prime \equiv (t', x_1', ..., x_{d-2}')$
	\begin{equation*}
			G_{\bR^d} (\underline{x}- \underline{x'}, z + z')|_{t=t^\prime}=0
	\end{equation*}
and
\begin{flalign*}
\partial_t &G_{\bR^d} (\underline{x}- \underline{x'}, z + z')|_{t=t^\prime}=\\ 
\end{flalign*}
where we used that $z+z^\prime>0$. To conclude, uniqueness descends from the general statement in \cite[Thm. 30]{Dappiaggi-Drago_2019}.
\end{proof} 

\begin{remark}\label{Rem: Green's Operators for D and N}
	We observe that, dropping the assumption that $(\underline{x}, z), (\underline{x'}, z')\in\bH^d$, we can read $G_{D/N}$ as elements of $\mathcal{D}^\prime(\bR^d\times\bR^d)$ and, thus, we shall denote by $\mathcal{G}_{D/N}$ the associated Green's operators. 
\end{remark}

\begin{remark}\label{Rem: D and N Propagators on Hd}
	Starting from Proposition \ref{Prop: D and N Causal Propagator} we can define, in the same spirit of Equation \eqref{Eq: Smart Trick},
	$$G^-_{D/N}=\Theta(t-t^\prime) G_{D/N}\quad\textrm{and}\quad G^+_{D/N}=-\Theta(t^\prime-t) G_{D/N}.$$
	These are advanced and retarded propagators as per Definition \ref{Def: SolFond on boundary flat}, since the support condition is inherited automatically from that of $G_{\bR^d}^{\pm}$, see Proposition \ref{Prop: Advanced and Retarded fundamental Solutions}. Observe in addition that, dropping the assumption that $(\underline{x}, z), (\underline{x'}, z')\in\bH^d$ in Proposition \ref{Prop: D and N Causal Propagator}, we can read $G^\pm_{D/N}$ as bidistributions lying in $\mathcal{D}^\prime(\bR^d\times\bR^d)$.
\end{remark}

\subsubsection{The Bondurant-Fulling map}\label{Bondurant-Fulling map}
Having discussed how to explicitly construct Dirichlet and Neumann fundamental solutions on $d$-dimensional half-Minkowski spacetime $(\mathbb{H}^d, \eta)$, we shall now tackle the problem of constructing a counterpart of $G_D$ and $G_N$ in Proposition \ref{Prop: D and N Causal Propagator} with generic Robin boundary condition. In this endeavour we shall make use of a map introduced in \cite{Bondurant_2005}. In addition to defining it, in the following we study its properties, especially in connection to its interplay with distributions, hence extending the analysis in \cite{Bondurant_2005}.

\vskip .2cm

\begin{definition}\label{Def: Bondurant-Fulling map}
	Given $d$-dimensional half-Minkowski spacetime $(\mathbb{H}^d, \eta)$, $ d \ge 2$, as per Equation \eqref{Eq: half Minkowski}, we denote by
	\begin{equation}
		\label{Eq: Dirichlet smooth functions}
		C^{\infty}_D(\mathbb{H}^d) \doteq \{ f \in C^{\infty}(\mathbb{H}^d) \, | \, f \vert_{z=0} \doteq f(\underline{x}, 0) = 0 \},
	\end{equation}
	the space of smooth functions abiding by Dirichlet boundary conditions at $\partial \mathbb{H}^d$ and by
	\begin{equation}
		\label{Eq: Robin smooth functions}
		C^{\infty}_{\kappa}(\mathbb{H}^d) \doteq \{ f \in C^{\infty}(\mathbb{H}^d) \, | \, \partial_z f \vert_{z=0} = -\kappa f \vert_{z=0} \},
	\end{equation}
    the space of smooth functions satisfying Robin boundary conditions at $\partial \mathbb{H}^d$ for a certain value of the Robin parameter $\kappa < 0$. 
	We call \textbf{Robin-to-Dirichlet (or Bondurant-Fulling) map}
	\begin{flalign}
		\notag 
		T_{\kappa} : C^{\infty}_{\kappa} (\mathbb{H}^d) &\longrightarrow C^{\infty}_D(\mathbb{H}^d) \\ f &\mapsto T_{\kappa}(f) \doteq (\mathbb{I}_{\underline{x}} \otimes (\partial_z + \kappa \mathbb{I}_z)) f. \label{Eq: Operator T}
	\end{flalign}
\end{definition} 
\noindent Note that the operator $T_{\kappa}$ can also be read as a linear operator on the functional space $$C^\infty_\kappa(\bR^d)=\{ f \in C^{\infty}(\bR^d) \, | \, \partial_z f \vert_{z=0} = -\kappa f \vert_{z=0} \},$$ whose kernel is 
\begin{equation}
 \operatorname{ker}(T_{\kappa}) = \{ f \in C^{\infty}_{\kappa}(\bR^d) \, | \, f(\underline{x}, z) = c(\underline{x}) e^{-\kappa z}\}. 
\end{equation}
Hence, the linear map 
\begin{flalign}
\notag
    \tilde{T}_{\kappa}: D(\tilde{T}_{\kappa}) \doteq \frac{C^{\infty}_{\kappa}(\bR^d)}{\text{ker}(T_{\kappa})} &\longrightarrow \text{Ran}(\tilde{T}_{\kappa}) \subset C^{\infty}_D(\bR^d) \\ \label{Eq: map tilde T kappa} [f] & \mapsto \tilde{T}_{\kappa} [f] \doteq T_{\kappa} (f),
\end{flalign}
is bijective per construction. Here $C^\infty_D(\bR^d)$ is defined in analogy to Equation \eqref{Eq: Dirichlet smooth functions}. Furthermore, this operator admits an inverse $\tilde{T}_{\kappa}^{-1}: \text{Ran}(\tilde{T}_{\kappa}) \rightarrow D(\tilde{T}_{\kappa})$. Since $C^{\infty}_D(\bR^d) \subset \mathcal{D}'(\bR^d)$, we can look for the corresponding distributional inverse. Denoting by $\mathcal{L}_\kappa \doteq \tilde{T}_{\kappa}^{-1}$, we look for $\mathcal{L}_\kappa \in \mathcal{D}'(\bR^d)$ such that 
\begin{equation}
    \label{Eq: fundamental solution of T kappa}
     \tilde{T}_{\kappa} \mathcal{L}_\kappa = \delta,
\end{equation}
where $\delta \in \mathcal{E}'(\mathbb{R}^d)$ is the Dirac delta distribution. 
This can be readily solved by
\begin{equation}
    \label{Eq: G_kappa}
    \mathcal{L}_\kappa (z) = - \Theta(-z) e^{-\kappa z},
\end{equation}
where, with a slight abuse of notation, we have omitted the dependence on the coordinates tangent to the boundary since they will play no r\^ole in the following discussion.
Observe that, choosing $\kappa < 0$, $\mathcal{L}_\kappa \in \mathcal{S}'(\bR^d)$, where we have implicitly taken into account the natural inclusion $\bH^d\subset\bR^d$. 

\begin{remark}
    \label{Rmk: on the choice of theta -z}
    The choice of the left-supported fundamental solution in Equation \eqref{Eq: G_kappa} is dictated by the image construction. Heuristically speaking, $\mathcal{L}_\kappa$ represents a source located in the reflected half-space, as required by the method of images. This is essential for the reflected contribution to have the correct causal support: the reflected ray must originate from the image point lying beyond the boundary, rather than from a point in the physical half-space $\mathbb{H}^d$. Choosing instead the right-supported solution $\Theta(z)e^{-\kappa z}$ would place the auxiliary source on the wrong side of the boundary and would not reproduce the desired reflected causal structure.
\end{remark}

Our strategy consists in using $\mathcal{L}_\kappa$ to construct a tempered distribution on $\bR^d$ which automatically abide by Robin boundary conditions, hence codifying an inverse of the statement in Definition \ref{Def: Bondurant-Fulling map}. The first step to achieve this goal is to identify distributions which obey Dirichlet boundary conditions.

\begin{definition}
\label{Def: Dirichlet distributions}
Given $\mathcal{D}^\prime(\bR^d)$, we establish the following subspaces:
\begin{itemize}
	\item[\ding{104}] the set of distributions which are constructed out of a reflection along the hyperplane $z=0$:
	\begin{flalign}
		\label{Eq: D distributions}
        \notag
		\mathcal{D}'_-(\mathbb{R}^d) &\doteq \{ u \in \mathcal{D}'(\mathbb{R}^d) \, | \, \exists v \in \mathcal{D}'(\mathbb{R}^d), u = v- \iota_z^* v \}, \\ \mathcal{S}'_-(\mathbb{R}^d) &\doteq \mathcal{S}'(\mathbb{R}^d) \cap \mathcal{D}'_{-}(\mathbb{R}^d),
	\end{flalign}
	where the map $\iota_z$ is as per Definition \ref{Def: Reflected Synge world function},
	\item[\ding{104}] \textbf{Dirichlet (tempered) distributions}, \textit{i.e.}, admitting a vanishing pull-back at $z=0$:
	\begin{equation}
		\label{Eq: Dirichlet distribution}
\mathcal{D}'_0(\mathbb{R}^d) \doteq \{ u \in \mathcal{D}'(\mathbb{R}^d) \, | \, j_0^* u = 0 \}\quad\textrm{and}\quad \mathcal{S}'_0(\mathbb{R}^d) \doteq \mathcal{D}'_0(\mathbb{R}^d) \cap \mathcal{S}'(\mathbb{R}^d),
	\end{equation}
where
	\begin{equation}
		\label{Eq: immersion map}
		\notag
		j_{0}: \mathbb{R}^{d-1} \to \mathbb{R}^d,\qquad 	\underline{x}\mapsto j_0(\underline{x}) \doteq (\underline{x}, 0).
	\end{equation}
\end{itemize}  
\end{definition}

Having established a notion of tempered Dirichlet distributions, we show that their convolution with $\mcL_\kappa$ as per Equation \eqref{Eq: G_kappa} is well-defined and yields in turn a tempered distribution.

\begin{propd}\label{Prop: Convolution}
    Let $u \in \mathcal{S}'_0(\mathbb{R}^d)$ as per Equation \eqref{Eq: D distributions}. Then, if $\kappa < 0$, the convolution $\mathcal{L}_\kappa \star u$ exists and, in addition, $\mathcal{L}_\kappa \star u \in \mathcal{S}'(\mathbb{R}^d)$.
\end{propd}

\begin{proof}
	Observe that 
	   \begin{equation*}
		\widehat{\mathcal{L}_\kappa}(p_z) = \frac{1}{ik_z - \kappa},
	\end{equation*}
	which entails that, since, for all $u \in \mathcal{S}'_0(\mathbb{R}^d)$, $\hat{u} \in \mathcal{S}'(\mathbb{R}^d)$, then
\begin{equation*}
\widehat{\mathcal{L}_{\kappa}} \hat{u} \in \mathcal{S}'(\mathbb{R}^d),
\end{equation*}
since $\widehat{\mathcal{L}_\kappa}$ is smooth on the real axis and decaying at infinity. Hence, we can define $\mathcal{L}_\kappa \star u \doteq \widecheck{\widehat{\mathcal{L}_{\kappa}} \hat{u}} \in \mathcal{S}'(\mathbb{R}^d)$, where the symbol $\widecheck{(\cdot)}$ denotes the inverse Fourier transform. 
\end{proof}

\noindent Motivated by the above theorem, we can give the following definition. 

\begin{definition}
\label{Def: Robin tempered distributions}
We call $\mathcal{S}'_{\kappa}(\mathbb{R}^d)$ the space of {\bf Robin tempered distributions} defined by
\begin{equation}
\label{Eq: Dirichlet tempered distributions}
    \mathcal{S}'_{\kappa}(\mathbb{R}^d) \doteq \mathcal{L}_\kappa \star \mathcal{S}_0'(\mathbb{R}^d). 
\end{equation}
\end{definition}

\begin{lemd}
    Let $u \in \mathcal{S}'_{\kappa}(\mathbb{R}^d)$ as per Definition \ref{Def: Robin tempered distributions}. Then, $u$ satisfies Robin boundary conditions, that is, $j_0^* \tilde{T}_{\kappa} u = 0$. 
\end{lemd}

\begin{proof}
By definition, if $u \in \mathcal{S}'_{\kappa}(\mathbb{R}^d)$, there exists $v \in \mathcal{S}'_0(\mathbb{R}^d)$ such that $u = \mathcal{L}_\kappa \star v$. Since $\tilde{T}_{\kappa}$ is a differential operator, we can write
\begin{equation*}
    j_0^* \tilde{T}_{\kappa} u = j_0^*(\tilde{T}_{\kappa} (\mathcal{L}_\kappa \star v)) = j_0^* ((\tilde{T}_{\kappa} \mathcal{L}_\kappa) \star v) = j_0^* v = 0,
\end{equation*}
which completes the proof.
\end{proof}

\paragraph{Advanced and Retarded Propagators for Robin boundary conditions on $\bH^d$.} In the remainder of the section, we shall apply the above results to identify the advanced and retarded propagators of the Klein-Gordon operator $P$ with Robin boundary conditions. In the following theorem, it is convenient to revert to working with Green's operators.

\begin{theorem}\label{Thm: Constrution of Robin}
    Denote by $\mathcal{G}^\pm_D$ the Dirichlet retarded $(-)$ and advanced $(+)$ Green's operators for the Klein-Gordon operator as per Remark \ref{Rem: D and N Propagators on Hd} combined with Definition \ref{Def: SolFond on boundary flat}. Then, 
    \begin{equation}
        \label{Eq: Robin fundamental solution via Fulling - Green}
        \mathcal{G}^\pm_\kappa \doteq \mathcal{L}_\kappa\circ\mathcal{G}^\pm_D\circ\tilde{T}_{\kappa},
    \end{equation}
    are Green's operators of $P$ abiding by Robin boundary conditions as per Equation \eqref{Eq: Boundary conditions Green}. 
\end{theorem}

\begin{proof}
The statement descends from the chain of identities
\begin{equation*}
    P\mathcal{G}^\pm_\kappa = \mathcal{L}_\kappa\circ P\mathcal{G}^\pm_D \circ\tilde{T}_{\kappa} =  \mathcal{L}_\kappa\circ\tilde{T}_{\kappa}=\mathrm{id}|_{C^\infty_0(\mathring{\bH}^d)},
\end{equation*}
where we exploited that $[P,\tilde{T}_\kappa]=0$ entails that we can exchange the action of $P$ and $\mcL_\kappa$. In addition, we have also used that $P\mathcal{G}^\pm_D=\mathrm{id}|_{C^\infty_0(\mathring{\bH}^d)}$. A similar reasoning entails that $\mathcal{G}^\pm_\kappa\circ P|_{C^\infty_0(\mathring{\bH}^d)} =\mathrm{id}|_{C^\infty_0(\mathring{\bH}^d)}$. The fact that $\mathcal{G}_\kappa^\pm$ satisfy Robin boundary conditions in Equation \eqref{Eq: Boundary conditions} is an immediate consequence of Equation \eqref{Eq: Robin fundamental solution via Fulling - Green}. 
\end{proof}

\begin{remark}\label{Rem: Constrution of Robin}
   In the following, it is convenient to recast Equation \eqref{Eq: Robin fundamental solution via Fulling - Green} at the level of integral kernels, namely, denoting by $G^\pm_D$ the Dirichlet retarded $(-)$ and advanced $(+)$ propagators for the Klein-Gordon operator as per Remark \ref{Rem: D and N Propagators on Hd}
    \begin{equation}
        \label{Eq: Robin fundamental solution via Fulling}
        G^\pm_\kappa \doteq \left(\mathcal{L}_\kappa\otimes\delta\right) \star G^\pm_D \circ (\mathbb{I}\otimes \tilde{T}_{\kappa}).
    \end{equation}
    Here, with a slight abuse of notation $\mathcal{L}_\kappa\otimes\delta$ is acting via convolution on the first entry of $G^\pm_D$, while $\mathbb{I}\otimes \tilde{T}_{\kappa}$ only on the second. Notice that, for any $f\in\mathcal{D}(\bR^d$), both $G^\pm_D(f)$ and $G^\pm_D\left(\tilde{T}_{\kappa}(f)\right)\in\mathcal{S}^\prime_0(\bR^d)$ where smearing against $f$ is a partial evaluation on the second entry, see Equation \eqref{Eq: Dirichlet tempered distributions}. Therefore Proposition \ref{Prop: Convolution} entails that the convolution in Equation \eqref{Eq: Robin fundamental solution via Fulling} is well-defined. Furthermore $G^\pm_\kappa(f)\in\mathcal{S}^\prime_\kappa(\bR^d)$, where $\mathcal{S}^\prime_\kappa(\bR^d)$ is as per Equation \eqref{Eq: Dirichlet tempered distributions}. 
\end{remark}

\begin{remark}
	Observe that we have not stated at this moment that $G^\pm_\kappa$ in Equation \eqref{Eq: Robin fundamental solution via Fulling} are advanced or retarded fundamental solutions since we have no control on their support.
\end{remark}

Starting from Equation \eqref{Eq: Robin fundamental solution via Fulling}, we can derive a notable identity concerning $G^\pm_\kappa$, which extends the result of \cite{Bondurant_2005} to dimensions higher than two. Henceforth, in order to make the various steps more transparent, it will be convenient to work at the level of integral kernels. In addition, we shall set once and for all the notation adopted hereafter. We denote by $G_r\in\mathcal{D}^\prime(\bR^d\times\bR^d)$ the bidistribution on $\mathbb{R}^d$ with integral kernel
\begin{equation}
\label{Eq: GD in terms of G and G+}
   G_r(\underline{x} - \underline{x}', z+z')=\left(\iota^*_z\otimes\mathrm{id}|_{\bR^d}\right)G_{\bR^d}(\underline{x} - \underline{x}', z-z^\prime),
\end{equation}
where $G_{\bR^d}$ is the retarded-minus-advanced fundamental solution of the Klein-Gordon operator $P$ on $(\mathbb{R}^d, \eta)$ while $\iota_z$ is the reflection map as per Definition \ref{Def: Reflected Synge world function}. 

\begin{propd}
\label{Prop: GR in terms of G+ and Gkappa}
   For all $\kappa\in (-\infty,0]$, the integral kernel of $G_\kappa=G^-_\kappa-G^+_\kappa$ where $G^\pm_\kappa$ is as per Equation \eqref{Eq: Robin fundamental solution via Fulling} can be decomposed as
    \begin{equation}\label{Eq: Kappa G}
        G_\kappa = G_N - 2 \kappa (\mathcal{L}_\kappa\otimes\delta)\star G_r, 
    \end{equation}
    where $G_N$ is the Neumann causal propagator as per Equation \eqref{Eq: G_N}.
\end{propd}

\begin{proof} 
In order to avoid a heavy notation, we shall omit the dependence on the $\underline{x}$ and $\underline{x}'$ variables since they play no r\^ole in what follows. Moreover, with a mild abuse of notation, by $K(f)$ we shall mean the partial evaluation against the function $f$ on the second entry of the bidistribution $K$. Combining Equations \eqref{Eq: Robin fundamental solution via Fulling} and \eqref{Eq: GD in terms of G and G+}, we have for all $f \in \mathcal{D}(\mathbb{R}^d)$,
\begin{gather}
\label{Eq: 2 contributions}
\notag
    \left((\mathcal{L}_\kappa \otimes \delta) \star G_D(\tilde{T}_{\kappa}f)\right)(z) = \\  =  \left((\mathcal{L}_\kappa \otimes \delta) \star G_{\bR^d}(\tilde{T}_{\kappa}f)\right)(z) -  \left((\mathcal{L}_\kappa \otimes \delta) \star G_r(\tilde{T}_{\kappa}f)\right)(z),
\end{gather}
where we used Equation \eqref{Eq: G_D} together with Equation \eqref{Eq: GD in terms of G and G+}. We evaluate the two different contributions separately. Focusing on the first one, we can write at the level of integral kernels
\begin{equation}
   \left((\mathcal{L}_\kappa \otimes \delta) \star G_{\bR^d}(T_{\kappa}f)\right)(z) = \int_{\mathbb{R}^2}  \, \mathcal{L}_\kappa(z') G_{\bR^d}(z -z'-\tilde{z})\left(f^\prime(\tilde{z})+\kappa f(\tilde{z})\right)d\tilde{z} \, dz' ,
\end{equation}
where we used that, since the underlying background is translation invariant, the causal propagator on $\mathbb{R}^d$ is a function only of the difference of its arguments, namely $G_{\bR^d}(z^\prime,\tilde{z})=G_{\bR^d}(z^\prime-\tilde{z})$. Using the change of variables $\tilde{z}\mapsto x\doteq z-z^\prime-\tilde{z}$ and then $z^\prime\mapsto y\doteq z-z^\prime-x$ we end up with 
\begin{gather*}
\left((\mathcal{L}_\kappa \otimes \delta) \star G_{\bR^d}(T_{\kappa}f)\right)(z) = \int_{\mathbb{R}^2}\mathcal{L}_\kappa(z-x-y)G_{\bR^d}(x)\left(f^\prime(y)+\kappa f(y)\right)dx \, dy=\\
\int_{\mathbb{R}^2}-\left(\frac{d}{dy}-\kappa\right)\mathcal{L}_\kappa(z-x-y)G_{\bR^d}(x)f(y)dx \, dy\overset{\scriptstyle y \mapsto -y}{=}\\
=\int_{\mathbb{R}^2}\left(\frac{d}{dy}+\kappa\right)\mathcal{L}_\kappa(z-x+y)G_{\bR^d}(x)f(-y)dx \, dy=\int\limits_{\bR} G_{\bR^d}(y+z)f(-y)dy,
\end{gather*}
which entails
\begin{equation}
\label{Eq: 1st contribution}
    \left((\mathcal{L}_\kappa \otimes \delta) \star G_{\bR^d}(T_{\kappa}f)\right)(z)=G_{\bR^d}(f)(z)
\end{equation}
For what concerns the second contribution to Equation \eqref{Eq: 2 contributions}, we can use the changes of variables $\tilde{z}\mapsto x\doteq z-z^\prime+\tilde{z}$ and $z^\prime\mapsto y\doteq x+z^\prime-z$ to obtain
\begin{gather*}
	\left((\mathcal{L}_\kappa \otimes \delta) \star G_r(T_{\kappa}f)\right)(z) = \int_{\mathbb{R}^2}\mathcal{L}_\kappa(y+x-z)G_r(x)\left(f^\prime(y)+\kappa f(y)\right)dx \, dy=\\
	\int_{\mathbb{R}^2}-\left(\frac{d}{dy}-\kappa\right)\mathcal{L}_\kappa(y+x-z)G_{\bR^d}(x)f(y)dx \, dy.
\end{gather*}
Adding and subtracting to this expression $ 2 \kappa \mathcal{L}_\kappa \star G_r(f)$, we end up with
\begin{equation}
\label{Eq: 2nd contribution}
    \left((\mathcal{L}_\kappa \otimes \delta) \star G_r(T_{\kappa}f)\right)(z)=-G_r(f)(z)+2 \kappa ((\mathcal{L}_\kappa \otimes \delta) \star G_r(f))(z).
\end{equation}
Combining together Equations \eqref{Eq: 1st contribution} and \eqref{Eq: 2nd contribution}, we obtain the sought result. 
\end{proof}

\noindent As a consistency check, it is worth observing that, in the case $\kappa=0$ Equation \eqref{Eq: Kappa G} coincides with the Neumann retarded-minus-advanced propagator as expected. In the following we will use this result to prove that $G^\pm_\kappa$ as per Equation \eqref{Eq: Robin fundamental solution via Fulling} abide by the support property encoded in Equation \eqref{Eq: Support at the boundary flat}. To this end, we need the following two ancillary results.

\begin{lemd}\label{Lem: First Figata}
	Given the operator $\mcL_\kappa$ as per Equation \eqref{Eq: G_kappa}, let $\delta(2\sigma_-)\in\mathcal{D}^\prime(\bR^d\times\bR^d),$ be the bi-distribution whose integral kernel is $$\delta((t-t^\prime)^2-(x_1-x^\prime_1)^2-\ldots-(x_{d-2}-x'_{d-2})^2-(z+z^\prime)^2).$$ It holds that
	$$\text{supp}\left(\left(\mathcal{L}_\kappa \otimes\delta\right)\star\delta(2\sigma_-)\right)\cap(\bH^d\times\bH^d)\subset \text{supp}(\Theta(2\sigma_-))\cap(\bH^d\times\bH^d),$$
	where $\Theta$ denotes the Heaviside step function. 
\end{lemd} 

\begin{proof}
	We work at the level of integral kernels and, not to burden the notation, we omit to indicate explicitly the dependency on the coordinates relative to the directions tangent to the boundary. In addition, with a slight abuse of notation, for a reason which will become clear in a moment, we set $\tau^2 \doteq (t-t^\prime)^2-(x_1-x^\prime_1)^2-\ldots-(x_{d-2}-x'_{d-2})^2$.  Equation \eqref{Eq: Kappa G} entails that we are interested in 
	\begin{flalign*}
		 ((\mathcal{L}_\kappa\otimes\delta) \star \delta(2\sigma_-))(z,z') = - \int_{\mathbb{R}} d\tilde{z} \, \Theta(\tilde{z} - z) e^{-\kappa(z - \tilde{z})} \delta (\tau^2 - (\tilde{z} +z')^2),
	\end{flalign*}    
which entails that $\tau^2\geq 0$, else $\delta(\tau^2-(\tilde{z}+z^\prime)^2)=0$. Bearing this in mind and considering $\tau^2>0$, we use the following distributional identity
\begin{equation*}
    \delta (\tau^2 - (z + z')^2) = \frac{1}{2 |\tau|} [\delta(|\tau| + z + z') + \delta(|\tau| - z - z')] = \frac{1}{2 |\tau|} \delta(|\tau| - z - z'),
\end{equation*}
which holds true for $z,z' \in \mathbb{H}^d$. Thus, we have that
\begin{flalign}
((\mathcal{L}_\kappa\otimes\delta) \star \delta(2\sigma_-))(z,z') &= -\frac{1}{2|\tau|} \int_{\mathbb{R}} d\tilde{z} \, \Theta(\tilde{z} - z) e^{-\kappa(z-\tilde{z})} \delta(- |\tau| +\tilde{z}+z')\notag \\ \notag 
		& =  \frac{1}{2|\tau|} \Theta(|\tau| - z - z') e^{-\kappa(-|\tau| + z + z')} \\ & = -\frac{1}{2|\tau|} \Theta(2\sigma_-) e^{-\kappa(-|\tau| + z +z')} \label{Eq: Aux2}, 
	\end{flalign}
where we exploited that, on $\bH^d\times\bH^d$, $\Theta(2\sigma_-)=\Theta((|\tau| +z +z')(|\tau| -z - z'))=\Theta(|\tau| - z  - z')$.

In order to complete the analysis we need to investigate what happens as $\tau=0$. Note that, assuming $z+z' > 0$, namely if at least one of the two points lies in $\mathring{\mathbb{H}}^d$, we obtain that for $|\tau|$ sufficiently small $\Theta (|\tau| - z- z') = 0$ and, therefore, the proof is complete. Otherwise, if $z+z' = 0$, the sought result descends via a limiting procedure starting from Equation \eqref{Eq: Aux2}, observing that $((\mathcal{L}_{\kappa} \otimes \delta) \star \delta(-2\sigma_-))$ yields a term proportional up to smooth terms to $\frac{\Theta(\tau^2)}{|\tau|}$.
\end{proof}

\begin{lemd}\label{Lem: Second Figata}
	Given the operator $\mcL_\kappa$ as per Equation \eqref{Eq: G_kappa} and denoting by $\Theta(2\sigma_-)\in\mathcal{D}^\prime(\bR^d\times\bR^d)$ the bi-distribution whose integral kernel is $$\Theta((t-t^\prime)^2-(x_1-x^\prime_1)^2-\ldots-(x_{d-2}-x'_{d-2})^2-(z+z^\prime)^2),$$ it holds that $$\text{supp}\left(\left(\mathcal{L}_\kappa \otimes\delta\right)\star\Theta(2\sigma_-)\right)\cap(\bH^d\times\bH^d)\subset \text{supp}(\Theta(2\sigma_-))\cap(\bH^d\times\bH^d).$$
\end{lemd} 

\begin{proof}
Also in this case we work at the level of integral kernels  and, for simplicity of the notation, we omit to indicate explicitly the dependency on the coordinates relative to the directions tangent to the boundary. In addition, we set $\tau^2 \doteq (t-t^\prime)^2-(x_1-x^\prime_1)^2-\ldots-(x_{d-2}-x'_{d-2})^2$, with a slight abuse of notation. Equation \eqref{Eq: Kappa G} entails that we are interested in 
\begin{flalign*}
	((\mathcal{L}_\kappa\otimes\delta) \star \Theta(2\sigma_-))(z,z') = -\int_{\mathbb{R}} d\tilde{z} \, \Theta( \tilde{z} - z) e^{-\kappa(z-\tilde{z})} \Theta (- \tau^2 + (\tilde{z} +z')^2),
\end{flalign*}  
which implies that $\tau^2 \ge 0$, else $\Theta(\tau^2-(\tilde{z} + z')^2) = 0$.
We observe that $\Theta(\tilde{z} - z)$ entails $0 < z < \tilde{z}$ while $\Theta(\tau^2 - (\tilde{z} +z')^2)$ entails that $\tilde{z}\in(-|\tau|-z^\prime,|\tau|-z^\prime)$. These conditions are compatible provided that $z < |\tau| - z^\prime$ which entails $\sigma_- > 0$ if we restrict the attention to $\bH^d\times\bH^d$ where $z+z^\prime>0$. As a consequence 
$$\Theta(\tilde{z} - z)\Theta (\tau^2 - (\tilde{z} +z')^2)=\Theta(|\tau| - (z+z^\prime))\Theta(z-\tilde{z})\Theta (\tau^2 - (\tilde{z} +z')^2),$$
but, on half-Minkowski spacetime $\Theta(|\tau| - (z+z^\prime))=\Theta(2\sigma_-)$ which completes the proof.
\end{proof}

Let us briefly comment on the $d=2$ massless case, although already covered in the seminal paper by Bondurant and Fulling \cite{Bondurant_2005}.   

\begin{example}
\label{Ex: 2D massless case BF coefficients}
A direct computation using Equation \eqref{Eq: GD in terms of G and G+} entails that the retarded Robin propagator for a real, massless scalar field on two-dimensional half-Minkowski spacetime $(\mathbb{H}^2,\eta)$ can be written as
\begin{equation}
\label{Eq: 2D massless case BF pure sigma}
G^-_\kappa(t,z;t',z')
= \Theta(t-t')\left[
\Theta(2\sigma)
+
\left(
-1+2e^{-\kappa(t-t'-z-z')}
\right)
\Theta(2\sigma_-)
\right],
\end{equation}
where $\sigma$ denotes the Synge world function as per Definition \ref{Def: Synge world function} and $\sigma_-$ its reflected counterpart as in Equation \eqref{Eq: reflected Synge world function}. We now rewrite the reflected contribution as a genuine power series in $\sigma_-$. To this end, set
$$
\tau \doteq t-t',
\qquad
s \doteq z+z'.
$$
Since $
2\sigma_-=\tau^2-s^2,$ on the support of $\Theta(t-t')\Theta(2\sigma_-)$ one has
$$
\tau=\sqrt{s^2+2\sigma_-}.
$$
Hence, away from the boundary corresponding to $s=0$, the Robin-dependent factor becomes
$$
-1+2e^{-\kappa(t-t'-z-z')} =
-1+2\exp\left[-\kappa\left(\sqrt{s^2+2\sigma_-}-s\right)\right].
$$
The argument of the exponential can be recast in the form
$$
-\kappa\left(\sqrt{s^2+2\sigma_-}-s\right) = \sum_{m=1}^{\infty}
\alpha_m (s, \kappa) \sigma_-^m, \qquad  
\alpha_m(s,\kappa)
\doteq
-\kappa
\binom{\frac12}{m}
\frac{2^m}{s^{2m-1}},
\quad m\geq 1.$$
Then
$$
\exp\left[-\kappa\left(\sqrt{s^2+2\sigma_-}-s\right)\right] = \sum_{q=0}^{\infty}
E_q(s,\kappa)\sigma_-^q,
$$
where
$$ E_q(s,\kappa)
\doteq
\frac{1}{q!}
B_q\left(1!\alpha_1,2!\alpha_2,\dots,q!\alpha_q\right), \quad E_0(s,\kappa)=1,
$$
and $B_q$ denotes the complete Bell polynomial. Therefore Equation \eqref{Eq: 2D massless case BF pure sigma} can be rewritten as
\begin{flalign}
\label{Eq: 2D massless case BF coefficients}
G^-_\kappa(t,z;t',z')
 = \Theta(t-t')
\left[
\Theta(2\sigma)
+
\Theta(2\sigma_-)
\sum_{q=0}^{\infty}
c_q(z+z',\kappa)\sigma_-^q
\right],
\end{flalign}
with
$$
c_q(s,\kappa)
\doteq
2E_q(s,\kappa)-\delta_{q0}.
$$
Equivalently,
$$
c_0(s,\kappa)=1,
\qquad
c_q(s,\kappa)=2E_q(s,\kappa)
\quad\text{for }q\geq 1.
$$
Thus the reflected part admits an expansion in powers of $\sigma_-$ whose coefficients depend on  $s=z+z'$ and on the Robin parameter $\kappa$, but not on $\sigma_-$ itself. In addition, the reflected coefficients above are manifestly symmetric, a property enjoyed by the direct ones as well, \textit{cf}., \cite{Moretti_2000}. Notice, however, that this expansion is valid only for $s>0$ and it is not uniform at $z=z'=0$.
\end{example}

In the following we discuss another notable example where Equation \eqref{Eq: Kappa G} can be made more explicit, namely, the case of the half-space in $d=4$ dimensions. This serves also as an inspiration for the analysis in Section \ref{Sec: Hadamard Recursion Relations}.

\begin{example}
\label{Ex: 4D massless case BF}
Let us consider the $4$-dimensional half-Minkowski spacetime $(\mathbb{H}^4, \eta)$ and the massless Klein-Gordon operator $m=0$. Working still at the level of integral kernels and omitting for simplicity of the notation to indicate all directions tangent to the boundary, Equation \eqref{Eq: Kappa G} entails that we are interested in evaluating
\begin{flalign*}
    2 \kappa (\mathcal{L}_\kappa \star G_r)(z,z') &= 2 \kappa \int_{\mathbb{R}} d\tilde{z} \, \mathcal{L}_\kappa (z - \tilde{z}) G_r(\tilde{z}, z') \\ 
    & = - \frac{2 \kappa}{\pi}\mathrm{sgn}(t-t^\prime) \int_{\mathbb{R}} d\tilde{z} \, \Theta( \tilde{z} - z) e^{-\kappa(z- \tilde{z})} \delta (-\tau^2 + (\tilde{z} +z')^2),
\end{flalign*} 
where we set $\tau^2 \doteq (t-t')^2 - (x-x')^2 -(y-y')^2$. Assuming $\tau^2 > 0$, can therefore apply Lemma \ref{Lem: First Figata} to infer that
\begin{flalign}
    2 \kappa& (\mathcal{L}_\kappa \star G_r) (z,z') =\notag\\
    &=-\frac{2\kappa}{\pi|\tau|}\mathrm{sgn}(t-t^\prime) \left[ \Theta(|\tau| -z -z') e^{-\kappa(-|\tau| +z+z')} + \Theta(-|\tau| -z-z')e^{-\kappa(|\tau|+z+z')} \right],\label{Eq: Aux1}
\end{flalign}
where we set $|\tau| \doteq +\sqrt{(t-t')^2 - (x-x')^2 - (y-y')^2}$. Hence the Robin propagator restricted to $\bH^d\times\bH^d$ reads
\begin{equation}\label{Eq: Gkappa sigma}
	G_\kappa(\tau, z,z') =\frac{\mathrm{sgn}(t-t^\prime)}{2\pi}\left(\delta(\sigma) + \delta(\sigma_-) - \frac{2\kappa}{|\tau|} \Theta(\sigma_-) e^{-\kappa(-|\tau| +z+z')}\right). 
\end{equation}
where $\sigma$ is the Synge world function as per Definition \ref{Def: Synge world function}, while $\sigma_-$ is the reflected counterpart as per Equation \eqref{Eq: reflected Synge world function H^d}. Observe that the limiting case $\tau=0$ can be dealt with as in Lemma \ref{Lem: First Figata}. To conclude this example, we make the following two important observations:
\begin{itemize}
	\item[\ding{104}] Equation \eqref{Eq: Gkappa sigma} entails that $G^-_\kappa=\Theta(t-t^\prime)G_\kappa$ and $G^+_\kappa=-\Theta(t^\prime-t)G_{\kappa}$ abide by Equation \eqref{Eq: Support at the boundary flat} and therefore they are retarded $(-)$ and advanced $(+)$ propagators in the sense of Definition \ref{Def: SolFond on boundary flat}.
	\item[\ding{104}] We can rewrite $G^-_\kappa$ as a series in powers of $\sigma_-$, namely Equation \eqref{Eq: Gkappa sigma} can be rewritten as
	\begin{flalign}
		\notag G^-_\kappa& (t,\underline{x},t', \underline{x}') =\\ \notag &= \frac{\Theta(t-t')}{2\pi} \left[\delta(\sigma) + \delta(\sigma_-) - \frac{2\kappa}{|\tau|} \sum_{j=0}^{\infty} \frac{(-2\kappa)^j}{j!} \frac{1}{(|\tau| + z + z')^j} (\sigma_{-})^j \Theta(\sigma_-) \right]\notag \\
        &=\frac{\Theta(t-t')}{2\pi} \left[\delta(\sigma) + \delta(\sigma_-) + \Theta(\sigma_-)\sum_{j=0}^{\infty} d_j(z+z^\prime,\kappa)\,\sigma_-^{\,j}\right],
        \label{Eq: 4D massless case BF}
	\end{flalign} 
\end{itemize}
where
$$d_j(z+z^\prime,\kappa)=2\kappa\sum_{n=0}^{j}A_n(z+z^\prime)\,E_{\,j-n}(z+z^\prime,\kappa),
\qquad
A_n(z+z^\prime)=\frac{(-1)^n}{(z+z^\prime)^{2n+1}}\frac{\binom{2n}{n}}{2^{\,n}},$$
while
$$E_q(z+z^\prime,\kappa)=\frac{1}{q!}\,B_q\!\big(1!c_1,\,2!c_2,\,\dots,\,q!c_q\big),
\qquad E_0=1,$$
where \begin{equation*}
    \quad
c_m(z+z^\prime,\kappa)=\frac{\kappa\,2^{\,m}}{(z+z^\prime)^{2m-1}}\binom{\tfrac12}{m}\ \ (m\ge1),
\end{equation*}
$B_q$ being the complete Bell polynomials.In addition, observe that the reflected coefficients obtained above are manifestly symmetric, just as their direct counterparts, \textit{cf.}, ~\cite{Moretti_2000}.

\end{example}

\noindent We conclude the section proving one of the main results of this paper, namely that Equation \eqref{Eq: Robin fundamental solution via Fulling} identifies advanced and retarded propagators as per Definition \ref{Def: SolFond on boundary}. For technical reasons we separate the odd from the even case, starting from the latter.

\begin{propd}\label{Prop: Propagators in even dimension}
	Let $(\bH^{d}, \eta)$, $d\geq 2$ be the $d$-dimensional half-Minkowski spacetime as per Equation \eqref{Eq: half Minkowski} and consider the massive Klein-Gordon operator $P$ as per Equation \eqref{Eq: KG equation}. Then $G^\pm_\kappa$ as per Equation \eqref{Eq: Robin fundamental solution via Fulling} are the advanced and retarded propagators for $P$ with Robin boundary conditions in the sense of Definition \ref{Def: SolFond on boundary}.
\end{propd}

\begin{proof}
Let us consider Equation \eqref{Eq: Robin fundamental solution via Fulling} and in particular the representation as in Equation \eqref{Eq: Kappa G} of the associated retarded-minus-advanced fundamental solution. Per construction this is compatible with the dynamics, see Equation \eqref{Eq: Boundary and PDE} and with the boundary conditions, see Equation \eqref{Eq: Boundary conditions}. We need to check the causal support of the $G_\kappa$. This distribution is comprised of two terms. The first one is $G_N$ whose associated $G^\pm_N$ are compatible with Equation \eqref{Eq: Support at the boundary flat} as one can infer per direct inspection from Equation \eqref{Eq: G_N}.
Therefore we need only to focus on $\textrm{supp}((\mathcal{L}_\kappa\otimes\delta)\star G_r)$. Using Equation \eqref{Eq: Causal Propagator in d Minkowski}, we can derive an exact expression for $G_r$, but, for our purposes, it is only relevant that, in even dimensions, it can be written as a linear combination of terms which are proportional either to $\delta^{(n)}(2\sigma_-)$, $n\geq 0$ or to $\Theta(2\sigma_-)F(\sigma_-)$ where $F$ is suitable linear combination of Bessel functions which is smooth in its arguments. In odd dimensions, instead, only terms of the second kind appear. Yet
\begin{itemize}
	\item[\ding{104}] using the properties of the convolution $\left(\mathcal{L}_\kappa \otimes\delta\right)\star\delta^{(n)}(2\sigma_-)=\frac{d^n}{d\sigma_-^n}\left(\mathcal{L}_\kappa \otimes\delta\right)\star\delta(2\sigma_-)$. Lemma \ref{Lem: First Figata} entails that $\text{supp}\left(\left(\mathcal{L}_\kappa\otimes\delta\right)\star\delta(2\sigma_-)\right)\cap(\bH^d\times\bH^d)\subseteq\text{supp}(\Theta(2\sigma_-))\cap(\bH^d\times\bH^d)$. Since derivatives shrink at most the support, these terms are causally supported, 
	\item[\ding{104}] if we consider $\Theta(2\sigma_-)F(\sigma_-)$, then we are interested in controlling the support properties of 
	$$\left(\mathcal{L}_\kappa \otimes\delta\right)\star\Theta(2\sigma_-)F(\sigma_-),$$
	where $F$ is such that the convolution is still well-defined. Yet, we can apply Lemma \ref{Lem: Second Figata} since we can include $F$ in the statement on account of the observation that the proof relies only on the support properties of the Heaviside distributions, which are left unchanged. This reasoning applies in particular to $G_r$ in odd spacetime dimensions.
\end{itemize}
Gathering these pieces of information we can infer the sought conclusion.
\end{proof}

\noindent As a last step, we prove uniqueness of $G^\pm_\kappa$ and we make contact with the spectral representation of the advanced and retarded propagators employed in \cite{Dappiaggi-Drago_2019}.

\begin{propd}
\label{Prop: Spectral Uniqueness}
The bi-distributions $G^\pm_\kappa\in\mathcal{D}^\prime(\bH^d\times\bH^d)$ as per Equation \eqref{Eq: Robin fundamental solution via Fulling} are the advanced $(+)$ and retarded $(-)$ propagators for the massive Klein-Gordon operator $P$ with Robin boundary conditions in the sense of \cite[Thm. 30]{Dappiaggi-Drago_2019}.
\end{propd}

\begin{proof}
Starting from Equation \eqref{Eq: Kappa G}, we consider $G_N=G_{\bR^d}+(\iota^*_z\otimes\mathbb{I})G_{\bR^d}$. Setting the notation $x=(t,x_\perp,z)\in\bR^d$ and similarly for $x^\prime\in\bR^d$, we recall that on Minkowski spacetime we can rewrite $G_{\bR^d}$ in Fourier modes as
$$G_{\bR^d}(x,x^\prime)=\int\limits_{\bR^{d-2}}\frac{dk_\perp}{(2\pi)^{d-2}}e^{ik_\perp(x_\perp-x^\prime_\perp)}\int\limits_\bR \frac{dk_z}{2\pi} e^{ik_z(z-z^\prime)}\frac{\sin\omega(t-t^\prime)}{\omega},$$
where we are working at the level of integral kernels and where $\omega^2=|k_\perp|^2+k^2_z+m^2$. Observe that $k_\perp\in\bR^{d-2}$ and that, consequently,
$$G_r(x,x^\prime)=(\iota^*_z\otimes\mathbb{I})G_{\bR^d}(x,x^\prime)=\int\limits_{\bR^{d-2}}\frac{dk_\perp}{(2\pi)^{d-2}}e^{ik_\perp(x_\perp-x^\prime_\perp)}\int\limits_\bR\frac{dk_z}{2\pi} e^{ik_z(z+z^\prime)}\frac{\sin\omega(t-t^\prime)}{\omega}.$$
This allows to evaluate the remaining term, namely, up to the multiplicative factor $-2\kappa$
\begin{gather*}
(\mathcal{L}_\kappa\otimes\delta)\star G_r(x,x^\prime)=\int\limits_0^\infty d\tilde{z} e^{-\kappa\tilde{z}}\int\limits_{\bR^{d-2}}\frac{dk_\perp}{(2\pi)^{d-2}}e^{ik_\perp(x_\perp-x^\prime_\perp)}\int\limits_\bR dk_z e^{ik_z(z+z^\prime+\tilde{z})}\frac{\sin\omega(t-t^\prime)}{\omega}\\ =
\int\limits_{\bR^{d-2}} \frac{dk_\perp}{(2\pi)^{d-2}}e^{ik_\perp(x_\perp-x^\prime_\perp)}\int\limits_\bR\frac{dk_z}{2\pi} \frac{e^{ik_z(z+z^\prime)}}{ik_z - \kappa}\frac{\sin\omega(t-t^\prime)}{\omega}.
\end{gather*}
Putting together all these identities we obtain
\begin{gather*}
G_\kappa(x,x^\prime)=  \\=\int\limits_{\bR^{d-2}}\frac{dk_\perp}{(2\pi)^{d-2}}e^{ik_\perp(x_\perp-x^\prime_\perp)}\int\limits_\bR \frac{dk_z}{2\pi} \left(e^{ik_z(z-z^\prime)}+e^{ik_z(z+z^\prime)}\left(1-\frac{2\kappa}{\kappa-ik_z}\right)\right) \frac{\sin\omega(t-t^\prime)}{\omega}\\
=\int\limits_{\bR^{d-2}}\frac{dk_\perp}{(2\pi)^{d-2}}e^{ik_\perp(x_\perp-x^\prime_\perp)}\int\limits_0^\infty dk_z \Psi_\kappa(z)\overline{\Psi_\kappa(z^\prime)} \frac{\sin\omega(t-t^\prime)}{\omega},
\end{gather*}
where $\Psi_\kappa(z)=\frac{1}{\sqrt{2\pi}}\left(e^{-ik_zz}-\frac{\kappa+ik_z}{\kappa-ik_z}e^{ik_z z}\right)$. One can recognize that, given two test-functions $f,f^\prime\in\mathcal{D}(\mathring{\mathbb{H}}^d)$, this last formula entails
\begin{gather*}
	G_\kappa(f,f^\prime)=\int\limits_{\bR^2}dt \, dt^\prime\left(f,A_\kappa^{-\frac{1}{2}}\sin(A^{\frac{1}{2}}_\kappa(t-t^\prime))f^\prime\right),
\end{gather*}
where $A_\kappa$ is the self adjoint extension of $\Delta+m^2$ on $(\bH^{d-1},\delta)$ with Robin boundary conditions, see Appendix \ref{App: Boundary triples}. Here $\Delta$ is the positive Laplace operator, while $(\cdot , \cdot)$ denotes the standard $L^2$-pairing on $\bH^{d-1}$. This is nothing but the same conclusion drawn in Theorem \ref{Thm: 30 Dappiaggi}.
\end{proof}

Proposition \ref{Prop: Spectral Uniqueness} entails that we can exploit the analysis of \cite{Dappiaggi-Drago_2019} to conclude that the advanced and retarded Green's operators are linear maps 
$$\mathcal{G}^\pm_\kappa:C^\infty_0(\bH^d)\to C^\infty_\kappa(\bH^d).$$

\begin{remark}
	An alternative way to realize $\mathcal G^\pm_\kappa$ on $C^\infty_0(\bH^d)$ is to consider the associated propagators $G^\pm_\kappa$ as per Equation \eqref{Eq: Robin fundamental solution via Fulling}. These can be read as the restriction to $\bH^d\times\bH^d$ of bidistributions on $\bR^d$, here denoted by $\widetilde G^\pm_\kappa\in\mathcal D'(\bR^d\times\bR^d)$ to avoid possible confusion.
	If $f\in C^\infty_0(\bH^d)$ and $f^0\in\mathcal E'(\bR^d)$ denotes its extension, namely $f^0=\Theta(z)f$ with $\Theta(0)=1$, then the partial evaluation of $\tilde{G}^\pm_\kappa$ against $f^0$ on the second entry
	is well defined on account of H\"ormander's criterion, see Theorem \ref{Thm: Hormander criterion}. 
\end{remark}

Yet, having established the support properties of $G^\pm_\kappa$ in Proposition \ref{Prop: Propagators in even dimension}, we can go one step further and extend to our scenario the results of \cite{Baer_2015}. More precisely, working at the level of Green's operators, we can infer that one can extend continuously $\mathcal{G}^\pm_\kappa$ to operators 
\begin{equation}\label{Eq: Extend Domain flat}
\mathcal{G}^-_\kappa: C^\infty_{\mathrm{pc}}(\bH^d)\to C^\infty_\kappa(\bH^d)\;\mathrm{and}\; \mathcal{G}^+_\kappa:C^\infty_{\mathrm{fc}}(\bH^d)\to C^\infty_\kappa(\bH^d),
\end{equation}
where the subscripts $\mathrm{fc/pc}$ stand respectively for future and past compact, namely
$$C^\infty_{\mathrm{pc}}(\bH^d)\doteq\{f\in C^\infty(\bH^d)\;|\;\exists t_f\in\bR\;\mathrm{for}\;\mathrm{which}\;f=0\;\forall t<t_f\},$$
while
$$C^\infty_{\mathrm{fc}}(\bH^d)\doteq\{f\in C^\infty(\bH^d)\;|\;\exists t_f\in\bR\;\mathrm{for}\;\mathrm{which}\;f=0\;\forall t>t_f\}.$$
In addition it holds that
\begin{equation}\label{Eq: Extended Domains 22}
P\circ\mathcal{G}^\pm_\kappa=\mathrm{id}|_{C^\infty_{\mathrm{fc/pc}}(\bH^d)}\;\mathrm{and}\;\mathcal{G}^\pm_\kappa\circ P|_{C^\infty_{\mathrm{fc/pc},\kappa}(\bH^d)}=\mathrm{id}|_{C^\infty_{\mathrm{fc/pc},\kappa}(\bH^d)},
\end{equation}
where $C^\infty_{\mathrm{pc/fc},\kappa}(\bH^d)=C^\infty_{\mathrm{pc/fc}}(\bH^d)\cap C^\infty_\kappa(\bH^d)$.

All the properties of the advanced and retarded fundamental solutions for the Klein-Gordon operator with Robin boundary conditions can now be combined together to give a characterization of the space of smooth solutions of Equation \eqref{Eq: KG equation} with Robin boundary conditions in terms of an exact sequence.

\begin{propd}\label{Prop: Exact Sequence flat}
    Let $P$ be the Klein-Gordon operator as per Equation \eqref{Eq: KG equation} with Robin boundary conditions and denote by $\mathcal{G}_\kappa=\mathcal{G}^-_\kappa-\mathcal{G}^+_\kappa$ the retarded-minus-advanced Green's operator constructed out $\mathcal{G}^\pm_\kappa$ as per Theorem \ref{Thm: Constrution of Robin}. Then, introducing the space of smooth and timelike compact functions, $C^\infty_{\mathrm{tc}}(\bH^d)\doteq C^\infty_{\mathrm{pc}}(\bH^d)\cap C^\infty_{\mathrm{fc}}(\bH^d)$, the following is an exact sequence
\begin{flalign*}
\xymatrix{
	0\ar[r] & C^\infty_{\mathrm{tc}, \kappa}(\bH^d) \ar[r]^{P} & C^\infty_{\mathrm{tc}}(\bH^d)\ar[r]^{\mathcal{G}_\kappa} & C^\infty_{\kappa}(\bH^d) \ar[r]^{P}& C^\infty(\bH^d)\ar[r] & 0},
\end{flalign*}
where $C^\infty_{\mathrm{tc},\kappa}(\bH^d)$ is the collection of smooth and timelike compact functions on $\bH^d$ abiding by Robin boundary conditions. As a consequence there exists an isomorphism of topological vector spaces between $\frac{C^\infty_{\mathrm{tc},\kappa}(\bH^d)}{P[C^\infty_{\mathrm{tc},\kappa}(\bH^d)]}$ and $\ker(P)|_{C^\infty_{\kappa}(\bH^d)}$, the space of smooth solutions of the Klein-Gordon equation abiding by Robin boundary conditions.
\end{propd}

\begin{proof}
    The first arrow in the sequence entails that $P$ is injective when acting on $C^\infty_{\mathrm{tc}}(\bH^d)$. As a matter of fact, given $f\in C^\infty_{\mathrm{tc}, \kappa}(\bH^d)$ such that $Pf=0$, then $\mathcal{G}^+_{\kappa} (Pf)=f=0$. 
    
    The second arrow of the sequence asserts that $\mathrm{Im}(P)=\ker(\mathcal{G}_\kappa)$. The inclusion $\subseteq$ is a direct consequence of $\mathcal{G}^\pm_\kappa \circ P = \mathrm{id}$ on $C^\infty_{\mathrm{tc}, \kappa}(\bH^d)$. To prove the converse, suppose that $f\in\ker\mathcal{G}_\kappa$. Since $\mathcal{G}_{\kappa} = \mathcal{G}_k^{-} - \mathcal{G}_k^+$, this entails that $h=\mathcal{G}^+_\kappa(f)=\mathcal{G}^-_\kappa(f)\in C^\infty_{\mathrm{tc}, \kappa}(\bH^d).$ In other words, $f=Ph$ which is the sought conclusion. 
    
    The third arrow codifies instead that $\mathrm{Im}(\mathcal{G}_\kappa)=\ker(P)$ on $C^\infty_\kappa(\bH^d)$. The inclusion $\subseteq$ is a direct consequence of the defining properties of $\mathcal{G}^\pm_\kappa$. Hence, assume $\Phi\in\ker (P)$ and consider $\chi\in C^\infty(\bR)$ such that $\chi=\chi(t)$ is equal to $1$ for $t>t_1$ while it vanishes for $t<t_0$. Setting $\Phi^+=\chi\Phi$ and $\Phi^-=(1-\chi)\Phi$, we observe that $\Phi^\pm\in C^\infty_{\mathrm{pc/fc},\kappa}(\bH^d)$. Furthermore $P\Phi=0$ entails $P\Phi^+=-P\Phi^-\in C^\infty_{\mathrm{tc}}(\bH^d)$. The support properties of $\mathcal{G}^\pm_\kappa$ guarantee both that $\mathcal{G}^-_\kappa(P\Phi^+)=\Phi^+$ and that $\mathcal{G}^+_\kappa(P\Phi^+)=-\Phi^-$. Hence $\Phi=\mathcal{G}_\kappa(P\Phi^+)$, namely $\ker(P)\subseteq\mathrm{Im}(\mathcal{G}_\kappa)$ on $C^\infty_\kappa(\bH^d)$. 

    The last arrow entails instead that $P$ is surjective on $C^\infty(\bH^d)$. Similarly to the preceding discussion, given $\Phi\in C^\infty_\kappa(\bH^d)$, we split it as $\Phi=\Phi^++\Phi^-$, where $\Phi^\pm\in C^\infty_{\mathrm{pc/fc}}(\bH^d)$. Setting $h=\mathcal{G}^-_{\kappa} \Phi^++\mathcal{G}^+_{\kappa}\Phi^-\in C^\infty_\kappa(\bH^d)$ we can infer by direct inspection that $Ph=\Phi^++\Phi^-=\Phi$. This concludes the proof since the last statement is a direct consequence of the properties of an exact sequence of vector spaces, combined with the property that all arrows are implemented by continuous maps.
\end{proof}

To conclude the section we recall that \cite[Thm. 30]{Dappiaggi-Drago_2019} establishes also uniqueness of $G^\pm_\kappa$ in terms of their spectral decomposition. We can strengthen this statement as follows.   

\begin{propd}
\label{Prop: Uniqueness}
The maps $\mathcal{G}^\pm_\kappa$, whose integral kernels are as per Equation \eqref{Eq: Robin fundamental solution via Fulling}, are the unique advanced $(+)$ and retarded $(-)$ Green's operators for the massive Klein-Gordon operator $P$ with Robin boundary conditions in the sense of Definition \ref{Def: SolFond on boundary}.
\end{propd}
\begin{proof}
    Assume that there exist two retarded Green's operators $\mathcal{G}^-_\kappa$ and $\widetilde{\mathcal{G}}^-_\kappa$ abiding by the underlying defining properties. This entails in particular that also $\widetilde{\mathcal{G}}^-_\kappa$ can be extended continuously to a linear map on $C^\infty_{\mathrm{pc}}(\bH^d)$. Keeping in mind this observation, consider $\Delta\mathcal{G}^-_\kappa=\mathcal{G}^-_\kappa-\widetilde{\mathcal{G}}^-_\kappa$. In view of our assumptions
$$P\Delta\mathcal{G}^-_\kappa=0\;\mathrm{and}\; (\partial_z+\kappa)\Delta\mathcal{G}^-_\kappa(f)=0\quad\forall f\in C^\infty_0(\bH^d).$$
Assume there exists $\tilde{f}\in C^\infty_0(\bH^d)$ such that $\Phi_{\tilde{f}}=\Delta\mathcal{G}^-_\kappa(\tilde{f})\neq 0$. On account of the support properties of the retarded Green's operators, $\Phi_{\tilde{f}}\in C^\infty_{pc,\kappa}(\bH^d)$. This entails that 
$$\Phi_{\tilde{f}}=P\mathcal{G}^-_\kappa\Phi_{\tilde{f}}=\mathcal{G}^-_\kappa P\Phi_{\tilde{f}}=0,$$
where we used Equation \eqref{Eq: Extend Domain flat} in the first equality and Equation \eqref{Eq: Extended Domains 22} in the second. This gives a contradiction which entails that $\Delta\mathcal{G}^-_\kappa=0$. Repeating the same line of reasoning for $\mathcal{G}^+_\kappa$ allows us to infer the sought conclusion.
\end{proof}

\section{Robin Hadamard States on \texorpdfstring{$\bH^d$}{Hd}}\label{Sec: Hadamard Recursion Relations}

\noindent The construction in Section \ref{Sec: Existence of Robin fundamental solutions} has led to the identification of advanced and retarded propagators on $\bH^d$, see Proposition \ref{Prop: Propagators in even dimension}, but, in comparison with the content of Section \ref{Sec: Dynamics and fundamental solutions for a real scalar field}, there are at least three key questions left open. First of all we have not identified a suitable counterpart of the notion of Hadamard state, see Definition \ref{Def: Hadamard 2-pt}, but, even more importantly, one is left to wonder also whether it is possible to devise a local Hadamard form, similar to that in Equation \eqref{Eq: local Hadamard parametrix}, tailored to the underlying Robin boundary condition. This is strongly connected to the last open question, namely if such a local form also exists for the retarded-minus-advanced propagator, similarly to Equation \eqref{Eq: local propagator form} on a globally hyperbolic spacetime and if these local forms can be determined up to smooth functions which can be determined as asymptotic power series whose coefficients abide by recursion relations similarly to Equations \eqref{Eq: Hadamard recursion relations on M even} and \eqref{Eq: Hadamard recursion relations on M odd}.

While, at the level of propagators, Equation \eqref{Eq: G_kappa} combined with Lemmas \ref{Lem: First Figata} and \ref{Lem: Second Figata} would allow us to give directly a positive answer, for the economy of this work, we feel worth discussing all these issues simultaneously.

\subsection{Hadamard states with Robin boundary conditions}
Devising a notion of Hadamard states on a manifold with a timelike boundary, such as half-Minkowski spacetime, which could replace Definition \ref{Def: Hadamard 2-pt} has been thoroughly studied in the past years by different research groups both for a wider class of boundary conditions and for a more general set of backgrounds. The reason lies in the great interest towards models constructed on asymptotically anti-de Sitter spacetimes which possess a conformal timelike boundary, see Remark \ref{Ex: AdS}. In this section, we shall use the same geometric language and tools employed in \cite{Dappiaggi-Marta_2021}, summarized in Appendix \ref{Sec: GBB} although a reader is encouraged to consult also \cite{Dappiaggi:2017wvj,Dappiaggi-Marta_2020,Dybalski:2018egv,Gannot_2022,Wrochna} for further details. At an heuristic level, we recall that Hadamard states capture the singular structure of a distinguished class of physically sensible bi-distributions in terms of a constraint on the underlying wavefront set and the following definition is an adaptation to the case in hand of \cite[Def. 5.1]{Dappiaggi-Marta_2021}.

\begin{definition}\label{Def: Hadamard 2-pt function}
	Let $(\bH^d,\eta)$ be half-Minkowski spacetime as per Equation \eqref{Eq: half Minkowski}. A bi-distribution $\omega_2\in\mathcal{D}^\prime(\bH^d\times\bH^d)$ is called of \textbf{global Hadamard form} if its restriction to $\mathring{\bH}^d$ has the following wavefront set:
	\begin{equation}\label{Eq: Hadamard_Wavefront_Set}
		\text{WF}( \omega_2 ) = \left\{ (x,k,x^\prime,-k^\prime) \in T^*(\mathring{\bH}^d\times\mathring{\bH}^d) \setminus \{ \boldsymbol{0} \}\; |\; (x,k) \dot{\sim} (x^\prime,k^\prime)\;\textrm{and}\; k \triangleright 0  \right\},
	\end{equation}
	where $\dot{\sim}$ entails that $(x,k)$ and $(x^\prime,k^\prime)$ are connected by a generalized broken bicharacteristic, see Definition \ref{Def: generalized broken bicharacteristics}, while $k\triangleright 0$ means that the co-vector $k$ at $x\in\mathring{\mathbb{H}}^d$ is future-pointing. Furthermore we call $\omega_{2,\kappa}\in\mathcal{D}^\prime(\bH^d\times\bH^d)$ a {\em Hadamard two-point function} associated to $P$ with Robin boundary conditions, if, in addition to Equation \eqref{Eq: Hadamard_Wavefront_Set}, it satisfies
	\begin{flalign}
		\label{Eq: Equation of motion Robin}(P\otimes\mathbb{I})\omega_{2,\kappa}=(\mathbb{I}\otimes P)\omega_{2,\kappa}=0,\\
		(\partial_{\mathbf{n}}\omega_{2,\kappa} + \kappa \omega_{2,\kappa}) \vert_{\partial\bH^d} = 0, \, \, \kappa\leq 0,\label{Eq: State boundary condition},
	\end{flalign}
   where, in Equation \eqref{Eq: State boundary condition}, the restriction is understood to act on either argument separately, rather than simultaneously on both. Moreover, for all $f,f^\prime\in\mathcal{D}(\mathring{\bH}^d)$,
	\begin{gather}\label{Eq: constraints on 2-pt function}
    \notag
		\omega_{2,\kappa}(\bar{f},f)\geq 0,\;\;\text{\bf[Positivity]}\\ \omega_{2,\kappa}(f,f^\prime)-\omega_{2,\kappa}(f^\prime,f)=iG_\kappa(f,f^\prime)\;\;\text{\bf[CCR]},
	\end{gather}
	where $P$ is the Klein-Gordon operator as in Equation \eqref{Eq: Cauchy initial value problem}, while $G_\kappa$ is the retarded-minus-advanced propagator as in Equation \eqref{Eq: Kappa G}. 
\end{definition}

\begin{remark}
    Observe that Equation \eqref{Eq: Hadamard_Wavefront_Set} does not depend on the choice of $\kappa$ and, hence, on the Robin boundary condition. At first glance, this might come as a surprise but it is a actually a direct consequence of the propagation of singularities in presence of a timelike boundary, as investigated first in \cite{Gannot_2022} and subsequently also in \cite{Dappiaggi-Marta_2020}. This guarantees that boundary conditions which are implemented by pseudodifferential operators of order $n \leq 0$ do not contribute to the singular structure of the underlying distribution. Nonetheless, one should also keep in mind that boundary conditions enter the definition of a Hadamard two-point function via the canonical commutation relations in Equation \eqref{Eq: constraints on 2-pt function}. These are implemented by means of the retarded-minus-advanced propagator $G_\kappa=G^-_\kappa-G^+_\kappa$, which depends structurally on $\kappa$, see Theorem \ref{Thm: Constrution of Robin}.
\end{remark}

\begin{remark}
	Observe that, in Definition \ref{Def: Hadamard 2-pt function} we are apparently discarding Dirichlet boundary conditions since they correspond to $\kappa\to -\infty$. Actually, this can be included modifying accordingly Definition \ref{Def: Hadamard 2-pt function}. For the sake of conciseness we avoid going through all the details, but none of the results that we obtain fails in this case.
\end{remark}

\noindent It is also natural to find a generalization to the case in hand of Definition \ref{Def: Parametrix} and of Equation \eqref{Eq: local Hadamard parametrix}.

\begin{definition}\label{Def: Robin-Hadamard paraemtrix}
	We call \textbf{Robin-Hadamard parametrix} any bidistribution $$H_\kappa\in\mathcal{D}^\prime(\bH^d\times\bH^d)$$ with $\kappa\leq 0$ arbitrary but fixed, such that, given any  Hadamard two-point function $\omega_{2,\kappa}\in\mathcal{D}^\prime(\bH^d\times\bH^d)$ as per Definition \ref{Def: Hadamard 2-pt function}, it holds that
	\begin{enumerate}
		\item $(P\otimes\mathbb{I})H_\kappa=(\mathbb{I}\otimes P)H_\kappa\in C^\infty(\bH^d\times\bH^d)$,
		\item $\omega_{2,\kappa}-H_\kappa\in C^\infty(\bH^d\times\bH^d)$, see Equation \eqref{Eq: Hadamard_Wavefront_Set},
		\item for all $f,f^\prime\in\mathcal{D}(\mathring{\bH}^d)$, $H_\kappa(f,f^\prime)-H_\kappa(f^\prime,f)=iG_\kappa(f,f^\prime)$ where $G_\kappa$ is as per Equation \eqref{Eq: G_kappa}.
	\end{enumerate}
\end{definition}

\noindent We conclude this section observing that existence of Hadamard states associated to the Klein-Gordon operator has been proven in \cite{Dappiaggi-Marta_2021} for a more general class of backgrounds and of boundary conditions using a deformation argument. In the case of half-Minkowski spacetime, we can adapt the construction of Section \ref{Sec: Existence of Robin fundamental solutions} to identify a canonical choice for a Hadamard two-point function. The starting point is the observation, investigated also in \cite{Dappiaggi-Nosari_2016} that, if we consider $\omega_2\in\mathcal{D}^\prime(\bR^d\times\bR^d)$, the two-point function of the unique Poincar\'e invariant ground state associated to the Klein-Gordon operator on Minkowski spacetime, then, adapting Equation \eqref{Eq: G_D}, the restriction to $\bH^d\times\bH^d$ of
\begin{equation}\label{Eq: Dirichlet Hadamard two-point function}
	\omega_{2,D}\doteq\omega_2-\left(\iota^*_z\otimes\mathrm{id}|_{\bR^d}\right)\omega_2,
\end{equation}
is a Hadamard two-point function abiding by Dirichlet boundary conditions, where $\iota_z$ is as per Definition \ref{Def: Synge world function}. 

\begin{remark}
	Observe that, in this analysis, we are discarding the case $d=2$ and $m=0$, since, due to infrared singularities, there does not exist a Poincar\'e invariant vacuum state for a massless real scalar field on $(\bR^2,\eta)$. The ensuing analysis could be repeated choosing another Hadamard state, but we will avoid going through all the details of this case.
\end{remark}

\begin{propd}\label{Prop: Hadamard 2-point function with Robin boundary conditions}
	Let $(\bH^d,\eta)$ be half-Minkowski spacetime for $d\geq 2$ as per Equation \eqref{Eq: half Minkowski} and let $P$ be the Klein-Gordon operator as per Equation \eqref{Eq: Cauchy initial value problem} barring the case $d=2$ and $m=0$. Let $\omega_{2,D}$ be the Hadamard state with Dirichlet boundary conditions as per Equation \eqref{Eq: Dirichlet Hadamard two-point function}. Then the restriction to $\bH^d\times\bH^d$ of
	\begin{equation}
		\label{Eq: omega2 kappa} \omega_{2,\kappa}\doteq(\mcL_\kappa\otimes\delta)\star\omega_{2,D}\circ(\mathbb{I}\otimes \tilde{T}_\kappa),\quad{ \kappa\leq 0}
	\end{equation}
	is a Hadamard two-point function with Robin boundary conditions in the sense of Definition \ref{Def: Hadamard 2-pt function}. Here $\tilde{T}_\kappa$ and $\mcL_\kappa$ are defined as in Equation \eqref{Eq: map tilde T kappa} and \eqref{Eq: G_kappa}, respectively.
\end{propd}

\begin{proof}
Repeating step by step the proof of Theorem \ref{Thm: Constrution of Robin} replacing $G^\pm_D$ with $\omega_{2,D}$ we can infer that $\omega_{2,\kappa}$ is a bi-solution of the equation of motion and using Proposition \ref{Prop: GR in terms of G+ and Gkappa} we can also infer that $\omega_{2,\kappa}(f,f^\prime)-\omega_{2,\kappa}(f^\prime,f)=iG_\kappa(f,f^\prime)$ for all $f,f^\prime\in\mathcal{D}(\mathring{\bH}^d)$. In order to control its wavefront set, we observe that the same reasoning used in Proposition \ref{Prop: GR in terms of G+ and Gkappa} entails that
\begin{equation}
   \label{Eq: omega2 Robin} \omega_{2,\kappa}=\omega_{2,N}+2\kappa\left(\mcL_\kappa\otimes\delta\right)\star\omega_{2,r},
\end{equation}
where 
\begin{equation}
    \label{Eq: omega2 Neumann}
    \omega_{2,N}=\omega_2+\left(\iota^*_z\otimes\mathrm{id}|_{\bR^d}\right)\omega_2,
\end{equation}
$\iota_z$ being as per Definition \ref{Def: Synge world function}. At the same time $\omega_{2,r}\doteq\left(\iota^*_z\otimes\mathrm{id}|_{\bR^d}\right)\omega_2$. Working on $\bR^d$, we observe that $\text{WF}(\omega_{2,\kappa})\subset \text{WF}(\omega_{2,N})\cup\text{WF}(\left(\mcL_\kappa\otimes\delta\right)\star\omega_{2,r})$. Since $\iota_z$ is a discrete isometry of Minkowski spacetime, we can infer that $\text{WF}(\omega_{2,N})=\text{WF}(\omega_{2,r}) \cup \text{WF}(\omega_2)$, which in turn is determined by Equation \eqref{Eq: WF omega2}. If we consider $\left(\mcL_\kappa\otimes\delta\right)\star\omega_{2,r}$, on the one hand we observe that the convolution is well-defined being $\omega_{2,r}$ a tempered distribution, while, on the other hand $\mcL_\kappa$ acts in Fourier space as the multiplication by $\frac{1}{ik_z-\kappa}$. This is a smooth function and in the $z-$variable it is a pseudodifferential operator of order $-1$. Hence, by standard microlocal analysis techniques, see \cite[Prop 3.16]{Dang_2023}, $\text{WF}(\left(\mcL_\kappa\otimes\delta\right)\star\omega_{2,r})\subset\text{WF}(\omega_{2,r})$. Since $\left(\mcL_\kappa\otimes\delta\right)\star\omega_{2,r}$ cannot compensate any of the singularities of $\omega_{2,N}$, restricting to $\bH^d\times\bH^d$ and comparing with Equation \eqref{Eq: Hadamard_Wavefront_Set} yields the sought result. We are left with discussing positivity of $\omega_{2,\kappa}$ and, to this end, we employ the same spectral techniques used in Proposition \ref{Prop: Uniqueness}. More precisely, recalling that, working at the level of integral kernel, the two-point function of the Poincar\'e vacuum reads
$$\omega_2(x,x^\prime)=\int\limits_{\bR^{d-2}}\frac{dk_\perp}{(2\pi)^{d-2}}e^{ik_\perp(x_\perp-x^\prime_\perp)}\int\limits_\bR \frac{dk_z}{2\pi} e^{ik_z(z-z^\prime)}\frac{e^{i\omega(t-t^\prime)}}{\omega},$$
where $x=(t,x_\perp,z)$ and similarly $x^\prime = (t', x'_{\perp}, z')$, while $\omega^2=|k_\perp|^2+k^2_z+m^2$. Following the same steps as in Proposition \ref{Prop: Uniqueness}, we end up with
\begin{gather*}
	\omega_{2,\kappa}(x,x^\prime)= \\=\int\limits_{\bR^{d-2}}\frac{dk_\perp}{(2\pi)^{d-2}}e^{ik_\perp(x_\perp-x^\prime_\perp)}\int\limits_\bR dk_z \left(e^{ik_z(z-z^\prime)}+e^{ik_z(z+z^\prime)}\left(1-\frac{2\kappa}{\kappa-ik_z}\right)\right)\frac{e^{i\omega(t-t^\prime)}}{\omega}=\\
	=\int\limits_{\bR^{d-2}}\frac{dk_\perp}{(2\pi)^{d-2}}e^{ik_\perp(x_\perp-x^\prime_\perp)}\int\limits_0^\infty dk_z \Psi_\kappa(z)\overline{\Psi_\kappa(z^\prime)}\frac{e^{i\omega(t-t^\prime)}}{\omega},
\end{gather*}
where $\Psi_\kappa(z)=\frac{1}{\sqrt{2\pi}}\left(e^{-ik_zz}-\frac{ik_z+\kappa}{\kappa-ik_z}e^{ik_z z}\right)$. From this expression one can infer by direct inspection that $\omega_{2, \kappa}(\bar{f},f)\geq 0$ for every $f\in\mathcal{D}(\bH^d)$. 
\end{proof}

\subsection{Local Hadamard form and Recursion Relations}
\label{Sec: local Hadamard form half-space}

In this section we investigate how to extend the notion of local Hadamard state which is essentially encoded on a globally hyperbolic spacetime in Equation \eqref{Eq: local Hadamard two-point function}. Following the same strategy as in the previous sections, we give a formal definition which is valid in full generality and, subsequently, we investigate it on half-Minkowski spacetime.

\begin{definition}\label{Def: Local Hadamard State}
Let $(\bH^d,\eta)$ be half-Minkowski spacetime and let $\mathcal{O} \subset \bH^d$ denote a geodesically convex open subset. We call $\omega_{2,\kappa}\in\mathcal{D}^\prime(\bH^d\times\bH^d)$ a \textbf{two-point function of local Hadamard form} associated to the Klein-Gordon operator $P$ with Robin boundary conditions, if, in addition to Equations \eqref{Eq: Equation of motion Robin}, \eqref{Eq: State boundary condition} and \eqref{Eq: constraints on 2-pt function}
\begin{itemize}
	\item[\ding{104}] $\omega_{2,\kappa}|_{\mathcal{O}\times\mathcal{O}}(x,x^\prime)$, the integral kernel of $\omega_{2,\kappa}$, is as in Equation \eqref{Eq: local Hadamard two-point function} if $\mathcal{O}\cap\partial\bH^d=\emptyset$,
	\item[\ding{104}] if $\mathcal{O}\cap\partial\bH^d\neq\emptyset$, there exists $U,U',V,V',W\in C^\infty(\mathcal{O}\times\mathcal{O})$ such that, assuming $z+z^\prime>0$, 
	\begin{flalign} 
		&\omega_{2,\kappa}(x,x') = \tilde{H}_\kappa(x,x^\prime)+W(x,x^\prime)\notag\\
		&\simeq \lim\limits_{\epsilon\to 0^+}\frac{U(x,x^\prime)}{\sigma_\epsilon^{\frac{d-2}{2}}} + \delta_d V(x,x^\prime) \ln \left(\frac{\sigma_\epsilon}{\lambda^2}\right) + \frac{U'(x,x^\prime)}{\sigma_{-,\epsilon}^{\frac{d-2}{2}}} + \delta_d V'(x,x^\prime) \ln \left(\frac{\sigma_{-,\epsilon}}{\lambda^2}\right),\label{Eq: Ansatz on the Robin parametrix}
	\end{flalign}
	 where the symbol $\simeq$ entails that the above equality holds true up to smooth contributions encoded in $W$. Here $\lambda\in \mathbb{R}\setminus \{0\}$, $\sigma_\epsilon$ and similarly $\sigma_{-\epsilon}$ are defined as per Equation \eqref{Eq: local Hadamard two-point function}, while
	\begin{equation*}
		\delta_d =
		\begin{cases}
			1 \, \, \text{if} \, \, d \, \, \text{is even}, \\
			0\, \, \text{if} \, \, d \, \, \text{is odd}.
		\end{cases}
	\end{equation*}
\end{itemize}
The bi-distribution $\tilde{H}_\kappa\in\mathcal{D}^\prime(\mathcal{O}\times\mathcal{O})$ is called \textbf{local Robin Hadamard parametrix}.
\end{definition}

\noindent To start with, we prove that the two-point correlation function constructed in Definition \ref{Def: Local Hadamard State} is also locally of Hadamard form.

\begin{theorem}\label{Thm: State is of local Hadamard form}
	The two-point correlation function $\omega_{2,\kappa}\in\mathcal{D}^\prime(\bH^d\times\bH^d)$ as in Equation \eqref{Eq: 
    omega2 kappa} is of local Hadamard form. 
\end{theorem}

\begin{proof}
	We observe that Equations \eqref{Eq: Equation of motion Robin}, \eqref{Eq: State boundary condition} and \eqref{Eq: constraints on 2-pt function} hold true per construction. Hence, it suffices to prove Equation \eqref{Eq: Ansatz on the Robin parametrix} with $\mathcal{O}=\mathbb{H}^d$, since, if this is the case, then we can infer the sought conclusion by restriction to any other admissible subset $\mathcal{O}$. To this end, we consider the representation of $\omega_{2,\kappa}$ as in Equation \eqref{Eq: omega2 kappa}. Using Equation \eqref{Eq: omega2 Neumann} we can infer that $\omega_{2,N}$ is already of the desired form since the Poincar\'e vacuum $\omega_2$ is of local Hadamard form on the whole Minkowski spacetime, see Equation \eqref{Eq: local Hadamard two-point function}. We can focus our attention directly on $(\mcL_\kappa\otimes\delta)\star\omega_{2,r}$ where, working at the level of integral kernels
	$$\omega_{2,r}(x,x^\prime)= \lim_{\epsilon \rightarrow 0^+} \frac{U(\iota_z(x),x')}{4 \pi \sigma_{-,\epsilon}^{\frac{d-2}{2}}(x,x')} + \delta_d V(\iota_z(x),x') \ln \frac{\sigma_{-,\epsilon}(x,x')}{\lambda^2} + \tilde{W}(\iota_z(x),x'), \, \, \lambda \in \mathbb{R} \setminus \{0\}
	$$
	where $\delta_d=0$ if $d$ is odd and $\delta_d=1$ if $d$ is even. Since $(\mcL_\kappa\otimes\delta)\star W$ is smooth being such $W$ itself, we can focus our attention on the singular contributions due to the logarithm and to the inverse powers of $\sigma_-$. We analyze these terms separately starting from the former. To simplify the notation we shall avoid writing explicitly the $\epsilon$-regularization and we shall work at the level of integral kernels. In addition we employ the notation $x=(\underline{x},z)$ and we write for simplicity $2\sigma_-(x,x^\prime)=\tau^2-(z+z^\prime)^2$ where $\tau^2=(t-t^\prime)^2-\sum\limits_{i=1}^{d-2}(x_i-x^\prime_i)^2$.
	
	\vskip .2cm
	
	\noindent{\em The $\ln\sigma_-$ term:} We are interested in evaluating convolutions of the form
	\begin{equation}\label{Eq: Aux12}
	(\mcL_\kappa\otimes\delta)\star (V\ln\sigma_-)=\int\limits_0^\infty e^{-\kappa s}V(\underline{x},z+s,x^\prime)\ln|\tau^2-(z+z^\prime+s)^2|ds,
	\end{equation}
	where the factor $\frac{1}{2}$ from the Synge world function has been omitted since it gives rise to a smooth contribution. We divide the analysis of the integral in two parts depending on $\tau^2$.
	\begin{itemize}
		\item[\ding{104}] If $\tau^2\leq 0$ and if $z+z^\prime>0$, the integrand is smooth and therefore the integral contributes to $W$ in Equation \eqref{Eq: Ansatz on the Robin parametrix}. 
		\item[\ding{104}] If $\tau^2>0$, then the only singular contribution comes from the points for which $\tau^2=(z+z^\prime+s)^2$ or, equivalently $s=s_*=-(z+z^\prime)+|\tau|$. Observe that we can consider the coordinate change $s\mapsto\alpha(s)=\tau^2-(z+z^\prime+s)^2$. This is well defined since $\partial_s\alpha(s)=-2(z+z^\prime+s)$ which is non vanishing since $s\geq 0$ and $z+z^\prime>0$. In addition $\alpha\in(-\infty,2\sigma_-]$ and the integral under scrutiny can be therefore rewritten as
		$$\int\limits_{-\infty}^{2\sigma_-}F(\alpha)\ln|\alpha| d\alpha,$$
		where $F(\alpha)=e^{-\kappa s(\alpha)}V(\underline{x},z+s(\alpha),x^\prime)\frac{\partial s}{\partial\alpha}$. Observing that $F$ is smooth and rapidly decaying at $-\infty$, we can introduce the primitive 
		$$K(x)=\int\limits_{-\infty}^{x}F(\alpha)d\alpha,$$
    which is also rapidly decreasing as $x\to-\infty$. A direct computation yields that
    \begin{flalign*}
        \int\limits_{-\infty}^{2\sigma_-}F(\alpha)\ln|\alpha| d\alpha &= \int\limits_{-\infty}^{2\sigma_-}F(\alpha)(\ln|\alpha| - \ln|2\sigma_-| + \ln|2\sigma_-|) d\alpha \\ &= K(2\sigma_-)\ln|2\sigma_-|+\int\limits_{-\infty}^{2\sigma_-}F(\alpha) \ln \left|\frac{\alpha}{2\sigma_-}\right| d\alpha.
    \end{flalign*}
    The second term in this last identity is locally integrable and it contributes with a logarithmic singularity.
	\end{itemize}
	
	\vskip .2cm
	
	\noindent{\em The $\sigma_{-}^{\frac{2-d}{2}}$ term:} We are interested in evaluating convolutions which read formally at the level of integral kernel
\begin{equation}\label{Eq: Aux14}
		(\mcL_\kappa\otimes\delta)\star (U\sigma_{-}^{\frac{2-d}{2}})=2^{\frac{d-2}{2}}\int\limits_0^\infty e^{-\kappa s}U(\underline{x},z+s,x^\prime)(\tau^2-(z+z^\prime+s)^2)^{\frac{2-d}{2}}ds.
	\end{equation}
	This requires to split the analysis between $d$ even and odd.
	\begin{itemize}
		\item[\ding{104}] If $d$ is even, setting $n=\frac{d-2}{2}\in\mathbb{N}$, we consider 
		$$(\mcL_\kappa\otimes\delta)\star (U\sigma_{-}^{-n}),$$
	where $\sigma_-^{-n}$ should be interpreted as the distribution $\text{PV}(\sigma_-^{-n}) + c_n\delta^{(n-1)}(\sigma_-)$ where $c_n\in\mathbb{C}$ is an irrelevant numerical factor. As before we observe that the integral yields a smooth contribution if $\tau^2<0$ or if $\tau^2=0$ and $z+z^\prime>0$. Therefore, we consider $\tau^2>0$ and we introduce a cut-off $\chi(s)$ supported in an arbitrarily small neighbourhood around $s_*=|\tau|-z-z^\prime$, which we denote by $(s_*-\epsilon,s_*+\epsilon)$, $\epsilon>0$. Adding in Equation \eqref{Eq: Aux14} a factor $1=\chi+(1-\chi)$ yields
	$$	(\mcL_\kappa\otimes\delta)\star (U\sigma_{-}^{\frac{2-d}{2}})=	\chi(\mcL_\kappa\otimes\delta)\star (U\sigma_{-}^{\frac{2-d}{2}})+	(1-\chi)(\mcL_\kappa\otimes\delta)\star (U\sigma_{-}^{\frac{2-d}{2}}).$$
	We start focusing on the first term. As in the analysis of the $\log$-term, we can consider the change of variables $s\mapsto\alpha(s)\doteq\tau^2-(z+z^\prime+s)^2\in(-\infty,2\sigma_-]$ which is well-defined on the whole domain of $s$, namely $(0,\infty)$. Working at the level of integral kernels this amounts to considering up to multiplicative numerical factors
	\begin{equation}\label{Eq: Aux15}
	\int\limits_{\alpha_-}^{\alpha_+}\chi(s(\alpha)) e^{-\kappa s(\alpha)}U(\underline{x},z+s(\alpha),x^\prime)\frac{ds}{d\alpha}\alpha^{-n}d\alpha=\int\limits_{\alpha_-}^{\alpha_+}G_\chi(\alpha)\alpha^{-n},
	\end{equation}
	where $\alpha_\pm=\pm 2|\tau|\epsilon-\epsilon^2$, while $G_\chi(\alpha)=\chi(s(\alpha))e^{-\kappa s(\alpha)}U(\underline{x},z+s(\alpha),x^\prime)\frac{ds}{d\alpha}\equiv\chi(\alpha)\tilde{G}(\alpha)$. Without loss of generality we choose $\epsilon$ so that $2|\tau|\epsilon-\epsilon^2>0$. The contribution due to $\delta^{(n-1)}(\sigma_-)=\delta^{(n-1)}(\frac{\alpha}{2})$ is smooth since the above integral is a formal expression for 
	$$\left(\delta^{(n-1)}\left(\frac{\alpha}{2}\right),G_\chi(\alpha)\right),$$
	where $G$ is a smooth function compactly supported on $(\alpha_-,\alpha_+)$. We can focus on the principal value recalling the distributional identity valid for any $\varphi\in C^\infty_0(\bR)$:
$$\left(\text{PV}(\alpha^{-n}),\varphi\right)=\frac{(-1)^{n-1}}{(n-1)!}\left(\frac{d^n\ln|\alpha|}{d\alpha^n},\varphi\right)=-\frac{1}{(n-1)!}\left(\ln|\alpha|,\frac{d^n\varphi}{d\alpha^n}\right).$$
The role of $\varphi$ is played by $G(\alpha)$ and we end up with
	$$
	\left( \mathrm{PV}\,\frac{1}{\alpha^n},\,G_\chi(\alpha) \right)
	=-\frac{1}{(n-1)!}\left(\ln|\alpha|,\frac{d^nG_\chi}{d\alpha^n}\right),$$
	which gives a smooth contribution. We are left with the analysis of the second term containing $(1-\chi)$. This yields two integrals, the first being 
	\begin{equation}\label{Eq: Aux18}
		\int\limits_{-\infty}^{\alpha_-}(1-\chi(s(\alpha))) e^{-\kappa s(\alpha)}U(\underline{x},z+s(\alpha),x^\prime)\frac{ds}{d\alpha}\alpha^{-n}d\alpha,
	\end{equation}
which yields a smooth contribution since the integrand decays exponentially at $\alpha\to-\infty$. Observe that the dependence on $\alpha_-$ is fictitious since it is reabsorbed by the one due to Equation \eqref{Eq: Aux15}. The second integral instead reads
\begin{equation}\label{Eq: AuxFinal}
	\int\limits_{\alpha_+}^{2\sigma_-}(1-\chi(s(\alpha))) e^{-\kappa s(\alpha)}U(\underline{x},z+s(\alpha),x^\prime)\frac{ds}{d\alpha}\alpha^{-n}d\alpha=\int\limits_{\alpha_+}^{2\sigma_-} \frac{G_{1-\chi}(\alpha)}{\alpha^n}d\alpha.
\end{equation}
Integrating repeatedly by parts with respect to the factor $\alpha^{-n}$ entails that this integral can be written as a linear combination of the form $\sum\limits_{k=1}^{n-1}\frac{c_k(x,x^\prime)}{\sigma_-^k}+c_0(x,x^\prime)\ln|\sigma_-|$ where the coefficients $c_k$ are smooth functions in both $x$ and $x^\prime$ for all $k=0,\dots,n-1$. As in the previous case the contribution form $\alpha_+$ is reabsorbed by the one due to Equation \eqref{Eq: Aux15}.
\item[\ding{104}] If $d$ is odd  we are interested in evaluating convolutions which read formally at the level of integral kernel
\begin{equation}
	(\mcL_\kappa\otimes\delta)\star (U\sigma_{-}^{\frac{2-d}{2}})=2^{\frac{d-2}{2}}\int\limits_0^\infty e^{-\kappa s}U(\underline{x},z+s,x^\prime)(\tau^2-(z+z^\prime+s)^2)^{\frac{2-d}{2}}ds.
\end{equation}
This is structurally identical to Equation \eqref{Eq: Aux14} and it can be dealt with in a similar way, hence we discuss it succinctly. Introducing the same cut-off function and coordinate change as in the case of $d$ even we have to deal with two contributions, one due to $\chi$ and one due to $(1-\chi)$. Working at the level of distributions, the first one reads
$$\left(\alpha^{\frac{2-d}{2}},G_\chi(\alpha)\right)=\left(C_d\frac{d^N|\alpha|^{\frac{1}{2}}}{d\alpha^N},G_\chi(\alpha)\right)=(-1)^NC_d\left(|\alpha|^{\frac{1}{2}},\frac{d^NG(\alpha)}{d\alpha^N}\right),$$
where $N=\frac{d-1}{2}$ while $C_d=\frac{\Gamma(\frac{3}{2}-N)}{\Gamma(\frac{3}{2})}$, $\Gamma$ being the Euler Gamma function. The second contribution is structurally identical to Equations \eqref{Eq: Aux18} and \eqref{Eq: AuxFinal} and, the last one in particular, yields a term of the form $\sum\limits_{k=1}^{\frac{d-1}{2}}\frac{c_k(x,x^\prime)}{\sigma_-^{k-\frac{1}{2}}}$ where $c_k(x,x^\prime)$ is smooth for all $k$.
\end{itemize}
Putting together all these data, the sought conclusion descends.
\end{proof}

\noindent This theorem shows that, when working with $\omega_{2,\kappa}$ the leading singularity is the one due to the Neumann part $\omega_{2,N}$, while the boundary condition affects only the other terms. In the following we shall prove that the functions $U,U',V,V'$ can be determined from the Klein-Gordon operator in terms of a power series either in $\sigma$ or in $\sigma_-$ whose coefficients abide by suitable recursion relations, which reflect the behaviour highlighted by Theorem \ref{Thm: State is of local Hadamard form}. In Section \ref{Sec: Comparison of Hadamard states} we shall compare Definitions \ref{Def: Hadamard 2-pt function} and \ref{Def: Local Hadamard State} investigating to the case under scrutiny the result in \cite{Radzikowski_1996} valid on globally hyperbolic spacetimes.

\begin{remark}
	It is worth highlighting that in Equation \eqref{Eq: Ansatz on the Robin parametrix} the choice of the symbols $U$ and $V$ is not accidental since they will ultimately turn out to be structurally the same as those in Equation \eqref{Eq: local Hadamard parametrix}. For this reason we felt unnecessary introducing additional symbols. 
\end{remark}

\subsubsection{Hadamard Recursion Relations: Even Dimensional Case}
\label{Sec: Hadamard Recurstion Relations even case ch2}
We shall begin our analysis by focusing on Equation \eqref{Eq: Ansatz on the Robin parametrix} in even dimensions. Mimicking the standard construction of the Hadamard recursion relations, see, {\it e.g.}, \cite{Garabedian_1964, Decanini:2005eg} and also Section \ref{Sec: Hadamard Recursion Relations}, we consider on any geodesically convex open subset $\mathcal{O}\subseteq\bH^d$, the following expansions
\begin{equation} \label{Eq: expansion of U,V,U',V'}
    \begin{cases}
    U(x,x^\prime) = \sum_{j=0}^{\frac{d-4}{2}} u_j (\underline{x},z, \underline{x}',z') \sigma^j \\
        V(x,x^\prime) = \sum_{j=0}^\infty v_j (\underline{x},z,\underline{x}',z') \sigma^j \\
        U'(x,x^\prime) = \sum_{j=0}^{\frac{d-4}{2}} u'_j (\underline{x},z, \underline{x}',z') \sigma_-^j \\
        V'(x,x^\prime) = \sum_{j=0}^\infty v'_j (\underline{x},z,\underline{x}',z') \sigma_-^j
    \end{cases},
\end{equation}
where the sum of the expansions of $U$ and $U'$ runs over a finite number of indices, since higher terms would yield a smooth contribution in Equation \eqref{Eq: Ansatz on the Robin parametrix} which could be reabsorbed in the definition of $W$.

Note that the action of the Klein-Gordon operator $P$ on the expansions of $U$ and $U'$ is formally the same, provided we replace $\sigma$ with $\sigma_-$ and the coefficients $\{u_j\}_{j=0}^{\frac{d-4}{2}}$, with their primed counterparts $\{u'_j\}_{j=0}^{\frac{d-4}{2}}$. An analogous statement holds true for the contributions $V \ln(\sigma)$ and $V' \ln(\sigma_-)$. Hence, it suffices to compute
\begin{flalign} 
\label{Eq: PU}
       \notag P\big[U(\sigma) \sigma^{-\frac{d-2}{2}} \big] &= (2-d) \sigma^\mu \partial_\mu u_0 \hspace{0.1cm} \sigma^{-\frac{d}{2}} \\ &+ \sum_{j=0}^{\frac{d}{2}-2} \big[Pu_j + (2j+4-d)\sigma^\mu \partial_\mu u_{j+1} + (j+1) (2j+4-d) u_{j+1} \big] \sigma^{j-\frac{d}{2}+1},
\end{flalign}
and 
\begin{flalign}
      \notag   P\big[ V(\sigma) \ln(\sigma) \big] &=  (PV)\ln(\sigma) + 2\eta^{\mu\nu}\partial_\mu V\partial_\nu \ln(\sigma) + V \Box \ln(\sigma) \\ \notag
        &= \big[2\sigma^\mu \partial_\mu v_0 + (d-2)v_0 \big] \sigma^{-1} + \\
        &+ \sum_{j=0}^\infty \big[Pv_j + 2(j+1)\sigma^\mu \partial_\mu v_{j+1} + (j+1)(d+2j)v_{j+1} \big] \sigma^j \ln(\sigma),
\end{flalign}
the other two contributions having the same functional dependence, replacing $\sigma$ with $\sigma_-$. Combining all terms together, we get
\begin{flalign}
\label{Eq: PHR}
 \notag P\tilde{H}_\kappa(\sigma, \sigma_-) &= (2-d) \sigma^\mu \partial_\mu u_0 \hspace{0.1cm} \sigma^{-\frac{d}{2}} \\ \notag
         &+ \sum_{j=0}^{\frac{d}{2}-3} \big[Pu_j + (2j+4-d)\sigma^\mu \partial_\mu u_{j+1} + (j+1) (2j+4-d) u_{j+1} \big] \sigma^{j-\frac{d}{2}+1} \\ \notag
         &+ \big[Pu_{\frac{d}{2}-2}+ 2\sigma^\mu \partial_\mu v_0 + (d-2)v_0 \big] \sigma^{-1} \\ \notag
         &+ \sum_{j=0}^\infty \big[Pv_j + 2(j+1)\sigma^\mu \partial_\mu v_{j+1} + (j+1)(d+2j)v_{j+1} \big] \sigma^j \ln(\sigma) \\ \notag
         &+ (2-d) \sigma_-^\mu \partial_\mu u'_0 \hspace{0.1cm} \sigma_-^{-\frac{d}{2}} \\ \notag
         &+ \sum_{j=0}^{\frac{d}{2}-3} \big[Pu'_j + (2j+4-d)\sigma_-^\mu \partial_\mu u'_{j+1} + (j+1) (2j+4-d) u'_{j+1} \big] \sigma_-^{j-\frac{d}{2}+1} \\ \notag
         &+ \big[Pu'_{\frac{d}{2}-2}+2\sigma_-^\mu \partial_\mu v'_0 + (d-2)v'_0 \big] \sigma_-^{-1} \\
         &+ \sum_{j=0}^\infty \big[Pv'_j + 2(j+1)\sigma_-^\mu \partial_\mu v'_{j+1} + (j+1)(d+2j)v'_{j+1} \big] \sigma_-^j \ln(\sigma_-).
\end{flalign}
In order for $P\tilde{H}_\kappa$ to lie in $C^\infty (\mathcal{O} \times \mathcal{O})$, one must require that the coefficients of the singular terms in Equation \eqref{Eq: PHR} vanish. Focusing on those related to $U$ and $V$, we obtain transport equations which need to be supplemented with suitable initial conditions. These can be expressed in terms of the coinciding point limits of the underlying coefficients, namely $[u_j]$ and $[v_j]$, see Equation \eqref{Eq: Coinciding Point limits flat}. In turn, since the equation for each of the coefficients $u_j, v_j$ depends on the preceding term $u_{j-1},v_{j-1}$ hence forming a set of recursion relations, consistency entails that only $[u_0]$ is free to be chosen. We select its value so to be the same as in half-Minkowski spacetime. 

Since the antisymmetric part of Equation \eqref{Eq: Ansatz on the Robin parametrix} must coincide up to a multiplicative constant with $G_\kappa$, the retarded-minus-advanced propagator for the Klein-Gordon equation with Robin boundary conditions, we can read $[u_0]$ on half-Minkowski spacetime from Equation \eqref{Eq: Kappa G}. More precisely since Lemmas \ref{Lem: First Figata} and \ref{Lem: Second Figata} guarantee us that the term $2 \kappa (\mathcal{L}_\kappa\otimes\delta)\star G_r$ is proportional to the Heaviside function $\Theta(\sigma_-)$, we can safely conclude that the leading singularity coincides with that of the retarded-minus-advanced fundamental solution of the Klein-Gordon operator on the whole Minkowski spacetime. In other words, also taking into account the conventions of 
\cite{Bondurant_2005}, we can set $[u_0] = 1$. This entails that the {\em recursion relations} for $U$ and $V$ are 

\begin{equation} \label{Eq: relations for U even dimension}
    \begin{cases}
        (2-d) \sigma^\mu \partial_\mu u_0 = 0, \\
        [u_0] = 1, \\\\
        Pu_j + (2j+4-d)\sigma^\mu \partial_\mu u_{j+1} + (j+1)(2j+4-d)u_{j+1} = 0, \\
        [u_{j+1}] = -\frac{[Pu_j]}{2j+4-d}, \hspace{0.2cm} 0\le j \le \frac{d}{2}-3, 
    \end{cases}
\end{equation}    
\begin{equation} \label{Eq: relations for V even dimension}  
 	\begin{cases}
        Pu_{\frac{d}{2}-2} + 2\sigma^\mu \partial_\mu v_0 + (d-2)v_0 = 0, \\
        [v_0] = -\frac{[Pu_{\frac{d}{2}-2}]}{d-2}, \\\\
        Pv_j + 2(j+1) \sigma^\mu \partial_\mu v_{j+1} + (j+1)(d+2j) v_{j+1} = 0, \\
        [v_{j+1}] = - \frac{[Pv_j]}{(j+1)(d+2j)}, \hspace{0.2cm} j \in \mathbb{N}_{0}.
    \end{cases}
\end{equation}

\begin{remark}
	We observe that Equations \eqref{Eq: relations for U even dimension} and \eqref{Eq: relations for V even dimension} are the same Hadamard recursion relations that one obtains on globally hyperbolic spacetimes, see for example \cite{Decanini:2005eg}. This is consistent with the fact that, convex geodesic neighbourhoods $\mathcal{O} \subset\bH^d$ such that $\mathcal{O} \cap\partial\bH^d=\emptyset$ are globally hyperbolic and, thereon, Equation \eqref{Eq: Ansatz on the Robin parametrix} takes the same form as Equation \eqref{Eq: local Hadamard two-point function} since all terms depending on $\sigma_-$ are smooth. Hence they can be reabsorbed in the definition of $W$.
\end{remark}

If we focus our attention on Equation \eqref{Eq: PHR} relatively to the coefficients coming from the expansions $U',V'$, one can derive transport equations similar to those in Equations \eqref{Eq: relations for U even dimension} and \eqref{Eq: relations for V even dimension}. Yet, one cannot supplement them with initial conditions in terms of coinciding point limits. Rather one needs to assign the behaviour of the coefficients at $\partial\bH^d$. To this end, we evaluate 

\begin{flalign} 
\label{Eq: derivative BC}
 \notag       \partial_z &\tilde{H}_\kappa (\sigma, \sigma_-) \big|_{z=0} \simeq \partial_z \bigg[ U(\sigma) \sigma^{-\frac{d-2}{2}} + V(\sigma)\ln(\sigma) + U'(\sigma_-) \sigma_-^{-\frac{d-2}{2}} + V'(\sigma_-)\ln(\sigma_-) \bigg] \bigg|_{z=0} \\ \notag & = \frac{1}{2} \big(2-d \big) \partial_z \sigma  \big(u_0 - u'_0 \big) \sigma^{-\frac{d}{2}} \big|_{z=0} \\ \notag &+\sum_{j=0}^{\frac{d}{2}-3} \bigg[ \partial_z u_j + \partial_z u'_j + \frac{1}{2} \big(2j+4-d\big) \partial_z \sigma \big( u_{j+1} - u'_{j+1} \big)\bigg] \sigma^{j-\frac{d}{2}+1} \bigg|_{z=0} \\
&+ \bigg[ \partial_z (u_{\frac{d}{2}-2}+ u'_{\frac{d}{2}-2}) + \partial_z \sigma \big(v_0-v'_0 \big)\bigg] \sigma^{-1} \bigg|_{z=0} + \sum_{j=0}^\infty \bigg[ \partial_z (v_j\sigma^j) + \partial_z(v'_j\sigma_-^j) \bigg] \ln(\sigma) \bigg|_{z=0},
\end{flalign}
where $\simeq$ denotes that we are omitting on the right hand side all smooth contributions and
\begin{flalign} \label{Eq: k term in BC}
\notag        \kappa\tilde{H}_\kappa(\sigma, \sigma_-) \big|_{z=0} &= \kappa \bigg[u_0 + u'_0 \bigg] \sigma^{-\frac{d}{2}+1} \bigg|_{z=0} + \kappa \sum_{j=1}^{\frac{d}{2}-3} \bigg[u_j+ u'_j \bigg] \sigma^{j-\frac{d}{2}+1} \bigg|_{z=0} + \\
        &+ \kappa \bigg[u_{\frac{d}{2}-2} + u'_{\frac{d}{2}-2} \bigg] \sigma^{-1} \bigg|_{z=0} + \kappa \sum_{j=0}^\infty \bigg[v_j+v'_j \bigg]\sigma^j \ln(\sigma) \bigg|_{z=0},
\end{flalign}
where we exploited the fact that $\sigma \vert_{z=0} = \sigma_- \vert_{z=0}$ and $\partial_z \sigma_- \vert_{z=0} = - \partial_z \sigma \vert_{z=0}$. 
To derive the boundary conditions satisfied by the coefficients $\{u_j'\}_{j=0}^{\frac{d-4}{2}}$ and $\{v_j'\}_{j=0}^{\infty}$, we compare the same orders in powers of $\sigma_-$. 

\noindent In view of these considerations the Hadamard recursion relations for the coefficients $U^\prime,V^\prime$ are
\begin{equation} 
\label{Eq: recursion for U', V'}
    \begin{cases}
        (2-d) \sigma_-^\mu \partial_\mu u'_0 = 0, \\
        u'_0 |_{z=0} = u_0 |_{z=0}, \\\\
        Pu'_j + (2j+4-d) \sigma_-^\mu \partial_\mu u'_{j+1} + (j+1)(2j+4-d) u'_{j+1} = 0, \\
        (\partial_z+\kappa) (u_j+u'_j) |_{z=0} + \frac{1}{2}(2j+4-d)\partial_z \sigma (u_{j+1}-u'_{j+1})|_{z=0} = 0 ,\hspace{0.2cm} 0 \le j \le \frac{d}{2}-3, \\\\
        Pu'_{\frac{d}{2}-2} + 2\sigma_-^\mu \partial_\mu v'_0 + (d-2) v'_0 = 0, \\
        \partial_z (u_{\frac{d}{2}-2} + u'_{\frac{d}{2}-2}) |_{z=0} + \partial_z \sigma (v_0-v'_0) |_{z=0} = - \kappa (u_{\frac{d}{2}-2}+u'_{\frac{d}{2}-2} )|_{z=0}, \\\\
        Pv'_j + 2(j+1) \sigma_-^\mu \partial_\mu v'_{j+1} + (j+1)(d+2j)v'_{j+1} = 0, \\
        (\partial_z+\kappa)(v_j+v^\prime_j)|_{z=0}+(j+1)\partial_z\sigma(v_{j+1}-v'_{j+1})|_{z=0}=0\hspace{0.2cm} j \in \mathbb{N}_0.
    \end{cases}
\end{equation}

\begin{remark}
	Observe that Equation \eqref{Eq: recursion for U', V'} is guaranteeing that $u_0=u^\prime_0$, which is tantamount to saying that the leading singularity of Equation \eqref{Eq: Ansatz on the Robin parametrix} is the same as that of $\omega_{2,N}$ while boundary conditions contribute to lower order terms. In addition the last recursion relation entails that, at $z=0$ where $\partial_z\sigma=z^\prime$, for all $j\in\mathbb{N}_0$,
    \begin{equation}\label{Eq: initial condition for u}
    u^\prime_{j+1}|_{z=0}=u_{j+1}|_{z=0}+\frac{(\partial_z+\kappa)(u_j+u^\prime_j)|_{z=0}}{(j+2-\frac{d}{2})z^\prime},
    \end{equation}
    and
    \begin{equation}\label{Eq: initial condition for v}
    v^\prime_{j+1}|_{z=0}=v_{j+1}|_{z=0}+\frac{(\partial_z+\kappa)(v_j+v^\prime_j)|_{z=0}}{(j+1)z^\prime}.
    \end{equation}
\end{remark}

To conclude the section we remark that the recursion relations that we have derived can also be applied at the level of the retarded-minus-advanced propagator as one can infer directly from Equation \eqref{Eq: State boundary condition}. We summarize this statement in the following corollary.

\begin{cord}\label{Cor: Fundamental Solutions}
	Let $G_\kappa\in\mathcal{D}^\prime(\bH^d\times\bH^d)$ be the retarded-minus-advanced propagator for the Klein-Gordon operator with Robin boundary conditions in even spacetime dimensions on half-Minkowski spacetime. Then 
	\begin{itemize}
		\item[\ding{104}] if $\mathcal{O}\cap\partial\bH^d=\emptyset$,  $G_{\kappa}|_{\mathcal{O}\times\mathcal{O}}(x,x^\prime)$, the integral kernel of $G_\kappa$, reads 
		$$G_\kappa(x,x^\prime)= \beta_d U(x,x^\prime)\delta^{\frac{d-4}{2}}(\sigma) + \beta^\prime_d V(x,x^\prime)\Theta(\sigma),$$
		where $\beta_d=\frac{(-1)^{\,\frac{d-2}{2}}}{2(2\pi)^{\frac{d-2}{2}}}$ if $d\geq 3$ whereas $\beta_d=0$ if $d=2$. At the same time $\beta^\prime_d=\pi$ if $d\geq 3$ while $\beta^\prime_d=\frac{1}{2}$ if $d=2$,
		\item[\ding{104}] if $\mathcal{O}\cap\partial\bH^d\neq\emptyset$, then
		\begin{gather} 
		 G_\kappa(x,x')
			= \beta_d U(x,x^\prime)\delta^{\frac{d-4}{2}}(\sigma) +\beta^\prime_d V(x,x^\prime) \Theta(\sigma) \\ + \beta_d U'(x,x^\prime)\delta^{\frac{d-4}{2}}(\sigma_-) +\beta^\prime_d  V^\prime(x,x^\prime) \Theta(\sigma_-)
		\end{gather}
		where $\sigma_{-}$ is defined as per Equation \eqref{Eq: reflected Synge world function}.
	\end{itemize}
The function $U,U^\prime,V,V^\prime\in C^\infty(\mathcal{O}\times\mathcal{O})$ can be expanded as per Equation \eqref{Eq: expansion of U,V,U',V'} and the coefficients abide by the recursion relations identified by Equations \eqref{Eq: relations for U even dimension}, \eqref{Eq: relations for V even dimension} and \eqref{Eq: recursion for U', V'}.
\end{cord}

\begin{example}
Having established the counterpart of the Hadamard recursion relations on $\bH^d$ with Robin boundary conditions, it is noteworthy that one can compare them with an exact formula considering the retarded-minus-advanced propagator for a massless scalar field in $d=4$, using Equation \eqref{Eq: 4D massless case BF}. In particular this formula entails that
\begin{equation} 
\label{Eq: u_j, v_j 4D massless}
\begin{cases}
        u_0 = u^\prime_0=1, \\
        v_j = 0, \hspace{0.2cm} j \in \mathbb{N}_0, \\
        v'_0 = -\frac{2\kappa}{z+z^\prime}, \\
        v'_j = 2\kappa\sum_{n=0}^{j}A_n(z+z^\prime)\,E_{j-n}(z+z^\prime,\kappa) \hspace{0.2cm} j \in \mathbb{N},
    \end{cases}
\end{equation}
where both $A_n$ and $E_{j-n}$ are defined in Equation \eqref{Eq: 4D massless case BF}. In addition, Equation \eqref{Eq: recursion for U', V'} entails that, for $j=0$, the Hadamard recursion relations yield
\begin{equation}
\label{Eq: recursions v'0 4D}
    \begin{cases}
        \Box u'_0 + 2 \sigma_-^\mu \partial_\mu v'_0+2v'_0 = 0, \\
        \partial_z (u_0 + u'_0) |_{z=0} + \partial_z \sigma (v_0-v'_0) |_{z=0} = \kappa (u_0+u'_0)|_{z=0 }
    \end{cases} .
\end{equation}
Using that $u'_0 = 1$ and $v'_0 = -\frac{2\kappa}{z+z^\prime}$,  
\begin{equation}
        \sigma_-^\mu \partial_\mu v'_0 = \frac{2\kappa}{z+z^\prime} = -v'_0,
\end{equation}
so that the first equation is satisfied. Focusing on the boundary conditions, we have that
\begin{equation}
\partial_z (u_0 + u'_0) |_{z=0} + \partial_z \sigma_- (v_0-v'_0) |_{z=0} = 2\kappa = \kappa (u_0+u'_0)|_{z=0}.
\end{equation}
Hence $v'_0$ satisfies the Hadamard recursion relations with Robin boundary conditions. Focusing on the coefficients $\{v^\prime_j\}_{j \ge 1}$ and bearing in mind that $v_j=0$ for $j \in \mathbb{N}_0$, we obtain from Equation \eqref{Eq: 4D massless case BF} that
\begin{equation} 
\label{Eq: recursions v'j 4D massless}
    \begin{cases}
        \Box v'_j + 2(j+1) \sigma_-^\mu \partial_\mu v'_{j+1}+2(j+1)(j+2)v'_{j+1} = 0, \\
        v^\prime_{j+1}|_{z=0}=\frac{(\partial_z+\kappa)(v^\prime_j)|_{z=0}}{(j+1)z^\prime}, \hspace{0.2cm} j \in \mathbb{N}_0.
    \end{cases}
\end{equation}
These are the Hadamard recursion relations as in Equation \eqref{Eq: recursion for U', V'}.
\end{example}

\begin{remark}
An analogous computation can be performed starting from Example \ref{Ex: 2D massless case BF coefficients}. This yields the reflected Hadamard coefficients in the expansion in powers of $\sigma_-$, which satisfy the corresponding transport and Robin boundary recursion relations. We omit the details, since they are identical to those in the four-dimensional case, apart from the dimension-dependent singular structure and minor normalization changes.
\end{remark}

\subsubsection{Hadamard Recursion Relations: Odd Dimensional Case}
We discuss odd dimensions by focusing only on the main formulae since their derivation is structurally identical to that in Section \ref{Sec: Hadamard Recurstion Relations even case ch2}. Mimicking the standard construction of the Hadamard recursion relations, see {\it e.g.} \cite{Garabedian_1964, Decanini:2005eg}, we consider the following expansions
\begin{equation} \label{Eq: expansion of U,V,U',V' odd}
	\begin{cases}
		U(x,x^\prime) = \sum_{j=0}^{\infty} u_j (\underline{x},z, \underline{x}',z') \sigma^j \\
		U'(x,x^\prime) = \sum_{j=0}^{\infty} u'_j (\underline{x},z, \underline{x}',z') \sigma_-^j 
	\end{cases}.
\end{equation}
As in the even scenario the coefficients of $U$ abide by the standard Hadamard recursion relations, namely
\begin{equation} \label{Eq: relations for U odd dimension}
	\begin{cases}
		(2-d) \sigma^\mu \partial_\mu u_0 = 0, \\
		[u_0] = 1, \\\\
		Pu_j + (2j+4-d)\sigma^\mu \partial_\mu u_{j+1} + (j+1)(2j+4-d)u_{j+1} = 0, \\
		[u_{j+1}] = -\frac{[Pu_j]}{2j+4-d}, \hspace{0.2cm} j\geq 0 
	\end{cases}
\end{equation}    
Focusing instead on $U^\prime$ we end up with
\begin{equation} 
	\label{Eq: recursion for U', V' odd}
	\begin{cases}
		(2-d) \sigma_-^\mu \partial_\mu u'_0 = 0, \\
		u'_0 |_{z=0} = u_0 |_{z=0}, \\\\
		Pu'_j + (2j+4-d) \sigma_-^\mu \partial_\mu u'_{j+1} + (j+1)(2j+4-d) u'_{j+1} = 0, \\
		\partial_z (u_j+u'_j) |_{z=0} + \frac{1}{2}(2j+4-d)\partial_z \sigma (u_{j+1}-u'_{j+1})|_{z=0} = - \kappa (u_j+u'_j)|_{z=0} ,\hspace{0.1cm} j\geq 0.
	\end{cases}
\end{equation}
\begin{remark}
	Observe that, as in the even case Equation \eqref{Eq: recursion for U', V' odd} is guaranteeing that $u_0=u^\prime_0$, which is tantamount to saying that the leading singularity of Equation \eqref{Eq: Ansatz on the Robin parametrix} is the same as that of $\omega_{2,N}$ while boundary conditions contribute to lower order terms.
\end{remark}

To conclude the section we remark that, as in the even case, the recursion relations that we have derived can also be applied at the level of the retarded-minus-advanced propagator as one can infer directly from Equation \eqref{Eq: State boundary condition}. We summarize this statement in the following corollary.

\begin{cord}
    \label{Cor: Fundamental Solutions odd}
	Let $G_\kappa\in\mathcal{D}^\prime(\bH^d\times\bH^d)$ be the retarded-minus-advanced propagator for the Klein-Gordon operator with Robin boundary conditions in odd spacetime dimensions $d>1$. Then 
	\begin{itemize}
		\item[\ding{104}] if $\mathcal{O}\cap\partial\bH^d=\emptyset$,  $G_{\kappa}|_{\mathcal{O}\times\mathcal{O}}(x,x^\prime)$, the integral kernel of $G_\kappa$, reads 
		$$G_\kappa(x,x^\prime)= \mathrm{sgn}(\Delta t)\,\frac{(-1)^{\frac{d-1}{2}}}{2\pi^\frac{d}{2}}\frac{U(x,x^\prime)}{(2\sigma)^{\frac{d-2}{2}}(x,x^\prime)}\Theta(\sigma(x,x^\prime)),$$
		\item[\ding{104}] if $\mathcal{O}\cap\partial\bH^d\neq\emptyset$, then
		\begin{flalign} 
			\notag &G_\kappa(x,x') =\\ &= \mathrm{sgn}(\Delta t)\,\frac{(-1)^{\frac{d-1}{2}}}{2\pi^\frac{d}{2}} \left(\frac{U(x,x^\prime)}{(2\sigma)^{\frac{d-2}{2}}(x,x^\prime)}\Theta(\sigma(x,x^\prime)) + \frac{U^\prime(x,x^\prime)}{(2\sigma_-)^{\frac{d-2}{2}}(x,x^\prime)}\Theta(\sigma_-(x,x^\prime))\right)
		\end{flalign}
		where $\sigma_{-}$ is defined as per Equation \eqref{Eq: reflected Synge world function}.
	\end{itemize}
	The function $U,U^\prime\in C^\infty(\mathcal{O}\times\mathcal{O})$ can be expanded as per Equation \eqref{Eq: expansion of U,V,U',V' odd} and the coefficients abide by the recursion relations identified by Equations \eqref{Eq: relations for U odd dimension} and \eqref{Eq: recursion for U', V' odd}.
\end{cord}

\subsection{Hadamard states}\label{Sec: Comparison of Hadamard states}
In this last section we discuss how to formulate a counterpart of the celebrated theorems by Radzikowski \cite{Radzikowski_1996, Radzikowski_1996_1}, see Theorem \ref{Thm: Radzikowski}. In Radzikowski's seminal work, the equivalence between the global Hadamard condition and the microlocal spectrum condition was established for Klein-Gordon fields on four-dimensional globally hyperbolic spacetimes without boundary. This result was later extended to higher-dimensional globally hyperbolic spacetimes, and more generally to vector-bundle valued fields, see \cite{Sahlmann_Verch_2001}. Here we discuss a generalization of these results adapted to the presence of a timelike boundary. 

\begin{theorem}
\label{Thm: Global-to-Local}
Let $(\mathbb{H}^d, \eta)$ be the $d$-dimensional half-Minkowski spacetime with $d\geq 2$, let $P: = \Box_{\eta} + m^2$ be the massive Klein-Gordon operator thereon and consider $\omega_{2, \kappa} \in  \mathcal{D}'(\mathbb{H}^d \times \mathbb{H}^d)$ abiding by Robin boundary conditions with $\kappa\leq 0$. The following statements are equivalent: 
\begin{itemize}
    \item[1.] $\omega_{2, \kappa}$ abides by Definition \ref{Def: Local Hadamard State}. 
    \item[2.] $\omega_{2, \kappa}$ satisfies Equation \eqref{Eq: State boundary condition} and the [CCR] in Equation \eqref{Eq: constraints on 2-pt function} modulo $C^{\infty}$, and
    \begin{equation*}
        \text{WF}(\omega_{2, \kappa}) = \{ (x, k, x', -k') \in T^{*}(\mathring{\mathbb{H}}^d \times\mathring{\mathbb{H}}^d) \setminus \{\boldsymbol{0}\} \, | \, (x, k) \, \dot{\sim} \, (x', k') \, \text{and} \, k \rhd 0 \},
    \end{equation*}
    where $\dot{\sim}$ indicates that the two points are connected by a generalized broken bicharacteristic (GBB) as per Definition \ref{Def: generalized broken bicharacteristics}.
\end{itemize}
    
\end{theorem}

\begin{proof}
$1 \Rightarrow 2$.  Following the same rationale as in \cite[Thm. 5.1]{Radzikowski_1996}, we focus on Equation \eqref{Eq: Ansatz on the Robin parametrix} starting from the bidistributions 
\begin{equation}
\label{Eq: b1, b2}
    b_1(x, x') \doteq \lim_{\epsilon \rightarrow 0^+} \frac{1}{\sigma_{\epsilon}^{\frac{d-2}{2}}(x, x^\prime)}, \, \, \, b_2(x, x') \doteq \lim_{\epsilon \rightarrow 0^+} \ln(\sigma_{\epsilon}(x, x^{\prime})), 
\end{equation}
where $\sigma_{\epsilon} (x, x')$ is defined as in Equation \eqref{Eq: local Hadamard two-point function}. In addition, we set  
\begin{equation}
\label{Eq: b1-, b2-}
    b_{1, -}(x, x') \doteq \lim_{\epsilon \rightarrow 0^+} \frac{1}{\sigma^{\frac{d-2}{2}}_{-, \epsilon}(x, x')}, \, \, \, b_{2, -}(x, x') \doteq \lim_{\epsilon \rightarrow 0^+} \ln(\sigma_{-, \epsilon}(x, x')), 
\end{equation}
where $\sigma_{-, \epsilon}(x, x') = \sigma_{-}(x,x') + 2 i \epsilon(t-t^\prime)+ \epsilon^2$, with $\sigma_{-}$ as per Equation \eqref{Eq: reflected Synge world function H^d}. Observe that both kernels in Equation \eqref{Eq: b1, b2} are defined on $\mathcal{O}\times\mathcal{O}\subset\bR^d\times\bR^d$. Therefore we can invoke directly \cite[Thm. 5.1]{Radzikowski_1996} to conclude that 
\begin{equation}
	\label{Eq: WF set b1m}
	\text{WF}(b_1) =\text{WF}(b_2)=\{ (x, k, x', -k') \in T^{*}(\mathcal{O} \times\mathcal{O}) \setminus \{\boldsymbol{0}\} \, | \, (x, k) \, \sim \, (x', k') \, \text{and} \, k \rhd 0 \} ,
\end{equation}
where $\sim$ entails that $x$ and $x^\prime$ are connected by a lightlike geodesic $\gamma$ to which $k$ is co-tangent, while $k^\prime$ is obtained from $k$ by parallel transport. Focusing on $b_{1,-}$ and $b_{2,-}$ we observe that 
$$b_{i,-}=(\iota^*_z\otimes\text{id})b_i, \, \, i = 1, 2,$$
where $\iota_z$ is the reflection map in Definition \ref{Def: Reflected Synge world function}. Hence, $\iota_z\otimes\text{id}$ is a diffeomorphism of $\bR^d\times\bR^d$, which entails \cite[Chap VIII]{Hormander_1990}
\begin{gather}
	\text{WF}(b_{1,-}) =\text{WF}(b_{2,-})=\text{WF}((\iota^*_z\otimes\text{id})b_i)=\notag\\
	=\{ (\iota_z(x), \iota^*_z(k), x', -k') \in T^{*}(\mathcal{O} \times\mathcal{O}) \setminus \{\boldsymbol{0}\} \, | \, (x, k) \, \dot{\sim} \, (x', k') \, \text{and} \, k \rhd 0 \},	\label{Eq: WF set b1m-}
\end{gather}
where, denoting $k=(k_0,k_1,\dots,k_{d-2},k_z)$, $\iota^*_z(k)=(k_0,k_1,\dots,k_{d-2},-k_z)$. To conclude we observe that $\omega_{2,\kappa}(x,x^\prime)=\Theta(z)\Theta(z^\prime)\tilde{\omega}_{2,\kappa}(x,x^\prime)$ where $\tilde{\omega}_{2,\kappa}$ has the same integral kernel of $\omega_{2,\kappa}$ though without the constraint that $z,z^\prime\geq 0$. On the one hand, we observe that this product of distributions is well defined on account of Theorem \ref{Thm: Hormander criterion}. On the other hand, it turns out that, for $z,z'>0$, being the Heaviside step functions smooth and equal to $1$, $\text{WF}(\omega_{2,\kappa})=\text{WF}(\tilde{\omega}_{2,\kappa})$. Combining this statement with Equations \eqref{Eq: WF set b1m} and \eqref{Eq: WF set b1m-}, the desired result descends.

\vskip .2cm

\noindent $2 \Longrightarrow 1$. Observe that the two-point correlation function in Proposition \ref{Prop: Hadamard 2-point function with Robin boundary conditions} satisfies the hypothesis on account of Theorem \ref{Thm: State is of local Hadamard form}. Consider a second state $\omega^\prime_{2,\kappa}$ which abides by the hypotheses of point {\em 2.}. Given any convex open subset $\mathcal{O}$ we call $\Delta\omega_{2,\kappa}=\omega^\prime_{2,\kappa}-\omega_{2,\kappa}$ restricted to $\mathcal{O}\times\mathcal{O}$. Since both two-point correlation functions must abide by the CCR condition in Equation \eqref{Eq: constraints on 2-pt function}, working at the level of integral kernels, it holds that $\Delta\omega_{2,\kappa}(x,x^\prime)=\Delta\omega_{2,\kappa}(x^\prime,x)$. At the same time 
$$\text{WF}(\Delta\omega_{2,\kappa})\subset\text{WF}(\omega_{2,\kappa})\cup\text{WF}(\omega^\prime_{2,\kappa})=\text{WF}(\omega_{2,\kappa}).$$ 
Yet, being $\Delta\omega_{2,\kappa}$ symmetric, it means that, if $(x,k,x^\prime,k^\prime)\in\text{WF}(\Delta\omega_{2,\kappa})$, then $(x^\prime,k^\prime,x,k)\in\text{WF}(\Delta\omega_{2,\kappa})$. Per hypothesis $k,-k^\prime\triangleright 0$, which means that $k^\prime$ is past directed. At the same time, if $(x^\prime,k^\prime,x,k)\in\text{WF}(\Delta\omega_{2,\kappa})$, then $k'$ is future directed and, therefore $k=k^\prime=0$, which entails $\text{WF}(\Delta\omega_{2,\kappa})=\emptyset$.
\end{proof}
 
We conclude by commenting on the r\^ole of the Feynman propagator. Following \cite{Duistermaat_1972} and the theory of distinguished parametrices, we can give the following definition; recall also Example \ref{Ex: WF set of propagators for KG}.

\begin{definition}\label{Def: Feynman Parametrix}
	Let $\bH^d$ be the $d$-dimensional half-Minkowski spacetime as per Equation \eqref{Eq: half Minkowski} and let $P$ be the Klein-Gordon operator. We say that $H^F_\kappa\in\mathcal{D}^\prime(\bH^d\times\bH^d)$ is a \textbf{Robin-Feynman parametrix} if 
	\begin{enumerate}
		\item it holds that
		$$(P\otimes\mathbb{I})H^F_\kappa=\delta+R_1\quad\textrm{and}\quad(\mathbb{I}\otimes P)H^F_\kappa=\delta+R_2,$$
		where $R_1,R_2\in C^\infty(\bH^d\times\bH^d)$. 
		\item given $\kappa<0$
		$$(\partial_{\mathsf{n}} H^F_\kappa + \kappa H^F_\kappa) \vert_{\partial \mathbb{H}^d} = 0,$$
        where $\mathsf{n}$ denotes the outward-pointing, unit normal to the boundary. 
		\item the singular structure of $H^{F}_{\kappa}$ is encoded by
		\begin{flalign}\label{Eq: WF Robin Feynmann parametrix}
        \notag
			&\operatorname{WF}(H^F_\kappa) = \\ &= \{(x,k_x, x', k_{x'}) \in \mathring{T}^*(\mathring{\bH}^d\times\mathring{\bH}^d) \, | \, (x,k_x) \, \dot{\sim}_{F} \, (x', -k_{x'}), k_x \ne 0 \} \cup \text{WF}(\delta_{2}),
		\end{flalign}
	where we adopt the short-hand notation $\mathring{T}^*(\mathring{bH}^d \times \mathring{\bH}^d) \doteq T^*(\mathring{\bH}^d\times\mathring{\bH}^d)\setminus\{\boldsymbol{0}\}$. Here $\dot{\sim}_{F}$ entails that there exists a generalized broken bicharacteristic connecting $(x,k_x)$ to $(x', -k_{x'})$ such that $-k_{x'}$ is the parallel transport of $k_x$ along it and if $x' \in J^{+}(x)$, then $k_x \triangleright 0$, while if $x' \in J^{-}(x)$, then $k_x \triangleleft 0$.
\end{enumerate}
\end{definition}

\begin{propd}\label{Prop: Existence of Feynman parametrices}
	Under the assumptions of Definition \ref{Def: Feynman Parametrix}, given $H_\kappa$ a Robin parametrix as per Definition \ref{Def: Robin-Hadamard paraemtrix} and $G^-_\kappa$ as per Equation \eqref{Eq: Robin fundamental solution via Fulling}, then $G^-_\kappa-iH_{\kappa}$ is a Feynman parametrix. 
\end{propd}

\begin{proof}
	On account of Theorem \ref{Thm: Global-to-Local} it suffices to prove the statement working with $\omega_{2,\kappa}$ as per Equation \eqref{Eq: omega2 Robin}. One can infer that, denoting by $G^F_\kappa\doteq G^-_\kappa-i\omega_{2,\kappa}$, it holds per construction that $(P\otimes\mathbb{I})G^F_\kappa=(\mathbb{I}\otimes P)G^F_\kappa=\delta$ and it abides by the Robin boundary conditions inheriting them from $G^-_\kappa$ and $\omega_{2, \kappa}$. In order to control the underlying wavefront set observe that, at the level of integral kernels, $G^F_\kappa(x,x^\prime)=\Theta(t-t^\prime)\omega_{2, \kappa}(x,x^\prime)+\Theta(t'-t)\omega_{2, \kappa}(x',x)$. Using Equation \eqref{Eq: WF Robin Feynmann parametrix}, one can apply the same line of reasoning used on globally hyperbolic spacetimes to draw the sought conclusion.
\end{proof}

    \chapter{Robin propagators and Hadamard states on spacetimes with timelike boundary}
\label{chapter3}

\begin{flushright}
\emph{``It seemed to be a sort of monster, or symbol representing a monster,\\ of a form which only a diseased fancy could conceive.''}\\
--- H.P. Lovecraft, \emph{The Call of Cthulhu}
\end{flushright}

\begin{flushright}
\emph{``An atom-blaster is a good weapon, but it can point both ways.''}\\
--- Isaac Asimov, \emph{Foundation}, Part V, The Merchant Princes
\end{flushright}

\noindent This chapter is based on: 
\begin{itemize}
    \item[\ding{104}]  \underline{Costeri, B.}, Dappiaggi, C. and Ju\'arez-aubry, B.A. (2026). \emph{The Hadamard Parametrix on Globally Hyperbolic Spacetimes with Robin Boundary Conditions: Fundamental Solutions and Hadamard States}. arXiv:2609.24465 [math-ph].
\end{itemize}

\begin{center}
    \textbf{Abstract}
\end{center}

On a $d$-dimensional, $d\geq 2$, standard static globally hyperbolic spacetime with a timelike boundary $(\mcM,g)$, we investigate the Klein-Gordon equation with Robin boundary conditions. First of all, we prove existence and uniqueness of the advanced and retarded fundamental solutions, deriving an explicit representation and discussing in addition their structural properties. Secondly, under the hypothesis of infinitesimal convexity of $\partial\mcM$ and of local finiteness of boundary reflections for broken null bicharacteristics, we characterize their wavefront set in the interior $\mathring{\mcM}=\mcM\setminus\partial\mcM$, using the propagation of singularities theorem of Melrose and Sj\"ostrand \cite[Thm. 4.1]{Melrose_1978}.

In the second part of the paper, we introduce a notion of Robin-Hadamard two-point correlation function as a positive distribution on $\mcM\times\mcM$ with prescribed antisymmetric part and singular structure, the latter being characterized in terms of its wavefront set. We complement this definition with a local Hadamard form. Up to a smooth remainder, this consists of the standard directed Hadamard parametrix together with additional contributions associated with the reflected null rays. Their coefficients are determined by transport equations supplemented by Robin matching conditions at the boundary. The construction applies to an arbitrary, but finite number of reflections. We prove that this local formulation is equivalent to the wavefront set condition, thereby establishing a counterpart of Radzikowski's theorem \cite{Radzikowski_1996, Radzikowski_1996_1} in the presence of a timelike boundary.

\vskip .1cm

\textbf{Main contributions:} My main contributions to the work on which this chapter is based concerned the variational construction of solutions to the mixed Cauchy problem for the Robin Klein--Gordon operator in Equation \eqref{Eq: KG equation curved} and the derivation of explicit formulae for the Dirichlet and Robin propagators, see Sections \ref{Sec: adv and ret Dirichlet propagators} and \ref{Sec: adv and ret Robin propagators}. More precisely, I constructed the corresponding fundamental solutions from those of an ambient globally hyperbolic spacetime and proved, by uniqueness, that they coincide with the propagators obtained through spectral methods. I also contributed substantially to the identification and formulation of the geometric assumptions underlying the analysis and derived the Hadamard recursion relations for both the direct and reflected coefficients, \textit{cf.}, Section \ref{Sec: Local Hadamard form and Recursion Relations}. The present chapter reflects only a preliminary version of the manuscript. The results were subsequently extended to general globally hyperbolic spacetimes with timelike boundary by removing the staticity assumption. I also made an essential contribution to this extension, in particular by verifying and adapting the variational construction to the more general setting and by revising the proof of the corresponding wavefront-set characterization.

\section{Introduction}
One of the key issues in quantum field theory on generic curved spacetimes is the lack of spacetime symmetries, which in turn entails the absence of a preferred notion of vacuum state. Even in the simplest theoretical setting of a free scalar field on a boundaryless background, this naturally raises the question of how to single out a physically meaningful class of states among the infinitely many algebraic states compatible with the underlying dynamics, see Section \ref{Sec: States and the GNS theorem}. On a globally hyperbolic spacetime $(\mcM,g)$ with empty boundary, this r\^ole is played by states of \emph{(global) Hadamard} form, \textit{cf.}, \cite{Sahlmann_Verch_2001}. Heuristically speaking, these are characterized by the universal structure of the singular part of their associated two-point correlation function. More precisely, the celebrated results of Radzikowski \cite{Radzikowski_1996, Radzikowski_1996_1} show that the global Hadamard condition, formulated in terms of the wavefront set of the two-point function, is equivalent to the \emph{local Hadamard condition}. In other words, a state is globally Hadamard if and only if, in a sufficiently small geodesically convex neighbourhood of every point of $\mcM$, the integral kernel of its two-point function is of local Hadamard form, that is, for every such neighbourhood $\mathcal{O}\subset\mcM$, one can write$$\omega_2 (x,y) = H(x,y) + W(x,y), \quad \text{for all} \, x, y \in \mathcal{O},$$ where $H$ admits a local expression in terms of the squared geodesic distance between the points, whilst $W$ is smooth. While the latter contribution contains the state-dependent information, the Hadamard parametrix $H$ encodes the universal ultraviolet singularities, which are determined locally by the geometry and the field equation. This property lies at the heart of the point-splitting construction of Wick polynomials and of the renormalized stress-energy tensor, \textit{cf.} Section \ref{Sec: Deformation Quantization} and Chapter \ref{Chapter 4}, while at the same time providing the analytic framework underlying perturbative quantum field theory on curved backgrounds, see, \textit{e.g.}, \cite{Brunetti_1996, Fewster:2013lqa}. In this sense, the Hadamard condition isolates precisely the short-distance behaviour expected of physically admissible states.

The presence of a timelike boundary modifies this picture in an essential way. Null singularities no longer propagate exclusively along ordinary null geodesics: once a null geodesic reaches the timelike boundary, it may be reflected and continue along a broken null trajectory, described in the language of $b$-calculus as a \emph{generalized broken bicharacteristic}, see \cite{Melrose_1993} and Appendix \ref{Sec: GBB}. Consequently, the singular structure of a two-point function satisfying a boundary condition cannot, in general, be captured solely by the ordinary Hadamard parametrix $H$. Already in the prototypical case of half-Minkowski spacetime, the singular kernel decomposes into a direct contribution, governed by the usual Synge world function, and a reflected contribution associated with null rays interacting with the boundary, \textit{cf.}, the analysis in Chapter \ref{chapter2}. The smooth coefficients entering the local expression of the reflected Hadamard parametrix satisfy a hierarchy of recursive relations, analogous to the standard Hadamard transport equations for the direct coefficients, supplemented by suitable boundary compatibility conditions, see Section \ref{Sec: Hadamard Recursion Relations} for their explicit computation in the half-space setting. One of the crucial questions addressed in this chapter is therefore whether such a local expansion persists once the assumption of a flat background is removed.

There is, however, a further reason for computing the reflected contribution to the two-point function explicitly, rather than merely characterizing its wavefront set. In the boundaryless theory, the Hadamard coefficients determine the universal local singular terms entering the point-splitting renormalization procedure. In the presence of a boundary, the reflected coefficients play an analogous r\^ole for boundary-induced singularities. In particular, when the bi-differential operator defining the quantum improved stress-energy tensor $T_{\mu\nu}$ is applied to the two-point function, the reflected Hadamard sector gives rise to a state-independent contribution to the singular behaviour of its expectation value as the boundary is approached. Computing these coefficients therefore provides direct access to the universal boundary divergence of local observables and allows it to be disentangled from the smooth, state-dependent contribution. This constitutes one of the main motivations for developing a local reflected Hadamard expansion on a generic curved background.

The goal of the present chapter is hence to extend the framework and the results obtained in Chapter \ref{chapter2} in the half-space setting to standard static globally hyperbolic spacetimes with timelike boundary and, in particular, to identify both the global microlocal structure and the corresponding local, branchwise Hadamard expansion of any physically admissible state. The analysis is carried out under a collection of geometric and analytic assumptions whose r\^ole is worth making explicit from the outset. Our basic setting is that of a standard static, globally hyperbolic spacetime $(\mcM,g)$ with non-empty timelike boundary $\partial \mcM \ne \emptyset$, whose Cauchy surface $(\Sigma,h)$ is of bounded geometry. Furthermore, we work under the standing assumption that the boundary is weakly locally (or infinitesimally) convex. These requirements are collected in the notion of an \emph{admissible spacetime} introduced in Definition \ref{Def: Standard Static Spacetime}. Let us discuss each of the aforementioned assumptions more in detail: 
\begin{itemize}
    \item[\ding{104}] Staticity of the underlying background is primarily an analytic rather than a microlocal restriction. It permits one to reduce the Klein-Gordon equation to an evolution equation governed by a self-adjoint spatial operator and hence to construct the advanced and retarded Robin propagators by spectral methods, following the strategy of \cite{Dappiaggi-Drago_2019}. It also makes available a distinguished ground-state two-point function through the functional calculus of the spatial realization. Neither r\^ole is intrinsic to the local propagation of singularities. Indeed, we are currently finalizing a generalization of the results discussed in this chapter to the case in which the staticity assumption on the underlying background is dropped. Preliminary computations indicate that the existence and uniqueness of the advanced and retarded Robin propagators can be established by means of a variational argument, similar in spirit to those discussed in Sections \ref{Sec: Variational Dirichlet propagators} and \ref{Sec: adv and ret Robin propagators} for Dirichlet and Robin boundary conditions, respectively. The microlocal propagation argument in Theorem \ref{Thm: WF of Propagators} can then be extended, with only minor modifications, to this considerably more general setting, still relying on the seminal work of Melrose and Sj"ostrand \cite{Melrose_1978}. What is genuinely lost once staticity is removed is the canonical ground-state construction based on positive frequency with respect to the static Killing flow. The existence of Hadamard two-point functions must then be addressed by different methods, for instance by a deformation argument in the same spirit of \cite{Dappiaggi-Marta_2021}. 
    \item[\ding{104}] The bounded-geometry assumption has a similarly identifiable analytic r\^ole. Together with the boundedness of the lapse function and of its inverse, it provides a robust Sobolev theory on $\Sigma$ and $\partial\Sigma$, including the trace maps required to formulate the Robin realization of the spatial operator and to apply the spectral construction of \cite{Dappiaggi-Drago_2019}. Thus, bounded geometry should not be regarded as an intrinsic ingredient in the local constructions developed below, for which one only needs the corresponding local geometric and analytic control. The assumption could therefore be weakened whenever existence, uniqueness and the required mapping properties of the Robin propagators are available by other means.
    \item[\ding{104}] Weak local convexity guarantees that sufficiently small geodesically convex neighbourhoods adapted to the manifold with boundary can be chosen so that the relevant geodesic segments remain entirely within $\mcM$. Consequently, the associated Synge world function is intrinsic to the spacetime with boundary and it does not depend on an arbitrary extension of the metric across $\partial\mcM$. More generally, this condition allows the ordinary and reflected Synge world functions to be simultaneously defined and compared in a suitable neighbourhood of the boundary. In the setting of Definition \ref{Def: Standard Static Spacetime}, weak local convexity of the boundary is equivalent to the \emph{no-glancing condition} of Definition \ref{Ass: no-glancing}. Geometrically, the no-glancing condition requires every null geodesic reaching the boundary from the interior to intersect it transversally. This restriction is not required in the general theory of propagation of singularities for hyperbolic boundary value problems. As a matter of fact, the seminal works of Melrose and Sj\"ostrand \cite{Melrose_1978,Melrose_1982} were specifically designed to accommodate glancing and grazing phenomena and, in particular, the tangential propagation of singularities along the boundary. Related developments, as well as a complementary treatment of propagation, reflection, and diffraction for wave equations in the presence of a boundary, can be found in \cite{Taylor1976}. Our stronger assumption serves a different purpose. By excluding glancing interactions, it ensures that every boundary hit relevant to the present construction occurs in the hyperbolic region, where incoming and outgoing null covectors are related by the usual reflection law and the reflected null dynamics admits a smooth branchwise description. This property is essential for defining the reflected Synge world function locally and for deriving the corresponding transport equations for the reflected Hadamard coefficients. We therefore do not claim that Hadamard states fail to exist in the presence of glancing rays. Rather, what ceases to be justified is the simple branchwise local representation employed here. In that more general setting, one should instead expect the compressed cotangent bundle and the full framework of generalized broken bicharacteristics developed by Melrose \cite{Melrose_1993} to become necessary.
\end{itemize}

A second group of hypotheses concerns the reflected null dynamics. Throughout most sections, we shall impose a \emph{local finiteness condition} on the reflected dynamics, see Assumption \ref{Ass: No Zeno points}, which rules out an accumulation of boundary interactions within a bounded interval of the global time coordinate. In particular, this excludes the Zeno-type behaviour discussed in Definition \ref{Def: Zeno point} and in Example \ref{Ex: Zeno}, in which infinitely many transversal reflections accumulate at finite time and approach a limiting glancing configuration. It is worth stressing that the no-glancing and no-Zeno requirements are logically distinct hypotheses. The former controls each individual interaction with the boundary, whereas the latter controls the accumulation of successive interactions. Local finiteness is used when identifying the wavefront set of the propagators with pairs of covectors connected by finite broken null bicharacteristics and when propagating singularities to a prescribed Cauchy hypersurface. If this assumption is removed, the Melrose-Sj\"ostrand theory still provides the natural language in which propagation should be formulated, but our description in terms of a finite sequence of ordinary reflections no longer captures all possible trajectories.

For the construction of the branchwise local Hadamard parametrix we make one further regularity assumption, namely, Assumption \ref{Ass: Finite regular reflections}. It excludes reflected conjugate points along the null branches under consideration and requires the incoming and outgoing branchwise Synge functions to admit compatible smooth one-sided extensions at the reflection points. Equivalently, our local analysis avoids caustics and their reflected analogues. This assumption is deliberately stronger than what is needed for the microlocal characterization of Hadamard states, but it is necessary to organize the singular set into smooth reflected branches and to construct the corresponding coefficients by transport equations. Accordingly, it can be dropped if one is interested only in the wavefront-set formulation. For the final equivalence between the global and branchwise local Hadamard conditions we also require the family of reflected parametrices to be \emph{microlocally admissible}, so that the sum over distinct reflected branches defines a distribution with microlocally controlled wavefront set. Local finiteness along each individual broken bicharacteristic does not by itself guarantee this property, since a fixed pair of endpoints may in principle be joined by infinitely many distinct regular branches.

Under these assumptions, our first main result concerns the classical dynamics. Starting from the advanced and retarded propagators associated with the Robin boundary condition, we determine their wavefront sets using the propagation theorem of Melrose and Sj\"ostrand \cite[Thm. 4.1]{Melrose_1978}. Robin boundary conditions fall within their real Neumann-type class, while the timelike character of $\partial\mcM$ makes the boundary non-characteristic for the Klein-Gordon operator. In the absence of glancing and accumulation points, their generalized broken Hamilton flow reduces in our setting to the reflected null dynamics described geometrically in Section \ref{Sec: Lorentzian manifolds with a timelike boundary}. This yields a precise characterization of the singular support of the Pauli-Jordan propagator in terms of pairs of covectors connected by finite broken null bicharacteristics. After introducing a boundary-adapted microlocal Hadamard condition, we construct, under the appropriate spectral assumptions, a distinguished Robin Hadamard two-point function associated with the static ground state. Here an additional restriction enters which is unrelated to the propagation analysis: we require the relevant spatial realization to be non-negative and to satisfy the infrared regularity condition needed for the inverse fractional powers entering the two-point function. In the sector considered explicitly in this work we exclude boundary bound states, see Remark \ref{Rmk: range of variability of kappa}. With our sign convention this is implemented by restricting to $\kappa\leq0$ when discussing Hadamard states. This restriction is not needed for the existence and uniqueness of the advanced and retarded propagators, for which it suffices that the spatial realization be bounded from below. The bound-state sector is subtler at the quantum level. Depending on the Robin parameter and the mass, boundary-localized modes may remain in the positive spectral sector, reach zero energy, or generate a negative component and therefore an instability obstructing the usual static ground-state prescription. Although one expects the contribution of a stable bound-state sector to be microlocally smoother than the propagating high-frequency part, this statement requires a separate analysis and will be addressed elsewhere. 

The second main part of the paper is devoted to the analysis of the local singular structure. For each regular reflected branch we construct a reflected counterpart of the Synge world function and derive transport equations determining the associated Hadamard coefficients. The resulting parametrix is the sum of the ordinary directed Hadamard contribution and one reflected contribution for each relevant null branch. In this way the boundary condition does not alter the direct ultraviolet singularity but supplements it by new singularities supported on reflected null relations. We finally prove a boundary counterpart of Radzikowski's local-to-global theorem \cite{Radzikowski_1996, Radzikowski_1996_1}. More precisely, under the branch regularity and microlocal admissibility assumptions described above, the branchwise local Robin Hadamard form is equivalent to the boundary-adapted microlocal spectrum condition. This extends our previous analysis of half-Minkowski spacetime \cite{Costeri_25} to standard static backgrounds.

Our results should also be compared with the extensive literature on quantum fields in anti-de Sitter and asymptotically anti-de Sitter spacetimes. Timelike conformal boundaries make these geometries a natural testing ground for the r\^ole of boundary conditions in quantum field theory, and both the construction of admissible states and the propagation of singularities have been investigated from several complementary viewpoints, see, \textit{e.g.}, \cite{Dappiaggi:2017wvj,Dappiaggi-Marta_2020, Dappiaggi-Marta_2021, Wrochna, Gannot_2022}. The setting considered here is nevertheless analytically different. In the Poincaré patch of anti-de Sitter spacetime, conformal compactification produces a Klein-Gordon operator with an effective potential singular at the conformal boundary. The present paper instead considers a smooth Lorentzian metric up to a genuine timelike boundary and regular Robin boundary conditions. The two theories therefore share much of their microlocal geometry but require different analytic treatments near the boundary.

Several questions are left open by the present analysis. A first natural problem concerns the reflected Hadamard coefficients themselves. In the boundaryless setting, the off-diagonal Hadamard coefficients are symmetric under interchange of their arguments and are related, order by order, to the Seeley-DeWitt coefficients of the corresponding heat-kernel expansion. The symmetry statement, whose proof in the smooth Lorentzian setting is due to Moretti \cite{Moretti_2000}, is particularly important for point-splitting renormalization of the stress-energy tensor. Our branch-reversal results establish the corresponding symmetry of the reflected parametrices modulo smooth contributions, but they neither require nor imply symmetry of the individual reflected coefficients. It would therefore be desirable to prove a genuine reflected analogue of Moretti's theorem and to identify the corresponding relation with boundary Seeley-DeWitt coefficients. We expect that the reflected Hadamard and heat-kernel coefficients encode the same local geometric information, although the relevant coefficients should appear in different linear combinations because the hyperbolic reflection problem and the elliptic heat-kernel expansion organize the boundary data differently. A second open issue is whether the results established in the aforementioned setting extend to the regime in which bound states, both stable and unstable, are present, see \cite{Wrochna2012StaticExternalPotentials, FelipePitelli2024}. At present, it remains unclear whether the presence of such boundary-localized modes obstructs the construction of Hadamard and ground states or modifies their singularity structure in an essential way. Preliminary computations, however, suggest that the contribution of the bound-state sector is in fact smooth and therefore does not affect the Hadamard singularities of the two-point function. Clarifying this point should ultimately lead to a boundary-sensitive formulation of the theory in terms of local algebras, allowing one to determine whether and how the presence of bound states can be detected at the level of local observables and their preferred representations.

\paragraph*{Synopsis --} 
A synopsis of the chapter is as follows. 

In Section \ref{Sec: Lorentzian manifolds with a timelike boundary}, we introduce the preliminary geometric notions used throughout the paper. More precisely, we work on \emph{admissible spacetimes} in the sense of Definition \ref{Def: Standard Static Spacetime}, \textit{i.e.}, globally hyperbolic manifolds with weakly convex timelike boundary and Cauchy surfaces of bounded geometry. To simplify the analysis, we also impose the no-glancing hypothesis \ref{Ass: no-glancing}, thereby excluding light rays propagating tangentially to the boundary. In Section \ref{Sec: Geodesic and Reflected Geodesic Distances Claudio}, we recall the definition and some basic properties of the Synge world function. Under the standing Assumption \ref{Ass: no-glancing}, we also construct a reflected counterpart of this quantity, encoding singularities propagating along reflected null geodesics. To this end, we introduce the notion of a {\em regular $N$-reflected branch chart}, see Definition \ref{Def: Regular reflected branch chart}, accounting for the possibility that the same pair of points in $\mathring{\mcM}$ may be connected by several broken geodesics undergoing different numbers of reflections at the boundary. This leads to the definition of the {\em branchwise $N$-reflected Synge world function}, \textit{cf.}, Definition \ref{Def: Reflected Synge's world function} and to establishing several of its useful properties, such as symmetry and the eikonal equation. In the last part of the section, we discuss the geometric assumptions needed to establish the equivalence between the microlocal characterization of Hadamard states and their local counterpart. 

Section \ref{Sec: BV problem curved} is devoted to the formulation of the problem under scrutiny, namely, the study of solutions to the Klein-Gordon equation with Robin boundary conditions on an admissible spacetime. In Section \ref{Sec: adv and ret Dirichlet propagators}, we first recall the spectral construction of the advanced and retarded propagators satisfying Dirichlet and Robin boundary conditions. We then develop a variational construction of the corresponding propagators, see Theorem \ref{Thm: variational Dirichlet problem}, and prove its equivalence with the spectral one. In addition, we derive explicit representations of the Dirichlet Green operators in terms of the propagators of the Klein-Gordon operator on a suitable ambient spacetime and, subsequently, of the Robin propagators in terms of the Dirichlet ones. This formulation is particularly well suited to the treatment of singular potentials. Building on the geometric framework developed in the first geometric section, we prove that these have indeed the desired wavefront set, see Theorem \ref{Thm: WF of Propagators}. 

In Section \ref{Sec: Hadamard states with Robin boundary conditions}, we introduce a notion of Hadamard two-point correlation function for the Klein-Gordon operator with Robin boundary conditions, under the standing geometric assumptions outlined in the previous sections and excluding the occurrence of bound states. Definition \ref{Def: Robin Hadamard two-point function} introduces a boundary-adapted microlocal Hadamard condition, in which singularities are required to propagate along broken null bicharacteristics with positive frequency in the first entry. We then construct an explicit representative of this class, namely the two-point function associated with the ground state. In parallel, we formulate a local Hadamard condition by prescribing the singular structure of admissible two-point functions on both ordinary geodesically convex neighbourhoods and regular reflected branch charts, see Definition \ref{Def: Regular reflected branch chart}. More precisely, distinguishing between even and odd spacetime dimensions, in Section \ref{Sec: Local Hadamard form and Recursion Relations}, we derive the directed and reflected Hadamard recursion relations for the corresponding coefficients on a $1$-reflected branch domain and then extend the construction inductively to arbitrary $N\geq1$. We finally prove a counterpart of Radzikowski's theorem \cite{Radzikowski_1996, Radzikowski_1996_1} for globally hyperbolic spacetimes with timelike boundary, establishing the equivalence between the branchwise local Robin-Hadamard form, \textit{cf.}, Definition \ref{Def: Admissible reflected Hadamard assembly but not yet an Avenger} and the microlocal boundary-adapted Hadamard condition, see Theorem \ref{Thm: Global-to-Local curved}. This extends the corresponding result obtained in \cite{Costeri_25} for the half-Minkowski spacetime.

\section{Lorentzian manifolds with a timelike boundary}
\label{Sec: Lorentzian manifolds with a timelike boundary}

The goal of this section is twofold. On the one hand we fix the main notations and conventions employed throughout this chapter. On the the other hand we introduce the key geometric data at the heart of our work. These can be divided between global and local structures and our presentation shall reflect such difference. At the same time we will limit ourselves to outlining only those properties which will be used in the following sections. Hence, a reader, who is interested in learning more details about these topics, is referred to \cite{Lee_2018}, \cite{ONeill83} and \cite{Ak_Hau_2020}. For a succinct overview of the key notions in Lorentzian geometry, albeit for boundaryless manifolds, we refer to Section \ref{Sec: Geometric preliminaries}. 

We recall that a {\em spacetime} is a pair $(\mathcal{M},g)$, where $\mcM$ is a $d-$dimensional, oriented and connected manifold, $d \ge 2$, endowed with a smooth Lorentzian metric $g$ of signature $(1, d-1)$, that is $(+,-,\dots, -)$, \textit{cf.}, Definition \ref{Def: spacetime}. Unless stated otherwise, we assume that $\partial\mcM$ might be non empty. Whenever the Lorentzian metric is clear from the context, we shall simply write $\mcM$ in place of $(\mcM,g)$, with a slight abuse of notation. In addition, we require that $(\mcM, g)$ is also {\em time-oriented}, namely there exists an everywhere non-vanishing timelike vector field $\chi\in\Gamma(T\mcM)$ which has been selected once and for all. 

\begin{definition}
\label{Def: time-like boundary}
	Given a spacetime $(\mathcal{M},g)$, we call $\partial \mathcal{M}$ a \textbf{timelike boundary} if $\partial\mathcal{M}\neq\emptyset$ and, denoting by $\iota: \partial \mathcal{M} \hookrightarrow \mathcal{M}$ the natural inclusion map, the pullback $\iota^* g$ identifies a Lorentzian metric on $\partial \mathcal{M}$. In this case, $(\mathcal{M}, g)$ is said to be a spacetime with timelike boundary and we denote by $\mathring{\mathcal{M}}=\mathcal{M}\setminus\partial\mathcal{M}$ its interior.
\end{definition}

Among the plethora of spacetimes with a timelike boundary as per Definition \ref{Def: time-like boundary}, we confine our attention to those which are \emph{globally hyperbolic} in the sense of Definition \ref{Def: globally hyperbolic manifold}, provided one considers the appropriate causal structure as discussed in \cite{Ak_Hau_2020}. A notable property of globally hyperbolic spacetimes has been proven in \cite[Thm 1.1]{Ak_Hau_2020} as a direct consequence of $(\mathcal{M},g)$ possessing a Cauchy orthogonal splitting. Here we report part of this result, limited to those aspects which will be of interest in our analysis.

\begin{propd}
\label{Prop: Globally Hyperbolic w boundary}
	Let $(\mcM,g)$ be a globally hyperbolic spacetime as per Definition \ref{Def: globally hyperbolic manifold}. There exists an isometry $\psi: \mathbb{R} \times \Sigma \rightarrow \mathcal{M}$ such that the line element associated to $\psi^* g$ is of the form
	\begin{equation}
		\label{Eq: line element psi*g}
		ds^2 = \beta dt^2 - h_t,
	\end{equation}
	where $\{t\}\times\Sigma$ is a smooth, spacelike, Cauchy hypersurface for all $t\in\bR$, while $t: \mathbb{R} \times \Sigma \rightarrow \mathbb{R}$ is a temporal function whose gradient $\nabla t$ is tangent to $\partial\mcM$. In addition $\beta \in C^{\infty}(\mathbb{R} \times \Sigma;(0,\infty))$, while $\{h_t\}_{t \in \mathbb{R}}$ is a family of smooth Riemannian metrics on $\{t\} \times \Sigma$, varying smoothly with $t$.
\end{propd}

\begin{remark}
Compared with item $(iii)$ of Theorem \ref{Thm: globally hyperbolic}, Proposition \ref{Prop: Globally Hyperbolic w boundary} contains an additional boundary compatibility condition: the gradient of the temporal function is required to be tangent to the timelike boundary. This ensures that the corresponding time function is adapted not only to the causal structure of the spacetime, but also to the geometry of the boundary.
\end{remark}

\noindent Observe that, since per hypothesis $\partial\mathcal{M}\neq\emptyset$, then also $\partial\Sigma\neq\emptyset$ and we denote the interior of a Cauchy surface as $\mathring{\Sigma}=\Sigma\setminus\partial\Sigma$. In our work, we want to make strong contact with \cite{Dappiaggi-Drago_2019} in which advanced and retarded fundamental solutions for the Klein-Gordon operator have been constructed on a suitable class of globally hyperbolic spacetimes, by means of spectral techniques. In turn, their application requires additional constraints on the underlying geometry, which we now outline succinctly. More precisely, we are interested in working with Lorentzian manifolds whose Cauchy surfaces are of bounded geometry. In the following we combine the setting outlined in \cite{GerardOulghaziWrochna2017HadamardBoundedGeometry} with the definitions, given in \cite{AmmannGrosseNistor}, of a Riemannian manifold of bounded geometry with a non empty boundary. As starting point we recall the following standard characterization, see \cite{Eichhorn1991BanachManifoldMetrics}.

\begin{definition}\label{Def: Bounded_geometry}
	A Riemannian manifold $(\mathsf{N},h)$ with $\partial \mathsf{N}=\emptyset$ is called of \textbf{bounded geometry} if the injectivity radius $r_{\mathrm{inj}}(\mathsf{N})>0$ and if $T \mathsf{N}$ is of totally bounded curvature, that is $\|\nabla^k \mathrm{Riem}\|_{L^\infty}<\infty$ for all $k\in\mathbb{N}\cup\{0\}$, $\mathrm{Riem}$ being the curvature tensor and $\nabla$ the Levi-Civita connection associated with the Riemannian metric $h$.
\end{definition}

\noindent To avoid the problem that $r_{\mathrm{inj}}(\mathsf{N})$ vanishes if we drop the assumption $\partial \mathsf{N}=\emptyset$, one must first consider the following generalization:

\begin{definition}\label{Def: Bounded_geometry_submanifold}
	Let $(\mathsf{N},h)$ be a Riemannian manifold of bounded geometry as per Definition \ref{Def: Bounded_geometry} and let $(Y,\iota_Y)$ be a codimension $1$ closed, embedded, smooth submanifold with an inward pointing, unit normal vector field ${\mathsf n}_Y$. We say that $(Y,\iota^*_Y h)$ is a \textbf{bounded geometry submanifold} if the following two conditions hold:
	\begin{enumerate}
		\item the second fundamental form $K_Y$ of $Y$ in $\mathsf{N}$ together with all its covariant derivatives along $Y$ is bounded.
		\item there exists $\epsilon_Y>0$ such that the map $$\varphi_{{\mathsf n}_Y}:Y\times(-\epsilon_Y,\epsilon_Y)\to \mathsf N, \qquad (x,z)\mapsto\varphi_{{\mathsf n}_Y}(x,z)\doteq\exp_x(z {\mathsf n}_{Y,x}),$$ is injective, where $\exp_x$ is the exponential map of $\mathsf N$ at $x \in Y$.
	\end{enumerate}
\end{definition} 

\noindent We observe that, as proven in \cite{AmmannGrosseNistor}, Definition \ref{Def: Bounded_geometry_submanifold} entails that $(Y,\iota^*_Y g)$ is automatically a Riemannian manifold of bounded geometry in the sense of Definition \ref{Def: Bounded_geometry}. We can thus introduce the class of Riemannian manifolds relevant to us. To disambiguate between Definition \ref{Def: Bounded_geometry} and to make contact with the structures already introduced, we denote by $\Sigma$ Riemannian manifolds with a non-empty boundary.

\begin{definition}\label{Def: Bounded_geometry_boundary}
	Let $(\Sigma,h)$ be a Riemannian manifold with $\partial\Sigma\neq\emptyset$. We say that $(\Sigma,h)$ has \textbf{bounded geometry} if there exists a Riemannian manifold of bounded geometry $(\widehat{\Sigma},\widehat{h})$ of the same dimension of $\Sigma$ such that 
	\begin{enumerate}
		\item $\Sigma$ is a closed subset of $\widehat{\Sigma}$ and $h=\widehat{h}|_\Sigma$.
		\item $(\partial\Sigma,\iota^*\widehat{h})$ is a bounded geometry submanifold of $\widehat{\Sigma}$, where $\iota:\partial\Sigma\to\widehat{\Sigma}$ is the embedding map.
	\end{enumerate}
\end{definition}

\begin{remark}
	We remark that in \cite{Schick2001BoundaryBoundedGeometry} a definition of a Riemannian manifold with boundary and of bounded geometry has been given without making any reference to the ambient space $(\widehat{\Sigma},\widehat{h})$. On the one hand, Definition \ref{Def: Bounded_geometry_boundary} is equivalent to one given in this reference. On the other hand, in the ensuing discussion, the existence of $\widehat{\Sigma}$ will play an important role and, therefore, we highlight it from the very beginning.
\end{remark}

\noindent Henceforth, we shall restrict our attention to a distinguished subclass of globally hyperbolic spacetimes for which the orthogonal splitting can be chosen with $t$-independent coefficients.

\begin{definition}\label{Def: Standard Static Spacetime}
	Let $(\mcM,g)$ be a $d$-dimensional, globally hyperbolic spacetime, $d\geq 2$, with a timelike boundary as per Definition \ref{Def: globally hyperbolic manifold} and Proposition \ref{Prop: Globally Hyperbolic w boundary}. We call $(\mcM, g)$ \textbf{admissible} if 
	\begin{itemize}
	\item[\ding{104}]  it is \textbf{(standard) static}, namely the representation in Equation \eqref{Eq: line element psi*g} can be chosen so that $\partial_t$ is a timelike Killing field, \textit{i.e.}, the lapse function $\beta$ is $t$-independent and $h_t=h_0\equiv h$ for all $t\in\bR$.
	\item[\ding{104}] it has a Cauchy surface of bounded geometry, that is, $(\Sigma,h)$ is a Riemannian manifold of bounded geometry as per Definition \ref{Def: Bounded_geometry_boundary}.
	\item[\ding{104}] it is \textbf{infinitesimally convex} at $\partial\mcM$. This means that, given a boundary-defining function $z \in C^\infty(\partial\mcM\times [0,\epsilon);[0,\infty))$, that is $\partial\mcM=z^{-1}(0)$ and $d z\neq 0$ at any point $p\in\partial\mcM$, the metric induced Hessian 
	$$\mathrm{Hess}_g(z)(X,X)\leq 0,\quad\forall X\in T_p\mcM,\;\mathrm{and}\;g(X,\mathsf{n})=0.$$
	Here $\mathsf{n}$ is the inward pointing normal vector to $\partial\mcM$ at $p$.
\end{itemize}
\end{definition}

\begin{remark}\label{Rem: Weak vs Infinitesimal Convexity}
We observe that, in the definition of infinitesimal convexity, we consider a collar neighbourhood of $\partial\mcM$ of the form $\partial\mcM\times [0,\epsilon)$, $\epsilon>0$, whose existence is a byproduct of Definition \ref{Def: Bounded_geometry_submanifold}.  As shown in \cite{Caponio13}, particularly Theorem 3.16 and its proof, generalizing a classical result by Bishop in the Riemannian setting, this condition is independent from the choice of the boundary function under the given assumptions, and it is equivalent to weak local convexity. Therefore we use interchangeably the adjectives \emph{infinitesimal} and \emph{weak local} when referring to convexity. The relevance of this condition will become clear when defining convex geodesic neighbourhoods in $\mcM$. In turn, these will be the geometric backbone for the construction of the reflected Hadamard parametrix in Section \ref{Sec: Local Hadamard form and Recursion Relations}.
\end{remark}

\begin{remark}\label{Rem: Comparison to GOW}
	We highlight that our assumptions on the underlying background are slightly different from those in \cite{GerardOulghaziWrochna2017HadamardBoundedGeometry}. In this reference Lorentzian manifolds of bounded geometry are introduced and, under the additional assumption of global hyperbolicity, an associated notion of Cauchy hypersurface of bounded geometry is developed, see \cite[Def. 3.1 \& 3.3]{GerardOulghaziWrochna2017HadamardBoundedGeometry}. These assumptions are motivated by the goal of establishing a global, pseudodifferential construction of Hadamard states. In our framework bounded geometry is a tool to guarantee the existence on each Cauchy surface of a good notion of Sobolev spaces and of trace maps thereon, see \cite{AmmannGrosseNistor}. Yet, if we impose in addition that, in Equation \eqref{Eq: line element psi*g}, $\beta\in C^\infty_b(\Sigma,h)$, namely $\beta$ is smooth and bounded with all its covariant derivatives up to all orders, then a globally hyperbolic spacetime $(\mathcal{M},g)$ as per Definition \ref{Def: Standard Static Spacetime} is also admissible according to \cite{GerardOulghaziWrochna2017HadamardBoundedGeometry}.
\end{remark}

\begin{example}
	The prototypical example of a globally hyperbolic spacetime with a non-empty timelike boundary abiding by Definition \ref{Def: Standard Static Spacetime} is $d-$dimensional Minkowski half-space $(\mathbb{H}^d, \eta)$, which serves as testing ground for the investigation of quantum field theories on more general backgrounds. We refrain from discussing it here, since a detailed account of this scenario can be found in \cite{Costeri_25}, see also Chapter \ref{chapter2}.
\end{example}

\begin{example}\label{Rem: no AdS}
	In the mathematical physics literature, the notion of a spacetime with timelike boundary is typically exemplified by the \emph{$d$-dimensional Anti-de Sitter spacetime} $\mathbb{A}d\mathbb{S}_{d}$, $d>2$. Upon considering the restriction to the Poincaré patch $P\mathbb{A}d\mathbb{S}_{d}$, a conformal rescaling of the metric identifies it with the interior of the $d$-dimensional Minkowski half-space, endowed with a timelike conformal boundary, see Remark \ref{Ex: AdS}. The main difficulty in this setting is that, under this conformal transformation, mass terms such as the one in the Klein-Gordon equation give rise on the half-space to a potential, singular at the boundary. This behaviour requires techniques different from those discussed in the present thesis in order to construct Hadamard states compatible with Robin boundary conditions, \textit{cf.}, \cite{DappiaggiJuarezAubrySingh26}. 
\end{example}

\noindent We conclude this first introductory part of the paper by establishing an ancillary geometric property possessed by the class of backgrounds that we consider, which, in turn, is a slight generalization of \cite[Cor 5.8]{Ak_Hau_2020}. For related results, see also \cite{GrosseMurro2020}.

\begin{propd}\label{Prop: Extension of Globally Hyperbolic}
Let $(\mathcal{M},g)$ be a standard static, globally hyperbolic spacetime with timelike boundary as per Definition \ref{Def: globally hyperbolic manifold} and the first item in Definition \ref{Def: Standard Static Spacetime}, such that, referring to the orthogonal splitting as per Proposition \ref{Prop: Globally Hyperbolic w boundary}, the Cauchy surface $(\Sigma,h)$ is of bounded geometry, \textit{cf.}, Definition \ref{Def: Bounded_geometry_boundary}. Then, there exists a standard static, globally hyperbolic spacetime $(\mcM^\prime,g^\prime)$ with empty boundary such that $(\mcM,g)$ embeds isometrically therein.
\end{propd}

Before proving Proposition \ref{Prop: Extension of Globally Hyperbolic}, we recall for the reader's convenience a preliminary result which will be used in the sequel, namely the \emph{Hopf-Rinow theorem}, see \cite[Thm. 7.1]{Petersen1998}.

\begin{theorem}
\label{Thm: Hopf-Rinow}
Let $(\Sigma,h)$ be a connected Riemannian manifold and let $p\in\Sigma$. The following statements are equivalent:
\begin{itemize}
\item[(i)] $\Sigma$ is geodesically complete at $p$, that is, every geodesic starting at $p$ is defined for all times.
\item[(ii)] $\Sigma$ is geodesically complete, namely every maximal geodesic on $\Sigma$ is defined on all of $\mathbb{R}$.
\item[(iii)] Every closed and bounded subset of $\Sigma$ is compact, that is, $\Sigma$ satisfies the Heine-Borel property.
\item[(iv)] $(\Sigma,h)$ is metrically complete with respect to the Riemannian distance induced by $h$.
\end{itemize}
Moreover, if any, hence all, of these equivalent conditions hold, then any two points in $\Sigma$ can be joined by a minimizing geodesic.
\end{theorem}

\begin{proof}
Under the given assumptions, Definition \ref{Def: Bounded_geometry_boundary} guarantees that there exists $(\widehat{\Sigma},\widehat{h})$, a Riemannian manifold of bounded geometry with $\partial\widehat{\Sigma}=\emptyset$ extending $(\Sigma, h)$. Up to the identification of $\mcM$ with $\bR\times\Sigma$ which is left implicit, we set $\mcM^\prime=\bR\times\widehat{\Sigma}$. We endow it with the metric $g^\prime$ whose associated line element reads
	$$ds^2= \beta^\prime dt^2 - \widehat{h}.$$
	Here $\beta^\prime\in C^\infty(\widehat{\Sigma};(0,\infty))$ must be chosen so that $\beta^\prime|_\Sigma=\beta$. In order for $(\mcM^\prime,g')$ to be globally hyperbolic, the Riemannian manifold $\widehat{\Sigma}$ endowed with the optical metric $(\beta')^{-1}\widehat{h}$ must be complete, see, {\it e.g.}, \cite[Thm. 4.4]{CaponioJavaloyesSanchez2011RandersCausality} and \cite[Rem. 7.3]{Sanchez2008GlobalHyperbolicity}. This result also entails that, being $(\mcM, g)$ globally hyperbolic per hypothesis, $q_\Sigma\doteq\beta^{-1}h$ is complete on $\Sigma$. Furthermore, since $\Sigma$ is per hypothesis a closed subset of $\widehat{\Sigma}$, there exists $\tilde{\beta}\in C^\infty(\widehat{\Sigma};(0,\infty))$ such that $\tilde{\beta}|_{\Sigma}=\beta$. However, there is no guarantee that the optical metric $q \doteq \tilde{\beta}^{-1}\widehat{h}$ is complete. 
    
    To circumvent this issue, we invoke a classical result in differential geometry, see \cite{NomizuOzeki1961}, which asserts that for every Riemannian manifold $(\widehat{\Sigma},q)$ there exists a smooth function $\Omega\in C^\infty(\widehat{\Sigma};(0,\infty))$ such that the conformally rescaled manifold $(\widehat{\Sigma},\Omega^2 q)$ is complete. We prove in the following that such $\Omega$ can be chosen so that $\Omega|_\Sigma=1$. Since $(\Sigma,q_\Sigma)$ is complete, using \cite{Gordon1973,Gordon1974} there exists a smooth proper function $r\in C^\infty(\Sigma;[0,\infty))$ such that $|dr|_{q_\Sigma}\doteq \sqrt{q_\Sigma^{-1}(dr,dr)}\leq\frac{1}{2}.$ Observe that the proof in these two references applies also to complete Riemannian manifolds with non-empty boundary. We extend $r$ to a smooth proper function $R\in C^\infty(\widehat{\Sigma};[0,\infty))$ such that $R|_{\Sigma}=r$ and on $\Sigma$, $|dR|_q=|dr|_{q_\Sigma}\leq\frac{1}{2}$. First of all, one can extend $r$ smoothly to a neighbourhood of $\Sigma$, using a collar neighbourhood of $\partial\Sigma$ in $\widehat\Sigma$, see Definition \ref{Def: Bounded_geometry_submanifold}. This extension is then patched with a smooth positive exhaustion of $\widehat\Sigma$, whose existence follows from \cite[Prop.~2.28]{Lee_2013}. The patching can be arranged so that the resulting function agrees with $r$ on $\Sigma$ and, by construction  $|dR|_q=|dr|_{q_\Sigma}$ on $\Sigma$. Herein we can extend $r$ smoothly across the boundary and, then, we proceed with an iteration building a smooth exhaustion function of $\widehat{\Sigma}$, see \cite[Prop 2.28]{Lee_2013}. Setting for simplicity $F\doteq|dR|_q^2$, we choose $\Theta\in C^\infty([0,\infty);[0,\infty))$ such that 
	$$\Theta(s)=0\;\mathrm{if}\; 0\leq s\leq \frac{1}{2}\quad\mathrm{and}\quad 1+\Theta(s)\geq \sqrt{s}\;\text{for all}\; s\geq0.$$
	Setting $\Omega\doteq1+\Theta\circ F$ this is per construction smooth and strictly positive. Furthermore, $|dr|_{q_\Sigma}\leq\frac{1}{2}$ entails $F|_\Sigma\leq\frac{1}{4}$ and thus $\Omega|_\Sigma=1$. We have found the sought candidate for the conformal factor and we verify that it enjoys the necessary properties. Hence, setting $q_\Omega\doteq\Omega^2 q$, for each $x\in\widehat{\Sigma}$
	$$|dR|_{q_\Omega}(x)=\Omega^{-1}(x)|dR|_{q}(x)=\frac{\sqrt{F(x)}}{1+\Theta(F(x))}\leq 1.$$
	Thus, for every piecewise differentiable curve $\gamma:[a,b]\to\widehat{\Sigma}$, with $a,b$ finite, it holds that
$$|R(\gamma(b))-R(\gamma(a))|	\leq\int_a^b |dR_{\gamma(t)}(\dot\gamma(t))|\,dt \leq	\int_a^b |\dot\gamma(t)|_{q_\Omega}\,dt=L_{q_\Omega}(\gamma),$$
where $L_{q_\Omega}(\gamma)$ denotes the length of the curve $\gamma$ with respect to the metric $q_\Omega$. In turn, this entails that, for every $x,y\in\widehat{\Sigma}$, 
$$|R(x)-R(y)|\leq d_{q_\Omega}(x,y),$$
namely $R$ is $1$-Lipschitz with respect to the Riemannian distance induced by $q_\Omega$. Having established this property, we can consider any but fixed point $x_0\in\widehat{\Sigma}$ and $L>0$. Denoting by $B_{q_\Omega}(x_0,L)$ the ball of radius $L$, centred at $x_0$, with distance induced by $q_\Omega$, it holds that, for any $y\in B_{q_\Omega}(x_0,L)$, 
$$R(y)\leq R(x_0)+L.$$
In other words $\overline{B_{q_\Omega}(x_0,L)}\subset	R^{-1}\bigl([0,R(x_0)+L]\bigr)$, which is a compact set, being $R$ proper. We have thus proven that any open ball is relatively compact. Consequently, since any bounded subset of $\widehat{\Sigma}$ is contained in one of such balls, it is also relatively compact. This entails that we can now invoke the Hopf-Rinow theorem, see Theorem \ref{Thm: Hopf-Rinow}, to conclude that $(\widehat{\Sigma}, q_\Omega)$ is complete. Setting $\beta^\prime\doteq\Omega^{-2}\tilde\beta$ is the last step in order to conclude the proof.
\end{proof}

\begin{remark}
We observe that Proposition \ref{Prop: Extension of Globally Hyperbolic} does not entail that $(\mcM^\prime,g^\prime)$ is a Lorentzian manifold of bounded geometry in the sense of \cite{GerardOulghaziWrochna2017HadamardBoundedGeometry} since there is no control on the boundedness of $\beta^\prime$ and of all its covariant derivatives up to all orders. 
\end{remark}

\begin{definition}\label{Def: Cauchy neighbourhood}
	Let $(\mcM,g)$ be an admissible spacetime as per Definition \ref{Def: Standard Static Spacetime} and let us identify it with $\bR\times\Sigma$, leaving the corresponding isometry implicit. We denote by $$\Sigma_0 \doteq\{0\}\times\Sigma,$$ the Cauchy hypersurface at $t=0$. For every $T>0$, we set
	$$\mathcal{N}_T\doteq t^{-1}((-T,T))=(-T,T)\times\Sigma.$$
	We call $\mathcal{N}_T$ a \textbf{causally convex Cauchy neighbourhood} of $\Sigma_0$. In the following we fix one such open set, denoting it simply by $\mathcal{N}$, and we set $\mathring{\mathcal{N}}\doteq\mathcal{N}\cap\mathring{\mcM}$.
\end{definition}

\noindent Recall that $t$ is a temporal function, hence strictly monotone along every causal curve. Hence, as in a globally hyperbolic spacetime with empty boundary, every causal curve whose endpoints lie in $\mathcal{N}_T$ is entirely contained therein. This entails that $\mathcal{N}_T$ is causally convex.

\subsection{On the Synge world function and its reflected counterpart}\label{Sec: Geodesic and Reflected Geodesic Distances Claudio} 

In this section we introduce a few additional geometric structures, which will play a key r\^ole in the identification of a local form for Hadamard states in presence of a timelike boundary. First and foremost, we will recall the standard notion of \emph{Synge world function}, and subsequently we will introduce a counterpart which accounts for the reflection of light rays at $\partial\mcM$. In this respect, we note that the weak local convexity of the boundary already avoids the possibility that a light ray can intersect tangentially the boundary. More precisely, the third item Definition \ref{Def: Standard Static Spacetime} is equivalent to requiring that the underlying spacetime abides by the \emph{no glancing} assumption. 

\begin{definition}
\label{Ass: no-glancing}
Let $(\mcM,g)$ be an admissible spacetime as per Definition \ref{Def: Standard Static Spacetime}. We say that $(\mcM,g)$ abides by the \textbf{no glancing hypothesis}, if, for any geodesic $\gamma:I\subseteq\bR\to M$ for which there exists $s,s_0\in I$ such that $\gamma(s)\in\mathring{\mcM}$, while $\gamma(s_0)\in\partial\mcM$, then
\begin{equation}
\label{Eq: No Glancing}
g(\dot{\gamma}(s_0),\mathsf{n})\neq 0,
\end{equation}
where $\dot{\gamma}$ is the tangent vector to $\gamma$ while $\mathsf{n}$ is the normal vector, inward pointing from $\partial\mcM$ at $s_0$. 
\end{definition}

\noindent We observe that the condition on the existence of a point $s\in I$ for which $\gamma(s)$ lies in the interior of $\mcM$ is necessary, since, being $\partial\mcM$ timelike, there are lightlike curves entirely contained in $\partial\mcM$. 

\begin{theorem}
Let $(\mcM, g)$ be a $d$-dimensional globally hyperbolic spacetime with a timelike boundary. Its boundary is weakly locally (or infinitesimally) convex [WC] as per third item in Definition \ref{Def: Standard Static Spacetime} if and only if the no-glancing condition [NG] in Definition \ref{Ass: no-glancing} holds true. 
\end{theorem}

\begin{proof}
($\Longrightarrow$). Given $p \in \partial \mcM$, we consider $\mathcal{U}_p\subset\mcM$ and Gaussian normal coordinates $(\mathsf{y}, z)$ so that the metric $g$ takes the form
\begin{equation*}
ds^2 = dz^2 + h(\mathsf{y},z)=dz^2+h_{ij}(\mathsf{y},z)d\mathsf{y}^i d\mathsf{y}^j,
\end{equation*}
where $h$ is a Lorentzian metric. Assume, by contradiction, that there exists a geodesic $\gamma: [0,1] \to \mcM$ with $\gamma(0) \in \mathring{\mcM}$ and $s_0\in (0,1]$ such that $\gamma(s_0)=p$ while $g(\dot{\gamma}(s_0), \partial_z) =0$. Since $\partial_z$ is normal to the boundary, this entails that $\dot{\gamma}(s_0)$ is tangent to $\partial\mcM$. Since $\Gamma^z_{zz}=\Gamma^z_{iz}=0$ and $\Gamma^z_{ij}=-\frac{1}{2}\partial_z h_{ij}$, it follows that 
$$\mathrm{Hess}_g(z)_{ij} = \nabla_i \nabla_j z = \partial_i \partial_j z - \Gamma^z_{ij} \partial_z z = - \Gamma^z_{ij}= \frac{1}{2}\partial_z h_{ij},$$ 
while the $z$-components of the geodesic equations reads
\begin{equation*}
\ddot{z}(s) + \Gamma^z_{k j} \dot{\gamma}^k(s) \dot{\gamma}^j(s) = \ddot{z}(s) - \frac{1}{2} \partial_z h_{kj} \, \dot{\mathsf y}^k(s) \dot{\mathsf y}^j(s) = 0.
\end{equation*}
Since, per hypothesis, at $p\in\partial\mcM$, $\mathrm{Hess}_g(z)_{ij}(s_0) = \frac{1}{2} \partial_z h_{ij}(s_0) \le 0$, it holds that
\begin{equation*}
\ddot{z}(s) = \frac{1}{2}\partial_z h_{kj} \, \dot{\mathsf y}^k(s) \dot{\mathsf y}^j(s) \le \frac{1}{2} \underbrace{[\partial_z h_{kj} - \partial_z h_{kj}(s_0)]}_{\Gamma^z_{kj}(s) - \Gamma^z_{kj}(s_0)} \, \dot{\mathsf y}^k(s) \dot{\mathsf y}^j(s).
    \end{equation*}
Smoothness of the Christoffel symbols entails that
\begin{equation*}
\bigg \vert \Gamma^z_{kj}(s) - \Gamma^z_{kj}(s_0) \bigg \vert = \bigg \vert \int_{s_0}^s \partial_\lambda \Gamma^z_{kj}(\lambda) \, d \lambda \bigg \vert = \bigg \vert \int_0^{z(s)} \partial_z \Gamma^z_{kj} \, dz \bigg \vert \le C |z(s)|,
\end{equation*}
where $C>0$ can be chosen uniformly on a sufficiently small compact subset of $\mathcal{U}_p$ containing both $p$ and $\gamma(s)$. Since, on a sufficiently small interval of the affine parameter $s$, we can also claim that $\dot{\mathsf{y}^k}$ is bounded for all $k=1,\dots, d-1$, with $d \doteq \dim\mcM$, this entails that there exists a second positive constant $C^\prime$ such that  $\ddot{z}(s)\leq C^\prime z(s)$, where we have dropped the absolute value being $z$ positive in $\mcM$. Recalling that $\dot{z}(s_0) = 0$, this inequality yields upon repeated integration
\begin{flalign*}
\dot{z}(s) & \leq C^\prime\int_{s_0}^s  z(\lambda) \, d\lambda, \\
z(s) &\leq C^\prime\int_{s_0}^s \int_{\lambda}^s z(\lambda) \, d\lambda \, d\eta =  C^\prime \int_{s_0}^s (s-\lambda) z(\lambda) \, d\lambda \leq C^\prime s \underbrace{\int_{s_0}^s z(\lambda) \, d\lambda}_{\mathsf R(s)}.
    \end{flalign*}
Notice that $\mathsf R (s_0) = 0$ and $\mathsf R'(s) = z(s) \le C' s \mathsf R(s)$. Since $\mathsf{R}(s)\geq 0$ being the integral of a positive quantity, by Gr\"onwall lemma, we obtain that $\mathsf R(s) = 0$ and, thus, $z(s) = 0$. This is a contradiction since the geodesic is evolving along $\partial\mcM$.

\vskip .2cm

($\Longleftarrow$) Assume the no-glancing hypothesis and that the boundary is not weakly infinitesimally convex. Then, there exists $p \in \partial \mcM$ and a vector field $X \in T_p \mcM$ such that $g(X,\partial_z)=0$ and $\mathrm{Hess}_g(z)(X,X) > 0$. As above, $z$ is a boundary function defined in an open subset $\mathcal{U}_p$ containing $p$ where Gaussian normal coordinates have been implicitly introduced. Let $\gamma: I \to \mcM$, $I=[0,1]$, be the geodesic such that $\gamma(0)=p$, while $\dot{\gamma}(0)=X$. Denoting by $z(s) \doteq z(\gamma(s))$ for any $s \in I$ we have that  $z(0)= 0$ and $\dot{z}(0) = d z(X) = 0$.  The geodesic equation entails in turn that
$$\ddot{z}(0)= -\Gamma^z_{ij} {X}^i {X}^j = \mathrm{Hess}_g(z) {X}^i {X}^j \equiv \mathrm{Hess}_g(z) (X, X) > 0.$$ 
Expanding $z(s)$ in Taylor series around $s = 0$, we therefore obtain $$z(s) = \frac12 \mathrm{Hess}_g(z) (X,X) s^2 + \mathcal{O}(s^2).$$ Therefore, neglecting the infinitesimal higher order contributions, there exists $s^\prime>0$ such that $z(s) > 0$ for all $s\in(0,s^\prime)$, which implies $\gamma(s)\in\mathring{\mcM}$. At the same time $dz(\dot{\gamma}(0))=g(\dot{\gamma}(0), \partial_z) =0$, which contradicts the no-glancing hypothesis and, hence, it concludes the proof.
\end{proof}

\paragraph{Synge World Function.} As next step we define a key ingredient in the analysis of the structural properties of Hadamard states. On account of our standing assumptions, we can guarantee the existence of a globally hyperbolic, static spacetime with empty boundary, $(\mcM^\prime,g^\prime)$ containing $(\mcM,g)$, see Proposition \ref{Prop: Extension of Globally Hyperbolic}. Let $\mathcal{U}^\prime\subset\mcM^\prime$ be a geodesically convex subset and let $\mathcal{U}\doteq \mathcal{U}^\prime\cap\mcM$. For any pair of points $x,y\in \mathcal{U}$, let $\gamma^{(x,y)}:[0,1]\to \mathcal{U}'$ be the unique geodesic in $\mcM^\prime$ connecting them, \textit{i.e.}, $\gamma^{(x,y)}(0) = x$ and $\gamma^{(x,y)}(1) = y$. Then we denote by $\sigma$ the \textbf{Synge world function}, that is the halved squared geodesic distance defined by
	\begin{equation}\label{Eq: Synge World Function Interior}
		\sigma(x,y)\doteq\frac{1}{2}\int\limits_0^1 g^\prime(\dot{\gamma}^{(x,y)}(s),\dot{\gamma}^{(x,y)}(s)) \, ds,
	\end{equation}
where $\dot{\gamma}^{(x,y)}$ is the tangent vector to $\gamma^{(x,y)}$. 

\begin{remark}
    Strictly speaking, in Equation \eqref{Eq: Synge World Function Interior}, we should have written $\sigma(y,x)$ instead of $\sigma(x,y)$. However, since the Synge world function is symmetric under the exchange of its arguments, as recalled below, this distinction is immaterial.
\end{remark}

\begin{remark}\label{Rem: Convexity of the boundary}
	Equation \eqref{Eq: Synge World Function Interior} codifies in a single formula two distinct possibilities that we have to account for:
	\begin{enumerate}
		\item $\mathcal{U}^\prime\subset\mathring{\mcM}$. In this case $\mathcal{U}^\prime=\mathcal{U}$ and we could have avoided referring to the ambient globally hyperbolic spacetime $\mcM^\prime$ replacing $g^\prime$ with $g$ in Equation \eqref{Eq: Synge World Function Interior} since $g^\prime|_\mcM=g$.
		\item $\mathcal{U}^\prime\cap\partial\mcM\neq\emptyset$. In this case $\mathcal{U}^\prime\neq \mathcal{U}$ and one should account for two different scenarios, namely, given any pair of points $x,y\in \mathcal{U}$, the connecting geodesic $\gamma^{(x,y)}$ is entirely contained in $\mathcal{U}$ or not. In the first instance, one can replace once more $g^\prime$ with $g$, while, in the second case, this is not possible. As a matter of fact, in the latter scenario, the definition of $\sigma(x,y)$ depends on the choice of $\mcM^\prime$ which is highly non-unique. If we require that $\mcM$ is weakly convex at $\partial\mcM$ as per Definition \ref{Def: Standard Static Spacetime}, one can fine tune $\mathcal{U}$ so that all geodesics connecting two points $x,y\in \mathcal{U}$ lie entirely therein, see \cite{Caponio13}. This is the reason why we have taken this condition as a standing assumption.
	\end{enumerate}
\end{remark}

For later convenience, we recall some standard properties of Synge's world function, as defined in Equation \eqref{Eq: Synge World Function Interior}. We omit their proof and refer the interested reader to \cite{Poisson_2011}.
As above, we denote by $\mathcal{U} \doteq \mathcal{U}^\prime\cap\mcM$ an open subset such that $\mathcal{U}^\prime$ is geodesically convex:
\begin{itemize}
	\item[\ding{104}] $\sigma\in C^\infty(\mathcal{U}\times \mathcal{U})$, it is symmetric and it vanishes if $x$ is connected to $y$ by a lightlike curve.
	\item[\ding{104}] $\sigma$ satisfies an {\em eikonal equation} in both variables, that is, 
	\begin{equation}\label{Eq: Eikonal Equation for Sigma}
	g^{-1}(d_x\sigma,d_x\sigma)=g^{-1}(d_y\sigma,d_y\sigma)=2\sigma,
	\end{equation}
	the subscripts $x$ and $y$ denoting respectively whether the differential is acting on the first or on the second entry.
\item[\ding{104}] Denoting the coincidence point limit by 
	$$[\cdot]:C^\infty(\mathcal{U}\times \mathcal{U})\to C^\infty(\mathcal{U}),\quad f(x,y)\mapsto [f](x)\doteq f(x,x),$$
	it holds that 
	\begin{equation}\label{eq: Coincidence Point Limit for Sigma}
	[\sigma]=0,\quad[\sigma_{;\nu}]=0,\quad[\sigma_{;\mu\nu}]=g_{\mu\nu},\quad[\Box_g \sigma]=d,
\end{equation}
where $d \doteq \dim\mcM$. Observe that the subscript $\sigma_{;\nu}\doteq \nabla_{\nu,x}\sigma$, the $x$ entailing that the covariant derivative acts on the first variable. Should we need to act on the second entry of $\sigma$, we would employ primed indices, {\it e.g.}, $\sigma_{;\mu^\prime}\doteq\nabla_{\mu,y}\sigma$. With reference to Remark \ref{Rem: Convexity of the boundary}, these identities do not depend on the choice of $\mcM^\prime$ and they hold true also at $\partial\mcM$.
\end{itemize}

\paragraph{Reflected Synge World Function.} In order to characterize the singularity structure of the two-point correlation function of a Hadamard state, as well as that of the advanced and retarded propagators associated with a Klein-Gordon operator on $(\mcM,g)$, an additional geometric structure is needed. Heuristically, this structure should encode the fact that geodesics, upon reaching $\partial\mcM$, are reflected back into the bulk. In Chapter \ref{chapter2}, in the case of half-Minkowski spacetime, this structure was constructed directly from Synge world function by exploiting the existence of a discrete isometry, namely $z\mapsto -z$, where $z$ denotes the coordinate orthogonal to the boundary, located at $z=0$. In the more general setting considered here, no such special geometric assumption is available. Therefore, a different construction is required, which we now outline. Heuristically speaking, despite the assumption that $\partial\mcM$ is weakly-convex, we need to account for the possibility that a geodesic has multiple reflections, that is it hits several time $\partial\mcM$. In the following, in order to make the r\^ole of reflections more transparent, we split the regime where only one reflection is possible, from that where an arbitrary number is allowed. The reason is that, in the first case all formulae and, more importantly, their interpretation are more transparent and accessible, especially if one seeks a comparison with Chapter \ref{chapter2}.

\vskip .2cm

Let $(\mcM,g)$ be an admissible spacetime as per Definition \ref{Def: Standard Static Spacetime}. For any $p\in\partial\mcM$, we define the \textbf{reflection map}
\begin{equation}\label{Eq: Reflection Vector}
	\mathcal{R}_p:T_p\mcM\to T_p\mcM,\quad v\mapsto\mathcal{R}(v)\doteq v-2g(v,\mathsf{n})\mathsf{n},
\end{equation}
where $\mathsf{n}\in T_p\mcM$ is the inward pointing unit vector, normal to $\partial \mcM$.

\begin{definition}\label{Def: N-reflected initial data}
	Let $N\geq 1$. We denote by $\Gamma_N\subset T\mathring{\mcM}$ the collection of those points $(x,v)$ for which there exist $\tau_0,\ldots,\tau_{N-1}\in(0,1)$, with $\tau_0<\cdots<\tau_{N-1}$, and a continuous, piecewise geodesic curve $\gamma_{(x,v)}:[0,1]\to\mcM$ of the form
	\begin{equation}\label{Eq: gamma map}
		\gamma_{(x,v)}(\tau)=\left\{
		\begin{array}{ll}
			\gamma_0(\tau) & \tau\in[0,\tau_0],\\
			\gamma_1(\tau) & \tau\in[\tau_0,\tau_1],\\
			\ldots & \\
			\gamma_N(\tau) & \tau\in[\tau_{N-1},1],
		\end{array}
		\right.
	\end{equation}
	such that the following conditions hold:
	\begin{itemize} 
		\item[\ding{104}] $\gamma_{(x,v)}(0)=x$ and $\dot{\gamma}_{(x,v)}(0)=v$. Furthermore, setting $x_i\doteq\gamma_{(x,v)}(\tau_i)$, it holds that $x_i\in\partial\mcM$ for all $i=0,\ldots,N-1$, while $\gamma_{(x,v)}(1)\in\mathring{\mcM}$.
		\item[\ding{104}] Each $\gamma_i$ is affinely parametrized and, setting $v_i\doteq\dot{\gamma}_i(\tau_i)$, it holds by continuity of $\gamma_{(x,v)}$ that
		$$\gamma_i(\tau_i)=\gamma_{i+1}(\tau_i)=x_i,\qquad \dot{\gamma}_{i+1}(\tau_i)=\mathcal{R}_{x_i}(v_i),$$
		for every $i=0,\ldots,N-1$.
		\item[\ding{104}] The curve has no further intersections with the boundary, namely, setting $\tau_{-1}= 0$ and $\tau_N= 1$, it holds that $\gamma_i[(\tau_{i-1},\tau_i)]\subset\mathring{\mcM}$ for every $i=0,\ldots,N$.
	\end{itemize}
	We call $\gamma_{(x,v)}$ the \textbf{$N$-reflected broken geodesic} generated by $(x,v)$, while $\tau_i$ and $x_i$ are called respectively its \emph{reflection times} and \emph{reflection points}.
\end{definition}

\noindent Observe that weak convexity of the boundary entails that $g(v_i,\mathsf{n})\neq 0$ at every reflection point, see also Definition \ref{Ass: no-glancing}. In the following we establish smooth dependence of the reflection times and points with respect to $(x,v)\in\Gamma_N$.  

\begin{lemd}\label{Lem: Smooth dependence of reflected geodesics}
	For every $N\geq 1$, $\Gamma_N$ is an open subset of $T\mathring{\mcM}$. Furthermore, the maps
	$$(x,v)\mapsto\tau_i(x,v),\qquad (x,v)\mapsto x_i(x,v),\qquad (x,v)\mapsto v_i(x,v),$$
	are smooth on $\Gamma_N$ for every $i=0,\ldots,N-1$. In addition, also the endpoint map $(x,v)\mapsto\gamma_{(x,v)}(1)$ is smooth.
\end{lemd}

\begin{proof}
	Let $(\bar{x},\bar{v})\in\Gamma_N$ and denote by $\bar{\tau}_0,\ldots,\bar{\tau}_{N-1}$ the corresponding reflection times. Consider first the geodesic segment stemming from $(\bar{x},\bar{v})$ and let $z$ be a boundary-defining function in a neighbourhood of its first reflection point. Denoting by $\phi_s$ the geodesic flow of the ambient spacetime $(\mcM^\prime,g^\prime)$ as per Proposition \ref{Prop: Extension of Globally Hyperbolic} and by $\pi:T\mcM^\prime\to\mcM^\prime$ the canonical projection, we set
	$$F_0(x,v,s)\doteq z\bigl(\pi\circ\phi_s(x,v)\bigr).$$
	At $(\bar{x},\bar{v},\bar{\tau}_0)$ it holds that $F_0=0$, while $\partial_sF_0\neq 0$ on account of the transversality condition in Definition \ref{Def: N-reflected initial data}. The implicit function theorem therefore identifies, in a neighbourhood of $(\bar{x},\bar{v})$, a unique smooth first reflection time $\tau_0(x,v)$. Consequently, both the first reflection point and the incoming and outgoing velocity vectors depend smoothly on $(x,v)$. The same argument can be applied iteratively starting from the geodesic segment stemming from the reflected initial datum at $x_0(x,v)$. This yields inductively the smoothness of all reflection times and points as well as of the incoming velocity vectors. One can draw a similar conclusion for the endpoint at $\tau=1$.
	
	We are left with one last property to establish, namely that, up to shrinking the neighbourhood of $(\bar{x},\bar{v})$, the broken geodesics obtained varying $(x,v)$ have no additional intersections with $\partial\mcM$. To this end, choose pairwise disjoint open intervals $I_i\subset(0,1)$, where each $I_i$ contains only the reflection time $\bar{\tau}_i$, but none of the others. The complement $K_0\doteq[0,1]\setminus\bigcup_{i=0}^{N-1}I_i$ is compact and, by Definition \ref{Def: N-reflected initial data}, its image $K\doteq\gamma_{(\bar{x},\bar{v})}(K_0)\subset\mathring{\mcM}$ is also compact. Since $\partial\mcM$ is closed, picking an auxiliary Riemannian metric on $\mcM$, the distance between $K$ and $\partial\mcM$ is strictly positive. Having already established the smooth dependence of the geodesic segments on their initial data, varying them in a sufficiently small neighbourhood of $(\bar{x},\bar{v})$, does not make this distance shrink to $0$. Hence they cannot intersect $\partial\mcM$ outside the intervals $I_i$. Consequently, every initial datum in this neighbourhood generates a broken geodesic with exactly $N$ reflections. Therefore, we have found that, for every $(\bar{x}, \bar{v}) \in \Gamma_N$, there exists an open subset $U_{(\bar{x},\bar{v})}$ of $T\mathring{\mcM}$ which lies entirely in $\Gamma_N$. Consequently we can cover the latter using these subsets, which is tantamount to saying that $\Gamma_N$ is open.
\end{proof}

Observe that, under the no glancing hypothesis, we know that, since $\dot{\gamma}_0(\tau_0)$ is outward pointing, then $\mathcal{R}(\dot{\gamma}_0(\tau_0))$ is directed towards the interior of $\mcM$. Iterating, the same applies at every reflection point.  We can collect this procedure in a {\em N-reflected exponential map}
\begin{equation}\label{Eq: Reflected Exp Map}
\mathrm{Exp}_{-,N}:\Gamma_N\to\mathring{\mcM},\quad (x,v)\mapsto\mathrm{Exp}_{-,N}(x,v)\doteq\gamma_{(x,v)}(1).
\end{equation}
In view of Lemma \ref{Lem: Smooth dependence of reflected geodesics}, the map $\mathrm{Exp}_{-,N}$ is smooth. These and some of the following concepts have appeared already in the literature with a slightly different nomenclature, especially in the analysis of billiard flows, see {\it e.g.} \cite{Sogge}. We associate to it the \emph{$N$-reflected endpoint map}, which serves the purpose of encoding both the initial and the endpoint of a broken geodesic:
\begin{equation}\label{Eq: N-reflected endpoint map}
\Phi_N:\Gamma_N\to\mathring{\mcM}\times\mathring{\mcM},\quad (x,v)\mapsto\Phi_N(x,v)\doteq\bigl(x,\mathrm{Exp}_{-,N}(x,v)\bigr).
\end{equation}
It is important to keep in mind that $\Phi_N$ need not be injective, since distinct $N$-reflected broken geodesics may connect the same pair of points. Before identifying suitable local restrictions of $\Phi_N$, we single out those initial data at which its differential is invertible, so that $\Phi_N$ is a local diffeomorphism. The following definition is inspired by a similar analysis in \cite{Wunsch}, see in particular Section 4.

\begin{definition}\label{Def: Regular reflected datum}
Let $N\geq 1$ and let $(x,v)\in\Gamma_N$, as per Definition \ref{Def: N-reflected initial data}. We call $\Gamma_N^{\rm reg}\subset\Gamma_N$ the collection of all \textbf{regular $N$-reflected data} $(x,v)$, that is the differential
$$d_v\mathrm{Exp}_{-,N}|_{(x,v)}:T_x\mcM\to T_{\mathrm{Exp}_{-,N}(x,v)}\mcM$$
	is an isomorphism. Here the subscript $v$ denotes differentiation along the fibres of $T\mathring{\mcM}$. At the same time, we say that $y\in\mathring{\mcM}$ is {\em reflected-conjugate} to $x$ (along $\gamma_{(x,v)}$) if $y=\mathrm{Exp}_{-,N}(x,v)$ but $d_v\mathrm{Exp}_{-,N}|_{(x,v)}:T_x\mcM\to T_y\mcM$ is not invertible.
\end{definition}

\begin{lemd}\label{Lem: Regularity endpoint map}
Let $N\geq 1$ and let $(x,v)\in\Gamma_N$, as per Definition \ref{Def: N-reflected initial data}. Then $(x,v)\in\Gamma_N^{\rm reg}$ if and only if
	$$d\Phi_N|_{(x,v)}:T_{(x,v)}\Gamma_N\to T_{\Phi_N(x,v)}(\mathring{\mcM}\times\mathring{\mcM})$$
	is an isomorphism. Furthermore, $\Gamma_N^{\rm reg}$ is an open subset of $\Gamma_N$.
\end{lemd}

\begin{proof}
Fix $(x,v) \in \Gamma_N$, and set $y \doteq \mathrm{Exp}_{-, N}(x,v).$ Since $\Gamma_N$ is an open subset of $T\mathring{\mcM}$ as per Lemma \ref{Lem: Smooth dependence of reflected geodesics}, Upon choosing a local trivialization of $T\mathring{\mcM}$ in a neighbourhood of $x$, one obtains a non-canonical identification $$T_{(x,v)}T\mathring{\mathcal M}\simeq T_x\mathcal M\oplus T_x\mathcal M,$$
where the first component corresponds to variations of the base point and the second to vertical variations of the fibre variable. Accordingly, both components may be represented by elements of $T_x\mcM$, although this splitting depends on the chosen trivialization. Similarly, $$T_{(x,y)} (\mathring{\mcM} \times \mathring{\mcM}) \simeq T_x \mcM \oplus T_y \mcM,$$ the splitting being canonical in this case. Take a tangent vector $(\xi, \eta) \in T_x \mcM \oplus T_x \mcM$. Since $$\Phi_N (x,v) = (x, \mathrm{Exp}_{-,N}(x, v)),$$ differentiation yields $$d \Phi_N \vert_{(x,v)} (\xi, \eta) = (\xi, d_x \mathrm{Exp}_{-,N} \vert_{(x,v)} \xi + d_v \mathrm{Exp}_{-,N} \vert_{(x,v)} \eta).$$
Equivalently, the differential of $\Phi_N$ at $(x,v)$ takes the block form
	$$d\Phi_N|_{(x,v)}=\left(\begin{array}{cc}
	\mathrm{id}_{T_x\mcM} & 0 \\ 
	d_x\mathrm{Exp}_{-,N}|_{(x,v)} & d_v\mathrm{Exp}_{-,N}|_{(x,v)}
	\end{array}\right).$$
Notice that the upper-left block is already invertible and, hence, $d\Phi_N|_{(x,v)}$ is an isomorphism if and only if $d_v\mathrm{Exp}_{-,N}|_{(x,v)}$ enjoys the same property. By definition, the latter condition is precisely $(x,v) \in \Gamma^{\mathrm{reg}}_N$.  Furthermore smoothness of $\mathrm{Exp}_{-,N}$ entails that $\Gamma_N^{\mathrm{reg}}$ is an open subset of $\Gamma_N$ and, hence, of $T\mathring{\mcM}$ on account of Lemma \ref{Lem: Smooth dependence of reflected geodesics}.
\end{proof}

\noindent As already mentioned, even if we restrict our attention to regular initial points for a broken geodesic with $N$ reflections, that is $(x,v_1)\in\Gamma_N^{\mathrm{reg}}$, it can happen that there exists $(x,v_2)\in\Gamma_N^{\mathrm{reg}}$ such that $\mathrm{Exp}_{-,N}(x,v_1)=\mathrm{Exp}_{-,N}(x,v_2)$, see Equation \eqref{Eq: Reflected Exp Map}. In other words the initial and final points in $\mathring{\mcM}$ are the same. In the following, we show that it is possible to subdivide $\Gamma_N^{\mathrm{reg}}$ in a countable family of open subsets, labelled by a parameter $\alpha\in\mathbb{N}$, where this phenomenon cannot occur. The statement that $\alpha$ is countable is a byproduct of two features. On the one hand, the base manifold is second countable, while, on the other hand, on each fibre $d\Phi_N|_{(x,v)}$ is an isomorphism. Hence, given an arbitrary but fixed base point $x\in\mathring{\mcM}$ it is not possible to find infinitely many pairs $\{(x,v_j)\}_{j \in \mathbb{N}}\in T_x\mathring{\mcM}$ with the same endpoint under $\mathrm{Exp}_{-,N}$. 

\begin{definition}\label{Def: Regular reflected branch chart}
	Let $N\geq 1$. A \textbf{regular $N$-reflected branch chart over $\mcM$} is a pair $(\mathcal{V}_{N,\alpha},\Omega_{N,\alpha})$, indexed by $\alpha \in \mathbb{N}$, such that both $\mathcal{V}_{N,\alpha}\subset\Gamma_N^{\rm reg}$ and $\Omega_{N,\alpha}\subset\mathring{\mcM}\times\mathring{\mcM}$ are open, while
	$$\Phi_{N,\alpha}\doteq\Phi_N|_{\mathcal{V}_{N,\alpha}}:\mathcal{V}_{N,\alpha}\to\Omega_{N,\alpha}$$
	is a diffeomorphism. 
\end{definition}

	Observe that, since, in the first component $\Phi_N$ acts as the identity and it is per definition invertible on $\mathcal{V}_{N,\alpha}$, we can identify a smooth map
	$$(x,y)\mapsto v_{N,\alpha}(x,y)\in T_x\mcM\; \text{such that}\;\Phi^{-1}_{N,\alpha}(x,y)=\bigl(x,v_{N,\alpha}(x,y)\bigr).$$
	For every $(x,y)\in\Omega_{N,\alpha}$, we set
	\begin{equation}\label{Eq: GammaN}
	\gamma_{N,\alpha}^{(x,y)}\doteq\gamma_{(x,v_{N,\alpha}(x,y))},
	\end{equation}
	and call it the {\em broken geodesic associated with the branch $(N,\alpha)$}.

\begin{lemd}
\label{Lem: Existence of regular reflected branch charts}
	Given $N\geq 1$ and $(x_0,v_0)\in\Gamma_N^{\rm reg}$, there exist $\alpha \in \mathbb{N}$ and a regular $N$-reflected branch chart $(\mathcal{V}_{N,\alpha},\Omega_{N,\alpha})$ over $\mathring{\mcM}$ such that $(x_0,v_0)\in\mathcal{V}_{N,\alpha}$.
\end{lemd}

\begin{proof}
	Since on account of Lemma \ref{Lem: Regularity endpoint map} the differential $d\Phi_N|_{(x_0,v_0)}$ is an isomorphism, we can apply the inverse function theorem. This yields open neighbourhoods $\mathcal{V}\subset\Gamma_N^{\rm reg}$ of $(x_0,v_0)$ and $\Omega\subset\mathring{\mcM}\times\mathring{\mcM}$ of $\Phi_N(x_0,v_0)$ such that
	$$\Phi_N|_{\mathcal{V}}:\mathcal{V}\to\Omega$$
	is a diffeomorphism. We identify $\mathcal{V}$ with the sought $\mathcal{V}_{N,\alpha}$.
\end{proof}

\begin{remark}\label{Rem: Overlapping reflected branches}
	Observe that distinct branch charts need not be disjoint. More precisely, for
	$\alpha\neq\beta$, the corresponding sets $\Omega_{N,\alpha}$ and
	$\Omega_{N,\beta}$ may intersect. Hence, a pair $(x,y)\in\Omega_{N,\alpha}\cap\Omega_{N,\beta}$ may be connected by
	distinct regular broken geodesics undergoing $N$ reflections. The branch
	label $\alpha$ serves to distinguish these possibilities, and we shall
	retain it whenever necessary.
\end{remark}

\begin{remark}\label{Rem: From M to N}	
Definition \ref{Def: Regular reflected branch chart} and the following Lemma \ref{Lem: Existence of regular reflected branch charts} have been formulated on $\mathring{\mcM}\times\mathring{\mcM}$. Yet, for later purposes, we will be interested in considering only $\mathcal{N}$, a causally convex Cauchy neighbourhood as per Definition \ref{Def: Cauchy neighbourhood}. The above statements can be adapted accordingly and, in this case, we shall replace $\Gamma_N^{\mathrm{reg}}$ with  $\Gamma^{\mathrm{reg}}_{N,\mathcal{N}}\doteq\Gamma^{\mathrm{reg}}_N\cap\Phi^{-1}_N[\mathring{\mathcal{N}}\times\mathring{\mathcal{N}}]$, that is, we want to consider $N$-reflected broken geodesics starting and ending in $\mathring{\mathcal{N}}$.
\end{remark}

\begin{definition}\label{Def: Reflected Synge's world function}
	Let $N\geq 1$ and let $(\mathcal{V}_{N,\alpha},\Omega_{N,\alpha})$ be a regular $N$-reflected branch chart as per Definition \ref{Def: Regular reflected branch chart}. We call {\bf branchwise $N$-reflected Synge's world function} associated with $(N,\alpha)$ the map $\sigma_{-,N,\alpha}:\Omega_{N,\alpha}\to\bR$ such that
	\begin{equation}\label{Eq: Reflected Synge world function}
		\sigma_{-,N,\alpha}(x,y)\doteq\frac{1}{2}\int_0^1 g\left(\dot{\gamma}_{N,\alpha}^{(x,y)}(s),\dot{\gamma}_{N,\alpha}^{(x,y)}(s)\right)\,ds,
	\end{equation}
	where $\gamma_{N,\alpha}^{(x,y)}$ is the broken geodesic associated with the branch $(N,\alpha)$ as per Equation \eqref{Eq: GammaN}.
\end{definition}

\begin{remark}\label{Rem: Branchwise reflected action}
Since every geodesic segment is affinely parametrized and the reflection map in Equation \eqref{Eq: Reflection Vector} is an isometry, the squared norm of the tangent vector is constant along the whole broken geodesic. Consequently,
	\begin{equation}\label{Eq: Branchwise reflected action}
		\sigma_{-,N,\alpha}(x,y)=\frac{1}{2}g_x\left(v_{N,\alpha}(x,y),v_{N,\alpha}(x,y)\right).
	\end{equation}
\end{remark}

\begin{remark}\label{Rem: Reversed reflected branch}
	For $(x,v)\in\Gamma_N$, let
	\begin{equation}\label{Eq: rN map}
	\mathfrak{r}_N:\Gamma_N\to\Gamma_N\quad\text{such that}\quad(x,v)\mapsto\mathfrak{r}_N(x,v)\doteq\left(\mathrm{Exp}_{-,N}(x,v),-\dot{\gamma}_{(x,v)}(1)\right).
	\end{equation}
	This is the initial datum generating the reversed broken geodesic $s\mapsto\gamma_{(x,v)}(1-s)$ and, in addition, $\mathfrak{r}^2_N=\mathrm{id}|_{\Gamma_N}$. Furthermore,
	$$\Phi_N\circ\mathfrak{r}_N=\mathfrak{s}\circ\Phi_N,$$
	where $\mathfrak{s}(x,y)\doteq(y,x)$. Hence every regular branch chart $(\mathcal{V}_{N,\alpha},\Omega_{N,\alpha})$ determines a reversed regular branch chart, denoted by $(\mathcal{V}_{N,\alpha^{\mathrm{op}}},\Omega_{N,\alpha^{\mathrm{op}}})$, where
	$$\mathcal{V}_{N,\alpha^{\mathrm{op}}}\doteq\mathfrak{r}_N(\mathcal{V}_{N,\alpha}),\qquad \Omega_{N,\alpha^{\mathrm{op}}}\doteq\mathfrak{s}(\Omega_{N,\alpha}).$$
	This is a generalization of the intuitive feature occurring when $N=1$. Suppressing the branch index, if we consider a $1$-reflected broken geodesic $\gamma^{(x,y)}_1$ connecting two points $x,y\in\mathring{\mcM}$, we can construct an inverse one starting from $y$ with initial velocity $-\dot{\gamma}^{(x,y)}_1$ and reaching $x$. 
\end{remark}

\noindent Having established a branchwise notion of reflected Synge world function, we investigate some of its structural properties and the relation with Equation \eqref{Eq: Synge World Function Interior}, limiting the attention only to those aspects which will play a r\^ole in our analysis. The proof of the following lemma is variation is spirit of that of \cite[Lem 3.1]{Wunsch}.

\begin{lemd}\label{Lem: Properties of Reflected Geodesic Distance}
	Let $N\geq 1$, let $(\mathcal{V}_{N,\alpha},\Omega_{N,\alpha})$ be a regular $N$-reflected branch chart and let $\sigma_{-,N,\alpha}$ be as per Definition \ref{Def: Reflected Synge's world function}. The following properties hold true:
	\begin{enumerate}
		\item $\sigma_{-,N,\alpha}\in C^\infty(\Omega_{N,\alpha})$.
		\item Denoting by $\alpha^{\mathrm{op}}$ the reversed branch as per Remark \ref{Rem: Reversed reflected branch}, it holds that
		$$\sigma_{-,N,\alpha}(x,y)=\sigma_{-,N,\alpha^{\mathrm{op}}}(y,x),\qquad (x,y)\in\Omega_{N,\alpha}.$$
		\item $\sigma_{-,N,\alpha}$ satisfies the eikonal equation separately in both entries:
		\begin{equation}\label{Eq: Eikonal Equation for sigma_-}
			g^{\mu\nu}\nabla_\mu\sigma_{-,N,\alpha}\nabla_\nu\sigma_{-,N,\alpha}=2\sigma_{-,N,\alpha}\; \; \mathrm{and}\; \;g^{\mu^\prime\nu^\prime}\nabla_{\mu^\prime}\sigma_{-,N,\alpha}\nabla_{\nu^\prime}\sigma_{-,N,\alpha}=2\sigma_{-,N,\alpha},
		\end{equation}
		where unprimed and primed indices refer respectively to derivatives acting on the first or on the second entry.
	\end{enumerate}
\end{lemd}

\begin{proof}
We prove the result first for $N=1$ and for a fixed branch label $\alpha$. To simplify the notation, throughout this proof we suppress $\alpha$ and write $v(x,y)\doteq v_{1,\alpha}(x,y)$, $\sigma_-\doteq\sigma_{-,1,\alpha}$ and $\gamma_-^{(x,y)}\doteq\gamma_{1,\alpha}^{(x,y)}$. We parametrize the broken geodesic as $\gamma_-^{(x,y)}:[0,1]\to\mcM$ such that
\begin{equation}\label{Eq: Broken Geodesic}
	\gamma_{-}^{(x,y)}(\tau)=\left\{\begin{array}{ll}
		\gamma_{(x,v(x,y))}(\tau) & \tau\in [0,\tau_\partial]\\
		\gamma_{(x_\partial,\mathcal{R}(v^{(x,y)}_\partial))}(\tau-\tau_\partial) & \tau\in [\tau_\partial,1]
	\end{array}
	\right. ,
\end{equation}
where $\tau_\partial\in (0,1)$ is such that $x_\partial \doteq \gamma_{(x,v(x,y))}(\tau_\partial)\in\partial\mcM$, while $\dot{\gamma}_{(x,v(x,y)}(\tau_\partial)\doteq v^{(x,y)}_\partial$. The map $\mathcal{R}$ is as per Equation \eqref{Eq: Reflection Vector}.

\vskip .2cm
	
{\em 1.} On account of Definition \ref{Def: Regular reflected branch chart}, the map $\Omega_{1,\alpha}\ni(x,y)\mapsto v(x,y)$ is smooth, where $v(x,y)\in T_x\mcM$ is such that $\mathrm{Exp}_{-, 1}(x,v(x,y)) \equiv \mathrm{Exp}_{-}(x, v(x,y)) =y$. The reflected broken geodesic $\gamma_-^{(x,y)}$ in Equation \eqref{Eq: Broken Geodesic} is constituted by two bits, each of which is a standard geodesic, hence of constant length. Focusing on the first bit, this entails that, for $s\in [0,\tau_\partial)$
\begin{flalign*}
  g(\dot{\gamma}^{(x,y)}_-(s), \dot{\gamma}^{(x,y)}_-(s))&=g_x(v(x,y),v(x,y))\\ &\Longrightarrow \frac{1}{2}\int_0^{\tau_\partial} g(\dot{\gamma}^{(x,y)}_-(s), \dot{\gamma}^{(x,y)}_-(s))\, ds=\frac{\tau_\partial}{2}g_x(v(x,y),v(x,y)).  
\end{flalign*}
Similarly the second bit of $\gamma_-^{(x,y)}$ yields for $s\in [\tau_\partial,1]$
\begin{flalign*}
	g(\dot{\gamma}^{(x,y)}_-(s), \dot{\gamma}^{(x,y)}_-(s))&=g_{x_\partial}(\mathcal{R}(v_\partial^{(x,y)}),\mathcal{R}(v_\partial^{(x,y)})) \\ &\Longrightarrow \frac{1}{2}\int_{\tau_\partial}^1 g(\dot{\gamma}^{(x,y)}_-(s), \dot{\gamma}^{(x,y)}_-(s))\, ds=\frac{1-\tau_\partial}{2}g_{x_\partial}(\mathcal{R}(v_\partial^{(x,y)}),\mathcal{R}(v_\partial^{(x,y)})).
\end{flalign*}
A direct calculation shows that the reflection map in Equation \eqref{Eq: Reflection Vector} is an isometry, \textit{i.e.},  
\begin{equation}\label{Eq: Reflection Isometry}
	g_{x_\partial}(\mathcal{R}(v_\partial^{(x,y)}),\mathcal{R}(v_\partial^{(x,y)}))=g_{x_\partial}(v_\partial^{(x,y)},v_\partial^{(x,y)}).
\end{equation}
Yet, constancy of the geodesic length entails that 
\begin{gather}
	g_{x_\partial}(v_\partial^{(x,y)},v_\partial^{(x,y)})=g_x(v(x,y),v(x,y))\Longrightarrow\notag\\
	\sigma_-(x,y)=\frac{1}{2}\int_0^1 g(\dot{\gamma}^{(x,y)}_-(s), \dot{\gamma}^{(x,y)}_-(s))\, ds=\frac{1}{2}g_x(v(x,y),v(x,y)).\label{Eq: Geodesic identity}
\end{gather}
Yet, since the metric smoothly depends on the base point $x$ and the assignment $(x,y)\mapsto v(x,y)$ is smooth, so must be $\sigma_-$. 


\vskip .2cm

{\em 2.} Given the reflected broken geodesic $\gamma_-^{(x,y)}(\tau)$, $\tau\in[0,1]$, the curve $\gamma_-^{(x,y)}(1-\tau)$ belongs to the reversed branch $\alpha^{\mathrm{op}}$ and connects $y$ to $x$. Replacing it in Equation \eqref{Eq: Reflected Synge world function} yields
$$\sigma_{-,1,\alpha}(x,y)=\sigma_{-,1,\alpha^{\mathrm{op}}}(y,x),$$
where we reinstate the subscripts for clarity.

\vskip .2cm

{\em 3.} By the previous item, the eikonal equation in the second entry follows from the corresponding equation in the first entry applied to the reversed branch. Therefore, it suffices to prove the statement for derivatives acting on the first entry. Let $(x,y)\in\Omega_{1,\alpha}$ and keep $y$ fixed. We let $x$ vary along a smooth curve $\lambda:I\to\mathring{\mcM}$ such that $I\subseteq\bR$ contains the origin, $\lambda(0)=x$ and $(\lambda(\varepsilon),y)\in\Omega_{1,\alpha}$ for every $\varepsilon\in I$. It descends from Equation \eqref{Eq: Reflected Synge world function} combined with Equation \eqref{Eq: Broken Geodesic} that we need to consider the contribution to $\sigma_-$ coming from both integrals. Focusing on the first one, we need to consider
$$I_1(\varepsilon)\doteq\int_0^{\tau_{\partial,\varepsilon}}g(\dot{\gamma}_{(\lambda(\varepsilon),v(\lambda(\varepsilon),y))}(s),\dot{\gamma}_{(\lambda(\varepsilon),v(\lambda(\varepsilon),y))}(s))\,d s.$$
The variation with respect to $\varepsilon$ evaluated at $\epsilon = 0$ yields two terms: Denoting by $$\Delta^+(s)\doteq\left.\frac{\partial\gamma_{(\lambda(\varepsilon),v(\lambda(\varepsilon),y))}(s)}{\partial\varepsilon}\right|_{\varepsilon=0} \quad \text{and} \quad \dot{\tau}_\partial=\left.\frac{\partial\tau_{\partial,\varepsilon}}{\partial\varepsilon}\right|_{\varepsilon=0},$$ we obtain
$$\left.\frac{dI_1}{d\varepsilon}\right|_{\varepsilon=0}=2\int_0^{\tau_\partial}g\left(\frac{d\Delta^+(s)}{ds},\dot{\gamma}_{(x,v(x,y))}(s)\right)\,ds+g_{x_\partial}(v_\partial,v_\partial)\dot{\tau}_\partial,$$
where $v_\partial\doteq\dot{\gamma}_{(x,v(x,y))}(\tau_\partial)$ while $x_\partial$ is the point hit at $\partial\mcM$ by the geodesic. Since the velocity of an affinely parametrized geodesic is covariantly constant, using the Leibniz rule, metric compatibility and the geodesic equation, we obtain 
\begin{gather*}
g\left(\frac{d\Delta^+(s)}{ds},\dot{\gamma}_{(x,v(x,y))}(s)\right)+g\left(\Delta^+(s),\frac{d\dot{\gamma}_{(x,v(x,y))(s)}}{ds}\right)=\\
g\left(\frac{d\Delta^+(s)}{ds},\dot{\gamma}_{(x,v(x,y))}(s)\right)=\frac{d}{ds}g\left(\Delta^+(s),\dot{\gamma}_{(x,v(x,y))}(s)\right).
\end{gather*}
Consequently, 
\begin{align*}
	\left.\frac{dI_1}{d\varepsilon}\right|_{\varepsilon=0}=&2g\left(\Delta^+(\tau_\partial),\dot{\gamma}_{(x,v(x,y))}(\tau_\partial)\right)-2g\left(\Delta^+(0),\dot{\gamma}_{(x,v(x,y))}(0)\right)+g_{x_\partial}(v_\partial^{(x,y)},v_\partial^{(x,y)})\dot{\tau}_\partial\\
	&=2g\left(\Delta^+(\tau_\partial),v_\partial^{(x,y)}\right)-2g\left(\Delta^+(0),v(x,y)\right)+g_{x_\partial}(v_\partial^{(x,y)},v_\partial^{(x,y)})\dot{\tau}_\partial.
\end{align*}
Observe that, in the equalities above, we have used the dominated convergence theorem to justify passing the limit $\varepsilon\to 0$ under the integral sign. Consider now
$$I_2(\varepsilon)\doteq\int_0^{\tau^\prime_{\partial,\varepsilon}}g\left(\dot{\gamma}_{(\lambda(\varepsilon)_\partial,\mathcal{R}(v^{(\lambda(\varepsilon),y)}_\partial))}(s^\prime),\dot{\gamma}_{(\lambda(\varepsilon)_\partial,\mathcal{R}(v^{(\lambda(\varepsilon),y)}_\partial))}(s^\prime)\right)\,d s^\prime.$$	
where we have replaced $s$ by $s^\prime=s-\tau_{\partial,\varepsilon}$ and we have set $\tau^\prime_{\partial,\varepsilon}=1-\tau_{\partial,\varepsilon}$. In addition $\lambda(\varepsilon)_\partial$ is the starting point of the $\varepsilon$-dependent family of geodesics at $\partial\mcM$. Denoting by $$\Delta^-(s^\prime)\doteq\left.\frac{\partial\gamma_{(\lambda(\varepsilon)_\partial,\mathcal{R}(v^{(\lambda(\varepsilon),y)}_\partial))}(s^\prime)}{\partial\varepsilon}\right|_{\varepsilon=0}$$ and repeating the same procedure as for $I_1$ we end up with
\begin{align*}
	\left.\frac{dI_2}{d\varepsilon}\right|_{\varepsilon=0}=&2g\left(\Delta^-(\tau^\prime_\partial),\dot{\gamma}_{(x_\partial,\mathcal{R}(v^{(x,y)}_\partial))}(\tau^\prime_\partial)\right)-2g\left(\Delta^-(0),\dot{\gamma}_{(x_\partial,\mathcal{R}(v^{(x,y)}_\partial))}(0)\right) \\ &-g_{x_\partial}(v_\partial^{(x,y)},v_\partial^{(x,y)})\dot{\tau}_\partial\\
	&=2g\left(\Delta^-(\tau^\prime_\partial),\dot{\gamma}_{(x_\partial,\mathcal{R}(v^{(x,y)}_\partial))}(\tau^\prime_\partial)\right)-2g\left(\Delta^-(0),\mathcal{R}(v^{(x,y)}_\partial)\right) \\ &-g_{x_\partial}(v_\partial^{(x,y)},v_\partial^{(x,y)})\dot{\tau}_\partial
\end{align*}
To derive the last term on the right-hand side we used implicitly that geodesics are of constant length, Equation \eqref{Eq: Reflection Isometry} and the identity $\frac{\partial\tau^\prime_{\partial,\varepsilon}}{\partial\epsilon}=-\frac{\partial\tau_{\partial,\varepsilon}}{\partial\varepsilon}$. Putting together these variational identities we obtain
\begin{align}
	\frac{1}{2}\left.\frac{d(I_1+I_2)}{d\varepsilon}\right|_{\varepsilon=0}=&g\left(\Delta^+(\tau_\partial),v_\partial\right)-g\left(\Delta^+(0),v(x,y)\right)+\notag\\
	&g\left(\Delta^-(\tau^\prime_\partial),\dot{\gamma}_{(x_\partial,\mathcal{R}(v^{(x,y)}_\partial))}\right)-g\left(\Delta^-(0),\mathcal{R}(v^{(x,y)}_\partial)\right).\label{Eq: Aux11}
\end{align}
Consider now the family $\lambda(\varepsilon)_\partial$ which parametrizes where each geodesic $\lambda(\varepsilon)$ intersects $\partial\mcM$ and let us denote by $B \doteq \left.\frac{\partial\lambda(\varepsilon)_\partial}{\partial\varepsilon}\right|_{\varepsilon=0}\in T_{x_\partial}\mcM$. Per construction $B$ is tangent to the boundary, that is $g_{x_\partial}(B, \mathsf n)=0$. At the same time, since $\lambda(\varepsilon)_\partial=\gamma_{(\lambda(\varepsilon),v(\lambda(\varepsilon),y))}(\tau_{\partial,\varepsilon})$, the chain rule entails
$$B=\left.\frac{\partial\lambda(\varepsilon)_\partial}{\partial\varepsilon}\right|_{\varepsilon=0}=\Delta^+(\tau_\partial)+v_\partial^{(x,y)}\dot{\tau}_\partial.$$ 
At the same time one can observe that, as a consequence of $\gamma_{(x,v(x,y))}(\tau_\partial)=\gamma_{(x_\partial,\mathcal{R}(v^{(x,y)}_\partial))}(0)$ in Equation \eqref{Eq: Broken Geodesic}, it holds that $\Delta^-(0)=B$. Furthermore, since the endpoint $y$ is fixed, it turns out that if we take the variation with respect to $\varepsilon$ of
$$y=\gamma_{(\lambda(\varepsilon)_\partial,\mathcal{R}(v^{(\lambda(\varepsilon),y)}_\partial))}(\tau^\prime_{\partial,\epsilon}),$$
applying the chain rule, we end up with
$$0=\Delta^-(\tau^\prime_\partial)+\dot{\eta}(\tau^\prime_\partial)\dot{\tau}^\prime_\partial=\Delta^-(\tau^\prime_\partial)-\dot{\eta}(\tau^\prime_\partial)\dot{\tau}_\partial.$$
Here we have already evaluated at $\varepsilon=0$ and we have set $\eta(s^\prime)\doteq\gamma_{(x_\partial,\mathcal{R}(v_\partial^{(x,y)}))}(s^\prime)$. Inserting these identities in Equation \eqref{Eq: Aux11} we obtain
\begin{flalign*}
	\frac{1}{2}\left.\frac{d(I_1+I_2)}{d\varepsilon}\right|_{\varepsilon=0}&=g\left(B-v_\partial^{(x,y)}\dot{\tau}_\partial,v_\partial^{(x,y)}\right)-g\left(\Delta^+(0),v(x,y)\right)+g\left(\dot{\eta}(\tau^\prime_\partial)\dot{\tau}_\partial,\dot{\eta}(\tau^\prime_\partial)\right)\\&-g\left(B,\mathcal{R}(v^{(x,y)}_\partial)\right).
\end{flalign*}
Observe that $g(B,v_\partial^{(x,y)}-\mathcal{R}(v^{(x,y)}_\partial))=0$ since the difference $v_\partial^{(x,y)}-\mathcal{R}(v^{(x,y)}_\partial)$ is proportional to $\mathsf{n}$, the vector normal to $\partial\mcM$, while $B$ is tangent to the boundary. Furthermore $$g\left(\dot{\eta}(\tau^\prime_\partial)\dot{\tau}_\partial,\dot{\eta}(\tau^\prime_\partial)\right)-g\left(v_\partial^{(x,y)}\dot{\tau}_\partial,v_\partial^{(x,y)}\right)=\dot{\tau}_\partial\left(g\left(\dot{\eta}(\tau^\prime_\partial),\dot{\eta}(\tau^\prime_\partial)\right)-g\left(v_\partial^{(x,y)},v_\partial^{(x,y)}\right)\right)=0,$$
since we use once more that geodesics have tangent vectors of constant length. To summarize 
$$\left.\frac{d\sigma_-(\lambda(\varepsilon),y)}{d\varepsilon}\right|_{\varepsilon=0} = \frac{1}{2}\left.\frac{d(I_1+I_2)}{d\varepsilon}\right|_{\varepsilon=0}=-g\left(\Delta^+(0),v(x,y)\right),$$
or equivalently $d_x\sigma_-(\Delta^+(0))=-g\left(\Delta^+(0),v(x,y)\right)$ Since $\Delta^+(0)$ is arbitrary, we can infer that, at the level of components this identity entails
\begin{equation}\label{Eq: Derivative of Sigma-}
	\nabla_\mu\sigma_-(x,y)=-g_{\mu\nu}v^\nu(x,y).
\end{equation}
In turn this yields together with Equation \eqref{Eq: Geodesic identity}
$$g^{\mu\nu}(x)(\nabla_\mu\sigma_-)(x,y)(\nabla_\nu\sigma_-)(x,y)=g_x(v(x,y),v(x,y))=2\sigma_-.$$

The generalization to an arbitrary branch $(N,\alpha)$ follows inductively on $N$. Since every geodesic segment is affinely parametrized and the reflection map in Equation \eqref{Eq: Reflection Vector} is an isometry, the squared norm of the tangent vector is constant along the whole broken geodesic. Consequently,
\begin{equation}\label{Eq: Branchwise reflected action 2}
\sigma_{-,N,\alpha}(x,y)=\frac{1}{2}g_x\left(v_{N,\alpha}(x,y),v_{N,\alpha}(x,y)\right).
\end{equation}
This entails smoothness. For the variational identity discussed above, one can decompose the action into the $N+1$ geodesic segments as in Equation \eqref{Eq: gamma map}. At each reflection point the endpoint contribution of the incoming segment cancels with that of the outgoing counterpart because
$$\dot{\gamma}_{i+1}(\tau_i)=\mathcal{R}_{x_i}(v_i).$$
Recall that the variation of the reflection point is tangent to $\partial\mcM$. Repeating the one-reflection cancellation at $x_0,\ldots,x_{N-1}$ leaves only the two endpoint terms. This proves the first-entry eikonal equation, while the second-entry identity follows by applying the same argument to the reversed branch $\alpha^{\mathrm{op}}$.
\end{proof}
\noindent We associate to every reflection point of a fixed regular branch two partial Synge world functions obtained by restricting the broken geodesic immediately before and after the reflection. Let $(\mathcal{V}_{N,\alpha},\Omega_{N,\alpha})$ be a regular $N$-reflected branch chart, let $(x,y)\in\Omega_{N,\alpha}$ and write
$$
\gamma\doteq\gamma_{N,\alpha}^{(x,y)}.
$$
We denote by $\tau_0<\cdots<\tau_{N-1}$ and $x_0,\ldots,x_{N-1}\in\partial\mcM$ its reflection times and reflection points, respectively. For every $j=0,\ldots,N-1$, choose $s<\tau_j$ on the geodesic segment immediately preceding $x_j$ and set $w\doteq\gamma(s)$. The restriction of $\gamma$ from $w$ to $y$, re-parametrized on $[0,1]$ as
$$
\widehat{\gamma}_s(u)\doteq\gamma\bigl(s+(1-s)u\bigr),
\qquad u\in[0,1],
$$
is generated by the initial datum
$$
\bigl(w,(1-s)\dot\gamma(s)\bigr)\in\Gamma_{N-j}.
$$
Likewise, if $s^\prime>\tau_j$ lies on the segment immediately following $x_j$ and $w^\prime\doteq\gamma(s^\prime)$, the restriction from $w^\prime$ to $y$ is generated by
$$
\bigl(w^\prime,(1-s^\prime)\dot\gamma(s^\prime)\bigr)
\in\Gamma_{N-j-1},
$$
for $j=0,\ldots,N-2$, whereas for $j=N-1$ it is the ordinary final geodesic segment. Whenever the reflected truncated data are regular, choose regular branch charts containing them and denote the corresponding branch labels by $\alpha_j^{\rm in}$ and $\alpha_j^{\rm out}$. Using Definition \ref{Def: Reflected Synge's world function}, we set
\begin{subequations}\label{Eq: Incoming outgoing reflected Synge functions}
	\begin{equation}\label{Eq: sigmajin}
		\sigma_{j,N,\alpha}^{\rm in}(w,y)\doteq\sigma_{-,N-j,\alpha_j^{\rm in}}(w,y),
	\end{equation}
	\begin{equation}\label{Eq: sigmajout}
		\sigma_{j,N,\alpha}^{\rm out}(w^\prime,y)\doteq
		\begin{cases}
			\sigma_{-,N-j-1,\alpha_j^{\rm out}}(w^\prime,y),&j=0,\ldots,N-2,\\
			\sigma(w^\prime,y),&j=N-1.
		\end{cases}
	\end{equation}
\end{subequations}
We call these respectively the \emph{incoming} and \emph{outgoing branchwise Synge functions} at the $j$-th reflection point. In the following we will be interested in extending the reflected Synge world functions, including their branch versions in Equations \eqref{Eq: sigmajin} and \eqref{Eq: sigmajout}, so that the points in the first entry are allowed also to lie at $\partial\mcM$. We shall employ the adjective {\em one-sided extension} to denote that the first entry can approach a boundary point $x_j$ along the incoming or outgoing side of the reflected branch. To avoid burdening the notation we will still employ the same symbols $\sigma_{j,N,\alpha}^{\rm in/out}$ and smoothness will be understood in the sense of $\mcM\times\mathring{\mcM}$.

\begin{notation}
\label{Not: latin letters}
    Henceforth, for the sake of clarity, we use Latin indices to denote directions tangent to $\partial\mcM$, \textit{e.g.}, $a=0,\ldots,d-2$. 
\end{notation}

\begin{lemd}\label{Lem: Matching N-reflected Synge world functions}
	Let $(\mathcal{V}_{N,\alpha},\Omega_{N,\alpha})$, $\alpha \in \mathbb{N}$, be a regular $N$-reflected branch chart and let $(x,y)\in\Omega_{N,\alpha}$. Suppose that, for every $j=0,\ldots,N-1$, the branchwise Synge functions
	$\sigma^{\rm in}_{j,N,\alpha}$ and $\sigma^{\rm out}_{j,N,\alpha}$ in Equations \eqref{Eq: sigmajin} and \eqref{Eq: sigmajout} are defined and admit smooth one-sided extensions to a common neighbourhood of $(x_j,y)$ in $\mcM\times\mathring{\mcM}$, denoted by the same symbols. Let $\{x^a\}_{a=0,\ldots,d-2}$ be local coordinates on $\partial\mcM$ such that the vector fields $\partial_\mu$ are tangent to the boundary, and let $\widetilde{\mathsf n}\in\Gamma(T\mcM)$ be any smooth extension of the inward-pointing unit normal vector field $\mathsf n$ to a neighbourhood of the reflection points. For every $j=0,\ldots,N-1$, the following identities hold at $(x_j,y)$:
	\begin{enumerate}
		\item The incoming and outgoing functions coincide:
		$$\sigma_{j,N,\alpha}^{\rm in}(x_j,y)=\sigma_{j,N,\alpha}^{\rm out}(x_j,y).$$
		\item Their tangential derivatives coincide, namely,
		$$(\nabla_a\sigma_{j,N,\alpha}^{\rm  in})(x_j,y)=(\nabla_a\sigma_{j,N,\alpha}^{\rm out})(x_j,y),\qquad a=0,\ldots,d-2,$$
		while their normal derivatives have opposite sign:
		$$(\nabla_{\mathsf n}\sigma_{j,N,\alpha}^{\rm in})(x_j,y)=-(\nabla_{\mathsf n}\sigma_{j,N,\alpha}^{\rm out})(x_j,y),$$
		where
		$$(\nabla_{\mathsf n}\sigma_{j,N,\alpha}^{\rm in/out})(x_j,y)\doteq\lim_{w\to x_j}(\nabla_{\tilde{{\mathsf n}}}\sigma_{j,N,\alpha}^{\rm in/out})(w,y).$$
		\item The following additional identities hold true:
		\begin{subequations}
			\begin{equation}
				\label{Eq: N-reflected_2nd_order_1}
				(\nabla_a\nabla_b\sigma_{j,N,\alpha}^{\rm in})(x_j,y)=(\nabla_a\nabla_b\sigma_{j,N,\alpha}^{\rm out})(x_j,y)+2K_{a b}(x_j)(\nabla_{\mathsf n}\sigma_{j,N,\alpha}^{\rm out})(x_j,y),
			\end{equation}
			\begin{equation}\label{Eq: N-reflected_2nd_order_2}
				(\nabla_a\nabla_{\mathsf n}\sigma_{j,N,\alpha}^{\rm in})(x_j,y)=-(\nabla_a\nabla_{\mathsf n}\sigma_{j,N,\alpha}^{\rm out})(x_j,y)+2K_a{}^b(x_j)(\nabla_b\sigma_{j,N,\alpha}^{\rm out})(x_j,y),
			\end{equation}
			\begin{flalign}
            \notag
				\label{Eq: N-reflected_2nd_order_3}
				(\nabla_{\mathsf n}\nabla_{\mathsf n}\sigma_{j,N,\alpha}^{\rm in})(x_j,y)&=(\nabla_{\mathsf n}\nabla_{\mathsf n}\sigma_{j,N,\alpha}^{\rm out})(x_j,y)\\ &+2K^{a b}(x_j)\frac{(\nabla_a \sigma_{j,N,\alpha}^{\rm out})(x_j,y)		(\nabla_b\sigma_{j,N,\alpha}^{\rm out})(x_j,y)}{(\nabla_{\mathsf n}\sigma_{j,N,\alpha}^{\rm out})(x_j,y)}.
			\end{flalign}
		\end{subequations}
		Here $K$ denotes the second fundamental form of $\partial\mcM$. 
	\end{enumerate}
	In particular, for $j=N-1$ one has $\sigma_{N-1,N,\alpha}^{\rm out}=\sigma$ and the identities above compare the function associated with the last reflected branch directly with the ordinary Synge world function as in Equation \eqref{Eq: Synge World Function Interior}.
\end{lemd}

\begin{proof}
As in Lemma \ref{Lem: Properties of Reflected Geodesic Distance}, we prove the result for $N=1$ and for a fixed branch $\alpha$, suppressing the branch label in the proof. In this case $j=0$ and

$$\sigma_{0,1,\alpha}^{\rm in}=\sigma_{-,1,\alpha}\equiv\sigma_-,\qquad \sigma_{0,1,\alpha}^{\rm out}=\sigma.$$
	
\vskip .2cm

{\em 1.} This is a direct consequence of the fact that extending Equation \eqref{Eq: Broken Geodesic} when $x=x_0\in\partial\mcM$ is tantamount to considering only $\gamma_{-}^{(x_0,y)}(\tau)=\gamma_{(x_0,v(x_0,y))}(\tau)$ with $\tau\in [0,1]$. Hence the reflected geodesic comprises only the ordinary geodesic connecting $x_0$ to $y$. This entails automatically that $\sigma(x_0,y)=\sigma_-(x_0,y)$.

\vskip .2cm

{\em 2.} Let us consider the function $F(x,y)=\sigma(x,y)-\sigma_-(x,y)$, which, on account of the previous item vanishes at $x=x_0$. This entails that $\nabla_a F(x_0,y)=\partial_a F(x_0,y)=0$ for all $a=0,\dots,d-2$ since $\partial_a$ is tangent to $\partial\mcM$, see Convention \ref{Not: latin letters}. This proves that $(\nabla_a \sigma)(x_0,y)=(\nabla_a\sigma_-)(x_0,y)$. Focusing on the normal derivatives we note that Equation \eqref{Eq: Derivative of Sigma-} entails $$\nabla_{\tilde{\mathsf n}}\sigma_-(x,y)=-g_{x}(\tilde{\mathsf n},v(x,y)),$$ where $\tilde{\mathsf n}\in\Gamma(T\mcM)$ is as per hypothesis. Consequently $$\nabla_\mathsf{n}\sigma_-(x_0,y)=-\lim\limits_{x\to x_0}g_{x}(\tilde{\mathsf n},v(x,y)).$$ Let us denote now by $\mathfrak w$ the velocity vector of the geodesic connecting the initial point $x$ to $y$. Using the identity $\nabla_\mu\sigma(x,y)=-g_{\mu\nu}(x){\mathfrak w}^{\nu}$, see \cite{Poisson_2011}, it holds that $\nabla_{\tilde{\mathsf n}}\sigma(x,y)=-g_x(\mathsf n,\mathfrak w)$. Taking the limit as $x\to x_0$, we recall that $v=\mathcal{R}(\mathfrak w)$ where $\mathcal{R}$ is defined in Equation \eqref{Eq: Reflection Isometry}. This reflection map is constructed in such a way to invert the normal component of the velocity vector, namely $g_{x_0}(\mathsf n,v)=-g_{x_0}(\mathsf n,\mathfrak w)$ from which the sought conclusion descends.

\vskip .2cm

{\em 3.} Using once more the shorthand notation $F(x,y)=\sigma(x,y)-\sigma_-(x,y)$, since $F$ vanishes at $x=x_0\in\partial\mcM$, it holds that, for all $a,b=0,\dots,d-2$ such that $\partial_a,\partial_b$ is tangent to $\partial\mcM$, then $(\partial_a \partial_b F)(x_0,y)=0$ or, equivalently 
$$(\nabla_a \nabla_b F)(x_0,y)=\Gamma^\lambda_{a b}(x_0)(\nabla_\lambda F)(x_0,y)=\Gamma^{\mathsf n}_{a b}(x_0)(\nabla_{\mathsf n} F)(x_0,y),$$
where only the component normal to the boundary can contribute in view of item {\em 2.}. Using the standard identity in Riemannian and Lorentzian geometry $\Gamma^{\mathsf n}_{ab}= K_{ab}$, see, {\it e.g.}, \cite[Lem. 8.3]{Lee_2018}, together with $$(\nabla_{\mathsf n} F)(x_0,y)=2(\nabla_{\mathsf n}\sigma)(x_0,y),$$ also consequence of item {\em 2.}, Equation \eqref{Eq: N-reflected_2nd_order_1} descends. 

In order to prove the second identity, we introduce the function $$G(x,y)=(\nabla_{\tilde{\mathsf n}}\sigma)(x,y)+(\nabla_{\tilde{\mathsf n}}\sigma_-)(x,y).$$ In view of item {\em 2.} it holds that $G(x_0,y)=0$. Hence, for all $a=0,\dots,d-2$ such that $\partial_a$ is tangent to $\partial\mcM$, it holds that $(\partial_a G)(x_0,y)=0$. This entails that
$$(\nabla_a G)(x_0,y)=-\Gamma_{a \mathsf n}^b((\nabla_b\sigma)(x_0,y)+(\nabla_b\sigma_-)(x_0,y)),$$
where only tangential derivative contribute to the right hand-side. Using that $\Gamma_{a \mathsf n}^b=-K_a^b$ and item {\em 2.} once more, it descends $(\nabla_a G)(x_0,y)=-2K_a^b(x_0)(\nabla_b\sigma)(x_0,y)$, which is Equation \eqref{Eq: N-reflected_2nd_order_2}. We are left with the last point. Both $\sigma$ and $\sigma_-$ satisfy the eikonal equation in the first entry as proven in item {\em 2.}
Taking a covariant derivative in the normal direction and then evaluating at $(x_0,y)$ yields
$$(\nabla^\mu \sigma)(x_0,y)(\nabla_\mu\nabla_{\mathsf n}\sigma)(x_0,y)=(\nabla_{\mathsf n}\sigma)(x_0,y),$$
and
$$(\nabla^\mu\sigma_-)(x_0,y)(\nabla_\mu\nabla_{\mathsf n}\sigma_-)(x_0,y)=(\nabla_{\mathsf n}\sigma_-)(x_0,y).$$
The latter becomes
$$(\nabla^a\sigma)(x_0,y)(\nabla_a\nabla_{\mathsf n}\sigma_-)(x_0,y)-(\nabla_{\mathsf n}\sigma)(x_0,y)(\nabla_{\mathsf n}\nabla_{\mathsf n}\sigma_-)(x_0,y)=-(\nabla_{\mathsf n}\sigma)(x_0,y),$$
where we employed the identities proven in item {\em 2.}.
Using Equation \eqref{Eq: N-reflected_2nd_order_2} we obtain
\begin{gather*}
-(\nabla^a\sigma)(x_0,y)(\nabla_a\nabla_{\mathsf n}\sigma)(x_0,y)-2(\nabla^a\sigma)(x_0,y)K_a{}^c(x_0)(\nabla_c\sigma)(x_0,y)\\
-(\nabla_{\mathsf n}\sigma)(x_0,y)(\nabla_{\mathsf n}\nabla_{\mathsf n}\sigma_-)(x_0,y)=-(\nabla_{\mathsf n}\sigma)(x_0,y).
\end{gather*}
To conclude it suffices to observe that differentiating Equation \eqref{Eq: Eikonal Equation for Sigma} gives
$$(\nabla^a\sigma)(x_0,y)(\nabla_a\nabla_{\mathsf n}\sigma)(x_0,y)+(\nabla_{\mathsf n}\sigma)(x_0,y)(\nabla_{\mathsf n}\nabla_{\mathsf n}\sigma)(x_0,y)=(\nabla_{\mathsf n}\sigma)(x_0,y).$$
We remark that Equation \eqref{Eq: N-reflected_2nd_order_3} rests on the no-glancing assumption which guarantees that $(\nabla_{\mathsf n}\sigma)(x_0,y)\neq 0$. 

For an arbitrary branch $(N,\alpha)$, the statement follows by backward induction on $j$. Here backward refers to the fact that initial step of the induction procedure refers to $j=N-1$, for which $\sigma_{N-1,N,\alpha}^{\rm out}=\sigma$. In this case the one-reflection argument above applies \emph{verbatim}. 
\end{proof}

\begin{remark}
We stress that Lemmas \ref{Lem: Properties of Reflected Geodesic Distance} and \ref{Lem: Matching N-reflected Synge world functions} generalizes the same relations discussed in Chapter \ref{chapter2} for half-Minkowski spacetime, though the form of Equations \eqref{Eq: N-reflected_2nd_order_1}, \eqref{Eq: N-reflected_2nd_order_2} and \eqref{Eq: N-reflected_2nd_order_3} is simpler in this reference since the boundary is totally geodesic, hence $K_{a b}=0$.
\end{remark}

\noindent Having established the structural properties of the Synge world function on every reflected branch, in the following we spell out the geometric assumptions which will allow us to establish in Section \ref{Sec: Comparison of Hadamard states curved} the equivalence between the microlocal characterization of Hadamard states and their local counterpart. We stress that they represent sufficient conditions and they could be dropped if one wishes only to focus on the microlocal structure. We will comment more on this point in Section \ref{Sec: Wavefront Set of the Propagators}.

\begin{assumption}\label{Ass: Finite regular reflections}
	Let $\mathcal{N}$ be a causally convex Cauchy neighbourhood as per Definition \ref{Def: Cauchy neighbourhood}. For every $N\geq 1$, set
	\begin{equation}\label{Eq: Gamma0N}
	\Gamma^{0}_{N,\mathcal{N}}\doteq\left\{(x,v)\in\Gamma_N \, \vert \, \Phi_N(x,v)\in\mathring{\mathcal{N}}\times\mathring{\mathcal{N}},\ \ g_x(v,v)=0\right\},
\end{equation}
	and define
	$$\Gamma^{0}_{\mathcal{N}}\doteq\bigsqcup_{N\geq 1}\Gamma^{0}_{N,\mathcal{N}}.$$
We assume that the following conditions hold:
	\begin{enumerate}
		\item Every reflected null datum with endpoints in $\mathring{\mathcal{N}}$ is regular, namely
		$$\Gamma^{0}_{N,\mathcal{N}}\subseteq\Gamma_N^{\rm reg},\qquad N\geq 1,$$
	where $\Gamma^{\mathrm{reg}}_N$ is as per Definition \ref{Def: Regular reflected datum}.
		\item Let $(x,v)\in\Gamma^{0}_{N,\mathcal{N}}$ and let $x_0,\ldots,x_{N-1}$ be the reflection points of $\gamma_{(x,v)}$. Setting $y\doteq\mathrm{Exp}_{-,N}(x,v)$, for every $j=0,\ldots,N-1$, the incoming and outgoing restrictions whose first endpoint is sufficiently close to $x_j$ are described by fixed branch labels $\alpha_j^{\rm in}$ and $\alpha_j^{\rm out}$ as in Equations \eqref{Eq: sigmajin} and \eqref{Eq: sigmajout}. The resulting branchwise Synge functions admit smooth one-sided extensions to a common open neighbourhood of $(x_j,y)$ in $\mcM\times\mathring{\mcM}$.
	\end{enumerate}
\end{assumption}

\begin{remark}\label{Rem: Meaning finite regular reflections}
	The following two comments on Assumption \ref{Ass: Finite regular reflections} are in due course:
	\begin{itemize}
		\item[\ding{104}] The first condition excludes reflected conjugate points along the lightlike branches. We focus only on these since they are the only curves relevant to the singular structure of the propagators and of Hadamard states, see Section \ref{Sec: Wavefront Set of the Propagators} and \ref{Sec: Hadamard states with Robin boundary conditions}. Observe that this a statement concerning points lying in the interior of the manifold. To make contact with a nomenclature often used on globally hyperbolic spacetimes with empty boundary, in this way we are avoiding caustics in our analysis. 
		\item[\ding{104}] The second condition guarantees instead that the matching relations of Lemma \ref{Lem: Matching N-reflected Synge world functions} hold true at every reflection point. In other words, we are avoiding that $y$ is reflected-conjugate to the boundary point $x_j$ or viceversa if we consider the curve connecting them with the opposite orientation. Furthermore Condition {\em 2.} also excludes a loss of smoothness.
	\end{itemize}
\end{remark}

The next proposition organizes the possibly many reflected null trajectories into a countable family of smooth local branches. This provides the geometric framework needed later to describe the reflected singularities of the Hadamard parametrix branch by branch, hence allowing us to establish a counterpart of Radzikowski's theorem in our setting, see Section \ref{Sec: Comparison of Hadamard states}.

\begin{propd}\label{Prop: Reflected null branch atlas}
	Let $(\mcM,g)$ be an admissible spacetime as per Definition \ref{Def: Standard Static Spacetime} abiding by Assumption \ref{Ass: Finite regular reflections} and consider a causally convex Cauchy neighbourhood $\mathcal{N}$ as per Definition \ref{Def: Cauchy neighbourhood}. For every $N\geq1$, we set
	$$\mathfrak{R}^{0}_{N,\mathcal N}\doteq\Phi_N\bigl(\Gamma^{0}_{N,\mathcal N}\bigr)\subset\mathring{\mathcal N}\times\mathring{\mathcal N},$$
	where $\Gamma^0_{N,\mathcal{N}}$ is as per Equation \eqref{Eq: Gamma0N}. Then there exist a countable index set $\mathcal{I}_N$ and a family of regular $N$-reflected branch charts, see Definition \ref{Def: Regular reflected branch chart},
	$$\left\{(\mathcal V_{N,\alpha},\Omega_{N,\alpha})\right\}_{\alpha\in\mathcal{I}_N},$$
	such that 
	\begin{enumerate}
		\item For every $\alpha\in\mathcal{I}_N$,
		$$\mathcal V_{N,\alpha}\subset\Gamma_N^{\rm reg}\cap\Phi_N^{-1}\bigl(\mathring{\mathcal N}\times\mathring{\mathcal N}\bigr),\quad\mathrm{and}\quad\Gamma^{0}_{N,\mathcal N}\subseteq\bigcup_{\alpha\in\mathcal{I}_N}\mathcal V_{N,\alpha}\quad\mathrm{with}\quad\Omega_{N,\alpha}\subset\mathring{\mathcal N}\times\mathring{\mathcal N}.$$
		\item The family can be chosen closed under reversal, that is, if $\alpha\in\mathcal{I}_N$, then $\alpha^{\mathrm{op}}\in\mathcal{I}_N$. Here the opposite index is associated to the $N$-reflected branch chart
		$$\mathcal V_{N,\alpha^{\rm op}}=\mathfrak r_N(\mathcal V_{N,\alpha}),\quad\Omega_{N,\alpha^{\rm op}}=\mathfrak s(\Omega_{N,\alpha}),$$
		where $\mathfrak r_N$ and $\mathfrak s$ are defined in Remark \ref{Rem: Reversed reflected branch}.		
		\item For every $\alpha\in\mathcal{I}_N$, the set
\begin{equation}\label{Eq: Z}		
\mathcal{Z}_{N,\alpha}\doteq\left\{(x,y)\in\Omega_{N,\alpha}\;|\;\sigma_{-,N,\alpha}(x,y)=0\right\},
\end{equation}
is a smooth hypersurface of $\Omega_{N,\alpha}$ and
$$\mathfrak{R}^{0}_{N,\mathcal N}=\bigcup_{\alpha\in\mathcal{I}_N}\mathcal{Z}_{N,\alpha}.$$
	\end{enumerate}
\end{propd}

\begin{proof}
	Letting $N\geq1$ be arbitrary but fixed, we observe that, on account of condition {\em 1.} in Assumption \ref{Ass: Finite regular reflections}, $\Gamma^0_{N,\mathcal N}\subseteq\Gamma_N^{\rm reg}$. Hence we can apply Lemma \ref{Lem: Existence of regular reflected branch charts} to establish the existence of a regular $N$-reflected branch chart around each $(x_0,v_0)\in\Gamma^0_{N,\mathcal{N}}$ and, without loss of generality, we can choose it so that its image under $\Phi_N$ is contained in $\mathring{\mathcal N}\times\mathring{\mathcal N}$. Using \cite[Prop. A.16]{Lee_2013}, we can extract a countable family of these charts covering $\Gamma^{0}_{N,\mathcal N}$, thereby establishing item {\em 1}. Since Equation \eqref{Eq: rN map} entails that $\mathfrak r_N\bigl(\Gamma^0_{N,\mathcal N}\bigr)=\Gamma^0_{N,\mathcal N}$, given any $\mathcal{O}$ in this family, we can construct $\mathfrak{r}_N[\mathcal{O}]$ adding it to the cover, if not already included. This procedure preserves the property of being countable, ultimately yielding item {\em 2.}
	
	Focusing on the last statement, for every $(x,y)\in\Omega_{N,\alpha}$, Equation \eqref{Eq: Branchwise reflected action 2} entails that $$\sigma_{-,N,\alpha}(x,y)=0,$$ if and only if $v_{N,\alpha}(x,y)$ is lightlike, where $y=\mathrm{Exp}_-(v_{N,\alpha}(x,y))$. Since $\Omega_{N,\alpha}\subset\mathring{\mathcal N}\times\mathring{\mathcal N}$, this implies $\bigl(x,v_{N,\alpha}(x,y)\bigr)\in\Gamma^{0}_{N,\mathcal N}$. We can now prove $	\mathfrak{R}^{0}_{N,\mathcal N}=\bigcup_{\alpha\in\mathcal{I}_N}\mathcal Z_{N,\alpha}$. We start from the inclusion $\subseteq$. Given $(x,y)\in\mathfrak R^0_{N,\mathcal N}$, by definition, there exists $(x,v)\in\Gamma^0_{N,\mathcal N}$ such that $\Phi_N(x,v)=(x,y)$. The covering property in item {\em 1.} entails that there exists $\alpha\in\mathcal{I}_N$ such that $(x,v)\in\mathcal{V}_{N,\alpha}$. 
	Since $\left.\Phi_N\right|_{\mathcal V_{N,\alpha}}\colon\mathcal V_{N,\alpha}\longrightarrow\Omega_{N,\alpha}$ is injective, it follows that $v_{N,\alpha}(x,y)=v$.
	Moreover, $(x,v)\in\Gamma^0_{N,\mathcal N}$ entails that $g_x(v,v)=0$. Hence $\sigma_{-,N,\alpha}(x,y)=\frac{1}{2}g_x(v,v)=0$ and therefore $(x,y)\in\mathcal Z_{N,\alpha}$. We conclude that
	$$\mathfrak R^0_{N,\mathcal N}\subseteq\bigcup_{\alpha\in\mathcal{I}_N}\mathcal Z_{N,\alpha}.$$
	
	We focus now on the reverse inclusion $\supseteq$. Hence, let $(x,y)\in\mathcal Z_{N,\alpha}$ with $\alpha\in\mathcal{I}_N$. Then $\bigl(x,v_{N,\alpha}(x,y)\bigr)\in\mathcal V_{N,\alpha}$,
	and, by item {\em 1.}, its endpoints lie in $\mathring{\mathcal N}$. Furthermore, $\sigma_{-,N,\alpha}(x,y)=\frac{1}{2}g_x\bigl(v_{N,\alpha}(x,y),v_{N,\alpha}(x,y)\bigr)=0$, so that $\bigl(x,v_{N,\alpha}(x,y)\bigr)\in\Gamma^0_{N,\mathcal N}$. Since $\Phi_N\bigl(x,v_{N,\alpha}(x,y)\bigr)=(x,y)$, it follows that $(x,y)\in\Phi_N\bigl(\Gamma^0_{N,\mathcal N}\bigr)=\mathfrak R^0_{N,\mathcal N}$.
	Thus
	$$\bigcup_{\alpha\in\mathcal{I}_N}\mathcal Z_{N,\alpha}\subseteq\mathfrak R^0_{N,\mathcal N}.$$
	
	In order to show that $\mathcal Z_{N,\alpha}$ is a smooth hypersurface we employ the same strategy as in item {\em 3.} of the proof of Lemma \ref{Lem: Properties of Reflected Geodesic Distance}. More precisely we let the endpoint of $\sigma_{-,N,\alpha}(x,y)$ vary, though allowing for an arbitrary number of reflections. It entails $d_x\sigma_{-,N,\alpha}(x,y)=-v_{N,\alpha}(x,y)^\flat$, where $\flat$ still denotes the musical isomorphism.
	On $\mathcal Z_{N,\alpha}$ the vector $v_{N,\alpha}(x,y)$, and hence $d_x\sigma_{-,N,\alpha}(x,y)$, cannot vanish, since it generates a broken geodesic with $N\geq1$ reflections. Therefore the regular level-set theorem, see \cite[Cor. 5.14]{Lee_2013} yields the claimed hypersurface property.
\end{proof}

\noindent While Proposition \ref{Prop: Reflected null branch atlas} focuses on pairs of points connected by reflected null rays, at a microlocal level, we need also to codify the corresponding covectors. The next result serves exactly this purpose and it is preparatory to the whole analysis in Section \ref{Sec: Hadamard states with Robin boundary conditions}.

\begin{cord}\label{Cor: Branchwise conormal resolution}
	Under the same assumptions of Proposition \ref{Prop: Reflected null branch atlas}, for every $N\geq 1$ and every $\alpha\in\mathcal I_N$, set
	\begin{equation}\label{Eq: Branchwise reflected conormal relation}
		\Lambda^{\triangleright}_{N,\alpha}
		\doteq
		\left\{
			\left(
			x,\lambda k_{x;N,\alpha},
			y,-\lambda k_{y;N,\alpha}
			\right)
			\in
			\mathring{T}^*(\mathring{\mathcal N}\times\mathring{\mathcal N})
			\;\middle|\;(x,y)\in\mathcal Z_{N,\alpha},\lambda\bigl(t(x)-t(y)\bigr)>0
			\right\},
	\end{equation}
	where $k_{x;N,\alpha}\doteq d_x\sigma_{-,N,\alpha}$, while $k_{y;N,\alpha}\doteq	-d_y\sigma_{-,N,\alpha}$, and $t:\mcM\to\bR$ is the underlying time function. Then
	$$\Lambda^{\triangleright}_{N,\alpha}\subseteq N^*\mathcal Z_{N,\alpha}\setminus\{\boldsymbol{0}\},$$
	where $\mathcal N^*\mathcal Z_{N,\alpha}$ denotes the conormal bundle of $\mathcal Z_{N,\alpha}$.
	Furthermore, defining
	\begin{equation}\label{Eq: N-reflected cotangent relation}
		\begin{aligned}
			\Lambda^{\triangleright}_{N,\mathcal N}
			\doteq
			\Bigl\{\,
			&(x,k_x;y,-k_y)
			\in
			\mathring{T}^*(
			\mathring{\mathcal N}\times\mathring{\mathcal N})
			\;\Big|\;
			\exists\,(x,v)\in\Gamma^0_{N,\mathcal N}
			\text{ such that }
			y=\mathrm{Exp}_{-,N}(x,v),
			\\
			&\exists\,\lambda\in\bR\setminus\{\boldsymbol{0}\}
			\text{ such that }
			k_x=-\lambda v^\flat,
			\quad
			k_y=-\lambda\dot\gamma_{(x,v)}(1)^\flat,
			\quad
			k_x\triangleright0
			\,\Bigr\},
		\end{aligned}
	\end{equation}
	where $\triangleright$ denotes that the covector is future pointing, it holds that
	\begin{equation}\label{Eq: Cotangent branch decomposition}
		\Lambda^{\triangleright}_{N,\mathcal N}
		=
		\bigcup_{\alpha\in\mathcal I_N}
		\Lambda^{\triangleright}_{N,\alpha}.
	\end{equation}
\end{cord}

\begin{proof}
	Since $d\sigma_{-,N,\alpha}$ does not vanish on $\mathcal Z_{N,\alpha}$, see the proof of Proposition \ref{Prop: Reflected null branch atlas}, its conormal bundle reads
	$$\mathcal N^*\mathcal Z_{N,\alpha}\setminus\{\boldsymbol{0}\}=\left\{\left(x,\lambda k_{x;N,\alpha}, y, -\lambda k_{y;N,\alpha}\right) \; \vert \;  (x,y)\in\mathcal Z_{N,\alpha},\ \lambda\neq 0\right\}.$$
	Observe that the sign condition in Equation \eqref{Eq: Branchwise reflected conormal relation} selects the component for which the covector in the first entry is future pointing since, if $y\in J^+(x)$, then $t(x)-t(y)<0$ and $k_{x;N,\alpha}$ is past pointing, which entails $\lambda<0$. If instead $x\in J^+(y)$, both signs are reversed. Using the same endpoint variation argument as in the proof of Lemma \ref{Lem: Properties of Reflected Geodesic Distance} or of Proposition \ref{Prop: Reflected null branch atlas}, it turns out that 
	\begin{equation}\label{Eq: Branchwise endpoint derivatives}
		k_{x;N,\alpha}=-v_{N,\alpha}(x,y)^\flat,
	\end{equation}
	where, for simplicity of the notation, we drop the $(x,y)$-dependence on the left-hand side. Using the reversed branch $\alpha^{\rm op}$ as per Remark \ref{Rem: Reversed reflected branch}, one also obtains
	\begin{align*}
		-k_{y;N,\alpha}=d_y\sigma_{-,N,\alpha}(x,y)=d_x\sigma_{-,N,\alpha^{\rm op}}(y,x)=-v_{N,\alpha^{\rm op}}(y,x)^\flat=\dot\gamma_{N,\alpha}^{(x,y)}(1)^\flat.
	\end{align*}
	Consequently, every element of $\Lambda^{\triangleright}_{N,\alpha}$ can be written as
	$$\left(x,-\lambda v_{N,\alpha}(x,y)^\flat,y,\lambda\dot\gamma_{N,\alpha}^{(x,y)}(1)^\flat\right)\doteq(x,k_x, y,-k_y),$$
	where $k_x=-\lambda v_{N,\alpha}(x,y)^\flat$ and $k_y=-\lambda\dot\gamma_{N,\alpha}^{(x,y)}(1)^\flat$. Since $(x,y)\in\mathcal Z_{N,\alpha}$, Proposition \ref{Prop: Reflected null branch atlas} entails that $\bigl(x,v_{N,\alpha}(x,y)\bigr)\in\Gamma^0_{N,\mathcal N}$. The condition $\lambda(t(x)-t(y))>0$ is equivalent to $k_x$ being future pointing. Hence,
	$$
	\bigcup_{\alpha\in\mathcal I_N}\Lambda^{\triangleright}_{N,\alpha}
	\subseteq
	\Lambda^{\triangleright}_{N,\mathcal N}.
	$$
	
	Conversely, let $(x,k_x,y,-k_y)\in\Lambda^{\triangleright}_{N,\mathcal N}$. By definition there exists $(x,v)\in\Gamma^0_{N,\mathcal N}$ generating a null broken geodesic from $x$ to $y$. Item \emph{1.} of Proposition \ref{Prop: Reflected null branch atlas} entails that there exists $\alpha\in\mathcal I_N$ such that $(x,v)\in\mathcal V_{N,\alpha}$. Therefore
	$$v=v_{N,\alpha}(x,y),\quad (x,y)\in\mathcal Z_{N,\alpha}.$$
	Equations \eqref{Eq: Branchwise endpoint derivatives} and the corresponding identity in the second entry shows that
	$$
	(x,k_x,y,-k_y)
	=
	\left(x,\lambda d_x\sigma_{-,N,\alpha}(x,y),
	y,\lambda d_y\sigma_{-,N,\alpha}(x,y)\right).
	$$
	Since $k_x$ is future pointing, $\lambda(t(x)-t(y))>0$, and thus $(x,k_x,y,-k_y)\in\Lambda^{\triangleright}_{N,\alpha}$. This proves the reverse inclusion and, thus, Equation \eqref{Eq: Cotangent branch decomposition}.
\end{proof}

\noindent Corollary \ref{Cor: Branchwise conormal resolution} establishes the branchwise conormal description of null broken geodesics with finitely many reflections. Taking the union over all $N\geq 1$ yields the corresponding description for all null broken geodesics in $\mathcal{N}$ having finitely many reflections.

\begin{cord}\label{Cor: Countable reflected conormal resolution}
Under the same assumptions of Proposition \ref{Prop: Reflected null branch atlas}, let
	\begin{equation}\label{Eq: Full reflected relation}
		\mathfrak R_{\mathcal N}^{0,\mathrm{ref}}\doteq\bigcup_{N\geq1}\mathfrak R^0_{N,\mathcal N},\quad\mathrm{and}\quad\Lambda_{\mathcal N}^{\triangleright,\mathrm{ref}}\doteq	\bigcup_{N\geq1}\Lambda^{\triangleright}_{N,\mathcal N}.
	\end{equation}
Then 
\begin{equation}\label{Eq: Full reflected pair branch decomposition}
\mathfrak R_{\mathcal N}^{0,\mathrm{ref}}=\bigcup_{(N,\alpha)\in\mathcal I_{\mathrm{ref}}}\mathcal Z_{N,\alpha},\quad\mathrm{and}\quad\Lambda_{\mathcal N}^{\triangleright,\mathrm{ref}}=\bigcup_{(N,\alpha)\in\mathcal I_{\mathrm{ref}}}\Lambda^{\triangleright}_{N,\alpha}.
\end{equation}
where $\mathcal I_{\mathrm{ref}}\doteq\bigsqcup_{N\geq1}\bigl(\{N\}\times\mathcal I_N\bigr)$ is an index set closed under branch reversal, that is $(N,\alpha)^{\rm op}\doteq(N,\alpha^{\rm op})$. Furthermore, for every $(N,\alpha)\in\mathcal I_{\mathrm{ref}}$,
\begin{equation}\label{Eq: Cotangent branch reversal}
(x,k_x,y,-k_y)\in\Lambda^{\triangleright}_{N,\alpha}\quad\Longleftrightarrow\quad(y,k_y,x,-k_x)\in\Lambda^{\triangleright}_{N,\alpha^{\rm op}}.
\end{equation}
\end{cord}

\begin{proof}
	Observe, that since $\mathcal I_N$ is countable on account of Proposition \ref{Prop: Reflected null branch atlas}, so is $\mathcal I_{\mathrm{ref}}$. Equation \eqref{Eq: Full reflected pair branch decomposition} follows from taking the union over $N\geq1$ in item \emph{3.} of Proposition \ref{Prop: Reflected null branch atlas} and in Equation \eqref{Eq: Cotangent branch decomposition}. Focusing on Equation \eqref{Eq: Cotangent branch reversal}, we observe that, on account of Remark \ref{Rem: Reversed reflected branch}, $\sigma_{-,N,\alpha^{\rm op}}(y,x)=\sigma_{-,N,\alpha}(x,y)$. Consequently, following Equation \eqref{Eq: Branchwise endpoint derivatives} and restoring the $(x,y)$-dependence,
	$$k_{y;N,\alpha^{\rm op}}(y,x)=-k_{y;N,\alpha}(x,y),\quad k_{x;N,\alpha^{\rm op}}(y,x)=-k_{x;N,\alpha}(x,y).$$
	Equation \eqref{Eq: Branchwise reflected conormal relation} entails that, if $(x,k_x,y,-k_y)\in\Lambda^{\triangleright}_{N,\alpha}$, there exists $\lambda\neq0$ such that $k_x=\lambda k_{x;N,\alpha}(x,y)$ and $k_y=\lambda k_{y;N,\alpha}(x,y)$ with $\lambda\bigl(t(x)-t(y)\bigr)>0$. Here $t$ is still the underlying time function. Setting $\lambda^{\rm op}\doteq-\lambda$, the preceding identities yield
	$$(y,k_y,x,-k_x)=\left(y,\lambda^{\rm op}k_{y;N,\alpha^{\rm op}}(y,x),x,-\lambda^{\rm op}k_{x;N,\alpha^{\rm op}}(y,x)\right),	$$
	while $\lambda^{\rm op}\bigl(t(y)-t(x)\bigr)=\lambda\bigl(t(x)-t(y)\bigr)>0$. Therefore $(y,k_y, x,-k_x)\in\Lambda^{\triangleright}_{N,\alpha^{\rm op}}$. The converse follows by applying the same argument to the reversed branch.
\end{proof}

\begin{remark}\label{Rem: Useful Formula}
For later convenience, we highlight that, for any regular $1$-reflected branch chart $(\mathcal{V}_{1,\alpha},\Omega_{1,\alpha})$ and any open subset of $\Omega_{1,\alpha}$ on which the ordinary Synge world function $\sigma$ is defined as per Equation \eqref{Eq: Synge World Function Interior}, it holds that, for every smooth scalar function $F=F(\sigma,\sigma_-)$, where $\sigma_-\equiv\sigma_{-,1,\alpha}$, 
\begin{equation}\label{Eq: Derivative operators with sigma, sigma-}
		\begin{cases}
			\partial_{\mu}F = \sigma_\mu \frac{\partial F}{\partial \sigma} + (\sigma_-)_\mu \frac{\partial F}{\partial \sigma_-}, \\
			\Box_g F= \sigma^{\mu}{}_\mu \frac{\partial F}{\partial \sigma} + 2\sigma \frac{\partial^2 F}{\partial^2 \sigma} + 2 g^{\mu \, \nu} \sigma_\mu (\sigma_-)_\nu \frac{\partial^2 F}{\partial \sigma \partial \sigma_-} + (\sigma_{-})^{\mu}{}_\mu \frac{\partial F}{\partial \sigma_-} + 2\sigma_- \frac{\partial^2 F}{\partial^2 \sigma_-},
		\end{cases}
	\end{equation}
	where we employed the notation $\sigma_{\mu \, \nu}\doteq \nabla_{\mu} \sigma_{\nu}$ and $g^{\mu \, \nu} \sigma_{\mu \, \nu} \doteq \sigma^{\mu}{}_{\mu}$. Observe that an analogous notation has been adopted also for $\sigma_-$.
\end{remark}

\section{Fundamental Solutions on spacetimes with timelike boundary}
\label{Sec: BV problem curved}

In this section, we introduce the field theory under consideration together with Robin boundary conditions and analyse the associated solution theory. In particular, we derive explicit formulae for the advanced and retarded fundamental solutions, henceforth referred to as propagators. Although such a construction is not strictly required for the purposes of the present work, it is relevant for possible extensions to settings involving singular potentials, where spectral methods may no longer be available, \textit{cf.}, \cite{DappiaggiJuarezAubrySingh26}. Our starting point is \cite{Dappiaggi-Drago_2019}, where the existence of the propagators was established by spectral techniques and their causal support properties were proved by means of suitable energy estimates, see, for comparison, \cite[Chap.~5]{FritzJohn1982} for the corresponding analysis in the absence of boundaries. We revisit this construction and prove, in addition, that the propagators obtained from our explicit formulae coincide with the spectral propagators of \cite{Dappiaggi-Drago_2019}. Consequently, they inherit the same causal support properties.

\subsection{Formulation of the problem}\label{Sec: Formulation of the problem}

In the following, we consider $(\mcM,g)$ to be a $d$-dimensional, $d\geq 2$, globally hyperbolic spacetime with a timelike boundary which is both admissible, see Definition \ref{Def: Standard Static Spacetime}. On top of $(\mcM,g)$, we consider a real scalar field $\varphi:\mcM\to\bR$ abiding by the Klein-Gordon equation
\begin{equation}\label{Eq: KG equation curved}
	P\varphi=(\Box_g+m^2)\varphi=0,
\end{equation}
where $\Box_g \doteq g^{\mu \nu} \nabla_{\mu} \nabla_{\nu}$ denotes the D'Alembert operator built out of the Lorentzian metric $g$, while 
\begin{equation}\label{eq: Effective mass}
	m^2=m^2_0+\xi \mathrm{R}.
\end{equation}
Here $m^2_0\geq 0$ is the squared mass of the field, $\mathrm{R}$ is the scalar curvature of $(\mcM, g)$ while $\xi\in \mathbb{R}$ is an arbitrary coupling parameter. It is worth mentioning that in our analysis we are including both the minimal, $\xi=0$, and the conformal coupling, $\xi=\frac{d-2}{4(d-1)}$, $d \doteq \dim\mcM$, see \cite{moretti}. Since $\mcM$ possesses a non-empty timelike boundary, the Cauchy problem for Equation \eqref{Eq: KG equation curved} must be supplemented by boundary conditions at $\partial\mcM$. Following the same rationale of \cite{Costeri_25}, we consider here those of Robin type, namely 
\begin{equation}\label{Eq: Robin Boundary Conditions}
	(\nabla_{\mathsf{n}}\varphi)|_{\partial\mcM}=-\kappa\varphi|_{\partial\mcM},
\end{equation} 
where $\mathsf{n}$ is the outward pointing, unit, normal vector field to $\partial\mcM$, while $\kappa \in \mathbb{R}$ is a real parameter. 

\begin{remark}
\label{Rmk: range of variability of kappa}
	In comparison to Chapter \ref{chapter2}, in Equation~\eqref{Eq: Robin Boundary Conditions}, we do not restrict the Robin parameter $\kappa$ to take values in $(-\infty,0]$. On half-Minkowski spacetime, such a restriction was motivated by the fact that positive values of $\kappa$ give rise to \emph{bound states}, namely modes localized near the timelike boundary, in the spectrum of the spatial realization of the Klein-Gordon operator. Their presence does not, by itself, affect the existence and uniqueness of the advanced and retarded fundamental solutions obtained by spectral methods, as the construction in \cite{Dappiaggi-Drago_2019} only requires that the spectrum of a suitable elliptic operator, built out of Equation \eqref{Eq: KG equation} and of the underlying boundary condition, is bounded from below. At the level of quantum states, however, the bound-state sector requires a separate analysis. At the level of quantum states, however, the bound-state sector requires a separate analysis. In particular, depending on the relation between $\kappa$ and the mass $m$, one might see the development of mode instabilities, possibly obstructing the standard ground-state construction for wave like operators on static spacetimes. Since the analysis of these additional regimes lies beyond the scope of the present work, in the discussion of Hadamard states in Section \ref{Sec: Hadamard states with Robin boundary conditions} we shall explicitly discard bound states and defer their treatment to future work.
	
	Furthermore, we observe that, setting $\kappa = 0$ in Equation \eqref{Eq: Robin Boundary Conditions} corresponds to considering \emph{Neumann} boundary conditions, whilst those of \emph{Dirichlet} type can be encoded by formally taking the limit $\kappa \rightarrow \pm \infty$.   
\end{remark}

To fix our nomenclature, we give a definition of advanced and retarded propagators associated to the Klein-Gordon operator $P$ with Robin boundary conditions as in Equation \eqref{Eq: Robin Boundary Conditions}. For more information on these structures for globally hyperbolic spacetimes with empty boundary, refer to Section \ref{Def: Lorentzian manifold} and to \cite{Baer_2007}.

\begin{definition}\label{Def: SolFond on boundary}
	Let $(\mcM, g)$ be a $d$-dimensional, $d\geq 2$, globally hyperbolic spacetime with a timelike boundary which is both admissible, see Definition \ref{Def: Standard Static Spacetime} and abiding by the no-glancing hypothesis, see Equation \eqref{Eq: No Glancing}. Let $P$ be the Klein-Gordon operator as per Equation \eqref{Eq: KG equation curved}. We call \textbf{advanced $(+)$} and \textbf{retarded $(-)$ propagators with Robin boundary conditions} any $G^\pm_\kappa \in \mathcal{D}^\prime(\mcM \times \mcM)$ such that, denoting by $\mathring{\mcM} \doteq \mcM\setminus\partial\mcM$,
	\begin{equation}
		\label{Eq: Boundary and PDE curved}
		(P\otimes\mathbb{I})G^\pm_\kappa\vert_{\mathring{\mcM}\times\mathring{\mcM}}=(\mathbb{I}\otimes P)G^\pm_\kappa\vert_{\mathring{\mcM}\times\mathring{\mcM}}=\delta\vert_{\mathring{\mcM}\times\mathring{\mcM}},
	\end{equation}
	and
	\begin{equation}\label{Eq: Boundary conditions curved}
		(\nabla_{\mathsf{n}}\otimes\mathbb{I})G^\pm_\kappa|_{\partial\mcM}=(-\kappa\otimes\mathbb{I})G^\pm_\kappa|_{\partial\mcM},
	\end{equation}
	where $\nabla_{\mathsf{n}} \doteq \mathsf{n}^{\mu} \nabla_{\mu}$ is such that $\mathsf{n}$ is the unit, inward pointing, normal vector field to $\partial\mcM$. Furthermore $(\cdot)\vert_{\partial \mathcal{M}}$ denotes the pull back to $\partial\mcM$ with respect to the first entry. Denoting by $\mathcal{G}_{\kappa}^{\pm}: \mathcal{D}(\mcM) \rightarrow C^{\infty}(\mcM)$ the \textbf{ advanced $(+)$} and \textbf{retarded $(-)$ Green operators} corresponding to $G^{\pm}_{\kappa}$, we have that
	\begin{equation}\label{Eq: Support at the boundary}
		\mathrm{supp}(\mathcal{G}^\pm_\kappa(f))\subseteq J^\mp(\mathrm{supp}(f)), \quad \forall f\in\mathcal{D}(\mathring{\mcM})
	\end{equation}
	where the partial evaluation is on the second entry.
\end{definition}

\begin{notation}
\label{Not: convention on complexification of propagators}
The Klein-Gordon operator in Equation \eqref{Eq: KG equation curved} has real coefficients. Hence its advanced and retarded Green operators are first defined on real-valued test functions, yielding real-valued solutions, and then extended by complex linearity to complex-valued test functions. Throughout this part, we shall write $\mathcal{D}(\mcM)$ and $\mathcal{D}'(\mcM)$ (and, similarly, for the other functional spaces involved) without explicitly indicating whether real or complex test functions and distributions are being used; the required complexification will always be understood from the context. 
\end{notation}

\begin{remark}\label{Rem: Well-defined pull-back}
Note that the pull back of $G^{\pm}_{\kappa}$ to the boundary is well-defined on account of \cite[Thm. 8.2.4]{Hormander_1990}. As a matter of fact, denoting by 
    $$\mathrm{Char}(P) \doteq
\{(x,k_x)\in T^*\mcM\setminus\{0\}\;|\; \sigma_P(x,k_x)= g_x^{-1}(k_x, k_x) = 0\},$$ the characteristic set of $P$,  Equation \eqref{Eq: Boundary and PDE curved} entails that $$\mathrm{WF}(G^\pm_\kappa)\subset \mathcal N^*\operatorname{Diag}_2(\mcM)\cup(\mathrm{Char}(P)\times\mathrm{Char}(P)),$$ where 
	$$\mathcal N^*\operatorname{Diag}_2(\mcM)=\{(x,k_x,x,-k_x)\in T^*(\mcM\times\mcM)\setminus\{\boldsymbol{0}\}\},$$
	while restriction at the boundary is codified by the canonical injection $\iota_1:\partial\mcM\times\mcM\to\mcM\times\mcM$ whose associated set of normal maps is 
	$$N_{\iota_1}\doteq\{(x,\lambda \mathsf{n}_x^\flat, y, 0)\in T^*(\partial\mcM\times\mcM)\setminus\{\boldsymbol{0}\}\},$$
	where $\mathsf{n}_x^\flat$ is the metric induced element of $T^*_x\mcM$ starting from $\mathsf n$, the inward pointing normal vector to $\partial \mcM$ at $x$. By direct inspection $N_{\iota_1}\cap \mathcal N^*\operatorname{Diag}_2(\mcM)=\emptyset$. Elements lying in $\mathrm{Char}(P)\times\mathrm{Char}(P)$ are of the form $(x,k_x,y,k_y)$ constrained by $g^{-1}_x(k_x,k_x)=g^{-1}_y(k_y,k_y)=0$. Comparison with $N_{\iota_1}$ entails that $k_y=0$, but if $x\in\partial\mcM$, then $k_x$ must be lightlike. We can split $k_x=k^\partial_x+\eta_k \mathsf{n}_x^\flat$, where $\eta_k=g^{-1}(k_x,n_x^\flat)$ while $k^\partial_x\doteq k_x-\eta_k \mathsf{n}_x^\flat$. The no-glancing hypothesis entails that $\eta_k\neq 0$. Hence 
	$$0=g^{-1}_x(k_x,k_x)\Longrightarrow g^{-1}_x(k^\partial_x,k^\partial_x)+\eta^2_k=0.$$
	This identity cannot hold true if $k^\partial_x =0$. Hence $k_x$ cannot be proportional to $\mathsf{n}_x^\flat$ entailing that $N_{\iota_1}\cap (\mathrm{Char}(P)\times\mathrm{Char}(P))=\emptyset$.
\end{remark}

\noindent In order to construct $G^\pm_\kappa$ it is convenient to introduce the \textbf{Pauli-Jordan (retarded-minus-advanced) propagator} $G_{\kappa} \doteq G_{\kappa}^{-} - G_{\kappa}^+\in\mathcal{D}^\prime(\mcM\times\mcM)$. It can be defined as the solution to the following distributional mixed initial and boundary-value problem: 
\begin{equation}
	\label{Eq: Cauchy problem for Gkappa}
	\begin{cases}
(P\otimes\mathbb{I})G_\kappa\vert_{\mathring{\mcM}\times\mathring{\mcM}}=(\mathbb{I}\otimes P)G_\kappa\vert_{\mathring{\mcM}\times\mathring{\mcM}} = 0\\
		G_{\kappa} \vert_{t-t^\prime=0} = 0, \quad \partial_t G_{\kappa} \vert_{t-t^\prime=0} = - \partial_{t'} G_{\kappa} \vert_{t-t^\prime=0} = \delta_{\mathring{\Sigma}} \\
		(\nabla_{\mathsf{n}} + \kappa \mathbb{I}) G_\kappa \vert_{\partial \mcM} = 0. 
	\end{cases}
\end{equation}
Here we have implicitly used that, being the underlying spacetime static, hence translation invariant in the time direction, the integral kernel of $G_\kappa$ shall depend only on $t-t^\prime$. Here $t$ is the time coordinate as in Equation \eqref{Eq: line element psi*g}. Consequently $G_\kappa \vert_{t-t^\prime=0}$ is a short cut to denote the pull back of $G_{\kappa} \vert_{\mathring{\mcM}\times\mathring{\mcM}}$ to $(\{t\} \times \mathring{\Sigma}) \times (\{t\} \times \mathring{\Sigma})$, with $\mathring{\Sigma} \doteq \Sigma \setminus \partial \Sigma$. Also, in this case, \emph{a priori} microlocal estimates entail that these pullbacks are well-defined. The presence of the boundary plays no r\^ole and, once more it is a direct application of \cite[Thm. 8.2.4]{Hormander_1990}.

\begin{remark}\label{Rmk: ret adv from causal prop}
Observe that it is possible to recover the advanced and retarded propagators from the solution $G_\kappa$ of Equation \eqref{Eq: Cauchy problem for Gkappa} as
\begin{equation}\label{Eq: Gpm from Gkappa}
 G^+_\kappa=-\Theta(t^\prime-t)G_\kappa, \quad G^-_\kappa=\Theta(t-t^\prime)G_\kappa.
\end{equation}
\cite[Thm. 8.2.10]{Hormander_1990} entails that the estimate $\mathrm{WF}(G_\kappa)\subset\mathrm{Char}(P)\times\mathrm{Char}(P)$ suffices to establish the existence of the product between the Heaviside distribution and $G_\kappa$. 
\end{remark}

As first step we construct $G_\kappa$ following the rationale outlined in \cite{Dappiaggi-Drago_2019}. We refer the reader to Appendix \ref{App: Boundary triples} for a succinct account of the formalism of boundary triples, limited to the aspects which are of interest for the present analysis. 

\noindent Starting from $(\mcM,g)$, it is convenient to consider the conformally rescaled, ultrastatic metric $\widetilde{g}$ whose line element reads
\begin{align}\label{Equation: conformally rescaled metric}
\widetilde{ds}^2=dt^2-\beta^{-1}h\,.
\end{align}
At the level of Equation \eqref{Eq: Cauchy problem for Gkappa}, this entails that, setting $d \doteq \dim\mcM$,
\begin{enumerate}
	\item The Klein-Gordon operator $P$ on $(\mcM,g)$ is mapped on $(\mcM,\widetilde{g})$ to 
    \begin{equation}
        \label{Eq: conformally rescaled KG}
        \widetilde{P}=\partial^2_t+A+\beta m^2
    \end{equation}
     such that 
	\begin{flalign}
    \label{Eq: Conformal Relation Between Wave Operators}
		\notag &P\circ\beta^{\frac{2-d}{4}}=
		\beta^{-\frac{2+d}{4}}\bigg[\partial_t^2+A_m\bigg],\notag\\ \notag
		A_m=A+\beta m^2 &\doteq
		\Delta_{\beta^{-1}h}+
		\frac{2-d}{2}\beta^{-\frac{1}{2}}\Delta_{\beta^{-1}h}(\beta^{\frac 12})\\ &-\frac{(2-d)(d-4)}{4}\,h^{ij}\nabla_i (\beta)\nabla_j(\beta)+\beta m^2\,,
	\end{flalign}
    where $\Delta_{\beta^{-1} h}$ is the positive Riemannian Laplacian with respect to the optical metric $\beta^{-1} h$.
	\item The operator $\nabla_\mathsf{n}+\kappa\mathbb{I}$ implementing the Robin boundary conditions at $\partial\mcM$ on $(\mcM,g)$ reads on $(\mcM,\widetilde{g})$
	\begin{equation}\label{Eq: Conformal Relation Boundary Condition}
\nabla_\mathsf{n}+\widetilde{\kappa}\mathbb{I}_\mathsf{n},\quad\widetilde{\kappa}=\kappa-\frac{d-2}{4} \mathsf{n}(\ln\beta),
	\end{equation}
\end{enumerate}
where $\mathsf{n}(\ln \beta) \doteq \nabla_{\mathsf{n}} (\ln \beta) \vert_{\partial \mcM}$ is the directional derivative of $\ln \beta$ along the outward-pointing, unit normal vector field $\mathsf{n}$, evaluated at the boundary. 
Following \cite{Dappiaggi-Drago_2019} it is convenient to construct advanced and retarded Green operators $\widetilde{\mathsf{G}}^\pm_{\widetilde{\kappa}}$ for $\widetilde{P}$ in Equation \eqref{Eq: conformally rescaled KG}. These are related to those of $P$, $G^\pm_\kappa$, via the identity
\begin{align}\label{Eq: Conformal Relation Between Propagators}
	\widetilde{\mathsf{G}}^\pm_{\widetilde{\kappa}}=
	\beta^{\frac{2-d}{4}}\circ G^\pm_\kappa\circ\beta^{\frac{2+d}{4}}\,.
\end{align}

\noindent \noindent In this framework we can formulate a straightforward generalization of \cite[Thm. 30]{Dappiaggi-Drago_2019}. In that reference only the D'Alembert wave operator is considered, but the construction rests on the following notable properties of $A$, see Equation \eqref{Eq: Conformal Relation Between Wave Operators}. This is first seen as a uniformly elliptic, symmetric operator on $C^\infty_0(\Sigma)\subset L^2(\Sigma,\beta^{-1}h)$. Afterwards, using the theory of boundary triples \cite{Grubb1968} as well as \cite[Prop. 19]{Dappiaggi-Drago_2019} and Appendix \ref{App: Boundary triples}, to each self-adjoint operator $\mathsf{K}$ on the space of square integrable functions on $\partial\Sigma$, one associates a self-adjoint extension of $A$, denoted by $A_\mathsf{K}$. Here $\mathsf{K}$ plays the r\^ole of codifying a boundary condition and, in our case, $\mathsf{K}=\widetilde{\kappa}^{-1}\mathbb{I}$. 

Here we need to apply this scheme to the operator $A_m$. On the one hand, since $m^2=m_0^2+\xi \mathrm{R}$ is a zeroth-order contribution, $A_m$ is uniformly elliptic. This a property governed only by the principal part of the differential operator, which is the same as that of $A$. On the other hand, the identification of the self-adjoint extensions of $A_m$ in terms of assigned boundary conditions strongly requires the existence of a good notion of underlying Sobolev spaces, as discussed in \cite[Sec. 1.2]{Dappiaggi-Drago_2019}. For this reason we impose the additional assumption, see Remark \ref{Rem: Comparison to GOW}:
\begin{center}
    $\beta,\beta^{-1}\in C^\infty_b(\Sigma,h)$.
\end{center}
Observe that this requirement entails both that $(\mcM,g)$ is a Lorentzian manifold of bounded geometry in the sense of \cite{GerardOulghaziWrochna2017HadamardBoundedGeometry}, as well as that $(\Sigma,q)$, with $q\doteq\beta^{-1}h$, is a complete Riemannian manifold. Under these assumptions, for every $s\in\mathbb{R}$, one can introduce a notion of Sobolev space $H^s(\Sigma,q)$ and, if $s>\frac{1}{2}$, also a continuous surjective map 
\begin{equation}\label{Eq: Gamma0}
\gamma_0:H^s(\Sigma,q)\to H^{s-\frac{1}{2}}(\partial\Sigma,q_\partial),
\end{equation}
where $q_\partial$ denotes the pull-back of $q$ to $\partial\Sigma$. For later convenience, recalling that $H^s(\Sigma,q)\hookrightarrow\mathcal{D}^\prime(\Sigma)$, we observe that $\gamma_0$ coincides with the pullback $\iota^*_\Sigma:\mathcal{D}^\prime(\Sigma)\to\mathcal{D}^\prime(\partial\Sigma)$ under the natural embedding map $\iota_\Sigma:\partial\Sigma\hookrightarrow\Sigma$, whenever $\iota^*_\Sigma$ is well-defined, see, {\it e.g.}, \cite[Thm. 8.2.4]{Hormander_1990} for sufficient criteria. If we denote by $\nu_q$ the outward pointing unit normal to $\partial\Sigma$ with respect to $q$, it turns out that $\nu_q=-\beta^{\frac{1}{2}} \mathsf n$ and for $s>\frac{3}{2}$ we can also introduce the continuous and surjective map
$$\gamma_1=-\gamma_0\circ\nabla_{\nu_q}:H^s(\Sigma,q)\to H^{s-\frac{3}{2}}(\partial\Sigma,q_\partial).$$
The Robin boundary condition in Equation \eqref{Eq: Robin Boundary Conditions} is encoded by the operator $\gamma_1-\beta^{\frac{1}{2}}\widetilde{\kappa}\gamma_0$. Having establishes the relevant notation we can state the following existence theorem for the propagators, whose proof is omitted being a straightforward generalization of Theorem \ref{Thm: 30 Dappiaggi}.

\begin{propd}
    \label{Prop: Existence Robin propagators}
	Let $(\mcM, g)$ be a $d$-dimensional, $d \geq 2$, globally hyperbolic spacetime with a timelike boundary which is both admissible, see Definition \ref{Def: Standard Static Spacetime}. Assume in addition that
	\begin{enumerate}
		\item $\beta,\beta^{-1}\in C^\infty_b(\Sigma,h)$, see Remark \ref{Rem: Comparison to GOW},
		\item Considering $A_m$ with $D(A_m)=C^\infty_0(\Sigma)\subset L^2(\Sigma,q)$, $q\doteq\beta^{-1}h$, and denoting by $A_{m,{\widetilde{\kappa}}}$ the self-adjoint extension individuated by the rescaled Robin boundary condition codified by Equation \eqref{Eq: Conformal Relation Boundary Condition} with
		$$D(A_{m,{\widetilde{\kappa}}})=\{f\in H^2(\Sigma, q)\;|\;\gamma_1 f=-\beta^{\frac{1}{2}}\widetilde{\kappa}\gamma_0 f\},$$
		its spectrum is bounded from below.
	\end{enumerate}
Under these assumptions, there exist unique advanced and retarded Green propagators $G^\pm_\kappa\in\mathcal{D}^\prime(\mcM\times\mcM)$ as per Definition \ref{Def: SolFond on boundary}
whose associated Pauli-Jordan propagator is $G_\kappa=G^-_\kappa-G^+_\kappa$ where 
\begin{equation}
    \label{Eq: Beta Gkappa}
    G_\kappa=\beta^{\frac{d-2}{4}}\circ\widetilde{G}_\kappa\circ\beta^{-\frac{d+2}{4}}.
\end{equation}
For all $f_1,f_2\in\mathcal{D}(\mcM)$, it holds
\begin{equation}
    \label{Eq: Spectral Gkappa}
    \widetilde{G}_\kappa(f_1,f_2)=\int_{\mathbb R^2}\left(f_1(t),	A_{m,\widetilde{\kappa}}^{-\frac{1}{2}}\sin\left(A_{m,\widetilde{\kappa}}^{\frac{1}{2}}(t-t')	\right)f_2(t')\right)_{L^2(\Sigma, q)}dt\,dt',
\end{equation}
where the operator in the integral is defined in terms of its spectral resolution.	
\end{propd}	

\subsection{Fundamental solutions and Poisson kernels}
\label{Sec: Fundamental solutions and Poisson kernels}

In this subsection, we develop an alternative construction of the advanced and retarded propagators with Robin boundary conditions for the Klein-Gordon operator $P$ in Equation \eqref{Eq: KG equation curved}. The motivation for this construction is therefore not that it provides the only possible route to the microlocal analysis of the singular structure of Robin propagators $G^\pm_\kappa$. Indeed, in the present geometrical setting, one may also proceed more directly by adapting the propagation results for generalized broken bicharacteristics in the sense of Melrose and Sj\"ostrand \cite{Melrose_1978}. Rather, the point of the construction developed below is that it is considerably more robust since it remains available in situations where \cite[Thm. 4.1]{Melrose_1978} is not applicable, for instance, when singular effective potentials occur \textit{cf.}, Example \ref{Ex: AdS}. In this regard, the argument provides a method which is less economical in the smooth boundary case analysed in this thesis, but better adapted to extensions beyond it \cite{DappiaggiJuarezAubrySingh26}. 

Our starting point is Proposition \ref{Prop: Extension of Globally Hyperbolic} which guarantees that $(\mcM,g)$ can be realized as a subset of static globally hyperbolic spacetime $(\mcM^\prime,g^\prime)$ with empty boundary. Consequently, there exists unique retarded and advanced Green operators for $P$ on $(\mcM', g')$, namely the continuous operators $\mathcal{G}^\pm:C^\infty_{\mathrm{fc} \setminus \mathrm{pc}}(\mcM^\prime)\to C^\infty(\mcM^\prime)$, see \cite{Baer_2007}, such that 
$$P\mathcal{G}^\pm=\mathcal{G}^\pm P|_{C^\infty_{\mathrm{fc} \setminus \mathrm{pc}}(\mcM^\prime)}=\mathrm{id}|_{C^\infty_{\mathrm{fc} \setminus \mathrm{pc}}(\mcM^\prime)},$$
and 
$$\mathrm{supp}(\mathcal{G}^\pm(f))\subseteq J^\mp(\mathrm{supp}(f)),$$
for any $f \in C^\infty_{\mathrm{fc} \setminus \mathrm{pc}}(\mcM')$, where the subscripts $\mathrm{fc}$ and $\mathrm{pc}$ denote respectively future compact and past compact test functions, namely, 
\begin{equation}
    \label{Eq: past compact functions}
    C^\infty_{\mathrm{pc}}(\mcM)\doteq\{f\in C^\infty(\mcM)\;|\;\exists t_f\in\bR\;\mathrm{for}\;\mathrm{which}\;f=0\;\forall t<t_f\},
\end{equation}
and
\begin{equation}
    \label{Eq: future compact functions}    
C^\infty_{\mathrm{fc}}(\mcM)\doteq\{f\in C^\infty(\mcM)\;|\;\exists t_f\in\bR\;\mathrm{for}\;\mathrm{which}\;f=0\;\forall t>t_f\}.
\end{equation}
Applying the Schwartz's kernel theorem, we can associate to them retarded and advanced propagators $\mathsf{G}^\pm\in\mathcal{D}^\prime(\mcM^\prime\times\mcM^\prime)$. Since $\mcM^\prime$ is static, this entails that $\mathsf{G}^\pm$ is invariant under time translation. At the level of integral kernels, denoting a point in $\mcM^\prime$ by $x=(t,\underline{x})$, where $t$ is chosen as in the proof of Proposition \ref{Prop: Extension of Globally Hyperbolic}, $\mathsf{G}^\pm(x,x^\prime)=\mathsf{G}^\pm(t-t^\prime,\underline{x},\underline{x}^\prime)$.

\subsubsection{Advanced and retarded Dirichlet propagators: an alternative construction.} \label{Sec: adv and ret Dirichlet propagators} 
The ensuing discussion is organized into three parts. In the first, we consider the spectral Dirichlet Green operators $\mathcal{G}_{D,\mathrm{sp}}^\pm$ constructed in \cite{Dappiaggi-Drago_2019} and, by adapting an argument developed therein, prove explicitly that they satisfy the required causal support properties. In the second, we proceed by a direct route proving existence and uniqueness of smooth solutions to the advanced/retarded Dirichlet problem and, hence, of the corresponding Green operators. In third and final part, we shall derive an explicit formula for the Dirichlet Green operators, starting from the propagators for the Klein-Gordon operator on an ambient spacetime. The latter approach is the most suited to deal with singular potentials \cite{Dappiaggi_26}. 

\paragraph{Part 1: Spectral Dirichlet propagators}.
\label{Sec: Part 1: Spectral Dirichlet propagators}
As a preliminary step, we consider the Dirichlet spectral propagators $\mathcal{G}_{D, \mathrm{sp}}^\pm$, constructed in \cite{Dappiaggi-Drago_2019}
In view of the splitting $$\mcM = \mathbb{R} \times \Sigma, \quad g = - \beta^2 dt^2 + h$$ with $\Sigma$ a Cauchy hypersurface and $h$ a time-independent Riemannian metric on $\Sigma$, consider the Helmholtz operator $A \doteq \Delta_h + m^2$ on $(\Sigma, h)$ and denote by $A_0  \doteq  A^* \vert_{\ker \gamma_0}$ its self-adjoint extension with Dirichlet boundary conditions, see Appendix \ref{App: Boundary triples} for further details. We recall that the advanced and retarded propagators $G^\pm_{D, \mathrm{sp}}$ associated to the Klein-Gordon operator $\partial_t^2 + A_0$ on $(\mcM, g)$ abiding by Dirichlet boundary conditions are fully characterised in terms of the retarded-minus-advanced Dirichlet propagator $G_{D, \mathrm{sp}}$, \textit{i.e.}, $G_{D, \mathrm{sp}}^\pm = \mp \Theta(\mp (t-t')) G_{D, \mathrm{sp}}$ with $$G_{D, \mathrm{sp}} \in \mathcal{D}'(\mathring{\mcM} \times \mathring{\mcM})$$ such that for all $f, f' \in \mathcal{D}(\mathring{\mcM})$, 
\begin{equation}
    \label{Eq: Dirichlet spectral propagator}
    G_{D, \mathrm{sp}}(f, f')  \doteq  \int_{\mathbb{R}^2} dt dt' \, \left( f(t) \big \vert A_0^{-\frac{1}{2}} \sin \left[ A_0^{\frac{1}{2}} (t-t')\right] f'(t')\right). 
\end{equation}
Here $f(t), f'(t) \in H^2(\Sigma)$ is the evaluation of $f, f'$, regarded as elements of $C^{\infty}_0(\mathbb{R}; H^{\infty}(\Sigma))$, while $A_0^{-\frac{1}{2}} \sin [ A_0^{\frac{1}{2}} (t-t')]$ is defined using the spectral calculus for $A_0$, \textit{cf}., \cite[Eq. (21)]{Dappiaggi-Drago_2019}. 

Causal support properties of the spectral propagators follow by suitable energy estimates. For the sake of the exposition, we recall here the proof of this fact, although this argument is already contained in \cite{Dappiaggi-Drago_2019}.

\begin{theorem}
\label{Thm: energy estimate}
    Let $G_{D, \mathrm{sp}}^\pm \in \mathcal{D}'(\mathring{\mcM} \times \mathring{\mcM})$ be the spectral advanced $(+)$ and retarded $(-)$ Dirichlet propagators built out of $G_{D, \mathrm{sp}}$ as per Equation \eqref{Eq: Dirichlet spectral propagator}. Denote by $$\mathcal{G}_{D, \mathrm{sp}}^\pm: C^\infty_0(\mathring{\mcM}) \rightarrow \mathcal{D}'(\mathring{\mcM})$$ the corresponding Green operators. Then, $\mathcal{G}_{D, \mathrm{sp}}^\pm$ are causally supported, \textit{i.e.}, 
    \begin{equation*}
        \operatorname{supp}(\mathcal{G}_{D, \mathrm{sp}}^\pm(f)) \subset J^\mp (\operatorname{supp} f), \quad \forall f \in \mathcal{D}(\mathring{\mcM}).
    \end{equation*}
\end{theorem}

\begin{proof}
For the sake of clarity, let us confine our attention to the retarded Green operator, the argument for the advanced one following suit with minor modifications. 

\noindent Fix $f \in C^\infty_0(\mathring{\mcM})$ and an initial time hypersurface $\Sigma_T$, $T \in \mathbb{R}$. Set $$u  \doteq  \mathcal{G}_{D, \mathrm{sp}}^- (f) \quad \text{such that} \quad u \vert_{t=T} = 0, \quad \partial_t u \vert_{t=T} = 0.$$ Consider a point $p = (t_p, x_p) \notin J^+ (\text{supp}(f))$ and let 
\begin{equation*}
    D_s  \doteq  J^-(p) \cap \{ T \le t \le s\} \quad \text{with} \quad T \le s \le t_p
\end{equation*}
be the truncated past domain whose boundary consists of the following four pieces: 
\begin{equation}
    \label{Eq: boundary of Ds}
    \partial D_s = \Omega_s \cup \Omega_T \cup B_s \cup N_s,  
\end{equation}
where $B_s  \doteq  ([T,s] \times \partial \Sigma) \cap J^-(p)$, while $ N_s  \doteq  \partial J^-(p) \cap ([T,s] \times \Sigma).$
Per construction, $u$ is a solution of the homogeneous Klein-Gordon equation with Dirichlet boundary conditions therein, that is, 
$$(\partial_t^2 + A_0) u = 0 \quad \text{in} \, D_s.$$
We define the energy functional on the slice $\Omega_s  \doteq  \Sigma_s \cap J^-(p)$ as
\begin{equation}
    \label{Eq: energy functional}
    E(s)  \doteq  \int_{\Omega_s} e(u) \, d\mu_h, \quad e(u)  \doteq  \frac{1}{2} \left( |\partial_t u|^2 + \langle \nabla u, \nabla u \rangle_h + m^2 |u|^2 \right), 
\end{equation}
where $d\mu_h$ denotes the metric induced volume measure on $(\Sigma_s, h)$, while $\langle \cdot, \cdot \rangle_h$ is the Riemannian pairing induced by $h$. To derive the sought-after energy estimate, let 
\begin{equation*}
    T_{\mu \nu}[u] = \nabla_\mu u \nabla_\nu u - \frac{1}{2} g_{\mu \nu} (g^{\alpha \beta} \nabla_\alpha u \nabla_\beta u + m^2 u^2), 
\end{equation*}
be the stress-energy tensor of a free scalar field theory and denote by
\begin{equation*}
    J^\mu  \doteq  T^{\mu}{}_\nu X^{\nu} \quad \text{with} \,  X = \partial_t
\end{equation*}
the corresponding conserved current, \textit{i.e.}, $\nabla_\mu J^\mu = 0$. Integrating the continuity equation over the domain $D_s$ and invoking Stokes theorem, we are left with four boundary contributions to examine:  
\begin{equation}
\label{Eq: conserved current}
    \int_{D_s} \nabla_\mu J^\mu \, d\mu_h =  \int_{\Omega_s} J \cdot n_s \, d\sigma_h + \int_{\Omega_T} J \cdot n_T \, d\sigma_h +  \int_{B_s} J \cdot \nu \, dS_{B_s} +  \int_{N_s} J \cdot L \, dS_{N_s} = 0, 
\end{equation}
where $n_r$ is the future unit normal to $\Sigma_r$ with $r = s, T$, $\nu$ is the outward unit normal to the timelike boundary $\mathbb{R} \times \partial \Sigma$, while $L$ denotes the outward future null normal of $N_s$. In addition, we indicate by $dS_{B_s}$ and by $dS_{N_s}$ the induced measures on $B_s$ and $N_s$, respectively. Let us compute each boundary term appearing in Equation \eqref{Eq: conserved current} explicitly. Observe that, since $X = \partial_t$, $$J \cdot n_r = T(n_r, X) = \frac{1}{2}(|\partial_t u|^2 + \langle \nabla u, \nabla u\rangle_h + m^2 |u|^2),$$ and, hence
\begin{equation*}
    \int_{\Omega_s} J \cdot n_s \, d\sigma_h = E(s) \quad  \text{and} \quad \int_{\Omega_T} J \cdot n_T \, d\sigma_h = E(T).
\end{equation*}
For what concerns the third contribution in Equation \eqref{Eq: conserved current}, we obtain $$J \cdot \nu = T(\nu, X) = (\partial_\nu u) (\partial_t u).$$ Yet, since we are imposing Dirichlet boundary conditions on the timelike boundary, $u \vert_{B_s} = 0$ and $\partial_t u \vert_{B_s}$. It descends that $$\int_{B_s} J \cdot \nu \, dS = 0.$$ Focusing on the remaining term, we show that it corresponds to an outward flux and, thus, it cannot increase the interior energy. Consider on $N_s$ a spatial orthonormal frame $(\eta, e_A)$ along each slice $N_s \cap \Sigma_t$, where $\eta$ is the outward unit normal to the moving front $\Gamma_t  \doteq  \partial \Omega_t \setminus \partial \Sigma$, while $\{e_A\}$ is an orthonormal frame in the tangent space to $N_s \cap \Sigma_t$. Thus, the future null generator of $N_s$ takes the form $L = \partial_t + \eta$ and $J \cdot L = T(L, \partial_t) = \frac{1}{2}(|\partial_t u + \partial_\eta u|^2 + |\nabla_{tan}u|^2 + m^2 |u|^2) \ge 0$. Therefore, the exact flux identity in Equation \eqref{Eq: conserved current} becomes 
\begin{equation}
    \label{Eq: flux identity}
    E(s) = E(T) - \frac{1}{2} \int_{N_s} (|\partial_t u + \partial_\eta u|^2 + |\nabla_{tan}u|^2 + m^2 |u|^2)\, dS \le E(T). 
\end{equation}
Yet, since both $u$ and $\partial_t u$ vanish at $T$, we have that $E(T) = 0$ which entails that $E(s) = 0$ for all $s \in [T, t_p]$ and, hence, $u(p) = 0$. Since the choice of $p$ was arbitrary, we conclude that $\text{supp}(\mathcal{G}_{D, \mathrm{sp}}^-(f)) \subseteq J^+(\operatorname{supp} f)$. 
As the Klein-Gordon operator $P$ and the Dirichlet boundary conditions are time-independent on a standard static spacetime, time-reversal symmetry implies that the advanced Dirichlet Green’s operator satisfies $\text{supp}(\mathcal{G}_{D, \mathrm{sp}}^+(f)) \subseteq J^-(\operatorname{supp}f)$. This concludes the proof. 
\end{proof}

\paragraph{Part 2: Variational Dirichlet propagators.}
\label{Sec: Variational Dirichlet propagators}
In this section, we establish existence and uniqueness of smooth solutions to the advanced and retarded Dirichlet problems, thereby characterizing the corresponding Green operators. For definiteness, we restrict the discussion to the retarded case, the advanced case being entirely analogous.

\begin{theorem}
\label{Thm: variational Dirichlet problem}
Let $(\mcM,g)$ be an admissible spacetime with timelike boundary as per Definition \ref{Def: Standard Static Spacetime}, $g = \beta dt^2 - h$, and let $P$ be the Klein-Gordon operator in Equation \eqref{Eq: KG equation curved}. For every $f\in\mathcal D(\mathring{\mcM})$, there exists a unique smooth solution $u\in C^\infty(\mcM)$ to the retarded Dirichlet problem
\begin{equation}
\label{Eq: retarded Dirichlet problem}
\begin{cases}
Pu=f,\\
\gamma_0 u = 0,
\end{cases}
\qquad
\operatorname{supp}(u)
\subset
J^+_\mcM(\operatorname{supp}f),
\end{equation}
where $\gamma_0: C^\infty(\mcM) \to C^\infty(\partial \mcM)$, $\gamma_0 u \doteq u \vert_{\partial \mcM}$ is the Dirichlet trace of $u$. Furthermore, the map
\begin{equation*}
\mathcal G_D^-:
\mathcal D(\mathring{\mcM})
\rightarrow
C^\infty(\mcM),
\qquad
\mathcal G_D^-f\doteq u,
\end{equation*}
is continuous and satisfies
\begin{equation*}
P\mathcal G_D^-f
=
\mathcal G_D^-Pf
=
f,
\qquad
\gamma_0\mathcal G_D^-f=0,
\qquad
\operatorname{supp}(\mathcal G_D^-f)
\subset
J^+_\mcM(\operatorname{supp}f),
\end{equation*}
for every $f\in\mathcal D(\mathring{\mcM})$. Hence, $\mathcal G_D^-$ is the retarded Dirichlet Green operator.
\end{theorem}

\begin{proof}
For the sake of readability, the proof is divided into several steps.

\noindent \textbf{Step 1: Existence and uniqueness.}
Fix $f\in\mathcal D(\mathring{\mcM})$ and choose $t_-\in\mathbb R$ such that
\begin{equation*}
\operatorname{supp}(f)
\subset
\{t>t_-\}.
\end{equation*}
For $T>t_-$, consider the initial-boundary value problem
\begin{equation}
\label{Eq: strong form eq Dirichlet}
\begin{cases}
Pu=f
\qquad \text{on }(t_-,T)\times\Sigma,\\
\gamma_0u=0
\qquad  \text{on }(t_-,T)\times\partial\Sigma,\\
u|_{t=t_-}=0,
\quad
\partial_tu|_{t=t_-}=0.
\end{cases}
\end{equation}
Here $(\cdot)|_{t=t_-}$ denotes the pullback to the initial hypersurface $\{t_-\}\times\Sigma$. Let us now introduce the Hilbert space
\begin{equation}
\label{Eq: Dirichlet energy spaces}
H
\doteq
L^2\left(
\Sigma,
\beta^{-\frac12}d\mu_h
\right), \qquad (v,w)_H \doteq \int_{\Sigma} \beta^{-\frac12} \overline{v}u \, d\mu_h,
\end{equation}
and the Dirichlet form domain
\begin{equation}
\label{Eq: Dirichlet form domain}
V_D
\doteq
H_0^1(\Sigma,h)
=
\ker\left(
\gamma_0:
H^1(\Sigma,h)
\longrightarrow
H^{\frac12}(\partial\Sigma,h_\partial)
\right),
\end{equation}
where $h_\partial \doteq
h|_{T\partial\Sigma}.$
The Sobolev spaces in Equation \eqref{Eq: Dirichlet form domain} are defined with respect to the Riemannian metric $h$. Since the lapse function $\beta$ and its inverse $\beta^{-1}$ are bounded, the weighted $L^2$-norm defining $H$ is equivalent to the standard $L^2(\Sigma,d\mu_h)$-norm. We thus obtain the Gelfand triple
\begin{equation*}
V_D
\hookrightarrow
H
\hookrightarrow
V_D',
\end{equation*}
where $V_D'$ denotes the continuous dual, or anti-dual in the complex-valued setting, of $V_D$. On $V_D$, define the Dirichlet quadratic form: for any $v, w \in V_D$, 
\begin{equation}
\label{Eq: Dirichlet quadratic form}
a_D[v,w]
\doteq
\int_\Sigma
\beta^{\frac12}
\left(
\langle\nabla_hv,\nabla_h\overline w\rangle_h
+
m^2v\overline w
\right)
d\mu_h,
\end{equation}
where $\langle \cdot, \cdot \rangle_h$ is the pointwise Riemannian pairing induced by $h$ on $\Sigma$. The boundedness of $\beta$ and $\beta^{-1}$ implies that $a_D$ is continuous on $V_D\times V_D$. Moreover,
\begin{equation*}
a_D[v,v]\geq0,
\end{equation*}
and there exists $c>0$ such that
\begin{equation}
\label{Eq: Dirichlet Garding inequality}
a_D[v,v]+|v|_H^2
\geq
c|v|_{H^1(\Sigma,h)}^2
\end{equation}
for every $v\in V_D$. The weak formulation of Equation \eqref{Eq: strong form eq Dirichlet} is
\begin{equation}
\label{Eq: weak form eq Dirichlet}
\left\langle
\partial_t^2u(t),v
\right\rangle_{V_D',V_D}
+
a_D[u(t),v]
=
(\beta f(t),v)_H,
\qquad
v\in V_D.
\end{equation}
Existence of a unique energy solution
\begin{equation}
\label{Eq: Dirichlet energy solution}
u
\in
C^0([t_-,T], V_D)
\cap
C^1([t_-,T], H),
\qquad
\partial_t^2u
\in
L^2([t_-,T], V_D'),
\end{equation}
follows from the standard variational theory for second-order hyperbolic evolution equations associated with continuous G\aa rding-coercive forms, see \cite[Ch.~2]{Lions1972}. Since $u(t)\in V_D$ for every $t\in[t_-,T]$, the homogeneous Dirichlet condition is satisfied in the trace sense, that is $\gamma_0 u(t) = 0$.
Define the Dirichlet energy functional
\begin{equation}
\label{Eq: Dirichlet energy}
E_D[u](t)
\doteq
\frac12
\int_\Sigma
\left[
\beta^{-\frac12}|\partial_tu|^2
+
\beta^{\frac12}
\left(
|\nabla_hu|_h^2
+
m^2|u|^2
\right)
\right]
d\mu_h.
\end{equation}
Equivalently,
\begin{equation}
\label{Eq: Dirichlet energy abstract}
E_D[u](t)
=
\frac12|\partial_tu(t)|_H^2
+
\frac12a_D[u(t),u(t)].
\end{equation}
Testing Equation \eqref{Eq: weak form eq Dirichlet} against $\partial_tu(t)$ gives
\begin{equation}
\label{Eq: time derivative Dirichlet energy}
\frac{d}{dt}E_D[u](t)
=
\mathfrak{Re}
\int_\Sigma
\beta^{\frac12}
f
\partial_t\overline u \, d\mu_h
=
\mathfrak{Re}
(F(t),\partial_tu(t))_H,
\end{equation}
where $F(t)\doteq\beta f(t).$ In order to control the full $H^1$-norm also in the massless case, we introduce the modified energy
\begin{equation}
\label{Eq: modified Dirichlet energy}
\mathcal E_D[u](t)
\doteq
E_D[u](t)
+
\frac12|u(t)|_H^2.
\end{equation}
Since $\beta$ and $\beta^{-1}$ are bounded, there exist constants $c_0,C_0>0$ such that
\begin{equation}
\label{Eq: Dirichlet norm estimate 1}
c_0
\left(
|\partial_tu(t)|_H^2
+
|u(t)|_{H^1(\Sigma,h)}^2
\right)
\leq
\mathcal E_D[u](t)
\end{equation}
and
\begin{equation}
\label{Eq: Dirichlet norm estimate 2}
\mathcal E_D[u](t)
\leq
C_0
\left(
|\partial_tu(t)|_H^2
+
|u(t)|_{H^1(\Sigma,h)}^2
\right).
\end{equation}
Differentiating Equation \eqref{Eq: modified Dirichlet energy} and using Equation \eqref{Eq: time derivative Dirichlet energy}, together with the Cauchy-Schwarz and Young inequalities, yields
\begin{equation*}
\frac{d}{dt}\mathcal E_D[u](t)
= \mathfrak{Re}
(F(t),\partial_tu(t))_H
+  \mathfrak{Re}
(u(t),\partial_tu(t))_H \leq 2\mathcal E_D[u](t)
+ \frac12|F(t)|_H^2.
\end{equation*}
For $t\in[t_-,T]$, Gr\"onwall's inequality gives
\begin{equation*}
\mathcal E_D[u](t)
\leq
e^{2(t-t_-)}
\left[
\mathcal E_D[u](t_-)
+
\frac12
\int_{t_-}^t
e^{-2(s-t_-)}
|F(s)|_H^2
,ds
\right].
\end{equation*}
Combining this estimate with Equations \eqref{Eq: Dirichlet norm estimate 1} and \eqref{Eq: Dirichlet norm estimate 2}, one obtains
\begin{flalign*}
\sup_{t\in[t_-,T]} &
\Bigl(
|u(t)|_{H^1(\Sigma,h)}^2
+
|\partial_tu(t)|_H^2
\Bigr)
\\ &\leq
C_T
\Biggl(
|u(t_-)|_{H^1(\Sigma,h)}^2
+
|\partial_tu(t_-)|_H^2 + 
\int_{t_-}^T
|\beta f(s)|_H^2
,ds
\Biggr).
\end{flalign*}
For the retarded problem the initial data vanish, and hence
\begin{equation}
\label{Eq: Dirichlet Gronwall estimate}
\sup_{t\in[t_-,T]}
\left(
|u(t)|_{H^1(\Sigma,h)}^2
+
|\partial_tu(t)|_H^2
\right)
\leq
C_T
\int_{t_-}^T
|\beta f(s)|_H^2
\; ds.
\end{equation}
If $f=0$ and the initial data vanish, Equation \eqref{Eq: time derivative Dirichlet energy} yields
\begin{equation*}
E_D[u](t)=E_D[u](t_-)=0.
\end{equation*}
It follows that
\begin{equation*}
\partial_tu=0,
\qquad
\nabla_hu=0.
\end{equation*}
Since $u(t_-)=0$, one concludes that $u=0$. This proves uniqueness of the variational solution.

\noindent \textbf{Step 2: Smoothness.}
Since $f\in\mathcal D(\mathring{\mcM})$, it vanishes in a neighbourhood of the timelike boundary and, by the choice of $t_-$, in a neighbourhood of the initial hypersurface. Hence the vanishing initial and boundary data satisfy the compatibility conditions at
\begin{equation*}
{t=t_-}\times\partial\Sigma
\end{equation*}
to every order. Let $A_D$ denote the spatial Dirichlet realization associated with the quadratic form $a_D$. Since the coefficients are independent of time, differentiating the evolution equation with respect to $t$ shows, at the level of the standard Galerkin approximations and, hence, after passing to the limit, that the time derivatives of $u$ satisfy analogous Dirichlet problems with source terms given by the corresponding time derivatives of $f$. Iterating the associated energy estimates therefore yields control of arbitrarily high time derivatives. At the same time, for any $k \in \mathbb{N}$, observe that the spatial part of the Klein-Gordon equation can be written as 
\begin{equation*}
    A_D \partial_t^k u = \partial_t(\beta^\frac12 f) - \partial_t^{k+2} u.
\end{equation*}
Consequently, elliptic regularity for the spatial Dirichlet problem improves the spatial regularity of $\partial_t^k u$ by two derivatives. Iterating this argument, using the compatibility conditions at the boundary, gives arbitrarily high regularity in both space and time, thereby giving
\begin{equation*}
u\in C^\infty([t_-,T]\times\Sigma).
\end{equation*}
The bounded-geometry hypotheses provide the uniform Sobolev, trace and elliptic estimates required in this bootstrap argument, see \cite{GrosseSchneider2013}.
Let $\{T_n\}_{n\in\mathbb N}$ be an increasing sequence such that
\begin{equation*}
\lim_{n\to\infty}T_n=+\infty.
\end{equation*}
For each $n\in\mathbb N$, denote by
\begin{equation*}
u_n\in C^\infty([t_-,T_n]\times\Sigma)
\end{equation*}
the smooth solution of the Klein-Gordon equation with source $f$, homogeneous Dirichlet boundary conditions and vanishing Cauchy data at $t=t_-$. By uniqueness of the variational Cauchy problem,
\begin{equation*}
u_{n+1}|_{[t_-,T_n]\times\Sigma}
=
u_n.
\end{equation*}
One may therefore define
\begin{equation*}
u(t,x)
\doteq
u_n(t,x)
\qquad
\text{whenever }t\leq T_n.
\end{equation*}
This definition is independent of $n$, since the solutions agree on overlapping time slabs. Let
\begin{equation*}
q=(t_q,x_q)
\in
[t_-,+\infty)\times\Sigma.
\end{equation*}
Choose $n$ such that $t_q<T_n$. Then $q$ admits an open neighbourhood contained in $[t_-,T_n]\times\Sigma$ on which $u=u_n$. Since $u_n$ is smooth, $u$ is smooth near $q$. Hence
\begin{equation*}
u\in C^\infty([t_-,+\infty)\times\Sigma).
\end{equation*}
To extend $u$ to $t<t_-$, choose $t_-$ sufficiently far in the past that there exists $\epsilon>0$ such that
\begin{equation*}
f=0
\qquad
\text{on }
(t_--\epsilon,t_-+\epsilon)\times\Sigma.
\end{equation*}
On $[t_-,t_-+\epsilon]\times\Sigma$, the solution satisfies the homogeneous equation with vanishing Cauchy data at $t=t_-$. By uniqueness,
\begin{equation*}
u=0
\qquad
\text{on }
[t_-,t_-+\epsilon]\times\Sigma.
\end{equation*}
Therefore, defining
\begin{equation*}
u(t,x)\doteq0,
\qquad
t<t_-,
\end{equation*}
produces a function which is smooth across $t=t_-$. Consequently,
\begin{equation*}
u
\in
C^\infty(\mathbb R\times\Sigma)
=
C^\infty(\mcM).
\end{equation*}

\noindent \textbf{Step 3: Causal support property.}
Fix a point $p=(t_p,x_p) \notin J^+_\mcM(\operatorname{supp}f).$
For $t_-\leq s\leq t_p$, define
\begin{equation*}
D_s
\doteq
J^-_\mcM(p)
\cap
\{t_-\leq t\leq s\}.
\end{equation*}
Observe that the domain $D_s$ is compact, even if the spacetime $(\mcM, g)$ admits non-compact Cauchy hypersurfaces. Indeed, since $\Sigma_{t_-}$ is a Cauchy hypersurface and $\mcM$ is a globally hyperbolic spacetime with timelike boundary, the set 
\begin{equation}
K_p \doteq J^-_\mcM(p) \cap \Sigma_{t_-}.
\end{equation}
is compact. Furthermore, if $q \in D_s$, any past-directed inextensible causal curve through $q$ intersects $\Sigma_{t_-}$ at a point $r \in K_p$. Hence $r \le q \le p$, and, thus, we can write
\begin{equation}
D_s \subset J^+_\mcM(K_p) \cap J^-_\mcM(p).
\end{equation}
The set on the right-hand side is compact by global hyperbolicity. Since $D_s$ is closed, it follows that $D_s$ is compact.

Its boundary decomposes as
\begin{equation}
\label{Eq: boundary Ds Dirichlet}
\partial D_s
=
\Omega_s
\cup
\Omega_{t_-}
\cup
B_s
\cup
N_s,
\end{equation}
where $\Omega_s$ and $\Omega_{t_-}$ are the spacelike portions, $B_s$ is the part contained in the timelike boundary $\partial\mcM$, and $N_s$ is the null portion. Since  $p \notin J^+_\mcM(\operatorname{supp}f)$, 
one has $D_s\cap\operatorname{supp}f=\emptyset.$ Hence $Pu=0$ in $D_s$. Define the bulk energy
\begin{equation}
\label{Eq: bulk energy Dirichlet}
E(s)
\doteq
\int_{\Omega_s}
e(u) \,d\mu_h,
\end{equation}
where
\begin{equation}
\label{Eq: bulk energy density Dirichlet}
e(u)
\doteq
\frac12
\left[
\beta^{-\frac12}|\partial_tu|^2
+
\beta^{\frac12}
\left(
|\nabla_hu|_h^2
+
m^2|u|^2
\right)
\right].
\end{equation}
Let $T_{\mu\nu}[u]$ be the stress-energy tensor of the Klein-Gordon field and define
\begin{equation*}
J^\mu
\doteq
T^\mu{}_\nu[u]X^\nu,
\qquad
X\doteq\partial_t.
\end{equation*}
Since $X$ is a Killing vector field and $Pu=0$ in $D_s$, $\nabla_\mu J^\mu=0.$ Applying Stokes' theorem over $D_s$ gives
\begin{equation}
\label{Eq: flux Dirichlet}
E(s)-E(t_-)
+
\int_{B_s}
J\cdot\mathsf n
\,dS_{B_s}
+
\int_{N_s}
J\cdot L
\,dS_{N_s}
=
0,
\end{equation}
where $\mathsf n$ is the inward pointing unit normal to the timelike boundary and the orientation of $L$ is chosen so that the null flux is non-negative. Notice that, thanks to the compactness of $D_s$ no additional contribution from spatial infinity arises when applying Stokes' theorem to this domain. The Dirichlet condition gives
$\gamma_0u=0$ on $B_s$. Since $u$ is smooth up to the boundary and the boundary condition holds for every time,
\begin{equation*}
\gamma_0(\partial_tu)
=
\partial_t(\gamma_0u)
=
0.
\end{equation*}
Therefore the flux through the timelike boundary vanishes:
\begin{equation*}
J\cdot\mathsf n
=
\mathfrak{Re}
\left(
\partial_{\mathsf n}u \,
\overline{\partial_tu}
\right)
=
0
\qquad
\text{on }B_s.
\end{equation*}
As in the proof of Theorem \ref{Thm: energy estimate}, the null flux satisfies
\begin{equation*}
\int_{N_s}
J\cdot L
\, dS_{N_s}
\geq0.
\end{equation*}
Equation \eqref{Eq: flux Dirichlet} thus yields
\begin{equation}
\label{Eq: Dirichlet causal energy inequality}
E(s)
+
\int_{N_s}
J\cdot L
\, dS_{N_s}
=
E(t_-).
\end{equation}
The Cauchy data vanish at $t=t_-$, and thus, $E(t_-)=0.$ Since both terms on the left-hand side of Equation \eqref{Eq: Dirichlet causal energy inequality} are non-negative, it follows that $E(s) = 0$ for every $s\in[t_-,t_p]$. Consequently,
$\partial_tu=0, \nabla_hu=0$ throughout $D_s$. Since $u|_{t=t_-}=0$, one concludes that
$u = 0$ in $D_s$. By continuity, letting $s\to t_p$ gives $u(p) = 0$
Since $p\notin J^+_\mcM(\operatorname{supp}f)$ was arbitrary,
\begin{equation*}
\operatorname{supp}u
\subset
J^+_\mcM(\operatorname{supp}f).
\end{equation*}

\noindent \textbf{Step 4: Retarded Green operator.}
For $f\in\mathcal D(\mathring{\mcM})$, set
\begin{equation*}
\mathcal G_D^-f\doteq u.
\end{equation*}
By construction,
\begin{equation*}
P\mathcal G_D^-f=f,
\qquad
\gamma_0\mathcal G_D^-f=0,
\qquad
\operatorname{supp}(\mathcal G_D^-f)
\subset
J^+_\mcM(\operatorname{supp}f).
\end{equation*}
It remains to verify the identity
\begin{equation*}
\mathcal G_D^-P f=f.
\end{equation*}
Let $f\in\mathcal D(\mathring{\mcM})$. Since $f$ vanishes in a neighbourhood of $\partial\mcM$, it satisfies $\gamma_0 f = 0$. Choose $t_-\in\mathbb R$ strictly before the temporal support of $f$. Both $\mathcal G_D^-Pf$ and $f$ solve
\begin{equation*}
Pu=Pf,
\qquad
\gamma_0u=0,
\end{equation*}
with vanishing Cauchy data at $t=t_-$. Uniqueness of the Dirichlet Cauchy problem therefore gives
\begin{equation*}
\mathcal G_D^-Pf=f.
\end{equation*}

Finally, iterating the higher-order energy estimates and combining them with finite propagation speed and local regularity up to the boundary shows that
\begin{equation*}
\mathcal G_D^-:
\mathcal D(\mathring{\mcM})
\longrightarrow
C^\infty(\mcM)
\end{equation*}
is continuous with respect to the standard LF topology on $\mathcal D(\mathring{\mcM})$ and the Fréchet topology on $C^\infty(\mcM)$. The bounded geometry Sobolev and trace estimates used in the regularity argument are provided by \cite{GrosseSchneider2013}. This concludes the proof.
\end{proof}

\paragraph{Part 3: Explicit construction of Dirichlet propagators.}
\label{Sec: explicit construction of Dirichlet propagators}
In this final part, we address the problem of constructing $G^\pm_D$, the retarded $(-)$ and advanced $(+)$ Green operators for $P$ in $(\mcM, g)$ abiding by Dirichlet boundary conditions, starting from $\mathsf{G}^\pm$. To this end, we need to introduce some auxiliary notation:
\begin{itemize}
	\item[\ding{104}] $e:\mathcal{D}(\mathring{\mcM})\to\mathcal{D}(\mcM^\prime)$ is the smooth extension by zero of test functions.
	\item[\ding{104}]  Denoting by $j: \mathring{\mcM} \to \mcM'$ the embedding of $\mathring{\mcM}$ into the ambient spacetime $\mcM'$, let $$j^*:\mathcal{D}^\prime(\mcM^\prime)\to\mathcal{D}^\prime(\mathring{\mcM})$$ be the restriction of a distribution from $\mcM^\prime$ to $\mathring{\mcM}$. Observe that $e$ is the formal dual of $j^*$, namely, for every $v\in\mathcal{D}^\prime(\mcM^\prime)$ and for all $f\in\mathcal{D}(\mathring{\mcM})$, it holds
	$$v(e(f))=j^*v(f).$$
	\item[\ding{104}] $\iota^*_{\mcM'}:\mathcal{D}^\prime(\mcM')\to\mathcal{D}^\prime(\partial\mcM)$ denotes the pull-back of a distribution from the ambient spacetime to the boundary under the natural inclusion map $\iota_{\mcM'}:\partial\mcM\to \mcM'$. This application is not always well-defined and sufficient criteria can be established, see Theorem \ref{Thm: wavefront set of pullback}.
\end{itemize}
 
Setting
\begin{equation}
    \label{Eq: tildeG minus}
    \widetilde{\mathcal{G}}^\pm \doteq \mathcal{G}^\pm \circ e : \mathcal{D}(\mathring{\mcM}) \to \mathcal{D}'(\mcM'),
\end{equation}
where $\mathcal{G}^\pm$ are the retarded and advanced Green operators on the ambient spacetime, our next goal is to prove that $\mathcal{G}^\pm_D$ can be written as the restriction to $\mathring{\mcM}$ of the ambient Dirichlet propagator
$$\widetilde{\mathcal{G}}^\pm_D \doteq \widetilde{\mathcal{G}}^\pm + \Delta \widetilde{\mathcal{G}}^\pm$$
that is, 
$$\mathcal{G}_D^\pm \doteq j^* \widetilde{\mathcal{G}}_D^\pm = j^* \widetilde{\mathcal{G}}^\pm + j^* \Delta \widetilde{\mathcal{G}}^\pm.$$
Focusing for simplicity and definiteness only on the retarded Green operator, we have that  
\begin{equation}\label{Eq: Correction to Propagator}
\begin{cases}
Pj^*\Delta \widetilde{\mathcal{G}}^-= j^*\Delta\widetilde{\mathcal{G}}^- P \vert_{\mathcal{D}(\mathring{\mcM})} =0 \quad \text{in} \, \mathring{\mcM}\\
\iota_{\mcM'}^* \Delta\widetilde{\mathcal{G}}^- = -\iota_{\mcM'}^* \widetilde{\mathcal{G}}^-,
\end{cases}
\end{equation}
where the boundary conditions are encoded by the distinguished ambient extension. Here the pullback of $\widetilde{\mathcal{G}}^-$ to the boundary is well-defined following the same reasoning of Remark \ref{Rem: Well-defined pull-back}. In order to solve Equation \eqref{Eq: Correction to Propagator}, we introduce the map
\begin{equation}\label{Eq: Extension}
	\mathrm{Ext}:\mathcal{D}^\prime_{\mathrm{pc}}(\partial\mcM)\to\mathcal{D}^\prime_{\mathrm{pc}}(\mcM^\prime),\quad u\mapsto\mathrm{Ext}(u)\doteq u\delta_{\partial\mcM},
\end{equation}
where $\delta_{\partial\mcM}$ is the Dirac delta centred at the boundary. Recalling that $\mcM$ is isometric to $\bR\times\Sigma$ and that $\Sigma$ is a Riemannian manifold of bounded geometry, Definition \ref{Def: Bounded_geometry_submanifold} entails that one can construct a smooth boundary function $z:\bR\times\partial\Sigma\times (-\varepsilon,\varepsilon) \to \mathbb{R}$, with $\varepsilon>0$, such that $\partial\mcM$ coincides with the locus $\{z=0\}$ and $\mathrm{Ext}(u)=u \otimes \delta(z)$. We stress that the action of the map $\mathrm{Ext}$ is well-defined on smooth past-compact test functions in $C^\infty_{\mathrm{pc}}(\partial \mcM)$, but the outcome will not in general be a smooth past-compact function on the ambient spacetime. 

\begin{remark}
Throughout, past compactness on $\partial\mcM$ is understood relative to the causal structure of the ambient spacetime $(\mcM',g')$. More precisely, we set
$$ \mathcal D'_{\mathrm{pc}}(\partial\mcM) \doteq \{u\in\mathcal D'(\partial\mcM) \, | \,
\operatorname{supp} u\cap J^-_{\mcM'}(p)
\text{ is compact for every }p\in\mcM'\}.$$
Here $\operatorname{supp} u$ is identified with its image under the inclusion
$\iota_{\mcM'}:\partial\mcM \hookrightarrow \mcM'$. Employing this convention,
$$
\operatorname{supp}\bigl(\operatorname{Ext}(u)\bigr) = \iota_{\mcM'} \bigl(\operatorname{supp}u\bigr),$$
and, hence, the extension map $\mathrm{Ext}$ is well-defined. Notice that the use of the ambient causal structure in the definition of
$\mathcal{D}'_{\mathrm{pc}}(\partial\mcM)$ is auxiliary and does not imply that the resulting Dirichlet Green operator $\mathcal{G}_D^-$ depends on the
chosen boundaryless extension, provided that it satisfies the
appropriate support condition, see Proposition \ref{Prop: Dirichlet propagator}. 
\end{remark}


Let us denote by
\begin{equation}
    \label{Eq: extension of propagator}
    \mathcal{G}^-_{\mathrm{pc}} : \mathcal{D}'_{\mathrm{pc}}(\mcM') \to \mathcal{D}'_{\mathrm{pc}}(\mcM').
\end{equation}
the extension of the retarded Green operator to past-compact distributions, \textit{i.e.},
\begin{equation*}
    \langle \mathcal{G}^-_{\mathrm{pc}} u, f \rangle_{\mcM'} \doteq \langle u, \mathcal{G}^+ f \rangle_{\mcM'}, \quad u \in \mathcal{D}'_{\mathrm{pc}}(\mcM'), f \in \mathcal{D}(\mcM'),
\end{equation*}
where $\mathcal{G}^+$ is the advanced Green operator and the right hand-side is well-defined on account of the fact that $\mathcal{G}^+ f \in  C^\infty_{\mathrm{fc}}(\mcM')$. Equation \eqref{Eq: Extension} can then be used to define
\begin{equation}\label{Eq: Extended Operator}
\mathcal{G}^-_{\mathrm{Ext}}\doteq \mathcal{G}^-_{\mathrm{pc}} \circ \mathrm{Ext}: \mathcal{D}'_{\mathrm{pc}}(\partial \mcM) \to \mathcal{D}'_{\mathrm{pc}}(\mcM'), 
\end{equation}
by setting, for any $u \in \mathcal{D}'_{\mathrm{pc}}(\partial \mcM)$,
$$\langle \mathcal{G}^-_{\mathrm{Ext}}u, f\rangle_{\mcM'} \doteq \langle\mathrm{Ext}(u),\mathcal{G}^+ f\rangle_{\mcM^\prime}=\langle u,\iota_{\mcM'}^*(\mathcal{G}^+f) \rangle_{\partial\mcM}, \quad f \in \mathcal{D}(\mcM'),$$ 
where $\langle \cdot,\cdot\rangle_{\mcM^\prime}$ and $\langle \cdot,\cdot\rangle_{\partial\mcM}$ are the standard distributional pairing on $\mcM^\prime$ and $\partial\mcM$, respectively. Observe that the restriction of $\mathcal{G}^+ f$ to the boundary is well-defined since it is a smooth function thereon. 
Our goal is now to construct a suitable boundary layer operator which allows to express the correction term in Equation \eqref{Eq: Correction to Propagator} in a more transparent form. To this end, it is more convenient to work at the level of distributional kernels: Let
$$
\mathsf{G}^-_{\operatorname{Ext}}
\doteq (\mathrm{id}_{\partial \mcM} \times \iota_{\mcM'})^* \mathsf{G}^- \in \mathcal{D}'(\mcM' \times \partial \mcM)
$$
the Schwartz kernel of the operator
$\mathcal{G}^-_{\operatorname{Ext}}$, whose action on test functions reads
\begin{equation*}
    \langle \mathsf{G}^-_{\mathrm{Ext}}, f \otimes h \rangle_{\mcM' \times \partial \mcM} = \langle \mathcal{G}^-_{\mathrm{Ext}} h, f\rangle_{\mcM'},
\end{equation*}
for any $f \in \mathcal{D}(\mcM')$ and $h \in \mathcal{D}(\partial \mcM)$. We can thus identify a \emph{single boundary layer operator} $\mathcal{V}^-$, which at the level of distributional kernels formally reads
 \begin{equation}
\label{Eq: Single Boundary Layer}
 	\mathsf{V}^- \doteq (\iota_{\mcM'} \times \operatorname{id}_{\partial \mcM})^* \mathsf{G}^-_{\mathrm{Ext}}.
\end{equation} 
We now prove the following result. 

\begin{propd}
\label{Prop: Well Posedness Equation Single Boundary Layer}
Equation \eqref{Eq: Single Boundary Layer} yields a well-defined bidistribution in $\mathcal{D}^\prime(\partial\mcM\times\partial\mcM)$. 
\end{propd}

\begin{proof}
First of all observe that $\mathsf{V}^-$ can be formally rewritten as
 $$\mathsf{V}^-=(\iota_{\mcM'}\times\iota_{\mcM'})^*\mathsf{G}^-.$$
 Secondly, we recall that $\mathsf{G}^-=\Theta(t-t^\prime)\mathsf{G}$ where $\mathsf{G}=\mathsf{G}^--\mathsf{G}^+$ is the retarded-minus-advanced fundamental solution or Pauli-Jordan propagator. Here $t$ is the time coordinate associated with the timelike Killing field whose existence is guaranteed by $(\mcM^\prime,g^\prime)$ being static. Hence $$\mathsf{V}^-=\Theta(t-t^\prime)(\iota_{\mcM'}\times\iota_{\mcM'})^*\mathsf{G}.$$
 	We recall that 
 	$$\operatorname{WF}(\mathsf{G})=\{(x,k_x,y,-k_y)\in \mathring{T}^*(\mcM^\prime\times\mcM^\prime)\;|\;(x,k_x)\sim (y,k_y)\},$$
 	where $\sim$ entails that $x$ is connected to $y$ by a lightlike geodesic $\gamma$, $k_x$ is a null covector and $k_y$ is obtained from $k_x$ via parallel transport along $\gamma$, see also Example \ref{Ex: WF set of propagators for KG}. Therefore, we can apply Theorem \ref{Thm: wavefront set of pullback} to infer that $\mathsf{G}_\partial\doteq(\iota_{\mcM'}\times\iota_{\mcM'})^*\mathsf{G}$ is well-defined and $$\operatorname{WF}((\iota_{\mcM'}\times\iota_{\mcM'})^*\mathsf{G})\subseteq (\iota_{\mcM'}\times\iota_{\mcM'})^*\operatorname{WF}(\mathsf{G}).$$ This includes points of the form $(\underline{x},k_{\underline{x}},\underline{x},-k_{\underline{x}})\in \mathring{T}^*(\partial\mcM\times\partial\mcM)$ with $k_{\underline{x}}$ a timelike covector. This entails that, one cannot apply blindly H\"ormander's criterion for the product of distributions, \textit{cf.}, Theorem \ref{Thm: Hormander criterion}, as $$\mathrm{WF}(\Theta)=\{(t,\underline{y},\lambda dt;t,\underline{y}^\prime,-\lambda dt)\in \mathring{T}^*(\partial\mcM\times\partial\mcM)\}, \quad \lambda \ne 0.$$ Since $(\iota_{\mcM'} \times\iota_{\mcM'})^*\operatorname{WF}(\mathsf{G})$ contains point at the boundary which are connected by a lightlike curve, it is convenient to use the splitting $$\mathsf{G}_\partial=\chi\mathsf{G}_\partial+(1-\chi)\mathsf{G}_\partial,$$ where $\chi\in C^\infty(\partial\mcM\times\mcM)$ vanishes outside a neighbourhood of the $\mathrm{Diag}_{\partial\mcM}$, the diagonal of $\partial\mcM\times\partial\mcM$. Hence $\Theta(t-t^\prime)(1-\chi)\mathsf{G}_\partial$ is well-defined using Theorem \ref{Thm: Hormander criterion}. Focusing on $\chi\mathsf{G}$, observe that $\mathrm{Diag}_{\partial\mcM}\subset\mathrm{Diag}_{\mcM^\prime}$, the diagonal of $\mcM^\prime\times\mcM^\prime$ since it contains points of the form $(\underline{x},0,\underline{x},0)$. Hence we choose a covering $\mathrm{Diag}_{\partial\mcM}=\bigcup\limits_{i\in I}\mathcal{O}_i$ where $I$ is a countable set, while $\mathcal{O}_i$ is a collection of geodesically convex open neighbourhoods of $\mcM^\prime$ centered at $\partial\mcM$. Here we are implicitly identifying $\mathrm{Diag}_{\mcM^\prime}$ with $\mcM'$ via the map $ \mcM' \ni x \to (x,x) \in \mathrm{Diag}_{\mcM'}$ and, similarly $\mathrm{Diag}_{\partial\mcM}$ with $\partial \mcM$. On each $\mathcal{O}_i$ the integral kernel of $\mathsf{G}$ can be written up to a smooth remainder in terms of the parametrix 
 	$$\mathrm{sgn}(t-t^\prime)\left[
 	\sum_{j=0}^{\frac{d-4}{2}}
 	U_j(x,y)
 	\delta^{(\frac{d-4}{2}-j)}(\sigma(x,y))
 	+
 	V(x,y)\Theta(\sigma(x,y))
 	\right],$$
 	where $\mathrm{sgn}$ is the sign function, $d=\dim\mcM^\prime$ is even, $\sigma(x,y)$ is the Synge world function in $\mathcal{O}_i$, while $U_j,V\in C^\infty(\mathcal{O}_i\times\mathcal{O}_i)$ for all $j=0,\dots,\frac{d-4}{2}$. If $d=2$ only the second term proportional to $\Theta$ is present. If $d$ is odd the parametrix reads
 	$$\mathrm{sgn}(t-t^\prime)\left[\Theta(\sigma(x,y))\sum_{j=0}^{\infty}V_j(x,y)\sigma(x,y)^{j-\frac{d-2}{2}}\right].$$ 
 	Since the pull-back $(\iota_{\mcM'}\times\iota_{\mcM'})^*$ corresponds to setting the points $x,y$ at the boundary, we can infer that the multiplication by the Heaviside $\Theta(t-t^\prime)$ is well-defined provided we set $$\Theta(t-t^\prime)\mathrm{sgn}(t-t^\prime) =\Theta(t-t^\prime).$$
 	
 \end{proof}

Given $\mathsf{V}^- \in \mathcal{D}'(\partial \mcM \times \partial \mcM)$ as per Proposition \ref{Prop: Well Posedness Equation Single Boundary Layer} and Equation \eqref{Eq: Vminus}, we can associate to it a {\em single boundary layer operator} $$\mathcal{V}^-: C^\infty_0(\partial \mcM) \to \mathcal{D}'(\partial \mcM),$$ defined in terms of partial evaluation on the second entry, \textit{i.e.},
\begin{equation}
    \label{Eq: Vminus}
    \langle \mathcal{V}^- f, f'\rangle_{\partial \mcM} \doteq \mathsf{V}^- (f' \otimes f), \quad \forall f,f' \in C^\infty_0(\partial \mcM).
\end{equation}
The single boundary layer operator also admits a distributional extension, still denoted by $\mathcal{V}^-$, which can be expressed in terms of the operator $\mathcal{G}^-_{\mathrm{Ext}}$, namely, 
\begin{equation}
    \label{Eq: single boundary layer operator}
    \mathcal{V}^- \doteq \iota_{\mcM'}^* \circ \mathcal{G}^-_{\mathrm{Ext}}: \mathcal{D}'_{\mathrm{pc}}(\partial \mcM) \to \mathcal{D}'_{\mathrm{pc}}(\partial \mcM). 
\end{equation}
The target space is again $\mathcal{D}'_{\mathrm{pc}}(\partial \mcM)$ since the pullback by $\iota_{\mcM'}^*$ preserve the past compact support.   

\begin{propd}\label{Prop: Invertibility of V}
The operator $\mathcal{V}^-$ defined by Equation \eqref{Eq: Vminus} is invertible on $\operatorname{Ran}[\iota_{\mcM'}^* \circ  \mathcal{G}^-]$ where $\mathcal{G}^-$ is the retarded Green operator on the ambient spacetimes $(\mcM', g')$.
\end{propd}

\begin{proof}
We show that $\mathcal{V}^-$ is injective. Given $f\in C^\infty_{\mathrm{pc}}(\partial\mcM)$ and recalling Equation \eqref{Eq: Single Boundary Layer}, assume that 
\begin{equation}
    \label{Eq: assumption 1}
    \mathcal{V}^-(f)=\iota^*_{\mcM'} \circ \mathcal{G}^-_{\mathrm{Ext}}(f)=\iota^*_{\mcM'} \circ \mathcal{G}^-(f\delta_{\partial\mcM})=0.
\end{equation}
Let $u\doteq\mathcal G^-(f\delta_{\partial\mcM})$, and denote by
\begin{equation*}
u_+ \doteq u \vert_{\mcM} = j^*_{+} u,
\qquad
u_{-}\doteq
u \vert_{\mcM'\setminus\mcM} = j^*_{-} u,
\end{equation*}
its restrictions to the two sides of $\partial\mcM$, where $j_+: \mcM \hookrightarrow \mcM'$, while $j_-: \mcM' \setminus \mathring{\mcM} \hookrightarrow \mcM'$. Furthermore, by Equation \eqref{Eq: assumption 1}, it holds that $u_\pm \vert_{\partial \mcM} = \iota_{\mcM'}^* u = 0$.
In addition, since $\mathcal{G}^-$ is an inverse of the Klein-Gordon operator $P$ and $\mathrm{supp}(f\delta_{\partial\mcM})\subset\partial\mcM$, $Pu_\pm =0$. Since $u_{\pm}$ are solutions of the Klein-Gordon equation abiding by Dirichlet boundary conditions, the uniqueness argument in the proof of Theorem \ref{Thm: variational Dirichlet problem} entails that $u_{\pm}=0$. Hence $\mathcal{G}^-_{\mathrm{Ext}}(f)=0$, which, applying $P$, yields $f=0$. 
	
	\vskip .2cm
	
	\noindent To show that $\mathcal{V}^-$ is surjective on $\operatorname{Ran}[\iota_\mcM^* \circ \mathcal{G}^-]$ we split the proof into two parts:
	\begin{enumerate}
		\item Let $\mathbb{P}^\infty_{\mathrm{pc}}(\partial\mcM)\subset C^\infty_{\mathrm{pc}}(\partial\mcM)$ be the collection of all smooth, past compact functions on $\partial\mcM$ which are growing in time at most as a polynomial, together with all time derivatives. Let $\mathcal{L}(f)(s)$, $f\in\mathbb{P}^\infty_{\mathrm{pc}}(\partial\mcM)\subset C^\infty_{\mathrm{pc}}(\partial\mcM)$, denote its Laplace transform in time where, for simplicity, we suppress the dependence on all other coordinates. Equations \eqref{Eq: Single Boundary Layer} and \eqref{Eq: Vminus} yield
		$$\mathcal{L}(\mathcal{V}^-(f))=\mathcal{L}(\mathcal{V}^-)\mathcal{L}(f),$$
		where $\mathcal{L}(\mathcal{V}^-)=\iota^*_{\partial\Sigma}\left(A_m+s^2\right)^{-1}\mathrm{Ext}_{\partial\Sigma}$. Here $A_m$ is an in Equation \eqref{Eq: Conformal Relation Between Wave Operators}, $\iota^*_{\partial\Sigma}$ is the pull-back to $\partial\Sigma$ recalling that $\partial\mcM\simeq\bR\times\partial\Sigma$, while
		$$\mathrm{Ext}_{\partial\Sigma}:\mathcal{D}^\prime(\partial\Sigma)\to\mathcal{D}^\prime(\Sigma),\quad u\mapsto\mathrm{Ext}_{\partial\Sigma}(u)\doteq u\delta_{\partial\Sigma}.$$
		If one chooses a boundary function $z$ as in Equation \eqref{Eq: Extension}, then $\mathrm{Ext}_{\partial\Sigma}(u)=u\delta(z)$. Observe that, $(A_m+s^2)^{-1}\mathrm{Ext}_{\partial\Sigma}(f)$ is a smooth function on $C^\infty(\widehat{\Sigma}\setminus\partial\Sigma)$ and it is continuous on $\partial\Sigma$. The operator $\mathcal{L}(\mathcal{V}^-)$ is invertible. Since injectivity is inherited from that of $\mathcal{V}^-$ it suffices to prove that, for every $\beta\in C^\infty(\partial\Sigma)$, we can find $\alpha\in C^\infty(\partial\Sigma)$ such that 
		$$\mathcal{L}(\mathcal{V}^-)(\alpha)=\beta.$$
		As in the previous part of the proof, consider on $\Sigma$ and on $\widehat{\Sigma} \setminus\mathring{\Sigma}$, distributions $u_\pm$ solving the elliptic boundary value problems 
		$$(A_m+s^2)u_\pm=0,\quad \iota^*_{\partial\Sigma}u_\pm=\beta.$$
		These equations admit a smooth solution and therefore, setting 
		$$u=\begin{cases}
			u_+  \quad \mathrm{on}\;\Sigma\\
			u_- \quad \mathrm{on} \; \widehat{\Sigma} \setminus \mathring{\Sigma}
			\end{cases} ,
		$$
		it holds that $(A_m+s^2)u=\mathrm{Ext}_{\partial\Sigma}[(\nabla_{\mathsf n} u)]$ where $[\cdot]$ denotes the jump of the argument at $\partial\Sigma$. This entails that $u=(A_m+s^2)^{-1}\mathrm{Ext}_{\partial\Sigma}[(\nabla_{\mathsf n} u)]$ and $\iota^*_{\partial\Sigma}u=\mathcal{L}(\mathcal{V}^-)([(\nabla_{\mathsf n} u)])=\beta$.
	\end{enumerate}
    This concludes the proof. 
\end{proof}

Having established that $\mathcal{V}^-$ is invertible in the retarded sense, we can now give an explicit formula for the correction term in Equation \eqref{Eq: Correction to Propagator}.  

\begin{propd}
\label{Prop: Dirichlet propagator}
In the aforementioned setting, let us denote by 
\begin{equation}
    \label{Eq: def of qf}
    q_f \doteq [(\mathcal{V}^-)^{-1} \iota_{\mcM'}^* \circ \widetilde{\mathcal{G}}^-] (f), \qquad f \in \mathcal{D}(\mathring{\mcM}). 
\end{equation}
It holds that, for any $f \in \mathcal{D}(\mathring{\mcM})$, 
	\begin{equation}
    \label{Eq: dirichlet on ambient spacetime}
		\widetilde{\mathcal{G}}^-_D f= \widetilde{\mathcal{G}}^- f - \mathcal{G}^-_{\mathrm{Ext}} q_f \in \mathcal{D}'(\mcM'),
	\end{equation}
is the ambient retarded Dirichlet Green operator for $P'$ on $(\mcM', g')$. The retarded Dirichlet Green operator on $(\mcM, g)$ is then obtained by setting 
\begin{equation}
\label{Eq: dirichlet propagator on M}
    \mathcal{G}_D^- \doteq j^* \circ \widetilde{\mathcal{G}}^-_D \in \mathcal{D}'(\mathring{\mcM}),
\end{equation}
where $j^*$ is the restriction map.  
\end{propd}

\begin{proof}
We begin by proving that $\mathcal{G}_D^-$ in Equation \eqref{Eq: dirichlet propagator on M} satisfies 
\begin{equation*}
    P \mathcal{G}_D^- = \operatorname{id} \vert_{\mathcal{D}(\mathring{\mcM})}, \quad \text{and} \quad \mathcal{G}_D^- P \vert_{\mathcal{D}(\mathring{\mcM})} = \operatorname{id} \vert_{\mathcal{D}(\mathring{\mcM})},
\end{equation*}
where $P$ is the Klein-Gordon operator on $(\mcM, g)$. For definiteness, we shall explicitly prove the first equation only, the other following suit. To this end, we can conveniently consider the ambient extension of the Dirichlet propagator $\widetilde{\mathcal{G}}_D^-$ and apply the Klein-Gordon operator $P'$ on the right, thus obtaining 
$$P' \widetilde{\mathcal{G}}_D^- f = P' \mathcal{G}^- (ef) - P' \mathcal{G}_{\mathrm{Ext}}^- q_f, \quad \text{for all} \, \,  f \in \mathcal{D}(\mathring{\mcM}).$$ 
Since $P' \mathcal{G}^- = \mathrm{id} \vert_{\mathcal{D}(\mathring{\mcM})}$, it holds that, calling $\tilde{f} \doteq e f \in \mathcal{D}(\mcM')$, 
\begin{equation*}
    P' \widetilde{G}^-_D f = \tilde{f} - \mathrm{Ext} \circ q_f.
\end{equation*}
The extra term on the right hand-side is precisely the source needed to enforce the boundary conditions. Taking now the restriction to $\mathring{\mcM}$, this last contribution vanishes since it is supported at the boundary. Hence, we end up with 
\begin{equation*}
    P \mathcal{G}_D^- f= f, \qquad \text{for all} \, \, f \in \mathcal{D}(\mathring{\mcM}),
\end{equation*}
where we used the fact that $r(\tilde{f}) = f$. 

We now turn to the boundary condition. Using the representation in Equation \eqref{Eq: dirichlet on ambient spacetime}, we compute
\begin{flalign*}
    \iota_{\mcM'}^* \widetilde{\mathcal{G}}_D^- f &= \iota^*_{\mcM'} \mathcal{G}^- (ef) - \iota_{\mcM'}^* \circ \mathcal{G}^-_{\mathrm{Ext}} q_f \\ &= \iota^*_{\mcM'} \mathcal{G}^- (ef) - \mathcal{V}^- [(\mathcal{V}^-)^{-1} \iota_{\mcM'}^* \circ \mathcal{G^-} \circ e] (f) \\ &= \iota^*_{\mcM'} \mathcal{G}^- (ef) - \iota^*_{\mcM'} \mathcal{G}^- (ef) = 0, 
\end{flalign*}
where we used Equation \eqref{Eq: def of qf}, together with the retarded invertibility of $\mathcal{V}^-$. 
\end{proof}

\begin{remark}
In the literature, it is customary to introduce the \textbf{retarded Poisson map}:
\begin{equation}
    \label{Eq: retarded Poisson map}
    \mathcal{P}_D^-: \mathcal{K}_{\partial}^- \subset \mathcal{D}'(\partial \mcM) \to \mathcal{D}'_{\mathrm{pc}}(\mathring{\mcM}), \qquad \mathcal{P}_D^- \doteq j^* \mathcal{G}^-_{\mathrm{Ext}} (\mathcal{V}^-)^{-1},  
\end{equation}
where $$\mathcal{K}_\partial^- \doteq \mathrm{Ran}[\iota_{\mcM'}^* \circ \mathcal{G}^-],$$ $j: \mathring{\mcM} \hookrightarrow \mcM'$, while $\mathcal{G}^-_{\mathrm{Ext}}$ and $\mathcal{V}^-$ are as per Equations \eqref{Eq: Extended Operator} and \eqref{Eq: Vminus}, respectively. Hence, we can recast Equation \eqref{Eq: dirichlet propagator on M} as follows: 
\begin{equation}
    \label{Eq: dirichlet propagator on M 1}
    \mathcal{G}_D^- \doteq \widetilde{\mathcal{G}}^- - \mathcal{P}_D^- \iota^*_{\mcM'} \widetilde{\mathcal{G}}^-. 
\end{equation}
The retarded Poisson operator takes values in $\mathcal D'_{\mathrm{pc}}(\mathring{\mcM})$ due to the retarded support properties of both factors entering its definition. More precisely, let $\varphi \in \mathcal{K}^-_\partial$ and set $\mu \doteq (\mathcal{V}^-)^{-1} \varphi$. Retarded invertibility of $\mathcal{V}^-$ entails that $\mu$ has past compact support. Since $\mathcal{G}^-_{\mathrm{Ext}}$ is retarded, it holds that 
$$\operatorname{supp}(\mathcal{G}^-_{\mathrm{Ext}} \mu) \subset J^+_{\mcM} (\operatorname{supp} \mu).$$
The causal future of a closed past-compact set is again past-compact in a globally hyperbolic spacetime. Finally, restriction by $j^*$ preserves past compactness. 

Note that it is also possible to define a distinguished ambient representative of the retarded Poisson map
\begin{equation}
        \label{Eq: ambient rep of PD}
        \widetilde{\mathcal{P}}_D^-: \mathcal{K}_\partial^- \to \mathcal{D}'_{\mathrm{pc}}(\mcM'), \qquad  \widetilde{\mathcal{P}}_D^- \doteq \mathcal{G}^-_{\mathrm{Ext}} (\mathcal{V}^-)^{-1}:
\end{equation} 
which is constructed from the ambient propagators. 
\end{remark}

It remains to verify that $\mathcal{G}_D^-$ as per Equation \eqref{Eq: dirichlet propagator on M} satisfies the causal support property. One possible approach is to prove, or else assume, a causal compatibility condition for the embedding of $\mcM$ into the ambient spacetime $\mathcal{M}'$. Instead, we shall show that the operator constructed above coincides with the spectral retarded Green operator as per Theorem \ref{Thm: 30 Dappiaggi}. To achieve this goal, it is more convenient to work at the level of distributional kernels.

\begin{remark}
\label{Rmk: distributional kernel of Dirichlet}
A direct consequence of Proposition \ref{Prop: Dirichlet propagator} is that we can associate to the retarded Dirichlet Green operator $\mathcal{G}^-_D : \mathcal{D}(\mathring{\mcM}) \to \mathcal{D}'(\mathring{\mcM})$ a bidistribution 
    \begin{equation*}
        G_D^- \in \mathcal{D}'(\mathring{\mcM} \times \mathring{\mcM}). 
    \end{equation*}
In addition, the ambient Green operator $\widetilde{\mathcal{G}}^-_D$ yields an ambient bidistribution $\widetilde{G}_D^- \in \mathcal{D}'(\mcM' \times \mathring{\mcM})$ such that $\widetilde{G}_D^- \vert_{\mathring{\mcM} \times \mathring{\mcM}} = G_D^-$, namely, it provides a distinguished extension of the interior kernel across the boundary in the first variable. It is therefore possible to regard the retarded Dirichlet propagator as an extendible bidistribution in $\mathcal{D}'_{\mathrm{ext}}(\mcM \times \mathring{\mcM})$.  
\end{remark}

By Theorem \ref{Thm: energy estimate}, since spectral propagators $G_{D,\mathrm{sp}}^\pm$ satisfy the required causal support property, it follows, by a uniqueness argument, that these must coincide with the bi-distribution $G^\pm_D$, explicitly defined by Proposition \ref{Prop: Dirichlet propagator} together with Remark \ref{Rmk: distributional kernel of Dirichlet}. We can thus prove the following lemma.

\begin{lemd}
    The advanced and retarded Dirichlet propagators $G_D^\pm$ as in Proposition \ref{Prop: Dirichlet propagator} and Remark \ref{Rmk: distributional kernel of Dirichlet} coincide with the spectral ones $G^\pm_{D, \mathrm{sp}}$, see Equation \eqref{Eq: Dirichlet spectral propagator}. 
\end{lemd}

\begin{remark}
\label{Rmk: boundary trace}
Henceforth, we shall distinguish the two boundary embeddings
$$
\iota_{\mcM'}:\partial\mcM \to \mcM',
\qquad
\iota_{\mcM}: \partial\mcM \to \mcM.
$$
Accordingly, when the layer-potential solution is regarded as an ambient distribution on $\mcM'$, its boundary trace is denoted by $\iota_{\mcM'}^*$. By contrast, for the spectral Dirichlet solution, which is defined intrinsically on the spacetime with timelike boundary, the boundary condition is encoded by the trace $\iota_{\mcM}^*$, or equivalently by the spatial Sobolev trace $\gamma_0$ associated with the Dirichlet realization of the static operator. Whenever an ambient representative restricts to an intrinsic solution and the relevant traces are defined, these two notations give the same boundary value.
\end{remark}

\begin{proof}
For the sake of brevity, we shall detail the proof of this lemma in the retarded case only, the advanced one being identical barring minor modifications.

\noindent Fix a test function $f \in \mathcal{D}(\mathring{\mcM})$ and denote by $$u_D  \doteq  \mathcal{G}_D^-(f) \in \mathcal{D}'(\mathring{\mcM}) \quad \text{and} \quad u_{D, \mathrm{sp}}  \doteq   \mathcal{G}_{D, \mathrm{sp}}^-(f) \in \mathcal{D}'(\mathring{\mcM}).$$ For the reader's convenience, we recall that both $u_D^-$ and $u_{D, \mathrm{sp}}^-$ are distributional solutions of
\begin{equation*}
    P u_{D} = f = Pu_{D, \mathrm{spec}}, \qquad \text{in} \, \, \mathcal{D}'(\mathring{\mcM}), 
\end{equation*}
with Dirichlet boundary conditions. This is a direct consequence of Proposition \ref{Prop: Dirichlet propagator}, together with the observation that $u_{D, \mathrm{sp}}$ is the solution associated with the Dirichlet self-adjoint realization of $P$. Hence, $\iota_{\mcM'}^* \tilde{u}_D = 0$, while $\iota_{\mcM}^* u_{D, \mathrm{sp}} = 0$, see also Remark \ref{Rmk: boundary trace}. Hence, the difference $w \doteq u_D - u_{D, \mathrm{sp}}$ satisfies 
\begin{equation*}
\begin{cases}
     P w = 0 \qquad \text{in} \, \, \mathcal{D}'(\mathring{\mcM}) \\
     \iota^* w = 0,
\end{cases}
\end{equation*}
where $\iota^*$ is just a shorthand notation for the pullback to the boundary. Let us now choose $T > 0$ such that $\operatorname{supp}(f) \subset \{t > T\}$. Since both  $\mathcal{G}^-_D$ and $\mathcal{G}^-_{D, \mathrm{sp}}$ are retarded, we have that $u_D = 0$ and $u_{D, \mathrm{sp}} = 0$ for $t < T$. This implies that $w = 0$ for $t < T$. By uniqueness of the homogeneous retarded Dirichlet problem for the Klein-Gordon operator on spacetimes with timelike boundary, \textit{cf}., \cite{Ginoux-Murro_2022}, we thus conclude that $w =0$. Therefore, $u_D = u_{D, \mathrm{sp}}$ in $\mathcal{D}'(\mathring{\mcM})$.
\end{proof}

Since the spectral Green operator $\mathcal{G}_{D, \mathrm{sp}}^-$ is already known to satisfy the required causal support estimate thanks to Theorem \ref{Thm: energy estimate}, this identifies $\mathcal{G}_D^-$ as the retarded Dirichlet Green operator. 

\begin{remark}
\label{Rmk: Dirichlet variational construction}
The variational construction established in Theorem \ref{Thm: variational Dirichlet problem} yields the existence and uniqueness of a retarded Dirichlet Green operator, which we denote by $$\mathcal G_{D,\mathrm{var}}^-: D(\mcM)\to C^\infty(\mcM).$$ On $\mathcal{D}(\mathring{\mcM})$, uniqueness of the retarded Dirichlet problem implies that $\mathcal G_{D,\mathrm{var}}^-$ coincides with the Dirichlet Green operator previously constructed through the distinguished ambient representative, see Equation \eqref{Eq: dirichlet propagator on M}. We shall therefore denote both operators simply by ${\mathcal G}_D^-$. In particular, the Dirichlet condition may be written intrinsically as
\begin{equation*}
\gamma_0\mathcal G_D^-f=0,
\end{equation*}
while the distinguished ambient representative $\widetilde{\mathcal G}_D^-f$ will only be retained when its normal trace $\gamma_1\widetilde{\mathcal G}_D^-f$ is required.
\end{remark}

We postpone the analysis of the singular structure of the Dirichlet propagators to Section \ref{Sec: Wavefront Set of the Propagators} and we now turn to the construction of Robin propagators. 

\subsubsection{Advanced and retarded Robin propagators: an alternative construction.}
\label{Sec: adv and ret Robin propagators} In this section, we address the construction of the advanced and retarded Robin Green operators. As in Section \ref{Sec: adv and ret Dirichlet propagators}, several approaches are available. One possibility is to construct the propagators by spectral methods and subsequently establish their causal support properties through suitable energy estimates, as discussed in Section \ref{Sec: Formulation of the problem} and in \cite{Dappiaggi-Drago_2019}. We do not reproduce the argument here, since it differs from the Dirichlet case only in minor respects, most notably in the introduction of a modified energy functional accounting for the Robin boundary contribution, \textit{cf.}, also the proof of Theorem \ref{Thm: variational Robin}. Instead, we seek to characterize the Robin Green operators in terms of their Dirichlet counterparts by identifying explicitly the corresponding Robin correction term. To this end, we combine a direct variational construction with boundary layer operators defined on suitably chosen domains.

Naively, one might be tempted to proceed as in Section \ref{Sec: explicit construction of Dirichlet propagators} and construct the Robin Green operators from the distinguished ambient representatives on $(\mcM',g')$. This direct approach, however, requires additional care in the treatment of the Robin boundary condition. For clarity and definiteness, we restrict attention to the retarded Robin Green operator, denoted by $\mathcal{G}_\kappa^-$. In the same spirit of Section \ref{Sec: adv and ret Dirichlet propagators}, define the following boundary layer operators
\begin{flalign*}
    \mathcal{V}^- &\doteq \gamma_0 \mathcal{G}^-_{\mathrm{Ext}}, \qquad \gamma_0 \tilde{u} \doteq (\iota_{\mcM'}^* \tilde{u}), \, \tilde{u} \in \mathcal{D}'(\mcM') \\
    \mathcal{N}^- &\doteq \gamma_1 \mathcal{G}^-_{\mathrm{Ext}}, \qquad \gamma_1 \tilde{u} \doteq \iota_{\mcM'}^* (\nabla_{\mathsf n} \tilde{u}), \,  \, \tilde{u} \in \mathcal{D}'(\mcM'),
\end{flalign*}
where $\mathcal{G}^-_{\mathrm{Ext}}$ is as per Equation \eqref{Eq: extension of propagator} and let
\begin{equation}
    \label{Eq: Bkappa}
    \mathcal{B}_\kappa \tilde{u} = \gamma_1 \tilde{u} + \kappa \gamma_0 \tilde{u} = \nabla_\mathsf{n} \tilde{u} \vert_{\partial \mcM} + \kappa \tilde{u} \vert_{\partial \mcM}, \qquad \kappa \le 0, 
\end{equation}
be the first-order operator encoding Robin boundary conditions. Here $\mathsf{n}$ is the inward-pointing unit normal to $\partial \mcM$. The \textbf{retarded Robin single-layer boundary operator} is formally given by
\begin{equation}
    \label{Eq: Robin single layer boundary operator}
    \mathcal{T}_\kappa^- \doteq \mathcal{B}_\kappa \mathcal{G}^-_{\mathrm{Ext}} = \mathcal{N}^- + \kappa \mathcal{V}^-.
\end{equation}
Assuming for the moment that this operator can be inverted on a suitable domain, we make the following ansatz on the form of the retarded Robin Green operator
\begin{equation}
    \label{Eq: ansatz form of retarded Robin green operator}
    \mathcal{G}_\kappa^-f \doteq j^* \left[ \widetilde{\mathcal{G}}^- - \mathcal{G}^-_{\mathrm{Ext}} (\mathcal{T}_\kappa^-)^{-1} \mathcal{B}_\kappa \widetilde{\mathcal{G}}^- \right] (f),
\end{equation}
for any $f \in \mathcal{D}(\mathring{\mcM})$, where $\widetilde{\mathcal{G}}^-$ is the retarded Green operator for the Klein-Gordon operator on the ambient spacetime. By direct inspection, it holds that $P \mathcal{G}_\kappa^- = \mathcal{G}^-_\kappa P = \mathrm{id}$ on $\mathcal{D}(\mathring{\mcM})$ and the correction term in Equation \eqref{Eq: ansatz form of retarded Robin green operator} is built precisely to enforce Robin boundary conditions. The causal support property also follows directly from the explicit formula.

The main difficulty of this approach is the construction of a retarded inverse for the Robin boundary-layer operator $\mathcal{T}_\kappa^-$ appearing in Equation \eqref{Eq: Robin single layer boundary operator}. More precisely, one would first have to identify suitable Sobolev trace spaces on the timelike boundary for which $\mathcal{T}_\kappa^-$ is continuous, and then prove that it is bijective, or at least invertible on the relevant causal subspace. The essential obstruction lies in excluding a non-trivial kernel and establishing that the inverse preserves retarded support. One would subsequently have to extend both the operator and its inverse to distributional boundary data while retaining the required mapping and support properties. Since this analysis would require a separate and technically substantial boundary-operator theory, while providing no advantage for the present purposes, we do not pursue it here and instead adopt a direct variational construction.

\begin{theorem}
\label{Thm: variational Robin}
Let $(\mcM, g)$ be an admissible spacetime as per Definition \ref{Def: Standard Static Spacetime}. 
Let $P$ be the Klein-Gordon operator in Equation \eqref{Eq: KG equation curved} and let $\mathcal{B}_\kappa$ be the operator encoding Robin boundary conditions as per Equation \eqref{Eq: Bkappa}. For every $f \in \mathcal{D}(\mathring{\mcM})$, there exists a unique smooth solution $u \in C^\infty(\mcM)$ to the retarded Cauchy problem 
    \begin{equation}
    \label{Eq: retarded Robin problem}
        \begin{cases}
            Pu = f, \\
            \mathcal{B}_\kappa u = 0,
        \end{cases} \qquad \operatorname{supp}(u) \subset J^+_\mcM (\operatorname{supp}(f)).
    \end{equation}
Furthermore, the map 
\begin{equation*}
    \mathcal{G}_\kappa^-: \mathcal{D}(\mathring{\mcM}) \to C^\infty(\mcM), \qquad \mathcal{G}_\kappa^- f \doteq u,
\end{equation*}
is continuous and satisfies 
\begin{equation*}
    P \mathcal{G}_\kappa^- f = \mathcal{G}_\kappa^- P f = f, \qquad \operatorname{supp}(\mathcal{G}_\kappa^- f) \subset J^+_{\mcM}(\operatorname{supp} f),
\end{equation*}
for every $f \in \mathcal{D}(\mathring{\mcM})$. Hence, $\mathcal{G}_\kappa^-$ is the retarded Robin Green operator.
\end{theorem}

\begin{proof}
For the sake of readability, the proof will be divided into several steps. 

\noindent \textbf{Step 1: Existence and Uniqueness}. Fix $f \in \mathcal{D}(\mathring{\mcM})$ and choose $t_- \in \mathbb{R}$ such that $\operatorname{supp}(f) \subset \{t > t_-\}$. For $T > t_-$, consider 
\begin{equation}
\label{Eq: strong form eq Robin}
    \begin{cases}
        P u = f, \qquad \text{on} \, \, (t_-, T) \times \Sigma, \\
        \mathcal{B}_\kappa u = 0 \qquad \text{on} \, \, (t_-, T) \times \partial \Sigma, \\
        u \vert_{t=t_-} = 0, \, \, \partial_t u \vert_{t=t_-} = 0, 
    \end{cases}
\end{equation}
where $(\cdot) \vert_{t=t_-}$ denotes the pullback to the initial time hypersurface $\{t_-\} \times \Sigma$. We define the energy spaces 
\begin{equation}
    \label{Eq: energy spaces}
    H \doteq L^2(\Sigma, \beta^{-\frac12} d\mu_h) \quad \text{and} \quad V \doteq H^1(\Sigma, \beta^{-\frac12} d\mu_h), 
\end{equation}
with $V \hookrightarrow H \hookrightarrow V'$. Since, per hypothesis, $\beta, \beta^{-1} \in C^{\infty}(\Sigma; (0, \infty))$, then the $H$-norm is equivalent to the standard norm on $L^2(\Sigma, d\mu_h)$. On $V$, we introduce the Robin quadratic form
\begin{equation}
    \label{Eq: Robin quadratic form}
    a_\kappa[v,w] \doteq \int_{\Sigma} \beta^{\frac12} (\langle \nabla_h v, \nabla_h \overline{w} \rangle_h + m^2 v \overline{w}) \, d\mu_h - \kappa \int_{\partial \Sigma} \beta^{\frac12} \gamma_0 v \overline{\gamma_0 w} \, d\sigma_h,
\end{equation}
where $d\sigma_h$ is the volume element obtained from the metric $h_{\partial} \doteq h \vert_{T^* \partial \Sigma}$, while 
\begin{equation*}
    \gamma_0: H^1(\Sigma, \beta^{-\frac12} d\mu_h) \to H^{\frac12}(\partial \Sigma, \beta^{-\frac12} d\sigma_h)
\end{equation*}
is the (continuous) Dirichlet trace map, see \cite{Dappiaggi-Drago_2019}. The trace theorem generalized to the Riemannian setting, together with the boundedness of $\beta$, entail that $a_k$ is continuous on $V \times V$. Moreover, $\kappa \le 0$ implies $a_\kappa[v,v] \ge 0$ and $$a_\kappa[v,v] + ||v||^2_H \ge c ||v||^2_{H^1} \qquad \text{for some} \, \, c > 0,$$
where $||\cdot||_H$ is the norm induced by the inner product on $H$. The weak form of Equation \eqref{Eq: strong form eq Robin} is 
\begin{equation}
    \label{Eq: weak form eq Robin}
    (\partial_t^2 u(t), v)_H + a_\kappa[u(t), v] = (\beta f(t), v)_H, \qquad v \in V.
\end{equation}
As in the Dirichlet case, the standard variational theory for second-order hyperbolic evolution equations associated with continuous forms satisfying a G\aa rding inequality  \cite[Ch.~2]{Lions1972} yields existence of an energy solution to the Robin initial-value problem 
\begin{equation}
    \label{Eq: energy solution}
    u \in C^0([t_-, T]; V) \cap C^1([t_-, T]; H), \quad \partial_t^2 u \in L^2([t_-, T]; V').
\end{equation}

To assess uniqueness, define the Robin energy functional 
\begin{flalign}
    \label{Eq: robin energy}
    \notag
    E_\kappa [u](t) &\doteq \frac12 \int_\Sigma \left[ \beta^{-\frac12} |\partial_t u|^2 + \beta^{\frac12} (|\nabla_h u|^2_h + m^2 |u|^2)\right] \, d\mu_h - \frac12 \kappa \int_{\partial \Sigma} \beta^{\frac12} |\gamma_0 u|^2 \, d\sigma_h \\ & = \frac12 ||\partial_t u(t) ||^2_H + \frac12 a_\kappa[u(t), u(t)].
\end{flalign}
It can be easily seen that 
\begin{equation}
\label{Eq: time derivative of robin energy}
    \frac{d}{dt} E_\kappa[u](t) = \mathfrak{Re} \int_{\Sigma} \beta^{\frac12} f \partial_t \overline{u} \, d\mu_h = \mathfrak{Re} (F(t), \partial_t u(t))_H,  
\end{equation}
where $F(t) \doteq \beta f(t)$. We now introduce the modified energy 
\begin{equation}
    \label{Eq: modified robin energy}
    \mathcal{E}[u](t) \doteq E_\kappa[u](t) + \frac{1}{2} ||u(t)||^2_H. 
\end{equation}
Under the assumptions that $\beta, \beta^{-1}$ and $\kappa$ are bounded and due to the continuity of the the trace map $\gamma_0$, there exist constants $c_0, C_0 > 0$ such that 
\begin{equation}
\label{Eq: norm estimate 1}
    c_0\left(||\partial_t u(t)||^2_H + ||u(t)||^2_{H^1} \right) \le \mathcal{E}[u](t), 
\end{equation}
and 
\begin{equation}
\label{Eq: norm estimate 2}
    \mathcal{E}[u](t) \le C_0 \left( ||\partial_t u(t)||^2_H + ||u(t)||^2_{H^1} \right).
\end{equation}
Differentiating Equation \eqref{Eq: modified robin energy} and using Equation \eqref{Eq: time derivative of robin energy}, we have that 
\begin{equation*}
    \frac{d}{dt} \mathcal{E}[u](t) \le \frac12 ||F(t)||^2_H + ||\partial_t u(t) ||^2_H + \frac12 ||u(t)||^2_H \le 2 \mathcal{E}[u](t) + \frac12 ||F(t)||^2_H. 
\end{equation*}
For $t \in [t_-, T]$, Gr\"onwall's inequality yields
\begin{equation*}
    \mathcal{E}[u](t) \le e^{2(t-t_-)} \left[ \mathcal{E}[u](t_-) + \frac12 \int_{t_-}^t e^{-2(s-t_-)} ||F(s)||^2_H \, ds\right]. 
\end{equation*}
In particular, by Equations \eqref{Eq: norm estimate 1} and \eqref{Eq: norm estimate 2}, we conclude that 
\begin{equation*}
    \sup_{t \in [t_-, T]} \left( ||u(t)||^2_{H^1} + || \partial_t u(t)||^2_H \right) \le C_T \left( ||u(t_-)||^2_{H^1} + ||\partial_t u(t_-)||^2_H + \int_{t_-}^T ||\beta f(s)||^2_H \, ds \right). 
\end{equation*}
Since for the retarded problem the initial data vanish, we have that 
\begin{equation}
\label{Eq: Gronwall estimate}
    \sup_{t \in [t_-, T]} \left( ||u(t)||^2_{H^1} + || \partial_t u(t)||^2_H \right) \le C_T \int_{t_-}^T ||\beta f(s)||^2_H \, ds. 
\end{equation}
In addition, for $f=0$ and vanishing initial data, we have that $E_\kappa[u](t) = 0$ and, thus, $\partial_t u = 0$. This, combined with that fact that $u(t_-) = 0$, implies that $u=0$. We have thus proved uniqueness of the solution to the retarded Cauchy problem, see \cite[App.~A]{Fournodavlos2023}. 

\noindent \textbf{Step 2: Smoothness}. Since $f\in\mathcal{D}(\mathring{\mcM})$, it vanishes in a neighbourhood of the timelike boundary and, by the choice of $t_-$, in a neighbourhood of the initial hypersurface. Hence the vanishing initial and boundary data satisfy the compatibility conditions at
\begin{equation*}
\{t=t_-\}\times\partial\Sigma
\end{equation*}
to every order. Let $A_\kappa$ denote the spatial Robin realization associated with the quadratic form $a_\kappa$. Since the spacetime is standard static and $\kappa$ is independent of time, the Robin boundary operator commutes with $\partial_t$. Thus, formally,
\begin{equation*}
\mathcal B_\kappa(\partial_t^k u) = \partial_t^k(\mathcal B_\kappa u) = 0,
\end{equation*}
for every $k\in\mathbb N_0$, where $\mathcal{B}_\kappa(\cdot) \doteq (\partial_\mathsf n + \kappa) (\cdot) \vert_{\partial \mcM}$ denotes the Robin operator. The corresponding higher-order energy estimates can be justified at the level of the Galerkin approximations for finite $N \in \mathbb{N}$ and then by taking the limit as $N \to \infty$. In this construction one may use, as a time-independent Galerkin basis for the form domain $H^1(\Sigma)$, the eigenfunctions of the Neumann Laplacian. The Robin boundary condition itself is instead encoded by the quadratic form $a_\kappa$ and is recovered in the limiting variational solution. The evolution equation can then be written, for every $k\in\mathbb N_0$, as
\begin{equation*}
A_\kappa\partial_t^k u
= \partial_t^k(\beta^\frac12 f) + \partial_t^{k+2}u.
\end{equation*}
Elliptic regularity for the spatial Robin problem therefore yields, schematically,
\begin{equation*}
|\partial_t^k u(t)|_{H^{s+2}(\Sigma)}
\leq C_s\left(||A_\kappa\partial_t^k u(t)||_{H^s(\Sigma)} + ||\partial_t^k u(t)||_{L^2(\Sigma)}\right),
\end{equation*}
for functions satisfying the homogeneous Robin boundary condition. Combining this estimate with the higher-order energy estimates and iterating in $k$ and $s$ gives arbitrarily high regularity in both time and space. Consequently,
\begin{equation*}
u\in C^\infty([t_-,T]\times\Sigma).
\end{equation*}
The bounded-geometry hypotheses provide the uniform Sobolev, trace and elliptic estimates required in this bootstrap argument, see \cite{GrosseSchneider2013}. By an analogous argument to the one detailed in Step 2 of the proof of Theorem \ref{Thm: variational Dirichlet problem}, the solution can then be extended to yield
\begin{equation*}
u\in C^\infty(\mcM).
\end{equation*}

\noindent \textbf{Step 3: Causal support property}. In order to prove the retarded support property, we rely on suitable energy estimates. In the same spirit of Theorem \ref{Thm: energy estimate}, we fix $f \in \mathcal{D}(\mathring{\mcM})$ and an initial hypersurface $\Sigma_{t_-}$, with $t_- \in \mathbb{R}$ such that $f =0$ on $\{t \le t_-\}$. Let  $u \in C^\infty(\mcM)$ be a smooth solution to $Pu = f$ on $\mathring{\mcM}$, with vanishing initial data $u|_{t=t_-} = 0, \, \partial_t u|_{t=t_-} = 0.$ Let $p = (t_p,x_p) \notin J^+_\mcM(\mathrm{supp}f)$ and define
\begin{equation*}
    D_s \doteq J^-_\mcM(p) \cap \{t_- \le t \le s\}, \quad t_- \le s \le t_p.
 \end{equation*}
To justify the subsequent application of Stokes' theorem in the case of a non-compact Cauchy surface, observe that the domain $D_s$ is nevertheless compact. Indeed, let
\begin{equation}
K_p \doteq J^-_\mcM(p) \cap \Sigma_{t_-}.
\end{equation}
Since $\Sigma_{t_-}$ is a Cauchy hypersurface and $\mcM$ is a globally hyperbolic spacetime with timelike boundary, $K_p$ is compact. Moreover, if $q \in D_s$, any past-directed inextensible causal curve through $q$ intersects $\Sigma_{t_-}$ at a point $r \in K_p$. Hence $r \le q \le p$, and therefore
\begin{equation}
D_s \subset J^+_\mcM(K_p) \cap J^-_\mcM(p).
\end{equation}
The set on the right-hand side is compact by global hyperbolicity. Since $D_s$ is closed, it follows that $D_s$ is compact. In particular, no additional contribution from spatial infinity arises when applying Stokes' theorem to $D_s$.

The boundary of $D_s$ decomposes as
\begin{equation}
 \label{Eq: boundary Ds Robin}
    \partial D_s = \Omega_s \cup \Omega_{t_-} \cup B_s \cup N_s,
\end{equation}
where the notation adopted is the same as in the proof of Theorem \ref{Thm: energy estimate}. In the domain $D_s$, since $D_s \cap \operatorname{supp} f = \emptyset$, $u$ solves the homogeneous Klein-Gordon equation with Robin boundary conditions, \textit{i.e.}, 
$$
Pu = 0, \quad \mathcal{B}_\kappa u = 0, \quad \kappa \le 0.
$$ 
We define the \emph{bulk energy}
\begin{equation}
\label{Eq: bulk energy Robin}
     E(s) \doteq \int_{\Omega_s} e(u)\, d\mu_h, \quad 
     e(u) \doteq \frac{1}{2}\left(\beta^{-\frac12} |\partial_t u|^2 + \beta^{\frac12} (|\nabla_h u|_h^2 + m^2 |u|^2)\right),
\end{equation}
where $|\cdot|_h^2 \doteq \langle \cdot, \cdot \rangle_h$ denotes the Riemannian pairing on $(\Sigma, h)$. Let $T_{\mu\nu}[u]$ be the stress-energy tensor of a free scalar field and $J^\mu \doteq T^\mu{}_\nu X^\nu$ with $X \doteq \partial_t$. As before, it holds that $\nabla_\mu J^\mu = 0$. Applying now Stokes' theorem over $D_s$, we obtain
\begin{equation}
\label{Eq: flux Robin}
   \int_{\Omega_s} J \cdot n_s \, d\mu_h
    + \int_{\Omega_{t_-}} J \cdot n_{t_-} \, d\mu_h
    + \int_{B_s} J \cdot \mathsf{n} \, dS_{B_s}
     + \int_{N_s} J \cdot L \, dS_{N_s}
     = 0,
\end{equation}
where $\mathsf{n}$ is the inward-pointing $h$-unit normal and the orientation of $L$ is chosen so that the flux is non-negative. The spacelike contributions over $\Omega_r$ with $r \in \{s, t_-\}$ yield
$$
 \int_{\Omega_s} J \cdot n_s \, d\mu_h = E(s), \qquad \int_{\Omega_{t_-}} J \cdot n_{t_-} \, d\mu_h = -E(t_-),
$$
respectively, where $E(r)$ is the bulk energy as per Equation \eqref{Eq: energy functional} for $r \in \{s, t_-\}$. 

On $B_s$, which lies on the timelike boundary, the Robin boundary condition gives $\partial_{\mathsf{n}}u=-\kappa\gamma_0u$. Hence, recalling that the energy current is real-valued, one obtains
\begin{equation}
J\cdot\mathsf{n} = \mathfrak{Re}\left((\partial_{\mathsf{n}}u)\partial_t\overline{\gamma_0 u}\right) \
= -\kappa \, \mathfrak{Re}\left(\gamma_0u,\partial_t\overline{\gamma_0u}\right)
= -\frac{1}{2}\kappa \,\partial_t|\gamma_0u|^2.
\end{equation}
Since the underlying spacetime is standard static as per Definition \ref{Def: Standard Static Spacetime}, the metric induced on the timelike boundary is $\beta dt^2 - h_\partial$, and, consequently, the metric-induced volume element reads 
\begin{equation}
dS_{B_s}=\beta^{\frac12} \, dt \, d\sigma_h.
\end{equation}
We now describe more explicitly the geometry of $B_s$. For every $x\in\Gamma_{t_-}$, define
\begin{equation}
\tau_p(x)\doteq \sup\left\{t\in[t_-,t_p] \, | \, (t,x)\in J^-_\mcM(p)\right\}.
\end{equation}
Since $J^-_\mcM(p)$ is closed and each curve $t\mapsto(t,x)$ is timelike, the intersection of such a curve with $J^-_\mcM(p)$ is a closed past interval. Hence $\tau_p(x)$ is attained and
\begin{equation*}
(t,x)\in J^-_\mcM(p)
\quad\Longleftrightarrow\quad
t\le\tau_p(x).
\end{equation*}
In particular,
\begin{equation}
\Gamma_s=\{x\in\Gamma_{t_-}\; \vert \; \tau_p(x)\ge s\},
\end{equation}
and $B_s$ may be written as
\begin{equation}
B_s=
\left\{(t,x) \; \vert \; x\in\Gamma_{t_-},\;
t_-\le t\le\min\{s,\tau_p(x)\}\right\}.
\end{equation}
Therefore, using that both $\beta$ and $\kappa$ are independent of $t$, the boundary contribution can be evaluated by integrating along the time fibres, namely, 
\begin{equation}
\begin{split}
\int_{B_s}J\cdot\mathsf{n} \,dS_{B_s}
&=
-\frac{1}{2}
\int_{\Gamma_{t_-}}
\int_{t_-}^{\min\{s,\tau_p(x)\}}
\kappa\beta^{\frac12}
\partial_t|\gamma_0u(t,x)|^2
\,dt\,d\sigma_h(x).
\end{split}
\end{equation}
Splitting $\Gamma_{t_-}$ as
\begin{equation}
\Gamma_{t_-}
=
\Gamma_s
\cup
\big(\Gamma_{t_-}\setminus\Gamma_s\big),
\end{equation}
we obtain
\begin{equation}
\label{Eq: Robin boundary term}
\begin{split}
\int_{B_s}J\cdot\mathsf{n}\,dS_{B_s}
&=
-\frac{1}{2}
\left[
\int_{\Gamma_s}
\kappa\beta^{\frac12}
|\gamma_0u(s)|^2\,d\sigma_h
-
\int_{\Gamma_{t_-}}
\kappa\beta^{\frac12}
|\gamma_0u(t_-)|^2\,d\sigma_h
\right]
+\mathcal Q_\kappa(s),
\end{split}
\end{equation}
where
\begin{equation}
\label{Eq: Q kappa}
\mathcal Q_\kappa(s)
\doteq
-\frac{1}{2}
\int_{\Gamma_{t_-}\setminus\Gamma_s}
\kappa\beta^{\frac12}
|\gamma_0u(\tau_p(x),x)|^2\,d\sigma_h(x).
\end{equation}
The term $\mathcal Q_\kappa(s)$ accounts for those time fibres of $B_s$ which intersect the null boundary $N_s$ before reaching the hypersurface $\Sigma_s$. Since $\kappa\le0$ per assumption, it follows immediately that
\begin{equation}
\mathcal Q_\kappa(s)\ge0.
\end{equation}

On the null boundary $N_s$, the same computation as in the Dirichlet case gives
\begin{equation}
\int_{N_s}J\cdot L\,dS_{N_s}\ge0.
\end{equation}
Notice that this term is distinct from $\mathcal Q_\kappa(s)$: the former is the flux of the bulk stress-energy current through $N_s$, whereas the latter arises as an endpoint contribution when the Robin flux is integrated along the timelike boundary $B_s$.

Combining the spacelike, timelike and null contributions in Equation \eqref{Eq: flux Robin}, we obtain
\begin{equation}
\label{Eq: modified energy identity Robin}
E_\kappa(s)
+\mathcal Q_\kappa(s)
+\int_{N_s}J\cdot L \,dS_{N_s}
=
E_\kappa(t_-),
\end{equation}
where
\begin{equation}
E_\kappa(r)
\doteq
E(r)
-\frac{1}{2}
\int_{\Gamma_r}
\kappa\beta^{\frac12}
|\gamma_0u(r)|^2\,d\sigma_h,
\qquad r\in\{t_-,s\}.
\end{equation}
Since both $\mathcal Q_\kappa(s)$ and the flux through $N_s$ are non-negative, Equation \eqref{Eq: modified energy identity Robin} yields
\begin{equation}
E_\kappa(s)\le E_\kappa(t_-).
\end{equation}
The initial data vanish at $t=t_-$, hence
$E_\kappa(t_-)=0.$ On the other hand, since $\kappa\le0$, the boundary contribution entering the definition of $E_\kappa(s)$ is non-negative, and therefore
\begin{equation}
0\le E(s)\le E_\kappa(s).
\end{equation}
Consequently, combining the above inqualities, we have 
\begin{equation}
E(s)=E_\kappa(s)=0
\end{equation}
for every $s\in[t_-,t_p]$. In particular, $\partial_tu=0$ on every $\Omega_s$. Since, for every point of $D_s$, the corresponding integral curve of $\partial_t$ remains in $D_s$ down to $\Sigma_{t_-}$, and since $u|*{t=t_-}=0$, it follows that $u=0$ throughout $D_s$. In particular, by continuity as $s \to t_p$, one concludes $u(p)=0$. Since the point $p$ was chosen arbitrarily, we conclude that
\begin{equation*}
    \operatorname{supp} u \subset J^+_\mcM(\operatorname{supp} f). 
\end{equation*}

\noindent \textbf{Step 4: Retarded Green operator}. Set $\mathcal{G}_\kappa^- f \doteq u$ for $f \in \mathcal{D}(\mathring{\mcM})$. Then, 
\begin{equation*}
    P \mathcal{G}_\kappa^- f = f, \quad \mathcal{B}_\kappa \mathcal{G}^-_\kappa f = 0, \quad \operatorname{supp}(\mathcal{G}_\kappa^- f) \subset J^+_\mcM (\operatorname{supp} f). 
\end{equation*}
It remains to verify that $\mathcal{G}_\kappa^- P f = f$. To this end, let $f \in \mathcal{D}(\mathring{\mcM})$. Since $f$ vanishes near the boundary, it automatically satisfies Robin boundary conditions, that is, $\mathcal{B}_\kappa f = 0$. Choose $t_- \in \mathbb{R}$ such that $\operatorname{supp} f \cap \{t=t_-\} = \emptyset$ and observe that, both $\mathcal{G}_\kappa^- P f$ and $f$ solve $$Pu = P f, \quad \mathcal{B}_\kappa u = 0,$$ with vanishing initial data at $t=t_-$. Uniqueness of the solution then gives $\mathcal{G}_\kappa^- P f = f$, which is precisely the identity we were seeking. 

Finally, combining the higher order energy estimates with finite propagation speed and local regularity up to the boundary, one obtains that 
\begin{equation*}
    \mathcal{G}_\kappa^-: \mathcal{D}(\mathring{\mcM}) \to C^\infty(\mcM)
\end{equation*}
is continuous with respect to the standard LF topology on $\mathcal{D}(\mathring{\mcM})$ and the Fréchet topology on $C^\infty(\mcM)$, \textit{cf}., \cite{GrosseSchneider2013}. This concludes the proof. 
\end{proof}

Having established the existence and uniqueness of smooth solutions to the retarded Robin problem \eqref{Eq: retarded Robin problem}, we now characterize the correction term relating the Robin and Dirichlet Green operators. Fix $f\in\mathcal D(\mathring{\mcM})$ and set
\begin{equation*}
u_\kappa\doteq\mathcal G_\kappa^-f,
\qquad
u_D\doteq\mathcal G_D^-f,
\end{equation*}
where $\mathcal G_D^-$ is the Dirichlet Green operator introduced in Equation \eqref{Eq: dirichlet propagator on M}. Its distinguished ambient representative will be denoted by $\widetilde{\mathcal G}_D^-$, so that its normal trace $\gamma_1\widetilde{\mathcal G}_D^-f$ is well-defined, see also Remark \ref{Rmk: Dirichlet variational construction}.
We can thus define the correction operator by
\begin{equation*}
\mathcal C_\kappa^-
\doteq
\mathcal G_\kappa^--\mathcal G_D^-.
\end{equation*}
Since both Green operators are right inverses of the same Klein-Gordon operator, while $$\gamma_0 u_D=0 \quad \text{and} \quad \mathcal B_\kappa u_\kappa=0,$$ the function $\mathcal C_\kappa^-f$ is characterized as the unique past-compact solution of
\begin{equation}
\label{Eq: equation for the correction term}
\begin{cases}
P\mathcal C_\kappa^-f=0,\\
\mathcal B_\kappa\mathcal C_\kappa^-f
=
-\gamma_1\widetilde{\mathcal G}_D^-f,
\end{cases} \qquad \operatorname{supp}(\mathcal C_\kappa^-f)
\subset
J^+_\mcM(\operatorname{supp}f).
\end{equation}
For the sake of notational brevity, we denote $
\operatorname{Ran}[\gamma_1\widetilde{\mathcal{G}}_D^-]$ by $\mathfrak{R}_D^-$, and observe that $\mathfrak{R}_D^- \subset C^\infty_{\mathrm{pc}}(\partial\mcM)$. On this range, define the retarded Robin Poisson operator
\begin{equation}
\label{Eq: retarded Robin Poisson operator}
\mathcal P_\kappa^-:
\mathfrak{R}_D^-
\longrightarrow
C^\infty_{\mathrm{pc}}(\mcM)
\end{equation}
by assigning to $\psi\in \mathfrak{R}_D^-$ the unique past-compact solution $v=\mathcal P_\kappa^-\psi$ of
\begin{equation*}
\begin{cases}
Pv=0,\\
\mathcal B_\kappa v=\psi.
\end{cases}
\end{equation*}
The operator is well defined on $\mathfrak{R}_D^-$ by existence and uniqueness of the corresponding retarded homogeneous problem. Equation \eqref{Eq: equation for the correction term} then yields
\begin{equation}
\label{Eq: Robin propagators on M}
\mathcal G_\kappa^- =
\mathcal G_D^- - \mathcal P_\kappa^-
\gamma_1\widetilde{\mathcal G}_D^-.
\end{equation}
The same correction may be expressed through a retarded Dirichlet Poisson operator. Let
\begin{equation*}
\mathfrak{T}_\kappa^- \doteq
\operatorname{Ran}[\gamma_0 \mathcal{C}_\kappa^-], 
\end{equation*}
which also coincides with $\operatorname{Ran}[\gamma_0 \mathcal{G}_\kappa^-]$ since $\gamma_0 \widetilde{\mathcal G}_D^-=0$. Define
\begin{equation*}
\mathcal P_D^-:
\mathfrak T_\kappa^-
\longrightarrow
C^\infty_{\mathrm{pc}}(\mcM)
\end{equation*}
by letting $\mathcal P_D^-\varphi$ be the unique past-compact solution of
\begin{equation*}
\begin{cases}
Pv=0,\\
\gamma_0v=\varphi.
\end{cases}
\end{equation*}
The associated \emph{retarded Dirichlet-to-Neumann map} is
\begin{equation*}
\Lambda_D^-
\doteq
\gamma_1 \mathcal P_D^-:
\mathfrak T_\kappa^-
\longrightarrow
C^\infty_{\mathrm{pc}}(\partial\mcM).
\end{equation*}
If
$\varphi
\doteq
\gamma_0\mathcal C_\kappa^-f,$
then
$\mathcal C_\kappa^-f =
\mathcal P_D^-\varphi.$
The Robin condition for
\begin{equation*}
\mathcal G_\kappa^-f
=
\mathcal G_D^-f+\mathcal P_D^-\varphi
\end{equation*}
gives the boundary equation
\begin{equation*}
(\Lambda_D^-+\kappa)\varphi
=
-\gamma_1\widetilde{\mathcal G}_D^-f,
\end{equation*}
where $\kappa$ acts by pointwise multiplication on boundary functions. Consequently, on the naturally occurring range spaces,
\begin{equation}
\label{Eq: Krein correction Robin}
\mathcal C_\kappa^-
=
-
\mathcal P_D^-
(\Lambda_D^-+\kappa)^{-1}
\gamma_1\widetilde{\mathcal G}_D^-.
\end{equation}
The existence of $\mathcal G_\kappa^-$ and $\mathcal G_D^-$ ensures solvability of this boundary equation for data in $\mathfrak R_D^-$. It does not, by itself, imply that $\Lambda_D^-+\kappa$ extends to a topological isomorphism between Sobolev spaces of arbitrary boundary data. Such a statement would require an independent analysis of the mapping, Fredholm and causal-support properties of the retarded Dirichlet-to-Neumann operator.

\subsection{Wavefront Set of the Propagators}\label{Sec: Wavefront Set of the Propagators}
Having established both the existence of the advanced and retarded fundamental solutions for the Klein-Gordon operator $P$ as in Equation \eqref{Eq: KG equation curved} with Robin boundary conditions and their causal structure, we can investigate their wavefront set. Spectral techniques are not best suited for this task and we rely instead on the seminal work by Melrose and Sj\"ostrand \cite{Melrose_1978}. Herein the authors consider a class of geometries which is larger than the one we are interested in, namely they allow both for grazing and glancing rays, see also Appendix \ref{Sec: GBB}. These are situations which we discard in this work since we are mainly interested in finding a counterpart of Radzikowski's theorem, see Section \ref{Sec: Hadamard Recursion Relations}. It is unclear whether their occurrence is compatible with the result that we are seeking. 

\vskip .2cm

In the following we introduce some additional geometric and analytic data, necessary for establishing the main result of this section. It is worth observing that none of the structures introduced below depends on the Robin parameter $\kappa$. To start with, following \cite{Hormander_1990}, we denote by $\sigma_P$ the principal symbol of the Klein-Gordon operator $P$ in Equation~\eqref{Eq: KG equation}, namely,
$$\sigma_P(x,k_x)\doteq g_x^{-1}(k_x,k_x),\quad\forall (x,k_x)\in T^*\mcM.$$
This comes accompanied by the characteristic set of $P$, that is
$$\mathrm{Char}(P)
\doteq
\{(x,k_x)\in T^*\mcM\setminus\{0\}\;|\; \sigma_P(x,k_x)=0\},$$
as well as by an Hamiltonian vector field $H_{\sigma_P}$. Its integral lines $\Gamma$ are also referred to as {\em null bicharacteristics}. At this stage, it  worth pausing the discussion to revisit the no-glancing hypothesis in Equation~\eqref{Eq: No Glancing} in this language with the aim of clarifying its r\^ole in the subsequent microlocal analysis.

\begin{remark}
\label{Rem: Connection to No Glancing}
For $(x,k_x)\in\mathrm{Char}(P)$, $x\in\partial\mcM$, we set
\begin{equation}
    \label{Eq: eta}
    \eta(x,k_x)\doteq g_x^{-1}(k_x,{\mathsf n}_x^\flat)=k_x(\mathsf{n}_x),
\end{equation}
where $\mathsf{n}_x$ is the inward pointing normal vector to $\partial\mcM$ at $x$ while $^\flat$ denotes the standard musical isomorphism. The no-glancing assumption in Equation \eqref{Eq: No Glancing} entails that every element of $\mathrm{Char}(P)$ with $x\in\partial\mcM$, reached by a null bicharacteristic issued from the interior, satisfies $\eta(x,k_x)\neq0$. For every $x\in\partial\mcM$, let $\mathcal{R}_x$ be the reflection map in Equation~\eqref{Eq: Reflection Vector}. Its dual counterpart is
\begin{equation}\label{Eq: Dual Reflection}
\mathcal{R}_x^*:T_x^*\mcM\rightarrow T_x^*\mcM,
	\qquad
	\mathcal{R}_x^*k
	\doteq
	k_x-2\eta(x,k_x)\mathsf{n}_x^\flat,
\end{equation}
which abides by the identities
	\[
	\sigma_P(x,\mathcal{R}_x^*k_x)=\sigma_P(x,k_x),
	\qquad
	\eta(x,\mathcal{R}_x^*k_x)=-\eta(x,k_x),
	\qquad
	(\mathcal{R}_x^*k_x)|_{T_x\partial\mcM}=k_x|_{T_x\partial\mcM}.
	\]
It is worth emphasizing, $\mathcal{R}_x^*$ preserves the characteristic cone $$\mathcal{N}^*_x=\{k_x\in T^*_x\mcM\setminus\{0\}\;|\;\sigma_P(x,k_x)=0\},$$ and the time orientation of null covectors.
\end{remark}

\noindent As already mentioned in the previous sections, we have to account for the reflection of light rays hitting the boundary $\partial\mcM$. Yet, in view of our standing geometric assumptions, there is no reason to assume that, starting from $(x,k_x)\in T^*\mathring{\mcM}\setminus\{0\}$ with $\sigma_P(x,k_x)=0$, the Hamiltonian flow encounters only at most once the boundary. Multiple reflections can and need to be accounted for. The following definition serves the purpose of giving a rigorous translation to this heuristic argument.

\begin{definition}\label{Def: Finite broken null bicharacteristic}
	A \textbf{finite broken null bicharacteristic (BNB)} is a map
	\[
	\Gamma:[a,b]\setminus\{s_1,\ldots,s_N\}\longrightarrow\mathrm{Char}(P),
	\qquad
	\Gamma(s)=(\gamma(s),k(s)),
	\]
	where $N\in\mathbb{N}$ and $a<s_1<\cdots<s_N<b$, such that
	\begin{enumerate}
		\item the base curve $\gamma$ extends continuously to $[a,b]$ and $\gamma(s_j)\in\partial\mcM, \forall j=1,\ldots,N$,
		\item on each connected component of $[a,b]\setminus\{s_1,\ldots,s_N\}$, $\Gamma$ is an integral curve of $H_{\sigma_P}$,
		\item the one-sided limits $k(s_j^-)$ and $k(s_j^+)$ exist and satisfy
		\[
		\eta(\gamma(s_j),k_x(s_j^-))\neq0,
		\qquad
		k_x(s_j^+)=\mathcal{R}_{\gamma(s_j)}^*k_x(s_j^-).
		\]
	\end{enumerate}
 Two points $(x,k_x)$ and $(x^\prime,k_{x^\prime})\in\mathrm{Char}(P)$ which are connected by a BNB are denoted by
	\[
	(x,k_x)\sim_{\mathrm b}(x^\prime,k_{x^\prime}).
	\]
By convention we set $(x,k_x)\sim_{\mathrm b}(x,k_x)$ and we write $(x,k_x)\sim (x^\prime k_{x^\prime})$ in the limiting case where no reflection occurs, hence $N=0$. In this case we say that these point are connected by a \emph{regular} bicharacteristic.
\end{definition}

\begin{remark}\label{Rem: BNG}
Under the no glancing hypothesis \ref{Ass: no-glancing} and considering the Klein-Gordon operator as per Equation \eqref{Eq: KG equation curved}, the curve $\gamma$ subordinated to a BNB is a piecewise smooth null geodesic and we shall refer to it as \emph{broken null geodesic}.
\end{remark}

Notice that the integer $N$ codifies the number of reflections of the broken null bicharacteristic. Furthermore, being the underlying manifold time-oriented, a BNB can be called future-directed ({\em resp.}  past-directed) if such is the co-vector $k(a)$ and we denote it by $k(a)\triangleright 0$ ({\em resp.} $k(a)\triangleleft0$). This property is preserved along the flow by all $k(s)$, $s\in [a,b]$.

\vskip .2cm

\noindent We can now establish a more direct connection between the geometric construction of Section \ref{Sec: Geodesic and Reflected Geodesic Distances Claudio} and the broken null relation governing the microlocal analysis below. To this end, first of all, we introduce the relevant notation. Given $(\mcM,g)$ an admissible spacetime as per Definition \ref{Def: Standard Static Spacetime}, abiding by Assumption \ref{Ass: Finite regular reflections} while $\mathcal{N}$ is a causally convex Cauchy neighbourhood as per Definition \ref{Def: Cauchy neighbourhood}, we set
\begin{equation}\label{Eq: Restricted future broken relation}
	\mathcal C_{\mathrm b,\mathcal N}^{\triangleright}
	\doteq
	\left\{
	(x,k_x,y,-k_y)\in T^*(\mathring{\mathcal N}\times\mathring{\mathcal N})\setminus\{\boldsymbol{0}\}\;|\;(x,k_x)\sim_{\mathrm b}(y,k_y),\; k_x\triangleright 0\right\}.
\end{equation}
and the direct component as
\begin{equation}\label{Eq: Directed null relation in N}
	\mathcal C_{\mathrm b,\mathcal N}^{\triangleright,\mathrm{dir}}\doteq{}\Delta_{\mathcal N}^{\triangleright}\cup
	\Bigl\{(x,k_x,y,-k_y)\in T^*(\mathring{\mathcal N}\times\mathring{\mathcal N})\setminus\{\boldsymbol{0}\}\;|\;(x,k_x)\sim (y,k_y),\; x\neq y,\; k_x\triangleright 0\Bigr\},
\end{equation}
where
\begin{equation}\label{Eq: Future characteristic diagonal in N}
	\Delta_{\mathcal N}^{\triangleright}\doteq\left\{(x,k_x,x,-k_x)\;|\; x\in\mathring{\mathcal N},\; (x,k_x)\in\mathrm{Char}(P),\; k_x\triangleright 0\right\},
\end{equation}	

\noindent We start by establishing an auxiliary result in the following lemma.

\begin{lemd}\label{Lem: Direct null conormal relation}
Let $(\mcM,g)$ be an admissible spacetime as per Definition \ref{Def: Standard Static Spacetime}, abiding by Assumption \ref{Ass: Finite regular reflections}. In addition let $\mathcal{N}$ be a causally convex Cauchy neighbourhood as per Definition \ref{Def: Cauchy neighbourhood}.	Let $\mathcal U\subset\mathring{\mathcal N}$ be a causally convex, geodesic, open neighbourhood and let thereon $\sigma$ be defined as per Equation \eqref{Eq: Synge World Function Interior}. Set
\begin{equation}\label{Eq: Direct null hypersurface}
\mathcal Z_{0,\mathcal U}\doteq	\left\{(x,y)\in\mathcal U\times\mathcal U\;|\;x\neq y,\; \sigma(x,y)=0\right\},\; k_{x,0}\doteq d_x\sigma(x,y)\;\mathrm{and}\; k_{y,0}\doteq-d_y\sigma(x,y),
\end{equation}
where we dropped in $k_{x,0}$ and $k_{y,0}$ the explicit dependence on $(x,y)$ for simplicity. Then $\mathcal Z_{0,\mathcal U}$ is a smooth hypersurface of $(\mathcal U\times\mathcal U)\setminus\operatorname{Diag}_2(\mathcal U)$ where $\operatorname{Diag}_2(\mathcal U)=\{(x,x) \; \vert \; x \in\mathcal{U}\}$. In addition, denoting by $t$ the underlying time function,
\begin{equation}\label{Eq: Direct branch conormal relation}
\Lambda_{0,\mathcal U}^{\triangleright}\doteq\left\{\left(x,\lambda k_{x,0},y,-\lambda k_{y,0}\right)\;|\;	(x,y)\in\mathcal Z_{0,\mathcal U},\; \lambda\bigl(t(x)-t(y)\bigr)>0\right\},
	\end{equation}
is the future-directed half of $\mathcal N^*\mathcal Z_{0,\mathcal U}\setminus\{\boldsymbol{0}\}$. Furthermore,
\begin{equation}\label{Eq: Local direct branch identification}
\Lambda_{0,\mathcal U}^{\triangleright}=\mathcal C_{\mathrm b,\mathcal N}^{\triangleright,\mathrm{dir}}\cap	T^*\left((\mathcal U\times\mathcal U)\setminus\operatorname{Diag}_2(\mathcal U)\right).
\end{equation}
\end{lemd}

\begin{proof}
	Since $\mathcal U$ is geodesically convex, every pair $(x,y)\in\mathcal U\times\mathcal U$ is connected by a unique geodesic $\gamma^{(x,y)}$ lying therein. For $x\neq y$, using the same endpoint variation argument as for example in the proof of item {\em 3.} of Proposition \ref{Prop: Reflected null branch atlas}, it turns out that
	$$d_x\sigma(x,y)=-\dot\gamma^{(x,y)}(0)^\flat\;\mathrm{and}\;d_y\sigma(x,y)=\dot\gamma^{(x,y)}(1)^\flat,$$
	where $\flat$ denotes the standard musical isomorphism. Hence $d\sigma$ does not vanish on $\mathcal Z_{0,\mathcal U}$ and, consequently, $0$ is a regular value of the restriction of $\sigma$ to
	$(\mathcal U\times\mathcal U)\setminus\operatorname{Diag}_2(\mathcal U)$. Using the regular level-set theorem, see \cite[Cor. 5.14]{Lee_2013}, entails that $\mathcal Z_{0,\mathcal U}$ is a smooth hypersurface therein. Its conormal bundle is
	$$\mathcal N^*\mathcal Z_{0,\mathcal U}\setminus\{\boldsymbol{0}\}=\left\{\left(x,\lambda k_{x,0}, y,-\lambda k_{y,0}\right)\;|\;(x,y)\in\mathcal Z_{0,\mathcal U},\;\lambda\neq 0\right\}.$$
	As in the proof of Corollary \ref{Cor: Branchwise conormal resolution}, the condition $\lambda(t(x)-t(y))>0$ selects the component for which the covector in the first entry is future pointing. To conclude, observe that, since $\mathcal U$ is a causally convex, geodesic neighbourhood, every BNB as per Definition \ref{Def: Finite broken null bicharacteristic} with no reflection points and distinct endpoints in $\mathcal U$ has as its base curve the unique null geodesic joining them. Furthermore its endpoint covectors are proportional to $d_x\sigma$ and to $-d_y\sigma$. Conversely, every element of $\Lambda_{0,\mathcal U}^{\triangleright}$ determines a null bicharacteristic whose base curve is the unique null geodesic joining its endpoints. This is nothing but the sought Equation \eqref{Eq: Local direct branch identification}.
\end{proof}

\begin{propd}\label{Prop: Resolution of broken null relation}
	Let $(\mcM,g)$ be an admissible spacetime as per Definition \ref{Def: Standard Static Spacetime}, abiding by Assumption \ref{Ass: Finite regular reflections}. In addition let $\mathcal{N}$ be a causally convex Cauchy neighbourhood as per Definition \ref{Def: Cauchy neighbourhood}. Using Equations \eqref{Eq: Restricted future broken relation} it holds that
	\begin{equation}\label{Eq: Full broken relation resolution}
		\mathcal C_{\mathrm b,\mathcal N}^{\triangleright}=\mathcal C_{\mathrm b,\mathcal N}^{\triangleright,\mathrm{dir}}\cup\Lambda_{\mathcal N}^{\triangleright,\mathrm{ref}}=\mathcal C_{\mathrm b,\mathcal N}^{\triangleright,\mathrm{dir}}\cup\bigcup_{(N,\alpha)\in\mathcal I_{\mathrm{ref}}}\Lambda_{N,\alpha}^{\triangleright},
	\end{equation}
where $\Lambda_{N,\alpha}^\triangleright$ is as per Equation \eqref{Eq: Branchwise reflected conormal relation}, while $\mathcal{I}_{\mathrm{ref}} \doteq \bigsqcup_{N \ge 1} (\{N\} \times \mathcal{I}_N)$, see Corollary \ref{Cor: Countable reflected conormal resolution}.
\end{propd}

\begin{proof}
	Given $(x,k_x,y,-k_y)\in\mathcal C_{\mathrm b,\mathcal N}^{\triangleright}$, Definition \ref{Def: Finite broken null bicharacteristic} entails the existence of a BNB connecting $(x,k_x)$ to $(y,k_y)$. On account of our assumptions this has a finite number of reflection points, say $N\geq 0$. The associated curve connecting $x$ to $y$ is piecewise continuous, lightlike and its time orientation is preserved at every reflection. Hence it lies entirely in $\mathcal N$ since it is causally convex.
	
	Assuming that $N=0$, we have two options. In the first one $x=y$, which implies $k_y=k_x$ or, equivalently,	$(x,k_x,y,-k_y)=(x,k_x,x,-k_x)\in\Delta_{\mathcal N}^{\triangleright}$, In the second one, $x\neq y$, which entails
	$(x,k_x)\sim (y,k_y)$, or, equivalently $(x,k_x, y,-k_y)\in\mathcal{C}_{\mathrm b,\mathcal N}^{\triangleright,\mathrm{dir}}$.
	
	Suppose instead that $N\geq1$. Up to an affine reparametrization of the underlying curve on $[0,1]$, we can identify a point $(x,v)\in\Gamma^0_{N,\mathcal N}$ and $\lambda\in\bR\setminus\{0\}$ such that
	$$y=\mathrm{Exp}_{-,N}(x,v),\quad k_x=-\lambda v^\flat,\quad k_y=-\lambda\dot\gamma_{(x,v)}(1)^\flat.$$
	Since, per hypothesis, $k_x\triangleright0$, it follows from Equation \eqref{Eq: N-reflected cotangent relation}, combined with Corollary \ref{Cor: Countable reflected conormal resolution} that
	$$(x,k_x,y,-k_y)\in\Lambda_{N,\mathcal N}^{\triangleright}\subseteq\Lambda_{\mathcal N}^{\triangleright,\mathrm{ref}}=\bigcup_{(N,\alpha)\in\mathcal I_{\mathrm{ref}}}\Lambda_{N,\alpha}^{\triangleright}.$$
	This proves that
	$$\mathcal C_{\mathrm b,\mathcal N}^{\triangleright}\subseteq\mathcal C_{\mathrm b,\mathcal N}^{\triangleright,\mathrm{dir}}\cup\bigcup_{(N,\alpha)\in\mathcal I_{\mathrm{ref}}}\Lambda_{N,\alpha}^{\triangleright}.$$
	To establish the opposite inclusion, first of all we observe that, per construction, $\mathcal C_{\mathrm b,\mathcal N}^{\triangleright,\mathrm{dir}}\subseteq\mathcal C_{\mathrm b,\mathcal N}^{\triangleright}$. Hence, let us consider $(x,k_x,y,-k_y)\in\Lambda_{\mathcal N}^{\triangleright,\mathrm{ref}}$. It follows that there exists $N\geq 1$ and $(x,v)\in\Gamma^0_{N,\mathcal N}$ and $\lambda\in\bR\setminus\{0\}$ such that
	$$y=\mathrm{Exp}{-,N}(x,v),\quad k_x=-\lambda v^\flat,\quad	k_y=-\lambda\dot\gamma{(x,v)}(1)^\flat.$$
	Setting $\gamma\doteq\gamma_{(x,v)}$ and $k(s)\doteq-\lambda\dot\gamma(s)^\flat$,  the map $s\longmapsto\bigl(\gamma(s),k(s)\bigr)$ 
	is, up to an affine reparametrization, an integral curve of the Hamiltonian vector field $H_{\sigma_P}$, which satisfies in addition all the hypotheses of Definition \ref{Def: Finite broken null bicharacteristic}. In other words $(x,k_x)\sim_{\mathrm{b}} (y,k_y)$ and, in addition $k_x\triangleright 0$ per definition of $\Lambda_{\mathcal N}^{\triangleright,\mathrm{ref}}$. We have thus shown
	$$\mathcal C_{\mathrm b,\mathcal N}^{\triangleright,\mathrm{dir}}\cup\bigcup_{(N,\alpha)\in\mathcal I_{\mathrm{ref}}}\Lambda_{N,\alpha}^{\triangleright}\subseteq\mathcal C_{\mathrm b,\mathcal N}^{\triangleright},$$
which is the sought conclusion.
\end{proof}

\begin{remark}\label{Rem: Full Directed and Reflected Singularities}
For future convenience we highlight that Equation \eqref{Eq: Full broken relation resolution} can be generalized dropping the requirement encoded by $\triangleright$ that the first covector is future-pointing. As a matter of fact, it holds that 
\begin{equation}\label{Eq: Full broken relation resolution no future directed}
\mathcal{C}_{\mathrm b,\mathcal{N}}=\mathcal{C}_{\mathrm b,\mathcal{N}}^{\mathrm{dir}}\cup\Lambda_{\mathcal{N}}^{\mathrm{ref}}=\mathcal{C}_{\mathrm b,\mathcal{N}}^{\mathrm{dir}}\cup\bigcup_{(N,\alpha)\in\mathcal{I}_{\mathrm{ref}}}\Lambda_{N,\alpha},
\end{equation}
where $\mathcal{C}^{\mathrm{dir}}_{\mathrm b,\mathcal{N}}$ and $\Lambda_{N, \alpha}$ are defined respectively as in Equations \eqref{Eq: Directed null relation in N} and \eqref{Eq: Branchwise reflected conormal relation} dropping the requirement $k_x\triangleright 0$.
\end{remark}

Definition \ref{Def: Finite broken null bicharacteristic} combined with the no-glancing hypothesis in Equation \eqref{Eq: No Glancing} seems to suggest that in our construction we allow only for generalized broken bicharacteristics which can hit as many times as they want the boundary $\partial\mcM$. Each time they are reflected towards the interior $\mathring{\mcM}$ and, furthermore, for every bounded time interval, only a finite number of reflections can occur. Yet, we are still failing to control a limiting scenario, individuated in \cite{Melrose_1978}. In the following we employ a terminology borrowed from impact dynamics, see \cite{Clark-Bloch_2023}.

\begin{definition}\label{Def: Zeno point}
Under the same assumptions of Definition \ref{Def: Finite broken null bicharacteristic}, we say that $p\in\partial\mcM$ is a \textbf{Zeno (or accumulation) point} associated to the Klein-Gordon operator $P$ on $(\mcM,g)$ if there exists a sequence $\{x_j\}_{j\in\mathbb{N}}$ of points in $\partial\mcM$ such that 
\begin{enumerate}
	\item $x_j\neq x_i$ for all $j\neq i$ and, denoting by $t$ the time coordinate on $\mcM$ associated to the underlying timelike Killing field, $t(x_j)>t(x_i)$ for all $j>i$,
	\item there exists a BNB whose reflection points are $\{x_j\}_{j \in \mathbb{N}}$,
	\item there exists $p\in\partial\mcM$ such that $\lim_{j\to\infty}x_j=p$.
\end{enumerate}
\end{definition}

\noindent Observe that, if a Zeno point is present, infinitely many reflections accumulate at a finite value of the global time function, that is $t(p)$. Furthermore, recalling that the underlying BNB can be parametrized as $\Gamma(s)=(\gamma(s),k(s))$ at $p\in\partial\mcM$, it turns out that $\eta(p,k(s_p))=0$, see Equation \eqref{Eq: eta}, where $s_p\in\bR$ is such that $\gamma(s_p)=p$. This can be realized as follows: Consider a sequence $\{x_j\}_{j\in\mathbb{N}}$ of points in $\partial\mcM$ converging to a Zeno point $p\in\partial\mcM$ and let $\gamma_j$ denote the curve connecting $x_j$ to $x_{j+1}$. Being the underlying background static, without loss of generality, we parametrize the curve with the coordinate time $t$. This entails, that, as $j\to\infty$, $\tau_j \doteq t(x_{j+1})-t(x_j)\to 0$, whereas there exist $v, v_j \in T_p\mcM$ such that $v \doteq \dot{\gamma}(t(p))$ and $v_j \doteq \dot{\gamma}(t(x_j))$. Denoting by $z:\partial\mcM\times [0,\varepsilon) \to [0, \varepsilon)$, $\varepsilon>0$, a boundary defining function, it holds that $z(x_j)=0$ for all $j\in\mathbb{N}$. Hence the difference quotient $\frac{z(\gamma(\tau_j))-z(\gamma(0))}{\tau_j}$ tends to $0$ as $\tau_j\to 0$, which entails $dz(v_j)=0$. By continuity this entails that $dz(v)=0$, that is, at the Zeno point, the curve $\gamma$ is tangent to the boundary. In other words at $p$ we end up with a glancing lightlike curve and this does not contradict Equation \eqref{Eq: No Glancing} since the phenomenon occurs only in the limit, while, at each finite reflection step, the no glancing hypothesis holds true.

\begin{example}
\label{Ex: Zeno}
A simple model in which Zeno-type behaviour occurs is obtained as follows. Consider a standard static spacetime
$$
\mathcal M=\mathbb R \times \Omega,\qquad g=-dt^2+h,
$$
where $(\Omega,h)$ is a two-dimensional \emph{Riemannian billiard domain}, \textit{i.e.}, a Riemannian manifold with boundary such that the spatial geodesic flow is continued at $\partial\Omega$ by the standard law of specular reflection: 
\begin{equation}
\label{Eq: reflection law}
    (t, p; \tau, \xi^-) \mapsto (t, p; \tau, \xi^+), \qquad \xi^+ = \xi^- - 2 \xi^-(\mathsf{n}_p) \mathsf{n}_p^{\flat}, 
\end{equation}
$\mathsf{n}_p$ being the outward-pointing, unit normal vector field to the boundary at $p \in \Omega$. Consider a sequence of reflection points $\{p_j\}_{j\geq 1}\subset \partial\Omega$ such that
$$
d_h(p_j,p_{j+1})=2^{-j},
$$
where $d_h$ denotes the distance induced by the Riemannian metric $h$. 
Assume that, near each $p_j$, the boundary is smooth and that its tangent line is chosen so that the incoming and outgoing spatial directions satisfy Equation \eqref{Eq: reflection law}. This can be arranged locally by taking the tangent line at $p_j$ to bisect the incoming and reflected directions. Moreover, the construction may be designed in such a way that the angle of incidence is bounded away from zero and from $\frac{\pi}{2}$. Equivalently, the normal component of the corresponding covector is bounded away from zero at every reflection point, that is $\xi^-(\mathsf{n}_p) \ne 0$. 

The associated broken null bicharacteristic then meets $\partial\mathcal M$ transversally at each reflection. Hence the no-glancing condition in Equation \eqref{Eq: No Glancing} is satisfied, \textit{cf.}, also Remark \ref{Rem: Connection to No Glancing}. However, the coordinate time elapsed between the $j$-th and the $(j+1)$-st reflection is precisely $d_h(p_j,p_{j+1})$, and therefore the total time elapsed along the broken ray is bounded by
$$
\sum_{j=1}^{\infty} d_h(p_j,p_{j+1}) = \sum_{j=1}^{\infty}2^{-j}
<\infty .
$$
Thus the ray undergoes infinitely many non-glancing reflections in finite time.
\end{example}

\noindent The above example shows that no-glancing and no-Zeno are logically distinct hypotheses. The former is a local transversality condition at each individual reflection point, while the latter is a global non-accumulation condition on the reflected flow. In particular, no-glancing prevents tangential contact with the boundary, but it does not control the distance, or the time, between successive transversal reflections.

\vskip .2cm

In the following, in order to avoid the occurrence of such accumulation points, we impose a local finiteness condition on the reflected null dynamics. Taking into account Definition \ref{Def: Finite broken null bicharacteristic}, for every
$$
\rho \doteq (x,k_x)\in\mathrm{Char}(P)\cap T^*\mathring{\mcM},
$$
let $\mathfrak{B}(\rho)$ denote the family of all finite broken null bicharacteristics whose image contains $\rho$. Given $\Gamma\in\mathfrak{B}(\rho)$, with reflection parameters
$$
s_1<\cdots<s_N,
$$
and a compact interval $I\subset\bR$, we set
$$
N_I(\Gamma)
\doteq\#
\left\{
	j\in{1,\ldots,N}\;
	\middle|\;
	t(\gamma(s_j))\in I
	\right\}.
$$

\begin{assumption}
\label{Ass: No Zeno points}
For every
$$\rho \doteq (x,k_x)\in\mathrm{Char}(P)\cap T^*\mathring{\mcM}$$
and every compact interval $I\subset\bR$, it holds that
$$\sup_{\Gamma\in\mathfrak{B}(\rho)}N_I(\Gamma)<+\infty.	$$
\end{assumption}

It may not be immediately apparent why the preceding assumption rules out the limiting scenario described in Example \ref{Ex: Zeno}. We therefore show explicitly that Assumption \ref{Ass: No Zeno points} implies the absence of Zeno points in the sense of Definition \ref{Def: Zeno point}. The converse implication also holds. However, its proof is considerably more involved and lies beyond the scope of the present work.

\begin{theorem}
    Under the standing assumptions that $(\mcM, g)$ is a $d$-dimensional globally hyperbolic spacetime with a timelike boundary which also abides by the second and third item in Definition \ref{Def: Standard Static Spacetime}, Assumption \ref{Ass: No Zeno points} implies that no Zeno point as per Definition \ref{Def: Zeno point} can occur.
\end{theorem}

\begin{proof}
We prove that if Zeno points are present, then the above assumption fails. Consider a GBB with reflection points $\{x_j\}_{j \in \mathbb{N}}$ such that $\lim_{j \to \infty} x_j = x_\ast \in \partial \mcM$ and $\lim_{j \to \infty} t_j = t_\ast < \infty$. For every $N \in \mathbb{N}$, we can truncate $\gamma$ after exactly $N$ reflections. Therefore, the BNB $\Gamma_N \in \mathfrak B (\rho)$ and $N_I(\Gamma_N) = N$, provided that $I$ is sufficiently large. Yet, $$\sup_{\Gamma\in\mathfrak{B}(\rho)}N_I(\Gamma) = +\infty,$$ which contradicts Assumption \ref{Ass: No Zeno points}. 
\end{proof}

This additional assumption entails that, along the reflected null trajectory through any interior characteristic point, only finitely many boundary interactions can occur in a bounded interval of
the global time coordinate. The corresponding bound is allowed to depend both on $\rho$ and on $I$. Furthermore, no uniform estimate over the characteristic set is assumed, since only the lack of
Zeno points is necessary. 

At last we can establish the sought result concerning the wave front set of the propagators under investigation.

\begin{theorem}\label{Thm: WF of Propagators}
Let $P$ be the Klein-Gordon operator as in Equation \eqref{Eq: KG equation curved} on $(\mcM, g)$ a $d$-dimensional, $d\geq 2$, globally hyperbolic spacetime with a timelike boundary which is both admissible, see Definition \ref{Def: Standard Static Spacetime} and by the no-accumulation Assumption \ref{Ass: No Zeno points}. Then, it holds that 
\begin{equation}\label{Eq: WF of Gkappa}
\mathrm{WF}(\left.G_\kappa\right|_{\mathring{\mcM}\times\mathring{\mcM}})=\mathcal{C}_{\mathrm b}(\mathring{\mcM}),
\end{equation}
where $\left.G_\kappa\right|_{\mathring{\mcM}\times\mathring{\mcM}}$ is the restriction to $\mathring{\mcM}\times\mathring{\mcM}$ of the Pauli-Jordan propagator with Robin boundary conditions, while
\begin{equation}
    \label{Eq: CbM}
\mathcal{C}_{\mathrm b}(\mathring{\mcM})
\doteq
\left\{
(x,k_x,y,-k_y)\in \mathring{T}^*(\mathring{\mcM}\times\mathring{\mcM})
\;\middle|\;
(x,k_x)\sim_{\mathrm b}(y,k_y)
\right\},
\end{equation}
where the symbol $\sim_{\mathrm b}$ entails that the two points are connected by a finite broken null bicharacteristic, see Definition \ref{Def: Finite broken null bicharacteristic}. 
\end{theorem}

\begin{proof}
The proof is divided in two parts, one for each inclusion necessary to establish Equation \eqref{Eq: WF of Gkappa}. 

\vskip .4cm

\noindent{\bf Part 1: Establishing $\mathrm{WF}(\left.G_\kappa\right|_{\mathring{\mcM}\times\mathring{\mcM}})\subseteq\mathcal{C}_{\mathrm b}(\mathring{\mcM})$} -- With a slight abuse of notation, in the following, we write $G_\kappa$ in place of $\left.G_\kappa\right|_{\mathring{\mcM}\times\mathring{\mcM}}$. When propagation in the first variable up to $\partial \mcM$ is considered, we shall regard $G_\kappa$ instead as the kernel $G_\kappa \vert_{\mcM \times \mathring{\mcM}}$. We further split the analysis into five different steps.

\vskip .2cm

{\em Step 1:} Since $P\otimes\mathbb{I}$ and $\mathbb{I}\otimes P$ are properly supported differential operators on $\mathring{\mcM}\times\mathring{\mcM}$, we can conclude that 
$$(P\otimes\mathbb{I})G_\kappa=(\mathbb{I}\otimes P)G_\kappa=0,$$
entails that $\mathrm{WF}(G_\kappa)\subseteq\mathrm{Char}(P\otimes\mathbb{I})\cap\mathrm{Char}(\mathbb{I}\otimes P)$ or, equivalently,
$$(x,k_x,y,k_y)\in\mathrm{WF}(G_\kappa) \Longrightarrow \begin{cases}
    k_x = 0 \quad \text{or} \quad (x,k_x) \in \operatorname{Char}(P), \\
    k_y = 0 \quad \text{or} \quad (y,k_y) \in \operatorname{Char}(P),
\end{cases}$$
where either $k_x,k_y$ may \emph{a priori} vanish, although they cannot vanish simultaneously. We exclude this option in the next step.

\vskip .2cm

{\em Step 2:} As byproduct of Proposition \ref{Prop: Existence Robin propagators}, of $P$ being formally self-adjoint as well as of the causal support properties of the advanced and retarded propagators, it turns out that, working a the level of integral kernels, $G^*_\kappa(x,y)=-G_\kappa(y,x)$. As a consequence, if $(x,k_x,y,0)\in\mathrm{WF}(G_\kappa)$, then also $(y,0,x,k_x)\in\mathrm{WF}(G_\kappa)$. Let us focus on $(x,k_x,y,0)$ and, recalling that $(\mcM,g)$ is static, it holds that, if $(x,k_x,y,k_y)\in\mathrm{WF}(G_\kappa)$, then $k_x(\partial_t) + k_y(\partial_t) \doteq (k_x)_0+(k_y)_0=0$ where the subscript $0$ denotes the time-component of the covector. In the case under scrutiny, being $(k_y)_0=0$ per assumption, it descends that $(k_x)_0=0$. Yet, $(x,k_x)\in\mathrm{Char}(P)$ entails that, being $x\in\mathring{\mcM}$, $k_x$ must be lightlike. Being $(k_x)_0=0$, this is possible if and only if $k_x=0$. Hence we have excluded all points of the form $(x,k_x,y,0)$ and $(y,0,x,k_x)$ from the wavefront set of $G_\kappa$. 	
We next record the form in which the propagation theorem of
\cite[Thm.~4.1]{Melrose_1978} is used for the bidistribution $G_\kappa$. In other words, we can conclude 
$$(x,k_x,y,k_y)\in\mathrm{WF}(G_\kappa)\Longrightarrow (x,k_x),(y,k_y)\in\mathrm{Char}(P).$$
For later convenience, we define
$$\mathrm{Char}_0(P\otimes\mathbb{I}) = \left\{(x,k_x,y,k_y)\in \mathring{T}^*(\mcM\times\mcM) \, \vert \, (x,k_x)\in\mathrm{Char}(P) \right\}.$$

\vskip .2cm

{\em Step 3:} In this part of the proof we establish that
$$(x,k_x,y,k_y)\in\operatorname{WF}(G_\kappa) \; \text{such that} \; (x,k_x)\sim_{\mathrm b} (w,k_w)\Rightarrow (w,k_w,y,k_y)\in\operatorname{WF}(G_\kappa),$$ see Definition \ref{Def: Finite broken null bicharacteristic}.
Considering the operator $(P\otimes\mathbb{I})$, acting on $\mcM \times\mathring{\mcM}$, its principal symbol reads $\widetilde{\sigma}(x,y;k_x,k_y)=\sigma_P(x,k_x)$ and the associated Hamilton vector field is $H_{\widetilde{\sigma}}=(H_{\sigma_P},0)$.
We can apply \cite[Thm.~4.1]{Melrose_1978} being the hypotheses fulfilled. We recall the statement of this result here for the reader's convenience. 

\begin{theorem}
    \label{Thm: 4.1 melrose}
Let $\mcM$ be a smooth manifold with boundary and let $P$ be a second-order linear differential operator with smooth coefficients on $\mcM$. Let $u \in \mathcal{D}'(\mcM)$ be such that $Pu \in C^\infty(\mcM)$. Assume that: 
\begin{itemize}
    \item[(i)] $P$ is of real principal type, namely, that its principal symbol $\tilde{\sigma} \in C^\infty(T^*\mcM)$ is real and $d\tilde{\sigma}$ and $\alpha$, the fundamental one-form on $T^*\mcM$, are linearly independent on $\Sigma(\tilde{\sigma}) \doteq \tilde{\sigma}^{-1}(0) \cap (T^*\mcM \setminus \{0\})$. 
    \item[(ii)] the boundary $\partial \mcM$ is non-characteristic for $P$, \textit{i.e.}, $\tilde{\sigma} \ne 0$ on $\mathcal N^* \partial \mcM \setminus \{0\}$, where $\mathcal N^* \partial \mcM$ is the conormal bundle to $\partial \mcM$. 
    \item[(iii)] Denoting by $\partial T^* \mcM \doteq T^* \mcM \vert_{\partial \mcM}$, it holds that 
    $$d \tilde{\sigma} \vert_{\partial T^* \mcM}, \alpha \vert_{\partial T^* \mcM} \quad \text{are linearly independent on} \, \, \Sigma(\tilde{\sigma}) \cap (\partial T^*\mcM \setminus \{0\}).$$
\end{itemize}
and, in addition, that either one of the following two conditions holds: 
\begin{itemize}
    \item[(iv-a)] Dirichlet boundary conditions: 
    $$u \vert_{\partial \mcM} \in C^\infty(\partial \mcM),$$
    \item[(iv-b)] Neumann type boundary conditions: 
    $$\partial_\mathsf{n} u - \gamma u \vert_{\partial \mcM} \in C^\infty(\partial \mcM),$$
    where $\gamma \in C^\infty(\partial \mcM)$ is a real-valued smooth function and $\partial_\mathsf{n}$ is the partial derivative in the direction normal to the boundary. In this case, we also require that the principal symbol of order $1$ of $P - P^*$ is zero on $\mathcal N^* \partial \mcM$.
\end{itemize}
Under the aforementioned hypotheses, the  $b$-wavefront set of $u$ is contained in the compressed characteristic set $\Sigma_b \doteq \pi_b (\Sigma(\tilde{\sigma}))$, see Appendix \ref{Sec: GBB}, and it is invariant under the broken Hamilton flow. 
\end{theorem}

In the case under scrutiny, since we are assuming both weak local convexity of the boundary, hence, no glancing and that no Zeno points occur, we can work with the ordinary wavefront set. The principal symbol $\widetilde{\sigma}$ of the Klein-Gordon operator is of real principal type on $\mathrm{Char}_0(P\otimes\mathbb{I})$. As a matter of fact, thereon, it is smooth, real-valued and, moreover, $d\widetilde{\sigma}$ and $\alpha$, the canonical $1$-form on $T^*\mcM$, are linearly independent. In addition $\partial\mcM$ is timelike
hence, non-characteristic for $P$, while the Robin boundary condition are of real Neumann type in the sense of \cite[Eq. (0.7)]{Melrose_1978}. Also the condition on the order-one principal symbol of $P-P^*$ in \cite[(0.8)]{Melrose_1978} is trivial since $P$ is formally self-adjoint. We also observe that, on account of the no-glancing hypothesis in Equation \eqref{Eq: No Glancing}, the bicharacteristic flow also intersects the boundary in hyperbolic points, see also Appendix \ref{Sec: GBB}. More precisely let $\pi_\partial:T^*\mcM|_{\partial\mcM}\to T^*\partial\mcM$ be the standard projection map which cancels the component orthogonal to the boundary of a covector. A point $\xi\in T^*\partial\mcM$ is called hyperbolic if $\pi^{-1}_\partial(\xi)\cap\mathrm{Char}(P)$ consists of two distinct points. At any such point the broken Hamilton flow of \cite{Melrose_1978}, here generated by $H_{\widetilde{\sigma}}$ identifies the incoming and outgoing null covectors $k^\pm_x$ having the same tangential component that is, using Equation \eqref{Eq: Dual Reflection}, $k^+_x=\mathcal R_x^*k^-_x$. In other words, we can conclude that 
$$(x,k_x)\sim_{\mathrm b}(w,k_w)\Longrightarrow(w,k_w,y,k_y)\in\operatorname{WF}(G_\kappa).$$

\vskip .2cm

{\em Step 4:} Here we establish that, if $(x,k_x,y,-k_y)\in\operatorname{WF}(G_\kappa)$ then $(y,k_y,y,-k_y)\in\mathrm{WF}(G_\kappa)$. To this end, recalling that $y\in\mathring{\mcM}$, we can choose a globally hyperbolic, causally convex, open neighbourhood of $y$, $\mathcal{U} \subset\mcM$ such that $\mathcal{U} \cap\partial\mcM=\emptyset$. Hence, recalling that $G_\kappa=G^-_\kappa-G^+_\kappa$ and the advanced and retarded propagators of $P$ on a globally hyperbolic spacetime are unique, we can infer that $G_\kappa|_{\mathcal{U}\times \mathcal{U}}$ must coincide with the Pauli-Jordan propagator of $P$ constructed intrinsically on $(\mathcal{U},g|_\mathcal{U})$. Thereon, it holds that \cite{Duistermaat_1972}
$$\operatorname{WF}(G_\kappa|_{\mathcal{U}\times \mathcal{U}})=\{(x,k_x,y,-k_y)\in \mathring{T}^*(\mathcal{U}\times \mathcal{U})\;|\; (x,k_x)\sim (y,k_y)\},$$
where $\sim$ here entails that $x$ and $y$ are connected by a lightlike geodesic to which $k_x$ is tangent and $k_y$ is obtained as the parallel transport of $k_x$. By choosing $(x,k_x) = (y, k_y)$ we obtain the sought statement. 
\vskip .2cm

{\em Step 5:} To conclude, consider the Cauchy surface $\Sigma_y\doteq\{t(y)\}\times \Sigma$ of $\mcM$. Per construction $y\in\Sigma_y$. Assume that $(x,k_x,y,-k_y)\in\mathrm{WF}(G_\kappa)$. Starting from $(x,k_x)$, we consider the Hamiltonian flow generated by $H_{\widetilde{\sigma}}$ and the no-glancing hypothesis combined with Assumption \ref{Ass: No Zeno points} entail that such flow must intersect $\Sigma_y$. Let $y^\prime$ denote such point and $k_{y^\prime}$ the corresponding covector. By construction $(x,k_x)\sim_{\mathrm{b}} (y^\prime,k_{y^\prime})$ and $t(y)=t(y^\prime)$, where $t$ is the time coordinate of $(\mcM,g)$ associated to the underlying timelike Killing field. From Step 3. we also know that $(y^\prime,k_{y^\prime},y, -k_y)\in\operatorname{WF}(G_\kappa)$. Since $G_{\kappa}$ is causally supported it must hold that $y^\prime\in J^+(y)\cup J^-(y)$, but, having the same time coordinate, the only possibility is $y^\prime=y$. At this point we can use Step 4. to conclude that $(y,k_{y^\prime},y, - k_y)\in\operatorname{WF}(G_\kappa)$ if and only if $k_{y^\prime}= k_y$. This concludes the first half of the proof, namely $\operatorname{WF}(\left.G_\kappa\right|_{\mathring{\mcM}\times\mathring{\mcM}})\subseteq\mathcal{C}_{\mathrm b}(\mathring{\mcM})$
	
\vskip .4cm

\noindent{\bf Part 2: Establishing $\mathcal{C}_{\mathrm b}(\mathring{\mcM})\subseteq\mathrm{WF}(\left.G_\kappa\right|_{\mathring{\mcM}\times\mathring{\mcM}})$} -- Consider a point $$(x,k_x,y,-k_y)\in \mathring{T}^*(\mathring{\mcM}\times\mathring{\mcM}) \quad \text{such that} \quad (x,k_x) \sim_{\mathrm b} (y,k_y)$$ and suppose that it does not lie in $\operatorname{WF}(G_\kappa)$. Yet, every point $(w,k_w)\in \mathring{T}^*\mathring{\mcM}$ lying on the bicharacteristic flow generated by $H_{\sigma_P}$ is such that $(w,k_w,y,-k_y)\notin\operatorname{WF}(G_\kappa)$. If not, one could apply the reasoning in the first part of the proof claiming that, by backtracking the Hamiltonian flow, $(x,k_x,y,-k_y)$ should lie in $\operatorname{WF}(G_\kappa)$. Yet, using the no-glancing hypothesis, we can follow the bicharacteristic flow up to the Cauchy surface of $\mcM$ containing $(y,-k_y)$. The same reasoning as in Step 5. above entails that $(w,k_w)=(y,k_y)$ and, in turn, that $(y,k_y,y,-k_y)\notin\operatorname{WF}(G_\kappa)$. This is not possible on account of Step 4. and this concludes the proof.
\end{proof}

\begin{cord}
\label{Cor: WF set of adv and ret Robin propagators}
Under the same assumptions of Theorem \ref{Thm: WF of Propagators}, denoting by $G^\pm_\kappa$ the advanced and retarded propagators for the Klein-Gordon operator $P$ with Robin boundary conditions, it holds that
	$$\mathrm{WF}(G^\pm_\kappa)=\mathcal{C}^\mp_{\mathrm b}(\mathring{\mcM})\cup \mathcal N^*\operatorname{Diag}_2(\mathring{\mcM}),$$
	where 
$$\mathcal{C}_{\mathrm b}^{\pm}(\mathring{\mcM})\doteq\left\{(x,k_x,y,-k_y)\in\mathcal{C}_{\mathrm b}(\mathring{\mcM})\;\middle|\; x\in J^{\mp}(y)\right\},$$
while 
$$\mathcal N^*\operatorname{Diag}_2(\mathring{\mcM})=\{(x,k_x,x,-k_x)\in \mathring{T}^*(\mathring{\mcM}\times\mathring{\mcM})\}.$$
\end{cord}

\begin{proof}
We establish the sought result for $G^-_\kappa \doteq G_\kappa^{-} \vert_{\mathring{\mcM} \times \mathring{\mcM}}$, the other following suit. Using Equation \eqref{Eq: Gpm from Gkappa} we write $G^-_\kappa=\Theta(t-t^\prime)G_k$. Hence, if $t<t^\prime$, $G^-_\kappa=0$ and its wavefront set is empty. On the contrary, if $t>t^\prime$, $G^-_\kappa=G_\kappa$ and, hence, thereon $\mathrm{WF}(G^-_\kappa)=\mathrm{WF}(G_\kappa)$. Combining this identity with the causal support of the retarded propagator, we have obtained $\mathcal{C}_{\mathrm b}^+(\mathring{\mcM})$. We are left with analysing the singular structure as $t=t^\prime$. Yet, it suffices to recall that
 $(P\otimes\mathbb{I})G^-_\kappa \vert_{\mathring{\mcM} \times \mathring{\mcM}}=\delta_{\operatorname{Diag}_2(\mathring{\mcM})}$ and, being $P\otimes\mathbb{I}$ a differential operator on $\mathring{\mcM}\times\mathring{\mcM}$ we can conclude that
 $\mathcal N^*\operatorname{Diag}_2(\mathring{\mcM})\subseteq\mathrm{WF}(G^-_\kappa)$. Since $G^-_\kappa$ is causally supported, at $t=t^\prime$, only points along the diagonal lie in the singular support and thus $\mathcal N^*\operatorname{Diag}_2(\mathring{\mcM})$ exhausts the whole set of possibilities. This concludes the proof.
\end{proof}

To conclude the section we extend to the case in hand the analysis of \cite{Costeri_25} aimed at giving a full characterization of the space of solutions for the Klein-Gordon equation \eqref{Eq: KG equation} in terms of an exact sequence. Generalizing \cite{Baer_2015}, we can infer that one can extend continuously $\mathcal{G}^\pm_\kappa$ as per Definition \ref{Def: SolFond on boundary} to operators 
\begin{equation}\label{Eq: Extend Domain}
	\mathcal{G}^-_\kappa: C^\infty_{\mathrm{pc}}(\mcM)\to C^\infty_\kappa(\mcM)\quad \mathrm{and}\quad \mathcal{G}^+_\kappa:C^\infty_{\mathrm{fc}}(\mcM)\to C^\infty_\kappa(\mcM),
\end{equation}
where $C^\infty_\kappa(\mcM)$ is the space of Robin smooth functions on $\mcM$ as per Equation \eqref{Eq: Robin smooth functions}, while the subscripts $\mathrm{fc} \setminus \mathrm{pc}$ stand respectively for future and past compact, respectively, see Equations \eqref{Eq: future compact functions} and \eqref{Eq: past compact functions}. In addition it holds that
\begin{equation}\label{Eq: Extended Domains 2}
	P\circ\mathcal{G}^\pm_\kappa=\mathrm{id}|_{C^\infty_{\mathrm{fc} \setminus \mathrm{pc}}(\mcM)}\;\mathrm{and}\;\mathcal{G}^\pm_\kappa\circ P|_{C^\infty_{\mathrm{fc} \setminus \mathrm{pc}, \kappa}(\mcM)}=\mathrm{id}|_{C^\infty_{\mathrm{fc} \setminus \mathrm{pc}, \kappa}(\mcM)},
\end{equation}
where $C^\infty_{\mathrm{fc} \setminus \mathrm{pc}, \kappa}(\mcM)=C^\infty_{\mathrm{fc} \setminus \mathrm{pc}}(\mcM)\cap C^\infty_\kappa(\mcM)$.

\begin{propd}\label{Prop: Exact Sequence}
	Let $P$ be the Klein-Gordon operator as per Equation \eqref{Eq: KG equation curved} with Robin boundary conditions and denote by $\mathcal{G}_\kappa=\mathcal{G}^-_\kappa-\mathcal{G}^+_\kappa$ the Pauli-Jordan Green operator constructed out $\mathcal{G}^\pm_\kappa$, whose associated bi-distribution is as per Proposition \ref{Prop: Existence Robin propagators}. Then, introducing the space of smooth and timelike compact functions, $C^\infty_{\mathrm{tc}}(\mcM)\doteq C^\infty_{\mathrm{pc}}(\mcM)\cap C^\infty_{\mathrm{fc}}(\mcM)$, the following is an exact sequence
	\begin{flalign*}
		\xymatrix{
			0\ar[r] & C^\infty_{\mathrm{tc}, \kappa}(\mcM) \ar[r]^{P} & C^\infty_{\mathrm{tc}}(\mcM)\ar[r]^{\mathcal{G}_\kappa} & C^\infty_{\kappa}(\mcM) \ar[r]^{P}& C^\infty(\mcM)\ar[r] & 0,}
	\end{flalign*}
	where $C^\infty_{\mathrm{tc},\kappa}(\mcM)\doteq C^\infty_{\mathrm{tc}}(\mcM)\cap C^\infty_\kappa(\mcM)$. As a consequence there exists an isomorphism of topological vector spaces between $\frac{C^\infty_{\mathrm{tc},\kappa}(\mcM)}{P[C^\infty_{\mathrm{tc},\kappa}(\mcM)]}$ and $\ker(P)|_{C^\infty_{\kappa}(\mcM)}$, the space of smooth solutions of the Klein-Gordon equation abiding by Robin boundary conditions.
\end{propd}

\begin{proof}
	The first arrow in the sequence entails that $P$ is injective when acting on $C^\infty_{\mathrm{tc}}(\mcM)$. As a matter of fact, given $f\in C^\infty_{\mathrm{tc}, \kappa}(\mcM)$ such that $Pf=0$, then $\mathcal{G}^+_{\kappa} (Pf)=f=0$. 
	
	The second arrow of the sequence asserts that $\mathrm{Im}(P)=\ker(\mathcal{G}_\kappa)$. The inclusion $\subseteq$ is a direct consequence of $\mathcal{G}^\pm_\kappa \circ P = \mathrm{id}$ on $C^\infty_{\mathrm{tc}, \kappa}(\mcM)$. To prove the converse, suppose that $f\in\ker\mathcal{G}_\kappa$. In view of the support properties of $\mathcal{G}^\pm_\kappa$ as per Definition \ref{Def: SolFond on boundary}, this entails that $h=\mathcal{G}^+_\kappa(f)=\mathcal{G}^-_\kappa(f)\in C^\infty_{\mathrm{tc}, \kappa}(\mcM).$ In other words $f=Ph$ which is the sought conclusion. 
	
	The third arrow codifies instead that $\mathrm{Im}(\mathcal{G}_\kappa)=\ker(P)$ on $C^\infty_\kappa(\mcM)$. The inclusion $\subseteq$ is a direct consequence of the defining properties of $\mathcal{G}^\pm_\kappa$. Hence, assume $\Phi\in\ker (P)$ and consider $\chi\in C^\infty(\bR)$ such that $\chi=\chi(t)$ is equal to $1$ for $t>t_1$ while it vanishes for $t<t_0$. Setting $\Phi^+=\chi\Phi$ and $\Phi^-=(1-\chi)\Phi$, we observe that $\Phi^\pm\in C^\infty_{\mathrm{pc}\setminus \mathrm{fc},\kappa}(\mcM)$. Furthermore $P\Phi=0$ entails $P\Phi^+=-P\Phi^-\in C^\infty_{\mathrm{tc}}(\mcM)$. The support properties of $\mathcal{G}^\pm_\kappa$ guarantee both that $\mathcal{G}^-_\kappa(P\Phi^+)=\Phi^+$ and that $\mathcal{G}^+_\kappa(P\Phi^+)=-\Phi^-$. Hence $\Phi=\mathcal{G}_\kappa(P\Phi^+)$, namely $\ker(P)\subseteq\mathrm{Im}(\mathcal{G}_\kappa)$ on $C^\infty_\kappa(\mcM)$. 
	
	The last arrow entails instead that $P$ is surjective on $C^\infty(\mcM)$. Similarly to the preceding discussion, given $\Phi\in C^\infty_\kappa(\mcM)$, we split it as $\Phi=\Phi^++\Phi^-$, where $\Phi^\pm\in C^\infty_{\mathrm{pc} \setminus \mathrm{fc}}(\mcM)$. Setting $h=\mathcal{G}^-_{\kappa} \Phi^++\mathcal{G}^+_{\kappa}\Phi^-\in C^\infty_\kappa(\mcM)$ we can infer by direct inspection that $Ph=\Phi^++\Phi^-=\Phi$. This concludes the proof since the last statement is a direct consequence of the properties of an exact sequence of vector spaces, combined with the property that all arrows are implemented by continuous maps.
\end{proof}

\section{Hadamard states with Robin boundary conditions}
\label{Sec: Hadamard states with Robin boundary conditions}
The goal of this section is twofold. On the one hand we give a definition of Hadamard two-point correlation function for the Klein-Gordon operator with Robin boundary conditions under the assumption that no bound state occurs and that the underlying geometry abides by the standing assumptions outlined in the previous sections. To complement this concept we establish the existence of an explicit representative within this class, which is nothing but the two-point function of the ground state, using a terminology more proper of the physics literature. On the other hand, we individuate a local Hadamard condition, that is, we constrain the form of the integral kernel of an admissible two-point correlation function on every locally convex geodesic neighbourhood, both reflected and non, see Definition \ref{Def: Regular reflected branch chart}. Our ultimate goal is to prove a counterpart of the celebrated Radzikowski's theorem on globally hyperbolic spacetimes with empty boundary \cite{Radzikowski_1996, Radzikowski_1996_1}, which establishes the equivalence of the local and microlocal notion of Hadamard states. We observe that this generalizes the content of Section \ref{Sec: Hadamard States}, where this assertion has been established on half-Minkowski spacetime.

\paragraph{Microlocal Formulation of the Hadamard Condition.} We address the first question, starting from a generalization of Definition \ref{Def: Hadamard 2-pt function}.

\begin{definition}\label{Def: Robin Hadamard two-point function}
	Let $P$ be the Klein-Gordon operator as in Equation \eqref{Eq: KG equation} on $(\mcM, g)$ a $d$-dimensional, $d\geq 2$, globally hyperbolic spacetime with a timelike boundary which is both admissible, see Definition \ref{Def: Standard Static Spacetime}, and abiding by Assumption \ref{Ass: No Zeno points}. We say that $\omega_{2, \kappa} \in\mathcal{D}^\prime(\mcM\times\mcM)$ is a \textbf{Robin-Hadamard two-point correlation function} if 
	\begin{itemize}
		\item[\ding{104}] $\omega_{2,\kappa}$ is such that
		\begin{equation}
			\label{Eq: Robin eqs of motion}
			\begin{cases}
				(P \otimes \mathbb{I}) \omega_{2,\kappa} = 0,  \quad \text{in} \quad \mathring{\mcM} \times \mathring{\mcM}, \\
				\left.((\nabla_\mathsf{n}+\kappa \mathbb{I}) \otimes \mathbb{I}) \omega_{2,\kappa}\right|_{\partial\mcM} = 0, \, \, \kappa\in [- \infty, 0],
			\end{cases}        
		\end{equation}
		where $\nabla_{\mathsf n} \doteq \mathsf{n}^{\mu} \nabla_{\mu}$ is such that $\mathsf{n}$ is the unit, inward pointing, normal vector field to $\partial\mcM$, while $\kappa \le 0$ in agreement with Remark \ref{Rmk: range of variability of kappa}. Furthermore $(\cdot)\vert_{\partial \mathcal{M}}$ denotes the pull back to $\partial\mcM$ with respect to the first entry.
		\item[\ding{104}] for all $f, f' \in \mathcal{D}(\mcM)$, $\omega_{2,\kappa}$ encodes
		\begin{equation}
			\label{Eq: positivity + CCR}
			\omega_{2, \kappa} (\bar{f}, f) \ge 0 \, [\text{\textbf{Positivity}}] \quad \text{and} \quad \omega_{2, \kappa}(f,f') - \omega_{2, \kappa}(f',f) = i G_\kappa(f,f') \, \text{\textbf{[CCR]}},
		\end{equation}
		where $G_\kappa \doteq G^-_\kappa - G^+_\kappa$ is the retarded-minus-advanced Robin propagator as per Proposition \ref{Prop: Existence Robin propagators}. 
		\item[\ding{104}] the restriction to $\mathring{\mcM}\times\mathring{\mcM}$ of $\omega_{2,\kappa}$, still denoted by the same symbol with a mild abuse of notation, has the following wavefront set:   
		\begin{equation}
			\label{Eq: Hadamard WF set Robin}
			\operatorname{WF}(\omega_{2,\kappa})=\mathcal{C}_{\mathrm b}^\triangleright(\mathring{\mcM})\doteq \left\{(x,k_x, y,k_y)\in\mathcal{C}_{\mathrm b}(\mathring{\mcM})\;\mathrm{and}\; k_x \triangleright 0\right\},
		\end{equation}
		where $\mathcal{C}_{\mathrm b}(\mathring{\mcM})$ is as per Equation \eqref{Eq: CbM}, while $\triangleright$ entails that the covector is future pointing.
	\end{itemize}
\end{definition}

\begin{remark}
	We observe that, in Equation \eqref{Eq: Robin eqs of motion} both the equation of motion and the boundary condition have been only imposed on the first entry since this is automatically inherited also by the second one. As a matter of fact, working at the level of integral kernel, Definition \ref{Def: Robin Hadamard two-point function} entails that $\omega_{2,\kappa}(x,y)=\mu_{\kappa}(x,y)+\frac{i}{2}G_\kappa(x,y)$. It turns out that $G_\kappa$ codifies the antisymmetric part of the two-point correlation function, since it is on-shell and it abides by the boundary conditions on both entries, see Proposition \ref{Prop: Existence Robin propagators}. Consequently, only $\mu_\kappa$, is not \emph{a priori} determined. Yet, being symmetric, since it must abide by the equation of motion and the boundary condition in the first entry, so it must in the second one.
\end{remark}

In the following we establish the existence of a distinguished example of Robin-Hadamard two-point correlation function, which is often associated both in the theoretical and in the mathematical physics literature to the concept of ground state. Here we generalize a renown result on globally hyperbolic spacetimes with empty boundary, see \cite{Junker, Sahlmann_Verch_2001}. We highlight that, contrary to what occurs in the construction of the advanced and retarded propagators, we need to introduce an additional spectral condition. This is necessary in order to avoid the insurgence of infrared divergences, a feature which occurs also on globally hyperbolic spacetimes with empty boundary, {\it e.g.}, a Hadamard ground state does not exist for a massless real scalar field on the two-dimensional Minkowski spacetime.

\begin{propd}\label{Prop: Ground 2-point function is Hadamard}
	Let $P$ be the Klein-Gordon operator as in Equation \eqref{Eq: KG equation} on a $d$-dimensional, $d\geq 2$, globally hyperbolic spacetime with a timelike boundary $(\mcM, g)$ which is both admissible, see Definition \ref{Def: Standard Static Spacetime}, and abiding by the no-accumulation assumption \ref{Ass: No Zeno points}. Denote by $G_\kappa=G^-_\kappa-G^+_\kappa$ the Pauli-Jordan propagator as per Proposition \ref{Prop: Existence Robin propagators} and by $\Sigma$ a Cauchy surface of $(\mcM,g)$. Then, if
	\begin{enumerate}
		\item the spectrum $\sigma(A_{m,\tilde{\kappa}})\subseteq [0,\infty)$,
		\item $C^\infty_0(\Sigma)\subset\mathrm{D}(A^{-1/4}_{m,\tilde{\kappa}})$,
	\end{enumerate}
	then, there is a Robin-Hadamard two-point correlation function  $\omega_{2,\kappa}\in\mathcal{D}^\prime(\mcM\times\mcM)$ such that for all $f,f^\prime\in C^\infty_0(\mcM)$
	\begin{equation}\label{Eq: Hadamard ground 2-point function}
		\omega_{2,\kappa}(f,f^\prime)=\int\limits_{\bR^2}\left(\beta^{\frac{d+2}{4}}f(t),A^{-\frac{1}{2}}_{m,\tilde{\kappa}}e^{i(t-t^\prime)A_{m,\tilde{\kappa}}}\beta^{\frac{d+2}{4}}f^\prime(t^\prime)\right)_{L^2(\Sigma,\beta^{-1}h)} \, dtdt^\prime,
	\end{equation}
	where $A_{m\tilde{\kappa}}$ is defined in Proposition \ref{Prop: Existence Robin propagators} while $(\cdot,\cdot)_{L^2(\Sigma,\beta^{-1}h)}$ is the $L^2$-inner product on the Cauchy surface endowed with the optical metric $\beta^{-1}h$. Furthermore, denoting by $\tau\doteq t-t^\prime$, it holds that $\omega_{2,\kappa}$ identifies a tempered distribution $\mathcal{W}^\otimes_\kappa$ along the $\tau$-direction and, at the level of the corresponding Fourier transform,
	\begin{equation}\label{Eq: Fourier Identity ground 2-point function}
		\mathcal{W}^\otimes_\kappa(k^0)=i\Theta(k^0)\widehat{G}_\kappa(k^0),
	\end{equation}
	where $\Theta$ is the Heaviside step-function. We call $\omega_{2,\kappa}$ the \textbf{ground state two-point correlation function}.
\end{propd}

\begin{proof}
	Setting for simplicity of notation $A \doteq A_{m,\tilde{\kappa}}$ and recalling that, on $\mathrm{D}(A)\subset L^2(\Sigma,\beta^{-1}h)$, $A=A^*$,  
	$$\omega_{2,\kappa}(f,f^\prime)=\int\limits_{\bR^2}\left(A^{-\frac{1}{4}}\beta^{\frac{d+2}{4}}f(t),e^{i(t-t^\prime)A}A^{-\frac{1}{4}}\beta^{\frac{d+2}{4}}f^\prime(t^\prime)\right)_{L^2(\Sigma,\beta^{-1}h)} \, dtdt^\prime.$$
	Since $C^\infty_0(\Sigma)$ is contained in the domain of $A^{-\frac{1}{4}}$, the $L^2$-pairing is well-defined, while the condition on the spectrum also entails the the right-hand side of Equation \eqref{Eq: Hadamard ground 2-point function} is finite. We subdivide the rest of the proof into 4 parts:
	
	\vskip .2cm
	
	{\em Part 1.} Equation \eqref{Eq: Robin eqs of motion} holds true per construction since $A$ is chosen as the self-adjoint extension encoding Robin boundary conditions. Similarly, focusing on Equation \eqref{Eq: positivity + CCR}, we can observe by direct inspection that the antisymmetric part of Equation \eqref{Eq: Hadamard ground 2-point function} coincides with $i G_\kappa$, {\it cf.}, Equation \eqref{Eq: Spectral Gkappa}. Furthermore, for every $f\in C^\infty_0(\Sigma)$
	$$0\leq \omega_2(f,f)=\left|\int\limits_{\bR}e^{itA}A^{-\frac{1}{4}}\beta^{\frac{d+2}{4}}f(t) \, dt\right|^2\leq\int\limits_{\bR}\|e^{itA}A^{-\frac{1}{4}}\beta^{\frac{d+2}{4}}f(t)\|^2_{L^2(\Sigma,\beta^{-1}h)} \, dt,$$
	where, once more, we have employed that $C^\infty_0(\Sigma)\subset\mathrm{D}(A^{-1/4})$ to infer that the last integral is finite.
	
	\vskip .2cm
	
	{\em Part 2.} Here we establish that $\omega_{2,\kappa}$ identifies an element lying in $\mathcal{S}^\prime(\bR;\mathcal{D}^\prime(\Sigma\times\Sigma))$ where the $\bR$-direction refers, at the level of integral kernels, to $\tau \doteq t-t^\prime$. We denote by $\mathcal{W}(\tau,\underline{x},\underline{y})$, the integral kernel of the linear map such that, for all $\varphi(\tau)\in\mathcal{S}(\bR)$ and for all  $u,v\in C^\infty_0(\Sigma)$, yields
	$$\mathcal{W}_\kappa(\varphi,u,v)=\int\limits_{\bR} \varphi(\tau)\left(A^{-\frac{1}{4}}\beta^{\frac{d+2}{4}}u,e^{i\tau A}A^{-\frac{1}{4}}\beta^{\frac{d+2}{4}}v\right)_{L^2(\Sigma,\beta^{-1}h)} \, d\tau.$$
	It descends that
	\begin{gather}
		|\mathcal{W}_\kappa(\varphi,u,v)|\leq\int\limits_{\bR} \left|\varphi(\tau)\left(A^{-\frac{1}{4}}\beta^{\frac{d+2}{4}}u,e^{i\tau A}A^{-\frac{1}{4}}\beta^{\frac{d+2}{4}}v\right)_{L^2(\Sigma,\beta^{-1}h)}\right|\, d \tau\leq\notag \\
		\leq\int\limits_{\bR} \left|\varphi(\tau)\right|\|A^{-\frac{1}{4}}\beta^{\frac{d+2}{4}}u\|_{L^2(\Sigma,\beta^{-1}h)}\;\|A^{-\frac{1}{4}}\beta^{\frac{d+2}{4}}v\|_{L^2(\Sigma,\beta^{-1}h)} \, d\tau= \notag\\
		=\|\varphi\|_{L^1(\mathbb{R})}\|A^{-\frac{1}{4}}\beta^{\frac{d+2}{4}}u\|_{L^2(\Sigma,\beta^{-1}h)}\;\|A^{-\frac{1}{4}}\beta^{\frac{d+2}{4}}v\|_{L^2(\Sigma,\beta^{-1}h)},\label{Eq: 2-point inequality}
	\end{gather}
	where we used the Cauchy-Schwartz inequality combined with the hypothesis on the spectrum of $A$. On the one hand, we observe that $\varphi\to\|\varphi\|_{L^1}$ is a continuous seminorm on $\mathcal{S}(\bR)$. On the other hand, keeping in mind the hypothesis $C^\infty_0(\Sigma)\subset\mathrm{D}(A^{-\frac{1}{4}})$, we observe that $A^{-\frac{1}{4}}$ is a self-adjoint, positive operator, hence closed, \cite[Thm 5.18]{Moretti_2017}. For every compact subset $K\subseteq\Sigma$, set $C^\infty_K(\Sigma) \doteq \{u\in C^\infty_0(\Sigma)\;|\;\operatorname{supp} u \subseteq K\}$, which is a Fr\'echet space. The restriction of $A^{-\frac{1}{4}}$ to $C^\infty_K(\Sigma)$ is also closed in the Fr\'echet topology being the canonical injection $\iota_K:C^\infty_K(\Sigma)\to L^2(\Sigma; \beta^{-1}h)$ continuous. Therefore we can apply \cite[Thm. B16]{Grubb1968} to conclude that, on this domain $A^{-\frac{1}{4}}$ is continuous. Taking an exhaustion by compacts of $\Sigma$, that is $\{K_j\}_{j\in\mathbb{N}}$ with $K_j$ compact $\forall j$ and $K_j\Subset K_{j+1}$, while $\bigcup_{j\in\mathbb{N}}K_j=\Sigma$, we have that $C^\infty_0(\Sigma)$ can be recovered as an inductive limit of Fr\'echet spaces, that is $C^\infty_0(\Sigma)=\bigcup_{j\in\mathbb{N}}C^\infty_{K_j}(\Sigma)$. Hence we can apply \cite[Thm B.18, (c)]{Grubb1968} to conclude that $A^{-\frac{1}{4}}$ is continuous on $C^\infty_0(\Sigma)$. This observation combined with Equation \eqref{Eq: 2-point inequality} entails that the map
	$$\mathcal{S}(\bR)\times C^\infty_0(\Sigma)\times C^\infty_0(\Sigma)\ni(\varphi,u,v)\mapsto\int\limits_\bR \varphi(\tau)\left(A^{-\frac{1}{4}}\beta^{\frac{d+2}{4}}u,e^{i\tau A}A^{-\frac{1}{4}}\beta^{\frac{d+2}{4}}v\right)_{L^2(\Sigma,\beta^{-1}h)} \, d\tau,$$
	is multilinear and jointly continuous. Equipping $\mathcal{S}(\bR)\times C^\infty_0(\Sigma)\times C^\infty_0(\Sigma)$ with the projective tensor-product topology \cite{Treves_1967}, we end up with $\mathcal{W}^\otimes_\kappa$, linear and continuous on $\mathcal{S}(\bR)\otimes C^\infty_0(\Sigma)\otimes C^\infty_0(\Sigma)$ and such that $\mathcal{W}_\kappa(\varphi,u,v)=\mathcal{W}^\otimes_\kappa(\varphi\otimes u\otimes v)$. This new application extends uniquely to the completion of the tensor product denoted by $\hat{\otimes}$, that is $\mathcal{W}^\otimes_\kappa$ is continuous on $\mathcal{S}(\bR)\hat{\otimes}C^\infty_0(\Sigma)\hat{\otimes}C^\infty_0(\Sigma)$. Since this space is isomorphic to $\mathcal{S}(\bR)\otimes C^\infty_0(\Sigma\times\Sigma)$, we can conclude that $\mathcal{W}^\otimes_\kappa\in\left(\mathcal{S}(\bR)\otimes C^\infty_0(\Sigma\times\Sigma)\right)^\prime$, which is nothing but $\mathcal{S}^\prime(\bR;\mathcal{D}^\prime(\Sigma\times\Sigma))$.
	
	\vskip .2cm
	
	{\em Part 3.} The next step consists of proving Equation \eqref{Eq: Fourier Identity ground 2-point function}. This is a consequence mainly of the spectral theorem applied to $A^{\frac{1}{2}}$, see for example \cite{Moretti_2017}. To start with, we denote by $E_{A^{\frac{1}{2}}}:\mathsf{B}(\bR)\to\mathcal{B}(L^2(\Sigma, \beta^{-1}h))$ the associated projection-valued measure where $\mathsf{B}(\bR)$ is the Borel $\sigma$-algebra over $\bR$. Given $u,v\in C^\infty_0(\Sigma)$ we can therefore introduce the complex-valued measure over $\mathsf{B}(\bR)$:
	$$\nu_{u,v}(I) \doteq \left(A^{-\frac{1}{4}}\beta^{\frac{d+2}{4}}u,E_{A^{\frac{1}{2}}}(I)A^{-\frac{1}{4}}\beta^{\frac{d+2}{4}}v\right)_{L^2(\Sigma,\beta^{-1}h)},$$
	which is well-defined on account of the hypotheses on the spectrum of $A$ and of the inclusion $C^\infty_0(\Sigma)\subset\mathrm{D}(A^{-1/4})$. Accordingly Equations \eqref{Eq: Hadamard ground 2-point function} and \eqref{Eq: Beta Gkappa} combined with Equation \eqref{Eq: Spectral Gkappa} yield via partial evaluation the following integral kernels
	$$G_{\kappa}(\tau,u\otimes v)=\int\limits_0^\infty\sin(\lambda\tau)d\nu_{u,v}(\lambda)\quad\mathrm{and}\quad\omega_{2,\kappa}(\tau,u\otimes v)=\int\limits_0^\infty \frac{e^{i\tau\lambda}}{2}d\nu_{u,v}(\lambda),$$
	where $\lambda$ is the spectral parameter. Since both $G_\kappa$ and $\omega_{2,\kappa}$ are tempered distributions along the $\tau$-variable as per Part 2., we can take the Fourier transform following the convention that, for $F\in L^1(\mathbb{R})$, $\widehat{F}(k^0)=\int\limits_{\bR}e^{-ik^0\tau}F(\tau) \, d\tau$. This yields that, working at the level of integral kernels,
	$$G_{\kappa}(k^0, u\otimes v)=-i\pi\int\limits_0^\infty\left(\delta(k^0-\lambda)+\delta(k^0+\lambda)\right)d\nu_{u,v}(\lambda),$$
    and $$\omega_{2,\kappa}(k^0, u\otimes v)=\pi\int\limits_0^\infty \delta(k^0-\lambda)d\nu_{u,v}(\lambda).$$
	Equation \eqref{Eq: Fourier Identity ground 2-point function} descends by multiplying the first expression by $i\Theta(k^0)$.

	\vskip .2cm
	
	{\em Part 4.} At last we need to establish that the wavefront set of $\omega_{2,\kappa}$ is of Hadamard form, that is Equation \eqref{Eq: Hadamard WF set Robin} holds true. We follow a reasoning very similar to that of the proof of Theorem \ref{Thm: WF of Propagators} and therefore we will only highlight the key differences. To start with we wish to prove that $\mathrm{WF}(\omega_{2,\kappa})\subseteq\mathcal{C}_{\mathrm b}^\triangleright(\mathring{\mcM})$. In comparison with the proof of Theorem \ref{Thm: WF of Propagators}, the first three steps are identical since they only rely on the underlying bidistribution being in the kernel of $(P\otimes\mathbb{I}), (\mathbb{I}\otimes P)$, on $(\mcM,g)$ being stationary and on the propagation of singularity theorem proved in \cite{Melrose_1978}. The first difference occurs in the fourth step, for which it is necessary to invoke a different argument. More precisely we must show that, for any $y\in\mathring{\mcM}$, $(y,k_y,y,k^\prime_y)\in\mathrm{WF}(\omega_{2,\kappa})$ if and only if $k_y\triangleright 0$ and $k^\prime_y=-k_y$. As a preliminary step, let us focus on the distribution $\mathcal{W}^\otimes_\kappa$ and let $(\tau_0,\underline{x}_0,\underline{y}_0,k_{\tau_0}, k_{\underline{x}_0},k_{\underline{y}_0})\in\mathrm{WF}(\mathcal{W}^\otimes_\kappa)$ with $\underline{x}_0,\underline{y}_0\in\mathring{\Sigma}$. Consider $\chi(\tau,\underline{x},\underline{y})=\chi_1(\tau)\chi_2(\underline{x},\underline{y})\in C^\infty_0(\bR\times\Sigma\times\Sigma)$ be such that $\chi(\tau_0,\underline{x}_0,\underline{y}_0)=1$. Hence, denoting by $\mathcal{F}_\tau$ the Fourier transform along the $\tau$-direction, 
	$$\mathcal{F}_\tau(\chi\mathcal{W}^\otimes_\kappa)=\mathcal{F}_\tau(\chi_1)\star(\chi_2(\underline{x},\underline{y})\mathcal{F}_\tau(\mathcal{W}^\otimes_\kappa))=\mathcal{F}_\tau(\chi_1)\star(\chi_2(\underline{x},\underline{y})\Theta(k^0)\widehat{G}_\kappa(k^0)),$$
	where we used Equation \eqref{Eq: Fourier Identity ground 2-point function}. Since $\Theta(k^0)\widehat{G}(k^0)$ vanishes for $k^0<0$, it turns out the only $\mathcal{F}_\tau(\chi_1)$ contributes to the negative frequencies of 
	$\mathcal{F}_\tau(\chi\mathcal{W}^\otimes_\kappa)$ which entails rapid decrease along such directions. In other words $k_{\tau_0}>0$. Switching back to $\omega_{2,\kappa}$ this entails that, if $(x,k_x,y,-k_y)\in\mathrm{WF}(\omega_{2,\kappa})$ then $k_x\triangleright 0$. Let us now assume that $(y,k_y,y,k^\prime_y)\in\mathrm{WF}(\omega_{2,\kappa})$.  Being the underlying metric stationary, it holds that $(k_y)_0+(k^\prime_y)_0=0$. Since $k_y\triangleright 0$, then $k^\prime_y$ must be past pointing. 
	
	At this point let $\omega_{2,\kappa}^T$ be the bi-distribution such that $\omega_{2,\kappa}^T(x,y)=\omega_{2,\kappa}(y,x)$. If $(y,k_y,y,k^\prime_y)\in\mathrm{WF}(\omega_{2,\kappa})$, $k_y$ and $k^\prime_y$ are future and past pointing, respectively. This entails that $(y,k^\prime_y,y,k_y)\in\mathrm{WF}(\omega_{2,\kappa}^T)$ but $(y,k_y,y,k^\prime_y)\notin\mathrm{WF}(\omega_{2,\kappa}^T)$. To draw the sought conclusion, we recall that, as a consequence of Definition \ref{Def: Robin Hadamard two-point function} $\omega_{2,\kappa}-\omega_{2,\kappa}^T=iG_\kappa$. Hence, given $(y,k_y,y,k^\prime_y)\in\mathrm{WF}(\omega_{2,\kappa})$, then $(y,k_y,y,k^\prime_y)\in\mathrm{WF}(G_\kappa)$ since this point does not lie in the wavefront set of $\omega_{2,\kappa}^T$. Yet, as established in Step 4. in the proof of Theorem \ref{Thm: WF of Propagators}, $(y,k_y,y,k^\prime_y)\in\mathrm{WF}(G_\kappa)$ if and only if $k^\prime_y=-k_y$. The converse statement follows by a similar argument. Consider $(y,k_y,y,-k_y)\in \mathring{T}^*(\mathring{\mcM}\times\mathring{\mcM})$ with $k_y\triangleright 0$. As in the previous part we can infer that $(y,k_y,y,-k_y)\in\mathrm{WF}(G_\kappa)$ and $(y,k_y,y,-k_y)\notin\mathrm{WF}(\omega_{2,\kappa}^T)$ since $k_y$ ought to be past-directed. Hence, using that $\omega_{2,\kappa}=iG_\kappa+\omega_{2,\kappa}^T$, we can conclude that $(y,k_y,y,-k_y)\in\mathrm{WF}(\omega_{2,\kappa})$.
	
	Having established that Step 4. in the proof of Theorem \ref{Thm: WF of Propagators} is valid also for $\omega_{2,\kappa}$, we can consider a point $(x,k_x,y,-k_y)\in\mathrm{WF}(\omega_{2,\kappa})$. It holds that $k_x\triangleright 0$ and $(w,k_w,y,-k_y)\in\mathrm{WF}(\omega_{2,\kappa})$ whenever $(x,k_x)\sim_\mathrm{b} (w,k_w)$. Using the no glancing hypothesis and the lack of Zeno points, we can consider without loss of generality $w\in\mathring{\mcM}$ such that the time component $t(w)=t(y)$. If $w\in\partial\mcM$, we can propagate $(y,k_y)$ along the bicharacteristic flow to a different point so to avoid this degenerate case. Once more the identity $\omega_{2,\kappa}-\omega_{2,\kappa}^T=iG_\kappa$ in combination with $(w,k_w,y,-k_y)\notin\mathrm{WF}(\omega^T_{2,\kappa})$ since $k_w\triangleright 0$ entails that $(w,k_w,y,-k_y)\in\mathrm{WF}(G_\kappa)$. Yet, since $t(w)=t(y)$, this can happen only if $w=y$, which forces, in turn, $k_w=k_y$. This entails that $\mathrm{WF}(\omega_{2,\kappa})\subseteq\mathcal{C}_{\mathrm b}^\triangleright(\mathring{\mcM})$. The reverse inclusion can be shown as follows. Suppose that $(x,k_x,y,-k_y)\in \mathcal{C}_{\mathrm b}^\triangleright(\mathring{\mcM})$ but it does not lie in $\mathrm{WF}(\omega_{2,\kappa})$. By propagation of singularities as per \cite{Melrose_1978}, $(w,k_w,y,-k_y)\notin\mathrm{WF}(\omega_{2,\kappa})$ for all $(w,k_w)\sim_\mathrm{b}(y,k_y)$. In particular, this entails $(y,k_y,y,-k_y)\notin\mathrm{WF}(\omega_{2,\kappa})$. Yet the identity $\omega_{2,\kappa}-\omega_{2,\kappa}^T=iG_\kappa$ combined with $(y,k_y,y,-k_y)\notin\mathrm{WF}(\omega_{2,\kappa}^T)$ since $k_y$ is future directed entails that $(y,k_y,y,-k_y)\notin\mathrm{WF}(G_\kappa)$ which is a contradiction.
	
\end{proof}

\begin{remark}
    Observe that, in Proposition \ref{Prop: Ground 2-point function is Hadamard}, it would suffice to require that $\sigma(A_{m,\tilde{\kappa}})\subseteq (0,\infty)$. This guarantees the absence of infrared divergences, but, at the same time, it excludes physically significant examples such as a massless scalar field in half-Minkowski spacetime. This is the reason why we consider a less stringent class of assumptions.
\end{remark}

\noindent From a microlocal viewpoint, establishing the existence of a Robin-Hadamard two point correlation function, guarantees control on the whole class of these distributions as the following result clarifies. This is a rather straightforward, yet informative, generalization of a standard result when the underlying globally hyperbolic spacetime has empty boundary.

\begin{cord}
	Let $\omega^\prime_{2,\kappa}\in\mathcal{D}^\prime(\mcM\times\mcM)$ be a Robin-Hadamard two-point correlation function for the Klein-Gordon operator $P$ as per Definition \ref{Def: Robin Hadamard two-point function}. Then, under the same assumptions of Proposition \ref{Prop: Ground 2-point function is Hadamard}, $\omega^\prime_{2,\kappa}-\omega_{2,\kappa}\in C^\infty(\mcM\times\mcM)$ where $\omega_{2,\kappa}$ is the ground state two-point correlation function.
\end{cord}

\begin{proof}
	Consider any Robin two-point correlation function $\omega^\prime_{2,\kappa}\neq\omega_{2,\kappa}$ as per Definition \ref{Def: Robin Hadamard two-point function}. Equation \eqref{Eq: positivity + CCR} entails that the antisymmetric part of $\omega^\prime_{2,\kappa}$ and that of $\omega_{2,\kappa}$ coincide. Hence $\Lambda \doteq \omega^\prime_{2,\kappa}-\omega_{2,\kappa}$ is a symmetric distribution. Furthermore, using Equation \eqref{Eq: Hadamard WF set Robin}, it holds that 
	$$\mathrm{WF}(\Lambda)\subseteq\mathrm{WF}(\omega^\prime_{2,\kappa})\cup\mathrm{WF}(\omega_{2,\kappa})=\{(x,k_x,y,k_y)\in\mathcal{C}_{\mathrm b}(\mathring{M})\;\mathrm{and}\;k_x\triangleright 0\}.$$
	Yet, being $\Lambda$ symmetric, if $(x,k_x,y,k_y)\in\mathrm{WF}(\Lambda)$ then $(y,k_y,x,k_x)\in\mathrm{WF}(\Lambda)$. At the same time the condition $(x,k_x,y,k_y)\in\mathcal{C}_{\mathrm b}(\mathring{M})$ entails that $k_x\triangleright 0\Longrightarrow -k_y\triangleright 0$. Thus, $(y,k_y,x,k_x)$ cannot lie in the wavefront set of $\Lambda$ and the only option left is $\mathrm{WF}(\Lambda)=\emptyset$, which is the desired conclusion.
\end{proof}

\subsection{Local Hadamard form and Recursion Relations}
\label{Sec: Local Hadamard form and Recursion Relations}

In this section we investigate the local formulation of a Robin-Hadamard two-point correlation function for a Klein-Gordon field, generalizing the standard one on globally hyperbolic spacetimes with empty boundary \cite{Kay_1991,Radzikowski_1996,Radzikowski_1996_1} and the half-Minkowski analysis of Section \ref{Sec: local Hadamard form half-space}. We will rely mainly on the geometric structures introduced in Section \ref{Sec: Geodesic and Reflected Geodesic Distances Claudio} and, in particular, directed propagation along null geodesics will be described exploiting that the underlying background can be realized as a submanifold of a globally hyperbolic extension $(\mcM^\prime,g^\prime)$. Observe that the latter is not necessarily required to be static  as the construction outlined in Proposition \ref{Prop: Extension of Globally Hyperbolic} is highly non-unique. Reflected propagation is subordinated instead to the existence of regular reflected branch charts as per Definition \ref{Def: Regular reflected branch chart}. For clarity of the exposition, where possible, we specialize each analytic construction on a single regular one-reflected branch and only afterwards extend the procedure to an arbitrary finite reflected branch by iteration. This choice has also the additional merit of making more transparent the comparison with our benchmark, the half-Minkowski scenario, see Chapter \ref{chapter2}.

In the remainder of this section $(\mcM, g)$ denotes a $d$-dimensional, $d\geq 2$, globally hyperbolic spacetime with a timelike boundary which is both admissible, see Definition \ref{Def: Standard Static Spacetime} and abides by Assumptions \ref{Ass: no-glancing}, \ref{Ass: Finite regular reflections} and \ref{Ass: No Zeno points}. 

\begin{definition}\label{Def: One-reflection Hadamard branch domain}
	Let $(\mathcal V_{1,\alpha},\Omega_{1,\alpha})$ be a regular $1$-reflected branch chart as per Definition \ref{Def: Regular reflected branch chart}. Let $\mathcal U^\prime\subset\mcM^\prime$ be a geodesically convex normal neighbourhood and set $\mathcal U\doteq\mathcal U^\prime\cap\mcM$. We call an open subset
	$$\Omega^{\mathrm H}_{1,\alpha}\subseteq\Omega_{1,\alpha}\cap(\mathring{\mathcal U}\times\mathring{\mathcal U})$$
	a \textbf{one-reflection Hadamard branch domain} if, for every $(x,y)\in\mathcal Z_{1,\alpha}\cap\Omega^{\mathrm H}_{1,\alpha}$, the incoming reflected Synge function and the outgoing ordinary Synge function admit a smooth one-sided extensions at the unique reflection point as per Lemma \ref{Lem: Matching N-reflected Synge world functions}.
\end{definition}

Observe that the existence of a one-reflection Hadamard branch domain is not an additional assumption, as it is guaranteed, for every regular $1$-reflected branch chart, by Condition \emph{2.} of Assumption \ref{Ass: Finite regular reflections}.

\paragraph{Directed Hadamard parametrix.} In \cite[Cor 5.8]{Ak_Hau_2020}, it has been established the existence of a globally hyperbolic spacetime $(\mcM^\prime,g^\prime)$ with empty boundary containing $(\mcM,g)$ isometrically. In addition, Proposition \ref{Prop: Extension of Globally Hyperbolic} establishes that this extension can be chosen, if necessary, to preserve the property of being static. Before delving into a detailed analysis of the structure of the modifications to the Hadamard parametrix due to the reflections at $\partial\mcM$, we exploit the existence of this global geometric structure to characterize the directed component. More precisely, given $\mathcal U^\prime\subset\mcM^\prime$, a geodesically convex normal neighbourhood, we call $\mathcal U\doteq\mathcal U^\prime\cap\mcM$. To avoid confusion we denote by $P^\prime$ the counterpart on $(\mcM', g')$ of the Klein-Gordon operator $P$ as in Equation \eqref{Eq: KG equation curved} and $P^\prime|_{\mathring{\mcM}}=P$. Since $(\mcM^\prime, g^\prime)$ has an empty boundary, we can rely on the theory of Hadamard parametrices in this setting, see, {\it e.g.}, \cite{Friedlander_1975,Kay_1991,Radzikowski_1996,Radzikowski_1996_1} and also Section \ref{Par: Parametrices}. Hence, calling $\sigma^\prime$ the Synge world function on $\mathcal{U}^\prime$, it holds that, on $\mathcal{U}^\prime\times\mathcal{U}^\prime$, the integral kernel of the {\em Hadamard parametrix} $\widetilde{H}\equiv\widetilde{H}^+$ reads
\begin{gather}\label{Eq: Boundaryless Parametrix}
\widetilde{H}^\pm(x,y) = \lim_{\epsilon \rightarrow 0^+}\frac{\Gamma(\frac{d}{2}-1)}{2(2\pi)^{\frac{d}{2}}}\left( \frac{\widetilde{U}(x,y)}{\sigma^\prime_{\pm\epsilon}(x,y)^{\frac{d-2}{2}}} + \delta_d\widetilde{V}(x,y) \ln \left(\frac{\sigma^\prime_{\pm\epsilon}(x,y)}{\zeta^2}\right)\right),
\end{gather}
where $\zeta\in \mathbb{R}\setminus \{0\}$ is a reference energy scale, $\Gamma$ is the Euler Gamma function, $$\widetilde{\sigma}_{\pm\epsilon} (x,y) \doteq\widetilde{\sigma}(x,y) \pm i \epsilon (t(x) - t(y)) + \epsilon^2,$$ with $\sigma$ the Synge world function as per Equation \eqref{Eq: Synge World Function Interior}. Furthermore, $t: \mcM^\prime \to \mathbb{R}$ is a time function, and
\begin{equation*}
	\delta_d =
	\begin{cases}
		1 \, \, \text{if} \, \, d \, \, \text{is even}, \\
		0\, \, \text{if} \, \, d \, \, \text{is odd}.
	\end{cases}
\end{equation*}

\begin{remark}
	We highlight that we have introduced for later convenience the disambiguation between the $\pm i\epsilon$ contribution in Equation \eqref{Eq: Boundaryless Parametrix}. From a physical and microlocal viewpoint, the $+i\epsilon$-prescription is tantamount to considering future pointing covectors in the first entry of the wavefront set of $\widetilde{H}$, see Equation \eqref{Eq: Restricted future broken relation}. This accounts to the condition of requiring positive frequencies in quantum field theory.
\end{remark}

\noindent In the following we shall define the component of the Hadamard parametrix on $(\mcM,g)$ which codifies the singular structure of an admissible two-point correlation function as the restriction of the one on the ambient space. Observe that this procedure can be read as the counterpart at the level of states of the notion of {\em F-locality} discussed in \cite{Kay_1992}.

\begin{definition}\label{Def: Directed Hadamard Parametrix}
Given $(\mathcal{M}, g)$ satisfying the aforementioned assumptions, if $\mathcal{O}$ is a causally convex, geodesic neighbourhood such that $\mathcal{U}\cap\partial\mathcal{M}=\emptyset$, we call \textbf{directed (component of the) Hadamard parametrix} $H\equiv H^+ \doteq \widetilde{H}^+|_{\mathcal{U}\times\mathcal{U}}\in\mathcal{D}^\prime(\mathcal{U}\times\mathcal{U})$. Similarly we set $H^- \doteq \widetilde{H}^-|_{\mathcal{U}\times\mathcal{U}}\in\mathcal{D}^\prime(\mathcal{U}\times\mathcal{U})$. 
\end{definition}

\noindent Given $H$ as per Definition \ref{Def: Directed Hadamard Parametrix}, its integral kernel descends from Equation \eqref{Eq: Boundaryless Parametrix} as
\begin{equation}\label{Eq: Directed Hadamard Parametrix}
	H^\pm(x,y) =  \lim_{\epsilon \rightarrow 0^+}\frac{\Gamma(\frac{d}{2}-1)}{2(2\pi)^{\frac{d}{2}}}\left( \frac{U(x,y)}{\sigma_{\pm\epsilon}(x,y)^{\frac{d-2}{2}}} + \delta_d V(x,y) \ln \left(\frac{\sigma_{\pm\epsilon}(x,y)}{\zeta^2}\right)\right),
\end{equation}
where $\sigma$ is the Synge world function which, by construction, is such that $\sigma=\widetilde{\sigma}|_{\mathcal{U}\times\mathcal{U}}$. Furthermore it also holds that $U=\widetilde{U}|_{\mathcal{U}\times\mathcal{U}}$ and $V=\widetilde{V}|_{\mathcal{U}\times\mathcal{U}}$.

Yet, as already mentioned several times in this paper and also in view of the analysis in Chapter \ref{chapter2}, in presence of a manifold with a non-empty timelike boundary, we must expect that the underlying parametrix catches the existence of a singularity when two-points $x$ and $y$ are connected by a broken null geodesic, see Remark \ref{Rem: BNG}. This enforces the existence of a new contribution to the Hadamard parametrix for every reflected null branch. The following definition serves the purpose to codify this observation starting from the case of just one reflection. 

\begin{definition}\label{Def: Local Hadamard State ch3}
	We say that $\omega_{2,\kappa}\in\mathcal{D}^\prime(\mcM\times\mcM)$ is a \textbf{two-point function of local Robin-Hadamard form} associated to the Klein-Gordon operator $P$ as per Equation \eqref{Eq: KG equation curved}, if, in addition to Equations \eqref{Eq: Robin eqs of motion} and \eqref{Eq: positivity + CCR}, it satisfies the following conditions: 
	\begin{itemize}
		\item[\ding{104}] if $\mathcal{U}$ is a causally convex, geodesic neighbourhood such that $\mathcal{U}\cap\partial\mathcal{M}=\emptyset$, there exists $W_\kappa\in C^\infty(\mathcal{U}\times\mathcal{U})$ such that the integral kernel of $\omega_{2,\kappa}$ restricted to $\mathcal{U}\times\mathcal{U}$ reads
		\begin{equation*}
			\omega_{2, \kappa} \vert_{\mathcal{U} \times \mathcal{U}}(x,y)  \doteq H(x,y) + W_\kappa(x,y), 
		\end{equation*}
		where $H \equiv H^+$ is the directed Hadamard parametrix as per Equation \eqref{Eq: Directed Hadamard Parametrix}.
		
		\item[\ding{104}] if $\Omega^{\mathrm H}_{1,\alpha}$ is a one-reflection Hadamard branch domain as per Definition \ref{Def: One-reflection Hadamard branch domain}, there exist $U^\prime,V^\prime,W^\prime_\kappa\in C^\infty(\Omega^{\mathrm H}_{1,\alpha})$ such that
		\begin{flalign}
			\omega_{2,\kappa}|_{\Omega^{\mathrm H}_{1,\alpha}}(x,y)&=H|_{\Omega^{\mathrm H}_{1,\alpha}}(x,y)+H^{\mathrm{ref}}_{\kappa;1,\alpha}(x,y)+W^\prime_\kappa(x,y),\quad H^{\mathrm{ref}}_{\kappa;1,\alpha}\equiv H^{\mathrm{ref},+}_{\kappa;1,\alpha} \notag \\ 
			H^{\mathrm{ref},\pm}_{\kappa;1,\alpha}(x,y)&=\lim_{\epsilon\to 0^+}\frac{\Gamma(\frac d2-1)}{2(2\pi)^{\frac d2}}\left(\frac{U^\prime(x,y)}{\sigma_{-,1,\alpha,\pm\epsilon}(x,y)^{\frac{d-2}{2}}} + \right. \notag \\ & \left. +\delta_d V^\prime(x,y)\ln\left(\frac{\sigma_{-,1,\alpha,\pm\epsilon}(x,y)}{\zeta^2}\right)\right),\label{Eq: Reflected Hadamard Parametrix}
		\end{flalign}
		where $H \equiv H^+$ is still as per Equation \eqref{Eq: Directed Hadamard Parametrix}. In addition
		$$\sigma_{-,1,\alpha,\pm\epsilon}(x,y)\doteq\sigma_{-,1,\alpha}(x,y)\pm i\epsilon\bigl(t(x)-t(y)\bigr)+\epsilon^2,$$
		where $\sigma_{-,1,\alpha}$ is the branchwise reflected Synge world function of Definition \ref{Def: Reflected Synge's world function}. By convention we set $\sigma_{-,1,\alpha,+\epsilon}=\sigma_{-,1,\alpha,\epsilon}$. We refer to $H^{\mathrm{ref}}_{\kappa;1,\alpha}$ as the \textbf{reflected component of the Hadamard parametrix} on the branch $(1,\alpha)$. 
	\end{itemize}
\end{definition}

\noindent With a slight abuse of nomenclature, we follow Chapter \ref{chapter2} and use the terminology \textbf{(local) Robin Hadamard parametrix}. On an interior geodesically convex neighbourhood this denotes the directed kernel $H$, while, on a one-reflection Hadamard branch domain, it denotes $H+H^{\mathrm{ref}}_{\kappa;1,\alpha}$. In the following we shall also discuss the case with arbitrary reflections adopting a similar nomenclature. Distinguishing between all possible scenarios would lead to introducing a complicate terminology on top of an already rather daunting notation.

In the following we investigate how to determine the functions $U,V$ and  $U^\prime, V^\prime$ as power series in $\sigma$ and $\sigma_{-,1,\alpha}$ respectively, whose coefficients satisfy suitable recursion relations in terms of transport equations. Following the same spirit of Section \ref{Sec: local Hadamard form half-space} we discuss separately even and odd dimensions, starting from the former.  

\subsubsection{Hadamard Recursion Relations: Even Dimensional Case}\label{Sec: Hadamard Recurstion Relations even case}
In this subsection we assume that the dimension $d$ of underlying manifold $\mcM$ is even. We work on a fixed one-reflection Hadamard branch domain $\Omega^{\mathrm H}_{1,\alpha}$ and, in order to simplify the notation, throughout  we suppress the branch label $(1,\alpha)$ and we set 
$$
\sigma_-\doteq\sigma_{-,1,\alpha}.
$$
In this section the $\epsilon$-prescription in the definition of the directed or reflected component of the Hadamard parametrix plays no r\^ole and hence we shall not disambiguate between $\pm i\epsilon$. Mirroring the standard construction of the Hadamard recursion relations on globally hyperbolic spacetimes without boundary, see, {\it e.g.}, \cite{Garabedian_1964, Decanini:2005eg} and Section \ref{Sec: Hadamard States}, we consider on $\Omega^{\mathrm H}_{1,\alpha}$, the following expansions
\begin{equation} \label{Eq: expansion of U,V,U',Vprime}
    \begin{cases}
    U(x,y) = \sum_{j=0}^{\frac{d-4}{2}} u_j (\underline{x},z, \underline{x}^\prime,z^\prime) \sigma^j \\
        V(x,y) \sim \sum_{k=0}^\infty v_k (\underline{x},z,\underline{x}^\prime,z^\prime) \sigma^k \\
        U^\prime(x,y) = \sum_{j=0}^{\frac{d-4}{2}} u^\prime_j (\underline{x},z, \underline{x}^\prime,z^\prime) \sigma_-^j \\
        V^\prime(x,y) \sim \sum_{k=0}^\infty v^\prime_k (\underline{x},z,\underline{x}^\prime,z^\prime) \sigma_-^k
    \end{cases},
\end{equation}
where $\sim$ denotes an asymptotic expansion. The sum both of $U$ and $U'$ runs over a finite number of indices, since higher terms would yield a smooth contribution in Equation \eqref{Eq: Directed Hadamard Parametrix} which could be reabsorbed in the definition of $W_\kappa$ or of $W^\prime_\kappa$. If $d=2$, we set $U=U^\prime=0$.

\paragraph{Directed Hadamard coefficients.} In view of our definition of the directed Hadamard parametrix the coefficients $u_j$, $j=0,\ldots,\frac{d-4}{2}$, and $v_k$, $k\in\mathbb N\cup\{0\}$, appearing in Equation \eqref{Eq: expansion of U,V,U',Vprime} are the restrictions of the Hadamard coefficients of $H$ on a geodesically convex normal neighbourhood $\mathcal{U}^\prime$ such that $\mathcal{U} \doteq \mathcal{U}^\prime\cap\mcM\neq\emptyset$. 

More precisely, we obtain a family of transport equations with prescribed initial data. These can be expressed in terms of the coinciding point limits of the underlying coefficients, namely $[u_j]$ and $[v_j]$, where we recall that
\begin{equation}\label{Eq: Coinding point limit on U}
		[\cdot]:C^\infty(\mathcal{U}\times\mathcal{U})\to\mathcal{U},\quad F(x,y)\mapsto [F](x) \doteq F(x,x).
\end{equation}
In turn, since the equation for each of the coefficients $u_j, v_k$ depends on the preceding term $u_{j-1},v_{k-1}$ hence forming a set of recursion relations, consistency entails that only $[u_0]$ is free to be chosen. Covariance and physical consistency requires to select its value so to be the same as in Minkowski spacetime, that is $[u_0]=1$. The outcome is known as the {\em (directed) Hadamard recursion relations}.  

In the case under scrutiny, these are identical to the corresponding ones known for the Hadamard parametrix on globally hyperbolic spacetimes with empty boundary since the directed component is not sensible to the presence of the boundary, contrary to the reflected counterpart. For this reason we do not derive them referring to Section \ref{Sec: Hadamard States} and to the literature for further details, see, {\it e.g.}, \cite{Decanini:2005eg, Garabedian_1964}. We limit ourselves to reporting them for completeness:

\begin{flalign} 
	&\begin{cases}\label{Eq: relations for U even dimension ch3}
		2\sigma^\mu \partial_\mu u_0 + (\sigma^{\mu}{}_{\mu}-d) u_0 = 0, \\
		[u_0] = 1, \\\\
		Pu_j + (2j+4-d)\sigma^\mu \partial_\mu u_{j+1} + \big[(j+1)(2j+\sigma^\mu{}_{\mu} + 4-2d) + \left(1-\frac{d}{2}\right) (\sigma^{\mu}{}_{\mu} -d)\big] u_{j+1} = 0, \\
		[u_{j+1}] = -\frac{[Pu_j]}{2j+4-d}, \hspace{0.2cm} 0\le j \le \frac{d}{2}-3, 
	\end{cases}&
\end{flalign}    

\begin{flalign} \label{Eq: relations for V even dimension ch3}  
	&\begin{cases}
		Pu_{\frac{d}{2}-2} + 2\sigma^\mu \partial_\mu v_0 + (\sigma^\mu{}_{\mu}-2)v_0 = 0, \\
		[v_0] = -\frac{[Pu_{\frac{d}{2}-2}]}{d-2}, \\\\
		Pv_k + 2(k+1) \sigma^\mu \partial_\mu v_{k+1} + (k+1)(\sigma^\mu{}_{\mu} +2k) v_{k+1} = 0, \\
		[v_{k+1}] = - \frac{[Pv_k]}{(k+1)(d+2k)}, \hspace{0.2cm} k \in \mathbb{N}\cup\{0\}.
	\end{cases}&
\end{flalign}

Observe that, if $d=\dim\mcM=2$, there is no contribution from the $U$-component of $H$ and, hence, only the $V$-term survives. In this case one must replace the initial condition in Equation \eqref{Eq: relations for V even dimension ch3} with $[v_0]=1$. In the following corollary we summarize two remarkable properties of the Hadamard coefficients of the directed parametrix, the first proven in \cite{Moretti_2000}.

\begin{cord}\label{Cor: Symmetry Directed Hadamard Coefficients}
Let $\mathcal{U}^\prime$ be a geodesically convex normal neighbourhood of $\mcM'$ and let $\mathcal{U} \doteq \mathcal{U}^\prime\cap\mcM\neq\emptyset$. Let $\{u_j\}_{j=0,\dots,\frac{d-4}{2}}$, $\{v_k\}_{k\in\mathbb{N}\cup\{0\}}$ be the Hadamard recursion coefficients as per Equations \eqref{Eq: relations for U even dimension ch3} and \eqref{Eq: relations for V even dimension ch3}. Then they are smooth on $\mathcal{U}\times\mathcal{U}$ and they are symmetric, that is 
		$$u_j(x,y)=u_j(y,x)\quad\mathrm{and}\quad v_k(x,y)=v_k(y,x).$$
\end{cord}

\noindent Observe that this last corollary applies also to neighbourhoods with a non-empty intersection with $\partial\mcM$ since the properties are all inherited from the corresponding ones in the ambient spacetime $(\mcM^\prime,g^\prime)$.

\begin{remark}\label{Rem: Convergence of U and V Series}
	As already mentioned in Section \ref{Sec: local Hadamard form half-space} in the analysis of half-Minkowski spacetime, the series in Equation \eqref{Eq: expansion of U,V,U',Vprime} are asymptotic. Focusing on $U$ and $V$, if the underlying manifold is analytic and if $\mathcal{U}$ is the restriction to $\mcM^\prime$ of a causally convex, geodesic neighbourhood $\mathcal{U}^\prime$, then one can establish convergence to an analytic function \cite[Thm. 4.3.1]{Friedlander_1975}. 
\end{remark}

For the reflected coefficients we cannot draw automatically the same conclusions of Remark \ref{Rem: Convergence of U and V Series}. Therefore, in the following, we establish an ancillary result which will allow us to conclude that the expansion for $V^\prime$ in Equation \eqref{Eq: expansion of U,V,U',Vprime} is asymptotic. Observe that the series for $U^\prime$ consists of finitely many terms, hence well-posedness is guaranteed \emph{a priori}. We also stress that the proof of the following lemma is an adaptation to the case in hand of a Borel summation argument as discussed for example in \cite[Thm. 1.2.6]{Hormander_1990}.

\begin{lemd}\label{Lem: Reflected asymptotic summation}
Let $\Omega^{\mathrm H}_{1,\alpha}$ be a one-reflection Hadamard branch domain as per Definition \ref{Def: One-reflection Hadamard branch domain} and let $\mathcal Z_{1,\alpha}$ be as per Equation \eqref{Eq: Z} setting $N=1$. Fix $(x_0,y_0)\in\mathcal Z_{1,\alpha}\cap\Omega^{\mathrm H}_{1,\alpha}$ and denoting by $p\in\partial\mcM$ the corresponding reflection point, there exists
\begin{enumerate}
\item $\mathcal{K}_0\Subset\Omega^{\mathrm H}_{1,\alpha}$ a relatively compact open neighbourhood containing $(x_0,y_0)$ and such that $d\sigma_{-,1,\alpha}\neq 0$ thereon. 
\item $\mathcal{K}_\partial\subset\mcM\times\mathring{\mcM}$, a relatively compact open neighbourhood containing $(p,y_0)$
and in turn contained in the open neighbourhood established by item {\em 2.} of Assumption \ref{Ass: Finite regular reflections}.
\end{enumerate}
Denoting by $\mathcal K$ either $\mathcal K_0$ or $\mathcal K_\partial$, for any $\{a_k\}_{k\in\mathbb N\cup\{0\}}\subset C^\infty(\mathcal{K})$, there exists $A\in C^\infty(\mathcal{K})$ such that, for every $M\geq0$,
$$A-\sum_{k=0}^{M}a_k\sigma_{-,1,\alpha}^k=\sigma_{-,1,\alpha}^{M+1}R_M,$$
where $R_M\in C^\infty(\mathcal{K})$.
\end{lemd}

\begin{proof}
Since Proposition \ref{Prop: Reflected null branch atlas} entails that $d\sigma_{-,1,\alpha}\neq0$ on $\mathcal{Z}_{1,\alpha}$, we can choose a relatively compact open subset $\mathcal{K}_0\Subset\Omega^{\mathrm H}_{1,\alpha}$ containing $(x_0,y_0)$ and such that, thereon, $d\sigma_{-,1,\alpha}\neq 0$. Focusing on the reflection point $p\in\partial\mcM$, item {\em 2.} of Assumption \ref{Ass: Finite regular reflections} entails that we can choose $\mathcal{K}_\partial$ in such a way that $\sigma_{-,1,\alpha}$ is smooth thereon. Items {\em 1.} and {\em 2.} of Lemma
\ref{Lem: Matching N-reflected Synge world functions} combined with the third item in Definition \ref{Def: Standard Static Spacetime} yield
$$\sigma_{-,1,\alpha}(p,y_0)=\sigma(p,y_0)=0\quad\mathrm{and}\quad\partial_z\sigma_{-,1,\alpha}(p,y_0)=-\partial_z\sigma(p,y_0)\neq 0,$$
where $z$ is a boundary function such that $\partial_z$ is the inward pointing vector at $p$ normal to $\partial\mcM$. Hence, we can choose $\mathcal K_\partial$ so that $d\sigma_{-,1,\alpha}\neq 0$ thereon.

Let now $\mathcal K$ denote either $\mathcal K_0$ or $\mathcal K_\partial$. In the latter case, we implicitly employ Gaussian normal coordinates centred at $p\in\partial\mcM$ and we extend both $\sigma_{-,1,\alpha}$ and each $a_k$, $k\in\mathbb{N}\cup\{0\}$, smoothly across $z=0$ hence working in a suitable neighbourhood of $\mcM^\prime\times\mcM$. In either case on $\mathcal{K}$ we can promote $r \doteq \sigma_{-,1,\alpha}$ to be a local coordinate and $\mathcal{K}\cap\mathcal{Z}_{1,\alpha}$ corresponds to the locus $r=0$. Denoting the remaining coordinates collectively as $\zeta=(\zeta^1,\dots,\zeta^{2d-1})$, $d=\dim\mcM$, for every $j\geq0$ we can set $b_j(\zeta)\doteq\left.\partial_r^j\left(\sum_{k=0}^{j}a_k(r,\zeta)r^k\right)\right|_{r=0}.$
After multiplying by a cut-off $\chi(\zeta)$ equal to one on a smaller relatively compact neighbourhood of $(x_0,y_0)$ we are exactly in the setting of \cite[Thm.~1.2.6]{Hormander_1990}. This entails the existence of a smooth function
$A(r,\zeta)$ such that
$$\left.\partial_r^jA(r,\zeta)\right|_{r=0}=b_j(\zeta),\qquad j\geq0.$$
For every $M\geq 0$ 
$$S_M(r,\zeta)\doteq\sum_{k=0}^{M}a_k(r,\zeta)r^k,\Longrightarrow\left.\partial_r^j(A-S_M)\right|_{r=0}=0,
\qquad 0\leq j\leq M.$$
Using Taylor's formula we can infer the existence of $R_M\in C^\infty(\mathcal{K})$ such that
$$A-S_M=r^{M+1}R_M.$$
This is the sought conclusion.
\end{proof}

\paragraph{Expansion of the Reflected Hadamard Parametrix.}  We now focus on $H^{\mathrm{ref}}_{\kappa;1,\alpha}$ in Equation \eqref{Eq: Reflected Hadamard Parametrix} and we establish transport equations for the coefficients of $U^\prime,V^\prime$ in Equation \eqref{Eq: expansion of U,V,U',Vprime}. The main difference from the preceding case is that initial conditions will be replaced by compatibility constraints with the coefficients of $U$ and $V$, which codify the Robin boundary conditions. As already specified. we work on a one-reflection Hadamard branch domain $\Omega^{\mathrm H}_{1,\alpha}$ and we suppress the branch labels from $\sigma_{-,1,\alpha}$ and from the reflected coefficients if no confusion can arise. Near the reflection point we choose Gaussian normal coordinates, with $z=0$ on $\partial\mcM$ and $\partial_z$ coinciding with the inward pointing, normalized and normal vector field. Equation \eqref{Eq: Derivative operators with sigma, sigma-} entails that

\begin{flalign}\label{Eq: PHR ch3}
	\notag PH^{\mathrm{ref}}_\kappa &=  \left(1- \frac{d}{2} \right) \big[ 2 (\sigma_-)^\mu \partial_\mu u'_0 + ((\sigma_-)^{\mu}{}_{\mu} -d) u'_0] \sigma_-^{-\frac{d}{2}} \\
	&+ \notag \sum_{j=0}^{\frac{d}{2} - 3}  \big[Pu'_j +(4+2j-d) (\sigma_-)^{\mu}\partial_{\mu} u'_{j+1} + (j+1)(2j + (\sigma_-)^{\mu}{}_{\mu} + 4 - 2d) u'_{j+1} \\
	& \notag + \left(1-\frac{d}{2} \right) ((\sigma_-)^{\mu}{}_{\mu} -d) u'_{j+1}\big] \sigma_-^{j-\frac{d}{2} + 1} + \notag \big[ Pu'_{\frac{d}{2}-2} + 2 \sigma_-^\mu \partial_\mu v'_0 + ((\sigma_-)^{\mu}{}_{\mu} -2) v'_0\big] \sigma_-^{-1} \\ &+  \sum_{k=0}^{\infty} \big[Pv'_k + 2 (k+1) (\sigma_-)^\mu \partial_\mu v'_{k+1}+ (k+1)(2k + (\sigma_-)^{\mu}_{\mu}) v'_{k+1} \big] \sigma_-^k \ln(\sigma_-)
\end{flalign}
In order for $PH^{\mathrm{ref}}_\kappa$ to lie in $C^\infty(\Omega^{\mathrm H}_{1,\alpha})$, one must require that the coefficients of the singular terms in Equation \eqref{Eq: PHR ch3} vanish. Yet, one cannot supplement the ensuing transport equations with initial conditions in terms of coinciding point limits, rather one needs to assign the behaviour of the coefficients at $\partial\mcM$. To this end, we evaluate 

\begin{flalign} 
\label{Eq: derivative BC ch3}
 \notag       \partial_z(H+H^{ref}_\kappa) & \big|_{z=0} \simeq \left(1- \frac{d}{2}\right) (u_0 - u'_0) (\partial_z \sigma) \sigma^{-\frac{d}{2}} \bigg\vert_{z=0} \\ &+ \notag \sum_{j=0}^{\frac{d}{2} - 3} \big[\partial_z(u_j+ u'_j) + \frac{1}{2} (2j+4-d)(u_{j+1} - u'_{j+1}) (\partial_z \sigma)\big] \sigma^{j-\frac{d}{2} + 1} \bigg\vert_{z=0} \\&+ \notag \big[\partial_z (u_{\frac{d}{2} -2} - u'_{\frac{d}{2} -2}) + (v_0 - v'_0) (\partial_z \sigma) \big] \sigma^{-1} \bigg\vert_{z=0} \\ &+ \sum_{k=0}^{\infty}   \big[ \partial_z(v_k + v'_k) + (k+1) (v_{k+1} - v'_{k+1}) (\partial_z \sigma)\big] \sigma^k \ln(\sigma) \bigg\vert_{z=0}, 
\end{flalign}
where $\simeq$ denotes that we are omitting on the right-hand side all smooth contributions and
\begin{flalign} 
\label{Eq: k term in BC}        \kappa(H+H^{\mathrm{ref}}_\kappa) \big|_{z=0} &= \kappa \sum_{j=0}^{\frac{d}{2} -2} (u_j + u_j') \sigma^{j - \frac{d}{2} + 1} \bigg\vert_{z=0} + \kappa \sum_{k=0}^{\infty} (v_k + v'_k) \sigma^k \ln(\sigma) \bigg\vert_{z=0},
\end{flalign}
where we exploited that, on account of Lemma \ref{Lem: Properties of Reflected Geodesic Distance}, $\sigma \vert_{z=0} = \sigma_- \vert_{z=0}$ and $\partial_z \sigma_- \vert_{z=0} = - \partial_z \sigma \vert_{z=0}$.  To derive the boundary conditions satisfied by the coefficients $\{u_j'\}_{j=0}^{\frac{d-4}{2}}$ and $\{v_k'\}_{k=0}^{\infty}$, we compare the same orders in powers of $\sigma_-$.

\noindent In view of these considerations we can infer that the Hadamard recursion relations for the coefficients $U^\prime,V^\prime$. The zeroth-order reads 
\begin{equation}\label{Eq: recursion order 0}
	\begin{cases}
	2 \sigma_-^\mu \partial_{\mu} u'_0 + ((\sigma_-)^{\mu}{}_{\mu} -d) u'_0= 0, \\
	u'_0 |_{z=0} = u_0 |_{z=0}.
	\end{cases}
\end{equation}

\begin{remark}\label{Rem: solution of u'0}
Observe that, while Equation \eqref{Eq: recursion order 0} and the following Equation \eqref{Eq: recursion for U', V' ch3} are structurally identically to their counterpart in half-Minkowski spacetime studied in Section \ref{Sec: local Hadamard form half-space}, one can expect marked differences at the level of solutions. In particular, on $(\bH^d,\eta)$ it turned out that $u_0=u^\prime_0$ if $d>2$. On a generic background among those admitted by our assumptions, this is no longer guaranteed, as one can realize by a close inspection of Equation \eqref{Eq: relations for U even dimension ch3} combined with Lemma \ref{Lem: Properties of Reflected Geodesic Distance}. As a matter of fact it turns out that
$$(\sigma_-)^\mu{}_\mu=\sigma^\mu{}_\mu-2K\nabla_z\sigma-2K^{\mu\nu}\frac{\nabla_\mu\sigma\nabla_\nu\sigma}{\nabla_z\sigma},$$
where the term at the denominator cannot vanish due to the no-glancing hypothesis. Here $K_{\mu\nu}$ is the extrinsic curvature at $\partial\mcM$ and $K$ its trace. Yet an explicit solution of Equation \eqref{Eq: recursion order 0} can be written in terms of the {\em reflected van-Vleck Morette determinant}, namely 
\begin{equation}\label{Eq: Reflected Van-Vleck-Morette Determinant}
	u^\prime_0(x,y)=\Delta^\frac{1}{2}(x,y),\quad\Delta(x,y) \doteq \frac{|\det(-\nabla_\mu\nabla_{\nu^\prime}\sigma_-(x,y))|} {|g_x|^{\frac{1}{2}}|g_y|^{\frac{1}{2}}},
\end{equation}
where $|g_x|,|g_y|$ are the absolute values of the determinant of the metric at the endpoints $(x,y)\in\Omega^{\mathrm H}_{1,\alpha}$, while $\nabla_{\nu^\prime}$ denotes a derivative in the second entry of $\sigma_-$. First of all, we observe that, in view of the regularity of the underlying $1$-reflected branch chart, namely Definitions \ref{Def: Regular reflected datum} and \ref{Def: Regular reflected branch chart}, together with the endpoint variation identity in Lemma \ref{Lem: Properties of Reflected Geodesic Distance}, the mixed Hessian $\nabla_\mu\nabla_{\nu^\prime}\sigma_-$ is non-degenerate. Secondly, a slight generalization of \cite[Sec. 7.2]{Poisson_2011}, entails that, since $\sigma_-$ satisfies the eikonal equation \eqref{Eq: Eikonal Equation for sigma_-}, then
$$d=(\sigma_-)^\mu{}_\mu+\sigma^\mu\ln(u^\prime_0)_\mu.$$
Hence one can reapply verbatim the derivation in \cite[Section 14.2]{Poisson_2011} to infer that 
$$2 \sigma_-^\mu \partial_{\mu} u'_0 + ((\sigma_-)^{\mu}{}_{\mu} -d) u'_0= 0.$$
In order to verify the boundary condition for $u^\prime_0$ in Equation \eqref{Eq: recursion for U', V' ch3}, we fix $x\in\partial\mcM$ and $y\in\mathring{\mcM}$. Using item {\em 3b.} in Lemma \ref{Lem: Properties of Reflected Geodesic Distance}, we can infer that 
$$|\det(-\nabla_\mu\nabla_{\nu^\prime}\sigma_-)|=|\det(-\nabla_\mu\nabla_{\nu^\prime}\sigma)|.$$
The absolute value cancels the sign switch in the $z$-derivative of the Synge world function and of its reflected counterpart. Since $u_0$ has the same functional form of $u^\prime_0$ with $\sigma_-$ replaced by $\sigma$ this entails the sought relation, namely $\left.u^\prime_0\right|_{z=0}=\left.u_0\right|_{z=0}$. 
\end{remark}

\noindent The higher order coefficients are:

\begin{equation} 
\label{Eq: recursion for U', V' ch3}
    \begin{cases}
        Pu'_j + (2j+4-d) \sigma_-^\mu \partial_\mu u'_{j+1} +\big[ (j+1)(2j+4 + (\sigma_-)^\mu{}_{\mu} -2d)+  \\ + \left(1 - \frac{d}{2}\right)((\sigma_-)^{\mu}{}_{\mu} -d) \big] u'_{j+1} = 0, \\
        (\partial_z+\kappa) (u_j+u'_j) |_{z=0} + \frac{1}{2}(2j+4-d)(\partial_z \sigma) (u_{j+1}-u'_{j+1})|_{z=0} = 0 ,\hspace{0.2cm} 0 \le j \le \frac{d}{2}-3, \\\\
        Pu'_{\frac{d}{2}-2} + 2\sigma_-^\mu \partial_\mu v'_0 + ((\sigma_-)^\mu{}_{\mu}-2) v'_0 = 0, \\
        (\partial_z+\kappa) (u_{\frac{d}{2}-2} + u'_{\frac{d}{2}-2}) |_{z=0} + (\partial_z \sigma) (v_0-v'_0) |_{z=0} = 0, \\\\
        Pv'_k + 2(k+1) \sigma_-^\mu \partial_\mu v'_{k+1} + (k+1)((\sigma_-)^\mu{}_{\mu} + 2k)v'_{k+1} = 0, \\
        (\partial_z+\kappa)(v_k+v^\prime_k)|_{z=0}+(k+1)\partial_z\sigma(v_{k+1}-v'_{k+1})|_{z=0}=0,\hspace{0.2cm} k\in \mathbb{N}\cup\{0\}.
    \end{cases}
\end{equation}

Having established the Hadamard recursion relations for the reflected branch, we can combine them with Lemma \ref{Lem: Reflected asymptotic summation} to conclude the existence of the functions $U^\prime$ and $V^\prime$ in Equation \eqref{Eq: Reflected Hadamard Parametrix}.

\begin{propd}\label{Prop: Existence one-reflection reflected coefficients even}
Given $\dim\mcM=d\geq 4$ even, setting $\Omega^{\mathrm H}_{1,\alpha}$ as per Definition \ref{Def: One-reflection Hadamard branch domain} and fixing $(x_0,y_0)\in\mathcal{Z}_{1,\alpha}\cap\Omega^{\mathrm H}_{1,\alpha}$ Equations \eqref{Eq: Reflected Van-Vleck-Morette Determinant} and \eqref{Eq: recursion for U', V' ch3} admit unique smooth solutions 
$$\{u'_j\}_{j=0,\ldots,\frac{d-4}{2}},\qquad\{v'_k\}_{k\in\mathbb N\cup\{0\}}$$ on a suitable relatively compact open neighbourhood $\mathcal{K}\subset\Omega^{\mathrm{H}}_{1,\alpha}$. Hence there exists $U^\prime,V^\prime\in C^\infty(\mathcal{K})$ such that
$$U'\doteq\sum_{j=0}^{\frac{d-4}{2}}u'_j\sigma_-^j\quad\mathrm{and}\quad V'\sim\sum_{k=0}^{\infty}v'_k\sigma_-^k,$$
where $\sim$ denotes an asymptotic expansion. If $d=2$, the same conclusion holds for $V'$.
\end{propd}

\begin{proof}
The proof is logically divided into two separate steps, existence of the coefficients with prescribed properties and identification of the functions $U^\prime, V^\prime$.

\vskip .2cm

{\em Step 1:} Given $p\in\partial\mcM$ the reflection point associated with $(x_0,y_0)$ in agreement with Definition \ref{Def: One-reflection Hadamard branch domain} and $z$ a boundary function such that the inward pointing normal vector at $p$ is $\partial_z$, item {\em 2.} of Lemma \ref{Lem: Matching N-reflected Synge world functions} entails that 
$\partial_z\sigma(p,y)\neq 0$ and $\partial_z\sigma_-(p,y)=-\partial_z\sigma(p,y)\neq 0$. By continuity and considering the open subset $\mathcal{K}_\partial\subset\mcM\times\mathring{\mcM}$ including the point $(p,y_0)$ chosen as in the proof of Lemma \ref{Lem: Reflected asymptotic summation}, these inequalities hold true also on $\mathcal{K}_\partial$.

This entails that the vector field $X_-\doteq\sigma_-^\mu\partial_\mu$ in Equation \eqref{Eq: recursion for U', V' ch3} is non-characteristic at the boundary corresponding to $z=0$, since $\sigma^z\neq 0$. In other words Equation \eqref{Eq: recursion for U', V' ch3} is a collection of first-order equations with boundary data determined by the Robin matching conditions.
Considering $d\geq 4$ and recalling that Equation \eqref{Eq: recursion order 0} determines  $u^\prime_0$ we proceed by induction. Suppose that $u^\prime_j$ has been constructed for $0\leq j\leq\frac{d}{2}-3$. The corresponding Robin matching condition in Equation \eqref{Eq: recursion for U', V' ch3} yields
$$u^\prime_{j+1}|_{z=0}=u_{j+1}|_{z=0}+\frac{2(\partial_z+\kappa)(u_j+u^\prime_j)|_{z=0}}{(2j+4-d)\partial_z\sigma|_{z=0}}.$$
Since the denominator does not vanish the transport equation for $u^\prime_{j+1}$ takes the form
$$(2j+4-d)\sigma_-^\mu\partial_\mu(u^\prime_{j+1})+a_j u'_{j+1}=-Pu'_j,$$
where $a_j$ is the smooth coefficient in Equation \eqref{Eq: recursion for U', V' ch3}. Since $\sigma_-^\mu\partial_\mu$ is non-characteristic at $z=0$, this transport equation admits a unique smooth solution with the prescribed boundary value, see, {\it e.g.}, \cite[Chap 1. Sec. 5]{FritzJohn1982}. Without loss of generality we can choose the domain of smoothness as $\mathcal{K}$, the same set in the proof of Lemma \ref{Lem: Reflected asymptotic summation}. In particular this entails that the iterative procedure yields all coefficients $u'_0,\ldots,u'_{\frac{d}{2}-2}$ and they are smooth in the first entry up to the boundary located at $z=0$.

Switching to $v^\prime_0$, the matching boundary condition yields
$$v^\prime_0|_{z=0}=v_0|_{z=0}+\frac{(\partial_z+\kappa)(u_{\frac{d}{2}-2}+u^\prime_{\frac{d}{2}-2})|_{z=0}}	{\partial_z\sigma|_{z=0}}.$$
As above Equation \eqref{Eq: recursion for U', V' ch3} entails existence of a smooth solution for $v^\prime_0$ in $\mathcal{K}$. The same induction procedure used for $u^\prime_j$ can be now applied to infer existence of the smooth coefficients $v^\prime_k$, particularly up to the boundary in the first entry at $z=0$.

\vskip .2cm

{\em Step 2:} Since the expansion of $U'$ is finite, the function $U^\prime\doteq\sum_{j=0}^{\frac{d-4}{2}}u^\prime_j\sigma_-^j$ exists and it is smooth. We focus hence on the family of smooth coefficients $\{v^\prime_k\}_{k\geq 0}$. Under the given hypotheses we can apply Lemma \ref{Lem: Reflected asymptotic summation} with $a_k=v^\prime_k$, concluding the existence of $V^\prime\in C^\infty(\mathcal{K})$ such that, for every $M\geq0$,
\begin{equation}\label{Eq: VM}
V^\prime-V^\prime_M \doteq V^\prime-\sum_{k=0}^{M}v^\prime_k\sigma_-^k=\sigma_-^{M+1}R_M,
\end{equation}
where $R_M \in C^\infty(\mathcal{K})$. Recall that $\mathcal{K}$ is chosen as in the proof of Lemma \ref{Lem: Reflected asymptotic summation}. This is the sought statement.
Moreover, denoting by $p\in\partial\mcM$ the reflection point associated with $(x_0,y_0)$, the coefficients $u'_j$, $v'_k$ and the amplitudes $U^\prime$, $V^\prime$ can be chosen to admit smooth extensions to a suitable neighbourhood of $(p,y_0)$ in $\mcM\times\mathring{\mcM}$. Thereon, Equation \eqref{Eq: VM} holds true with $R_M$ smooth up and including point at the boundary in the first entry. We conclude by observing that the case $d=2$ can be dealt by following the same procedure and therefore we omit the proof.
\end{proof}

\begin{remark}\label{Rem: Symmetry of the Reflected Hadamard Coefficients}
Given a one-reflection Hadamard branch domain $\Omega^{\mathrm H}_{1,\alpha}$ and assuming that $\mcM$ is even dimensional, Proposition \ref{Prop: Existence one-reflection reflected coefficients even} entails that Equation \eqref{Eq: recursion for U', V' ch3} establishes existence of smooth Hadamard coefficients $\{u^\prime_j\}_{j=1,\dots,\frac{d-4}{2}}$, $\{v^\prime_k\}_{k\in\mathbb{N}\cup\{0\}}$ abiding by the boundary condition in the first entry. Yet, one cannot conclude that these coefficients are symmetric and it does not seem possible to easily adapt the reasoning in \cite{Moretti_2000} due to the the presence of the boundary condition. We do not address the problem of proving the symmetry of the remaining coefficients in this paper, since we expect it to be a long detour from our main goal.
\end{remark}

\subsubsection{Hadamard Recursion Relations: Odd Dimensional Case} \label{Sec: Hadamard Recursion Relations: Odd Dimensions}
In this subsection we assume that the dimension $d$ of underlying manifold $\mcM$ is odd. Since the procedure is, {\em mutatis mutandis}, structurally identical to the even dimensional one, we limit ourselves to reporting the main identities without delving into their derivation. Also in this case there is no reason to disambiguate between the $\pm i\epsilon$-prescription in the directed or reflected component of the Hadamard parametrix, hence we omit it. As before, given a one-reflection Hadamard branch domain $\Omega^{\mathrm H}_{1,\alpha}$, we consider the following expansions
\begin{equation} \label{Eq: expansion of U,V,U',V' odd ch3}
	\begin{cases}
		U(x,y) \sim \sum_{j=0}^{\infty} u_j (x,y) \sigma^j(x,y) \\
		U'(x,y) \sim \sum_{j=0}^{\infty} u'_j (x,y) \sigma_-^j(x,y)
	\end{cases},
\end{equation}
where $\sim$ denotes an asymptotic expansion. As in the even scenario the coefficients of $U$ are the restriction to $\mathcal{U}=\mathcal{U}^\prime\cap\mcM$ of the standard Hadamard coefficient, where $\mathcal{U}^\prime$ is a geodesically convex, normal neighbourhood of the ambient globally hyperbolic spacetime $(\mcM^\prime,g^\prime)$ with empty boundary. Similarly to the preceding section, the coefficients $\{u_j\}_{j\in\mathbb{N}}$ must abide by the standard Hadamard recursion relations, namely
\begin{equation} \label{Eq: relations for U odd dimension ch3}
	 \begin{cases}
        2\sigma^\mu \partial_\mu u_0 + (\sigma^{\mu}{}_{\mu}-d) u_0 = 0, \\
        [u_0] = 1, \\\\
        Pu_j + (2j+4-d)\sigma^\mu \partial_\mu u_{j+1} + \big[(j+1)(2j+\sigma^\mu{}_{\mu} + 4-2d) + \left(1-\frac{d}{2}\right) (\sigma^{\mu}{}_{\mu} -d)\big] u_{j+1} = 0, \\
        [u_{j+1}] = -\frac{[Pu_j]}{2j+4-d}, \hspace{0.2cm}  j \ge 0.
    \end{cases}
\end{equation}    
Their smoothness and symmetry, see \cite{Moretti_2000}, are inherited directly from the known properties on $\mathcal{U}^\prime$. Focusing instead on $U^\prime$ we end up with
\begin{equation} 
	\label{Eq: recursion for U', V' odd}
	\begin{cases}
		2 \sigma_-^\mu \partial_{\mu} u'_0 + ((\sigma_-)^{\mu}{}_{\mu} -d) u'_0= 0, \\
        u'_0 |_{z=0} = u_0 |_{z=0}, \\\\
        Pu'_j + (2j+4-d) \sigma_-^\mu \partial_\mu u'_{j+1} +\big[ (j+1)(2j+4 + (\sigma_-)^\mu{}_{\mu} -2d) \\ + \left(1 - \frac{d}{2}\right)(\sigma_-^{\mu}{}_{\mu} -d) \big] u'_{j+1} = 0, \\
        (\partial_z+\kappa) (u_j+u'_j) |_{z=0} + \frac{1}{2}(2j+4-d)(\partial_z \sigma) (u_{j+1}-u'_{j+1})|_{z=0} = 0 ,\hspace{0.2cm} j \ge 0, 
	\end{cases}
\end{equation}

\begin{remark}\label{Rem: Symmetry of the Reflected Hadamard Coefficients - odd scenario}
As in the even dimensional case,  particularly Remark \ref{Rem: solution of u'0}, we can infer right away that $u^\prime_0$ is the reflected van-Vleck Morette determinant,
$$u^\prime_0(x,y)=\Delta_-^\frac{1}{2}(x,y),\quad\Delta_-(x,y) \doteq \frac{|\det(-\nabla_\mu\nabla_{\nu^\prime}\sigma_-(x,y))|} {|g_x|^{\frac{1}{2}}|g_y|^{\frac{1}{2}}}.$$
\end{remark}

\noindent Similarly to the even dimensional case we can deduce the existence both of a smooth solution for each $u^\prime_j$ and of a smooth function $U^\prime$ as per Equation \eqref{Eq: expansion of U,V,U',V' odd ch3} in the sense of an asymptotic expansion. The proof of the following statement is identical to that of Proposition \ref{Prop: Existence one-reflection reflected coefficients even} and, hence, we omit it.

\begin{propd}\label{Prop: Existence one-reflection reflected coefficients odd}
Given $\dim\mcM=d\geq 3$ odd, setting $\Omega^{\mathrm H}_{1,\alpha}$ as per Definition \ref{Def: One-reflection Hadamard branch domain} and fixing $(x_0,y_0)\in\mathcal{Z}_{1,\alpha}\cap\Omega^{\mathrm H}_{1,\alpha}$ Equation \eqref{Eq: recursion for U', V' odd} admits unique smooth solutions $\{u^\prime_j\}_{j\in\mathbb N\cup\{0\}}$ on a suitable relatively compact open neighbourhood $\mathcal{K}_0\subset\Omega^{\mathrm{H}}_{1,\alpha}$. Furthermore there exists $U^\prime\in C^\infty(\mathcal{O})$ such that
\begin{equation}\label{Eq: UprimeN}
U'\sim \sum_{j=0}^\infty u^\prime_j\sigma_-^j,
\end{equation}
where $\sim$ denotes an asymptotic expansion. Moreover, denoting by $p\in\partial\mcM$ the reflection point associated with $(x_0,y_0)$, both the coefficients $u^\prime_j$, $j\in\mathbb{N}\cup\{0\}$ and $U^\prime$ can be chosen smooth on a suitable relatively open compact subset $\mathcal{K}_\partial\subset\mcM\times\mathring{\mcM}$ including $(p,y_0)$. Thereon, for every $M\geq 0$,
$$U^\prime-\sum_{j=0}^{M}u^\prime_j\sigma_-^j=\sigma_-^{M+1}R_M,$$
with $R_M\in C^\infty(\mathcal{K}_\partial)$.
\end{propd}

\begin{remark}\label{Rem: No symmetry Hadamard Coefficients odd}
Proposition \ref{Prop: Existence one-reflection reflected coefficients odd} establishes the existence on a one-reflection Hadamard branch domain $\Omega^{\mathrm H}_{1,\alpha}$ of smooth Hadamard coefficients $\{u^\prime_j\}_{j\in\mathbb{N}\cup\{0\}}$ abiding by the boundary condition in the first entry. Yet, as in the even dimensional case, we cannot conclude that they are symmetric.
\end{remark}

\subsubsection{Parametrix and Pauli-Jordan Propagator} Combining Equation \eqref{Eq: Directed Hadamard Parametrix} with Propositions \ref{Prop: Existence one-reflection reflected coefficients even} and \ref{Prop: Existence one-reflection reflected coefficients odd} we have established the existence of smooth functions $U^\prime,V^\prime$ with a prescribed asymptotic expansion. They are compatible with Equation \eqref{Eq: Reflected Hadamard Parametrix} in Definition \ref{Def: Local Hadamard State ch3} although we have still to address two key compatibility issues. On the one hand  $H|_{\Omega^{\mathrm H}_{1,\alpha}}(x,y)+H^{\mathrm{ref}}_{\kappa;1,\alpha}(x,y)$ must be shown to be a Robin parametrix modulo smooth terms. Once more we shall study this issue in the case of a single reflection, commenting subsequently on the extension to the general scenario. On the other hand we must establish that the antisymmetric part of this parametrix can be chosen to coincide with the Pauli-Jordan propagator $G_\kappa$ as per Proposition \ref{Prop: Existence Robin propagators}.

Given $(x_0,y_0)\in\mathcal Z_{1,\alpha}\cap\Omega^{\mathrm H}_{1,\alpha}$ we fix $\mathcal{K}\Subset\Omega^{\mathrm H}_{1,\alpha}$ a relatively compact open subset as in the proof of Lemma \ref{Lem: Reflected asymptotic summation}. Herein the functions $U^\prime,V^\prime$ as per Propositions \ref{Prop: Existence one-reflection reflected coefficients even} or \ref{Prop: Existence one-reflection reflected coefficients odd} exist. Henceforth, unless stated otherwise, we shall be working only on $\mathcal{K}$. Furthermore, for convenience of the notation, we set
\begin{equation}\label{Eq: H+}
\mathsf{H}_{\kappa;1,\alpha}^+\doteq H+H^{\mathrm{ref}}_{\kappa;1,\alpha},
\end{equation}
where the $+$ sign on the left-hand side is a placeholder to remind us that we have chosen the $i\epsilon$-prescription in Equations \eqref{Eq: Directed Hadamard Parametrix} and \eqref{Eq: Reflected Hadamard Parametrix}. We recall that this choice is also motivated by the connection with the requirement of selecting future pointing covectors in Equation \eqref{Eq: Hadamard WF set Robin}.

We denote by $\mathsf{H}_{\kappa;1,\alpha}^{-}=H^-+H^{\mathrm{ref},-}_{\kappa;1,\alpha}$ the distributions whose integral kernels are as per Equations \eqref{Eq: Directed Hadamard Parametrix} and \eqref{Eq: Reflected Hadamard Parametrix}. Observe that being both $U,V,U^\prime,V^\prime$ as well as $\sigma,\sigma_-$ real-valued functions
$$\mathsf{H}_{\kappa;1,\alpha}^-=\overline{\mathsf{H}_{\kappa;1,\alpha}^+},$$ where $\overline{(\cdot)}$ denotes complex conjugation. We define for later convenience
\begin{equation}\label{Eq: One-reflection causal Hadamard kernel}
E_{\kappa;1,\alpha}\doteq -i\left(\mathsf{H}_{\kappa;1,\alpha}^+-\mathsf{H}_{\kappa;1,\alpha}^-\right) = E^{\mathrm{dir}}_{\kappa;1,\alpha}+E^{\mathrm{ref}}_{\kappa;1,\alpha},
\end{equation}
where the directed and reflected components are the sum of the counterparts in $\mathsf{H}_{\kappa;1,\alpha}^\pm$. 

\noindent We start by addressing the first of these two issues, whose proof relies on recollecting the already established results.

\begin{propd}\label{Prop: Robin Parametrix Verified}
Under the standing assumptions of Section \ref{Sec: Local Hadamard form and Recursion Relations}, there exists a relatively compact open subset $\mathcal{K}\subseteq\mcM\times\mathring{\mcM}$ such that $\mathsf{H}_{\kappa;1,\alpha}^\pm\in\mathcal{D}^\prime(\mathcal{K}\times\mathcal{K})$ and
$$P_x\mathsf{H}_{\kappa;1,\alpha}^\pm\in C^\infty(\mathcal{K}),\qquad\left.\mathcal B_{\kappa,x}\mathsf{H}_{\kappa;1,\alpha}^\pm\right|_{\partial\mcM}\in C^\infty(\mathcal{K}_\partial),$$
where $P_x=(P\otimes\mathbb{I})$ while $\mathcal{B}_{\kappa,x}\doteq(\nabla_{\mathsf n}+\kappa \mathbb{I})\otimes\mathbb{I}$ is the operator implementing the Robin boundary condition in the first entry with the convention of Definition \ref{Def: Robin Hadamard two-point function}.	
\end{propd}

\begin{proof}
We focus on $H_{\kappa;1,\alpha}^+$ being the reasoning for $H_{\kappa;1,\alpha}^-$ identical, barring minor modifications, and we choose $\mathcal{K}$ as in the proof of Lemma \ref{Lem: Reflected asymptotic summation}. Hence all functions involved can be evaluated at $\partial\mcM$ in the first entry being smooth thereon. This applies also to $\sigma$ and $\sigma_-$, see item {\em 1.} and {\em 2.} in Lemma \ref{Lem: Matching N-reflected Synge world functions}. Comparing with Equation \eqref{Eq: H+}, the first contribution to $\mathsf{H}_{\kappa;1,\alpha}^{\pm}$ is the restriction to $\mathcal{K}$ of the standard Hadamard parametrix on the ambient spacetime introduced in Equation \eqref{Eq: Boundaryless Parametrix}. Hence, $P_x H\in C^\infty(\mathcal{K})$, see, {\it e.g.}, \cite{Radzikowski_1996,Radzikowski_1996_1}. 

Focusing on $H^{\mathrm{ref}}_{\kappa;1,\alpha}$, the second contribution, and assuming that $\dim\mcM=d\geq 4$ is even, we denote by $V^\prime_M$ the truncation at order $M$ of the asymptotic expansion of $V^\prime$, see Equation \eqref{Eq: VM}. Equation \eqref{Eq: recursion for U', V' ch3} entails that all singular terms arising from the action of $P_x$ vanish, while the associated Robin matching conditions yield the same conclusion after applying $\mathcal B_{\kappa,x}$ at $\partial\mcM$.
	
By Lemma \ref{Lem: Reflected asymptotic summation}, Equation \eqref{Eq: VM} entails, in particular, that $V^\prime-V^\prime_M=\sigma_-^{M+1}R_M$, with $R_M\in C^\infty(\mathcal{K})$. Hence, when applying $P_x$, the worst singular term in $P_xH^{\mathrm{ref}}_{\kappa;1,\alpha}$ is of the form $R^{M-1}\sigma_-^M\ln\sigma_-$, the preceding ones being cancelled by the Hadamard recursion relations. This term is therefore of class $C^{M-2}$, but $M$ can be chosen arbitrarily large. This implies that the corresponding remainder is of class $C^m$ for every $m\in\mathbb N$. A similar reasoning and conclusion can be drawn working with $\mathcal{B}_{\kappa,x}$. In other words 
$$P_x\mathsf{H}_{\kappa;1,\alpha}^+\in C^\infty(\mathcal{K})\quad\mathrm{and}\quad\left.\mathcal B_{\kappa,x}\mathsf{H}_{\kappa;1,\alpha}^+\right|_{\partial\mcM}\in C^\infty(\mathcal{K}_\partial),$$
where $\mathcal{K}_\partial$ denotes the realization of $\mathcal{K}$ introduced in the proof of Lemma \ref{Lem: Reflected asymptotic summation}. For $d$ odd or $d=2$ the same line of reasoning leads to an identical conclusion.
\end{proof}

\noindent In the following key proposition, we establish the existence of a connection between the choice of a Robin Hadamard parametrix and the underlying Pauli-Jordan propagator. We stress the relevance of this consistency condition both for its application to the realm of mathematical physics, in connection to the existence of covariant quantization schemes for Bosonic scalar field theories, and for its key r\^ole in establishing our main result, Theorem \ref{Thm: Global-to-Local curved}.

\begin{propd}\label{Prop: One-reflection Robin parametrix and causal propagators}
Under the standing assumptions of Section \ref{Sec: Local Hadamard form and Recursion Relations}, there exists a relatively compact open subset $\mathcal{K}\subseteq\mcM\times\mathring{\mcM}$ such that the following two statements hold true:
\begin{enumerate}
\item There exists $K^\pm_{\kappa;1,\alpha}\in\mathcal{D}^\prime(\mathcal{K}\times\mathcal{K})$ such that, at the level of integral kernel 
\begin{equation}\label{Eq: One-reflection causal parametrices}
K^-_{\kappa;1,\alpha}(x,y)\doteq\Theta\bigl(t(x)-t(y)\bigr)E_{\kappa;1,\alpha}(x,y)\; \mathrm{and}\;		K^+_{\kappa;1,\alpha}\doteq-\Theta\bigl(t(y)-t(x)\bigr)E_{\kappa;1,\alpha}(x,y),
\end{equation}
where $t:\mcM\to\mathbb{R}$ is the underlying time function. These distributions satisfy
$$P_xK^\pm_{\kappa;1,\alpha}=\left.\delta_{\operatorname{Diag}_2(\mathring{\mcM})}\right|_{\mathcal{K}}+R^\pm\quad\mathrm{and}\quad
\left.\mathcal B_{\kappa,x}K^\pm_{\kappa;1,\alpha}\right|_{\partial\mcM}=B^\pm,$$
where $R^\pm,B^\pm\in C^\infty(\mathcal{K})$ while $\operatorname{Diag}_2(\mathring{\mcM})=\{(x,x)\;|\;x\in\mathring{\mcM}\}$.
\item Let $G^\pm_\kappa$ be the exact advanced and retarded Robin propagators obtained out of Proposition \ref{Prop: Existence Robin propagators} combined with Equation \eqref{Eq: Gpm from Gkappa}. Given $(x_0,y_0)\in\mathcal Z_{1,\alpha}\cap\Omega^{\mathrm H}_{1,\alpha}$, there exists $\mathcal{K}^\prime\Subset\mathcal{K}$ such that
\begin{equation}\label{Eq: Local Pauli-Jordan one-reflection}
G^\pm_\kappa|_{\mathcal{K}^\prime}-K^\pm_{\kappa;1,\alpha}|_{\mathcal{K}^\prime}\in C^\infty(\mathcal{K}^\prime)\Longrightarrow G_\kappa|_{\mathcal{K}^\prime}-E_{\kappa;1,\alpha}|_{\mathcal{K}^\prime}\in C^\infty(\mathcal{K}^\prime),
\end{equation}
where $G_\kappa=G^-_\kappa-G^+_\kappa$.
\end{enumerate}
\end{propd}

\begin{proof}
We prove the two items separately.
	
\vskip .2cm
	
{\em Item 1:}  Here we employ a microlocal argument. More precisely, starting from Equation \eqref{Eq: One-reflection causal Hadamard kernel}, for any $d=\dim\mcM\geq 2$, Proposition \ref{Prop: Robin Parametrix Verified} entails that $P_xE_{\kappa;1,\alpha}$ is smooth. This implies that $$\operatorname{WF}(E_{\kappa;1,\alpha})\subseteq\operatorname{Char}(P_x)=\{(x,k_x,y,k_y)\in \mathring{T}^*(\mathring{\mcM}\times\mathring{\mcM})\;|\; g_x(k_x,k_x)=0)\}.$$
	In other words $k_x$ is a lightlike covector and, since $\operatorname{WF}(\Theta(t(x)-t(y))$ only contains timelike covectors, we can apply Theorem \ref{Thm: Hormander criterion}, to infer existence of the sought $K^\pm_{\kappa;1,\alpha}\in\mathcal{D}^\prime(\mathcal{K}\times\mathcal{K})$. Focusing on the action of $P_x$, we recall Equation \eqref{Eq: H+}. Using the properties of second order normally hyperbolic partial differential operators on a globally hyperbolic spacetime with empty boundary, see, {\it e.g.}, \cite{Baer_2007}, we can infer that, on a relatively compact subset $\mathcal{K}$ as that of the proof of Lemma \ref{Lem: Properties of Reflected Geodesic Distance}, denoting by $E^{\operatorname{dir}}_{\kappa;1,\alpha}$ the contribution to $E_{\kappa;1,\alpha}$ coming from the directed Hadamard parametrix $H$, this coincides up to smooth terms with the Pauli-Jordan propagator $G'$ of the Klein-Gordon operator $P'$ on $(\mcM^\prime,g^\prime$). Hence, 
$$P_xE^{\operatorname{dir}}_{\kappa;1,\alpha}=\delta_{\operatorname{Diag}_2(\mathring{\mcM})}|_{\mathcal K} + R_{\operatorname{dir}},$$
where $R_{\operatorname{dir}}\in C^\infty(\mathcal{K})$. Denoting by $E^{\operatorname{ref}}_{\kappa;1,\alpha}$ the contribution to $E_{\kappa;1,\alpha}$ coming from the reflected component, we can observe that Equation \eqref{Eq: Reflected Hadamard Parametrix} combined with the choice of $\mathcal{K}$ as per Lemma \ref{Lem: Regularity endpoint map} entails that
$$\operatorname{supp}(E^{\operatorname{ref}}_{\kappa;1,\alpha})\subseteq\{(x,y)\in\mathcal{K}\;|\;\sigma_-(x,y)\leq 0\}.$$
Furthermore, since Proposition \ref{Prop: Robin Parametrix Verified} entails that $P_x(E^{\operatorname{ref}}_{\kappa;1,\alpha})\in C^\infty(\mathcal{K})$, the only singularities in $P_x(\Theta\bigl(t(x)-t(y)\bigr)E_{\kappa;1,\alpha}(x,y))$ can occur when $t(x)=t(y)$. Yet, a direct inspection of Definition \ref{Def: Reflected Synge's world function} unveils that $\sigma_-(x,y)\leq 0$ implies that $t(x)\neq t(y)$. The same conclusion can be drawn for $\Theta\bigl(t(y)-t(x)\bigr)E_{\kappa;1,\alpha}(x,y)$.

Focusing on the boundary condition, Proposition \ref{Prop: Globally Hyperbolic w boundary} entails that, on a globally hyperbolic spacetime with a timelike boundary $\nabla t$ is tangent to $\partial\mcM$. Hence $\mathsf n(t)=0$, where $\mathsf n$ is the inward pointing normal vector field to $\partial\mcM$.	Consequently 
$$\left.\mathcal B_{\kappa,x}K^\pm_{\kappa;1,\alpha}\right|_{\partial\mcM}=\pm\Theta\bigl(\pm(t(x)-t(y))\bigr)	\left.\mathcal{B}_{\kappa,x}E_{\kappa;1,\alpha}\right|_{\partial\mcM}.$$
On account of Proposition \ref{Prop: Robin Parametrix Verified}, $\left.\mathcal{B}_{\kappa,x}E_{\kappa;1,\alpha}\right|_{\partial\mcM}\in C^\infty(\mathcal{K}_\partial)$, where $\mathcal K_\partial$ is one of the realization of $\mathcal{K}$ as per Lemma \ref{Lem: Reflected asymptotic summation}. Moreover, extending the reasoning used in the previous point, we can infer that 
$$\operatorname{supp}(E_{\kappa;1,\alpha})\subseteq\{(x,y)\in\mathcal{K}\;|\;\sigma(x,y)\leq 0\;\mathrm{or}\;\sigma_-(x,y)\leq 0\}.$$
Since the restriction to $\partial\mcM$ entails that $x\in\partial\mcM$, while $y\in\mathring{\mcM}$, the support condition implies that $t(x)\neq t(y)$. This establishes that the Heaviside function does not yield a singular contribution, hence the sought conclusion.
	
\vskip .2cm
	
{\em Item 2:} On account of the previous item, working still on $\mathcal{K}$ chosen as above and setting $D^\pm\doteq G^\pm_\kappa-K^\pm_{\kappa;1,\alpha}$, 
$$P_xD^\pm=-R^\pm,\quad\mathrm{and}\quad\left.\mathcal B_{\kappa,x}D^\pm\right|_{\partial\mcM}=-B^\pm.$$
We show that we can find suitable smooth correcting terms to $D^\pm$ which make the right-hand side of these two identities vanish. To start with and, shrinking if necessary the underlying domain $\mathcal{K}$, we choose $\chi\equiv\chi(z)\in C^\infty_0([0,\epsilon))$, $\epsilon>0$ so that $\chi=0$ in a neighbourhood of $z=0$ while $\partial_z\chi|_{z=0}=1$. Defining $Q^\pm\doteq-\chi(z)B^\pm$,	it holds that
$$\left.\mathcal B_{\kappa,x}Q^\pm\right|_{z=0}=-B^\pm \Longrightarrow\left.\mathcal B_{\kappa,x}(D^\pm-Q^\pm)\right|_{\partial\mcM}=0.$$
Hence, setting $F^\pm \doteq -R^\pm-P_xQ^\pm$ and introducing $D_Q^\pm \doteq D^\pm-Q^\pm$, we are left with a Robin boundary value problem:
\begin{equation}\label{Eq: Auxiliary Robin Problem}
P_xD_Q^\pm=F^\pm\quad\mathrm{and}\quad B_{\kappa,x}D_Q^\pm=0.
\end{equation}
Given $(x_0,y_0)\in\mathcal Z_{1,\alpha}\cap\Omega^{\mathrm H}_{1,\alpha}$, first we fix $\mathcal{K}\subset\mathring{\mcM}\times\mathring{\mcM}$ as in the proof of Lemma \ref{Lem: Reflected asymptotic summation}. Subsequently we choose a relatively compact subset $\mathcal{K}^\prime\Subset\mathcal{K}$ and a cutoff function $\chi\in C^\infty_0(\mathcal{K})$ such that $\chi=1$ on $\mathcal{K}^\prime$. Replacing $F^\pm$ with $F^\pm_\chi \doteq \chi F^\prime$ in Equation \eqref{Eq: Auxiliary Robin Problem}, we obtain a compactly supported, smooth source. Hence a corresponding solution is 
$$Q^\pm_\chi=G^\pm_{\kappa,x}(F^\pm_\chi),$$
where $G^\pm_{\kappa,x}$ is the Robin advanced/retarded propagators as per Proposition \ref{Prop: Existence Robin propagators} combined with Equation \eqref{Eq: Gpm from Gkappa}. The subscript $x$ indicates that the propagator is acting on the first entry of $F^\pm_\chi$. Furthermore $Q^\pm_\chi$ is smooth and it coincides on $\mathcal{K}^\prime$ with $Q^\pm$. Hence we have found a solution of Equation \eqref{Eq: Auxiliary Robin Problem} and the proof is concluded.	
\end{proof}

\begin{remark}\label{Rem: No symmetry needed causal construction}
	Proposition \ref{Prop: One-reflection Robin parametrix and causal propagators} does not require symmetry of the reflected Hadamard coefficients. Equation \eqref{Eq: One-reflection causal Hadamard kernel} compares the two boundary values of the same kernel and it does not involve transposition or branch reversal. 
\end{remark}

\noindent As a byproduct of our analysis we can also establish for later convenience the singular structure both of $\mathsf{H}^\pm_{\kappa;1,\alpha}$ and of $K^\pm_{\kappa;1,\alpha}$. 

\begin{cord}\label{Cor: WF One-Reflection}
	Under the standing assumptions of Section \ref{Sec: Local Hadamard form and Recursion Relations}, let $(x_0,y_0)\in\mathcal Z_{1,\alpha}\cap\Omega^{\mathrm H}_{1,\alpha}$. Consider a causally convex Cauchy neighbourhood $\mathcal{N}$ as per Definition \ref{Def: Cauchy neighbourhood} and let $\mathcal K\Subset\Omega^{\mathrm H}_{1,\alpha}\cap\mathcal{N}$ be a relatively compact open neighbourhood containing $(x_0,y_0)$ as in the proof of Lemma \ref{Lem: Regularity endpoint map}. Then it holds that
	\begin{equation}\label{Eq: WF one-reflection reflected causal kernel}
		\operatorname{WF}\!\left(E^{\mathrm{ref}}_{\kappa;1,\alpha}|_{\mathcal K}\right)
		=\left(\mathcal N^*\mathcal Z_{1,\alpha}\setminus\{\boldsymbol 0\}\right)\cap T^*\mathcal K.
	\end{equation}
	while	
	\begin{equation}\label{Eq: WF one-reflection Hadamard kernel}
		\operatorname{WF}\!\left(\mathsf{H}^+_{\kappa;1,\alpha}|_{\mathcal K}\right)=\left(		C^{\triangleright,\mathrm{dir}}_{b,\mathcal K}\cup\Lambda^{\triangleright}_{1,\alpha}\right)\cap T^*\mathcal K,
		\quad\operatorname{WF}\!\left(\mathsf{H}^-_{\kappa;1,\alpha}|_{\mathcal K}\right)=\left(		C^{\triangleleft,\mathrm{dir}}_{b,\mathcal K}\cup\Lambda^{\triangleleft}_{1,\alpha}\right)	\cap T^*\mathcal K.
	\end{equation}
where $\Lambda^{\triangleright}_{1,\alpha}$ is as per Equation \eqref{Eq: Branchwise reflected conormal relation} setting $N=1$, while $\Lambda^{\triangleleft}_{1,\alpha}$ is defined similarly, though requiring that $\lambda(t(x)-t(y))<0$. At the same time $C^{\triangleright,\mathrm{dir}}_{b,\mathcal K}$ is the restriction to $T^*\mathcal{K}$ of Equation \eqref{Eq: Directed null relation in N}, while $C^{\triangleleft,\mathrm{dir}}_{b,\mathcal K}$ is defined similarly, though requiring that $k_x$ is past directed.
\end{cord}

\begin{proof}
Choosing $\mathcal{K}$ sufficiently small, Equation \eqref{Eq: WF one-reflection reflected causal kernel} is a byproduct of item {\em 2.} of Proposition \ref{Prop: One-reflection Robin parametrix and causal propagators}	which entails that on $T^*\mathcal{K}$, $\operatorname{WF}\!\left(E^{\mathrm{ref}}_{\kappa;1,\alpha}|_{\mathcal K}\right)=\operatorname{WF}\!\left(G_\kappa\right)$. The latter has been computed in Theorem \ref{Thm: WF of Propagators}. In view of Remark \ref{Rem: Full Directed and Reflected Singularities} it comprises two contributions, one from the directed and one from the reflected components. On account of Equations \eqref{Eq: One-reflection causal Hadamard kernel} and \eqref{Eq: H+} combined with Definitions \ref{Def: Directed Hadamard Parametrix} and \ref{Def: Local Hadamard State ch3}, we can infer that $\operatorname{singsupp}(E^{\mathrm{dir}}_{\kappa;1,\alpha}|_{\mathcal{K}})\cap\operatorname{singsupp}(E^{\mathrm{ref}}_{\kappa;1,\alpha}|_{\mathcal{K}})=\emptyset$ and hence their wavefront sets are disjoint. Since the directed component accounts for $C^{\mathrm{dir}}_{\mathsf b,\mathcal{K}}$, the second accounts for $\Lambda^{\mathrm{ref}}_{\mathcal{K}}:=\Lambda^{\mathrm{ref}}_{\mathcal{N}}\cap T^*\mathcal{K}$. Comparing with Equation \eqref{Eq: Branchwise reflected conormal relation}, we obtain Equation \eqref{Eq: WF one-reflection reflected causal kernel}.

We need to prove Equation \eqref{Eq: WF one-reflection Hadamard kernel} and we focus only on $\mathsf{H}^+_{\kappa;1,\alpha}|_{\mathcal{K}}$ since the identity concerning $\mathsf{H}^-_{\kappa;1,\alpha}|_{\mathcal{K}}$ follows suit. Equation \eqref{Eq: H+} entails that $\mathsf{H}^+_{\kappa;1,\alpha}|_{\mathcal{K}}$ is the sum between the directed and the reflected parametrix $H$ and $H^{\mathrm{ref}}_{\kappa;1,\alpha}$. Comparing Equations \eqref{Eq: Directed Hadamard Parametrix} and \eqref{Eq: Reflected Hadamard Parametrix} we can infer that $\operatorname{singsupp}(H)\cap\operatorname{singsupp}(H^{\mathrm{ref}}_{\kappa;1,\alpha})=\emptyset$, the first being subordinated to the equation $\sigma(x,y)=0$, while the second to $\sigma_-(x,y)=0$. Hence on $T^*\mathcal{K}$
$$\operatorname{WF}(\mathsf{H}^+_{\kappa;1,\alpha})=\operatorname{WF}(H)\cup\operatorname{WF}(H^{\mathrm{ref}}_{\kappa;1,\alpha}).$$
The wavefront set of the directed component is nothing but $C^{\triangleright,\mathrm{dir}}_{\mathsf b,\mathcal{K}}$, the restriction to $\mathcal{K}$ of that of the Hadamard parametrix associated to the two-point correlation function of Klein-Gordon field on $(\mcM^\prime,g^\prime)$, see, {\it e.g.}, \cite{Radzikowski_1996,Radzikowski_1996_1}. We focus on $H^{\mathrm{ref}}_{\kappa;1,\alpha}$. We recall that $\mathcal{K}$ has been devised so that, thereon, we may use coordinates $(r,\zeta)$ such that
$$r=\sigma_-(x,y),$$
while $\zeta=(\zeta^1,\dots,\zeta^{2d-1})$, $d=\dim\mcM$, denotes the remaining ones. Moreover $\tau(x,y)\doteq t(x)-t(y)\neq 0$ on the locus $r=0$.  Recalling that the wavefront set of a distribution is invariant under diffeomorphisms and, hence, under coordinate reparametrization of a distribution, it is legit to work with these coordinates. Furthermore, we observe that, as a direct consequence of \cite[8.1.8]{Hormander_1990} and of the explicit form of the Fourier transform in the $(r,\zeta)$-coordinates, for $\beta>0$, the homogeneous distributions $r_+^{-\beta} \doteq \lim\limits_{\epsilon\to 0^+}(r+i\epsilon\tau)^{-\beta}\in\mathcal{D}^\prime(\mathcal{K}\times\mathcal{K})$ have the following singular structure
\begin{equation}\label{Eq: WFaux1}
\mathrm{WF}\!\left(r_+^{-\beta}\right)=\left\{(0,\lambda,w,0)\in T^*(\mathcal{K}\times\mathcal{K})\setminus\{\boldsymbol{0}\}\;|\;\lambda \tau(0,w)>0\right\}.
\end{equation}
whereas, setting $\ln (r_+) \doteq \lim\limits_{\epsilon\to 0^+}\ln (r+i\epsilon\tau)$,
\begin{equation}\label{Eq: WFaux2}
\mathrm{WF}\!\left(\ln(r_+)\right)=\left\{(0,\lambda,w,0)\in T^*(\mathcal{K}\times\mathcal{K})\setminus\{\boldsymbol{0}\}\;|\;\lambda \tau(0,w)>0\right\}.
\end{equation}
This last identity descends from two observations. The first is that we can read $\ln(r_+)$ as the pull-back to $T^*\mathcal{K}$ of the one-dimensional distribution $\ln (x_+) \doteq \lim\limits_{\epsilon\to 0^+}\ln (x+i\epsilon)$ under the map $\pi:\mathcal{K}\to\mathbb{R}$ such that $\pi(r,\zeta)=r$. Observing that in one dimension $\operatorname{WF}(\ln(x_+))=\operatorname{WF}(x_+^{-1})$, Theorem \ref{Thm: properties of the wavefront set} yields the inclusion $\subseteq$ in Equation \eqref{Eq: WFaux2}. Observing that $r_+^{-1}=\partial_r\ln(r_+)$ yields the converse inclusion combining Equation \eqref{Eq: WFaux1} with $\operatorname{WF}(Pu)\subseteq\operatorname{WF}(u)$ for every $u\in\mathcal{D}^\prime(\Omega)$, $\Omega\subseteq\bR^d$, and for $P$ a differential operator. Restoring $r=\sigma_{-,1,\alpha}(x,y)$, it turns out that $(0,\zeta)$ are the pairs $(x,y)\in\mathcal{K}\times\mathcal{K}$ such that $\sigma_{-,1,\alpha}(x,y)=0$, $x\in J^+(y)\cup J^-(y)$. Furthermore $\lambda$ becomes $\lambda d\sigma_{-,1,\alpha}(x,y)=(k_x,-k_y)$ where $k_x=\lambda d_x\sigma_{-,1,\alpha}$ and $k_y=-\lambda d_y\sigma_{-,1,\alpha}$. Observe that, if $y\in J^+(x)$, $\tau(x,y)<0$ and, hence $d_x\sigma_{-,1,\alpha}$ is past-directed, that is $\lambda<0$. This entails that $\lambda d_x\sigma_{-,1,\alpha}$ is future-directed and, with a similar reasoning, the same holds true if $x\in J^+(y)$. 
In other words we have shown that 
$$\mathrm{WF}(H^{\mathrm{ref}}_{\kappa,1,\alpha})\subseteq\Lambda^{\triangleright}_{1,\alpha}.$$
Here the inclusion is byproduct of Equation \eqref{Eq: Reflected Hadamard Parametrix} which entails that, for $d>2$ even
$$\operatorname{WF}(H^{\mathrm{ref}}_{\kappa;1,\alpha})\subseteq\operatorname{WF}\left(\frac{U^\prime}{\sigma_{-,\epsilon}^{\frac{d-2}{2}}}\right)\cup\operatorname{WF}\left(V^\prime\ln\left(\frac{\sigma_{-,\epsilon}}{\zeta^2}\right)\right).$$
Furthermore Proposition \ref{Prop: Existence one-reflection reflected coefficients even} entails that $U'$ is a finite linear combination of positive powers of $\sigma_-$ such that the first coefficient $u_0$ is never vanishing on $\mathcal{K}$, see Remark \ref{Rem: solution of u'0}. Hence $U^\prime\sigma_{-,\epsilon}^{\frac{2-d}{2}}$ contributes to the wavefront set as per Equation \eqref{Eq: WFaux1}. \emph{Mutatis mutandis} a similar conclusion can be drawn for $d=2$ or for $d$ odd. 

In order to prove the opposite inclusion, we can proceed by contradiction as, for example, in the proof of Theorem \ref{Thm: WF of Propagators}. As a matter of fact, assume that there exists $(x,k_x,y,-k_y)\in\Lambda^{\triangleright}_{1,\alpha}$ which does not lie in $\mathrm{WF}(H^{\mathrm{ref}}_{\kappa,1,\alpha})$. Consequently it cannot lie in $\mathrm{WF}(H^+_{\kappa;1,\alpha})$. Since $P_xH^+_{\kappa;1,\alpha}\in C^\infty(\mathcal{K})$ as per Proposition \ref{Prop: Robin Parametrix Verified}, we can use once more the propagation of singularities as proven in \cite{Melrose_1978} to transport $(x,k_x)$ to $(y,k_y)$ inferring that $(y,k_y,y,-k_y)\notin\mathrm{WF}(\mathsf{H}^+_{\kappa;1,\alpha})$. Yet, since this point lies in $\mathrm{WF}(H)$, the directed Hadamard parametrix, and since, by construction, $\mathrm{WF}(H)\cap\mathrm{WF}(H^{\mathrm{ref}}_{\kappa,1,\alpha})=\emptyset$, then we have obtained the sought contradiction.
\end{proof}

\noindent We need one last result concerning the interplay between the kernels studied in Corollary \ref{Cor: WF One-Reflection} and those, one would obtain considering the reversed branch.

\begin{cord}\label{Cor: One-reflection reversal covariance}
Under the same assumptions of Corollary \ref{Cor: WF One-Reflection}, let $\alpha^{\rm op}$ be the reversed branch as per Remark \ref{Rem: Reversed reflected branch}. Let $\mathcal K\Subset\Omega^{\mathrm H}_{1,\alpha}$ be as in Corollary \ref{Cor: WF One-Reflection} and set $\mathcal K^{\rm op}\doteq\{(y,x)\mid (x,y)\in\mathcal K\}$. It holds that
\begin{equation}\label{Eq: One-reflection reversal covariance}
\left(\mathsf{H}^+_{\kappa;1,\alpha}|_{\mathcal K}\right)^T-\mathsf{H}^-_{\kappa;1,\alpha^{\rm op}}|_{\mathcal{K}^{\rm op}}\in C^\infty(\mathcal{K}^{\rm op})\; \mathrm{and}\; \left(\mathsf{H}^-_{\kappa;1,\alpha}|_{\mathcal{K}}\right)^T	-\mathsf{H}^+_{\kappa;1,\alpha^{\rm op}}|_{\mathcal{K}^{\rm op}}\in C^\infty(\mathcal{K}^{\rm op}),
\end{equation}
where, at the level of integral kernels, $\left(\mathsf{H}^\pm_{\kappa;1,\alpha}\right)^T(x,y)\doteq \mathsf{H}^\pm_{\kappa;1,\alpha}(y,x)$.
\end{cord}

\begin{proof}
Using item {\em 2.} of Proposition \ref{Prop: One-reflection Robin parametrix and causal propagators}, applied to the branches $\alpha$ and $\alpha^{\rm op}$, we can infer that
$$G_\kappa-E_{\kappa;1,\alpha}\in C^\infty(\mathcal{K})\quad\mathrm{and}\quad G_\kappa-E_{\kappa;1,\alpha^{\rm op}}\in C^\infty(\mathcal{K}^{\rm op}).$$
Yet, as a consequence of Equation \eqref{Eq: Spectral Gkappa}, the Pauli-Jordan propagator is antisymmetric, that is $G_\kappa^T=-G_\kappa$. In other words $E_{\kappa;1,\alpha}^T+E_{\kappa;1,\alpha^{\rm op}}\in C^\infty(\mathcal{K}^{\rm op})$. Motivated by Equation \eqref{Eq: One-reflection causal Hadamard kernel}, we introduce the kernels
$$\mathsf A\doteq\left(\mathsf{H}^+_{\kappa;1,\alpha}\right)^T-\mathsf{H}^-_{\kappa;1,\alpha^{\rm op}}\quad\mathrm{and}\quad	\mathsf B\doteq\left(\mathsf{H}^-_{\kappa;1,\alpha}\right)^T-\mathsf{H}^+_{\kappa;1,\alpha^{\rm op}}.$$
Then $\mathsf{B} - \mathsf{A}=i(E_{\kappa;1,\alpha^{\rm op}}+E^T_{\kappa;1,\alpha})\in C^\infty(\mathcal{K}^{\rm op})$. On account of Corollary \ref{Cor: WF One-Reflection} and Equation \eqref{Eq: Cotangent branch reversal}, $\operatorname{WF}(\mathsf A)$ can contain only past-directed covectors in the first entry, while $\operatorname{WF}(\mathsf B)$ can contain only future-directed ones. In other words $\operatorname{WF}(\mathsf A)\cap\operatorname{WF}(\mathsf B)=\emptyset$, but since $\mathsf A + \mathsf B$ is smooth, the algebraic identities $\mathsf A =(\mathsf A + \mathsf B)- \mathsf B$ and $\mathsf B=(\mathsf A+ \mathsf B)- \mathsf A$ entail that both $\mathsf A$ and $\mathsf B$ have empty wavefront set. Hence they are smooth, thereby proving Equation \eqref{Eq: One-reflection reversal covariance}.
\end{proof}

\begin{remark}\label{Rem: Observation on Ref}
We observe that the conclusion of Corollary \ref{Cor: Symmetry Directed Hadamard Coefficients} holds true also if we restrict the attention only to the reflected component, since the contribution of the directed Hadamard parametrix as per Equation \eqref{Eq: Directed Hadamard Parametrix} cancel out. Indeed, by the symmetry of the directed Hadamard coefficients, we can infer that $(H^\pm)^T=H^\mp$. In other words
$$\left(H^{\mathrm{ref},+}_{\kappa;1,\alpha}\right)^T-H^{\mathrm{ref},-}_{\kappa;1,\alpha^{\rm op}}\in C^\infty(\mathcal{K}^{\rm op})\quad\mathrm{and}\quad\left(H^{\mathrm{ref},-}_{\kappa;1,\alpha}\right)^T-H^{\mathrm{ref},+}_{\kappa;1,\alpha^{\rm op}}\in C^\infty(\mathcal{K}^{\rm op}).$$
\end{remark}

\begin{remark}\label{Rem: Reversal without coefficient symmetry}
We stress once more that Corollary \ref{Cor: One-reflection reversal covariance} neither requires nor implies symmetry of the reflected Hadamard coefficients.
\end{remark}

\subsubsection{Finite-reflection Hadamard branch chains} In the preceding part of this section, we assumed the existence of only a single reflection. In the following, instead, we extend our analysis to an arbitrary, though finite, number of reflections, also in agreement with the idea at the heart of Assumption \ref{Ass: Finite regular reflections}. We start by generalizing Definition \ref{Def: One-reflection Hadamard branch domain}.

\begin{definition}\label{Def: N-reflection Hadamard branch domain}
Let $(\mathcal V_{N,\alpha},\Omega_{N,\alpha})$, $\alpha \in \mathbb{N}$, be a regular $N$-reflected branch chart as per Definition \ref{Def: Regular reflected branch chart}. We call an open subset
$$\Omega^{\mathrm H}_{N,\alpha}\Subset\Omega_{N,\alpha}$$
an \textbf{$N$-reflection Hadamard branch domain} if, taking into account Equation \eqref{Eq: Z}, for every	$(x,y)\in\mathcal Z_{N,\alpha}\cap\Omega^{\mathrm{H}}_{N,\alpha}$ and every reflection point $x_j$ of $\gamma^{(x,y)}_{N,\alpha}$, the incoming and outgoing branchwise Synge functions $\sigma^{\mathrm{in}}_{j,N,\alpha}$ and 	$\sigma^{\mathrm{out}}_{j,N,\alpha}$ as per Equation \eqref{Eq: Incoming outgoing reflected Synge functions} admit smooth one-sided extensions to a common neighbourhood of $(x_j,y)$ as per Lemma \ref{Lem: Matching N-reflected Synge world functions}.
\end{definition}

Observe that the existence of $\Omega^{\mathrm H}_{N,\alpha}$ does not require any additional assumption since, being $N$ finite, Condition \emph{2.} of Assumption \ref{Ass: Finite regular reflections} allows one to shrink $\Omega_{N,\alpha}$ so that the requirement in Definition \ref{Def: N-reflection Hadamard branch domain} holds simultaneously at every reflection point. 

\begin{definition}\label{Def: Branchwise reflected Hadamard kernel}
Given an $N$-reflection Hadamard branch domain $\Omega^{\mathrm H}_{N,\alpha}$ as per Definition \ref{Def: N-reflection Hadamard branch domain} we define
\begin{equation}\label{Eq: Branchwise reflected iepsilon phase}
\sigma_{-,N,\alpha,\pm\epsilon}(x,y)\doteq\sigma_{-,N,\alpha}(x,y)\pm i\epsilon\bigl(t(x)-t(y)\bigr)+\epsilon^2,\quad\epsilon>0,
\end{equation}
where $t$ is the underlying time function. A \textbf{branchwise reflected Hadamard kernel} associated with $(N,\alpha)$ is a distribution $H^{\mathrm{ref}}_{\kappa;N,\alpha}\equiv H^{\mathrm{ref},+}_{\kappa;N,\alpha}\in\mathcal{D}^\prime(\Omega^{\mathrm H}_{N,\alpha})$ such that, at the level of integral kernels
\begin{flalign}\label{Eq: Branchwise reflected Hadamard kernel}
H^{\mathrm{ref},\pm}_{\kappa;N,\alpha}(x,y)&\doteq\lim_{\epsilon\to 0^+}\frac{\Gamma\!\left(\frac{d}{2}-1\right)}		{2(2\pi)^{\frac{d}{2}}}\left(\frac{U^\prime_{N,\alpha}(x,y)}{\sigma_{-,N,\alpha,\pm\epsilon}(x,y)^{\frac{d-2}{2}}} + \right. \notag \\ & \left. + \delta_d V^\prime_{N,\alpha}(x,y)\ln\!\left(\frac{\sigma_{-,N,\alpha,\pm\epsilon}(x,y)}{\zeta^2}\right)\right),
\end{flalign}
where $U'_{N,\alpha},V'_{N,\alpha}\in C^\infty(\Omega^{\mathrm H}_{N,\alpha})$, while $\delta_d$ is as in Definition \ref{Def: Local Hadamard State ch3}. If $d=2$, the $U^\prime$-term is omitted. In addition, we set
\begin{equation}\label{Eq: Branchwise reflected causal kernel}
E^{\mathrm{ref}}_{\kappa;N,\alpha}\doteq -i\left(H^{\mathrm{ref},+}_{\kappa;N,\alpha}-	H^{\mathrm{ref},-}_{\kappa;N,\alpha}\right).
\end{equation}
\end{definition}

\vskip .2cm

\noindent Given $(x,y)\in\mathcal Z_{N,\alpha}\cap\Omega^{\mathrm H}_{N,\alpha}$, we denote by $x_0,\ldots,x_{N-1}$ the reflection points of $\gamma^{(x,y)}_{N,\alpha}$, see Equation \eqref{Eq: GammaN}. Using Equations \eqref{Eq: sigmajin} and \eqref{Eq: sigmajout}, at the $j$-th reflection we set
\begin{equation}\label{Eq: Incoming outgoing branchwise Hadamard kernels}
H^{\mathrm{in},\pm}_{\kappa;j,N,\alpha}\doteq H^{\mathrm{ref},\pm}_{\kappa;N-j,\alpha^{\mathrm{in}}_j},\qquad	H^{\mathrm{out},\pm}_{\kappa;j,N,\alpha}\doteq
\begin{cases}
H^{\mathrm{ref},\pm}_{\kappa;N-j-1,\alpha^{\mathrm{out}}_j},&j=0,\ldots,N-2,\\
H^\pm,&j=N-1.
\end{cases}
\end{equation}
where $H^\pm$ are the Hadamard kernels of Equation \eqref{Eq: Directed Hadamard Parametrix}. We also set
$$E^{\mathrm{in/out}}_{\kappa;j,N,\alpha}\doteq -i\left(H^{\mathrm{in/out},+}_{\kappa;j,N,\alpha}-H^{\mathrm{in/out},-}_{\kappa;j,N,\alpha}\right).$$
We call the collection in Equation \eqref{Eq: Incoming outgoing branchwise Hadamard kernels} the \textbf{Hadamard branch chain} generated by $(N,\alpha)$. At the $j$-th reflection the incoming member has $N-j$ remaining reflections, while the outgoing member has one reflection fewer.

Considering the kernels in Equation \eqref{Eq: Incoming outgoing branchwise Hadamard kernels}, we denote their smooth amplitudes by $U^{\mathrm{in/out}}_{j,N,\alpha}$ and $V^{\mathrm{in/out}}_{j,N,\alpha}$ and their formal Hadamard coefficients by $u^{\mathrm{in/out}}_{r;j,N,\alpha}$ and $v^{\mathrm{in/out}}_{r;j,N,\alpha}$. In dimension $d>2$ even,
$$U^{\mathrm{in/out}}_{j,N,\alpha}=\sum_{r=0}^{\frac{d}{2}-2}u^{\mathrm{in/out}}_{r;j,N,\alpha}\left(\sigma^{\mathrm{in/out}}_{j,N,\alpha}\right)^r,\quad\mathrm{and}\quad V^{\mathrm{in/out}}_{j,N,\alpha}\sim\sum_{r=0}^{\infty} v^{\mathrm{in/out}}_{r;j,N,\alpha}\left(\sigma^{\mathrm{in/out}}_{j,N,\alpha}\right)^r,$$
while for $d=2$ the $U$-term is absent. We shall refer to them as the {\em incoming/outgoing Hadamard coefficients}. In odd dimension the $V$-term is absent and
$$U^{\mathrm{in/out}}_{j,N,\alpha}\sim\sum_{r=0}^{\infty}u^{\mathrm{in/out}}_{r;j,N,\alpha}\left(\sigma^{\mathrm{in/out}}_{j,N,\alpha}\right)^r.$$
Here the symbol $\sim$ denotes that the right-hand side is an asymptotic expansion of the left one. Furthermore there is no need to disambiguate between the $\pm i\epsilon$-prescription since it plays no r\^ole. In the following proposition we establish that the Hadamard coefficients entering the reflected members of the branch chain in Equation \eqref{Eq: Incoming outgoing branchwise Hadamard kernels} can be constructed recursively, starting from the directed one and proceeding backwards from the last reflection point $x_{N-1}$ to $x_0$, the first one.

\begin{propd}\label{Prop: Recursive branchwise Hadamard coefficients}
Given $(N,\alpha)\in\mathcal I_{\mathrm{ref}}$ as per Corollary \ref{Cor: Countable reflected conormal resolution} and given $\Omega^{\mathrm H}_{N,\alpha}$, an $N$-reflection Hadamard branch domain as per Definition \ref{Def: N-reflection Hadamard branch domain}, let $(x_0,y_0)\in\mathcal Z_{N,\alpha}\cap\Omega^{\mathrm H}_{N,\alpha}$. We denote by $x_0,\ldots,x_{N-1}\in\partial\mcM$ the reflection points of the associated broken geodesic. 
	
Then for every $j=0,\ldots,N-1$, the incoming Hadamard coefficients associated with the branch $(N-j,\alpha^{\mathrm{in}}_j)$ admit smooth solutions on a suitable relatively compact open subset $\mathcal{K}^{\mathrm{in}}_{j,0}\Subset\Omega^{\mathrm{H}}_{N-j,\alpha^{\mathrm{in}}_j}$, while, for $j=0,\ldots,N-2$, the same holds true for the outgoing ones associated with $(N-j-1,\alpha^{\mathrm{out}}_j)$ on a suitable relatively compact open subset $\mathcal{K}^{\mathrm{out}}_{j,0}\Subset\Omega^{\mathrm{H}}_{N-j-1,\alpha^{\mathrm{out}}_j}$. In addition 
\begin{itemize}
	\item[\ding{104}] The corresponding Hadamard expansions admit smooth asymptotic expansions on these neighbourhoods, with the same structure as in Propositions \ref{Prop: Existence one-reflection reflected coefficients even} and \ref{Prop: Existence one-reflection reflected coefficients odd}.
	\item[\ding{104}]  It holds that
	\begin{equation}\label{Eq: Branchwise interior transport condition}
	P_xH^{\mathrm{in},\pm}_{\kappa;j,N,\alpha}\in C^\infty\!\left(\mathcal K^{\mathrm{in}}_{j,0}\right)\quad\mathrm{and}\quad P_xH^{\mathrm{out},\pm}_{\kappa;j,N,\alpha}\in 	C^\infty\!\left(\mathcal K^{\mathrm{out}}_{j,0}\right),
	\end{equation}
	where the first statement holds true for $j=0,\ldots,N-1$, the second only up to $j=N-2$.
	\item[\ding{104}]  For all $j=0,\ldots,N-1$, there exists a relatively compact open subset $\mathcal{K}_{j,\partial}\subset\mcM\times\mathring{\mcM}$ containing $(x_j,y_0)$ on which both $\sigma^{\mathrm{in}}_{j,N,\alpha}$ and	$\sigma^{\mathrm{out}}_{j,N,\alpha}$ admit the smooth one-sided extensions of Definition \ref{Def: N-reflection Hadamard branch domain}. Setting $\mathcal{K}^\partial_{j,\partial}\doteq\mathcal{K}_{j,\partial}\cap\left(\partial\mcM\times\mathring{\mcM}\right)$,
	it holds that
	\begin{equation}\label{Eq: Compact branchwise Robin matching}
	\left.\mathcal B_{\kappa,x}\left(H^{\mathrm{in},\pm}_{\kappa;j,N,\alpha}+H^{\mathrm{out},\pm}_{\kappa;j,N,\alpha}	\right)\right|_{\mathcal K^\partial_{j,\partial}}\in C^\infty\!\left(\mathcal K^\partial_{j,\partial}\right),
	\end{equation}
\end{itemize}
contained in the common neighbourhood appearing in Definition \ref{Def: N-reflection Hadamard branch domain}, 
\end{propd}

\begin{proof}
We proceed backwards along the branch chain and we specify that all relatively compact open subset $\mathcal{K}_{j,\partial}$ and $\mathcal{K}_{j,0}$ are chosen following the same construction as in the proof of Lemma \ref{Lem: Reflected asymptotic summation}. At the last reflection point $x_{N-1}$, the outgoing component is the Hadamard kernel $H^\pm$. Lemma \ref{Lem: Matching N-reflected Synge world functions} yields the relations between $\sigma^{\mathrm{in}}_{N-1,N,\alpha}$ and $\sigma$ which were used in the previous section in the analysis of the one-reflection scenario. Hence Propositions \ref{Prop: Existence one-reflection reflected coefficients even} and \ref{Prop: Existence one-reflection reflected coefficients odd} entail the statement of the proposition.
	
Assume now that the outgoing component at $x_j$ has already been constructed. Lemma \ref{Lem: Matching N-reflected Synge world functions} shows that the cancellation of the singular boundary terms is governed by the same one-reflection system after the replacements
\begin{equation}\label{Eq: Branchwise recursion replacement rule}
(\sigma_-,U',V';\sigma,U,V)	\longmapsto	\left(\sigma^{\mathrm{in}}_{j,N,\alpha},U^{\mathrm{in}}_{j,N,\alpha},		V^{\mathrm{in}}_{j,N,\alpha};\sigma^{\mathrm{out}}_{j,N,\alpha},U^{\mathrm{out}}_{j,N,\alpha},		V^{\mathrm{out}}_{j,N,\alpha}\right).
\end{equation}
The already constructed outgoing coefficients therefore provide the boundary data for the incoming transport equations. The no-glancing hypothesis entails $\nabla_{\mathsf n}\sigma^{\mathrm{in}}_{j,N,\alpha}(x_j,y)\neq 0$, where $\mathsf n$ is the inward pointing unit vector normal to $\partial \mcM$ at the reflection point $x_j$. Accordingly the boundary is non-characteristic for these first-order equations and the same local existence argument used in the one-reflection case applies.
	
Existence of the functions $U^{\mathrm{out}}_{j,N,\alpha}, V^{\mathrm{out}}_{j,N,\alpha}$ descends from the same Borel summation argument as in the proof of Lemma \ref{Lem: Reflected asymptotic summation}. These properties hold for every incoming branchwise Synge function by Assumption \ref{Ass: Finite regular reflections}, Lemma \ref{Lem: Matching N-reflected Synge world functions} and the no-glancing hypothesis, see Equation \eqref{Eq: No Glancing}. Iterating the procedure from $j=N-1$ up to $j=0$ yields Equations \eqref{Eq: Branchwise interior transport condition} and \eqref{Eq: Compact branchwise Robin matching}.
\end{proof}

\begin{remark}
We observe that, when $d>2$, the leading matching relation at the $j$-th reflection is
$$\left.u^{\mathrm{in}}_{0;j,N,\alpha}\right|_{x_j}=\left.u^{\mathrm{out}}_{0;j,N,\alpha}\right|_{x_j}.$$
As in the case of one single reflection we can built explicitly the solution, namely
$$u^{\mathrm{in}}_{0;j,N,\alpha}(x,y)=\frac{\left|\det\!\left(	-\nabla_\mu\nabla_{\nu'}\sigma^{\mathrm{in}}_{j,N,\alpha}(x,y)\right)\right|^{\frac{1}{2}}}{|g_x|^{\frac{1}{4}}|g_y|^{\frac{1}{4}}},$$
which is not vanishing in the regions under consideration. Furthermore, once more no symmetry of the reflected coefficients is used in Proposition \ref{Prop: Recursive branchwise Hadamard coefficients} and this property is not investigated.
\end{remark}

\noindent The preceding proposition constructs the analytic data along the whole finite branch chain. The next result compares Equation \eqref{Eq: Branchwise reflected causal kernel} with the exact Robin Pauli-Jordan propagator, microlocally along the $N$-reflection branch.

\begin{propd}\label{Prop: Finite-reflection branchwise causal comparison}
	Let $(N,\alpha)\in\mathcal{I}_{\mathrm{ref}}$ and let $\Omega^{\mathrm H}_{N,\alpha}$ be an $N$-reflection Hadamard branch domain as per Definition \ref{Def: N-reflection Hadamard branch domain}. Denoting by ${\mathcal N}^*\mathcal Z_{N,\alpha}$ the conormal bundle of the hypersurface $\mathcal Z_{N,\alpha}$ defined in Equation \eqref{Eq: Z}, for every $q\in\left({\mathcal N}^*\mathcal Z_{N,\alpha}\setminus\{\boldsymbol{0}\}\right)\cap T^*\Omega^{\mathrm H}_{N,\alpha}$ there exists an open conic neighbourhood $\Gamma_q\subset T^*\Omega^{\mathrm H}_{N,\alpha}\setminus\{\boldsymbol{0}\}$ such that
	\begin{equation}\label{Eq: Branchwise microlocal causal comparison}
		\Gamma_q\cap\operatorname{WF}\!\left(\left.G_\kappa\right|_{\Omega^{\mathrm H}_{N,\alpha}}-E^{\mathrm{ref}}_{\kappa;N,\alpha}\right)=\emptyset,
	\end{equation}
	where $E^{\mathrm{ref}}_{\kappa;N,\alpha}$ is as per Equation \eqref{Eq: Branchwise reflected causal kernel}.
\end{propd}

\begin{proof}
Given $q=(x,k_x,y,-k_y)\in\left( {\mathcal N}^*\mathcal Z_{N,\alpha}\setminus\{\boldsymbol{0}\}\right)\cap T^*\Omega^{\mathrm H}_{N,\alpha}$, we denote by $x_0,\ldots,x_{N-1}\in\partial\mcM$ the reflection points of $\gamma^{(x,y)}_{N,\alpha}$, ordered according to the underlying affine parameter. For every $j=0,\ldots,N-1$, let $k^{\mathrm{in}}_j,k^{\mathrm{out}}_j\in T^*_{x_j}\mcM$ be the covectors obtained by propagating $k_x$ along the corresponding broken bicharacteristic immediately before and after the $j$-th reflection. On account of Equations \eqref{Eq: sigmajin} and \eqref{Eq: sigmajout}, there exists $\lambda_j\neq 0$ such that	$$k^{\mathrm{in}}_j=\lambda_jd_x\sigma^{\mathrm{in}}_{j,N,\alpha}(x_j,y)\quad\textrm{and}\quad	k^{\mathrm{out}}_j=\lambda_jd_x\sigma^{\mathrm{out}}_{j,N,\alpha}(x_j,y).$$
We recall that both $d_x\sigma^{\mathrm{in/out}}_{j,N,\alpha}(x_j,y)$ are lightlike covectors due to the eikonal equation \eqref{Eq: Eikonal Equation for sigma_-}. We fix the notation $q^{\mathrm{in}}_j\doteq(x_j,k^{\mathrm{in}}_j,y,-k_y)$ and $q^{\mathrm{out}}_j\doteq(x_j,k^{\mathrm{out}}_j,y,-k_y)$ observing that, due to Lemma \ref{Lem: Matching N-reflected Synge world functions} combined with the weak convexity of the boundary, see also Definition \ref{Ass: no-glancing}, $k^{\mathrm{in}}_j\neq k^{\mathrm{out}}_j$.
	
We start from the last reflection point $x_{N-1}$. By Equation \eqref{Eq: Incoming outgoing branchwise Hadamard kernels}, $E^{\mathrm{out}}_{\kappa;N-1,N,\alpha}$ agrees with the contribution coming from the direct null geodesic, while $E^{\mathrm{in}}_{\kappa;N-1,N,\alpha}$ is its reflected counterpart. Hence the sought statements have already been proven in Proposition \ref{Prop: One-reflection Robin parametrix and causal propagators} and Corollary \ref{Cor: WF One-Reflection}. This entails the existence of a suitable relatively compact open neighbourhood $\mathcal{K}_{N-1,\partial}\subset\mcM\times\mathring{\mcM}$ containing $(x_{N-1},y)$ such that
\begin{equation}\label{Eq: Last reflection causal comparison}
\left.G_\kappa\right|_{\mathcal{K}_{N-1,\partial}}-\left.E^{\mathrm{in}}_{\kappa;N-1,N,\alpha}\right|_{\mathcal{K}_{N-1,\partial}}-\left.E^{\mathrm{out}}_{\kappa;N-1,N,\alpha}\right|_{\mathcal{K}_{N-1,\partial}}\in C^\infty(\mathcal{K}_{N-1,\partial}).
\end{equation}
Furthermore 
\begin{equation}\label{Eq: Initial backward regularity}
q^{\mathrm{in}}_{N-1}\notin\operatorname{WF}\!\left(G_\kappa-E^{\mathrm{in}}_{\kappa;N-1,N,\alpha}\right).
\end{equation}
We proceed inductively in the index $j$, hence, heuristically speaking, backwards along $\gamma^{(x,y)}_{N,\alpha}$.
Suppose that, for some $j_0\in\{1,\ldots,N-1\}$, the backward procedure has been carried out at all reflection points $x_j$ with $j\geq j_0$. In particular,
\begin{equation}\label{Eq: Backward induction hypothesis causal}
	q^{\mathrm{in}}_{j_0}\notin\operatorname{WF}\!\left(G_\kappa-E^{\mathrm{in}}_{\kappa;j_0,N,\alpha}\right).
\end{equation}
We prove that the sought statement holds true also at $x_{j_0-1}$, the following reflection point. By construction of the Hadamard branch chain, see Equation \eqref{Eq: Incoming outgoing branchwise Hadamard kernels}, the incoming member at $x_{j_0}$ coincides with the outgoing member at $x_{j_0-1}$. Hence, there exists $\mathcal{U}_{j_0-1}\subset\mathring{\mcM}\times\mathring{\mcM}$, an open neighbourhood containing this segment of the broken geodesic, so that Proposition \ref{Prop: Recursive branchwise Hadamard coefficients} entails that
$$P_x\left(G_\kappa-E^{\mathrm{out}}_{\kappa;j_0-1,N,\alpha}\right)\in C^\infty(\mathcal{U}_{j_0-1}).$$
Therefore, propagation of singularities applied to Equation \eqref{Eq: Backward induction hypothesis causal} yields 
$$q^{\mathrm{out}}_{j_0-1}\notin\operatorname{WF}\!\left(G_\kappa-E^{\mathrm{out}}_{\kappa;j_0-1,N,\alpha}\right).$$ 
By Definition \ref{Def: N-reflection Hadamard branch domain}, we can choose a relatively compact open neighbourhood $\mathcal{K}_{j_0-1,\partial}\subset\mcM\times\mathring{\mcM}$ including $(x_{j_0-1},y)$ where both $\sigma^{\mathrm{in}}_{j_0-1,N,\alpha}$ and $\sigma^{\mathrm{out}}_{j_0-1,N,\alpha}$ admit smooth one-sided extensions. Setting $\mathcal{K}^\partial_{j_0-1,\partial}\doteq\mathcal{K}_{j_0-1,\partial}\cap(\partial\mcM\times\mathring{\mcM})$, on $\mathcal{K}_{j_0-1,\partial}$ consider 
$$D_{j_0-1}\doteq G_\kappa-E^{\mathrm{in}}_{\kappa;j_0-1,N,\alpha}-E^{\mathrm{out}}_{\kappa;j_0-1,N,\alpha}.$$ 
Proposition \ref{Prop: Recursive branchwise Hadamard coefficients} and Equation \eqref{Eq: Compact branchwise Robin matching} entail, possibly after shrinking $\mathcal{K}_{j_0-1,\partial}$, that 
\begin{equation}\label{Eq: Dj smooth defects} 
	P_xD_{j_0-1}\in C^\infty(\mathcal{K}_{j_0-1,\partial})\quad\textrm{and}\quad\left.\mathcal B_{\kappa,x}D_{j_0-1}\right|_{\mathcal{K}^\partial_{j_0-1,\partial}}\in C^\infty(\mathcal{K}^\partial_{j_0-1,\partial}). 
\end{equation} 
The same proof of Corollary \ref{Cor: WF One-Reflection}, applied to $\sigma^{\mathrm{in}}_{j_0-1,N,\alpha}$, shows that $q^{\mathrm{out}}_{j_0-1}\notin\operatorname{WF}(E^{\mathrm{in}}_{\kappa;j_0-1,N,\alpha})$. Combined with 
$q^{\mathrm{out}}_{j_0-1}\notin\operatorname{WF}(G_\kappa-E^{\mathrm{out}}_{\kappa;j_0-1,N,\alpha})$, this entails that $q^{\mathrm{out}}_{j_0-1}\notin\operatorname{WF}(D_{j_0-1})$. Proceeding as in the proof of Proposition \ref{Prop: One-reflection Robin parametrix and causal propagators}, one reduces to the case of homogeneous Robin boundary conditions without altering the wavefront set. The Melrose-Sj\"ostrand propagation theorem \cite[Thm. 4.1]{Melrose_1978}, applied as in the proof of Theorem \ref{Thm: WF of Propagators}, then yields 
$$q^{\mathrm{in}}_{j_0-1}\notin\operatorname{WF}(D_{j_0-1}).$$ 
At the same time, applying the proof of Corollary \ref{Cor: WF One-Reflection} to $\sigma^{\mathrm{out}}_{j_0-1,N,\alpha}$ entails that 
\begin{equation}\label{Eq: Incoming regularity at j} 
q^{\mathrm{in}}_{j_0-1}\notin\operatorname{WF}\!\left(G_\kappa-E^{\mathrm{in}}_{\kappa;j_0-1,N,\alpha}\right). 
\end{equation} 
This completes the inductive step. Iterating the preceding step down to $j_0=1$ yields
$$q^{\mathrm{in}}_0\notin\operatorname{WF}(G_\kappa-E^{\mathrm{in}}_{\kappa;0,N,\alpha}).$$ Since $E^{\mathrm{in}}_{\kappa;0,N,\alpha}$ is the one-sided realization of $E^{\mathrm{ref}}_{\kappa;N,\alpha}$, ordinary propagation of singularities along the initial segment of $\gamma^{(x,y)}_{N,\alpha}$ entails
$$q\notin\operatorname{WF}\!\left(\left.G_\kappa\right|_{\Omega^{\mathrm H}_{N,\alpha}}-E^{\mathrm{ref}}_{\kappa;N,\alpha}\right).$$
Equation \eqref{Eq: Branchwise microlocal causal comparison} follows since the complement of the wavefront set is open and conic.
\end{proof}

\begin{propd}\label{Prop: WF branchwise reflected Hadamard kernel}
Under the assumptions of Proposition \ref{Prop: Finite-reflection branchwise causal comparison}, it holds that
\begin{equation}\label{Eq: WF branchwise reflected causal kernel}
\operatorname{WF}\!\left(E^{\mathrm{ref}}_{\kappa;N,\alpha}\right)=\mathcal N^*\mathcal{Z}_{N,\alpha}		\setminus\{\boldsymbol{0}\}\quad\mathrm{and}\quad\operatorname{WF}\!\left(H^{\mathrm{ref},\pm}_{\kappa;N,\alpha}\right)=		\Lambda^{\triangleright/\triangleleft}_{N,\alpha},
\end{equation}
where $\Lambda^{\triangleright}_{N,\alpha}$ is as per Equation \eqref{Eq: Branchwise reflected conormal relation}, while $\Lambda^{\triangleleft}_{N,\alpha}$ is defined by replacing $\lambda(t(x)-t(y))>0$ with $\lambda(t(x)-t(y))<0$.
\end{propd}

\begin{proof}
We can mimic the proof of Corollary \ref{Cor: WF One-Reflection}. As a matter of fact, replacing $\sigma_{-,1,\alpha}$ with $\sigma_{-,N,\alpha}$ is harmless since Proposition \ref{Prop: Reflected null branch atlas} entails that $	d\sigma_{-,N,\alpha}\neq 0$ on $\mathcal{Z}_{N,\alpha}$. Hence the first part of the proof of Corollary \ref{Cor: WF One-Reflection} yields the inclusions 
$$\operatorname{WF}\!\left(H^{\mathrm{ref},+}_{\kappa;N,\alpha}\right)\subseteq\Lambda^{\triangleright}_{N,\alpha}\quad\mathrm{and}\quad\operatorname{WF}\!\left(H^{\mathrm{ref},-}_{\kappa;N,\alpha}\right)\subseteq\Lambda^{\triangleleft}_{N,\alpha}.$$
Consequently Equation \eqref{Eq: Branchwise reflected causal kernel} entails
$$\operatorname{WF}\!\left(E^{\mathrm{ref}}_{\kappa;N,\alpha}\right)\subseteq \mathcal N^*\mathcal{Z}_{N,\alpha}	\setminus\{\boldsymbol{0}\}.$$
To prove the converse inclusion, take $q\in \mathcal N^*\mathcal{Z}_{N,\alpha}\setminus\{\boldsymbol{0}\}$. On account of Theorem \ref{Thm: WF of Propagators}, $q\in\operatorname{WF}(G_\kappa)$ and, thus, Proposition \ref{Prop: Finite-reflection branchwise causal comparison} yields $q\in\operatorname{WF}\!\left(E^{\mathrm{ref}}_{\kappa;N,\alpha}\right)$, proving Equation \eqref{Eq: WF branchwise reflected causal kernel}. To conclude, if $q\in\Lambda^{\triangleright}_{N,\alpha}$, then Equation \eqref{Eq: WF branchwise reflected causal kernel} yields $q\in\operatorname{WF}\!\left(	E^{\mathrm{ref}}_{\kappa;N,\alpha}\right)$,  while the already established inclusion entails that $q\notin 	\operatorname{WF}\!\left(H^{\mathrm{ref},-}_{\kappa;N,\alpha}\right)$ since the first covector is future pointing. Equation \eqref{Eq: Branchwise reflected causal kernel} therefore entails $q\in\operatorname{WF}\!\left(H^{\mathrm{ref},+}_{\kappa;N,\alpha}\right)$. The other case follows suit and we have reached the sought conclusion.
\end{proof}

\noindent The next result generalizes Corollary \ref{Cor: One-reflection reversal covariance} and the proof is structurally identical, hence we omit it.

\begin{cord}\label{Cor: Finite-reflection reversal covariance}
Under the same assumptions of Proposition \ref{Prop: WF branchwise reflected Hadamard kernel}, let $\alpha^{\rm op}$ be the reversed branch as per Remark \ref{Rem: Reversed reflected branch}. The Hadamard branch domains for $\alpha$ and $\alpha^{\rm op}$ can be chosen so that $\Omega^{\mathrm{H}}_{N,\alpha^{\rm op}}= \mathfrak{s}(\Omega^{\mathrm{H}}_{N,\alpha})$, where $\mathfrak{s}(x,y)=(y,x)$. Let $\mathcal{K}\Subset\Omega^{\mathrm H}_{N,\alpha}$ and set $\mathcal{K}^{\rm op}\doteq \mathfrak{s}(\mathcal{K})$.Then
\begin{equation}\label{Eq: Finite-reflection reversal covariance}
\left(H^{\mathrm{ref},+}_{\kappa;N,\alpha}|_{\mathcal{K}}\right)^T-H^{\mathrm{ref},-}_{\kappa;N,\alpha^{\rm op}}|_{\mathcal{K}^{\rm op}}\in	C^\infty(\mathcal{K}^{\rm op})\;\mathrm{and}\;\left(H^{\mathrm{ref},-}_{\kappa;N,\alpha}|_{\mathcal{K}}\right)^T-H^{\mathrm{ref},+}_{\kappa;N,\alpha^{\rm op}}|_{\mathcal{K}^{\rm op}}\in	C^\infty(\mathcal{K}^{\rm op}),
\end{equation}
where, once more, at the level of integral kernels $\left(H^{\mathrm{ref},\pm}_{\kappa;N,\alpha}|_{\mathcal{K}}\right)^T(x,y)= \left( H^{\mathrm{ref},\pm}_{\kappa;N,\alpha}|_{\mathcal{K}} \right)(y,x)$.
\end{cord}

\begin{remark}
	Corollary \ref{Cor: Finite-reflection reversal covariance} neither requires nor implies symmetry of the reflected Hadamard coefficients. It is the finite-reflection counterpart of Corollary \ref{Cor: One-reflection reversal covariance} and Remark \ref{Rem: Reversal without coefficient symmetry}.
\end{remark}

\paragraph{Multi-branch local Robin-Hadamard condition.} We combine all the finite-reflection contributions. For every $N\geq1$ we refine the countable family of Proposition \ref{Prop: Reflected null branch atlas} by $N$-reflection Hadamard branch domains, see Definition \ref{Def: N-reflection Hadamard branch domain} and we choose a locally finite partition of unity on a neighbourhood of $\Gamma^0_{N,\mathcal{N}}$ subordinate to the corresponding sets in $\Gamma_N^{\mathrm{reg}}$,
$$\psi_{N,\alpha}\in C^\infty_0(\mathcal{V}_{N,\alpha})\quad\mathrm{and}\quad \sum_{\alpha\in\mathcal{I}_N}\psi_{N,\alpha}=1,$$
with $\operatorname{supp}\psi_{N,\alpha}$ contained in the preimage under $\Phi_{N,\alpha}$ of $\Omega^{\mathrm H}_{N,\alpha}$. We choose the refinement closed under branch reversal and we keep the notation $\mathcal{I}_{\mathrm{ref}}$ for the resulting countable index set. On $\Omega^{\mathrm{H}}_{N,\alpha}$ we set
$$\chi_{N,\alpha}\doteq\psi_{N,\alpha}\circ\Phi_{N,\alpha}^{-1},$$
and we let $\widetilde{H}^{\mathrm{ref}}_{\kappa;N,\alpha}$ be the extension by zero to $\mathring{\mathcal{N}}\times\mathring{\mathcal{N}}$ of $\chi_{N,\alpha}H^{\mathrm{ref},+}_{\kappa;N,\alpha}$.

\begin{remark}\label{Rem: No unrestricted branch sum}
Neither $\mathcal I_{\mathrm{ref}}$ being countable nor Assumption \ref{Ass: No Zeno points} entails that the family of supports
$$\left\{\operatorname{supp}(\widetilde{H}^{\mathrm{ref}}_{\kappa;N,\alpha})\right\}_{(N,\alpha)\in\mathcal{I}_{\mathrm{ref}}},$$
is locally finite in $\mathring{\mathcal{N}}\times\mathring{\mathcal{N}}$. Assumption \ref{Ass: No Zeno points} controls the number of reflections along each fixed broken null bicharacteristic in a bounded time interval, but, to the best of our understanding, the number of distinct regular branches meeting a given pair of endpoints is not necessarily bounded. In this case, when summing family of distributions $(N,\alpha)$, we might not automatically obtain a distribution, nor one with a compatible wavefront set. In the following we discard this option and, to this end, we recall the following notation \cite[Sec. 8.2]{Hormander_1990}, namely, that, given a smooth manifold $X$ and a closed cone $\Gamma\subset T^*X\setminus\{0\}$, $u\in\mathcal{D}^\prime_\Gamma(X)$ if $u\in\mathcal{D}^\prime(X)$ and $\operatorname{WF}(u)\subseteq\Gamma$, see also Appendix \ref{App: microlocal analysis}, in particular Section \ref{Sec: Singular structure of distributions I: Wavefront set}.
\end{remark}

\begin{definition}\label{Def: Admissible reflected Hadamard assembly but not yet an Avenger}
The family
$$\left\{\widetilde{H}^{\mathrm{ref}}_{\kappa;N,\alpha}\right\}_{(N,\alpha)\in\mathcal{I}_{\mathrm{ref}}}$$
is called \textbf{microlocally admissible} if
$$H^{\mathrm{ref}}_{\kappa,\mathcal{N}}\doteq\sum_{(N,\alpha)\in\mathcal{I}_{\mathrm{ref}}}	\widetilde{H}^{\mathrm{ref}}_{\kappa;N,\alpha}\in\mathcal{D}^\prime_{\mathcal{C}^{\triangleright}_{\mathrm b,\mathcal{N}}}
\!\left(\mathring{\mathcal{N}}\times\mathring{\mathcal{N}}\right),$$
where convergence of the series is in the H\"ormander topology, see \cite[Def. 8.2.2]{Hormander_1990} as well as Section \ref{Sec: Singular structure of distributions I: Wavefront set}, while $\mathcal{C}^{\triangleright}_{\mathrm b,\mathcal{N}}$ is as per Equation \eqref{Eq: Restricted future broken relation}. A two-point correlation function $\omega_{2,\kappa}\in\mathcal D^\prime(\mcM\times\mcM)$ satisfying Equations \eqref{Eq: Robin eqs of motion} and \eqref{Eq: positivity + CCR} is of \textbf{branchwise local Robin-Hadamard form} on $\mathcal{N}$ if the above family can be chosen to be admissible and if, for every causally convex, geodesically convex open subset $\mathcal{U}\Subset\mathring{\mathcal{N}}$,
\begin{equation}\label{Eq: Branchwise local Robin Hadamard form}
\left.\omega_{2,\kappa}\right|_{\mathcal{U}\times\mathcal{U}}=H_{\mathcal{U}\times\mathcal{U}}+\left.H^{\mathrm{ref}}_{\kappa,\mathcal{N}}\right|_{\mathcal{U}\times\mathcal{U}}+W_{\kappa,\mathcal{U}\times\mathcal{U}},
\end{equation}
where $H_{\mathcal{U}\times\mathcal{U}}$ is the directed Hadamard parametrix as per Definition \ref{Def: Local Hadamard State ch3} while $W_{\kappa,\mathcal{U}\times\mathcal{U}}\in C^\infty(\mathcal{U}\times\mathcal{U})$. 
\end{definition}

\noindent The localization procedure outlined above entails that the reflected parametrices $H^{\mathrm{ref}}_{\kappa;N,\alpha}$ need to be localized by means of a cut-off function. The following corollary guarantees that, as expected, this procedure does not alter the underlying microlocal properties.

\begin{cord}\label{Cor: Union WF localized reflected branches}
Under the same assumptions of Definition \ref{Def: Admissible reflected Hadamard assembly but not yet an Avenger}
\begin{equation}\label{Eq: Union WF localized reflected branches}
\bigcup_{(N,\alpha)\in\mathcal{I}_{\mathrm{ref}}}\operatorname{WF}\!\left(\widetilde{H}^{\mathrm{ref}}_{\kappa;N,\alpha}\right)=\Lambda^{\triangleright,\mathrm{ref}}_{\mathcal{N}}.
\end{equation}
\end{cord}

\begin{proof}
Multiplication by the smooth functions $\chi_{N,\alpha}$ does not add singularities. Conversely, at every datum in $\Gamma^0_{N,\mathcal N}$ at least one function $\psi_{N,\alpha}$ is non-zero. At the corresponding base point multiplication by $\chi_{N,\alpha}$ therefore preserves the branch singularity. Proposition \ref{Prop: WF branchwise reflected Hadamard kernel} and Corollary \ref{Cor: Countable reflected conormal resolution} yield Equation \eqref{Eq: Union WF localized reflected branches}.
\end{proof}

\subsection{Hadamard states}\label{Sec: Comparison of Hadamard states curved}

In this last section we discuss a counterpart of the celebrated theorems by Radzikowski \cite{Radzikowski_1996, Radzikowski_1996_1}, which establish the equivalence between the microlocal and local notions of Hadamard two-point functions introduced in Definitions \ref{Def: Robin Hadamard two-point function} and \ref{Def: Local Hadamard State ch3}, hence generalizing the result discussed in Section \ref{Sec: Comparison of Hadamard states}.

\begin{theorem}\label{Thm: Global-to-Local curved}
Let $(\mcM,g)$ be a $d$-dimensional, $d\geq2$, globally hyperbolic spacetime with timelike boundary which is admissible as per Definition \ref{Def: Standard Static Spacetime} and it satisfies Assumptions \ref{Ass: Finite regular reflections} as well as \ref{Ass: No Zeno points}. Given the Klein-Gordon operator $P$ as in Equation \eqref{Eq: KG equation}, let $\mathcal{N}$ be a causally convex Cauchy neighbourhood as per Definition \ref{Def: Cauchy neighbourhood}, and let $\omega_{2,\kappa}\in\mathcal D^\prime(\mcM\times\mcM)$ satisfy Equations \eqref{Eq: Robin eqs of motion} and \eqref{Eq: positivity + CCR}. Assume in addition that there exists a microlocally admissible family $$\left\{\widetilde{H}^{\mathrm{ref}}_{\kappa;N,\alpha}\right\}_{(N,\alpha)\in\mathcal{I}_{\mathrm{ref}}},$$ as per Definition \ref{Def: Admissible reflected Hadamard assembly but not yet an Avenger} and denote the corresponding reflected sum by $H^{\mathrm{ref}}_{\kappa,\mathcal{N}}$. Then the following conditions are equivalent:
\begin{enumerate}
\item $\omega_{2,\kappa}$ is branchwise local on $\mathcal N$ as per Definition \ref{Def: Admissible reflected Hadamard assembly but not yet an Avenger}.
\item It holds that
\begin{equation}\label{Eq: Radzikowski counterpart WF}
\operatorname{WF}\!\left(\omega_{2,\kappa}|_{\mcM\times\mathring\mcM}\right)=\mathcal{C}_{\mathrm b}^\triangleright(\mathring\mcM)=\left\{(x,k_x, y,k_y)\in\mathcal{C}_{\mathrm b}(\mathring{\mcM})\;\mathrm{and}\; k_x \triangleright 0\right\},
\end{equation}
where $\mathcal{C}_{\mathrm b}(\mathring{\mcM})$ is as per Equation \eqref{Eq: CbM}.
\end{enumerate}
\end{theorem}

\begin{proof}
{\em 1 $\!\Longrightarrow\!$ 2.} Let $\mathcal{U}\Subset\mathring{\mathcal{N}}$ be a causally convex, geodesically convex open subset. Equation \eqref{Eq: Branchwise local Robin Hadamard form} yields
$$\omega_{2,\kappa}|_{\mathcal{U}\times\mathcal{U}}=H_{\mathcal{U}\times\mathcal{U}}+H^{\mathrm{ref}}_{\kappa,\mathcal{N}}|_{\mathcal{U}\times\mathcal{U}}+W_{\kappa, \mathcal{U}\times\mathcal{U}}.$$
Using \cite{Radzikowski_1996, Radzikowski_1996_1} we can infer directly 
$$\operatorname{WF}(H_{\mathcal{U}\times\mathcal{U}})=\mathcal{C}^{\triangleright,\mathrm{dir}}_{\mathrm b,\mathcal{N}}|_{T^*(\mathcal{U}\times\mathcal{U})},$$
where $\mathcal{C}^{\triangleright,\mathrm{dir}}_{\mathrm b,\mathcal{N}}$ is as per Equation \eqref{Eq: Restricted future broken relation}. For the reflected contribution we employ Proposition \ref{Prop: WF branchwise reflected Hadamard kernel}, which, combined with Definition \ref{Def: Admissible reflected Hadamard assembly but not yet an Avenger}, ultimately yields
\begin{equation}\label{Eq: Local WF upper inclusion}
\operatorname{WF}\!\left(\omega_{2,\kappa}|_{\mathcal{U}\times\mathcal{U}}\right)\subseteq\mathcal{C}^{\triangleright}_{\mathrm b,\mathcal{N}}|_{T^*(\mathcal{U}\times\mathcal{U})}.
\end{equation}
For the converse inclusion, let $\rho=(x,k_x,y,-k_y)\in\mathcal{C}^{\triangleright}_{\mathrm b,\mathcal{N}}|_{T^*(\mathcal{U}\times\mathcal{U})}$. By Theorem \ref{Thm: WF of Propagators}, $\rho\in\operatorname{WF}(G_\kappa)$, whereas Equation \eqref{Eq: Local WF upper inclusion} entails $\rho\notin\operatorname{WF}(\omega_{2,\kappa}^{T})$. Hence Equation \eqref{Eq: positivity + CCR} yields $\rho\in\operatorname{WF}(\omega_{2,\kappa})$. Therefore equality holds in Equation \eqref{Eq: Local WF upper inclusion}. Since we can choose the open subsets $\mathcal{U}$ to cover a neighbourhood of the Cauchy hypersurface contained in $\mathcal{N}$, propagation of singularities as in Theorem \ref{Thm: WF of Propagators}, see also \cite[Thm. 4.1]{Melrose_1978}, extends this equality throughout $\mathring{\mathcal{N}}\times\mathring{\mathcal{N}}$. The no-glancing condition, which is in turn implied by weak convexity of the boundary, together with Assumption \ref{Ass: No Zeno points} then allow us to propagate it to the whole $\mcM\times\mathring\mcM$, proving Equation \eqref{Eq: Radzikowski counterpart WF}.
	
\vskip .2cm
	
{\em 2 $\!\Longrightarrow\!$ 1.} Let $\omega_{2,\kappa}$ satisfy Equation \eqref{Eq: Radzikowski counterpart WF} and fix $\mathcal{U}\Subset\mathring{\mathcal{N}}$ as above. Set
$$D_{\kappa,\mathcal{U}}\doteq\omega_{2,\kappa}|_{\mathcal{U}\times\mathcal{U}}-H_{\mathcal{U}\times\mathcal{U}}-H^{\mathrm{ref}}_{\kappa,\mathcal{N}}|_{\mathcal{U}\times\mathcal{U}}.$$
Equation \eqref{Eq: Radzikowski counterpart WF} and Definition \ref{Def: Admissible reflected Hadamard assembly but not yet an Avenger} entail that $\operatorname{WF}(D_{\kappa,\mathcal{U}})\subseteq\mathcal{C}^{\triangleright}_{\mathrm b,\mathcal{N}}|_{T^*(\mathcal{U}\times\mathcal{U})}$. At the same time, Proposition \ref{Prop: Finite-reflection branchwise causal comparison}, combined with Corollary \ref{Cor: Finite-reflection reversal covariance}, entails that the antisymmetric part of $H_{\mathcal{U}\times\mathcal{U}}+H^{\mathrm{ref}}_{\kappa,\mathcal{N}}|_{\mathcal{U}\times\mathcal{U}}$ coincides, up to a smooth remainder, with $iG_\kappa$ as in Equation \eqref{Eq: positivity + CCR}. Hence
$$D_{\kappa,\mathcal{U}}-D^T_{\kappa,\mathcal{U}}\in C^\infty(\mathcal{U}\times\mathcal{U}).$$
If $\operatorname{WF}(D_{\kappa,\mathcal{U}})\neq\emptyset$, the last identity would force the same covectors to belong to $\operatorname{WF}(D^T_{\kappa,\mathcal{U}})$ in order for them to cancel out. This is impossible since the covector of the first entry of $\operatorname{WF}(D_{\kappa,\mathcal{U}})$ is future pointing while it is past pointing for $\operatorname{WF}(D^T_{\kappa,\mathcal{U}})$. Therefore $D_{\kappa,\mathcal{U}}\in C^\infty(\mathcal{U}\times\mathcal{U})$ and Equation \eqref{Eq: Branchwise local Robin Hadamard form} follows with $W_{\kappa, \mathcal{U}\times\mathcal{U}}=D_{\kappa,\mathcal{U}}$. Since $H^{\mathrm{ref}}_{\kappa,\mathcal{N}}$ is microlocally admissible per hypothesis, $\omega_{2,\kappa}$ is branchwise local on $\mathcal{N}$ as per Definition \ref{Def: Admissible reflected Hadamard assembly but not yet an Avenger}.
\end{proof}

\begin{remark}\label{Rem: Ground state branchwise local}
Under the assumptions of Proposition \ref{Prop: Ground 2-point function is Hadamard} and Theorem \ref{Thm: Global-to-Local}, the ground-state two-point correlation function $\omega_{2,\kappa}$ is an example of a branchwise local Robin-Hadamard two-point correlation function on $\mathcal{N}$. As a matter of fact, Proposition \ref{Prop: Ground 2-point function is Hadamard} establishes Equation \eqref{Eq: Radzikowski counterpart WF}, hence the conclusion follows from Theorem \ref{Thm: Global-to-Local}.
\end{remark}

\noindent We shall now introduce the notion of Feynman parametrix $H^F_{\kappa}$ associated the Klein-Gordon operator $P$ abiding by Robin boundary conditions, see \cite{Duistermaat_1972, Islam_2024} for the corresponding structures on globally hyperbolic spacetimes with empty boundary. 

\begin{definition}
\label{Def: Robin Feynman parametrix}
Let $(\mcM, g)$ denotes a $d$-dimensional, $d\geq 2$, globally hyperbolic spacetime with a timelike boundary which is both admissible, see Definition \ref{Def: Standard Static Spacetime}, abiding by \ref{Ass: Finite regular reflections} and \ref{Ass: No Zeno points}. We call $H^F_{\kappa} \in \mathcal{D}^\prime(\mcM\times\mcM)$ a \textbf{Robin Feynman parametrix} if it abides by the following conditions: 
\begin{itemize}
\item[(i)] $H^F_{\kappa}$ is the inverse modulo smooth terms of the Klein-Gordon operator $P$, \textit{i.e.}, 
\begin{equation*}
(P \otimes \mathbb{I}) H^F_{\kappa} = \delta + R_1, \quad (\mathbb{I} \otimes P) H^F_{\kappa} = \delta + R_2, 
\end{equation*}
where $R_1, R_2 \in C^{\infty}(\mcM\times\mcM)$. 
\item[(ii)] $H^F_{\kappa}$ satisfies Robin boundary conditions, namely, for $\kappa < 0$, 
\begin{equation*}
(\partial_{\mathsf n} H^F_{\kappa} + \kappa H^F_{\kappa}) \vert_{\partial \mathcal{M}} = 0,
\end{equation*}
where $\mathsf n$ is the inward pointing unit, normal vector field to $\partial \mcM$.
\item[(iii)] the singular structure of $H^F_{\kappa}$ is codified in 
\begin{equation*}
\text{WF}(H^F_{\kappa}) = \{ (x, k_x, y, k_y) \in \mathring{T}^*(\mathring{\mcM}\times\mathring{\mcM)}\} \, \vert \, (x,k) \, \dot{\sim}_F \, (y, - k_y), k_x \ne 0 \} \cup \text{WF}(\delta_2),
\end{equation*}
where $\dot{\sim}_F$ implies that there exists a broken bicharacteristic joining $(x,k_x)$ and $(y, - k_y)$ such that $-k_y$ is the parallel transport of $k_x$ along it and if $y\in J^+(x)$, then $k_x \triangleright 0$, whilst if if $y\in J^-(x)$, then $k_x \triangleleft 0$.
\end{itemize}
\end{definition}

\begin{remark}\label{Rem: Feynmann Parametrix on Curved Backgrounds}
We observe that, generalizing Proposition \ref{Prop: Existence of Feynman parametrices} to our setting it turns out that, given a Robin parametrix $H_{\kappa}$ and the unique advanced Robin propagator $G^-_{\kappa}$ associated to $P$ as per Proposition \ref{Prop: Existence Robin propagators}, it is always possible to construct a bi-distribution $H^F_{\kappa}\in\mathcal{D}^\prime(\mcM\times\mcM)$ abiding by Definition \ref{Def: Robin Feynman parametrix}, namely
\begin{equation}
	H^F_{\kappa} \doteq G^-_{\kappa} - i H_{\kappa}. 
\end{equation}
\end{remark}

    \chapter{Interacting Stress-Energy Tensor}
\label{Chapter 4}

\begin{flushright}
\emph{``To want to understand is an attempt to recapture something we have lost.''}\\
--- Peter H{\o}eg, \emph{Smilla's sense for snow}
\end{flushright}

\begin{flushright}
\emph{``Wir m\"ussen wissen. Wir werden wissen.''}\\
--- David Hilbert
\end{flushright}

\noindent This chapter is based on: 
\begin{itemize}
    \item[\ding{104}]  \underline{Costeri, B.}, Dappiaggi, C., and Goi, M. (2026). \emph{Conservation Law and Trace Anomaly for the Stress-Energy Tensor of a Self-interacting Scalar Field}. In: Annales Henri Poincaré, \textbf{27} (5), pp. 1843-1884. Cham: Springer International Publishing.
\end{itemize}

\begin{center}
    \textbf{Abstract}
\end{center}

We consider a self-interacting, massive, real scalar field on a four-dimensional globally hyperbolic spacetime and the associated stress-energy tensor. Using techniques proper of the algebraic approach to perturbative quantum field theory, we study the associated, Wick-ordered, quantum observable. In particular we generalize a construction, first developed in the free field theory scenario by Moretti in \cite{moretti}, aimed at exploiting the existing freedoms in the definition of the classical stress-energy tensor, in order to define a quantum counterpart which is divergence free. We focus on Minkowski spacetime proving that this procedure can be adapted also to cubic or
quartic self-interactions, at least up to order $\mathcal{O}(\lambda^3)$ in perturbation theory. We remark that this result can be extended to arbitrary globally hyperbolic spacetimes, although, in this case one needs to exploit the existing regularization freedom in the construction of the Wick ordered stress-energy tensor.

\vskip .1cm

\textbf{Main contributions:} I established the key conservation result for the interacting theory, \textit{cf.}, Theorem \ref{Thm: Conservation Interacting Stress-Energy Tensor}, and carried out the renormalization analysis required to obtain a conserved Wick-ordered quantum stress-energy tensor and a consistent trace anomaly, including the interaction-dependent corrections. In so doing, I corrected and completed the existing computations, extended the analysis from Minkowski spacetime to four-dimensional globally hyperbolic backgrounds, and identified the precise renormalization freedoms available at the relevant order of the perturbative expansion, thereby extending the results of Moretti \cite{moretti} to the interacting setting, see Theorem \ref{Thm: Interacting Trace Anomaly}. The project built on an initial analysis contained in Michele Goi's M.Sc. thesis, submitted in partial fulfillment of the requirements to obtain a M.Sc. degree in Theoretical Physics. I performed and checked the computations, drafted substantial parts of the manuscript, and coordinated its revision. 

\section{Introduction}
In the realm of classical and quantum field theory both on flat and on curved, globally hyperbolic, spacetimes, the stress-energy tensor represents one of the most relevant observables. On the one hand, it encodes the information of the energy content of the underlying physical system, while, on the other hand, it is the source term for the Einstein equations, hence capturing how matter fields influence the spacetime geometry. At a classical level, among its properties, the most notable one is that, if one considers on-shell field configurations, it is divergence free. This is a feature which encodes energy-momentum conservation and it is essential for Einstein's equations to be well-posed since also the Einstein tensor is per construction divergence free.

When one switches from the classical to the quantum realm, the scenario changes drastically. As a matter of fact, even considering for simplicity a non-interacting real scalar field, the stress-energy tensor is quadratic in the field configuration and therefore its quantum counterpart cannot be defined directly since it would involve ill-defined products of distributions. The way out from this obstruction lies in considering Wick ordered products of the underlying fields, see Section \ref{Sec: Deformation Quantization} and Appendix \ref{Par: Wick polynomials}. While, on Minkowski spacetime, this procedure is usually implemented in terms of normal ordering of the annihilation and creation operators, on a generic curved background this approach is no longer feasible. 

The algebraic approach to quantum field theory, see, {\it e.g.}, \cite{brunetti}, is a framework which is best suited to discuss the quantization of a field theory on a globally hyperbolic spacetime, as highlighted in Section \ref{Sec: Deformation Quantization}. One can summarize it as a two-step procedure. The first step consists in the identification of a suitable $*$-algebra of observables $\mathcal{A}$ which encodes all structural properties, such as covariance, dynamics, locality and the canonical commutation or anti-commutation relations, depending on whether the underlying field theory has a Bosonic or Fermionic character, respectively. The second one calls for the selection of an algebraic state, that is a positive, normalized and linear functional on the quantum algebra $\mathcal{A}$, which allows to recover the standard probabilistic interpretation proper of quantum theories via the renown GNS theorem, \textit{cf}., Theorem \ref{Thm: GNS}. Among the plethora of admissible states, only a handful can be recognized as being physically sensible. They are characterized by the {\em Hadamard property} which is a constraint on the singular structure of the underlying two-point correlation function as per Definition \ref{Def: Hadamard 2-pt}. In turn, this guarantees that the quantum fluctuations of all observables are finite and that it is possible to identify a local and covariant algebra of Wick polynomials, see also \cite{HollandsWald2001, HollandsWald2002}. This last feature is particularly noteworthy since it entails the possibility of giving a local and covariant definition of a Wick-ordered, quantum stress energy tensor. Yet, in order to ensure covariance, the procedure of constructing a Wick polynomial consists of the subtraction of the singular, covariant component of the two-point function of a Hadamard state. This is known as \emph{Hadamard parametrix}, see Equation \eqref{Eq: local Hadamard parametrix}, and it has two notable properties. First and foremost, it is a bi-solution of the underlying equation of motion only up to a smooth remainder. Furthermore, its definition is not unique and this leads to the existence of regularization freedoms in the construction of Wick polynomials \cite{KhavkineMoretti2015AQFT}. The first property has notable consequences in the definition of the quantum stress-energy tensor since being divergence free relied at a classical level on choosing on-shell configurations. Therefore this feature is no longer automatically assured when considering the Wick-ordered, quantum stress-energy tensor. Yet, at the same time, consistence with Einstein's equations entails that one cannot give up on it with a light heart. Still considering a free scalar field, this problem has been thoroughly investigated and solved in the literature, for example in \cite{HollandsWald2005} using the principle of general local covariance and exploiting the freedoms in the definition of the Hadamard parametrix. 

Henceforth, we consider instead a complementary approach discussed in \cite{moretti}. The starting point is the observation that, in the definition of the classical stress-energy tensor, there is an underlying freedom. Calling $P$ the Klein-Gordon operator and $\varphi$ the underlying scalar field, one can always add to the classical stress-energy tensor a contribution of the form $\eta g_{\mu\nu}\varphi P\varphi$, where $\eta\in\mathbb{R}$, while $g$ is the background metric. If one considers at a classical level on-shell configurations, this term is vanishing, conserved and traceless. Yet, when promoting it at a quantum level, these features are lost due to Wick ordering. In \cite{moretti} it is shown that, if and only if one sets $\eta=\frac{1}{3}$, then the Wick-ordered quantum stress-energy tensor is divergence free. The price to pay for this result is that, at the level of trace, an additional, state independent contribution appears. Since this depends only on the mass of the field and on the geometry of the underlying background, this is known as {\em trace (or conformal) anomaly}, see \cite{Wald1978TraceAnomaly} and see also \cite{FerreroFranchinoVinasFrobLima2024TraceAnomaly} for a generalized, universal notion of the trace anomaly for theories which are not conformally invariant at the classical level. This feature is not proper only of a scalar field theory but it appears also in the analysis of other models, see, {\it e.g.}, \cite{DappiaggiHackPinamonti2009DiracTraceAnomaly, FrobZahn2019ChiralTraceAnomaly} for the investigation of spinor fields.

As far as free field theories are concerned, these results lead to a satisfactory scenario, but, the situation is less crystal clear if one considers instead interacting models. In this last chapter of the thesis, we analyse a self-interacting, real and massive scalar field on a four-dimensional globally hyperbolic spacetime and we investigate the structural properties of the associated stress-energy tensor. 

While, at a classical level nothing changes, the non-linear nature of the dynamics alters drastically the behaviour of the system at a quantum level. We shall work within the framework of perturbative algebraic quantum field theory (pAQFT), introduced in Section \ref{Sec: Interacting Theories in pAQFT}. This approach has been developed mainly in the past fifteen years, see for instance \cite{brunetti,klaus, Rejzner_2016}, and it provides a mathematical formalization of the perturbative approach to interacting field theories which has the notable property of being directly applicable also to models on curved backgrounds. 

It is worth mentioning that pAQFT has been very successful in making precise several aspects of perturbation theory, especially in connection to Epstein-Glaser renormalization, see also \cite{klaus} and in developing an algebraic approach to gauge theories \cite{FredenhagenRejzner2012BVClassical, FredenhagenRejzner2013BVPerturbativeAQFT}. It is also versatile enough to allow proving the convergence of the perturbative series in certain instances such as the sine-Gordon model, see \cite{BahnsPinamontiRejzner2023EquilibriumSineGordon, BahnsRejzner2018SineGordonPAQFT}, but also \cite{BonicelliDappiaggiRinaldi2023StochasticNLS} for a recent application of pAQFT to the realm of complex systems. Nevertheless, when one restricts attention to Minkowski spacetime, pAQFT is sometimes perceived within parts of the theoretical physics community as a technically demanding framework. Moreover, since its formulation is intrinsically based in position space, it may appear less directly suited to the computational techniques traditionally associated with momentum-space Feynman diagrams. We believe, however, that this perspective captures only part of the picture. In particular, pAQFT provides a powerful framework for clarifying several conceptual and structural aspects of quantum field theory, complementing rather than replacing more conventional perturbative methods. In particular, in this chapter, we will be interested in studying the stress-energy tensor at a quantum level for a real and massive scalar field with a cubic or a quartic self-interaction. Exactly as in the free field scenario, the necessity of replacing classical products of fields with suitable Wick polynomials leads to a loss of the conservation law codified by the stress-energy tensor being divergence free. Using the framework of pAQFT and adapting the approach advocated in \cite{moretti}, we will show that it is still possible to add at a classical level a term which is on-shell vanishing, conserved and traceless. Yet, at a quantum level, it allows us to codify that the quantum stress-energy tensor is divergence free. More precisely we shall prove this statement in Minkowski spacetime up to order $\mathcal{O}(\lambda^3)$ in the coupling constant, although there are no structural hurdles to go at higher order, except for an exponential increase in the computational complexity due to the insurgence of new contributions. The reason for focusing our attention on this background is our desire to make contact with models of interest in hadronic physics as explained below. Yet our approach and all the formulae we obtain can be used on a generic globally hyperbolic spacetime. In this case, it turns out that, in order to cancel the additional terms in the divergence of the stress-energy tensor due to the interacting potential, we are left with a remaining contribution. This is constructed out of geometric tensors, and, therefore, it is both local and covariant. In Minkowski spacetime, as well as in every maximally symmetric globally hyperbolic background, it is automatically zero, but, in general, one can cancel it by exploiting that the Wick-ordered stress-energy tensor admits a large class of regularization ambiguities, as already discussed in \cite{HollandsWald2005}. We feel that this is rather remarkable since, contrary to expectations, it points in the direction that the approach advocated in \cite{moretti} also works for interacting models, provided one takes into account all the ambiguities discussed in \cite{HollandsWald2005}. One of the reasons for this unexpected outcome lies in the fact that, after adding an on-shell vanishing, conserved and traceless contribution following \cite{moretti}, the stress-energy tensor becomes quadratic in the underlying fields. However, it is unclear whether this property would survive at higher orders in perturbation theory.

From a physical viewpoint the problem under investigation is of interest since the trace anomaly plays a crucial r\^ole in the computation of a property of the energy momentum tensor (EMT) known as \emph{D-term}, see \cite{Maynard2025EnergyMomentumPhi4, PolyakovSchweitzer2018ForcesInsideHadrons}. Unlike other EMT form factors, the D-term is not framed by fundamental properties of particles, like mass or spin, but, being related to the variation of the spatial components of the spacetime metric, it can be expressed in terms of the stress-energy tensor.  
However, in view of the complexity of hadronic structures and of computations in quantum chromodynamics, it is convenient to study the D-term in the case of simpler theories. For instance, the D-term of a free, scalar field theory on Minkowski spacetime has been computed in the literature, see, \textit{e.g.}, \cite{HudsonSchweitzer2017DTermSpin0}. Therefore, the next sensible step is to investigate how the D-term associated to the scalar theory changes under an infinitesimally small interaction. This question has been addressed up to one-loop order in \cite{Maynard2025EnergyMomentumPhi4}, where it was shown that the D-term for the $\Phi^4$ theory is strongly affected by interactions. The same finding was obtained for the $\Phi^3$ theory, suggesting that this behavior should be independent from the type of interaction. This discussion entails that the D-term must be the particle property most sensitive to the variations of the dynamics in a system. As a consequence, we expect that it can be retrieved from the trace anomaly of the interacting stress-energy tensor and this represents a key motivation for the realization of this work. 

\paragraph{Synopsis --} The outline of the chapter is the following. In Section \ref{Sec: Free Stress-Energy Tensor} we focus on free field theories and we rewrite the approach of \cite{moretti} in the language of functionals which is more suited to the perturbative approach. The main results are discussed in Section \ref{Sec: Interacting Stress-Energy Tensor} where we consider a massive, real scalar field with a cubic or a quartic self-interaction. We prove that a generalization of the work of \cite{moretti} to these cases is possible and we show that the Wick-ordered, the quantum stress-energy tensor is divergence free up to order $\mathcal{O}(\lambda^3)$ in perturbation theory. We establish this result under the specific assumption that $v_1(z,z)$ as per Equation \eqref{Eq: v1} is a constant function. This property holds true on maximally symmetric backgrounds, such as Minkowski or de Sitter spacetimes. In addition we compute explicitly the corrections to the trace anomaly for a quartic self-interaction term.

For the background material needed throughout this part, we refer to Chapter \ref{chapter1}, in particular Sections \ref{Sec: Deformation Quantization} and \ref{Sec: Interacting Theories in pAQFT}, and to Appendices \ref{App: microlocal analysis} and \ref{App: Wick Polynomials}.

\section{On the stress-energy tensor for a free theory}\label{Sec: Free Stress-Energy Tensor}

We begin with the free real scalar field on a four-dimensional globally hyperbolic spacetime $(\mathcal{M},g)$. Its dynamics is governed by the Klein-Gordon operator
\begin{equation}
    \label{Eq: KG SET}
    P \doteq \Box_g + m^2 + \xi \mathrm{R},
\end{equation}
where $\Box_g \doteq g_{\mu \nu} \nabla^\mu \nabla^\nu$ is the D'Alembert operator associated with $g$, $m^2\geq 0$, and $\xi\in\mathbb{R}$ is the coupling to the scalar curvature $\mathrm{R}$. The aim of this section is to recast the construction and the basic properties of the corresponding stress-energy tensor in the functional language used throughout perturbative algebraic quantum field theory. This formulation will then be adapted, in Section \ref{Sec: Interacting Stress-Energy Tensor}, to the self-interacting case. We follow mainly the approach of \cite{moretti}, with particular emphasis on the conservation law and on the emergence of the trace anomaly.

At the classical level, the stress-energy tensor is obtained by varying the action with respect to the inverse metric:
\begin{equation}
\label{Eq: Definition of Stress-Energy Tensor}
        T_{\mu \, \nu} = \frac{-2}{\sqrt{|g|}} \frac{\delta S}{\delta g^{\mu \, \nu}},
\end{equation}
where $S$ denotes the total action. For the free action $S_0$ in Equation \eqref{Eq: Action Terms}, this gives
\begin{flalign}
\label{Eq: SET free theory}
\notag
    T_{\mu \, \nu}(x) &= \partial_{\mu} \varphi(x) \partial_{\nu} \varphi(x) - \frac{1}{2} g_{\mu \, \nu}(x) [\partial^{\rho} \varphi(x) \partial_{\rho} \varphi(x) + m^2 \varphi^2(x)] \\ &+ \xi G_{\mu \, \nu}(x) \varphi^2(x) + \xi [g_{\mu \, \nu}(x) \Box_g - \nabla_{\mu} \nabla_{\nu}] \varphi^2(x),
\end{flalign}
where $G_{\mu \, \nu} = \operatorname{R}_{\mu \, \nu} - \frac{1}{2}\mathrm{R}g_{\mu \, \nu}$ is the Einstein tensor. For $\xi=\frac{1}{6}$ and for $g$ equal to the Minkowski metric, Equation \eqref{Eq: SET free theory} reduces to the improved stress-energy tensor introduced in \cite{coleman}.

\begin{remark}
In spacetime dimension $d\geq 2$, the conformal value of the curvature coupling is
\begin{equation}
\label{Eq: xid}
    \xi_d \doteq \frac{d-2}{4(d-1)}.
\end{equation}
\end{remark}

The tensor in Equation \eqref{Eq: SET free theory} can be interpreted as the integral kernel of a local functional. To fix notation, for $k,k'\in\mathbb{N}$ and for differential operators $K_1,K_2$, we set
$$
(K_1 \Phi^k K_2 \Phi^{k'})_f(\varphi) \doteq \int_{\mathcal{M}^2} d\mu_x d\mu_y\, K_1\varphi^k(x) K_2'\varphi^{k'}(y) f(x)\delta_2(x,y), \qquad \varphi\in\mathcal{E}(\mathcal{M}),
$$
where the prime denotes differentiation with respect to the $y$-variable. At the level of integral kernels, the functional form of the stress-energy tensor is then
\begin{flalign}
    \textbf{T}_{\mu \, \nu}(\varphi)(z)  &=  (\partial_{\mu} \Phi \partial_{\nu} \Phi)(\varphi)(z) - \frac{1}{2}g_{\mu \, \nu}(z)(\partial^{\rho}\Phi\partial_{\rho}\Phi)(\varphi)(z) - \frac{m^2}{2}g_{\mu \, \nu}(z)\Phi^2(\varphi)(z) \notag\\
    \label{Eq: Functional Stress-Energy Tensor} &+ \xi G_{\mu \, \nu}(z)\Phi^2(\varphi)(z) + \xi g_{\mu \, \nu}(z)(\Box_g\Phi^2)(\varphi)(z) - \xi(\nabla_{\mu}\nabla_{\nu}\Phi^2)(\varphi)(z).
\end{flalign}
This is the functional counterpart of the classical improved stress-energy tensor, \textit{cf.} \cite{CallanColemanJackiw1970}. After smearing with a compactly supported test tensor, it defines an element of $\mathcal{P}_{loc}(\mathcal{M})$:
$$
    \textbf{T}_{\mu \, \nu,f}(\varphi) = \int_{\mathcal{M}} d\mu_x\, T_{\mu \, \nu}(x) f^{\mu \, \nu}(x), \qquad \varphi\in\mathcal{E}(\mathcal{M}),
$$
with $f^{\mu \, \nu}\in\Gamma_0^\infty(T\mathcal{M}^{\otimes_s 2})$. Henceforth, unless otherwise stated, we work directly with integral kernels and leave the test tensor implicit. With this mild abuse of notation, we write $\textbf{T}_{\mu \, \nu}\in\mathcal{P}_{loc}(\mathcal{M})$.

Since Equations \eqref{Eq: SET free theory} and \eqref{Eq: Functional Stress-Energy Tensor} are purely classical, they retain the usual on-shell conservation law.

\begin{propd}
Let $(\mathcal{M},g)$ be a globally hyperbolic spacetime and let $\textbf{T}_{\mu \, \nu}\in\mathcal{P}_{loc}(\mathcal{M})$ be the stress-energy tensor in Equation \eqref{Eq: Functional Stress-Energy Tensor}, associated with the Klein-Gordon operator $P$ in Equation \eqref{Eq: KG SET}. If $\mathcal{S}_P(\mathcal{M})$ denotes the space of smooth solutions to the Klein-Gordon equation, see Equation \eqref{Eq: SP}, then
$$
    \nabla^{\mu}\textbf{T}_{\mu \, \nu}(\varphi_0)(z)=0, \qquad \varphi_0\in\mathcal{S}_P(\mathcal{M}).
$$
\end{propd}

\begin{proof}
The result follows by differentiating Equation \eqref{Eq: Functional Stress-Energy Tensor}, using the Bianchi identity for $G_{\mu\nu}$, and imposing $P\varphi_0=0$. Since this is the standard classical computation, we omit the details.
\end{proof}

We shall also need the trace, since this is the quantity in which the conformal anomaly appears after quantization. In four spacetime dimensions, on shell one obtains
\begin{equation}
\label{Eq: Classical Trace}
    T(\varphi_0)(z) \doteq g^{\mu \, \nu}(z)\textbf{T}_{\mu \, \nu}(\varphi_0)(z) = -m^2\Phi^2(\varphi_0)(z) + \frac{1}{2}(6\xi-1)(\Box_g\Phi^2)(\varphi_0)(z),
\end{equation}
for all $\varphi_0\in\mathcal{S}_P(\mathcal{M})$. Thus the classical trace vanishes for a massless, conformally coupled real scalar field, namely when $m=0$ and $\xi=\frac{1}{6}$.

\begin{remark}
In the massless theory and in dimension $d\geq 2$, the classical trace takes the form
$$
    T(\varphi_0)(z) = \frac{\xi_d-\xi}{4\xi_d-1}\Box_g\Phi^2(\varphi_0)(z), \qquad \varphi_0\in\mathcal{S}_P(\mathcal{M}),
$$
where $\xi_d$ is the conformal coupling in Equation \eqref{Eq: xid}; see also \cite[Sec. 2]{moretti}.
\end{remark}

We now pass to the quantum theory. In view of Section \ref{Sec: Deformation Quantization}, the quantum stress-energy tensor is obtained by representing the functional in Equation \eqref{Eq: Functional Stress-Energy Tensor} on the algebra $\mathrm{Pol}_{\Delta_+}(\mathcal{M})$ of microcausal functionals, where $\Delta_+$ denotes the Hadamard two-point function, \textit{cf.} Convention \ref{Not: two-point function}. The construction proceeds in two steps. First, one defines an abstract Wick-ordered stress-energy tensor, in the sense of Definition \ref{Def: Wick ordering}. Equivalently, one may use point-splitting to define the regularized stress-energy tensor \cite{moretti}:
\begin{equation}
    \label{Eq: regularized stress-energy tensor}
    \wickk{(T_{\mu \, \nu})_\omega(f)} \doteq \lim_{y\to x} D_{\mu \, \nu'}(\Delta_+-H)(f\delta_2),
\end{equation}
where primed indices refer to the $y$-variable. The bi-differential operator $D_{\mu\nu'}$ is given by
\begin{equation}
\label{eq:improved-bidifferential-operator}
\begin{aligned}
D_{\mu \nu'}
={}& (1-2\xi)\nabla_\mu \nabla_{\nu'}
-2\xi\, g_{\nu'}{}^{\nu}\nabla_\mu \nabla_\nu
+\left(2\xi-\frac{1}{2}\right)g_{\mu \nu'}g^{\rho \sigma'}\nabla_\rho \nabla_{\sigma'}  \\
&+2\left(\xi-\frac{1}{6}\right)g_{\mu \nu'}\Box_g
-\frac{1}{6}m^2g_{\mu \nu'}
+\xi\left(\mathrm{R}_{\mu \nu'}-\frac{1}{6}\mathrm{R}g_{\mu \nu'}\right),
\end{aligned}
\end{equation}
see \cite[Def. 3.1, Def. 3.2 and Eq. (44)]{moretti} and \cite{DappiaggiFredenhagenPinamonti2008}. The second step consists in representing the resulting object on $\mathrm{Pol}_{\Delta_+}(\mathcal{M})$ according to Definition \ref{Def: Concrete Wick ordering}.

This quantization procedure preserves locality and covariance, but it does not automatically preserve dynamical identities. The reason is that the Hadamard parametrix $H$ is a bi-solution of the field equation only modulo smooth terms. Consequently, the Wick-ordered stress-energy tensor of a free field need not be divergence free. This obstruction can be removed by exploiting the renormalization freedom in the definition of Wick polynomials, as in \cite{HollandsWald2005}.

The equivalent procedure adopted in \cite{moretti}, and followed here, uses a classical freedom already present before quantization. One may add to the stress-energy tensor a term proportional to the equation of motion. This term vanishes on shell and is both conserved and traceless on shell. Thus, for a parameter $\eta\in\mathbb{R}$, we set
\begin{flalign}
\label{Eq: improved SET}
    T_{\mu \, \nu}^{(\eta)}(z) &= \partial_\mu\varphi(z)\partial_\nu\varphi(z) - \frac{1}{2}g_{\mu \, \nu}(z)[\partial^\rho\varphi(z)\partial_\rho\varphi(z)+m^2\varphi^2(z)] \notag\\
    &+ \xi G_{\mu \, \nu}(z)\varphi^2(z) + \xi[g_{\mu \, \nu}(z)\Box_g-\nabla_\mu\nabla_\nu]\varphi^2(z) + \eta g_{\mu \, \nu}(z)\varphi(z)(P\varphi)(z),
\end{flalign}
where $P$ is the Klein-Gordon operator in Equation \eqref{Eq: KG SET}. In functional form this corresponds to
\begin{flalign}
\label{Eq: Functional Extra Stress-Energy Tensor}
\textbf{T}_{\mu \, \nu}^{(\eta)}(\varphi)(z)  &=  (\partial_{\mu}\Phi\partial_{\nu}\Phi)(\varphi)(z) - \frac{1}{2}g_{\mu \, \nu}(z)(\partial^\rho\Phi\partial_\rho\Phi)(\varphi)(z) - \frac{m^2}{2}g_{\mu \, \nu}(z)\Phi^2(\varphi)(z) \notag\\
&+ \xi G_{\mu \, \nu}(z)\Phi^2(\varphi)(z) + \xi g_{\mu \, \nu}(z)(\Box_g\Phi^2)(\varphi)(z) - \xi(\nabla_\mu\nabla_\nu\Phi^2)(\varphi)(z) \notag\\
&+ \eta g_{\mu\nu}(z)(\Phi P\Phi)(\varphi)(z),
\end{flalign}
with $\varphi\in\mathcal{E}(\mathcal{M})$. The following result is the functional reformulation of \cite[Thm. 3.2]{moretti}, stated in four spacetime dimensions.

\begin{theorem}
\label{Thm: Quantum SET}
Let $(\mathcal{M},g)$ be a $4$-dimensional globally hyperbolic spacetime and let $\Delta_+$ be a Hadamard two-point function for a real scalar field whose dynamics is governed by the Klein-Gordon operator $P$ in Equation \eqref{Eq: KG SET}. Let $\wickk{\textbf{T}_{\mu \, \nu}^{(\eta)}}(z)=\alpha_{-H}(\textbf{T}_{\mu \, \nu}^{(\eta)})(z)$ denote the integral kernel of the Wick-ordered stress-energy tensor, as in Equation \eqref{Eq: Wick ordering}. Then:
    \begin{itemize}
        \item[1.] $\nabla^\mu\wickk{\textbf{T}_{\mu \, \nu}^{(\eta)}}(z)=0$ if and only if $\eta=\frac{1}{3}$;
        \item[2.] the Wick-ordered functional $\wickk{g_{\mu\nu}(\Phi P\Phi)}(z)=g_{\mu\nu}(z)\alpha_{-H}(\Phi P\Phi)(z)$ is proportional to the identity functional, namely
        $$
            \wickk{(\Phi P\Phi)}(z) = \frac{3}{4\pi^2}v_1(z,z)\textbf{1},
        $$
        where $v_1$ is the first coefficient in the Hadamard expansion in Equation \eqref{Eq: Hadamard recursion relations on M even};
        \item[3.] if $\eta=\frac{1}{3}$ and $\xi=\frac{1}{6}$, then the trace is
        \begin{equation}
        \label{Eq: trace SET}
            \wickk{\textbf{T}}(z) = g^{\mu\nu}(z)\wickk{\textbf{T}_{\mu \, \nu}^{(\frac{1}{3})}}(z) = -m^2\wickk{\Phi^2}(z) + \frac{1}{4\pi^2}v_1(z,z)\textbf{1}.
        \end{equation}
        The term proportional to $v_1(z,z)$ is called the \textbf{conformal}, or \textbf{trace}, \textbf{anomaly}.
    \end{itemize}
\end{theorem}

The anomaly in Equation \eqref{Eq: trace SET} is state independent and therefore expresses a structural feature of the quantized stress-energy tensor. Using the Hadamard recursion relations, $v_1$ can be written in terms of local curvature invariants. For $\xi=\frac{1}{6}$ one obtains, see \textit{e.g.} \cite{Decanini:2005eg},
\begin{equation}
\label{Eq: v1}
    v_1(z,z) = \frac{m^4}{8}+\frac{1}{720}\left[C_{\mu\nu\rho\sigma}(z)C^{\mu\nu\rho\sigma}(z) + \operatorname{R}_{\mu\nu}(z)\operatorname{R}^{\mu\nu}(z)-\frac{\mathrm{R}^2}{3}(z)+\Box_g\mathrm{R}(z)\right],
\end{equation}
where $C_{\mu\nu\rho\sigma}$ and $\operatorname{R}_{\mu\nu}$ denote, respectively, the Weyl and Ricci tensors associated with $g$.

We conclude this section by spelling out the flat-spacetime case, where the Hadamard coefficients can be computed explicitly.

\begin{example}
Let $\mathbb{M}\doteq(\mathbb{R}^4,\eta)$ be four-dimensional Minkowski spacetime. Here $\eta$ denotes the Minkowski metric and should not be confused with the parameter $\eta$ in Equation \eqref{Eq: improved SET}, which is now set equal to $\frac{1}{3}$. Consider a real scalar field on $\mathbb{M}$, and let $\omega^{\mathbb{M}}$ be a Gaussian Hadamard state with associated Hadamard parametrix $H$. Since all curvature tensors vanish, Equation \eqref{Eq: v1} gives
\begin{equation}
      [v_1] = \frac{m^4}{8}.
\end{equation}
The Wick-ordered stress-energy tensor is
\begin{flalign}
\notag
       \wickk{T_{\mu \, \nu}^{(\frac{1}{3})}}(z)  &\doteq \wickk{\partial_{\mu}\varphi(z)\partial_{\nu}\varphi(z)} - \frac{1}{2}\wickk{\eta_{\mu \, \nu}(z)\partial_\rho\varphi(z)\partial^\rho\varphi(z)} \\
       &- \frac{m^2}{2}\wickk{\eta_{\mu \, \nu}(z)\varphi^2(z)} + \frac{1}{3}\wickk{\eta_{\mu \, \nu}(z)\varphi(z)(\Box_\eta+m^2)\varphi(z)},
\end{flalign}
where the last term is precisely the additional contribution selected in Theorem \ref{Thm: Quantum SET}. In this setting, Equation \eqref{Eq: trace SET} becomes
$$
      T = \langle 0 | \eta_{\mu \, \nu}(T^{(\frac{1}{3})})^{\mu \, \nu} |0\rangle = - :m^2\varphi^2(f): + \frac{m^4}{16\pi^2}\int_{\mathbb{M}} f(x)\,dx, \qquad f\in\mathcal{D}(\mathbb{M}).
$$
Thus, in the conformal limit $m\to 0^+$, the stress-energy tensor is traceless. This conclusion relies on the special geometry of Minkowski spacetime, and more precisely on the absence of curvature. Finally, if $H_\lambda,H_{\lambda'}\in\mathcal{D}'(\mathbb{M}^2,\mathbb{C})$ are two Hadamard parametrices corresponding to different length scales, then
$$
       \wickk{T_{\mu \, \nu}^{(\frac{1}{3})}(z)}_{\lambda} = \wickk{T_{\mu \, \nu}^{(\frac{1}{3})}(z)}_{\lambda'} + \frac{m^4}{32\pi^2}\eta_{\mu \, \nu}\ln\frac{\lambda}{\lambda'},
$$
where $\wickk{T_{\mu \, \nu}(z)}_{\lambda}$ and $\wickk{T_{\mu \, \nu}(z)}_{\lambda'}$ denote the corresponding Wick-ordered stress-energy tensors.
\end{example}

\section{Stress-energy tensor for a self-interacting theory}\label{Sec: Interacting Stress-Energy Tensor}

We now turn to a real scalar field on a four-dimensional globally hyperbolic spacetime $(\mathcal{M},g)$, whose dynamics is determined by the classical action in Equation \eqref{Eq: Action Splitting}. We consider polynomial self-interactions of degree $n=3$ or $n=4$. Varying the action with respect to the inverse metric gives
\begin{flalign}
    \mathcal{T}_{\mu \, \nu}(z) &= \partial_{\mu}\varphi(z)\partial_{\nu}\varphi(z) - \frac{1}{2}g_{\mu \, \nu}(z)[\partial^\rho\varphi(z)\partial_\rho\varphi(z)-m^2\varphi^2(z)] \notag\\
    &- \frac{\lambda}{n!}g_{\mu \, \nu}(z)\varphi^n(z) + \xi G_{\mu \, \nu}(z)\varphi^2(z) + \xi[g_{\mu \, \nu}(z)\Box_g-\nabla_\mu\nabla_\nu]\varphi^2(z). \label{Eq: Interacting Stress-Energy Tensor}
\end{flalign}

As in the free case, we regard \eqref{Eq: Interacting Stress-Energy Tensor} as the integral kernel of a local functional $\boldsymbol{\mathcal{T}}_{\mu \, \nu}\in\mathcal{P}_{loc}(\mathcal{M})$. Thus, for every $\varphi\in\mathcal{E}(\mathcal{M})$,
\begin{flalign}
    \boldsymbol{\mathcal{T}}_{\mu \, \nu}[\varphi](z) &= (\partial_{\mu}\Phi\partial_{\nu}\Phi)[\varphi](z) - \frac{1}{2}g_{\mu \, \nu}(z)[(\partial^\rho\Phi\partial_\rho\Phi)[\varphi](z)-m^2\Phi^2[\varphi](z)] \notag\\
    &- \frac{\lambda}{n!}g_{\mu \, \nu}(z)\Phi^n[\varphi](z) + \xi G_{\mu \, \nu}(z)\Phi^2[\varphi](z) + \xi[[g_{\mu \, \nu}(z)\Box_g-\nabla_\mu\nabla_\nu]\Phi^2](\varphi)(z). \label{Eq: Functional Interacting Stress-Energy Tensor}
\end{flalign}
Equations \eqref{Eq: Interacting Stress-Energy Tensor} and \eqref{Eq: Functional Interacting Stress-Energy Tensor} are still classical objects. In particular, they encode the on-shell conservation law before any Wick ordering or perturbative construction is introduced.

\begin{propd}
Let $(\mathcal{M},g)$ be a globally hyperbolic spacetime without boundary, and let $\boldsymbol{\mathcal{T}}_{\mu \, \nu}\in\mathcal{P}_{loc}(\mathcal{M})$ be the stress-energy tensor in Equation \eqref{Eq: Functional Interacting Stress-Energy Tensor}, associated with the nonlinear dynamics in Equation \eqref{Eq: non-linear dynamics}. Define
$$
\mathcal{S}_{P_\lambda}(\mathcal{M}) \doteq \left\{\varphi\in\mathcal{E}(\mathcal{M})\,\middle|\, P\varphi=\frac{\lambda}{(n-1)!}\varphi^{n-1}\right\}.
$$
Then
$$
    \nabla^\mu\boldsymbol{\mathcal{T}}_{\mu \, \nu}[\varphi_0](z)=0, \qquad \varphi_0\in\mathcal{S}_{P_\lambda}(\mathcal{M}).
$$
\end{propd}

\begin{proof}
Fix $\varphi_0\in\mathcal{S}_{P_\lambda}(\mathcal{M})$. It is enough to work at the level of integral kernels. Applying $\nabla^\mu$ to Equation \eqref{Eq: Interacting Stress-Energy Tensor}, using the Bianchi identity for $G_{\mu\nu}$ and the scalar identity
\begin{equation}
\label{Eq: identity on scalar functions}
    \nabla_\nu\Box_g - \Box_g\nabla_\nu = -\mathrm{R}_{\mu \, \nu}\nabla^\mu,
\end{equation}
one obtains
$$
    \nabla^\mu\mathcal{T}_{\mu \, \nu}[\varphi_0](z) = -\left[(\Box_g+m^2+\xi\mathrm{R}(z))\varphi_0(z)-\frac{\lambda}{(n-1)!}\varphi_0^{n-1}(z)\right]\partial_\nu\varphi_0(z).
$$
The right-hand side vanishes because $\varphi_0$ satisfies the interacting equation of motion.
\end{proof}

The quantum theory introduces two additional features. First, products of fields must be replaced by Wick polynomials, exactly as in the free case. Secondly, the dynamics is nonlinear, so the classical field must be replaced by the corresponding interacting quantum field. In pAQFT this is done through the Bogoliubov map, see Section \ref{Sec: Bogoliubov map}, and all statements are therefore understood as formal power series in the coupling constant $\lambda$. The goal is to show that the construction of \cite{moretti} can still be implemented perturbatively: after a suitable classical modification, the quantum interacting stress-energy tensor is conserved up to second order in perturbation theory. The corresponding trace is modified accordingly.

The required classical modification is the analogue of the one used in the free theory. We add an on-shell vanishing contribution which is also conserved and traceless on shell:
$$
    \eta g_{\mu \, \nu}(z)\left(\varphi(z)P\varphi(z)-\frac{\lambda}{(n-1)!}\varphi^n(z)\right).
$$
Accordingly, we define $\boldsymbol{\mathcal{T}}^\eta_{\mu \, \nu}\in\mathcal{P}_{loc}(\mathcal{M})$ by
\begin{equation}
\label{Eq: Extended Intracting Quantum Stress-Energy Tensor}
\boldsymbol{\mathcal{T}}^\eta_{\mu \, \nu}(z)=\boldsymbol{\mathcal{T}}_{\mu \, \nu}(z)+\eta g_{\mu\nu}(z)\left((\Phi P\Phi)(z)-\frac{\lambda}{(n-1)!}\Phi^n(z)\right).
\end{equation}

To determine the value of $\eta$ which cancels the divergence of the quantum stress-energy tensor, we represent Equation \eqref{Eq: Extended Intracting Quantum Stress-Energy Tensor} on $\mathrm{Pol}_{\Delta_+}(\mathcal{M})$, see Definition \ref{Def: local and covariant algebra of Wick polynomials}, and then apply the Bogoliubov map in Equation \eqref{Eq: Bogoliubov map}. The terms appearing in this expansion have the same algebraic structure, which is isolated in the following lemma.

\begin{lemd}\label{Lem: Il conto si fa così}
Let $(\mathcal{M},g)$ be a $4$-dimensional globally hyperbolic spacetime without boundary. Let
$$
\begin{cases}
    D_1 = a(x)\nabla_{\mu_1}\ldots\nabla_{\mu_i}, \qquad a\in C^\infty(\mathcal{M}), \\
    D_2 = b(x)\nabla_{\nu_1}\ldots\nabla_{\nu_j}, \qquad b\in C^\infty(\mathcal{M}),
\end{cases}
$$
be finite-order differential operators built from the Levi-Civita connection of $g$. Let $F\in\mathcal{P}_{loc}(\mathcal{M})$ be defined by
$$
    F_f[\varphi] = \int_{\mathcal{M}} d\mu_x\, f(x)D_1\varphi(x)D_2\varphi(x),
$$
where $f\in\Gamma_0^\infty(T\mathcal{M}^{\otimes(i+j)})$. Then, for every bi-distribution $K\in\mathcal{D}'(\mathcal{M}^2,\mathbb{C})$ and for all $f,h\in\mathcal{D}(\mathcal{M})$, one has, at the level of integral kernels,
\begin{flalign}
    &(V_h\star_K F_f)[\varphi] = V_h[\varphi]F_f[\varphi] - \frac{\hbar^2}{(n-2)!}\int_{\mathcal{M}^2} d\mu_x d\mu_z\, h(x)f(z)D_1K(x,z)D_2K(x,z)\varphi^{n-2}(x) \notag\\
    &- \frac{\hbar}{(n-1)!}\int_{\mathcal{M}^2} d\mu_x d\mu_z\, h(x)f(z)[D_1K(x,z)D_2\varphi(z)+D_1\varphi(z)D_2K(x,z)]\varphi^{n-1}(x), \label{Eq: Useful product}
\end{flalign}
where $V_h$ is the interaction potential in Equation \eqref{Eq: Action Terms}.
\end{lemd}

\begin{proof}
The formula follows by expanding the star product in Equation \eqref{Eq: star product}. Since $F_f$ is quadratic in the field, only the terms up to second order in the exponential can contribute.
\end{proof}

We can now compute the expectation value of the interacting quantum stress-energy tensor. As in Section \ref{Sec: Examples}, we apply the Bogoliubov map \eqref{Eq: Bogoliubov map} and evaluate the resulting expression at $\varphi=0$, in accordance with Remark \ref{Rem: Expectation value}. Iterating Lemma \ref{Lem: Il conto si fa così} gives
\begin{equation}
\label{Eq: Expanded Stress-Energy Tensor}
    R_{\lambda V}(\boldsymbol{\mathcal{T}}^\eta_{\mu \, \nu})\vert_{\varphi=0}(z) = \boldsymbol{\mathcal{T}}^\eta_{\mu \, \nu}\vert_{\varphi=0}(z) + R_{\lambda V}^{(2)}(\boldsymbol{\mathcal{T}}^\eta_{\mu \, \nu})\vert_{\varphi=0}(z) + \mathcal{O}(\lambda^3).
\end{equation}
The first-order term in $\lambda$ vanishes identically at $\varphi=0$. The contribution of order $\lambda^2$ is
\begin{flalign}
R_{\lambda V}^{(2)} &(\boldsymbol{\mathcal{T}}^\eta_{\mu \, \nu})\vert_{\varphi=0}(z) = \frac{\lambda^2\hbar^{n-1}}{2(n-1)!}\int_{\mathcal{M}^2} d\mu_x d\mu_y\, h(x)h(y) \notag\\
&\left[2H^{n-1}(x,y)A_{\mu\nu,1}(x,y,z)-H_{AF}^{n-1}(x,y)A_{\mu\nu,2}(x,y,z)-H_F^{n-1}(x,y)A_{\mu\nu,3}(x,y,z)\right], \label{Eq: Quantum Stress-Energy Tensor Splitting}
\end{flalign}
where the three kernels have the same form. For two kernels $K_1,K_2$, define
\begin{flalign}
\label{Eq: Generic A Kernel}
A_{\mu\nu}[K_1,K_2]&(x,y,z) = \partial_\mu K_1(x,z)\partial_\nu K_2(y,z) + \partial_\nu K_1(x,z)\partial_\mu K_2(y,z) \notag\\
&- g_{\mu \, \nu}(z)\partial_\rho K_1(x,z)\partial^\rho K_2(y,z) - (g_{\mu \, \nu}(z)m^2-2\xi G_{\mu \, \nu}(z))K_1(x,z)K_2(y,z) \notag\\
&+4\xi g_{\mu \, \nu}(z)\partial_\rho K_1(x,z)\partial^\rho K_2(y,z) \notag\\
&+2\xi g_{\mu \, \nu}(z)(K_1(x,z)\Box_gK_2(y,z)+\Box_gK_1(x,z)K_2(y,z)) \notag\\
&-2\xi(\partial_\mu K_1(x,z)\partial_\nu K_2(y,z)+\partial_\nu K_1(x,z)\partial_\mu K_2(y,z)) \notag\\
&-2\xi(K_1(x,z)\nabla_\mu\partial_\nu K_2(y,z)+\nabla_\mu\partial_\nu K_1(x,z)K_2(y,z)) \notag\\
&+\eta g_{\mu \, \nu}(z)(K_1(x,z)P K_2(y,z)+P K_1(x,z)K_2(y,z)).
\end{flalign}
Then
\begin{align}
A_{\mu\nu,1}(x,y,z) &\doteq A_{\mu\nu}[H,H_F](x,y,z), \label{Eq: A1}\\
A_{\mu\nu,2}(x,y,z) &\doteq A_{\mu\nu}[H,H](x,y,z), \label{Eq: A2}\\
A_{\mu\nu,3}(x,y,z) &\doteq A_{\mu\nu}[H_F,H_F](x,y,z). \label{Eq: A3}
\end{align}
The powers $H_F^{n-1}$ and $H_{AF}^{n-1}$ in Equation \eqref{Eq: Quantum Stress-Energy Tensor Splitting}, for $n=3,4$, are not canonically defined as distributions on $\mathcal{M}\times\mathcal{M}$. As in Equation \eqref{Eq: Perturbative Squared Field} and in the discussion following it, this requires an extension, hence a choice of renormalization scheme. In what follows such an extension is assumed to be fixed.

\begin{notation}\label{Not: Assumption on H}
From now on, $H$ denotes the two-point function of a Gaussian Hadamard state on the globally hyperbolic spacetime $(\mathcal{M},g)$, and $H_F$ denotes the associated Feynman propagator. This is a slight abuse of notation, but it allows us to use the same symbols as above while imposing the additional identities needed in the following computations.
\end{notation}

\begin{theorem}\label{Thm: Conservation Interacting Stress-Energy Tensor}
Let $(\mathcal{M},g)$ be a $4$-dimensional globally hyperbolic spacetime without boundary, and let $V$ be the interaction potential in Equation \eqref{Eq: Action Terms}. Let $R_{\lambda V}(\boldsymbol{\mathcal{T}}^\eta_{\mu \, \nu})(z)$ be the integral kernel of the interacting quantum stress-energy tensor associated with Equation \eqref{Eq: Extended Intracting Quantum Stress-Energy Tensor}. The order-$\lambda^2$ contribution to its divergence vanishes if and only if $\eta=\frac{1}{n}$, for $n=3,4$. In that case,
\begin{equation}
\label{Eq: Divergence Stress-Energy Tensor order 2}
     \nabla^\mu R_{\lambda V}(\boldsymbol{\mathcal{T}}^\eta_{\mu \, \nu})\vert_{\varphi=0}(z)=\frac{1-3\eta}{4\pi^2}\partial_\nu v_1(z,z)+\mathcal{O}(\lambda^3),
\end{equation}
where $v_1$ is the first Hadamard coefficient in Equation \eqref{Eq: Hadamard recursion relations on M even}.
\end{theorem}

\begin{proof}
Consider first the term $R_{\lambda V}^{(2)}(\boldsymbol{\mathcal{T}}^\eta_{\mu \, \nu})\vert_{\varphi=0}(z)$ in Equation \eqref{Eq: Quantum Stress-Energy Tensor Splitting}. The three contributions, proportional respectively to $H^{n-1}$, $H_{AF}^{n-1}$ and $H_F^{n-1}$, have the same algebraic structure. We therefore write them as $H^{n-1}(x,y)A_{\mu\nu}(x,y,z)$, suppressing the label that distinguishes Equations \eqref{Eq: A1}, \eqref{Eq: A2} and \eqref{Eq: A3}. By the Leibniz rule,
\begin{flalign*}
    \nabla^\mu\left(H^{n-1}(x,y)A_{\mu\nu}(x,y,z)\right)
    &= (n-1)H^{n-2}(x,y)\nabla^\mu H(x,y)A_{\mu\nu}(x,y,z) \\
    &\quad + H^{n-1}(x,y)\nabla^\mu A_{\mu\nu}(x,y,z).
\end{flalign*}
For a generic pair of kernels $H_1,H_2$, the kernel $A_{\mu\nu}$ is given by Equation \eqref{Eq: Generic A Kernel}. A direct computation gives
\begin{flalign}
\label{Eq: Useful Formula}
    \nabla^{\mu}&\left[A_{\mu\nu}[H_1,H_2](x,y,z)-\eta g_{\mu \, \nu}(z)(H_1(x,z)PH_2(y,z)+PH_1(x,z)H_2(y,z))\right] \notag\\
    &= \Box_gH_1(x,z)\partial_\nu H_2(y,z) + \partial_\nu H_1(x,z)\Box_gH_2(y,z) \notag\\
    &\quad -(m^2+\xi\mathrm{R})(\partial_\nu H_1(x,z)H_2(y,z)+H_1(x,z)\partial_\nu H_2(y,z)) \notag\\
    &\quad +2\xi[H_1(x,z)\partial_\nu\Box_gH_2(y,z)-H_1(x,z)\Box_g\partial_\nu H_2(y,z)+\mathrm{R}_{\mu \, \nu}H_1(x,z)\partial^\mu H_2(y,z)] \notag\\
    &\quad +2\xi[\partial_\nu\Box_gH_1(x,z)H_2(y,z)-\Box_g\partial_\nu H_1(x,z)H_2(y,z)+\mathrm{R}_{\mu \, \nu}\partial^\mu H_1(x,z)H_2(y,z)].
\end{flalign}
Using the identity in Equation \eqref{Eq: identity on scalar functions}, the last two lines cancel, and therefore
$$
    \nabla^\mu[\cdots] = -PH_1(x,z)\partial_\nu H_2(y,z)-\partial_\nu H_1(x,z)PH_2(y,z).
$$
Collecting all surviving terms, one obtains
\begin{flalign}
\label{Eq: nabla R}
    \nabla^{\mu} &R_{\lambda V}(\boldsymbol{\mathcal{T}}^\eta_{\mu \, \nu})\vert_{\varphi=0}(z) = \frac{\lambda^2\hbar^{n-1}}{2(n-1)!}\int_{\mathcal{M}^2} d\mu_x d\mu_y\, h(x)h(y) \notag\\
    &\left\{2H^{n-1}(x,y)[-PH(x,z)\partial_\nu H_F(y,z)-\partial_\nu H(x,z)PH_F(y,z)]\right. \notag\\
    &\left. -H_{AF}^{n-1}(x,y)[-PH(x,z)\partial_\nu H(y,z)-\partial_\nu H(x,z)PH(y,z)]\right. \notag\\
    &\left. -H_F^{n-1}(x,y)[-PH_F(x,z)\partial_\nu H_F(y,z)-\partial_\nu H_F(x,z)PH_F(y,z)]\right\} \\
    &+ \eta\frac{\lambda^2\hbar^{n-1}}{(n-1)!}\int_{\mathcal{M}} d\mu_y\, h(y)g_{\mu \, \nu}(z)\nabla^\mu[H^n(z,y)-H_F^n(z,y)] + \mathcal{O}(\lambda^3).
\end{flalign}
The last integral satisfies
\begin{flalign*}
    \int_{\mathcal{M}} d\mu_y\, h(y)g_{\mu \, \nu}(z)\nabla^\mu[H^n(z,y)-H_F^n(z,y)]
    &= n\int_{\mathcal{M}} d\mu_y\, h(y)[H^{n-1}(z,y)\partial_\nu H(z,y) \\
    &\quad - H_F^{n-1}(z,y)\partial_\nu H_F(z,y)].
\end{flalign*}
Using Convention \ref{Not: Assumption on H}, we further have, at the level of integral kernels,
$$
    PH(x,z)=0, \qquad PH_F(y,z)=\delta(y,z).
$$
It follows that
\begin{flalign*}
    \nabla^\mu &R_{\lambda V}^{(2)}(\boldsymbol{\mathcal{T}}^\eta_{\mu \, \nu})\vert_{\varphi=0}(z) = \frac{\lambda^2\hbar^{n-1}}{2(n-1)!}\int_{\mathcal{M}} d\mu_y\, h(y) \\
    &\times\left\{-2H^{n-1}(z,y)\partial_\nu H(z,y)+2H_F^{n-1}(z,y)\partial_\nu H_F(z,y)\right\} \\
    &+ \eta\frac{\lambda^2\hbar^{n-1}n}{(n-1)!}\int_{\mathcal{M}} d\mu_y\, h(y)[H^{n-1}(z,y)\partial_\nu H(z,y)-H_F^{n-1}(z,y)\partial_\nu H_F(z,y)] + \mathcal{O}(\lambda^3).
\end{flalign*}
This expression vanishes precisely for $\eta=\frac{1}{n}$. It remains to account for the leading-order contribution. By \cite[Thm. 2.1]{moretti}, in four spacetime dimensions,
\begin{equation}
\label{Eq: epiphany}
\nabla^\mu R_{\lambda V}(\boldsymbol{\mathcal{T}}^\eta_{\mu \, \nu})\vert_{\varphi=0}(z)=\frac{1-3\eta}{4\pi^2}\partial_\nu v_1(z,z),
\end{equation}
where $v_1$ is the Hadamard coefficient appearing in Equation \eqref{Eq: Hadamard recursion relations on M even}. This proves the claim.
\end{proof}

A useful consequence is obtained on Minkowski spacetime. In that case the curvature terms vanish and $v_1(z,z)$ is constant, so the geometric contribution in Equation \eqref{Eq: Divergence Stress-Energy Tensor order 2} drops out.

\begin{cord}
\label{Cor: Conservation on Minkowski}
Under the hypotheses of Theorem \ref{Thm: Conservation Interacting Stress-Energy Tensor}, assume in addition that $(\mathcal{M},g)\equiv(\mathbb{R}^4,\eta)$ is four-dimensional Minkowski spacetime and that $\eta=\frac{1}{n}$. Then
$$
\nabla^\mu R_{\lambda V}(\boldsymbol{\mathcal{T}}^\eta_{\mu \, \nu})\vert_{\varphi=0}(z)=\mathcal{O}(\lambda^3).
$$
\end{cord}

\begin{proof}
The statement follows from Equation \eqref{Eq: Divergence Stress-Energy Tensor order 2} and from Equation \eqref{Eq: v1}, since on Minkowski spacetime $v_1(z,z)=\frac{m^4}{8}$.
\end{proof}

Having controlled the divergence up to second order in perturbation theory, we now examine the trace. We restrict again to a four-dimensional background, assume conformal coupling $\xi=\frac{1}{6}$, and consider a quartic interaction. In this case the conservation argument selects $\eta=\frac{1}{4}$.

\begin{theorem}\label{Thm: Interacting Trace Anomaly}
Let $R_{\lambda V}(\boldsymbol{\mathcal{T}}^\eta_{\mu \, \nu})(z)\vert_{\varphi=0}$ be the integral kernel of the interacting quantum stress-energy tensor, expanded up to second order as in Equation \eqref{Eq: Expanded Stress-Energy Tensor}, on a four-dimensional globally hyperbolic spacetime $(\mathcal{M},g)$ without boundary. If $\eta=\frac{1}{4}$ and $\xi=\frac{1}{6}$, then
\begin{equation}
\label{eq: Trace Anomaly 2nd order}
    g^{\mu \, \nu}R_{\lambda V}(\boldsymbol{\mathcal{T}}^\eta_{\mu \, \nu})(z)\vert_{\varphi=0} = -m^2(R_{\lambda V}^{(0)}(\Phi^2)+R_{\lambda V}^{(2)}(\Phi^2))\vert_{\varphi=0}(z)+\mathcal{O}(\lambda^3).
\end{equation}
\end{theorem}

\begin{proof}
Starting from Equation \eqref{Eq: Expanded Stress-Energy Tensor}, the trace has two contributions. The zeroth-order part is obtained from the free-theory formula of \cite[Eq. (72)]{moretti}, now with $\eta=\frac{1}{4}$:
$$
     g^{\mu \, \nu}\boldsymbol{\mathcal{T}}^{\frac{1}{4}}_{\mu \, \nu}(z)\vert_{\varphi=0} = -m^2\Phi^2(z)\vert_{\varphi=0}.
$$
Here $\Phi^2(z)\vert_{\varphi=0}=R_{\lambda V}^{(0)}(\Phi^2)\vert_{\varphi=0}(z)$. In contrast with the free case $\eta=\frac{1}{3}$, no term proportional to $v_1(z,z)$ appears, because in \cite[Eq. (72)]{moretti} that contribution is multiplied by $4\eta-1$.

It remains to compute the trace of $R_{\lambda V}^{(2)}(\boldsymbol{\mathcal{T}}^\eta_{\mu \, \nu})(z)$. As in the proof of Theorem \ref{Thm: Conservation Interacting Stress-Energy Tensor}, the three relevant terms have the same algebraic form. For $\eta=\frac{1}{4}$, contraction of the generic kernel gives
\begin{flalign*}
    g^{\mu \, \nu}A_{\mu\nu}[H_1,H_2](x,y,z)
    &= 2(6\xi-1)\partial_\nu H_1(x,z)\partial^\nu H_2(y,z)-2m^2H_1(x,z)H_2(y,z) \\
    &\quad +(6\xi-1)H_1(x,z)\Box_gH_2(y,z)+(6\xi-1)\Box_gH_1(x,z)H_2(y,z),
\end{flalign*}
where all derivatives act on the $z$-variable. We used
$$
    \nabla^\mu\partial_\mu H_i(x,z)=\Box_g H_i(x,z), \qquad i=1,2,
$$
and
$$
    g^{\mu \, \nu}g_{\mu \, \nu}=4, \qquad g^{\mu \, \nu}G_{\mu \, \nu}=-\mathrm{R},
$$
together with Equation \eqref{Eq: KG SET}. Setting $\xi=\frac{1}{6}$ leaves only the mass term. Therefore,
\begin{flalign*}
    g^{\mu \, \nu}&R_{\lambda V}^{(2)}(\boldsymbol{\mathcal{T}}^\eta_{\mu \, \nu})(z)\vert_{\varphi=0} = -2m^2\frac{\lambda^2\hbar^3}{12}\int_{\mathbb{M}^2} d\mu_x d\mu_y\, h(x)h(y) \\
    &\times\left\{2H^3(x,y)H(x,z)H_F(y,z)-H_{AF}^3(x,y)H(x,z)H(y,z)-H_F^3(x,y)H_F(x,z)H_F(y,z)\right\} \\
    &= -m^2R_{\lambda V}^{(2)}(\Phi^2)(z)\vert_{\varphi=0}.
\end{flalign*}
Combining this identity with the zeroth-order term proves Equation \eqref{eq: Trace Anomaly 2nd order}.
\end{proof}

Theorem \ref{Thm: Interacting Trace Anomaly}, together with Corollary \ref{Cor: Conservation on Minkowski}, shows that a quartically self-interacting real scalar field admits, on Minkowski spacetime and up to second order in perturbation theory, a conserved quantum stress-energy tensor. The trace is modified accordingly. Unlike in the free theory, this modification is not an additional anomalous curvature term; rather, it is proportional to the interacting Wick square and therefore vanishes in the massless case. This change reflects the shift from $\eta=\frac{1}{3}$ in the free theory to $\eta=\frac{1}{4}$ for the quartic interaction.

\begin{remark}
For a cubic self-interaction on Minkowski spacetime, the same analysis can be repeated with $\eta=\frac{1}{3}$ and $\xi=\frac{1}{6}$. In this case the counterpart of Equation \eqref{eq: Trace Anomaly 2nd order} is
\begin{flalign*}
 g^{\mu \, \nu}R_{\lambda V}(\boldsymbol{\mathcal{T}}^{\frac{1}{3}}_{\mu \, \nu})(z)\vert_{\varphi=0}
    &= \frac{1}{4\pi^2}v_1(z,z)+\frac{\lambda^2\hbar^2}{6}\int_{\mathcal{M}^2} d\mu_x\, [H^3(x,z)-H_F^3(x,z)]h(x)h(z) \\
    &\quad -\frac{5}{3}m^2\left.R_{\lambda V}^{(2)}(\Phi^2)(z)\right|_{\varphi=0}.
\end{flalign*}
Here $v_1(z,z)=\frac{m^4}{8}$, see Equation \eqref{Eq: v1}. The first term is the same anomalous contribution as in the free theory, since the cubic case selects $\eta=\frac{1}{3}$, while the term proportional to $\lambda^2$ is due to the interaction.
\end{remark}

\begin{remark}
This result is consistent with \cite{Hathrell1982TraceAnomaliesPhi4}. There, using path-integral methods, it is argued that in the conformally invariant case $m=0$ and $\xi=\frac{1}{6}$, the first $\lambda$-dependent contribution to the trace anomaly should occur at the next perturbative order. In the present construction, choosing $\eta=\frac{1}{n}$ makes the quantum stress-energy tensor quadratic in the fields. This explains why, for $m=0$, the trace anomaly obtained at this order is state independent. At higher orders, however, $\eta$ may itself acquire a $\lambda$-dependence, and then this conclusion would have to be revisited.
\end{remark}

\begin{remark}
It is natural to ask whether Corollary \ref{Cor: Conservation on Minkowski} extends to arbitrary four-dimensional globally hyperbolic spacetimes. Equation \eqref{Eq: epiphany} shows that the obstruction is the term $\partial_\mu v_1(z,z)$. By Equation \eqref{Eq: v1}, this term does not vanish in general, except on special backgrounds such as maximally symmetric spacetimes. However, as emphasized in \cite{HollandsWald2005}, the Wick-ordered stress-energy tensor already admits, in the free theory, finite renormalization ambiguities. These can be used to cancel the non-vanishing contribution in Equation \eqref{Eq: epiphany} by adding a local and covariant geometric tensor of the form
$$
Q_{\mu\nu}=\frac{1}{\pi^2}g_{\mu\nu}v_1(z,z).
$$
For a quartic interaction, where $\eta=\frac{1}{4}$, this suggests that the approach of \cite{moretti} extends to interacting models at least perturbatively, provided the full set of renormalization freedoms is taken into account. In this case, Theorem \ref{Thm: Interacting Trace Anomaly}, and in particular Equation \eqref{eq: Trace Anomaly 2nd order}, would be modified only by the additional state-independent trace contribution
$$
Q=g^{\mu\nu}Q_{\mu\nu}=\frac{4}{\pi^2}v_1(z,z).
$$
This is consistent with the fact that the value $\eta=\frac{1}{4}$ is independent of the background and cancels the additional anomalous contribution associated with the interacting potential.
\end{remark}

\appendix
    \backmatter

    
    \pagestyle{fancy}
    \fancyhf{}
    \fancyhead[LE,RO]{\chaptermark \ CONCLUSIONS}
    \fancyfoot[LE,RO]{\thepage}
    
\chapter{Conclusions}
\label{conclusion}

\begin{flushright}
\emph{``And AC said, "LET THERE BE LIGHT!" \\
And there was light --''}\\
--- Isaac Asimov, \emph{The Last Question}
\end{flushright}

\noindent In this thesis, we have presented two distinct applications of the perturbative algebraic framework to scalar quantum field theory on curved spacetimes: first, to theories in the presence of a timelike boundary, and second, to self-interacting theories.

\vskip .2cm

In Chapters \ref{chapter2} and \ref{chapter3}, we addressed the construction of fundamental solutions and Hadamard states for the real scalar field, first on half-Minkowski spacetime and subsequently on standard static, globally hyperbolic spacetimes with timelike boundary. The well-posedness of the corresponding initial-boundary value problem requires the specification of suitable boundary conditions. We focused on static Robin boundary conditions, which relate the normal derivative of the field to its boundary value through a real parameter and provide a non-trivial generalization of the standard Dirichlet and Neumann cases.

In the half-space setting described in Chapter \ref{chapter2}, we exploited the Bondurant-Fulling map and extended its construction to the $d$-dimensional case. This allowed us to derive explicit expressions for the advanced and retarded propagators subject to Robin boundary conditions. These formulae made it possible to determine directly their microlocal singularity structure and, moreover, to obtain a local representation of their integral kernels in geodesically convex open neighbourhoods. One of the main original results of this analysis is a boundary counterpart of the celebrated theorems by Radzikowski. More precisely, we established an equivalence between the global microlocal characterization of Hadamard states and an appropriate local Hadamard form incorporating the singularities generated by reflection at the boundary.

Chapter \ref{chapter3} was devoted to extending this analysis from the highly symmetric half-space to standard static globally hyperbolic spacetimes with timelike boundary. The geometric structure of the problem is substantially richer in this setting. In particular, two points lying in the same neighbourhood may be connected by several broken geodesics undergoing different numbers of reflections at the boundary, so that the simple image-type structure available in half-Minkowski spacetime is no longer present. A principal original contribution of this chapter was therefore the identification of geometric and dynamical hypotheses under which the fundamental features of the half-space analysis survive in this considerably more general setting. Under these assumptions, we constructed the Robin propagators from their Dirichlet counterparts, themselves obtained from the propagators of a suitable ambient spacetime, and characterized the propagation of their singularities along reflected null geodesics. A second main achievement was the construction of a genuinely boundary-adapted local Hadamard parametrix. Its singular structure incorporates the different reflected geodesic branches allowed by the geometry, while its coefficients were shown to be smooth and to satisfy the corresponding transport equations. This construction ultimately led to a curved-spacetime analogue of the Radzikowski's theorem in the presence of a timelike boundary, establishing the equivalence between the microlocal spectrum condition and the local boundary Hadamard form. Taken together, these results provide a systematic extension of the Hadamard framework from boundaryless globally hyperbolic spacetimes, and from the explicitly solvable half-space model, to a broad class of curved spacetimes with timelike boundary and abiding by Robin boundary conditions.

\vskip .2cm 

In Chapter \ref{Chapter 4}, we demonstrated the versatility of the perturbative algebraic framework in the analysis of self-interacting scalar field theories. We considered a real massive scalar field with cubic or quartic self-interaction on a four-dimensional globally hyperbolic spacetime and constructed an improved classical stress-energy tensor by exploiting the freedom to add terms vanishing on shell. A central original result was the identification of the distinguished choice of the improvement parameter, $\eta= \frac{1}{n}$, $n = 3, 4$ depending on the form of the interaction, for which the interaction-dependent contributions to the divergence of the corresponding Wick-ordered interacting stress-energy tensor cancel through second order in the coupling constant. While this mechanism yields conservation directly on Minkowski spacetime, on a generic curved background a residual local geometric contribution remains. We showed that this obstruction can be removed by exploiting the finite, local and covariant renormalization freedom of the theory, thereby extending to interacting fields the conservation mechanism previously established in the free case. We subsequently analysed the corresponding trace and proved that, for a massless, conformally coupled $\varphi^4$ theory, no new interaction-dependent contribution to the trace anomaly arises at the perturbative order considered, whereas for a cubic interaction an explicit $\lambda^2$ contribution survives, reflecting the breaking of conformal invariance by the interaction.

\section*{Future perspectives}

\subsection*{Bound states: stable and unstable sectors}
Boundary conditions may induce non-trivial spectral phenomena, among which the occurrence of bound states is particularly delicate. These correspond to modes localized near the boundary and may arise, for instance, on spacetimes with timelike boundary subject to Robin-type conditions with attractive boundary parameter $\kappa>0$ \cite{Costeri_25, FelipePitelli2024}. Depending on the spectral regime, such modes may lead to instabilities and obstruct the construction of distinguished states \cite{Lima2013UnstableScalarFields}. Analogous difficulties occur on boundaryless backgrounds in the presence of overcritical static external potentials \cite{Wrochna2012StaticExternalPotentials}. In the half-space model with Robin boundary conditions, the boundary-localized branch is characterized by
$$
\omega_b^2(\boldsymbol p)=|\boldsymbol p|^2+m^2-\kappa^2.
$$
This immediately distinguishes three regimes. If $0<\kappa<m$, the bound branch is stable, since $\omega_b^2(\boldsymbol p)>0$ for all tangential momenta. If $\kappa>m$, instead, a low-momentum sector satisfies $\omega_b^2(\boldsymbol p)<0$ and gives rise to exponentially growing and decaying solutions. At the threshold $\kappa=m$, a zero mode occurs, suggesting the possible emergence of an infrared obstruction. These different sectors can be separated by suitable spectral projections associated with the Robin spatial realization $A_{m, \tilde{\kappa}}$, see Section \ref{Sec: adv and ret Robin propagators} as well as Appendix \ref{App: Boundary triples}. 

A natural continuation of the analysis developed in this thesis and, in particular, in Chapters \ref{chapter2} and \ref{chapter3}, is therefore to determine which parts of the construction of Robin Hadamard states survive in each of these regimes. In the stable case, namely, when the spatial realization of the Robin Klein-Gordon operator has positive spectrum, the main technical hurdle is to establish whether the contribution of the boundary-localized branch is compatible with the Hadamard condition. One expects this contribution to modify the two-point function by an additional term localized near the boundary, without generating singularities beyond those permitted by propagation along generalized broken bicharacteristics. This expectation, however, requires a precise microlocal analysis of the corresponding spectral contribution. The unstable regime is more subtle. One possible strategy is to separate the positive and negative spectral sectors and analyse whether the latter contributes only a smoothing correction. Should this fail, one may instead consider the reduced theory obtained by projecting onto the positive spectral subspace. Such a projection can restore a positive-frequency dynamics, but it is intrinsically non-local in space and may therefore spoil locality of the resulting observables. A central question would then be whether the reduced theory still admits a meaningful local algebraic formulation, or whether the elimination of the unstable sector necessarily obstructs the construction of a Haag-Kastler net for the underlying field theory.

\subsection*{Frequency-dependent boundary conditions and stochastic effects}
Dynamical boundary conditions arise naturally in physically relevant systems in which the boundary itself carries non-trivial degrees of freedom and its response cannot be described by a Robin-type relation with a constant in time Robin parameter. A prominent example is provided by \emph{generalized Wentzell boundary conditions}, for which the boundary value of the field satisfies an intrinsic evolution equation coupled to the normal derivative of the bulk field, see, \textit{e.g.}, \cite{Zahn2018Wentzell,Dappiaggi-Marta_2020}. Such conditions provide, more generally, a natural model for interfaces with a dispersive response, since temporal derivatives entering the boundary dynamics translate into a frequency-dependent relation between the field and its normal derivative after Fourier transformation in the time variable \cite{FoscoLombardoMazzitelli2013,FalomirReboraLoewe2001}. A typical dynamical boundary condition belonging to this class takes the form
\begin{equation*}
\tilde{\gamma}_1 u = (\partial_t^2 + \widetilde{\mathrm K}) \tilde{\gamma}_0 u,
\end{equation*}
where $\widetilde{\mathsf K}$ denotes the natural extension to $C^\infty(\mathbb{R},D(\mathsf K))$ of a self-adjoint operator $\mathsf K$ acting on $L^2(\partial\Sigma)$, while $\tilde{\gamma}_0, \tilde{\gamma}_1$ are the Lorentzian counterpart of the Lions-Magenes traces. Well-posedness and causal propagation for generalized Wentzell boundary conditions have been established in several settings, while explicit constructions of the corresponding quantum theory have been obtained in particular for anti-de Sitter backgrounds \cite{Zahn2018Wentzell,DappiaggiFerreiraJuarezAubry2018, DappiaggiJuarezAubryMarta2022}. It would therefore be natural to extend the analysis developed in Chapters \ref{chapter2} and \ref{chapter3} to this class of dynamical boundary conditions and, more generally, to boundary operators whose coefficients depend explicitly on time. A particularly relevant goal would be to characterize the wavefront set of the associated advanced and retarded propagators and to construct a corresponding local Hadamard parametrix, ultimately establishing an analogue of Radzikowski's theorem in this setting. The main source of complications would be the loss, for genuinely time-dependent boundary operators, of the reduction to a time-independent self-adjoint spatial operator and hence of the spectral-calculus techniques available in the static case. At the microlocal level, one would moreover have to control the interaction between bulk propagation and the additional dynamics carried by the boundary condition itself. This requires a refined analysis of the boundary characteristic set and of the propagation of singularities thereon. A natural framework is provided by Melrose's $b$-calculus \cite{Melrose_1993}, which has already proved effective in the treatment of pseudodifferential boundary conditions \cite{Dappiaggi-Marta_2020}. The additional time dependence would, however, require adapting this machinery to a non-stationary boundary operator and determining how its principal symbol modifies the reflected propagation of singularities.

In addition, realistic materials may exhibit disorder due, for instance, to the presence of randomly distributed impurities or defects. A paradigmatic model for such effects is provided by the \emph{Anderson Hamiltonian} \cite{Anderson1958}, which describes a quantum particle subject to a random potential. In the continuum and in finite volume, it formally takes the form
\begin{equation*}
\mathcal{H} f \doteq -\Delta f + \xi f, \quad \text{on} \; \mathbb{R}^d \; \text{or} \;  \left(-\frac{L}{2}, \frac{L}{2}\right)^d,
\end{equation*}
where $L$ denotes the side length of the spatial domain and $\Delta$ is the Laplacian. Here, the random potential may be idealized as a white noise $\xi$, \textit{i.e.}, a random Schwartz distribution on $\mathbb{R}^d$ characterized by
$
\langle \xi, \varphi \rangle \sim \mathcal{N}(0, ||\varphi||^2_{L^2})
$
for every test function $\varphi$. Since $\xi$ is distribution-valued, the expression $-\Delta+\xi$ is only formal and, in dimensions where the product with $\xi$ is singular, the corresponding operator has to be defined through an appropriate renormalization procedure. In \cite{Labbe2019Anderson}, the spectral properties of the resulting Anderson Hamiltonian were analysed under periodic and Dirichlet boundary conditions. Using the techniques developed in this reference, it would therefore be natural to investigate how Robin boundary conditions affect its spectral properties, thereby providing a setting in which boundary effects and stochastic disorder can be studied simultaneously.

\subsection*{Generalized free fields}
Combining the microlocal analysis developed in Chapter \ref{chapter3} with the study of the stress-energy tensor in Chapter \ref{Chapter 4}, a natural future direction is the investigation of generalized free fields (GFFs). In the sense relevant here, a generalized free field is a scalar quantum field whose commutator is a scalar, or $c$-number, distribution, but which need not satisfy a fixed equation of motion \cite{Greenberg1961,Sanders2010}. On Minkowski spacetime, the standard examples of generalized free fields may be described through a K\"all\'en-Lehmann spectral representation, in which the two-point function is obtained as a positive superposition of free two-point functions with different masses \cite{Greenberg1961,DutschRehren2003}. 

The absence of a distinguished equation of motion is precisely what makes the construction of the stress-energy tensor particularly interesting in this case. For the real scalar field considered in Chapter \ref{Chapter 4}, the existence of a Klein-Gordon operator $P$ plays an essential r\^ole both in the classical definition of the stress-energy tensor and in its quantum renormalization. In particular, the freedom to add an on-shell vanishing contribution proportional to $g_{\mu\nu}\varphi P\varphi$ is crucial for restoring the conservation law after Wick ordering. For a generalized free field, by contrast, there is in general no single differential operator $P$ such that $P\varphi=0$, and hence no immediate counterpart of this mechanism. More fundamentally, a generalized free field need not arise from a local Lagrangian, so that a canonical stress-energy tensor cannot in general be obtained by metric variation. A first indication that a meaningful notion of stress-energy tensor may nevertheless exist was provided in \cite{DutschRehren2003}. There, for generalized free fields on Minkowski spacetime, a stress-energy tensor was constructed as a singular limit of Wightman fields and shown to define a conserved local density for the generators of spacetime translations. This raises the natural question of whether such a construction admits a locally covariant extension to curved spacetimes. In particular, it would be interesting to determine under which assumptions on the generalized free field one can define a local quantum stress-energy tensor, characterize its finite renormalization freedom, and impose a suitable conservation law. If a divergence-free tensor can be constructed, one may subsequently investigate its trace and ask whether an analogue of the trace anomaly arises. In this context, a particularly relevant problem would be to understand how the resulting local terms depend on the spectral data characterizing the generalized free field and, for conformally covariant models, whether this spectral structure gives rise to additional anomalous contributions. Such questions would test which aspects of the construction in Chapter \ref{Chapter 4} rely essentially on the Klein-Gordon dynamics and which instead follow from locality, covariance and the short-distance structure of the theory.

From the microlocal perspective, a natural starting point is provided by \cite{Sanders2010}. For generalized free fields on curved spacetimes, it was shown that a generalized Hadamard condition for the two-point function, formulated directly in terms of its admissible wavefront set, controls the singularity structure of all higher $n$-point distributions and implies the corresponding microlocal spectrum condition. In particular, the argument does not require the field to satisfy a Klein-Gordon equation. We stress that, in the absence of a fixed normally hyperbolic operator there is, in general, no canonical local Hadamard parametrix whose coefficients are determined by transport equations. It would therefore be natural to investigate a boundary counterpart of this analysis and to determine whether a generalized Hadamard condition can be formulated for generalized free fields on spacetimes with timelike boundary. The results of Chapter \ref{chapter3} suggest replacing the usual null-geodesic relation entering the microlocal spectrum condition by its boundary-adapted counterpart, in which singular covectors are related by generalized broken bicharacteristics undergoing reflection at the boundary. The main difficulty is that, without a fixed hyperbolic equation of motion, the propagation-of-singularities argument used for the Klein-Gordon field is no longer directly available, nor can one rely on the transport and boundary matching equations that determine the direct and reflected Hadamard coefficients. One would therefore have to identify additional structural assumptions on the commutator $G_\kappa$ or on the two-point function $\omega_{2,\kappa}$ which ensure that their singularities propagate according to the reflected causal geometry. A tractable first step could be provided by generalized free fields whose two-point functions are obtained from suitable spectral superpositions of Robin Klein-Gordon two-point functions. In such a setting, the results of Chapter \ref{chapter3} could be used to control the singular structure of each component before performing the spectral superposition. One could then ask under which conditions the integration over the spectral parameter preserves the boundary-adapted Hadamard condition. This would provide a concrete framework to connect generalized free fields, boundary conditions and the construction of local observables, \textit{e.g.}, the stress-energy tensor.

  \pagestyle{fancy}
    \fancyhf{}
    \fancyhead[LE,RO]{\chaptermark \ APPENDICES}
    \fancyfoot[LE,RO]{\thepage}

\chapter{Appendices}
\renewcommand{\thesection}{\Alph{section}}
\numberwithin{equation}{section}

\begin{flushright}
\emph{``When I heard the learn'd astronomer, \\
When the proofs, the figures, were ranged in columns before me,\\
When I was shown the charts and diagrams, to add, divide, and measure them,\\
When I sitting heard the astronomer where he lectured with much applause in the lecture-room,\\
How soon unaccountable I became tired and sick,\\
Till rising and gliding out I wander'd off by myself,\\
In the mystical moist night-air, and from time to time,\\
Look'd up in perfect silence at the stars.''} \\
\vskip .1cm
--- Walt Whitman, \emph{When I heard the learn'd astronomer}
\end{flushright}

\section{Jet bundles}
\label{App: Jet bundles}
In this appendix, we introduce a geometric construction that is essential for the formulation of algebraic quantum field theory on fibre bundles, namely, \emph{jet bundles}. The notion of \emph{jet} was introduced in a series of seminal papers by Ehresmann, \textit{cf.}, \cite{Ehresmann_1951a}, \cite{Ehresmann_1951b}, \cite{Ehresmann_1951c}, \cite{Ehresmann_1952}, and it has found significant applications in the calculus of variations for systems of PDEs, see, \textit{e.g.}, \cite{Kruglikov_2008} and \cite{Krasil_2011}. As a notable example, in classical field theory, the Lagrangian density depends on the field and on its derivatives. Although these derivatives are not independent of the field, they must be treated as independent variables in the variational calculus. Jet bundles provide a natural framework for bypassing such hurdles, as they allow one to encode a field together with all its derivatives up to a given order into a single geometric object. Henceforth, we mainly refer to \cite[Ch. 4 -- 7]{Saunders_1989}, \cite{Saunders_2021} for an extensive discussion of these topics.

Let $E \doteq E[M, \pi, V]$ be a finite-rank vector bundle, where $M$ is a $m-$dimensional manifold of class $C^k$, with $k \ge 1$, called \emph{base space}, $\pi: E \to M$ is a continuous, surjective map called \emph{projection}, while $V$ is a finite-dimensional vector space, $\dim V = n$, known as \emph{typical fibre}. For notational brevity, we will denote the bundle $E[M, \pi, V]$ simply by $(E, \pi, M)$, when the typical fibre is clear from the context, or by $E \to M$, whenever no confusion on the projection can arise. In some instances, we shall also use the shorthand notation $\pi$ to denote the bundle $(E,\pi,M)$. 

\begin{remark}
The results presented below admit a natural extension to bundles $E \to M$ whose typical fibre is itself a fibre bundle $F \to N$, \textit{cf.} \cite[Ch. 4 -- 7]{Saunders_1989}. We do not pursue this level of generality here, as it lies beyond the scope of the present work.
\end{remark}

In the aforementioned setting, for any point $p \in M$, there exists an open neighbourhood $U \subset M$ of $p$, such that the restriction $E \vert_U \doteq \pi^{-1}(U)$ is locally trivial, namely, $E \vert_U \simeq U \times V$. The existence of such a local product structure on the total space $E$ allows us to use distinguished local coordinates on $E$ called adapted
coordinates, see \cite[Def. 1.1.5]{Saunders_1989}. These can be constructed as follows. Choose local coordinates $x^i = \{x^i\}_{i=1, \ldots, m}$ on an open neighbourhood $U \subset M$ of $p$, and, on the typical fibre $V$, consider the coordinates $u^\alpha = \{u^\alpha\}_{\alpha = 1, \ldots, n}.$ A local trivialization $\psi: E \vert_U \rightarrow U \times V$, then induces coordinates $(x^i, u^\alpha) \doteq (\{x^i\}_{i=1, \ldots, m}, \{u^\alpha\}_{\alpha=1, \ldots, n})$, which form a system of adapted coordinates for the bundle $E \to M$. A local section of $E$ is a map $\phi_U: U \to E\vert_U$, with $U \subset M$ an open set, such that $\pi \circ \phi_U = \text{id}_U$. We denote by $\Gamma_U(\pi)$ the space of local sections of $E$ with domain $U$ and by $\Gamma_p (\pi), p \in M$ the set of all local sections whose domain contains the point $p$.

\begin{notation}
A standard notation in the literature for the set of local sections of a vector bundle $E[M, \pi, V]$ over an open set $U \subset M$ is $\Gamma_U(E)$, or simply $\Gamma(U)$, when the bundle structure is clear from the context. In this work, following \cite[Def. 1.2.4]{Saunders_1989}, we adopt the notation $\Gamma_U(\pi)$ -- and, similarly, $\Gamma_p(\pi)$ for local sections at $p$ -- in order to emphasise the underlying bundle structure. Throughout the work, we may use these equivalent notations interchangeably whenever no ambiguity arises. 
\end{notation}

\begin{definition}
\label{Def: jet}
Let $M$ and $N$ be $C^k-$manifolds, $k \in \mathbb{N}$, and let $p \in M$. Consider two maps $f_1: U_1 \to N$ and $f_2: U_2 \to N$ of class $C^k$, where $U_1, U_2 \subset M$ are open neighbourhoods of $p$ in $M$. We say that $f_1$ and $f_2$ have the same $k-$jet at $p$, and write $f_1 \sim^k_p f_2$, if, for some coordinate charts $(U,x)$ around $p$ and $(W, y)$ around $f_1(p) = f_2(p)$, the coordinate representations $$y \circ f_1 \circ x^{-1}, \quad y \circ f_2 \circ x^{-1},$$
have the same partial derivatives at $x(p)$ up to order $k$, \textit{i.e.}, 
\begin{equation*}
    \partial^{I} (y \circ f_1 \circ x^{-1}) (x(p)) = \partial^{I} (y \circ f_2 \circ x^{-1}) (x(p)), \, \text{for all} \, I\in \mathbb{N}_0^{m}, \, 1 \le |I| \le k. 
\end{equation*}
The equivalence class of a function $f: U \to N$ with respect to this relation is called \emph{$k-$jet of $f$ at $p$} and it is denoted by $j^k_p f$.
\end{definition}

\begin{example}
\label{Ex: jet}
Let $M$ be a $m-$dimensional manifold of class $C^k$, $k \in \mathbb{N}$. The simplest example of jet, in the sense of Definition \ref{Def: jet}, is a tangent vector to $M$ at a point $p$. In the standard geometric approach, a tangent vector $v$ at a point $p \in M$ is defined as an equivalence class $$v = [(\{v^i\}_{i=1}^m, \{x^i\}_{i=1}^m)] \in T_p M,$$ where $\{v^i\}_{i=1}^m \subset \mathbb{R}^m$ and $(U, x^i)$ is a coordinate chart on $M$ with $p \in U$. The equivalence relation is determined by compatibility between coordinate charts. More precisely, given two charts $(U,x^i)$ and $(V, \mathfrak{x}^i)$ at $p \in U \cap V$, we declare that $$(\{w^i\}_{i=1}^m, \{\mathfrak{x}\}_{i=1}^m) \sim (\{v^i\}_{i=1}^m, \{x\}_{i=1}^m) \quad \text{if} \quad w^j = \frac{\partial \mathfrak{x}^j}{\partial x^i} \bigg\vert_p v^i, \, \, \text{for any} \, \, j =1, \ldots, m,$$ where we used Einstein summation convention on repeated indices. In Ehresmann approach, a tangent vector $v$ at a point $p \in M$ is instead characterised as an equivalence class $[\gamma]$ of curves $\gamma: \mathbb{R} \to M$ with $\gamma(0) = p$, where two curves $\gamma$ and $\tilde{\gamma}$ are equivalent if \begin{equation}
    \label{Eq: equivalence rel}
    \tilde{\gamma}(0) = \gamma(0) = p \quad \text{and} \quad (f \circ \tilde{\gamma})'(0) = (f \circ \gamma)'(0), \, \text{for all} \, f \in C^1(M).
\end{equation} This definition can be shown to coincide with the standard one. Indeed, by fixing a coordinate chart $(U,x^i)$ around $p$, it suffices to require that the components of the tangent vector associated with a curve $\gamma$ are given by $$v^i = \frac{d}{dt} \bigg\vert_{t=0} (x^i \circ \gamma)(t), \, \, i=1, \ldots, m.$$ 
\end{example}
\noindent Henceforth, we shall assume that all manifolds and maps are smooth and the equivalence relation in Definition \ref{Def: jet} involves smooth functions as well. 

\begin{remark}
   Notice that Equation \eqref{Eq: equivalence rel} can be generalised to the case in which the (smooth) manifold $M$ is replaced by the total space of a fibred manifold $F \to N$. This leads to the definition of \emph{first-order velocities}, namely, equivalence classes $j^1_0 \gamma$ of maps $\gamma: \mathbb{R}^m \supset B(0, \epsilon) \to F$, defined on an open ball centred at the origin of $\mathbb{R}^m$ and of radius $\epsilon$, for some $\epsilon > 0$. The equivalence relation is given by a counterpart of Equation \eqref{Eq: equivalence rel}, with $p \in M$ replaced by $q \in F$ and $f \in C^\infty(F)$. The set of such velocities at $q$ is denoted by $T^1_{m, q}(F)$ and the disjoint union $T^1_m(F) \doteq \bigsqcup_{q \in F} T^1_{m, q}(F)$ defines a vector bundle over $F$ known as \emph{bundle of $m-$dimensional $1-$velocities on $F$} -- see \cite[Sec. 2.2]{Saunders_2021} for additional details. 
\end{remark}

Given a finite-rank vector bundle $E \to M$, we aim to define the notion of the jet of a (local) section at a point. As recalled in Example \ref{Ex: jet}, a tangent vector $v \in T_p M$ at $p \in M$ can be interpreted as an equivalence class of curves passing through $p$, where two curves are equivalent if they have the same first-order behaviour at that point, \textit{i.e.}, the same velocity in any coordinate system. A \emph{first-order jet} hence generalises this idea from curves on the base manifold to sections of arbitrary vector bundles. A natural instance of this construction is given by vector fields on $M$, which are smooth sections of the tangent bundle $TM \doteq \bigsqcup_{p \in M} T_p M$. Instead of comparing curves by their first derivatives at a point, one compares local sections by requiring that they agree at the point and have the same first-order derivatives in any local trivialisation of the underlying bundle, as clarified by the following definition. 

\begin{definition}
\label{Def: first-order jet}
    Let $E[M, \pi, V]$ be a finite-rank vector bundle over a smooth manifold $M$ and fix a point $p \in M$. We say that the local sections $\phi, \tilde{\phi} \in \Gamma_p(\pi)$ are \emph{$1-$equivalent} at $p$ if 
    \begin{equation}
        \label{Eq: first order jet}
        \phi(p) = \tilde{\phi}(p) \quad \text{and} \quad \frac{\partial \phi^\alpha}{\partial x^i} \bigg\vert_p = \frac{\partial \tilde{\phi}^\alpha}{\partial x^i} \bigg\vert_p, \, \, \text{for any} \, \, i =1, \ldots, m,
    \end{equation}
    in some adapted coordinate system $(\{x^i\}_{i=1, \ldots, m}, \{u^\alpha\}_{\alpha=1, \ldots, n})$ on $(E, \pi, M)$. The equivalence class of $\phi$, denoted by $j^1_p \phi$, is called \emph{$1-$jet of $\phi$ at $p$}.
\end{definition}

\begin{remark}
Equation \eqref{Eq: first order jet} does not depend on the choice of an adapted coordinate system on $\pi: E \to M$, \textit{cf.}, \cite[Lem. 4.2.11]{Saunders_1989}. Hence, Definition \ref{Def: first-order jet} is well-posed. 
\end{remark}

Definition \ref{Def: first-order jet} admits a natural generalisation to higher-order jet bundles. In this setting, $k-$jets of local sections $\phi \in \Gamma_p(\pi), p \in M$ are defined as equivalence classes of local sections whose partial derivatives up to order $k$ are the same when evaluated at $p$. 

\begin{definition}
\label{Def: higher-order jet manifold}
    Let $(E, \pi, M)$ be a vector bundle and fix a point $p \in M$. We say that two local sections $\phi, \psi \in \Gamma_p(\pi)$ are \emph{$k-$equivalent} at $p$ if $\phi(p) = \psi(p)$ and, in some adapted coordinate system $(\{x^i\}_{i=1, \ldots, m}, \{u^\alpha\}_{\alpha = 1, \ldots, n})$ around $\phi(p)$, it holds that 
    \begin{equation}
        \frac{\partial^{|I|} \phi^\alpha}{\partial x^I} \bigg\vert_p =  \frac{\partial^{|I|} \psi^\alpha}{\partial x^I} \bigg\vert_p, \quad \text{for any} \, \, I \in \mathbb{N}_0^{m} \, \, \text{with} \, \, 1 \le |I| \le k, \, \, \alpha = 1, \ldots, m.
    \end{equation}
We call \emph{$k-$jet of $\phi$ at $p$} the equivalence class which contains $\phi$ and we denote it by $j^k_p \phi$.
\end{definition}

\begin{remark}
It seems natural to wonder whether Definition \ref{Def: higher-order jet manifold} is independent of the choice of adapted coordinates on the bundle $\pi: E \to M$. This is indeed the case, as discussed in \cite[Lem. 6.2.1]{Saunders_1989}. Furthermore, notice that, for any $\phi \in \Gamma_p(\pi)$, the $k-$jet of $\phi$ at $p$ always contains a local section whose coordinate representation coincides with the $k-$th Taylor polynomial of $\phi$ around $p$ -- see also Example \ref{Ex: kth Taylor polynomial}. 
\end{remark}

The set of $k-$jets as per Definition \ref{Def: higher-order jet manifold} naturally possesses the structure of a differentiable manifold, whose atlas is induced from the one of adapted coordinates on $E \to M$. 

\begin{definition}
\label{Def: kth jet manifold}
We call \emph{$k-$th jet manifold} of the bundle $\pi$ the set 
\begin{equation}
    \label{Eq: first jet manifold}
    J^k \pi \doteq \{ j^k_p \phi\, | \, p \in M, \phi \in \Gamma_p(\pi)\},
\end{equation}
which can be endowed with $(k+1)$ different projection maps: 
\begin{itemize}
    \item[\ding{104}] the \emph{source projection}, \textit{i.e.},
    \begin{equation}
        \label{Eq: source projection}
        \pi_k: J^k \pi \to M, \quad j^k_p \phi \mapsto p,
    \end{equation}
    \item[\ding{104}] the \emph{target projection}, that is,  
     \begin{equation}
        \label{Eq: target projection}
        \pi_{k,0}: J^k \pi \to E, \quad j^k_p \phi \mapsto \phi(p).
    \end{equation}
    \item[\ding{104}] the \emph{$l-$jet projection} defined as 
\begin{equation}
    \label{Eq: ljet projections}
    \pi_{k, l}: J^k \pi \to J^l \pi, \quad j^k_p \phi \to j^l_p \phi,
\end{equation}
for any $1 \le l \le k.$ 
\end{itemize}
\end{definition}

\noindent By direct inspection, one can see that $\pi_k = \pi \circ \pi_{k,0}$ and that, for any $0 \le m < l$, it holds that $\pi_{k,m} = \pi_{l,m} \circ \pi_{k,l}$. The map $\pi_{k,k}: J^k \pi \to J^k \pi$ as per Equation \eqref{Eq: ljet projections} with $l = k$, is the identity map on the $k-$th jet manifold, whilst $J^0 \pi$ is conventionally identified with the bundle $E$. 

For the sake of notational ease, throughout the rest of the section, we shall adopt the following multi-index notation.

\begin{notation}
\label{Not: multindex} 
If $
I=(I_1,\ldots,I_m)\in \mathbb{N}_0^m$ is a multi-index, we write
\[
|I|\doteq I_1+\ldots+I_m,\quad
I!\doteq I_1!\ldots I_m!, \quad 
\text{and} \quad 
\frac{\partial^{|I|}}{\partial x^I}
\doteq \prod_{i=1}^m
\left(\frac{\partial}{\partial x^i} \right)^{I_i}.
\]
If $|I| = 0$, then $\frac{\partial^{|I|}}{\partial x^I}$ coincides with the identity operator. 
\end{notation}

\begin{definition}
\label{Def: coordinate on kth jet manifold}
In the same setting of Definition \ref{Def: kth jet manifold}, if $(U,u)$, with $$u = (\{x^i\}_{i = 1, \ldots, m}, \{u^\alpha\}_{\alpha = 1, \ldots, n}),$$ defines an adapted coordinate system on the bundle $E \to M$, the \emph{induced coordinate system} on $J^k \pi$ is $(U^k, u^k)$, where 
\begin{equation*}
    U^k = \{j^k_p \phi \, | \, \phi(p) \in U\} \subset J^k \pi, \quad 
    u^k = (x^i, u^\alpha, u^\alpha_I), \quad 1 \le |I| \le k, 
\end{equation*}
with $x^i(j^k_p \phi) = x^i(p)$, $u^{\alpha}(j^k_p \phi) = u^\alpha(\phi(p))$ and 
\begin{equation*}
    u^\alpha_I : U^k \to \mathbb{R}, \quad u^\alpha_I(j^k_p \phi) = \frac{\partial^{|I|} \phi^\alpha}{\partial x^I} \bigg\vert_p.
\end{equation*}
The maps $u^\alpha_I$ are known in the literature as \emph{derivative coordinates}. The collection of charts $(U^k, u^k)$ is a finite-dimensional smooth atlas on $J^k \pi$, \textit{cf.}, \cite[Prop.6.2.5]{Saunders_1989}. 
\end{definition}

\begin{notation}
To denote the derivative coordinates $u^\alpha_I$ on the jet bundle, one may equivalently use the notation $u^\alpha_{i_1\ldots i_r}$, with $1\leq i_1\leq \ldots \leq i_r\leq m$, in which case $I_j$ records how many times the index $j$ appears among $i_1,\ldots,i_r$. 
\end{notation}

\begin{example}
\label{Ex: kth Taylor polynomial}
Let $(E, \pi, \mathbb{R}^m)$ be a trivial vector bundle over the base manifold $\mathbb{R}^m$ with typical fibre $\mathbb{R}^n$, that is, $E \simeq \mathbb{R}^m \times \mathbb{R}^n \simeq \mathbb{R}^{m+n}$. Consider global coordinates $(x^1, \ldots, x^m; u^1, \ldots, u^n)$ on $\mathbb{R}^m \times \mathbb{R}^n$. Then, 
$$\bigl(x^i; u^\alpha; u^\alpha_{i_1}, u^\alpha_{i_1 i_2}, \ldots, u^\alpha_{i_1 \cdots i_k}\bigr),$$
with $1 \leq i_1 \leq \cdots \leq i_r \leq m$, $1 \leq r \leq k$, define global coordinates on the $k$-jet bundle $J^k\pi$ as per Definition \ref{Def: coordinate on kth jet manifold}. Each jet $j^k_p \phi \in J^k\pi$, with $p = (p^1, \ldots, p^m) \in \mathbb{R}^m$ yields a polynomial map $\Psi: \mathbb{R}^m \to \mathbb{R}^n$ of degree at most $k$, given componentwise by
\begin{equation}
\label{Eq: Taylor polynomial map}
\Psi^\alpha(q) =
\sum_{|I| \leq k}
\frac{1}{I!}
\, u^\alpha_{I}(j^k_p \phi)
\,(q - p)^{I},
\quad \alpha = 1, \ldots, n,
\end{equation}
where $I = (I_1, \ldots, I_m)$ is a multi-index as per Convention \ref{Not: multindex}, $(q - p)^{I} = (q^1 - p^1)^{I_1} \ldots (q^m - p^m)^{I_m}$, while $u^\alpha_{I}(j^k_p \phi)$ are the partial derivatives
$$ u^\alpha_{I}(j^k_p \phi)
= \frac{\partial^{|I|} \phi^\alpha}{\partial (x^1)^{I_1} \cdots \partial (x^m)^{I_m}}(p), \quad \phi^\alpha \doteq u^\alpha \circ \phi.$$ Here, we adopt the convention $u^\alpha_0\doteq u^\alpha$ for the zero multi-index $0=(0,\ldots,0)$. The map $\Psi$ in Equation \eqref{Eq: Taylor polynomial map} is precisely the Taylor polynomial of order $k$ of $\phi$ at $p$. Therefore, the jet $j^k_p \phi$ encodes the same information as this Taylor polynomial, providing a coordinate-independent representation of derivatives up to order $k$.
\end{example}

The source and target projections in Equations \eqref{Eq: source projection}, \eqref{Eq: target projection} and the $l-$jet projection in Equation \eqref{Eq: ljet projections} are smooth, surjective submersions \cite[Lem. 6.2.6 \& Cor. 6.2.7]{Saunders_1989}. Consequently, it is possible to endow $J^k \pi$ with $(k+1)$ different bundle structures, induced by these projections, namely, $(J^k \pi, \pi_k, M)$ and $(J^k \pi, \pi_{k,l}, J^l \pi)$, for $0 \le l < k$. Observe that, since $(E, \pi, M)$ is a vector bundle, $(J^k \pi, \pi_k, M)$ inherits a natural vector bundle structure. In addition, $\pi_{k,k-1}: J^k\pi \to J^{k-1} \pi$ has the structure of an affine bundle over the base space $J^{k-1} \pi$, 
which is modelled on the vector bundle \begin{equation*}
\bigl( \pi^*_{k-1} (S^k T^*M) \otimes \pi^*_{k-1, 0}(V\pi), \bigl( S^k \tau^*_{J^{k-1}\pi} \bigg\vert_{\pi^*_{k-1} S^k T^* M} \bigr) \otimes \pi^*_{k-1,0} (\tau_E \vert_{V \pi}), J^{k-1} \pi \bigr)
\end{equation*} 
where $(V\pi, \tau_E \vert_{V\pi}, E)$ denotes a sub-bundle of $TE$ called the vertical bundle to $(E, \pi, M)$, whilst $S^k T^*M$ is the $k$-th symmetric power of the cotangent bundle $T^*M$, see \cite[Thm. 6.2.9]{Saunders_1989}. This associated vector bundle will prove crucial in the study of the properties of jet bundles. 
In contrast, if $0 < l < k-1$, the bundles $(J^k \pi, \pi_{k,l}, J^l \pi)$ do not carry an affine bundle structure in the general fibred manifold setting. 

\begin{remark}
If $(E, \pi, M)$ is a trivial vector bundle, \textit{i.e.}, $E \simeq M \times V$, the vector bundle structure of $(J^k \pi, \pi_k, M)$ is globally induced by the identification
$$J^k \pi \simeq \bigoplus_{r=0}^k S^r T^*M \otimes V.$$ Furthermore, provided that $M$ is globally diffeomorphic to $\mathbb{R}^m$, the $k-$th jet bundle $(J^k \pi, \pi_k, \mathbb{R}^m)$ is also trivial, \textit{cf}., \cite[Lem. 6.2.12]{Saunders_1989}. In this case, one can show that $J^k \pi \simeq \mathbb{R}^m \times T^k V$, where $T^k V$ denotes the $k$-th order tangent bundle of the fibre $V$. The manifold $T^k V$ can be naturally identified with $J^k_0 \pi$, whose elements are equivalence classes of curves in $V$ passing through a given point. Two curves belong to the same equivalence class if and only if their derivatives agree up to order $k$ at that point.
\end{remark}

\begin{example}
Let $(E, \pi, M)$ be the trivial vector bundle, \textit{i.e.}, $E \simeq M \times V$. Assume, in addition, that the typical fibre $V \simeq \mathbb{R}$. In this case, $\pi = \operatorname{pr}_1$, where $\operatorname{pr}_1: M \times \mathbb{R} \to M$ is the projection onto the first factor of the product manifold $M \times \mathbb{R}$. Observe that there exists a canonical isomorphism between the first jet manifold $J^1 \pi$ and $T^*M \times \mathbb{R}$. To construct it explicitly, consider a coordinate chart $(U, x^i)$ around a point $\overline{p} \in M$ and, for each $\phi\in \Gamma_U(\pi)$, define $\phi_2 \doteq \operatorname{pr}_2 \circ \, \phi\in C^\infty (U)$, where $\operatorname{pr}_2: M \times \mathbb{R} \to \mathbb{R}$ is the projection onto the second factor. Then, for any $p \in U$, $$j^1_p \phi\doteq \{ \tilde{\phi} \in \Gamma_p(\pi) \, | \, \tilde{\phi}_2(p) = \phi_2(p), d (\tilde{\phi}_2)_p = d (\phi_2)_p\}.$$
Therefore, the map
\begin{equation}
\label{Eq: canonical diffeomorphism trivial bundle}
J^1 \pi \to T^*M \times \mathbb{R}, \quad j^1_p \phi\to (d (\phi_2)_p,\phi_2(p)),
\end{equation}
is well-defined and injective, per construction. Moreover, in local coordinates $(x^i,u)$ on the product bundle $M\times\mathbb{R}$, the induced coordinates on $J^1\pi$ are $(x^i,u,u_i)$, where $u_i$ denotes the derivative coordinate associated with $\partial_i\phi$. The chart $\{x^i\}_{i=1, \ldots, m}$ on $M$ induces fibre coordinates $\{\xi_i\}_{i=1, \ldots, m}$ on $T^*M$ through the expansion $\eta=\xi_i\,dx^i\vert_p$ for $\eta\in T_p^*M$. Under the map in Equation \eqref{Eq: canonical diffeomorphism trivial bundle}, the coordinates are identified by $u_i=\xi_i$, and thus the map is a diffeomorphism.
\end{example}



We are now in a position to introduce the notion of \emph{jet prolongation of a section}, which will play a key r\^ole in characterising solutions of differential equations defined on the $k$-th jet bundle $J^k\pi$, \textit{cf.}, Definitions \ref{Def: differential equation with jets} and \ref{Def: solution of S}.

\begin{definition}
    \label{Def: prolongation of local sections}
Let $U \subset M$ be an open set and consider a local section of $\pi$ with domain $U$, that is, $\phi \in \Gamma_U(\pi)$. We define \emph{$k$-th} prolongation of $\phi$ the map 
\begin{equation}
    \label{Eq: kth prolongation of a section} j^k \phi: U \to J^k \pi, \quad j^k \phi(p) = j^k_p(\phi), \, \, \forall p \in U. 
\end{equation}
\end{definition}
\noindent The $k-$th jet prolongation of $\phi$ satisfies $\pi_k \circ j^k \phi = \text{id}_U$, hence it identifies a true section of the bundle $J^k \pi$. In local coordinates, $j^k \phi$ reads $$ \left( \phi^\alpha, \frac{\partial^{|I|} \phi^{\alpha}}{\partial x^I} \right), \quad 1 \le |I| \le k, \quad \alpha = 1, \ldots, n.$$ Furthermore, leaving the natural identification between $J^0 \pi$ and the underlying bundle $E$ implicit, we may also write $\phi$ in place of $j^0 \phi$.

\begin{definition}
    \label{Def: prolongation of bundle morphism}
Given two finite-rank vector bundles $(E, \pi, M)$ and $(E', \pi', M')$, consider a bundle morphism, that is, a pair $(f, \bar{f})$, where $f: E \to E'$, $\bar{f}: M \to M'$ and $ \pi' \circ f = \bar{f} \circ \pi$. Assume in addition that $\bar{f}$ is a diffeomorphism. We call \emph{$k-$th prolongation of $f$} the map 
\begin{equation}
    \label{Eq: kth jet prolongation of bundle morphism}
j^k(f,\bar{f}): J^k\pi \to J^k \pi', \quad j^k(f,\bar{f}) (j^k_p \phi) = j^k_{\bar{f}(p)} \tilde{f} (\phi), 
\end{equation}
where $\tilde{f}(\phi) \doteq f \, \circ \, \phi \, \circ \, \bar{f}^{-1} \vert_{\bar{f}(\text{domain of} \, \phi)}.$ 
We may also adopt the shorthand notation $j^k(f, \bar{f}) = j^k f$, provided there is no ambiguity. 
\end{definition}

Jet bundles provide a natural geometric framework for formulating differential equations in a coordinate-free fashion. Heuristically, instead of expressing an equation in terms of partial derivatives with respect to chosen local coordinates on the base manifold, one regards it as a condition on jets, which encode the local behaviour of sections up to a given order. As clarified by the ensuing definition, a differential equation thus corresponds to a submanifold -- or, more in general, a subset -- of an appropriate jet bundle, thereby allowing for a description of solutions which is independent of any particular coordinate system.

\begin{definition}
\label{Def: differential equation with jets}
Let $(E, \pi, M)$ be a finite-rank vector bundle over $M$. We call \emph{differential equation} thereon a closed, embedded submanifold $S$ of $J^k\pi$, see Definition \ref{Def: higher-order jet manifold}. The order of the differential equation described by $S$ is the largest $r \in \mathbb{N}$ such that
\begin{equation}
    \label{Eq: order of S}
    \pi^{-1}_{r, r-1}(\pi_{k, r-1} S) \ne \pi_{k, r} S,  \quad 1 \le r \le k. 
\end{equation}
If no such $r$ exists, the order of $S$ is set to be equal to zero. 
\end{definition}

\begin{remark}
   Notice that Equation \eqref{Eq: order of S}, which fixes the order of the differential equation $S$, entails that derivative variables $u^\alpha_I$ with $|I| > r$ do not provide any additional information about $S$.  
\end{remark}

\begin{definition}
\label{Def: solution of S}
A \emph{solution} of a differential equation $S$ as per Definition \ref{Def: differential equation with jets} can be identified with a local section $\phi \in \Gamma_U(\pi)$, where $U$ is an open submanifold of $M$ such that, for any $p \in U$, $j^k_p \phi \in S$. 
\end{definition}

\noindent Alternatively, a solution of $S$ can be characterised as a local section $\phi$ whose $k-$th prolongation $j^k \phi$ as per Definition \ref{Def: prolongation of local sections} takes value in $S \subset J^k \pi$. 

\begin{remark}
To recover the standard notion of differential equation, a coordinate formulation of Definition \ref{Def: differential equation with jets} is required. To clarify the \textit{rationale} behind this construction, we focus on the case in which $S$ is a closed, embedded submanifold of the first jet manifold $J^1 \pi$. Fix a point $p \in M$ and a local section $\phi \in \Gamma_p(\pi)$ of the bundle $(E, \pi, M)$ satisfying $j^1_p \phi \in S$. Let $N\doteq \dim J^1 \pi$ and $Q\doteq N - \dim S$. Define a function $F: U^1 \to \mathbb{R}^Q$ such that $S \cap U^1 = F^{-1}(0)$, where $U^1$ is a sufficiently small neighbourhood of $j^1_p \phi$. On $U^1$, we can introduce the jet coordinate system $u^1 \equiv (x^i, u^\alpha, u^\alpha_i), u^1: U^1 \to \mathbb{R}^N$. The map $F \circ (u^1)^{-1}$ then defines a partial differential equation in the usual sense -- see \cite[Ex. 4.1.25]{Saunders_1989} for the explicit correspondence of the two notions in the case of a globally trivial bundle. 
\end{remark}

Field equations arising in classical field theory are typically local, in the sense that their value at a point is determined by the field itself together with finitely many of its derivatives. For instance, the Klein-Gordon equation discussed in Section \ref{Sec: Dynamics and fundamental solutions for a real scalar field} defines a second-order differential operator $J^2(M \times \mathbb{R}) \to M \times \mathbb{R}$. Thus, such equations are naturally encoded by bundle morphisms whose domains are jet bundles. This observation motivates the definition of a differential operator of order $k$ as a bundle morphism defined on the $k$-th jet bundle $J^k\pi$, thereby making explicit the finite-order local dependence of the equation on the underlying field.

\begin{definition}
\label{Def: differential operator associated to f}
Let $(E, \pi, M)$ and $(E', \pi', M)$ be vector bundles and consider  a bundle morphism $(f, \text{id}_M)$ from the $k-$th jet bundle $(J^k \pi, \pi_k, M)$ to $(E', \pi', M)$. The map 
\begin{flalign}
\label{Eq: differential operator associated to f}
    \notag D_f: \Gamma_{loc}(\pi) &\to \Gamma_{loc}(\pi') \\
    (D_f(\phi))(p) & = f(j^k_p\phi),
\end{flalign}
is called \emph{differential operator associated to $f$}. 
\end{definition}

\begin{definition}
\label{Def: differential equations determined by Df}
In the same setting of Definition \ref{Def: differential operator associated to f}, denote by $\phi'$ a local section of the bundle $(E', \pi', M)$. The subset $S_{f; \phi'} \subset J^k\pi$ defined by
\begin{equation}
\label{Eq: Sfphi}
    S_{f; \phi'} \doteq \{ j^k_p \phi \, | \, f(j^k_p \phi) = \phi'(p)\},
\end{equation}
on the domain of $\phi'$, is known as the \emph{differential equation determined by $D_f$ and $\phi'$.} A solution of $S_{f; \phi'}$ is a local section $\phi \in \Gamma_U(\pi)$ such that $D_f(\phi) = \phi' \vert_{U}$. 
\end{definition}

\begin{remark}
A relevant special case of Definition \ref{Def: differential equations determined by Df} occurs when $(E',\pi',M)$ is globally trivial and $\phi'$ is chosen to be its zero section $z$. Under these assumptions, a local section $\phi$ of $(E,\pi,M)$ is a solution of $S_{f;z}$ precisely when $D_f(\phi) = 0$ on the domain of $\phi$. 
\end{remark}

\begin{example}
Assume that both $(E, \pi, M)$ and $(E', \pi', M)$ coincide with the trivial bundle $(\mathbb{R}^2 \times \mathbb{R}, \operatorname{pr}_1, \mathbb{R}^2)$. On $\mathbb{R}^2 \times \mathbb{R}$, consider global coordinates $(x^1, x^2; u)$ and define a bundle morphism $f: J^2 \pi \to \mathbb{R}^2 \times \mathbb{R}$ by 
$$ f(j^2_p \phi) = (p^1, p^2; u_{12}(j^2_p \phi) - \sin u(\phi(p))),$$ where $p =(p^1, p^2) \in \mathbb{R}^2$. Denoting by $z \in \Gamma(\pi')$ the zero section, we obtain
$$S_{f;z} = \{j^2_p \phi \, | \, (u_{12} - \sin u)(j^2_p \phi) = 0\},$$ and solutions of the differential equation described by the submanifold $S_{f;z}$ satisfy the sine-Gordon equation on the domain of $\phi$, \textit{i.e.}, $$\frac{\partial^2 \phi}{\partial x^1 \partial x^2} = \sin \phi.$$
\end{example}

\begin{remark} 
Infinitesimal symmetries of differential equations can be described in terms of prolongations of vector fields on the fibred manifold $E\to M$. More precisely, a projectable vector field on $E$ admits a canonical prolongation to $J^k\pi$, and its action on a differential equation $S_{f; \phi'} \subset J^k\pi$ allows one to characterise whether the corresponding infinitesimal transformation preserves the equation. This construction is closely related to the \emph{contact structure} on jet bundles, \textit{cf.}, \cite[Sec. 4.3, 4.4, 4.5 \& Sec. 6.3]{Saunders_1989}. We shall not delve into the details here, as they lie beyond the scope of the present work.
\end{remark}

We conclude this succinct overview of jet bundles by recalling that, in some contexts, one is led to consider  \emph{infinite jets}. These are equivalence classes of local sections whose derivatives agree at a given point to all orders, rather than up to some order $k$. For a fibred manifold $(E, \pi, M)$, the space of infinite jets $j^\infty_p \phi$ of a local section $\phi$ at a point $p \in M$ is denoted by $J^\infty_p \phi$ and it can be endowed with projections $\pi_{\infty}: J^\infty\pi \to M$ and $\pi_{\infty, k}: J^\infty\pi \to J^k \pi$, $k \in \mathbb{N}$. The space $J^\infty\pi$ can be understood as the inverse limit of the finite-order jet bundles $J^k\pi$ and carries the structure of an infinite-dimensional Fréchet manifold, locally modelled on a space of infinite sequences. We refer the reader to \cite[Ch. 7]{Saunders_1989} for a detailed treatment of infinite jet bundles and to \cite[Sec. 3]{Saunders_2021} for a more concise account.

\section{Microlocal analysis: Wavefront set and scaling degree}
\label{App: microlocal analysis}

This appendix is devoted to a concise review of standard notions and results in \emph{microlocal analysis}, which play a central r\^ole in the microlocal arguments developed throughout this work. As main references for this part, we rely on \cite[Sec.~1.1 \& 1.2]{Baer_2007} and \cite{Hormander_1990}.

Microlocal analysis provides the natural language for describing the singular structure of distributions, which play a central role in the formulation of quantum field theories on vector bundles. As discussed in Section~\ref{Sec: Classical dynamics on vector bundles}, the dynamics of classical fields is encoded by a normally hyperbolic operator acting, in general, on smooth sections of a finite-rank vector bundle. Hence, unless one restricts attention to a trivial rank-one vector bundle, as in the case of the real free scalar field, one is led to the study of systems of equations. Moreover, even in the scalar case, the analysis of the Cauchy problem and of the associated solution theory for the Klein-Gordon operator, presented in Section~\ref{Sec: Dynamics and fundamental solutions for a real scalar field}, naturally involves singular objects. It is therefore necessary to enlarge the class of admissible sections from smooth to distributional ones, and to study their singular behaviour by microlocal methods.

To this end, we begin by considering distributions defined on manifolds. The following discussion is mainly based on \cite[Ch.~VIII]{Hormander_1990}. Since every real, smooth, $d$-dimensional manifold $M$ is locally modelled on an open subset of $\mathbb{R}^d$, it would in principle suffice to restrict attention to the case of open subsets of the Euclidean space. Nevertheless, it is more convenient, and better suited to the geometric framework of this work, to formulate the theory in its intrinsic manifold setting. We shall omit the proofs of the results presented below, as they lie beyond the scope of this work and can be easily found in the standard literature.

\subsection{Preliminaries on distributions}
\label{Sec: Preliminaries on distributions on vector bundles}

We start our analysis by fixing the terminology and conventions once and for all. 

Throughout this part, let $\Omega\subset\mathbb{R}^d$ be open, with $d\geq 1$. We denote by $\mathcal{D}(\Omega)\doteq C^\infty_0(\Omega)$ the space of smooth compactly supported functions on $\Omega$, endowed with its canonical LF topology. The topological dual of $\mathcal{D}(\Omega)$ is denoted by $\mathcal{D}'(\Omega)$ and is called the space of distributions on $\Omega$. Moreover, let $\mathcal{E}(\Omega)\doteq C^\infty(\Omega)$ be the space of smooth functions on $\Omega$, equipped with its standard Fréchet topology. The strong dual of $\mathcal{E}(\Omega)$, denoted by $\mathcal{E}'(\Omega)$, can be identified with the space of distributions on $\Omega$ having compact support. Given a distribution $u \in \mathcal{D}'(\Omega)$, we indicate by $\operatorname{supp}(u)$ the \emph{support} of $u$, namely, the set of points $x$ in $\Omega$ such that there exist no open neighbourhood $\Omega_x$ of $x$ where $u \vert_{\Omega_x}$ is vanishing, see \cite[Definition 2.2.2]{Hormander_1990}. For a detailed account of the theory of distributions on open subsets of $\mathbb{R}^d$, we refer to \cite[Ch. 2]{Hormander_1990}. In the remainder of this appendix, we shall focus only on those notions and results that are needed for the subsequent analysis.

\paragraph{Scalar distributions on manifolds.}

Let $M$ be a smooth, differentiable manifold, $\text{dim} \, M \doteq d \ge 1$, \textit{cf.}, \cite[Def. 6.3.1]{Hormander_1990}. Henceforth, we shall implicitly assume that $M$ is Hausdorff, connected, second-countable and without boundary. The smooth structure on $M$ is determined by a collection $\mathfrak{U}$ of \emph{local charts} $\{(U, \phi)\}$, where $U \subset M$ is an open set and $\phi: U \to \Omega \subset \mathbb{R}^d$ is a homeomorphism, satisfying the following two requirements:  
\begin{itemize}
    \item[(i)] For any $(U, \phi), (U', \phi') \in \mathfrak{A}$, the transition map 
    $$\phi' \circ \phi^{-1}: \phi(U \cap U') \to \phi'(U \cup U'),$$
    is infinitely differentiable as a map from open sets in $\mathbb{R}^d$, together with its inverse. 
    \item[(ii)] If $\phi_0: U_0 \to \Omega_0$ is a homeomorphism of an open set $U_0 \subset M$ to an open set $\Omega_0 \subset \mathbb{R}^d$ and it is such that the map
    $$ \phi \circ \phi_0^{-1}: \phi_0(U \cup U_0) \to \phi(U \cup U_0),$$
 and its inverse are infinitely differentiable for any $(U, \phi) \in \mathfrak{A}$, then $(U_0, \phi_0) \in \mathfrak{A}$. 
\end{itemize}
The family $\mathfrak{U}$ defines a \emph{maximal smooth atlas} on $M$. 

\begin{remark}
   At this stage, the discussion can be carried out in full generality, without requiring $M$ to be endowed with a Lorentzian metric. This additional structure will, however, be assumed throughout the rest of the work. In order to distinguish the purely differential-topological setting from the Lorentzian one, we shall denote by $\mcM$ a spacetime endowed with a Lorentzian metric, see Definition \ref{Def: Lorentzian manifold}, while $M$ will refer to the underlying smooth manifold. 
\end{remark}

\begin{definition}
    \label{Def: scalar distribution on manifolds}
Let $M$ be a smooth $d-$dimensional manifold with $d \ge 1$. If for all local charts $(U, \phi) \in \mathfrak{U}$ of $M$ there exist distributions $u_\phi \in \mathcal{D}'(\phi(U))$ such that 
\begin{equation*}
    u_{\phi'} = (\phi \circ (\phi')^{-1})^* u_{\phi}, \quad \text{in} \, \, \phi'(U \cap U'), 
\end{equation*}
we call the system $u \doteq \{u_{\phi}\}$ a \textbf{distribution on $M$}. We denote the collection of all distributions on $M$ by $\mathcal{D}'(M).$
\end{definition}

\begin{remark}
    As shown in \cite[Thm. 6.3.4]{Hormander_1990}, if $M \equiv \mathbb{R}^d$ this definition coincides with the standard one on open subsets of $\mathbb{R}^d$, \textit{cf.}, \cite[Def. 2.1.1]{Hormander_1990}. 
\end{remark}

It seems natural to wonder why the space of distributions on $M$ is not defined directly as the topological dual of $\mathcal{D}(M)$, \textit{i.e.}, the space of smooth compactly supported test functions on $M$, endowed with its canonical LF topology. The reason is that, on an arbitrary smooth manifold $M$, there is no canonical way of integrating functions. Consequently, if $u\in C^0(M)$ and $f\in\mathcal{D}(M)$, the expression
$\int_M u f$ is not intrinsically defined unless a smooth positive density has been fixed. The coordinate-independent object which can be integrated on $M$ is instead a compactly supported density. Thus, strictly speaking, scalar distributions on $M$ are naturally identified with continuous linear functionals on $\mathcal{D}(M,\Omega_1)$, where $\Omega_1 \to M$ denotes the density bundle over $M$, \textit{cf.} \cite[Ch. 16]{Lee_2013}. This prompts the following, equivalent definition of scalar distributions on $M$. 

\begin{definition}
\label{Def: scalar distributions on manifolds density bundle}
Let $M$ be a smooth $d$-dimensional manifold, with $d\geq 1$, and let $\Omega_1 \to M$ denote the density bundle over $M$, see \cite[Ch. 16]{Lee_2013}. We denote by $\mathcal{D}(M,\Omega_1)\doteq \Gamma^\infty_0(M,\Omega_1)$ the space of compactly supported smooth densities on $M$, endowed with its usual LF topology. A \textbf{scalar distribution on $M$} is a continuous linear functional $u:\mathcal{D}(M,\Omega_1)\to \mathbb{K},$
where $\mathbb{K}=\mathbb{R}$ or $\mathbb{K}=\mathbb{C}$. The space of scalar distributions on $M$ is denoted by
$\mathcal{D}'(M)\doteq \mathcal{D}(M,\Omega_1)'.$
\end{definition}

\noindent The intrinsic formulation given in Definition~\ref{Def: scalar distributions on manifolds density bundle} is equivalent to the local coordinate description of Definition~\ref{Def: scalar distribution on manifolds}.

As a matter of fact, let $u: \mathcal{D}(M,\Omega_1)\to \mathbb{K}$ be a continuous linear functional as per Definition \ref{Def: scalar distributions on manifolds density bundle}. If $(U,\phi) \in \mathfrak{A}$ is a local chart on $M$, then every compactly supported density on $U$ can be written in local coordinates as $$\phi^*(f\,|dx^1\ldots dx^d|), \qquad f\in\mathcal{D}(\phi(U)),$$ where $(x^1, \ldots, x^d)$ denote the standard Cartesian coordinates on $\mathbb{R}^d$. We can therefore define a distribution $u_\phi\in\mathcal{D}'(\phi(U))$
by setting
\begin{equation}
\label{Eq: distribution uphi}
\langle u_\phi,f\rangle
\doteq
u\big(\phi^*(f \,|dx^1\ldots dx^d|)\big),
\qquad f\in\mathcal{D}(\phi(U)),
\end{equation}
where the pulled-back density is extended by zero outside $U$. Equation \eqref{Eq: distribution uphi} entails that if $(U,\phi)$ and $(U',\phi')$ are two overlapping charts, the corresponding local representatives satisfy 
\begin{equation*}
u_{\phi'} = \big(\phi\circ(\phi')^{-1}\big)^* u_\phi
\qquad \text{on } \, \phi'(U\cap U').
\end{equation*}
Hence, a distribution density determines a compatible family $\{u_\phi\}$ of local distributions in the sense of Definition~\ref{Def: scalar distribution on manifolds}.

Conversely, suppose that a family $u \doteq \{u_\phi\}$ of distributions $u_\phi \in \mathcal{D}'(\phi(U))$ in the sense of Definition \ref{Def: scalar distribution on manifolds} has been assigned. Let $\{\chi_j\}_{j \in J}$, where $J$ is a suitable index set, be a smooth partition of unity subordinate to a locally finite cover of $M$ by coordinate neighbourhoods $\{(U_j, \phi_j)\}_{j \in J}$. For every $\rho \in \mathcal{D}(M, \Omega_1)$, each density $\chi_j \rho$ is compactly supported in $U_j$ and can be written in coordinates as 
$$ (\phi_j^{-1})^*(\chi_j \rho) = f_j |dx_1 \ldots dx_d|, \qquad \, f_j \in \mathcal{D}(\phi_j(U_j)).$$ We then set $$u(\rho) \doteq \sum_{j \in J} \langle u_{\phi_j}, f_j \rangle, \qquad \rho \in \mathcal{D}(M, \Omega_1).$$ The compatibility condition on the family $\{u_{\phi_j}\}$ ensures that the definition of $u$ is independent of the chosen partition of unity and of the chosen coordinate charts. Moreover, $u$ is a continuous linear functional on $\mathcal{D}(M, \Omega_1)$ as per Definition \ref{Def: scalar distributions on manifolds density bundle}. 

Therefore, Definition~\ref{Def: scalar distribution on manifolds}, given in terms of compatible local representatives, is equivalent to the intrinsic definition of scalar distributions as continuous linear functionals on compactly supported smooth densities. 

The definition of the support of a distribution on a smooth manifold is completely analogous to that on $\mathbb{R}^d$, provided one replaces open subsets of $\mathbb{R}^d$ by open subsets of $M$. We shall again denote by $\operatorname{supp}(u)$ the support of $u \in \mathcal{D}'(M)$. Hence, in a similar fashion as Definition \ref{Def: scalar distributions on manifolds density bundle}, one can characterise the space of compactly supported distributions on $M$, denoted by $\mathcal{E}'(M)$, as the strong dual of $\mathcal{E}(M, \Omega_1) \doteq \Gamma^\infty(M, \Omega_1)$, equipped with its usual Fréchet topology. 

\begin{remark}
    If a smooth positive density $d\mathrm{V}$ is fixed on $M$, then one may identify $\mathcal{D}(M)$ with $\mathcal{D}(M,\Omega_1)$ by mapping $f$ to $f d\mathrm{V}$. Under this additional choice, scalar distributions may equivalently be regarded as continuous linear functionals on $\mathcal{D}(M)$.
\end{remark}

\paragraph{Distributions on vector bundles.}
Let $M$ be a smooth, differentiable manifold with $\text{dim} \, M \doteq d \ge 1$, \textit{cf.}, \cite[Def. 6.3.1]{Hormander_1990} endowed with a smooth volume density $d\mathrm{V}$ and let $V$ be a $n-$dimensional vector bundle over the field $\mathbb{K}$, with either $\mathbb{K} = \mathbb{R}$ or $\mathbb{K} = \mathbb{C}$. Consider a $\mathbb{K}-$vector bundle $E \equiv E[M, \pi, V]$ and define the \emph{dual vector bundle to $E$} by $E^* \doteq \bigsqcup_{p \in M} E^*_p$, where $E^*_p$ is the dual vector space of $E_p \doteq \pi^{-1}(p)$ for each $p \in M$. Notice that we will sometimes adopt the shorthand notation $E \to M$ introduced in Appendix \ref{App: Jet bundles} and leave the projection map implicit. 

\noindent For later convenience, we introduce the following distinguished vector bundles over $M$:
\begin{itemize}
\item[\ding{104}] We call \emph{tangent bundle} of $M$ the smooth vector bundle of rank $d$ whose total space is
\begin{equation*}
\label{Eq: tangent bundle}
TM \doteq \bigsqcup_{p \in M} T_p M,
\end{equation*}
where $T_pM$ denotes the tangent space to $M$ at $p \in M$. A smooth section $X \in \Gamma^\infty(M, TM)$ is called a \emph{vector field}.
\item[\ding{104}] We call \emph{cotangent bundle} of $M$ the smooth vector bundle of rank $d$ whose total space is
\begin{equation*}
    \label{Eq: cotangent bundle}
    T^*M \doteq \bigsqcup_{p \in M} T_p^* M,
\end{equation*}
where $T_p^*M$ denotes the cotangent space to $M$ at $p \in M$. Smooth sections of $T^*M$ are called \emph{covector fields}, or equivalently \emph{one-forms}, and are indicated by $\sigma \in \Gamma^\infty(M, T^*M)$. 
\end{itemize}

\begin{notation}
\label{Not: punctured tangent and cotangent bundles}
For brevity, we shall use the notation
$$\mathring{T}M \doteq TM\setminus \{\boldsymbol{0}\},
\qquad \mathring{T}^*M \doteq T^*M\setminus \{\boldsymbol{0}\},
$$
where $\boldsymbol{0}$ denotes the zero section of the corresponding bundle. These will be referred to as the \emph{punctured tangent bundle} and the \emph{punctured cotangent bundle}, respectively.
\end{notation}

Let $f \in C^l(M; E)$ be a continuously $l-$differentiable section of $E$ with $l \ge 1$. The $l-$th covariant derivative $\nabla^l f \in C^0(M; \underbrace{T^*M \otimes \ldots \otimes T^*M}_{l-\text{times}} \otimes E)$, where with a mild abuse of notation we denote by the same symbol $\nabla$ the induced connection on the tensor bundles $T^*M \otimes \ldots \otimes T^*M \otimes E$. Moreover, these bundles are endowed with the natural metric induced by the Riemannian metric on $T^*M$ and by a fibre metric on $E$, which is a Riemannian metric in the real case and a Hermitian metric in the complex case. 

\begin{definition}
    \label{Def: Ck norm for sections}
    Let $f \in C^l(M; E)$, $l \ge 0$, and let $K \Subset M$ be a compact set. We define the \textbf{$C^l-$norm} of $f$ by setting
    \begin{equation}
        \label{Eq: Cknorm for sections}
        || f||_{C^l(K)} \doteq \max_{j = 0, \ldots, l} \sup_{x \in K} |\nabla^j f(x)|. 
    \end{equation}
\end{definition}

\begin{remark}
Definition~\ref{Def: Ck norm for sections} may be extended by replacing the compact set $K \Subset M$ with an arbitrary subset $U\subset M$, although the resulting quantity need not be finite in general. The compactness of $K$ is used to guarantee that different choices of fibre metrics and connections on the relevant tensor bundles yield topologically equivalent $C^l-$norms.
\end{remark}

Let us denote by $\mathcal{D}(M,E) \doteq \Gamma^\infty_0(M, E)$, \textit{i.e.}, the space of smooth and compactly supported sections in $E$. On the space $\mathcal{D}(M,E)$, one can introduce the usual topology of test sections as follows.

\begin{definition}
\label{Def: test section on E}
We call \textbf{space of test sections on $E$} the space $\mathcal{D}(M,E)$ equipped with its usual LF topology. In particular, we say that a sequence of test sections $\{f_j\}_{j \in \mathbb{N}} \subset \mathcal{D}(M,E)$ converges to $f \in \mathcal{D}(M,E)$, and we denote it by $f_j \xrightarrow[j \to \infty]{} f$ if: 
\begin{itemize}
    \item[1.] There exists a compact set $K \Subset M$ such that $\operatorname{supp}(f_j) \subset K$ for all $j \in \mathbb{N}$.
    \item[2.] For each $k \in \mathbb{N}$, the sequence converges to $f$ with respect to the $C^k-$norm over $K$, namely, $$||f - f_j||_{C^k(K)} \xrightarrow[j \to \infty]{} 0,$$
    see Equation \eqref{Eq: Cknorm for sections}. 
\end{itemize}
\end{definition}

We are now in a position to define distributions on the vector bundle $E$.

\begin{definition}
\label{Def: distribution on vector bundles}
Let $W$ be a finite-dimensional vector space over the field $\mathbb{K}$, with either $\mathbb{K}=\mathbb{R}$ or $\mathbb{K}=\mathbb{C}$. A \textbf{distribution on $E$ with values in $W$} is a $\mathbb{K}$-linear map
$$ u:\mathcal{D}(M, E^*)\to W, $$ that is continuous, \textit{i.e.}, for every sequence $\{f_j\}_{j\in\mathbb{N}}\subset\mathcal{D}(M, E^*)$ converging to $f\in\mathcal{D}(M, E^*)$, one has
$u(f_j)\xrightarrow[j\to\infty]{}u(f)$
in $W$. The space of all distributions on $E$ with values in $W$ will be denoted by $\mathcal{D}'(M,E,W)$.
\end{definition}

\noindent  The space $\mathcal{D}'(M, E, W)$ can be endowed with the weak topology. More precisely, we say that a sequence of distributions $\{u_j\}_{j \in \mathbb{N}} \subset \mathcal{D}'(M, E, W)$ converges to $u \in \mathcal{D}'(M, E, W)$ if and only if $u_j(f) \xrightarrow[j \to \infty]{} u(f)$ for any test section $f \in \mathcal{D}(M, E^*).$ Notice, in addition, that for any open subset $U \subset M$, we can define the restriction of a distribution $u \in \mathcal{D}'(M, E, W)$ to $U$ by smearing $u$ against test sections lying in $\mathcal{D}(U, E^*)$. As a matter of fact,
there exists an embedding $\mathcal{D}(U, E^*) \subset \mathcal{D}(M, E^*)$, as every $f \in \mathcal{D}(U, E^*)$ can be extended by zero outside their support to yield a test section in $\mathcal{D}(M, E^*)$. 

\begin{notation}
A special case of Definition~\ref{Def: distribution on vector bundles} is obtained by taking $W=\mathbb{K}$, with $\mathbb{K}=\mathbb{R}$ or $\mathbb{K}=\mathbb{C}$. In particular, we shall denote by $\mathcal{D}'(M,E)$ the space of complex-valued distributions on $E$, namely
$\mathcal{D}'(M,E)\doteq \mathcal{D}'(M,E,\mathbb{C}).$
\end{notation}

\begin{remark}
The finite-dimensional space $W$ appearing in Definition \ref{Def: distribution on vector bundles} may often be interpreted as the space of internal degrees of freedom, independent of the spacetime point. A remarkable example in this regard is the case of two scalar fields $\boldsymbol{\Phi}=(\varphi_1,\varphi_2) \in \mathcal{E}(\mcM) \oplus \mathcal{E}(\mcM)$ on a globally hyperbolic spacetime $(\mcM, g)$, see \cite{Costeri_2026}. One may take $W=\mathbb{R}^2$, so that smearing the field against a test section $f\in \mathcal{D}(M,E)$ yields
\begin{equation*}
 \boldsymbol{\Phi}(f)=\bigl(\varphi_1(f),\varphi_2(f)\bigr)\in \mathbb R^2.
\end{equation*}
In this case, $W$ simply records the field-species index. Another natural example is given by Lie-algebra-valued currents. If $\mathfrak g$ is a finite-dimensional Lie algebra and $j$ is a current taking values in $\mathfrak{g}$, then one may regard $j \in \mathcal{D}'(M,E,\mathfrak g),$
so that $j(f)\in\mathfrak{g}$ for every $f\in\mathcal{D}(M,E)$. Here $W = \mathfrak{g}$ encodes the internal gauge degrees of freedom.
\end{remark}

The following lemma provides an alternative, albeit equivalent, characterisation of distributions on $E$, \textit{cf.}, \cite[Lem. 1.1.3]{Baer_2007}. 

\begin{lemd}
    \label{Lem: equivalent def of distributions on E}
    Let $u \in \mathcal{D}'(M, E, W)$ as per Definition \ref{Def: distribution on vector bundles} and let $K \subset M$. Then, there exist $k \in \mathbb{N}, C > 0$ such that 
    \begin{equation}
        \label{Eq: equivalent def of distributions on E}
         |u(f)| \le C ||f||_{C^k(K)}, \quad \text{for all} \, f \in \mathcal{D}(M, E^*) \; \text{with} \, \operatorname{supp}(f) \subset K.
    \end{equation}
In addition, we call \textbf{order} of the distribution $u$ over the compact set $K$ the smallest non-negative integer $k$ for which Equation \eqref{Eq: equivalent def of distributions on E} is satisfied. 
\end{lemd}

\begin{remark}
Since a volume density $d\mathrm{V}$ on $M$ has been fixed \emph{a priori}, compactly supported sections of $E^*$ can be identified with compactly supported sections of $E^*\otimes\Omega_1$. For this reason, the density bundle $\Omega_1$ does not appear explicitly in Definition~\ref{Def: distribution on vector bundles}.
Furthermore, it is worth highlighting that Definition \ref{Def: scalar distributions on manifolds density bundle} can be recovered from Definition \ref{Def: distribution on vector bundles} by setting $E = \mathbb{K} \times M$ and $W = \mathbb{K}$, with $\mathbb{K}$ coinciding either with $\mathbb{R}$ or $\mathbb{C}$.
\end{remark}

Before turning to the finer microlocal description of the singular structure of distributions in $E$, we first discuss some notable examples of distributions as per Definition \ref{Def: distribution on vector bundles}.

\begin{example}
    \label{Ex: distribution on vector bundle}
Consider a finite-rank vector bundle $E \to M$ and fix a point $p \in M$. 
\begin{itemize}
\item[\ding{104}] The \emph{Dirac delta distribution} defined by 
\begin{equation}
    \label{Eq: Dirac delta distribution on E}
    \delta_p(f) \doteq f(p), \quad \text{for} \, f \in \mathcal{D}(M, E^*) 
\end{equation}
is a distribution in $E$ with values in the fibre $E^*_p$ at $p \in M$, as per Definition \ref{Def: distribution on vector bundles}. It can be deduced from Equation \eqref{Eq: equivalent def of distributions on E} that the order of $\delta_p$ is zero. 
\item[\ding{104}] Let $u \in L^1_{loc}(M, E)$ be a locally integrable section of $E$ and set, for all $f \in \mathcal{D}(M, E^*)$, 
\begin{equation*}
    u(f) \doteq \int_M d\mathrm{V} \, \langle f, u\rangle_p, 
\end{equation*}
where $d \mathrm{V}$ denotes the smooth volume density on $M$ and $\langle \cdot, \cdot \rangle_p$ is canonical fibrewise duality pairing between $E^*$ and $E$. Then, $u$ can be regarded as a scalar distribution in $\mathcal{D}'(M, E, \mathbb{K})$ and its order as a distribution is zero. 
\end{itemize}
\end{example}

We conclude this section by succinctly discussing the action of differential operators on distributions lying in $\mathcal{D}'(M, E, W)$. Consider a linear differential operator 
\begin{equation*}
    P: C^\infty (M, E) \to C^\infty(M, F),
\end{equation*}
where $E \to M$ and $F \to M$ are $\mathbb{K}-$vector bundle over $M$ with $\mathbb{K} = \mathbb{R}$ or $\mathbb{K} = \mathbb{C}$. Then, one can uniquely define the \emph{formal adjoint of $P$} as the linear operator $P^*: C^\infty (M, F^*) \to C^\infty (M, E^*)$ satisfying 
\begin{equation}
    \label{Eq: adjoint relation}
    \int_M d \mathrm{V} \, f'(P f) = \int_M d\mathrm{V}, (P^*f') f, \qquad \text{for any} \, f \in \mathcal{D}(M,E) \, \text{and} \, f' \in \mathcal{D}(M, F^*). 
\end{equation}
Furthermore, it holds that $(P^*)^* = P$ with respect to the canonical identification $E= (E^*)^*$. Any such $P$ can be extended to a linear operator acting on vector-valued distributions on $E$, \textit{i.e.}, 
\begin{equation}
\label{Eq: differential operator on distributions}
    P: \mathcal{D}'(M, E, W) \to \mathcal{D}'(M, F, W), \quad Pu(f) \doteq u(P^*f), \, \text{for any} \, f \in \mathcal{D}(M, F^*).
\end{equation}
We still denote the extension by $P$, with a mild abuse of notation. It follows from the sequential continuity of $u$ and from the continuity of the formal adjoint $P^*$ on test sections that $Pu$ defines again an element of $\mathcal{D}'(M,E,W)$, see, \textit{e.g.}, \cite[Sec.~1.1.2]{Baer_2007}. Observe, in addition, that the map in Equation \eqref{Eq: differential operator on distributions} is $\mathbb{K}-$linear. 

\begin{remark}
Let $P$ be a differential operator of order $k$ and consider a $C^k-$section $f$ in $E$, regarded as a distribution in $E$ with values in $\mathbb{K}$. Then, the distribution $P f$ can be identified with the continuous section obtained by applying $P$ to $f$. In particular, if $k = 0$, one has that $P \in C^\infty(M, \mathrm{Hom}(E,F))$ and $P^* \in C^\infty(M, \mathrm{Hom}(F^*,E^*))$. 
\end{remark}

\begin{example}
\label{Ex: KG operator}
Once the underlying manifold is endowed with a Lorentzian metric $g$, see Definition~\ref{Def: Lorentzian manifold}, the Klein-Gordon operator $P\doteq \Box_g+m^2$, $m \ge 0$, provides a distinguished example of a second-order differential operator acting on smooth sections of the line bundle $E = \mcM\times\mathbb{R}$, \textit{cf.}, Section \ref{Sec: Dynamics and fundamental solutions for a real scalar field}. 
\end{example}

We conclude this section by defining the notion of support for a vector-valued distribution in $E$. 

\begin{definition}
\label{Def: support of a distribution in E}
    The \textbf{support} of a distribution $u \in \mathcal{D}'(M, E, W)$ is the closed set 
    \begin{flalign}
        \label{Eq: support of u in E} 
        \notag
        \operatorname{supp}(u) \doteq \{ x & \in M \, | \, \forall U \, \text{neighbourhood of} \, x, \\ &\exists f \in \mathcal{D}(M, E^*), \, \text{with} \, \operatorname{supp}(f) \subset U \, \text{and} \, u(f) \ne 0\}.
    \end{flalign}
\end{definition}

\subsection{Singular structure of distributions I: Wavefront set}
\label{Sec: Singular structure of distributions I: Wavefront set}
Distributions provide a flexible framework for treating singular objects, whose singular behaviour cannot, however, be understood solely in terms of their support. Indeed, one needs to identify not only the points at which a distribution is non-vanishing, but also those at which it fails to be smooth. This information is encoded in the \emph{singular support}, \textit{cf.}, Definition \ref{Def: singular support}. Nevertheless, the singular support remains a purely local notion in configuration space and does not describe the directions along which the singularity occurs. The \emph{wavefront set} refines this notion by encoding both the singular points and the corresponding cotangent directions, see Definition \ref{Def: wavefront set}. It therefore provides the natural microlocal tool for describing the propagation of singularities and for formulating criteria under which standard operations are well-defined, see, \textit{e.g.}, Theorem \ref{Thm: Hormander criterion}.

The following discussion is mainly based on \cite[Ch.~VIII]{Hormander_1990}. We shall first formulate most of the results on open subsets of $\mathbb{R}^d$, exploiting the fact that every smooth, $d-$dimensional manifold is locally diffeomorphic to an open subset of Euclidean space. The extension to the manifold setting will then be briefly described in terms of local coordinate charts, see also \cite[Sec.~2]{Sahlmann_Verch_2001}. We shall omit the proofs of the results presented below, since they fall outside the scope of this work and they are available in the standard literature.

With these premises and employing the notation introduced at the beginning of this section, we can give a preliminary geometric notion necessary for the ensuing analysis.

\begin{definition}
\label{Def: conic neighbourhood}
    Let $\Omega \subset \mathbb{R}^d$ be an open set and fix a point $x \in \Omega$. A subset $\Gamma \subset \mathring{T}^*_x \Omega$ is said to be \textbf{conic} if for all $k \in \Gamma$ and $s > 0$, $sk \in \Gamma$. Furthermore, such a subset $\Gamma$ is called a \textbf{conic neighbourhood} of $k \in \mathring{T}^*_x \Omega$ if $k \in \Gamma$ and if it is a conic subset of the punctured cotangent space $\mathring{T}^*_x \Omega$ at $x \in \Omega$.
\end{definition}

\noindent The first step towards the characterisation of the singular structure of a distribution is the study of its \emph{singular support}. The singular support provides the first refinement of the notion of support: while the latter only records where a distribution is non-vanishing, the former identifies the region where the distribution fails to be represented by a smooth function. This distinction is crucial in the analysis of partial differential equations, since distributional solutions may be smooth away from a geometrically meaningful singular set, \textit{e.g.} the thin diagonal of the underlying manifold. In particular, the singular support serves as a preliminary tool for the microlocal analysis of distributions, later refined by the \emph{wavefront set}, see Definition \ref{Def: wavefront set}.

To introduce this concept, we first need the notion of \emph{regular direction}, \textit{cf.}, \cite[Sec. 2]{Sahlmann_Verch_2001}.

\begin{definition}
\label{Def: frequency set}
    Let $\Omega \subset \mathbb{R}^d$ and let $u \in \mathcal{D}'(\Omega)$. A pair $(x, k) \in \mathring{T}^* \Omega$ is said to be a \textbf{regular direction} of $u$ if there exist a non-vanishing function $\psi \in \mathcal{D}(\Omega)$, a conic neighbourhood $\Gamma$ of $k$ as per Definition \ref{Def: conic neighbourhood}, and real constants $\{C_N\}_{N \in \mathbb{N}}$ such that 
    \begin{equation}
    \label{Eq: condition regular set}
      \sup_{k \in \Gamma} (1 + |k|)^N |\widehat{\psi u} (k)| \le C_N < \infty, \qquad \text{for all} \, k \in \Gamma, N \in \mathbb{N},
    \end{equation}
    where $\widehat{\psi u}$ denotes the Fourier transform of the distribution $\psi \cdot u$, whilst $|\cdot|$ denotes the Euclidean norm on $\mathbb{R}^d$. If Equation \eqref{Eq: condition regular set} holds true, we say that $\widehat{\psi u} (k)$ is rapidly decreasing along the direction $k \in \Gamma$. Moreover, denoting by $\mathring{\mathbb{R}}^d \doteq \mathbb{R}^d \setminus \{0\}$, the set 
    \begin{equation*}
        \Sigma(u) \doteq \mathring{\mathbb{R}}^d \setminus \left\{ k \in \mathring{\mathbb{R}}^d \, \vert \, u \, \text{is regular in the direction of} \, k \right\}, 
    \end{equation*}
    is called the \textbf{frequency set} of $u$. 
\end{definition}

\noindent We now possess all the ingredients to state one of the key definitions of this appendix. 

\begin{definition}
\label{Def: singular support}
Let $\Omega$ be an open subset of $\mathbb{R}^d$ and let $u \in \mathcal{D}'(\Omega)$. The \emph{singular support} of $u$ is the set of point in $x \in \Omega$ such that there exists no open neighbourhood $\Omega_x$ of $x$ in which the restriction of $u$ to $\Omega_x$ is generated by a smooth function via integration against a test function. We denote the singular support of $u$ by $\operatorname{singsupp}(u).$
\end{definition}

\begin{remark}
A direct consequence of Definition~\ref{Def: singular support} is that the restriction of $u\in\mathcal{D}'(\Omega)$ to $\Omega\setminus\operatorname{singsupp}(u)$ is smooth. Moreover, $\Omega\setminus\operatorname{singsupp}(u)$ is the largest open subset of $\Omega$ with this property: if $\Omega' \subset\Omega$ is open and $u|_{\Omega'}$ is smooth, then $\Omega' \subset \Omega\setminus\operatorname{singsupp}(u)$.
\end{remark}

At singular points lying in $\operatorname{singsupp}(\cdot)$, one can further refine this description by identifying the cotangent directions along which the Fourier transform of a given distribution $u \in \mathcal{D}'(\Omega)$ fails to be rapidly decreasing. These high-frequency directions encode the oscillatory components responsible for the singular behaviour of $u$ and they can be described by the notion of \emph{singular cone}.

\begin{definition}
\label{Def: singular cone}
 Let $\Omega \subset \mathbb{R}^d$ be an open set and let $u \in \mathcal{D}'(\Omega)$. For $x \in \Omega$, we define 
\begin{equation*}
        \mathscr{S}_x(\Omega) \doteq \{g \in C^{\infty}_0(\mathbb{R}^d) \, | \, \operatorname{supp}(g) \subset \Omega, \, g(x) \ne 0\}
 \end{equation*}
the collection of probes at $x$. We call \textbf{singular cone} of $u$ at $x$ the set
    \begin{equation*}
        \Sigma_x(u) \doteq \bigcap_{g \in \mathscr{S}_x(\Omega)} \Sigma (gu) \subset \mathring{\mathbb{R}}^d. 
    \end{equation*}
\end{definition}

We can now define the notion of \emph{wavefront set} of a distribution, which combines the localization of singularities, codified by the singular support, with the directional information, encoded by the singular cone. 

\begin{definition}
\label{Def: wavefront set}
    Let $\Omega \subset \mathbb{R}^d$ be an open set and let $u \in \mathcal{D}'(\Omega)$. The set 
    \begin{equation*}
        \operatorname{\operatorname{WF}}(u) \doteq \bigsqcup_{x \in \Omega} \Sigma_x(u) = \{ (x,k) \in \mathring{T}^* \Omega \, | \, k \in \Sigma_x(u) \}, 
    \end{equation*}
    is called \textbf{wavefront set} of $u$. 
\end{definition}

\noindent The wavefront set is a closed conic subset of the punctured cotangent bundle $\mathring{T}^*\Omega$. Furthermore, for any $u \in \mathcal{D}'(\Omega)$, the pullback $(\pi_{T^*\Omega})^*\operatorname{WF}(u)$, where $\pi_{T^*\Omega}$ denotes the base projection of $T^*\Omega$, coincides with the singular support of $u$. 

\begin{remark}
Notice that, $u \in C^\infty(\Omega)$ if and only if $\operatorname{WF}(u) = \emptyset$. In this case, all $(x,k) \in \mathring{T}^*\Omega$ are regular directions for $u$, \textit{cf.}, Definition \ref{Def: frequency set}. 
\end{remark}

\noindent The notion of wavefront set has several notable advantages. First and foremost, it provides sharp criteria for extending several operations to the distributional setting, such as the restriction of a distribution to a submanifold and the product of two distributions, see Theorem~\ref{Thm: Hormander criterion}. In addition, differential operators and their fundamental solutions retain a local behaviour with respect to the wavefront set. This feature makes the wavefront set an essential tool in the analysis of partial differential equations and, in particular, in the study of propagation of singularities. 

The extension of these operations to the distributional setting requires a few preliminary notions, which we now recall. Consider an open set $\Omega \subset \mathbb{R}^d$ and denote by 
\begin{equation*}
   \mathcal{D}'_{\Gamma}(\Omega) \doteq  \{u \in \mathcal{D}'(\Omega), \operatorname{WF}(u) \subset \Gamma \},
\end{equation*}
the space of distributions whose wavefront set lies in the closed cone $\Gamma \subset \mathring{T}^*\Omega$. We can endow this space with the \emph{H\"ormander topology}: we say that a sequence of distributions $\{u_j\}_{j \in \mathbb{N}} \subset \mathcal{D}'_{\Gamma}(\Omega)$ converges to $u \in \mathcal{D}'_{\Gamma}(\Omega)$ if $u_j \to u$ as $j \to \infty$ weakly in $\mathcal{D}'(\Omega)$ and if $$\sup_{V \subset \mathbb{R}^d} |k|^N |\widehat{\phi u}(k) - \widehat{\phi u_j}(k)| \to 0, \quad \text{as}\, j \to \infty,$$ for all $N \in \mathbb{N}$ and $\phi \in \mathcal{D}(\Omega)$, where $V$ is a closed cone in $\mathbb{R}^d$ such that $\Gamma \cap (\operatorname{supp} \phi \times V) = \emptyset.$ 

\begin{theorem}
\label{Thm: wavefront set of pullback}
Let $\Omega_1 \subset \mathbb{R}^{d_1}$ and $\Omega_2 \subset \mathbb{R}^{d_2}$ be open sets and consider a smooth map $f: \Omega_1 \to \Omega_2$. We denote by 
\begin{equation}
    \label{Eq: set of normals}
    N_f \doteq \{(f(x), \eta) \in \Omega_2 \times \mathbb{R}^{d_2} \, | \, {}^tdf(x) \eta = 0\},
\end{equation}
the set of normals of $f$.
Then, for all $u \in \mathcal{D}'(\Omega_1)$ with 
\begin{equation}
    \label{Eq: requirement on u}
    N_f \cap \operatorname{WF}(u) = \emptyset,
\end{equation}
 the pullback $f^*u$ is well-defined as a distribution in $\mathcal{D}'(\Omega_2)$. If $u \in C^\infty(\Omega_1)$, we set $f^* u \doteq u \circ f$. Furthermore, for every closed conic subset $\Gamma \subset \mathring{T}^*\Omega_2$ with $\Gamma \cap N_f = \emptyset$, the map 
\begin{equation*}
    f^*: \mathcal{D}'_\Gamma(\Omega_2) \to \mathcal{D}'_{f^*\Gamma}(\Omega_1), \qquad f^*\Gamma = \{(x, {}^tdf(x) \eta) \, | \, (f(x), \eta) \in \Gamma\}
\end{equation*}
is continuous with respect to the H\"ormander topology. 
If $u \in \mathcal{D}'(\Omega_1)$ abides by Equation \eqref{Eq: requirement on u}, it holds 
\begin{equation}
    \label{Eq: WF of pullback}
    \operatorname{WF}(f^* u) \subset f^* \operatorname{WF}(u).
\end{equation}
\end{theorem}

In the following, we shall collect some useful properties of the wavefront set, beginning with the product of two distributions. Recall that the pointwise product of two functions can be obtained by pulling back their tensor product along the diagonal embedding. Motivated by this observation, we first consider the tensor product of two distributions.

\begin{theorem}
Consider open subsets $\Omega \subset \mathbb{R}^d$ and $\Omega_1 \subset \mathbb{R}^{d_1}$, where $d_1 \ge 1$ is not necessary equal to $d$, and let $u \in \mathcal{D}'(\Omega)$, $v \in \mathcal{D}'(\Omega_1)$. The wavefront set of the tensor product $u \otimes v$ is
    \begin{flalign}
        \operatorname{WF}(u \otimes v) \subset &[\operatorname{WF}(u) \times \operatorname{WF}(v)] \cup [(\operatorname{supp}(u) \times \{0\}) \times \operatorname{WF}(v)] \\ \notag & \cup [\operatorname{WF}(u) \times (\operatorname{supp}(v) \times \{0\})]. 
    \end{flalign}
\end{theorem}

\noindent We can now state \emph{H\"ormander's criterion}, which establishes a sufficient condition for the well-posedness of the product of two distributions, see \cite[Thm. 8.2.10]{Hormander_1990}.

\begin{theorem}
\label{Thm: Hormander criterion}
Let $\Omega \subset \mathbb{R}^d$ be open and let $u,v \in \mathcal{D}'(\Omega)$ be such that for all $(x, k) \in \operatorname{\operatorname{WF}}(u)$, $(x, -k) \notin \operatorname{\operatorname{WF}}(v)$. Then, there exists the \textbf{pointwise product} $uv \in \mathcal{D}'(\Omega)$, defined as 
\begin{equation*}
    uv \doteq \iota^*(u \otimes v),
\end{equation*}
where $\iota^*$ denotes the pullback along the diagonal of $\Omega \times \Omega$. Furthermore, the wavefront set of the product distribution can be gauged with the condition
\begin{equation*}
    \operatorname{\operatorname{WF}}(uv) \subset \{(x, k) \in \mathring{T}^*\Omega \, | \, k = \eta + \zeta \ne 0 \}, 
\end{equation*}
where $(x, \eta) \in \operatorname{\operatorname{WF}}(u) \cup (x,0)$, $(x, \zeta) \in \operatorname{\operatorname{WF}}(v) \cup (x,0)$. 
\end{theorem}

\noindent Other relevant properties of the wavefront set are listed in the following theorem, \textit{cf.}, \cite[Thms. 8.2.12, 8.2.13, 8.2.14]{Hormander_1990} for a proof. 

\begin{theorem}
\label{Thm: properties of the wavefront set}
Let $\Omega \subset \mathbb{R}^d$ be an open subset. Then, 
    \begin{itemize}
        \item[1.] If $P$ is a pseudo-differential operator with smooth principal symbol and $u \in \mathcal{D}'(\Omega)$, 
        \begin{equation}
            \operatorname{\operatorname{WF}}(Pu) \subset \operatorname{\operatorname{WF}}(u) \subset \operatorname{\operatorname{WF}}(Pu) \cup \operatorname{Char}(P),
        \end{equation}
        where $\operatorname{Char}(P)$ is the characteristic set of $P$, \textit{i.e.},  
        \begin{equation*}
            \operatorname{Char}(P) \doteq \{(x, k) \in \mathring{T}^*\Omega \, | \, \sigma_p(x, k) = 0 \}, 
        \end{equation*}
        $\sigma_p(x, k)$ being the principal symbol of $P$.
    \item[2.] Let $\Omega_1 \subset \mathbb{R}^{d_1}$ be open, with $d_1$ not necessarily equal to $d$, let $\mathcal{K} \in \mathcal{D}'(\Omega \times \Omega_1)$ and $u \in \mathcal{E}'(\Omega)$. We set 
    \begin{equation*}
        \operatorname{WF}'_2(\mathcal{K}) \doteq \{(x_1, k_1) \in T^*\Omega_1 \, \vert \, \exists x \in \Omega, (x, 0, x_1, -k_1) \in \operatorname{WF}(\mathcal{K})\}. 
    \end{equation*}
    If $\operatorname{WF}'_2(\mathcal{K}) \cap \operatorname{WF}(u) = \emptyset$, then $\mathcal{K} \star u \in \mathcal{D}'(\Omega)$, where $(\mathcal{K} \star u) (f) \doteq \mathcal{K}(f \otimes u)$, for all $f \in \mathcal{D}(\Omega)$. In addition, 
    \begin{equation}
        \operatorname{WF}(\mathcal{K} \star u) \subset \operatorname{WF}_1(\mathcal{K}) \cup \operatorname{WF}'(\mathcal{K}) \circ \operatorname{WF}(u), 
    \end{equation}
    where we have set 
    \begin{flalign*}
        \operatorname{WF}_1(\mathcal{K}) &\doteq \{(x, k) \in \mathring{T}^* \Omega \, \vert \, \exists x_1 \in \Omega_1, (x, k, x_1, 0) \in \operatorname{WF}(\mathcal{K})\}, \\
        \operatorname{WF}'(\mathcal{K}) &\doteq \{ (x, k, x_1, k_1) \in \mathring{T}^*(\Omega \times \Omega_1) \, \vert \, (x, k, x_1, -k_1) \in \operatorname{WF}(\mathcal{K})\}, \\
        \operatorname{WF}'(\mathcal{K}) \circ \operatorname{WF}(u) &\doteq \{(x, k) \in \mathring{T}^* \Omega \, \vert \, \exists (x_1, k_1) \in \operatorname{WF}(u), (x, k, x_1, -k_1) \in \operatorname{WF}(\mathcal{K}) \}.
    \end{flalign*}
    We call $\operatorname{WF}'(\cdot)$ the \emph{twisted wavefront set}.
    \end{itemize}
\end{theorem}

\begin{remark}
\label{Rmk: property of WF set of homogeneous solutions}
Notice that item 1. in the above theorem implies that if $P$ is a differential operator and $u \in \mathcal{D}'(\Omega)$ solves $Pu = 0$ on $\Omega \subset \mathbb{R}^d$, then $\operatorname{\operatorname{WF}}(u) \subset \operatorname{Char}(P)$.
\end{remark}

\paragraph{Scalar distributions on manifolds.} Since the natural arena of quantum field theory are time-oriented Lorentzian manifolds, goal of this paragraph is to extend Definition \ref{Def: wavefront set} to the manifold setting.  Let $M$ be a smooth differentiable manifold of dimension $d\geq 1$, which is also second-countable and Hausdorff. Since distributions on $M$, in the sense of Definition~\ref{Def: scalar distribution on manifolds}, are described by compatible local representatives in coordinate charts, Theorem~\ref{Thm: wavefront set of pullback} ensures that the local wavefront sets transform consistently under changes of coordinates. This allows one to define the wavefront set of any $u\in\mathcal{D}'(M)$ as a well-defined conic subset of $\mathring{T}^*M$.

\begin{definition}
\label{Def: wavefront set of distributions on manifolds}
Let $u\in\mathcal{D}'(M)$ be a distribution on $M$ in the sense of Definition~\ref{Def: scalar distribution on manifolds}. For every local coordinate chart $(U,\phi)\in\mathfrak{U}$, let $u_\phi\in\mathcal{D}'(\phi(U))$
be the corresponding local representative. The \textbf{wavefront set} of $u$ is the conic subset of $T^*M\setminus{\boldsymbol{0}}$ defined by
\begin{equation*}
\operatorname{WF}(u)\cap T^*U \doteq
\phi^*\operatorname{WF}(u_\phi).
\end{equation*}
This definition is independent of the chosen coordinate chart, by the transformation law of the wavefront set under diffeomorphisms, \textit{cf.}, Theorem \ref{Thm: wavefront set of pullback}.
\end{definition}

\begin{remark}
Observe that, denoting by $\pi_{T^*M}: T^*M \to M$ the base projection of the bundle $T^*M$, it holds that $$(\pi_{T^*M})^* \operatorname{WF}(u) = \operatorname{singsupp}(u), \quad \text{for all}\, u \in \mathcal{D}'(M),$$ where $\operatorname{singsupp}(\cdot)$ is the singular support. In the manifold setting, the singular support is characterised in analogy to Definition \ref{Def: singular support} as the complement of the set of all points $p \in M$ for which there exists an open neighbourhood $U$ and a smooth top-form $\alpha_U \in \Omega^d(U)$ such that $$u(f) = \int_U f \cdot \alpha_U, \quad \text{for all} \, f \in \mathcal{D}(U).$$
\end{remark}

\begin{example}
\label{Ex: WFset of Dirac delta}
Let us consider the submanifold $\text{Diag}(M) \doteq \{(x,x) \, \vert \, x \in M\} \subset M \times M$, which defines the diagonal of $M \times M$. The wavefront set of the Dirac delta distribution $\delta_2$ on $\text{Diag}(M)$ is the set
\begin{equation}
    \label{Eq: WF set Dirac delta}
    \operatorname{WF}(\delta_2) \doteq \{ (x, k, x, -k) \in \mathring{T}^*(M \times M) \, \vert \, x \in M, k \in \mathring{T}^*M \}.
\end{equation}
\end{example}

\begin{remark}
   All the properties of the wavefront set listed above, including Theorems \ref{Thm: Hormander criterion} and \ref{Thm: properties of the wavefront set}, remain valid in the manifold setting. 
\end{remark}

We conclude this paragraph presenting an example of paramount relevance for the analysis of hyperbolic equations, see Section \ref{Sec: Dynamics and fundamental solutions for a real scalar field}.

\begin{example}
\label{Ex: WF set of propagators for KG}
Consider a real massive scalar field on a globally hyperbolic spacetime $(\mathcal{M},g)$ without boundary and let $P \doteq \Box_g + m^2$ be the associated Klein-Gordon operator, \textit{cf.}, Section \ref{Sec: Dynamics and fundamental solutions for a real scalar field}. In light of the analysis of Duistermaat and H\"ormander \cite{Duistermaat_1972}, one can single out four distinguished fundamental solutions of $P$, characterised by their microlocal singular structure:
\begin{itemize}
    \item[\ding{104}] the advanced $(+)$ and retarded $(-)$ fundamental solutions $G^\pm \in \mathcal{D}'(\mcM \times \mcM)$
    \begin{equation}
        \label{Eq: WF set of adv and ret propagators}
        \operatorname{WF}(G^\pm) = \{(x, k_x, y, k_y) \in \mathring{T}^*(\mcM \times \mcM) \, | \, (x, k_x) \sim_{\pm} (y, -k_y), \, k_x \ne 0\} \cup \operatorname{WF}(\delta_2), 
    \end{equation}
    where the symbol $\sim_{\pm}$ entails that $x \in J^+(y)$ and there exists a lightlike geodesic $\gamma$ connecting $x$ and $y$ such that $k_x$ is parallel and tangent to $\gamma$ at $x$ and $-k_y$ is the parallel transport from $x$ to $y$ along $\gamma$ of $k_x$. Here $\delta_2$ is the Dirac delta distribution on the diagonal of $\mcM \times \mcM$, see Equation \ref{Eq: WF set Dirac delta}. 
    \item[\ding{104}] the Feynman $(F)$ and Dyson $(\bar{F})$ propagators $G^{F \setminus \bar{F}} \in \mathcal{D}'(\mcM \times \mcM)$
     \begin{equation}
        \label{Eq: WF set of F and barF propagators}
        \operatorname{WF}(G^{F \setminus \bar{F}}) = \{(x, k_x, y, k_y) \in \mathring{T}^*(\mcM \times \mcM) \, | \, (x, k_x) \sim_{F \setminus \bar{F}} (y, -k_y), \, k_x \ne 0\} \cup \operatorname{WF}(\delta_2), 
    \end{equation}
    where the symbol $\sim_{F \setminus \bar{F}}$ implies that there exists a lightlike geodesic $\gamma$ connecting $x$ and $y$ such that $-k_y$ is the parallel transport of $k_x$ along $\gamma$.
\end{itemize}
In addition, denoting by $G \doteq G^- - G^+ \in \mathcal{D}'(\mathcal{M} \times \mathcal{M})$ the fundamental kernel associated to the causal propagator of the theory, it holds that 
\begin{equation}
\label{Eq: WF set causal propagator}
    \operatorname{\operatorname{WF}}(G) \doteq \left \{(x, k_x, y, k_y) \in \mathring{T}^*(\mathcal{M} \times \mathcal{M}) \, \vert \, (x,k_x) \sim (y,-k_y) \right\}, 
\end{equation}
where the symbol $\sim$ means that there exists a null geodesic $\gamma$ connecting $x$ and $y$ such that $k_x$ is parallel and tangent to $\gamma$ at $x$ and $-k_y$ is the parallel transport of $k_x$ along $\gamma$. The parametrices $H^\pm, H^F$ and $H^{\bar{F}}$ introduced in Section \ref{Sec: Dynamics and fundamental solutions for a real scalar field}, have the same wavefront set as the corresponding propagators, since they reproduce their singular structure modulo smooth remainders.
\end{example}

\paragraph{Distributions on vector bundles.}
The notions introduced in the previous paragraph extend naturally to distributions defined on a finite-rank vector bundle $E = E[M, \pi, V]$. Most notably, one can introduce counterparts of the singular support and the wavefront set adapted to this setting.
 
\begin{definition}
\label{Def: singular support of distributions on vector bundle}
Let $u \in \mathcal{D}'(M, E, W)$ as per Definition \ref{Def: distribution on vector bundles}. The \textbf{singular support} of $u$, denoted by $\operatorname{singsupp}(u)$, is the set of point $x \in M$ such that there is no neighbourhood $U$ of $x$ for which the restriction of $u$ to $U$ coincides with a smooth section. 
\end{definition}

\noindent As for scalar distributions, the singular support is a closed set and we have the inclusion $\operatorname{singsupp}(u) \subset \operatorname{supp}(u)$, where $\operatorname{supp}(u)$ is as per Definition \ref{Def: support of a distribution in E}. 

\begin{remark}
An equivalent definition of singular support of $u \in \mathcal{D}'(M, E, W)$ is the following. For $W$ a finite-dimensional vector space, $\text{dim} \, W \doteq N$, choose a basis $\{\mathfrak{e}_{\beta}\}_{\beta = 1}^N$, and write $$u = \sum_{\beta=1}^N u^\beta \mathfrak{e}_\beta, \quad u^\beta \in \mathcal{D}'(M, E) \, \text{for all} \, \beta \in \{1, \ldots, N\}.$$ Then,
\begin{equation}
\label{Eq: alternative def of singsupp}
    \operatorname{singsupp}(u) \doteq \bigcup_{\beta =1}^N \operatorname{singsupp}(u^\beta),
\end{equation}
and this definition is independent on the chosen basis of $W$. The singular support of $u^\beta \in \mathcal{D}'(M, E)$ in Equation \eqref{Eq: alternative def of singsupp} can be characterised as the complement of all points $p \in M$ for which there exist an open neighbourhood $U$ of $x$, a smooth section $X \in \Gamma^\infty(M, E^*)$ of the dual bundle $E^*$ and a smooth, top-form $\alpha_U \in \Omega^d(U)$ such that $$u^\beta(f) = \int_U X(f) \cdot \alpha_U, \quad \text{for all} \, f \in \mathcal{D}(U, E_U).$$ 
\end{remark}

\begin{definition}
\label{Def: WF vector valued distributions}
Let $u \in \mathcal{D}'(M, E, W)$ as per Definition \ref{Def: distribution on vector bundles}, where $E \equiv E[M, \pi, V]$ a finite-rank vector bundle over $M$ and $W$ is a finite-dimensional vector space over $\mathbb{K}$, $\text{dim}\, W \doteq N$. Let $U \subset M$ be an open set over which $E$ is trivial, and choose a local frame $\{e_i\}_{i=1}^n$ of $E$ on $U$, with dual frame $\{e^i\}_{i=1}^n$ of $E^*$. The restriction $u|_{U}$ determines for each $i \in \{1, \ldots, n\}$ a $W-$valued distribution $u_i \in \mathcal{D}'(U, W)$ defined by $u_i(f) \doteq u \vert_U (fe^i),$ for any $f \in \mathcal{D}(U)$. Equivalently, if $\{\mathfrak{e}^{\beta}\}_{\beta =1}^{N}$ is a basis of $W^*$, then $u_i^{\beta} \doteq \mathfrak{e}^{\beta} \circ u_i \in \mathcal{D}'(U)$. The \textbf{wavefront set} of $u$ on $U$ is defined by
\begin{equation}
    \label{Eq: WFset of distributions in E}
    \operatorname{WF}(u) \cap T^* U \doteq \bigcup_{i=1}^n \bigcup_{\beta =1}^N \mathrm{\operatorname{WF}}(u_i^{\beta}) \subset T^* U \setminus \{\boldsymbol{0}\}.
\end{equation}
This definition is independent of the choice of local trivialization and of the basis of $W^*$. Hence, Equation \eqref{Eq: WFset of distributions in E} identifies a global subset $\mathrm{\operatorname{WF}}(u) \subset T^*M \setminus \{\boldsymbol{0}\}$.
\end{definition}

\begin{remark}
Let us succinctly discuss two special cases of Definition \ref{Def: WF vector valued distributions}. 
\begin{itemize}
    \item[\ding{104}] For $W = \mathbb{K}$, each $u_i$ already identifies a scalar distribution in $\mathcal{D}'(U)$ and, hence, $$\operatorname{WF}(u) \cap T^*U \doteq \bigcup_{i=1}^n \operatorname{WF}(u_i).$$
    \item[\ding{104}] If $E = M \times \mathbb{K}$ is the trivial line bundle, then Equation \eqref{Eq: WFset of distributions in E} yields the unpolarized wavefront set for vector-valued distributions on $M$. Although this will not be needed in what follows, one may further refine the notion of wavefront set by introducing its polarized version, which records not only the singular covectors but also the corresponding directions in the target space $W$, see \cite{Dencker1982PolarizationSets}.
\end{itemize}
\end{remark}

The properties of the wavefront set recalled above in the scalar case remain valid, with the appropriate modifications, for distributions belonging to $\mathcal{D}'(M,E,W)$.

\subsection{Singular structure of distributions II: Scaling degree}

Although the wavefront set is essential for the identification of singularities in the distributional setting, it is not sufficiently refined for our purposes. For instance, the notion of wavefront set does not distinguish between the singular structure of the Dirac delta distribution on $\mathbb{R}$, \textit{cf.}, Example \ref{Ex: WFset of Dirac delta}, and the one induced by the continuous function $f(x) = |x|$, which, despite exhibiting different degrees of singular behaviour at the origin, have the same wavefront set. This motivates the introduction of a more refined and computationally effective tool: the \emph{Steinmann scaling degree}. The scaling degree of a distribution provides a powerful criterion for determining the existence of admissible extensions of singular distributions. The following exposition is mainly modelled on \cite{brunetti}, where Steinmann's results are recast in a language closer to the microlocal formalism.

As a preliminary step, let us discuss how to extend a distribution $u \in \mathcal{D}'(\mathbb{R}^d)$, $d \ge 1$, which is ill-defined at a point. Henceforth, fixed a point $y \in \mathbb{R}^d$ and a conic open subset $\Omega \subset \mathbb{R}^d$, we denote by $$\Omega_y \doteq \Omega + y \doteq \{x +y \, | \, x \in \Omega\}.$$ Furthermore, for all $f \in \mathcal{D}(\Omega)$ and for any $\lambda > 0$, we set $f^{\lambda}_{y} \doteq \lambda^{-d} f(\lambda^{-1} (x-y)) \in \mathcal{D}(\Omega_y)$.

\begin{definition}
\label{Def: scaling degree at a point}
Under the aforementioned assumptions, consider $u \in \mathcal{D}'(\Omega)$ and denote by $u^{\lambda}_y \in \mathcal{D}'(\Omega_y)$ the distribution defined by $u^{\lambda}_y(f) \doteq u(f^{\lambda}_y)$, for all $f \in \mathcal{D}(\Omega)$. The \textbf{scaling degree} of $u$ at $y$ is given by
\begin{equation}
   \operatorname{sd}_y(u) \doteq \inf \{ \omega \in \mathbb{R} \, \vert \, \lim_{\lambda \rightarrow 0^+} \lambda^{\omega} u^{\lambda}_y = 0 \}. 
\end{equation}
\end{definition}
\noindent Before discussing how this notion can be generalised to scalar distributions which are ill-defined on an embedded submanifold, let us present a notable example.

\begin{example}
    Consider the Dirac delta distribution on $\delta_y \in \mathcal{D}'(\mathbb{R}^d)$ centred at a point $y \in \mathbb{R}^d$. A straightforward application of Definition \ref{Def: scaling degree at a point} shows that $\delta^{\lambda}_y = \lambda^{-d} \delta_y$ and, hence, $\operatorname{sd}(\delta_{y}) = d$. 
\end{example}

\paragraph{Scalar distributions on manifolds.}
We can now extend Definition \ref{Def: scaling degree at a point} to the case in which a scalar distribution $u \in \mathcal{D}'(M)$ is ill-defined at an embedded submanifold. To this avail, we shall need some preliminary notions. 

\begin{definition}
\label{Def: admissible map}
Let $M$ be a smooth, $d-$dimensional manifold, $d \ge 1$, which is Hausdorff and second-countable. Let $N \subset M$ be an embedded submanifold and denote by $\iota: N \hookrightarrow M$ the embedding map. Consider a star-shaped neighbourhood $V$ of the zero section $Z(T_NM)$ of $T_N M \doteq \bigcup_{x \in N} T_x M$. We call \textbf{admissible} a map
    \begin{equation*}
        \alpha: V \rightarrow N \times M,
    \end{equation*}
    which is a diffeomorphism onto its range and satisfies the following properties: 
    \begin{itemize}
        \item[1.] If $x \in N$, $\alpha (x,0) = (x,x)$,
        \item[2.] $\alpha(TN \cap V) \subset N \times M$,
        \item[3.] $\alpha(x,v) \in \{x\} \times M, \, \text{for} \, x \in N$ and $v \in T_xM$, 
        \item[4.] writing $\alpha(x,v)=(x,\alpha_2(x,v))$, one has $d_v\alpha_2(x,0)=\operatorname{id}_{T_xM}.$
    \end{itemize}
    We shall denote the collection of admissible maps by $\mathcal{Z}$. 
\end{definition}

\noindent Henceforth, we shall adopt the following notation. Given $u\in\mathcal{D}'(M)$ and an admissible map $\alpha:V\to N\times M$, we define
\begin{equation*}
u^\alpha \doteq \alpha^*(\mathbf{1}\otimes u)\in\mathcal{D}'(V),
\end{equation*}
where $\mathbf{1}\otimes u\in\mathcal{D}'(N\times M)$ denotes the tensor product distribution, while $\boldsymbol{1}$ is the distribution generated by the constant function $1$. For any $\lambda\in (0,1]$, let
\begin{equation*}
\rho_\lambda:V\to V,
\qquad
\rho_\lambda(x,v)\doteq (x,\lambda v),
\end{equation*}
be the fibrewise dilation in $T_N M$. We then set
\begin{equation*}
u^\alpha_\lambda \doteq \rho_\lambda^*u^\alpha ,
\end{equation*}
or, equivalently, in local coordinates on the bundle $T_N M$, $u^\alpha_\lambda(x,v)=u^\alpha(x,\lambda v).$
Thus $u^\alpha_\lambda$ defines a distribution on $V$, or on any star-shaped neighbourhood of the zero section of $T_N M$ on which the dilation $\rho_\lambda$ is well-defined.

The following definition introduces an auxiliary construction needed to define the \emph{microlocal scaling degree} at a submanifold.

\begin{definition}
Let $M$ be a $d-$dimensional smooth manifold, $d\ge 1$, which is Hausdorff and second-countable, and let $N \xhookrightarrow[\iota]{} M$ be an embedded submanifold. We call \textbf{conormal bundle} to $N$ the set
    \begin{equation}
        \mathcal{N}^* N \doteq \{ (x, k) \in T^*M \, \vert \, x \in N, \langle k, v \rangle = 0, \, \text{for all} \, v \in T_x^{(M)} N\}, 
    \end{equation}
where $v \in T_x^{(M)}N$ if and only if $\exists \tilde{v} \in T_xN$ such that $\tilde{v} = d \iota(v)$. 
\end{definition}

\begin{definition}
\label{Def: Microlocal scaling degree}
    Let $\alpha \in \mathcal{Z}$ be an admissible map, see Definition \ref{Def: admissible map}. A distribution $u \in \mathcal{D}'(M)$ has a \textbf{microlocal scaling degree} $\mu \, \operatorname{sd}_N^{\Gamma_0} (u, \alpha)$ at a submanifold $N \xhookrightarrow[\iota]{} M$ with respect to the closed conic set $\Gamma_0 \subset \mathring{\mathcal{N}}^*N$ if the following two conditions are satisfied: 
    \begin{itemize}
        \item[1.] there exists $\Gamma \subset \mathring{T}^*(T_N M)$ such that $\operatorname{WF}(u^{\alpha}_{\lambda}) \subset \Gamma$ and $\Gamma \vert_{TN} \subset \alpha^* (Z(T^*N) \times \Gamma_0)$, 
        \item[2.] it holds that 
        \begin{equation}
            \mu \, \operatorname{sd}^{\Gamma_0}_N (u, \alpha) = \inf \{ \omega \in \mathbb{R} \, \vert \, \lim_{\lambda \rightarrow 0^+} \lambda^{\omega} u^{\alpha}_{\lambda} = 0 \}, 
        \end{equation}
        where the limit has to be understood in the H\"ormander topology of $\mathcal{D}'_\Gamma(V)$, see Section \ref{Sec: Singular structure of distributions I: Wavefront set}. 
    \end{itemize}
\end{definition}

\begin{remark}
Observe that the dilation $u_\lambda$ acts only in the directions transverse to the submanifold $N$. The microlocal scaling degree, hence, measures the strength of the singularity of $u$ as one approaches $N$, while the closed conic set $\Gamma_0\subset \mathring{\mathcal{N}}^*N$ records the conormal directions in which this singular behaviour is microlocally controlled. In particular, Definition \ref{Def: Microlocal scaling degree} refines the ordinary scaling degree, \textit{cf.}, Definition \ref{Def: scaling degree at a point}, by imposing uniform control of the wavefront set of the rescaled distributions with respect to the H\"ormander topology.
\end{remark}

\begin{definition}
In the same setting as Definition \ref{Def: Microlocal scaling degree}, assume that $u \in \mathcal{D}'(M \setminus N)$. Then, for every admissible map $\alpha \in \mathcal{Z}$, we set 
    \begin{equation}
        u^{\chi}_{\lambda} \doteq (\textbf{1} \otimes \chi) \circ \alpha \cdot u^{\alpha}_{\lambda} \in \mathcal{D}'(V),
    \end{equation}
 where $\chi \in C^{\infty}(M), \, \operatorname{supp}(\chi) \cap N = \emptyset$ and $V$ is a star-shaped neighbourhood of $Z(T_N M)$, while $\textbf{1}$ is the distribution generated by the constant function $1$. To such $u$ we can associate its \textbf{scaling degree at $N$} defined as follows:
    \begin{equation}
    \label{sdsub}
        \operatorname{sd}_N(u) \doteq \inf \{ \omega \in \mathbb{R} \, \vert \, \lim_{\lambda \rightarrow 0^+} \lambda^{\omega} u^{\chi}_{\lambda} = 0 \}. 
    \end{equation}
Equation \eqref{sdsub} is independent of the choice of the function $\chi$. 
\end{definition}

With these definitions at hand, we can now state a theorem providing a sufficient condition for the existence and uniqueness of extensions of a distribution, which is ill-defined at a submanifold, \textit{cf.} \cite[Thm. 6.9]{brunetti}. 

\begin{theorem}
\label{Thm: Degree of divergence}
Consider a smooth, $d-$dimensional manifold $M$ and an embedded submanifold $N$ and let $u_0 \in \mathcal{D}'(M \setminus N)$. Then, 
    \begin{itemize}
        \item[1.] if $\operatorname{sd}_N(u_0) < \mathrm{codim}(N)$, there exists a unique extension $u \in \mathcal{D}'(M)$ which preserves the scaling degree at $N$, \textit{i.e.},
        \begin{equation*}
            u \vert_{M \setminus N} = u_0, \quad \text{and} \quad \operatorname{sd}_N(u_0) = \operatorname{sd}_N(u).
        \end{equation*}
        \item[2.] if $ \mathrm{codim} (N)\le \operatorname{sd}_N(u_0) < \infty$, then there exists at least one $u \in \mathcal{D}'(M)$ such that 
        \begin{equation*}
            u \vert_{M \setminus N} = u_0, \quad \text{and} \quad \operatorname{sd}_N(u_0) = \operatorname{sd}_N(u).
        \end{equation*}
        In addition, the difference between any pair of extensions $u, u'$ reads
        \begin{equation*}
            u - u' = \sum_{j=0}^{\rho_N(u)} c_j \delta^{(j)}_N, \quad c_j \in C^{\infty}(N),
        \end{equation*}
        where $\rho_N(u) \doteq \lfloor \mathrm{codim}(N) - \operatorname{sd}_N(u) \rfloor $ is the \textbf{degree of divergence of $u$ at $N$}.  
    \end{itemize}
\end{theorem}

\begin{example}
\label{Ex: scaling degree of propagators}
Consider the Klein-Gordon operator $P \doteq \Box_g + m^2 + \xi \mathrm{R}$ on a $d-$dimensional globally hyperbolic spacetime $(\mcM, g)$, with $d \ge 1$. The advanced $(+)$ and retarded $(-)$ fundamental solutions of $P$, denoted by $G^\pm \in \mathcal{D}'(\mcM \times \mcM)$, are singular at the diagonal of $\mcM \times \mcM$, $$\textrm{Diag}(\mcM) \doteq \{(p,p) \, \vert \, p \in \mcM\}.$$ A direct computation based on the local expressions of these propagators shows that their scaling degree along the diagonal $\operatorname{Diag}(\mcM) \subset \mcM \times \mcM$ is equal to $d-2$ for $d \geq 2$, and to zero for $d=1$. This value is independent of the mass and curvature coupling, since these terms are of lower differential order and, therefore, they do not affect the leading short-distance singularity. Since $\textrm{Diag}(\mcM)$ is a submanifold of codimension $d$ in $\mcM \times \mcM$, the degree of divergence of the Klein-Gordon propagators considered above is $\rho_{\textrm{Diag}(\mcM)}(G^\pm)= 2 > 0$ for $d \ge 2$, while in the case $d=1$ one obtains $\rho_{\textrm{Diag}(\mcM)}(G^\pm)= 1 > 0$. The same degree of divergence is shared by the Feynman propagator $G^F$ and by the Hadamard parametrix $H$, see Example \ref{Ex: WF set of propagators for KG}. In particular, notice that the degree of divergence is positive for any $d \ge 1$. Hence the restriction of $G^\pm$, $G^F$, or $H$ to $\mcM \times \mcM \setminus \textrm{Diag}(\mcM)$ admits an extension to the whole of $\mcM \times \mcM$ preserving the scaling degree. In addition, according to Theorem \ref{Thm: Degree of divergence} this extension is unique. 
\end{example}

\paragraph{Distributions on vector bundles.} 
For completeness, we briefly mention how the previous definitions extend to the vector-bundle setting. 

Let $E = E[M, \pi, V]$ be a finite-rank vector bundle over a smooth, $d$-dimensional manifold $M$, $d\geq 1$, which is Hausdorff and second-countable. Let $W$ be a finite-dimensional vector space over the field $\mathbb{K}$, with either $\mathbb{K} = \mathbb{R}$ or $\mathbb{K} = \mathbb{C}$. Then, the notion of microlocal scaling degree generalizes in a natural way to distributions $u \in \mathcal{D}'(M, E, W)$, \textit{cf.}, Definition \ref{Def: distribution on vector bundles}. As a matter of fact, in the case of vector-valued distributions in $E$, Definition \ref{Def: Microlocal scaling degree} has to be understood componentwise: after choosing a local trivialization for $E$ and a basis of $W^*$, the corresponding scalar components of $u^\alpha_\lambda$ are required to satisfy the requirements in Definition \ref{Def: Microlocal scaling degree}, and the resulting value is the supremum of the microlocal scaling degrees of the components. This definition is independent of the chosen basis and local trivialization, see \textit{e.g.}, \cite[Sec. 2.4]{Sahlmann_Verch_2001}.

\section{An operatorial perspective on AQFT}
\label{App: Wick Polynomials}
\paragraph{Wick polynomials.} \label{Par: Wick polynomials} This paragraph comprises a brief and self-contained discussion of the operatorial construction of Wick polynomials for a real scalar field on a globally hyperbolic spacetime, henceforth denoted by $(\mcM, g)$, see Section \ref{Sec: Geometric preliminaries}. While the main body of this work adopts a functional formulation, \textit{cf.}, Section \ref{Sec: Deformation Quantization}, based on microcausal polynomial functionals and deformation of the pointwise product, it is useful to recall how Wick-ordered observables arise from the more traditional algebraic construction in terms of smeared field operators, see Definition \ref{Def: algebra of smeared fields}. This construction provides the operatorial counterpart of the functional Wick ordering used throughout the thesis. In particular, the dependence on the auxiliary Hadamard state, or equivalently on the chosen Hadamard parametrix, is only apparent. As clarified by Proposition \ref{Prop: Hollands and Wald 2001}, different choices of Hadamard states give rise to canonically isomorphic algebras, since the corresponding two-point functions differ by a smooth kernel. The presentation of this section follows mainly \cite{Brunetti_1996,HollandsWald2001}, with the functional interpretation compared with the treatment in \cite{Rejzner_2016}.

At the quantum level, products of smeared fields evaluated at the same spacetime point are in general singular and, hence, they require to be defined via a suitable subtraction procedure. For instance, for any but fixed quasi-free Hadamard state $\omega$ on the CCR algebra, the squared of the quantum field $\hat{\Phi}_\omega^2(f)$ reads \emph{formally} at the level of integral kernels
\begin{equation}
\label{Eq: square of the quantum field}
    \hat{\Phi}_\omega^2(f) \doteq \omega_2(f \delta_2) = \int_{\mcM^2} d\mu_x d\mu_y \, \omega_2(x,y) \delta(x,y) f(x), \quad \forall f \in C^\infty_0(\mcM), 
\end{equation}
where $\delta_2$ denotes the Dirac delta distribution supported on the diagonal of $\mcM \times \mcM$. From Equation \eqref{Eq: square of the quantum field}, it can be readily seen that, due to the singular structure of the two-point function in Equation \eqref{Eq: WF omega2}, the product $\omega_2 \delta_2$ is ill-defined, \textit{cf.} also Example \ref{Ex: WFset of Dirac delta}. Therefore, in the case of the squared quantum field, one can define its Wick- or normal-ordered counterpart to be 
\begin{equation}
    \label{Eq: Wick ordered square field}
    : \hat{\Phi}_\omega^2(f) : \doteq (\omega_2 - H) (f \delta_2) \doteq \int_{\mcM} d\mu_x \, W(x,x) f(x), \quad \forall f \in C^\infty_0(\mcM), 
\end{equation}
where $H$ and $W$ are as per Equation \eqref{Eq: local Hadamard two-point function}. Higher powers of the quantum fields, known as \emph{Wick monomials} $:\hat{\Phi}_\omega^n (f):$, $n \ge 1$, can be treated in a similar fashion by setting
\begin{equation}
    \label{Eq: Wick ordered monomials}
    :\hat{\Phi}_\omega^n (f): \doteq : \hat{\Phi}_\omega(x_1) \ldots \hat{\Phi}_\omega(x_n) (f(x_1) \delta_n):, \quad f \in C^\infty_0(\mcM), 
\end{equation}
where $\delta_n \in \mathcal{D}'(\mcM^n, \mathbb{C})$ is the Dirac delta distribution supported on the thin diagonal of $\mcM^n \doteq \underbrace{\mcM \times \ldots \mcM}_{n-\text{times}}$, while
\begin{flalign*}
    &:\hat{\Phi}_\omega(f_1) \ldots \hat{\Phi}_\omega(f_{n+1}) : \doteq \\ & :\hat{\Phi}_\omega(f_1) \ldots \hat{\Phi}_\omega(f_{n}) : \cdot :\hat{\Phi}_\omega(f_{n+1}): - \sum_{k=1}^n  :\hat{\Phi}_\omega(f_1) \ldots \widetilde{\hat{\Phi}_\omega(f_k)} \ldots \hat{\Phi}_\omega(f_{n}) : H(f_k, f_{n+1}), 
\end{flalign*}
for all $f_1, \ldots f_{n+1} \in C^\infty_0(\mcM)$. Here the symbol $\widetilde{(\cdot)}$ entails that the element beneath has been omitted from the sum. We stress that, since Equation~\eqref{Eq: Wick ordered monomials} involves the choice of a quasi-free Hadamard state $\omega$, it should be interpreted as yielding the expectation values of the Wick polynomials in the state $\omega$, rather than the Wick polynomial itself. 

\begin{remark}
\label{Rmk: dependence on zeta of Wick polynomials}
As mentioned in Remark~\ref{Rmk: critical dependence of H on zeta}, the Hadamard parametrix and, hence, the corresponding Hadamard two-point function, bears a critical dependence on the choice of a reference energy scale, which is inherited by Wick-ordered fields. In particular, for the squared quantum field, the corresponding Wick-ordered expression carries a regularization ambiguity proportional to the mass,
\textit{i.e.}, at the level of distributional kernels, one has that 
    \begin{equation*}
        :\hat{\Phi}^2_{\omega, \zeta} : (x) \doteq :\hat{\Phi}^2_{\omega, \zeta'} : (x)  + \alpha(\zeta, \zeta') m^2,
    \end{equation*}
    where $\alpha(\zeta, \zeta') \in \mathbb{R}$ is a constant depending on the reference energy scales $\zeta, \zeta' \in \mathbb{R}_+$. This feature exists on any globally hyperbolic spacetime, independently of the spacetime dimension, see \cite{Wald_1984}. 
\end{remark}

Equation \eqref{Eq: Wick ordered monomials} can be generalized to powers and products of derivatives of a quantum field, which enter the definition of interacting observables, such as the quantum stress energy tensor, see Chapter \ref{Chapter 4}. To this avail, we shall collect Wick powers in a suitable $*$-algebra, called the \emph{extended algebra of Wick polynomials}. To construct such algebra, we need the following preliminary ingredients: 
\begin{itemize}
    \item[\ding{104}] the space of all symmetric distributions on $\mcM^n$, \textit{i.e.}, 
    \begin{equation*}
    \mathcal{D}'_{\mathrm{sym}}(\mcM^n, \mathbb{C}) \subset \mathcal{D}'(\mcM^n, \mathbb{C}).
    \end{equation*}
    \item[\ding{104}] the space $\mathcal{E}'_{\mathrm{sym}, \Xi_n}(\mcM^n, \mathbb{C})$ of symmetric, compactly supported distributions such that for any $u \in \mathcal{E}'_{\mathrm{sym}, \Xi_n}(\mcM^n, \mathbb{C})$
    \begin{equation*}
        \operatorname{WF}(u) \subseteq \Xi_n, 
    \end{equation*}
    where $\Xi_n \subset \mathring{T}^*(\mcM^n)$ is as per Definition \ref{Def: microcausal, regular and local functional}, specialised to the present setting. 
    \item[\ding{104}] for any but fixed quasi-free Hadamard state $\omega^W$ on the Weyl algebra $\mathcal{W}_P(\mcM)$, the associated GNS triple $(\mathcal{D}_\omega, \pi_\omega, \Omega_\omega)$ with $\mathcal{D}_\omega \subset \mathcal{H}_\omega$ a dense subspace of the Hilbert space $\mathcal{H}_\omega$ with respect to the inner product induced by $\omega$. 
    \item[\ding{104}] for $n \ge 1$, the maps 
    \begin{flalign}
        \label{Eq: Wick quantum fields}
        \notag \widehat{W}_{\omega, n}: &\underbrace{C^\infty_0(\mcM) \otimes \ldots \otimes C^\infty_0(\mcM)}_{n-\mathrm{times}}  \to \mathcal{L}(\mathcal{H}_\omega) \\
    f_1 \otimes \ldots \otimes f_n &\mapsto \widehat{W}_{\omega, n}( f_1 \otimes \ldots \otimes f_n) \doteq : \hat{\Phi}_\omega (f_1) \ldots \hat{\Phi}_\omega (f_n):  .  
\end{flalign}
\end{itemize}

\noindent Notice that, for any $u \in \mathcal{E}'_{\mathrm{sym}, \Xi_n}(\mcM^n, \mathbb{C})$ and for any symmetric test function $\chi \in C^\infty_0(\mcM^n)$ with $\chi = 1$ in a neighbourhood of $\operatorname{supp}(u)$, the product 
\begin{equation}
    \label{Eq: W hat on u}
    \widehat{W}_{\omega, n}(u) \doteq (u \cdot \widehat{W}_{\omega, n})(\chi) \in \mathcal{L}(\mathcal{H}_\omega), 
\end{equation}
is well-defined on account of Theorem \ref{Thm: Hormander criterion}. 

\begin{remark}
\label{Rmk: correspondence W Phi}
Recalling the construction of a Wick ordered $n$-th power of the scalar field, we can establish the following correspondence: 
\begin{equation*}
    :\hat{\Phi}_\omega^n(f): \doteq \widehat{W}_{\omega, n}(f \delta_n), \quad \forall f \in C^\infty_0(\mcM),
\end{equation*}
where $\delta_n$ is the Dirac delta distribution supported on the thin diagonal of $\mcM^n$. 
\end{remark}

In order to equip the collection of operators $\widehat{W}_{\omega, n}(u)$ as in Equation~\eqref{Eq: W hat on u}, with a $*$-algebra structure, we first identify a suitable product which encodes both Wick's theorem and the fact that these operators act on a Hilbert space.
More precisely, as proven in \cite{HollandsWald2001}, one can conveniently set, for any $u \in \mathcal{E}'_{\mathrm{sym}, \Xi_n}(\mcM^n, \mathbb{C}), v \in \mathcal{E}'_{\mathrm{sym}, \Xi_m}(\mcM^m, \mathbb{C})$, 
\begin{equation}
    \label{Eq: product of the extended algebra of Wick polynomials}
    \widehat{W}_{\omega, n}(u) \widehat{W}_{\omega, n}(v) \doteq \sum_{k=0}^p \widehat{W}_{\omega, n+m -qk}(u \otimes_k v),
\end{equation}
with 
\begin{equation} 
\label{Eq: p}
p=
    \begin{cases}
        \frac{n+m}{2}, \quad \text{if} \, n+m \, \text{is even} \\
        \frac{n+m-1}{2}, \quad \text{if} \, n+m \, \text{is odd},
    \end{cases}
\end{equation}
while $(u \otimes_k v)$ reads at the level of integral kernels
\begin{flalign*}
    (u \otimes_k v)&(x_1, \ldots, x_{n+m-2k}) \doteq \mathbf{S} \frac{n! m!}{(n-k)!(m-k)! k!} \int_{\mcM^{2k}} u(y_1, \ldots, y_k, x_1, \ldots, x_{n-k}) \cdot \\ &\cdot v(y_{k+1}, \ldots, y_{2k}, x_{n-k+1}, \ldots, x_{n+m-2k}) \prod_{i=1}^k H(y_i, y_{k+i}) \, d\mu_{y_i} d\mu_{y_{k+1}}, 
\end{flalign*}
where $\mathbf{S}$ stands for the symmetrization in $x_1, \ldots x_{n+m-2k}$. 

\begin{definition}
    \label{Def: extended algebra of Wick polynomials}
With the notation introduced above, the \textbf{extended $*$-algebra of Wick polynomials}, denoted by $\mathcal{P}_\omega(\mcM)$, is the $*$-algebra of operators on $\mathcal{H}_\omega$ generated by $\widehat{W}_{\omega, 0} \doteq \mathbb{I}$ and, for all $n \ge 1$ and $u \in \mathcal{E}'_{\mathrm{sym}, \Xi_n}(\mcM^n, \mathbb{C})$, by $\widehat{W}_{\omega, n}(u)$ as in Equation \eqref{Eq: W hat on u}. The algebra product is defined by taking the linear extension to $\mathcal{P}_\omega(\mcM)$ of Equation \eqref{Eq: product of the extended algebra of Wick polynomials}, whereas the involution is fully determined by the relation $\widehat{W}_{\omega, n}(u)^* \doteq \widehat{W}_{\omega, n}(\overline{u})$, where the symbol $\overline{(\cdot)}$ denotes complex conjugation. 
\end{definition}

\noindent The extended algebra of Wick polynomials is precisely the operatorial counterpart of the algebra of microcausal polynomial functionals $\mathrm{Pol}(\mathcal M)$ endowed with the product $\star_H$ as per Definition \ref{Def: Local and Covariant algebra}.

\begin{remark}
If we consider the algebra of smeared fields $\mathcal{F}_P(\mcM)$ as per Definition \ref{Def: algebra of smeared fields}, its representation $\pi_\omega(\mathcal{F}_P(\mcM))$ yields a $*$-subalgebra of $\mathcal{P}_\omega(\mcM)$, whose generators are $$\widehat{W}_{\omega, 1}(f) \doteq : \hat{\Phi}_\omega (f):,$$ where we use the identification discussed in Remark \eqref{Rmk: correspondence W Phi}. 
\end{remark}

At this stage, it is natural to ask how different choices of Hadamard states on the CCR algebra affect the construction of Wick polynomials. To this end, we define the map $\alpha_{\omega \omega'}: \mathcal{P}_\omega(\mcM) \to \mathcal{P}_\omega(\mcM)$ by considering the linear extension of the action on the generators, \textit{i.e.}, 
\begin{equation}
    \label{Eq: alpha omega omega'} 
    \alpha_{\omega \omega'}(\widehat{W}_{\omega, 0}) = \widehat{W}_{\omega, 0}, \qquad  \alpha_{\omega \omega'}(\widehat{W}_{\omega, n}) = \sum_{k=0}^p \widehat{W}_{\omega', n -2k}(\langle \mathrm{d}^{\otimes k}, u \rangle), 
\end{equation}
where 
\begin{equation*}
    p = \begin{cases}
        \frac{n}{2}, \quad \text{for} \, n \, \text{even},\\ 
        \frac{n-1}{2} \quad \text{for} \, n \, \text{odd},
    \end{cases}
\end{equation*}
while $\mathrm{d} \doteq \omega_2 - \omega_2' \in C^\infty(\mcM^2) \hookrightarrow \mathcal{D}'(\mcM^2, \mathbb{C})$ is such that
\begin{flalign*}
    \langle \mathrm{d}^{\otimes k}, u \rangle (x_1, \ldots, x_{n-2k}) &\doteq \frac{n!}{(2k)! (n-2k)!} \int_{\mcM^{2k}} u(y_1, \ldots, y_{2k}, x_1, \ldots, x_{n-2k}) \cdot \\
    & \cdot \prod_{i=1}^k \mathrm{d} (y_{2i-1}, y_{2i}) \, d\mu_{y_{2i-1}} d\mu_{y_{2i}}. 
\end{flalign*}
The following proposition then settles this issue.

\begin{propd}
\label{Prop: Hollands and Wald 2001}
Let $\omega$ and $\omega'$ be two quasi-free Hadamard states on the Weyl algebra $\mathcal{W}_P(\mcM)$ and let $\mathcal{P}_\omega(\mcM)$ and $\mathcal{P}_{\omega'}(\mcM)$ be the associated extended algebras of Wick polynomials as per Definition \ref{Def: extended algebra of Wick polynomials}. Then, the map $\alpha_{\omega \omega'}: \mathcal{P}_\omega(\mcM) \to \mathcal{P}_{\omega'}(\mcM)$ in Equation \eqref{Eq: alpha omega omega'} is a $*$-isomorphism, see \cite[Lem. 2.1]{HollandsWald2001}.
\end{propd}

We can thus introduce an abstract version of Definition \ref{Def: extended algebra of Wick polynomials}, which is nothing but the operator-algebraic realization of Definition \ref{Def: Wick ordering}. 

\begin{definition}
    \label{Def: abstract algebra of Wick polynomials}
The \textbf{(abstract) $*$-algebra of Wick polynomials}, denoted by $\mathcal{P}(\mcM)$ is the unital, $*$-algebra generated by the identity $\mathbb{I}$ and by $\{W_n(u)\}_{n \in \mathbb{N}}$ for all $u \in \mathcal{E}'_{\mathrm{sym}, \Xi_n}(\mcM^n, \mathbb{C})$. The product and the $*$-operation are obtained by linear extension to $\mathcal{P}(\mcM)$ of the following relations: 
\begin{flalign}
    W_n(u) W_m(v) &= \sum_{k=0}^p W_{n+m-2k}(u \otimes_k v), \quad v \in \mathcal{E}'_{\mathrm{sym}, \Xi_m}(\mcM^m, \mathbb{C}) \\
    W_n(u)^* &= W_n(\overline{u}),
\end{flalign}
respectively, where $p$ is as per Equation \eqref{Eq: p}. 
\end{definition}

\begin{definition}
    \label{Def: concrete representation}
Fix a quasi-free Hadamard state $\omega$ on the CCR algebra $\mathcal{F}_P(\mcM)$ and consider the abstract $*$-algebra of Wick polynomials $\mathcal{P}(\mcM)$ as per previous definition. We call \textbf{concrete representation of $\mathcal{P}(\mcM)$} the $*$-isomorphism 
\begin{equation}
    \label{Eq: concrete representation}
    \alpha_\omega : \mathcal{P}(\mcM) \to \mathcal{P}_\omega(\mcM), \quad W_n(u) \mapsto \alpha_\omega(W_n(u)) \doteq \widehat{W}_{\omega, n}(u), 
\end{equation}
where $\widehat{W}_n(u)$ is as per Equation \eqref{Eq: W hat on u}. 
\end{definition}

\noindent As already observed for the functional-analytic formulation in Section \ref{Sec: Deformation Quantization}, the algebraic content of Wick polynomials is not tied to a distinguished choice of Hadamard state. Indeed, as a by-product of Proposition \ref{Prop: Hollands and Wald 2001}, different Hadamard states yield canonically isomorphic algebras of Wick polynomials. Furthermore, if $\omega$ is a quasi-free Hadamard state, the singular part of its two-point function $\omega_2$ is completely determined by the local Hadamard parametrix $H$, which depends only on the background geometry and on the differential operator ruling the dynamics. Hence the genuinely local and covariant input is encoded solely in the Hadamard parametrix. This motivates the following definition of the \emph{locally covariant algebra of Wick polynomials}, which, in the present operatorial setting, can be characterized as follows, see also Definition \ref{Def: Local and Covariant algebra}.

\begin{definition}
    \label{Def: local and covariant algebra of Wick polynomials}
Let $H$ be the Hadamard parametrix of a quasi-free Hadamard state as in Equation \eqref{Eq: local Hadamard parametrix}. We call \textbf{locally covariant $*$-algebra of Wick polynomials $\mathcal{P}_H(\mcM)$} the unital, $*$-algebra generated by $\mathbb{I}$ and $W_n(u)_H$ for all $n \in \mathbb{N}$ and $u \in \mathcal{E}'_{\mathrm{sym}, \Xi_n}(\mcM^n, \mathbb{C})$, where 
\begin{equation}
    W_n(u)_H \doteq \alpha_\omega^{-1} (\alpha_{H\omega} (\widehat{W}_{\omega, n}(u))), 
\end{equation}
with $\alpha_{H\omega}$ as per Equation \eqref{Eq: alpha omega omega'} with $\mathrm{d}(x,y) \doteq \omega_2(x,y) - H(x,y)$. 
\end{definition}

\noindent The abstract characterization of Wick ordering in Definition~\ref{Def: Wick ordering} can indeed be explicitly related to the construction of the locally covariant algebra of Wick polynomials $\mathcal{P}_H(\mcM)$. Given a kernel $u\in \mathcal{E}'_{\mathrm{sym},\Xi_n}(\mcM^n,\mathbb{C})$, consider the polynomial functional $A_u(\varphi)\doteq \langle u,\varphi^{\otimes n}\rangle$ for any $\varphi \in \mathcal{E}(\mcM)$. In view of Equation \eqref{Eq: Wick ordering}, note that $\alpha_H^{-1}$ subtracts from $A_u$ all self-contractions with respect to the Hadamard parametrix $H$, and therefore provides the abstract counterpart of normal ordering. Hence, the correspondence is given by the $*$-isomorphism
\begin{equation}
\mathcal{Q}_H:
(\mathrm{Pol}(\mcM),\star_H,*)
\longrightarrow
\mathcal{P}_H(\mcM),
\end{equation}
which identifies the abstract Wick-ordered functional $:A_u:_H \doteq \alpha_H^{-1}(A_u)$ with the corresponding operatorial Wick polynomial, namely
\begin{equation}
\mathcal{Q}_H(:A_u:_H)
= W_n(u)_H.
\end{equation}
Schematically, one may also write
\begin{equation*}
\mathcal{P}_H(\mcM)
\xleftrightarrow[\mathcal{Q}_H]{\simeq}
(\mathrm{Pol}(\mcM),\star_H,*),
\qquad
W_n(u)_H
\leftrightarrow
\, :A_u:_H.
\end{equation*}

\begin{remark}
In \cite[Sec. 4]{HollandsWald2001}, the renormalization freedom inherent in the construction of local and covariant Wick polynomials is formulated within a mathematically coherent axiomatic framework. More precisely, admissible prescriptions for Wick powers are required to satisfy a list of structural conditions, including local covariance, hermiticity when smeared with real-valued test functions, suitable commutation relations with the basic field, microlocal regularity, continuous and analytic dependence on the background geometry and on the parameters of the theory, and almost homogeneous scaling under rescalings of the metric. These axioms do not single out a unique prescription; rather, they characterize the remaining ambiguity as a finite renormalization freedom. In particular, two admissible definitions of Wick powers of the scalar field may differ only by local and covariant lower-order terms, \textit{cf.}, \cite[Thm. 5.1]{HollandsWald2001}. 
\end{remark}

\paragraph{Axiomatic construction of time-ordered products.} \label{Par: Axiomatic construction of time-ordered products}

As discussed in Section~\ref{Sec: Interacting Theories in pAQFT}, the perturbative treatment of interactions requires the definition of products of local interacting quantum fields at coinciding spacetime points. These products are singular and give rise to the ultraviolet problem. A mathematically rigorous way to address this issue is provided by \emph{causal perturbation theory}, originally developed by Epstein and Glaser in their seminal paper~\cite{EpsteinGlaser1973}. In this framework, the interaction Lagrangian is first multiplied by a smooth compactly supported cut-off, so that the interaction is switched on only in a bounded spacetime region. Interacting observables are then constructed perturbatively by means of local $S$-matrices and relative $S$-matrices. The removal of the cut-off, when meaningful, is formulated as an adiabatic limit, or, in the locally covariant setting, at the level of the local algebras of interacting observables.

The central analytic problem is the extension of distributions which are initially defined away from the thin diagonal in $\mcM^n$. In particular, the time-ordered products involve powers of Feynman propagators, whose extensions to coinciding points are not unique. As indicated by the scaling degree analysis in Example~\ref{Ex: scaling degree of propagators}, this non-uniqueness is precisely the renormalization freedom. Hence one has to impose additional physical and structural requirements in order to select admissible extensions.

This leads to the axiomatic formulation of time-ordered products. In the spirit of the axioms introduced by Hollands and Wald for local and covariant Wick polynomials in~\cite{HollandsWald2001, HollandsWald2002}, one requires time-ordered products to satisfy suitable conditions, listed in the following. These axioms characterize the allowed renormalization prescriptions and make the remaining freedom explicit in terms of local and covariant counterterms.

Henceforth, let us consider the abstract algebra of Wick polynomials $\mathcal{P}(\mcM)$ as per Definition \ref{Def: abstract algebra of Wick polynomials} and introduce the \textbf{(abstract) time-ordered product}
\begin{equation}
\label{Eq: abstract time-ordered product}
T \doteq \{T_n\}_{n \geq 1},
\qquad
T_n: \mathcal{P}(\mcM)^{\otimes n} \longrightarrow \mathcal{P}(\mcM),
\end{equation}
where $T_n$ is the multilinear map assigning to $n$ Wick-polynomial observables their renormalized time-ordered product. In particular, for $A_1,\ldots,A_n \in \mathcal{P}(\mcM)$, one has
\begin{equation*}
T_n(A_1,\ldots,A_n) \in \mathcal{P}(\mcM).
\end{equation*}
Then, the following axioms are fulfilled: 

\begin{itemize}
   \item[T1. ] \textbf{Locality and covariance}. Let $\iota:\mcN \to \mcM$ be a causality-preserving isometric embedding of a globally hyperbolic spacetime $(\mcN,g')$ into another globally hyperbolic spacetime $(\mcM,g)$, with $g' \doteq \iota^* g$. Then $\iota$ induces an injective $*$-homomorphism
\begin{equation*}
\alpha_\iota:\mathcal{P}(\mcN) \longrightarrow \mathcal{P}(\mcM),
\end{equation*}
which is completely determined by its action on the generators, namely
\begin{equation*}
\alpha_\iota\bigl(W_n(u)\bigr) \doteq W_n(\iota_*u),
\end{equation*}
for all $u \in \mathcal{E}'_{\mathrm{sym},\Xi_n}(\mcN^n,\mathbb{C}).$
The locality and covariance axiom requires that the time-ordered products intertwine this embedding. More precisely, for every collection of Wick monomials $:\Phi_1: (f_1),\ldots,:\Phi_n:(f_n)$ and test functions $f_1,\ldots,f_n \in C^\infty_0(\mcN)$, one has
\begin{equation*}
    \alpha_\iota (T^\mcN_n (:\Phi_1: (f_1)\ldots:\Phi_n:(f_n))) = T^\mcM_n(:\Phi_1: (\iota_*f_1)\ldots:\Phi_n:(\iota_*f_n)),
\end{equation*}
see Equation \eqref{Eq: abstract time-ordered product}. Thus, the time-ordered products are constructed locally and covariantly from the spacetime geometry, and do not depend on auxiliary global choices such as a preferred state or a preferred coordinate system.
\item[T2. ] \textbf{Scaling}. Under a rescaling of the spacetime metric $g \to \lambda^{-2}g$, the time-ordered product scales \textit{almost homogeneously}. More precisely, let $\Phi$ be a local and covariant field in $n$ variables, \textit{e.g.}, the time-ordered product of $n$ Wick monomials, $\Phi = :\Phi^{k_1}:(x_1) \ldots :\Phi^{k_n}:(x_n)$. Denote by $S_\lambda \Phi[g] \doteq \lambda^{-4n} \mathfrak{i}_\lambda \Phi[\lambda^{-2}g]$ the rescaled local and covariant counterpart, where $\mathfrak{i}_\lambda: \mathcal{W}(\mcM, \lambda^{-2} g) \to \mathcal{W}(\mcM, g)$ is the canonical isomorphism of Weyl algebras. We define by
\begin{equation*}
    d_\Phi \doteq \inf \{ s \in \mathbb{R} \, \vert \, \lim_{\lambda \to 0^+} \lambda^{-s} S_\lambda \Phi = 0\}, 
\end{equation*} 
the scaling dimension of $\Phi$ and we require that 
\begin{flalign*}
    \lambda^{-d_T} S_\lambda (T(:\Phi^{k_1}: (x_1)\ldots:\Phi^{k_n}:(x_n))) &= T(:\Phi^{k_1}: (x_1)\ldots:\Phi^{k_n}:(x_n)) \\ &+ \sum_{j=1}^N \ln^j \lambda \Psi_j(:\Phi^{k_1}: (x_1)\ldots:\Phi^{k_n}:(x_n)),
\end{flalign*}
where $N \ge 1$ is some natural number, while $d_T \doteq \sum_{i=1}^n k_i$ is the scaling dimension of the local and covariant fields $\Psi_j$. 
\item[T3. ] \textbf{Microlocal spectrum condition}. Consider a quasi-free Hadamard state $\omega$ as per Definition \ref{Def: Hadamard 2-pt} and let us denote by 
\begin{equation*}
    \omega_n (x_1, \ldots, x_m) \doteq \alpha_\omega \left(T\left(\prod_{i=1}^n :\Phi^{k_i}: (x_i) \right)\right).
\end{equation*}
It holds that $ \operatorname{WF}(\omega_n) \subset \mathcal{C}_T(\mcM, g)$, with 
\begin{flalign}
\label{Eq: Ct}
\notag
    \mathcal{C}_T(\mcM, g) &\doteq \bigg\{ (x_1, k_1, \ldots, x_n, k_n) \in \mathring{T}^*(\mcM^n) \ |\, \exists \, \text{a decorated embedded graph} \, G(p) \\ & 
    \text{with vertices} \, x_1, \ldots, x_n \, \text{s.t.} \, k_i = \sum_{e: s(e) = i} p_e - \sum_{e: t(e) = i} p_e \text{for all} \, i \in \{1, \ldots, n\} \bigg\}, 
\end{flalign}
where an \emph{decorated embedded graph} is an embedded graph $G(p) \subset \mcM$ with vertices $x_1, \ldots, x_n$ and edges $e$ which are oriented null-geodesics and connect pair of vertices $x_i, x_j$ with $i < j$. We call $i = s(e)$ the source and $j = t(e)$ the target of the edge $e$. Moreover, each of such null geodesics is equipped
with a cotangent vector $p_e$, that is coparallel to $e$ and such that $p_e$ is future (\textit{resp}. past) pointing if $x_{t(e)} \in J^\pm(x_{s(e)})$, respectively, see also \cite[Ax. T3]{HollandsWald2002}.
\item[T4. ] \textbf{Smoothness}. Let $\{g^{(s)}\}_{s \in \mathbb{R}}$, be a smooth, one-parameter family of metrics such that $g^{(0)} = g$. Consider a real scalar field on $(\mcM, g^{(s)})$ whose dynamics is governed by the operator $P_s \doteq \Box_{g^{(s)}} + m^2$, with the sign convention illustrated in Equation \eqref{Eq: KG equation} and denote by $T^{(s)}$ the corresponding one-parameter family of time-ordered products. Then, for every quasi-free Hadamard state $\omega^{(s)}$,
\begin{equation*}
    \omega_n^{(s)} (x_1, \ldots, x_n) \doteq \alpha_{\omega^{(s)}} (T^{(s)}(:\Phi^{k_1}:(x_1) \ldots :\Phi^{k_n}:(x_n))), \, \, n \ge 1
\end{equation*}
has a smooth dependence on $s$ with respect to $C_T^{(s)}$, \textit{i.e.}, the counterpart of Equation \eqref{Eq: Ct} for $g = g^{(s)}$. More precisely, for all $n \ge 1$, it holds that
\begin{flalign*}
    \operatorname{WF}(\omega_n^{(s)}) \subset \bigg\{(s, \rho; x_1, k_1, \ldots, x_n, k_n) \in \mathring{T}^*(\mathbb{R} \times \mcM^n) \, | \, ( x_1, k_1, \ldots, x_n, k_n) \in \mathcal{C}_T^{(s)} \bigg\}.
\end{flalign*}
\item[T5. ] \textbf{Analyticity}. Let $\{g^{(s)}\}_{s \in \mathbb{R}}$, be a one-parameter family of metrics, depending analytically on $s \in \mathbb{R}$, such that $g^{(0)} = g$. Then, Axiom T4 holds true by replacing the smooth wavefront set with the analytic wavefront set. In other words, this entails that, for an analytic family of states, the expectation value of the time ordered products varies analytically.
\item[T6. ] \textbf{Symmetry}. The maps $T_n$ in Equation \eqref{Eq: abstract time-ordered product} are symmetric, namely, for every permutation $\pi\in S_n$ and every $A_1,\ldots,A_n\in\mathcal P(\mcM)$, one has
\begin{equation*}
    T_n(A_1, \ldots, A_n) = T_n (A_{\pi(1)}, \ldots, A_{\pi(n)}).
\end{equation*}
\item[T7. ] \textbf{Unitarity}. Consider a quasi-free Hadamard state $\omega$. Regarding $T$ as an operator on the GNS Hilbert space $\mathcal{H}_\omega$, one has that $T^* = \overline{T}$, where $\overline{T}$ is the \emph{anti-time ordered product}. The operator $\overline{T}$ is completely characterized by its action on a a collection of integral kernels of Wick polynomials $\{:\Phi^{k_i}:(x)\}_{i=1, \ldots, n}$, namely, 
\begin{flalign}
    \label{Eq: anti-time ordered product}
    \notag &\overline{T}(:\Phi^{k_1}: (x_1)\ldots:\Phi^{k_n}:(x_n)) \doteq \\ &= \sum_{I_1 \sqcup \ldots \sqcup I_j = \{1, \ldots, n\}} (-1)^{n+j} T\left( \prod_{i_1 \in I_1} :\Phi^{k_1}:(x_{i_1}) \right) \ldots T\left(\prod_{i_j \in I_j} :\Phi^{k_j}:(x_{i_j} )\right), 
\end{flalign}
where $I_1, \ldots, I_j$ correspond to all partitions of $\{1, \ldots n\}$ into $j$ disjoint subsets. 
\item[T8. ] \textbf{Causal Factorization}. For a single factor, we require that
\begin{equation*}
    T(:\Phi^{k_i}:(x)) = :\Phi^{k_i}:(x), \, \, \forall k_i \in \mathbb{N}, i \in \{1, \ldots, n\}.
\end{equation*}
For more than one factor, the time ordered product is required to satisfy the
following causal factorization rule, for $(x_1, \ldots, x_n) \in \mcM^n$, 
\begin{equation*}
    T\left( :\Phi^{k_1}:(x_1) \ldots :\Phi^{k_n}:(x_n)\right) = T \left( \prod_{i \in I} :\Phi^{k_i}:(x_i) \right) T\left( \prod_{j \in I^c} :\Phi^{k_j}:(x_j)\right),
\end{equation*}
where $I$ and $I^c$ are a partition of $\{1, \ldots, n\}$ into two non-empty disjoint subsets, such that $x_i \notin J^-(x_j)$ for all $i \in I$ and $j \in I^c$. 
\item[T9. ] \textbf{Commutator}. Let $\{:\Phi^{k_i}:(x)\}_{i=1, \ldots, n}$ be a family of (integral kernels) of Wick polynomials and set $\Phi(y) \doteq :\Phi:(y)$. Then, the commutator of a time ordered product of Wick polynomials with a free field $\Phi$ with respect to the product in $\mathcal{P}(\mcM)$ is specified by 
\begin{flalign*}
   & [T(:\Phi^{k_1}:(x_1) \ldots :\Phi^{k_n}:(x_n)), \Phi(y)] = \\ &= i \sum_{j=1}^n k_j G(x_j, y) T(:\Phi^{k_1}:(x_1) \ldots :\Phi^{k_{j} -1}:(x_j) \ldots :\Phi^{k_{n}}:(x_n)), 
\end{flalign*}
where $G(x_j, y)$ is the integral kernel of the causal propagator of $P$.  
\end{itemize}

\begin{remark}
In agreement with the discussion in Section \ref{Sec: Interacting Theories in pAQFT}, the anti-time-ordered product of Axiom T7 is implemented by contractions with the anti-Feynman, or Dyson, propagator.
\end{remark}

The axioms above are stated for products of Wick polynomials only. However, as pointed out in Chapter \ref{Chapter 4}, Wick polynomials involving derivatives of the field play a crucial r\^ole in the definition of physically relevant observables, such as the stress-energy tensor. It is therefore necessary to extend the definition of time-ordered products to this larger class of observables. Such an extension was developed in \cite{HollandsWald2005}; for completeness, we recall the corresponding additional axiom below.

\begin{itemize}
    \item[T10. ] \textbf{Leibnitz rule / Master Ward Identity}. Let $\{:\Phi^{k_i}:(x)\}_{i=1, \ldots, n}$ be a family of (integral kernels) of Wick polynomials and set $\Phi(y) \doteq :\Phi:(y)$. Then, 
    \begin{equation*}
        \partial_\mu^{(y)} T \left( \Phi(y) :\Phi^{k_1}:(x_1) \ldots :\Phi^{k_n}:(x_n) \right) = T \left(\partial_\mu^{(y)} \Phi(y) :\Phi^{k_1}:(x_1) \ldots :\Phi^{k_n}:(x_n) \right),
    \end{equation*}
where the superscript $(y)$ on the partial derivative implies that it is acting in the $y$-variable, see also \cite{Decanini:2005eg}. 
\end{itemize}

\begin{remark}
\label{Rmk: principle of perturbative agreement}
In \cite{HollandsWald2005}, a further axiom is formulated, known as the \emph{principle of perturbative agreement} (PPA). Heuristically, this principle states that, in an interacting theory, a quadratic contribution to the Lagrangian may be treated either as part of the free Lagrangian or as part of the interaction. In the former case, this contribution modifies the free dynamics and hence the associated propagators and quantum states, whilst in the latter case, it enters perturbatively through the S-matrix. The principle of perturbative agreement requires these two descriptions to be equivalent, see also \cite{DragoHackPinamonti2017} for a generalised version.
\end{remark}

\section{Basics of \textit{b}-calculus}
\label{Sec: GBB}

For the sake of completeness, this appendix recalls some basic notions from $b$-calculus, with particular emphasis on the geometric and analytic structures that arise naturally on manifolds with boundary. These tools provide a convenient framework for treating differential and pseudodifferential operators whose behaviour is adapted to the boundary geometry. In the present thesis, however, the main analysis is carried out under a no-glancing hypothesis, which allows one to avoid the full use of $b$-microlocal techniques. The material collected here is therefore intended primarily as background and as a point of reference for possible extensions beyond the no-glancing regime, see, for instance, \cite{Melrose_1978, Melrose_1982, GMP}.

Henceforth, we shall work on a globally hyperbolic spacetime $(\mcM,g)$, $\text{dim} \,\mcM = d \ge 2$, with a timelike boundary. Furthermore, we assume that the reader is already familiar with $b$-geometry techniques, see \cite{Melrose_1993} for a detailed account. In the same spirit of \cite{GMP}, we will content ourselves with setting the basic notations and conventions. 

Under the aforementioned assumptions, setting $\mathring{\mcM}\doteq\mcM\setminus\partial\mcM$, let us denote by ${}^bT\mcM$ the {\em $b$-tangent bundle}, that is, the vector bundle whose smooth sections are the vector fields tangent to $\partial\mcM$. Its fibres are given by
$$
{}^bT_p\mcM=
\left\{
\begin{array}{ll}
	T_p\mcM, & p\in \mathring{\mcM},\\[0.3em]
	\Gamma({}^bT\mcM)/\mathcal I_p\,\Gamma({}^bT\mcM), & p\in \partial\mcM,
\end{array}
\right.
$$
where $\mathcal I_p=\{f\in C^\infty(\mcM)\, | \, f(p)=0\}$ is the ideal of smooth functions vanishing at $p$. Equivalently, if $p\in\partial\mcM$ and $(z,x^1,\dots,x^{d-1})$ are local coordinates near $p$, then ${}^bT_p\mcM$ is locally generated by the classes of
$$
z\partial_z,\ \partial_{x^1},\dots,\partial_{x^{d-1}}.
$$
Here $z:\mcM\to\mathbb R$ is a boundary defining function, \emph{i.e.}, locally $\partial\mcM \equiv \{z=0\}$ and $dz\neq 0$ on $\partial\mcM$.
By duality, one also introduces the {\em $b$-cotangent bundle} ${}^bT^*\mcM$, whose fibres are
$$
{}^bT_p^*\mcM=
\left\{
\begin{array}{ll}
	T_p^*\mcM, & p\in \mathring{\mcM},\\[0.3em]
	\bigl(\Gamma({}^bT\mcM)/\mathcal I_p\,\Gamma({}^bT\mcM)\bigr)^*, & p\in \partial\mcM.
\end{array}
\right.
$$
Equivalently, near a boundary point $p\in\partial\mcM$, ${}^bT_p^*\mcM$ is locally generated by the classes of
$$
\frac{dz}{z},\ dx^1,\dots,dx^{d-1}.
$$
For later convenience, in any but fixed chart $U$ of $\mcM$ centred at a point $p\in\partial\mcM$, we will denote by $\{(z,x^i,\xi,\eta_i)\}_{i=1}^{d-1}$ and by $\{(z,x^i,\zeta,\eta_i)\}_{i=1}^{d-1}$, with $d-1=\dim\partial\mcM$, local coordinates respectively of $T^*\mcM|_U$ and of ${}^bT^*\mcM|_U$. Since $(\mcM,g)$ is globally hyperbolic as per Definition \ref{Def: globally hyperbolic manifold}, we can identify implicitly $x^{d-1}\equiv t$, where $t$ is the distinguished time direction on $\mcM$, {\it cf.} Equation \eqref{Eq: line element psi*g}. Note that there exists also a natural projection map 
\begin{equation}
    \label{Eq: projection map}
    \pi:T^*\mcM\to{}^b T^*\mcM,\quad (z,x_i,\xi,\eta_i)\mapsto \pi(z,x_i,\xi,\eta_i)=(z,x_i,z\xi,\eta_i),
\end{equation}
which, however, fails to be injective. The projection map $\pi$ allows for the construction of a key geometric structure, \emph{i.e.}, the {\em compressed $b$-cotangent bundle} 
\begin{equation}\label{Eq: Compressed b-cotangent bundle}
	{}^b\dot{T}^*\mcM\doteq\pi[T^*\mcM],
\end{equation}
which is a vector sub-bundle of ${}^bT^*\mcM$, such that, for any $p\in\mathring{\mcM}$, ${}^b\dot{T}^*_p\mcM\equiv T^*_p\mcM$. In addition, we define the {\em b-cosphere bundle} as the quotient manifold obtained via the action of the dilation group on ${}^bT^*\mcM\setminus\{0\}$, that is
\begin{equation}\label{Eq: cosphere bundle}
	{}^bS^*\mcM\doteq\bigslant{{}^bT^*\mcM\setminus\{0\}}{\mathbb{R}^+}.
\end{equation}
Observe that, taking any local chart $U\subset\mcM$ such that $U\cap\partial\mcM\neq\emptyset$ and the associated local coordinates $\{(z,x_i,\zeta,\eta_i)\}_{i=1}^{d-1}$, with $d-1=\dim\partial\mcM$, on ${}^bT^*_U \mcM\doteq{}^bT^*\mcM|_U$, it is possible to devise a natural counterpart on ${}^bS^*\mcM \vert_{U}$, namely, $\{(z,x_i,\widehat{\zeta},\widehat{\eta}_i)\}_{i=1}^{d-1}$ where $\widehat{\zeta}=\frac{\zeta}{|\eta_{d-1}|}$ and $\widehat{\eta_i}=\frac{\eta_i}{|\eta_{d-1}|}$, $i=1,..., d-1$, provided $\eta_{d-1}\neq 0$.

If we confine our attention to the Klein-Gordon operator $P$ as per Equation \eqref{Eq: KG equation}, whose principal symbol reads $\widehat{p}\doteq\widehat{g}(X,X)$, where $X\in\Gamma(T^*\mcM)$, the associated {\em characteristic set} is of the form
\begin{equation}\label{Eq: characteristic set}
	\mathcal{N}=\left\{(q,k_q)\in T^*\mcM\setminus\{0\}\;|\; \widehat{g}^{ij}(k_q)_i (k_q)_j=0\right\},
\end{equation}
whilst we define the {\em compressed characteristic set} as 
\begin{equation}\label{Eq: compressed characteristic set}
	\dot{\mathcal{N}}=\pi[\mathcal{N}]\subset{}^b\dot{T}^*\mcM,
\end{equation}
$\pi$ being the projection map in Equation \eqref{Eq: projection map}. $\dot{\mathcal{N}}$ can be equipped with the subspace topology inherited from the compressed b-cotangent bundle ${}^b\dot{T}^*\mcM$. In addition, it is convenient to identify the following three conic subsets of ${}^b\dot{T}^*\mcM$:

\vskip.2cm

\begin{itemize}
\item[\ding{104}] The {\em elliptic} region consists of those compressed covectors $q\in{}^b\dot{T}^*\mcM\setminus\{0\}$ such that no characteristic covector projects to $q$. Equivalently,
\begin{equation}\label{Eq:elliptic-region}
\mathcal{E}(\mcM)
=\left\{
q\in{}^b\dot{T}^*\mcM\setminus\{0\} \, | \, 
\pi^{-1}(q)\cap\mathcal{N}=\emptyset
\right\}.
\end{equation}
In local coordinates $(z,x)$ near the boundary, with $z$ a boundary defining function and dual variables $(\xi,\eta)$, this means that the equation
$$
\hat{p}(0,y,\xi,\eta)=0
$$
has no real solution in the normal covariable $\xi$.
Microlocally, no real characteristic curve reaches the boundary over such a point. Thus the operator is elliptic in the normal direction, and the usual elliptic regularity mechanisms apply. In particular, singularities cannot propagate to or from the boundary through elliptic points.

\vskip.2cm

\item[\ding{104}] The {\em glancing} region is the intermediate regime in which a compressed covector has precisely one characteristic preimage. Equivalently,
\begin{equation}\label{Eq:glancing-region}
	\mathcal{G}(\mcM)
	=
	\{
	q\in{}^b\dot{T}^*\mcM\setminus\{0\}
	\;:\;
	\mathrm{Card}\bigl(\pi^{-1}(q)\cap\mathcal{N}\bigr)=1
	\},
\end{equation}
where $\mathrm{Card}(\cdot)$ denotes the cardinality of the set within brackets. In local coordinates, this corresponds to the case in which the equation
$$
\hat{p}(0,y,\xi,\eta)=0
$$
has a multiple real root in $\xi$. Equivalently, the Hamilton vector field associated with the principal symbol $\hat{p}$ is tangent to the boundary at the corresponding characteristic covector. Thus the bicharacteristic does not meet the boundary transversally, but rather touches it to first order. This is precisely the regime in which the standard transversal reflection picture breaks down. Glancing points are therefore technically more delicate to handle: singularities may propagate along the boundary, and their analysis typically requires $b$-calculus techniques.  

\vskip.2cm

\item[\ding{104}] The {\em hyperbolic} region consists of those compressed covectors with two distinct characteristic preimages, namely, 
\begin{equation}\label{Eq:hyperbolic-region}
	\mathcal{H}(\mcM)
	=
	\{
	q\in{}^b\dot{T}^*\mcM\setminus\{0\}
\, | \, 
	\mathrm{Card}\bigl(\pi^{-1}(q)\cap\mathcal{N}\bigr)=2
	\}.
\end{equation}
In local coordinates, this is tantamount to saying that the equation
$$
\hat{p}(0,y,\xi,\eta)=0
$$
has two distinct real roots in the normal covariable $\xi$. In this case, the corresponding bicharacteristics meet the boundary transversally. For second-order wave-type operators, the two real roots correspond to incoming and outgoing characteristic directions. The chosen boundary condition then determines how incoming and outgoing singularities are related. From the microlocal point of view, this is the region in which propagation of singularities can be described by reflection of bicharacteristics at the boundary, as clarified by Remark \ref{Rmk: GBB}.
\end{itemize}

A related concept is the following: 

\begin{definition}\label{Def: generalized broken bicharacteristics}
Let $I \subset \mathbb{R}$, we say that a continuous map $\gamma : I \rightarrow \dot{\mathcal{N}}$ is a {\bf generalized broken bicharacteristic} (GBB) if, for any $s_0 \in I$, the following conditions hold true:
	\begin{itemize}
		\item[a)] Denoting by $\pi:T^*\mcM\to{}^bT^*\mcM$ the projection map onto the b-cotangent bundle as per Equation \eqref{Eq: projection map}, if $q_0 = \gamma(s_0) \in \mathcal{G}(\mcM)$, then for every $\omega\in C^\infty({}^bT^*M)$, 
		\begin{equation}
			\left.\frac{d}{ds}\right|_{s=s_0}(\omega \circ \gamma) = \{ \widehat{p},\pi^* \omega \}(\eta_0),
		\end{equation}
		where $\eta_0 \in \mathcal{N}$ is the unique point for which $\pi(\eta_0)=q_0$, while $\{,\}$ are the Poisson brackets on $T^*\mcM$.
		\item[b)] If $q_0 = \gamma(s_0)$ lies in $ \mathcal{H}(\mcM)$, then $\exists \varepsilon > 0$ such that $z(\gamma(s))\neq 0$, whenever $0 < |s-s_0| < \varepsilon $,  where $z$ is the underlying local boundary function.
	\end{itemize}
\end{definition}

\begin{remark}
\label{Rmk: GBB}
Condition $(a)$ states that, away from boundary interactions, GBBs coincide with the integral curves of the Hamilton vector field of $\hat{p}$. Condition $(b)$ encodes the behaviour at the boundary: at hyperbolic points, a GBB undergoes instantaneous reflection, passing from the incoming to the outgoing characteristic direction over the same compressed covector. Hence, in the hyperbolic region, the curve does not propagate along the boundary. Such boundary propagation can occur only at glancing points, where the Hamilton vector field is tangent to the boundary.  
\end{remark}

\section{Boundary triples and fundamental solutions on spacetimes with timelike boundary}
\label{App: Boundary triples}

This appendix provides a concise overview of the framework of boundary triples, following mainly \cite[Sec. 1--3]{Dappiaggi-Drago_2019}, see also \cite{Grubb1968}. Boundary triples provide an effective tool to characterize self-adjoint extensions of elliptic operators on Riemannian manifolds with boundary. In this approach, the possible self-adjoint realizations of a given symmetric operator are encoded in terms of boundary operators, thereby allowing one to treat different boundary conditions within a unified operator-theoretic framework.

The applicability of this formalism relies on suitable regularity assumptions on the underlying geometric background. Throughout this appendix, we shall require that $(N,h)$ is a Riemannian manifold with non-empty boundary $\partial N \ne \emptyset$ and of bounded geometry in the sense of Definition \ref{Def: Bounded_geometry}. This ensures that Sobolev spaces can be consistently defined and they enjoy the expected mapping properties. Most notably, appropriate generalizations of the classical Lions-Magenes trace theorems are available in this setting.

Since our ultimate goal is to apply these results to the Klein-Gordon equation \eqref{Eq: KG equation} on an admissible spacetime $(\mcM,g)$ as per Definition \ref{Def: Standard Static Spacetime} with $\mcM=\mathbb{R}\times\Sigma$, throughout the main body of this work, we will focus on the spatial operator $A_m$ arising from the conformally rescaled Klein-Gordon operator in Equation \eqref{Eq: conformally rescaled Klein-Gordon operator}. For the purposes of the present discussion, however, we recall the construction in a slightly more general form, allowing for arbitrary boundary conditions encoded by pseudodifferential boundary operators of order strictly smaller than two, see also \cite{Dappiaggi-Marta_2020}. Observe that this class encompasses also the static Robin boundary conditions, considered in Chapters \ref{chapter2} and \ref{chapter3}, see Remark \ref{Rmk: robin bcs}. 

\paragraph{Sobolev spaces on Riemannian manifolds with boundary.} In this section, we recall the construction developed in \cite{AmmannGrosseNistor}. Our first goal is to introduce a suitable framework for Sobolev spaces on a Riemannian manifold $(N,h)$, with $\dim N=d-1$ and non-empty boundary $\partial N\neq\emptyset$. More precisely, we shall give a local definition which relies on a suitable partition of unity subordinated to a convenient system of coordinates near the boundary, known as \emph{Fermi coordinates}, \textit{cf}. Definition \ref{Def: Fermi coordinates} below. 

We begin our discussion by fixing the notation used throughout this part.  We denote by $r_{\textrm{inj}}(N)$ and by $r_{\textrm{inj}}(\partial N)$ the injectvity radii of $N$ and $\partial N$, respectively. In addition, let $r_{\partial} \doteq \epsilon_{\partial N}$ be the parameter introduced in item $2.$ of Definition \ref{Def: Bounded_geometry_submanifold}. Let $p \in \partial N$ and consider: 
\begin{itemize}
    \item[\ding{104}] $\exp_p^{\partial N}: B_r^{T_p \partial N}(0) \to B_r^{\partial N}(p),$ which is a diffeomorphism for $r < r_{\mathrm{inj}}(\partial N)$. One may also identify $T_p \partial N$ with $\mathbb{R}^{d-2}$ by means of an orthonormal basis, thus obtaining a diffeomorphism $\exp_p^{\partial N}: B_r^{d-2}(0) \to B_r^{\partial N}(p),$ where $B_r^{d-2}(0)$ is the open ball in $\mathbb{R}^{d-2}$, centred at the origin and with radius $r$.
    \item[\ding{104}] the \emph{normal exponential map} $\exp^\perp: \partial N \times [0, r_\partial) \to N,$ defined by $\exp^\perp(x,t) \doteq \exp^{N}_x(t \nu_x), $ where $\nu$ is a local unit normal vector field to $\partial N$, \textit{cf}, \cite[Eq. (7)]{AmmannGrosseNistor}. 
\end{itemize}
With these ingredients in place, we can define the maps
\begin{equation}
    \label{Eq: maps kappa}
    \begin{cases}
        \rho_p: B^{d-2}_r(0) \times [0, r) \to N, \quad \rho_p(x,t) \doteq \exp^\perp (\exp^{\partial N}_p(x), t), \quad \text{if} \, \, p \in \partial N \\
        \rho_p: B^{d-1}_r(0) \to N, \quad \rho_p(v) \doteq \exp^{N}_p(v), \quad \text{if} \, \, p \in \mathring{N}
    \end{cases}
\end{equation}
whose ranges identify the following sets
\begin{equation}
    \label{Eq: Wp}
    W_p(r) \doteq \begin{cases}
        \rho_p(B^{d-2}_r(0) \times [0, r)) \subset N, \quad \text{if} \, \, p \in \partial N \\
        \rho_p(B^{d-1}_r(0)) = \exp_p^N (B^{d-1}_r(0)) \quad \text{if} \, \, p \in \mathring{N}.
    \end{cases}
\end{equation}

\begin{definition}
\label{Def: Fermi coordinates}
    Let $p \in \partial N$ and denote by 
    \begin{equation}
        \label{Eq: rFC}
        r_{\mathrm{FC}} \doteq \min\left\{\frac{1}{2} r_{\mathrm{inj}}(\partial N), \frac{1}{4} r_{\mathrm{inj}}(N), \frac{1}{2} r_\partial\right\}.
    \end{equation}
For any but fixed $r \in [0, r_{\mathrm{FC}}]$, we call the map 
\begin{equation*}
    \rho_p: B^{d-2}_r(0) \times [0, r) \to W_p(r)
\end{equation*}
a \textbf{Fermi coordinate chart} and the associated coordinates $(x^i, r): W_p(r) \to \mathbb{R}^{d-1} \times [0, \infty)$ are known as \emph{Fermi coordinates around $p$}. 
\end{definition}

Equation \eqref{Eq: Wp}, together with Definition \ref{Def: Fermi coordinates}, suggests that the construction should rely on a suitable covering of $N$, adapted to the distinction between interior and boundary regions. More precisely, on the elements of the covering whose closure is contained in the interior of $N$, we use geodesic normal coordinates, while on those intersecting the boundary $\partial N$, we use Fermi coordinates. This prompts the following definition of "good cover". 

\begin{definition}
    \label{Def: r covering subset}
    Let $(N, h)$, $\mathrm{dim} N = d-1$, be a Riemannian manifold with boundary and of bounded geometry as per Definition \ref{Def: Bounded_geometry}. Under the assumption that $r \in [0, r_{\mathrm{FC}}]$ with $r_{\mathrm{FC}}$ as per Equation \eqref{Eq: rFC}, an \textbf{$r$-covering subset of $N$} is a subset of $N$ consisting of points $\{p_i\}_{i \in I}$, where $I$ is a countable index set, such that: 
    \begin{itemize}
        \item[(i)] For each $p \in N$ and for any $\tilde{r} > 0$, there exists $N_{\tilde{r}} \in \mathbb{N}$ such that the set $$\{i \in I \, | \, d_h(p_i,p) < \tilde{r}\}$$ has at most $N_{\tilde{r}}$ elements, where $d_h(\cdot, \cdot)$ denotes the distance induced by the Riemannian metric $h$. 
        \item[(ii)] For each $i \in I$, either $p_i \in \partial N$ or $d_h(p_i, \partial N) \ge r$, so that $W_i \doteq W_{p_i}(r)$ is well-defined, see Equation \eqref{Eq: Wp}. 
        \item[(iii)] $W_i$ is a covering of $N$, that is,
        $$N \subset \cup_{i=1}^{\infty} W_i.$$
    \end{itemize}
\end{definition}

\begin{remark}
For any $r \in [0, r_{\mathrm{FC}}]$, an $r$-covering subset of $N$ always exists, see \cite[Rmk. 4.6]{GrosseSchneider2013}. In the same setting of Definition \ref{Def: r covering subset}, item $(\mathrm{i})$ entails that the coverings $\{W_i\}$ of $N$ and $\{W_i \cap \partial N\}$ of $\partial N$ are \emph{uniformly locally finite}, namely, $\exists N_0 > 0$ such that each element of the cover intersects at most $N_0$ other sets belonging to such cover. 
\end{remark}

We can now introduce the relevant class of partitions of unity, defined using $r$-covering sets of $N$ as per Definition \ref{Def: r covering subset}. 

\begin{definition}
\label{Def: r partition of unity}
    Consider an $r$-covering set $\{p_i\}_{i \in I}$ of $N$ as per Definition \ref{Def: r covering subset}. We call \textbf{$r$-partition of unity subordinated to $\{p_i\}_{i \in I}$} a partition of unity $\{\phi_i\}_{i \in I}$ of $N$ such that: 
    \begin{itemize}
        \item[(i)] For each $i \in I$, $\mathrm{supp}(\phi_i) \subset W_i$
        \item[(ii)] For any multi-index $\alpha$, there exists a positive constant $C_\alpha > 0$ such that, for all $i \in I$, it holds that $|\partial^\alpha \phi_i| \le C_{\alpha}$, where the derivatives are computed in the normal geodesic coordinates (\textit{resp}., Fermi coordinates) on $W_i$. 
    \end{itemize}
\end{definition}

\begin{remark}
    Note that, given an $r$-covering set with $r \le \frac{1}{4} r_{\mathrm{FC}}$, an associated $r$-uniform partition of unity always exists on account of the fact that $(N, h)$ is of bounded geometry, \textit{cf}., \cite[Lem. 4.8]{GrosseSchneider2013}. 
\end{remark}

Using the notation introduced above, for any $s\in\mathbb{R}$ and for any integer $1 < \ell < \infty$, we define the Sobolev space $H^s_\ell(N)$ by localization as
\begin{equation}
\label{Eq: sobolev spaces on manifolds with boundary}
H^s_\ell(N) \doteq \{u \in \mathcal{D}'(\mathring N) \, | \, |||u||| < \infty\},
\end{equation}
where
\begin{equation}
\label{Eq: Sobolev norm}
|||u||| \doteq \left[\sum_{i \in I} ||(\phi_i u) \circ \rho_i||^\ell_{H^s} \right]^{\frac{1}{\ell}}.
\end{equation}
Here $||\cdot||_{H^s}$ denotes the standard Sobolev norm on either $\mathbb{R}^{d-1}$ or on the half-space $\mathbb{R}^{d-1}_+$, according to whether the corresponding chart lies in the interior of $N$ or intersects $\partial N$. In the latter case, $H^s(\mathbb{R}^{d-1}_+)$ is understood as the restriction space of $H^s(\mathbb{R}^{d-1})$. 

\begin{remark}
\label{Rmk: comparison of approaches}
Let us briefly compare the approach adopted here with the one used in \cite{GrosseSchneider2013,Dappiaggi-Drago_2019}. In these references, Sobolev spaces on manifolds of bounded geometry are described in terms of admissible trivializations. Heuristically speaking, these consist of uniformly locally finite systems of charts, together with subordinate partitions of unity, whose coordinate changes are uniformly controlled and which are compatible with the geodesic atlas $(W^{\mathrm{geo}}_\beta, \rho_\beta^{\mathrm{geo}})$ of the underlying Riemannian manifold.

In this section, instead, we followed the formalism of \cite{AmmannGrosseNistor}, which is tailored to manifolds with boundary. In this setting, the r\^ole of an admissible trivialization is played by an $r$-covering together with an associated $r$-uniform partition of unity. The covering is constructed so that two types of local charts occur: geodesic normal coordinates on sets lying away from the boundary, and Fermi coordinates on sets intersecting $\partial N$. The uniformity assumptions imposed on the $r$-partition of unity ensure the required control of all derivatives in these coordinate systems.

Thus, although the terminology differs, the underlying mechanism is the same: Sobolev norms are defined, or equivalently characterized, by localizing functions with respect to a uniformly controlled partition of unity and then measuring their Euclidean Sobolev regularity in the corresponding local charts. In the language of \cite{GrosseSchneider2013,Dappiaggi-Drago_2019}, the $r$-coverings and $r$-uniform partitions of unity used in \cite{AmmannGrosseNistor} provide the analogue, in the presence of a boundary, of an admissible trivialization. This is why the resulting Sobolev spaces enjoy the same invariance properties under changes of the auxiliary covering and partition of unity.
\end{remark}

The bounded geometry assumptions, together with \cite[Prop. 2.32]{AmmannGrosseNistor}, ensure that this definition is independent, up to equivalence of norms, of the chosen $r$-covering and associated $r$-uniform partition of unity, as clarified by the following proposition.

\begin{propd}
\label{Prop: equivalence of Sobolev norms}
    Let $(N,h)$ be a Riemannian manifolds with boundary and of bounded geometry as per Definition \ref{Def: Bounded_geometry} and let $\{\phi_i\}_{i \in I}$ be a uniform partition of unity subordinated to the $r$-covering set $\{p_i\}$ of $N$. Then the Sobolev norm in Equation \eqref{Eq: Sobolev norm} is equivalent to the usual norm on $H^s_\ell(N)$, \textit{i.e.},  
    $$||u||_{H^s_\ell(N)} \doteq \left[\sum_{j=0}^s ||\nabla^j u||^\ell_{L^\ell(N)}\right]^{\frac{1}{\ell}},$$
\end{propd}
$\nabla$ being the covariant derivative built out of the metric $h$. 

\begin{remark}
In view of Remark \ref{Rmk: comparison of approaches}, Proposition \ref{Prop: equivalence of Sobolev norms} corresponds to \cite[Prop. 14]{Dappiaggi-Drago_2019}, which proves that the definition of Sobolev spaces on $(N,h)$ is independent, up to equivalence of norms, of the choice of an admissible trivialization compatible with the geodesic atlas.
\end{remark}

\begin{remark}
\label{Rmk: subspace H0}
In the more general case in which $(N,h)$ is a manifold with boundary which is not necessarily metrically complete, one can introduce the subspace $H^s_{0,\ell}(N)\subset H^s_\ell(N)$ as the completion of $\mathcal{D}(\mathring N)$ with respect to the norm in Equation \eqref{Eq: Sobolev norm}.
\end{remark}

We conclude this section by stating a counterpart of the trace theorem tailored to this setting.

\begin{theorem}
    \label{Thm: trace theorem}
    Let $(N, h)$ be a Riemannian manifold with boundary and of bounded geometry as per Definition \ref{Def: Bounded_geometry}. For $s \in \mathbb{R}$, denote by $H^s(N) \doteq H^s_2(N)$ and by $H^s_0(N) \doteq H^s_{0, 2}(N)$, see Remark \ref{Rmk: subspace H0}. Then, the restriction map $\mathrm{res}: \mathcal{D}(N) \to \mathcal{D}(\partial N)$, extends to a continuous, surjective map, which we denote by 
\begin{equation}
    \label{Eq: trace map}
    \Gamma: H^s(N) \to H^{s-\frac{1}{2}}(\partial N),
\end{equation}
    for any $s > \frac{1}{2}$. If $s \ge 1$, $\mathrm{ker}(\Gamma) = H^s(N) \cap H^1_0(N).$
\end{theorem}

\paragraph{Boundary triples.} Having established the geometric tools underpinning our analysis, this section is devoted to the discussion of the framework of boundary triples, specifically applied to second-order elliptic differential operators on a Riemannian manifold with boundary and of bounded geometry $(N, h)$, \textit{cf}., Definition \ref{Def: Bounded_geometry}. Throughout this section, let $H$ be a separable, Hilbert space over $\mathbb{C}$ and denote by $S: D(S) \subset H \to H$ a closed, symmetric linear operator.
 \begin{definition}
     \label{Def: boundary triple}
     We call \textbf{boundary triple} for the adjoint $S^*$ a triple $(\mathrm{h}, \gamma_0, \gamma_1)$, where 
     \begin{itemize}
         \item[\ding{104}] $\mathrm{h}$ is a separable Hilbert space over $\mathbb{C}$.
         \item[\ding{104}] $\gamma_i: D(S^*) \to \mathrm{h}$, for $i=0,1$, are linear maps such that the following Green-type identity holds:
         \begin{equation}
             \label{Eq: relation btw gamma0 e gamma1}
             (S^*f, f')_H - (f, S^*f')_H = (\gamma_1 f, \gamma_0f')_{\mathrm{h}} - (\gamma_0 f, \gamma_1 f')_{\mathrm{h}}, \quad \forall f, f' \in D(S^*). 
         \end{equation}
     \end{itemize}
 \end{definition}

\noindent By means of boundary triples, self-adjoint extensions of $S$ can be equivalently characterized in terms of suitable boundary conditions assigned on $\mathrm{h}$. This heuristic idea is made more precise by the following proposition. 

\begin{propd}
    \label{Prop: boundary triples and bcs}
    Let $S: D(S) \subset H \to H$ be a closed, symmetric linear operator. Then, a boundary triples $(\mathrm{h}, \gamma_0, \gamma_1)$ for $S^*$ exists if and only if $S$ has equal deficiency indices. Furthermore, given a closed and densely-defined linear operator $\mathsf{K}: D(\mathsf{K}) \subseteq \mathrm{h} \to \mathrm{h}$, then $$S_\mathsf{K} \doteq S^* \vert_{\operatorname{ker}(\gamma_1 - \mathsf{K} \gamma_0)}: D(S_\mathsf{K}) \to H, \quad D(S_\mathsf{K}) \doteq \{f \in D(S^*) \, \vert \, \gamma_0(f) \in D(\mathsf{K}), \gamma_1(f) = \mathsf{K}\gamma_0(f)\},$$ is a closed extension of $S$. The map $\mathsf{K} \mapsto S_\mathsf{K}$ is one-to-one and it holds that $S^*_\mathsf{K} = S_{\mathsf{K}^*}$. 
\end{propd}

\begin{remark}
\label{Rmk: Dirichlet and Neumann self-adj ext}
Two distinguished self-adjoint extensions of $S$ are obtained by setting
\begin{equation*}
S_0 \doteq S^* \vert_{\ker \gamma_0}
\quad \text{and} \quad
S_1 \doteq S^* \vert_{\ker \gamma_1}.
\end{equation*}
These correspond, respectively, to Dirichlet and Neumann boundary conditions, see also Example \ref{Ex: application to 2nd order elliptic op}. While $S_1$ is recovered from Proposition \ref{Prop: boundary triples and bcs} by choosing $\mathsf{K}=0$, the extension $S_0$ corresponds to a degenerate case and must therefore be included in the analysis separately.
\end{remark}

\begin{remark}
For an operator $S$ as per hypotheses of Proposition \ref{Prop: boundary triples and bcs}, it can be shown that its self-adjoint extensions are in one-to-one correspondence with surjective isometries between the deficiency spaces, \textit{cf.}, Examples \cite[Ex. 18 \& Ex. 20]{Dappiaggi-Drago_2019}
\end{remark}

Before stating the key result of this section, namely the interplay between boundary triples and spectral property of the self-adjoint extensions of the operator under scrutiny, we need an auxiliary lemma, whose proof can be found in \cite[Lem. 21]{Dappiaggi-Drago_2019}.

\begin{lemd}
    Let $S: D(S) \subset H \to H$ be a closed, symmetric operator and consider the corresponding boundary triple $(\mathrm{h}, \gamma_0, \gamma_1)$ as per Definition \ref{Def: boundary triple}. For any self-adjoint extension $S'$ of $S$, $S \subset S' \subset S^*$ denote by $\rho(S')$ the resolvent set of $S'$ and by $\dot{+}$ the direct sum of subspaces. Then, 
    $$D(S^*) = D(S') \dot{+} \mathcal{N}_\lambda (S^*), \quad \mathcal{N}_\lambda(S^*) \doteq \operatorname{ker}(S^*-\lambda \mathbb{I}),$$
    where $\lambda \in \rho(S')$. 
\end{lemd}

\begin{theorem}
\label{Thm: spectrum via boundary triples}
    Let $H$ be a separable Hilbert space over $\mathbb{C}$ and let $S: D(S) \subset H \to H$ be a closed, symmetric linear operator on $H$. Consider $(\mathrm{h}, \gamma_0, \gamma_1)$ the associated boundary triple for $S^*$ as per Definition \ref{Def: boundary triple} and a self-adjoint operator $\mathsf{K}: D(\mathsf{K}) \subset \mathrm{h} \to \mathrm{h}$. Denote by $S_{\mathsf{K}}$ the corresponding self-adjoint extension of $S$ induced by $\mathsf{K}$ and by $\rho, \sigma_p, \sigma_c$ the resolvent, point and continuous spectrum of an operator, respectively. Then, for every $\lambda \in \rho(S_0)$, where $S_0 \doteq S^* \vert_{\operatorname{ker} \gamma_0}$, the following statements hold true: 
    \begin{itemize}
        \item[(i)]  $\lambda \in \rho(S_{\mathsf{K}})$ if and only if $0 \in \rho (\mathsf{K} - M(\lambda))$, where $M$ is the \textbf{Weyl function}, \textit{i.e.}, $$M(\lambda) \doteq \gamma_1 \circ \Gamma(\lambda), \quad \Gamma(\lambda) \doteq [\gamma_0 \vert_{\mathcal{N}_{\lambda} (S^*)}]^{-1}.$$ 
        \item[(ii)] $\lambda \in \sigma_i(S_{\mathsf{K}})$ if and only if $0 \in \sigma_i (\mathsf{K} - M(\lambda))$, with $i = p, c$. 
    \end{itemize}
\end{theorem}

\begin{remark}
    Theorem \ref{Thm: spectrum via boundary triples} implies that it is sufficient to compute the spectra of the Dirichlet self-adjoint extension $S_0$ and of $\mathsf{K} - M(\lambda)$, see Remark \ref{Rmk: Dirichlet and Neumann self-adj ext}, to fully determine the spectrum of the self-adjoint realization $S_\mathsf{K}$. 
\end{remark}

To conclude the section, we discuss an informative example concerning the application of the above framework to the Laplace-Beltrami operator. 

\begin{example}
\label{Ex: application to 2nd order elliptic op}
Let $(N, h)$ be a $(d-1)$-dimensional Riemannian manifold with boundary and of bounded geometry, see Definition \ref{Def: Bounded_geometry}. Consider the Laplace-Beltrami operator $\Delta_h \doteq -h^{ij}\nabla_i \nabla_j$, where $\nabla$ denotes the Levi-Civita connection built out of the metric $h$. Notice that $\Delta_h$ is a closed, symmetric operator on $H \doteq L^2(N)$. Moreover, it is uniformly elliptic on account of the fact that the underlying background is of bounded geometry. Let us introduce the trace maps: 
\begin{equation*}
    \Gamma_0: H^2(N) \to H^{\frac{3}{2}}(\partial N), \quad \Gamma_0(f) \doteq \Gamma(f), 
\end{equation*}
and 
\begin{equation*}
    \Gamma_1: H^2(N) \to H^{\frac{1}{2}}(\partial N), \quad \Gamma_01(f) \doteq -\Gamma(\nabla_n f), 
\end{equation*}
where $\Gamma$ is as per Theorem \ref{Thm: trace theorem} and $n$ is the outward pointing unit normal to $\partial N$. These maps satisfy the following Green's identity
\begin{equation*}
    (\Delta_h^*f_1 , f_2)_H - (f_1, \Delta_h^* f_2)_H = (\Gamma_1 f_1, \Gamma_0 f_2)_\mathsf{h} - (\Gamma_0 f_1, \Gamma_1 f_2)_\mathsf{h}, 
\end{equation*}
for any $f_1, f_2 \in H^2(N) \doteq D_{\mathrm{max}}(\Delta_h^*)$, where $\mathsf{h} \doteq L^2(\partial N)$. Since the pairing on $\mathrm{h}$ extends continuously to a pairing between suitable Sobolev spaces, it holds that for any $(\phi, \psi) \in H^{\frac{1}{2}}(\partial N) \times H^{-\frac{1}{2}}(\partial N)$ and $(\phi', \psi') \in  H^{\frac{3}{2}}(\partial N) \times H^{-\frac{3}{2}}(\partial N)$ we can write 
\begin{equation*}
    (\phi, \psi)_{(-1/2, 1/2)} = (j_+ \phi, j_-\psi)_\mathrm{h}, \quad (\phi', \psi')_{(-3/2, 3/2)} = (i_+ \phi, i_-\psi)_\mathrm{h}, 
\end{equation*}
for suitable isomorphisms
\begin{equation*}
 j_\pm : H^{\pm \frac{1}{2}}(\partial N) \to \mathrm{h}, \quad i_\pm : H^{\pm \frac{3}{2}}(\partial N) \to \mathrm{h}.
\end{equation*}
The notation already indicates that $\mathsf{h}$ is expected to serve as the separable Hilbert space in the candidate boundary triple for $\Delta_h^*$. In addition, the Green identity above for the adjoint is precisely of the form required by the boundary maps $\gamma_i$, $i=0,1$, in Definition \ref{Def: boundary triple}. Thus, it remains only to identify the appropriate trace maps, which in this setting are explicitly given by 
\begin{flalign*}
    \gamma_0 &: H^2(N) \to \mathsf{h}, \quad \gamma_0(f) \doteq i_+\Gamma_0(f) \\
    \gamma_1 &: H^2(N) \to \mathsf{h}, \quad \gamma_1(f) \doteq j_+ \Gamma_1(f).
\end{flalign*}
Hence, $(\mathrm{h}, \gamma_0, \gamma_1)$ is the sought-after boundary triple for $\Delta_h^*$. Furthermore, note that the self-adjoint extension $\Delta_h^* \vert_{\operatorname{ker}\gamma_0}$ coincides with the Dirichlet Laplacian $\Delta_h^* \vert_{H^2(N) \cap H^1_0(N)}$, thus motivating the nomenclature used in Remark \ref{Rmk: Dirichlet and Neumann self-adj ext}. 
\end{example}

\begin{remark}
Notice that the results of Example \ref{Ex: application to 2nd order elliptic op} extend \emph{mutatis mutandis} to the case in which the Laplace--Beltrami operator $\Delta_h$ is supplemented by smooth and bounded zeroth-order terms, as discussed, for instance, in Chapter \ref{chapter3}. A more careful analysis is required if $\Delta_h$ is replaced by a general second-order elliptic differential operator, see \cite[Rmk. 26]{Dappiaggi:2017wvj}.
\end{remark}

\paragraph{Fundamental solutions on spacetimes with timelike boundary.} In this final section, we detail the construction of fundamental solutions for the Klein-Gordon operator $P$ as per Equation \eqref{Eq: KG equation} on a standard static globally hyperbolic manifold with a timelike boundary $(\mcM, g)$, $M = \mathbb{R} \times \Sigma$. In order to apply the results illustrated in the previous sections, we shall require that the Riemannian manifold $(\Sigma, h)$, $h \doteq \iota^*g$ where $\iota: \Sigma \to \mcM$, is of bounded geometry. We recall from Section \ref{Sec: Fundamental solutions and Poisson kernels} that, after a conformal rescaling of the metric, the Klein-Gordon operator $P$ can be written in the form
\begin{equation}
    \label{Eq: KG rescaled APP}
    P = \partial_t^2 + A_m,
\end{equation}
where $A_m$ is a uniformly elliptic differential operator on spatial slices. To $A^*_m$ we can thus associate a boundary triple $(L^2(\partial \Sigma), \gamma_0, \gamma_1)$, where the maps $\gamma_i, i=0,1$ are defined in analogy to Example \ref{Ex: application to 2nd order elliptic op}, albeit accounting for the zeroth order contributions now present in $A_m$, see also \cite[Rmk. 26]{Dappiaggi-Drago_2019}.

Having in mind the characterization of advanced and retarded fundamental solutions given in Definition \ref{Def: SolFond on boundary} as well as the discussion in Section \ref{Sec: Fundamental solutions and Poisson kernels}, we can state the central theorem of this appendix, see \cite[Thm. 30]{Dappiaggi-Drago_2019} for a proof of this result. For the sake of the exposition, we shall state this result in the massless case and for vanishing scalar curvature. 

\begin{theorem}
\label{Thm: 30 Dappiaggi}
Let $(\mcM,g)$ be a $d$-dimensional standard static globally hyperbolic spacetime with timelike boundary, see Definition \ref{Def: Standard Static Spacetime}. Let $(L^2(\partial \Sigma),\gamma_0,\gamma_1)$ be the boundary triple associated with the elliptic operator $A$, and let $\mathsf{K}$ be a densely defined self-adjoint operator on $L^2(\partial \Sigma)$. We denote by
\begin{equation*}
A_{\mathsf{K}}:D(A_\mathsf{K})\subset L^2(\Sigma)\to L^2(\Sigma),
\quad
A_\mathsf{K}\doteq A^*\vert_{D(A_\mathsf{K})},
\quad
D(A_\mathsf{K})\doteq \operatorname{ker}(\gamma_1-\mathsf{K}\gamma_0),
\end{equation*}
the self-adjoint extension of $A$ corresponding to $\mathsf{K}$. Assume furthermore that the spectrum of $A_\mathsf{K}$ is bounded from below. Then there exist unique advanced and retarded Green operators $\mathcal{G}^\pm_\mathsf{K}$ associated with
$$
P_\mathsf{K}\doteq \partial_t^2+A_\mathsf{K}.
$$
They are characterized by the bidistributions in $\mathcal{D}'(\mathring{\mcM} \times \mathring{\mcM})$, see also Convention \ref{Not: convention on complexification of propagators},
$$
G^\pm_\mathsf{K}\doteq \mp \Theta(\pm(t-t'))G_\mathsf{K},
$$
where
\begin{equation}
\label{Eq: Pauli-Jordan propagator with spectral techn}
G_\mathsf{K}(f_1,f_2)
\doteq
\int_{\mathbb{R}^2} dt,ds,
\left(f_1(t),A_\mathsf{K}^{\frac{1}{2}}
\sin\left[A_\mathsf{K}^{\frac{1}{2}}(t-s)\right]f_2(s)\right),
\quad
f_1,f_2\in C^\infty(\mathbb{R},H^\infty(\Sigma)).
\end{equation}
Here $A_\mathsf{K}^{\frac{1}{2}}\sin\left[A_\mathsf{K}^{\frac{1}{2}}(t-s)\right]$ is defined by the spectral calculus for $A_\mathsf{K}$. Moreover, setting
$$
H^\infty_\mathsf{K}\doteq \bigcap_{k\geq 0}D(A_\mathsf{K}^k),
$$
one has
\begin{equation}
\label{Eq: BCs for Kappa}
\mathcal{G}^\pm_\mathsf{K}:\mathcal{D}(\mathring{\mcM})
\to C^\infty(\mathbb{R},H^\infty_\mathsf{K}(\Sigma)),
\quad
\gamma_1(\mathcal{G}^\pm_\mathsf{K}(f))
=
\mathsf{K}\gamma_0(\mathcal{G}^\pm_\mathsf{K}(f)),
\end{equation}
for every $f\in\mathcal{D}(\mathring{\mcM})$.
\end{theorem}

\begin{remark}
\label{Rmk: robin bcs}
Static Robin boundary conditions are recovered by choosing the boundary operator $\mathsf{K}$ to be a multiplication operator on $L^2(\partial\Sigma)$. More precisely, if $\kappa\in \mathbb{R}$, one sets
$$
\mathsf{K}f\doteq \kappa f,
\qquad
f\in L^2(\partial\Sigma).
$$
Then the abstract boundary condition
$$
\gamma_1 u=\mathsf{K}\gamma_0 u
$$
becomes, after identifying $\gamma_0$ and $\gamma_1$ with the Dirichlet and Neumann trace maps in the sense of Example \ref{Ex: application to 2nd order elliptic op}, the Robin boundary condition
$$
\nabla_n u\vert_{\partial\Sigma}=\kappa u\vert_{\partial\Sigma},
$$
up to the sign convention adopted for the normal derivative in the definition of $\gamma_1$. Thus the corresponding self-adjoint extension $A_{ \kappa}$ is the Robin realization of $A$, and the propagators $\mathcal{G}^\pm_\kappa$ are the advanced and retarded propagators with Robin boundary conditions, see Chapter \ref{chapter3} for further details.
\end{remark}

\begin{remark}
In the cases considered in this work, the self-adjoint extensions of $A$ are bounded from below, as can be verified directly from Equation \eqref{Eq: conformally rescaled Klein-Gordon operator}. We shall not address situations in which this assumption may fail, since they are outside the scope of the present analysis.
\end{remark}

\vskip .2cm

\begin{flushright}
  \emph{``I did it for me. I liked it. I was good at it. And...I was alive.''} \\
--- Walter White, \emph{Felina}  
\end{flushright}

  \pagestyle{fancy}
    \fancyhf{}
    \fancyhead[LE,RO]{\chaptermark \ LIST OF PUBLICATIONS}
    \fancyfoot[LE,RO]{\thepage}

\chapter*{List of publications}

\paragraph{Peer-Reviewed: published or accepted for publishing}

\begin{itemize}
 \item[1. ] \textbf{Costeri, B.}, Dappiaggi, C., Rinaldi, P., Savasta, M. (2026). Schauder estimates for germs of distributions on smooth manifolds. Accepted for publication in: {\it Journal of Mathematical Analysis and Applications}. arXiv: 2602.19593 [math-ph], \url{https://doi.org/10.48550/arXiv.2602.19593} 
\item[2. ]	\textbf{Costeri, B.}, Dappiaggi, C., Juárez-Aubry, B. A., and Singh, R. D. (2026). The Hadamard Parametrix on Half-Minkowski with Robin Boundary Conditions: Fundamental Solutions and Hadamard States. In: {\it Annales Henri Poincaré} (pp. 1-50). Springer International Publishing, \url{https://doi.org/10.1007/s00023-026-01702-2}
\item [3. ] Capoferri, M., \textbf{Costeri, B.}, Dappiaggi, C. (2026). Spectral Asymmetry via Pseudodifferential Projections: the massless Dirac operator. {\it Analysis and Mathematical Physics} \textbf{16} (4), 74 \url{https://doi.org/10.1007/s13324-026-01210-w}. 
\item[4. ] \textbf{Costeri, B.}, Dappiaggi, C., and Goi, M. (2026). Conservation Law and Trace Anomaly for the Stress-Energy Tensor of a Self-interacting Scalar Field. In {\it Annales Henri Poincaré}, \textbf{27} (5), pp. 1843-1884. Cham: Springer International Publishing, \url{https://doi.org/10.1007/s00023-025-01580-0}.
\item[5. ] \textbf{Costeri, B.}, Dappiaggi, C. (2025). An Invitation to Quantum Field Theory and to Its Interplay with Microlocal Analysis and PDEs. International Conference on Analysis, PDEs and Applications (pp. 13-21). Cham: Springer Nature Switzerland. \url{https://doi.org/10.1007/978-3-031-89463-3_2} (conference proceeding). 
\item[6. ] Bonicelli, A., \textbf{Costeri, B.}, Dappiaggi, C., and Rinaldi, P. (2024). A microlocal investigation of stochastic partial differential equations for spinors with an application to the Thirring model. In: {\it Mathematical Physics, Analysis and Geometry}, \textbf{27} (3), 16 \\ \url{https://doi.org/10.1007/s11040-024-09488-7}
\end{itemize}

\paragraph{Submitted Manuscripts with Peer-Review}
\begin{itemize}
 \item[1. ] \textbf{Costeri, B.}, Murro, S., Schmid, G. and Singh, R.D. (2026). Hadamard States for Yang-Mills Theory Linearised Around Flat Connections on Globally Hyperbolic Spacetimes. arXiv:2611.36171 [math-ph], \url{https://arxiv.org/abs/2611.36171v1}.
\item[2. ] \textbf{Costeri, B.}, Dappiaggi, C. and Ferrari A. (2026). Projection of massive and interacting conformal theories to the future null infinity. arXiv: 2611.17943 [math-ph], \url{https://arxiv.org/abs/2611.17943}.
\item[3. ] \textbf{Costeri, B.}, Dappiaggi, C., Juárez-Aubry, B.A. (2026). The Hadamard Parametrix on Globally Hyperbolic Spacetimes with Robin Boundary Conditions: Fundamental Solutions and Hadamard States. arXiv: 2609.24465 [math-ph], \url{https://doi.org/10.48550/arXiv.2609.24465} 
\item[4. ] \textbf{Costeri, B.} (2026). A perturbative approach to the Wetterich equation for Bosonic and Fermionic interacting fields. arXiv:2605.22436 [math-ph], \url{https://doi.org/10.48550/arXiv.2605.22436}
\end{itemize}

\pagestyle{fancy}
    \fancyhf{}
    \fancyhead[LE,RO]{\chaptermark \ BIBLIOGRAPHY}
    \fancyfoot[LE,RO]{\thepage}
\printbibliography

\end{document}